\documentclass[12pt]{article}
\IfFileExists{mathrsfs.sty}{\usepackage{mathrsfs}}{}
\usepackage{amsmath,amssymb}
\ifx\pdfoutput\undefined
\else
  \ifnum\pdfoutput>0
  \fi
\fi
\usepackage{longtable,array}
\makeatletter
\newcounter{msTable}
\renewcommand{\themsTable}{\arabic{msTable}}
\newsavebox{\@tabcapbox}
\newcommand{\tablecaption}[1]{%
  \par\nopagebreak\refstepcounter{msTable}%
  \vspace{4pt}\nopagebreak%
  \sbox{\@tabcapbox}{\normalsize\normalfont Table~\themsTable:\def\@tempa{#1}\ifx\@tempa\@empty\else\ #1\fi}%
  \ifdim\wd\@tabcapbox>\linewidth
    {\normalsize\normalfont\noindent Table~\themsTable:\ #1\par}%
  \else
    \hbox to \linewidth{\hfil\usebox{\@tabcapbox}\hfil}%
  \fi
  \vspace{6pt}%
}
\makeatother
\makeatletter
\renewcommand{\@pnumwidth}{2.6em}
\renewcommand{\@tocrmarg}{3.5em}
\makeatother

\newcommand{\appendeqnum}[1]{%
  \refstepcounter{equation}\label{#1}%
  \hspace*{0.5em}\penalty100\hspace*{\fill}\mbox{\normalsize\normalfont(\theequation)}%
}

\providecommand{\sfac}{\sqrt{\frac{M+N}{MN}}}

\renewcommand{\arraystretch}{1.18}
\newcommand{\Tstrut}{\rule{0pt}{3.3ex}}
\newcommand{\Bstrut}{\rule[-1.7ex]{0pt}{0pt}}
\newcommand{\TBstrut}{\Tstrut\Bstrut}
\newcommand{\TDstrut}{\rule{0pt}{4.7ex}}
\newcommand{\BDstrut}{\rule[-3.1ex]{0pt}{0pt}}
\allowdisplaybreaks[4]
\newbox\eqrelbox
\newcommand{\eqop}[1]{\mathrel{\setbox\eqrelbox=\hbox{$\displaystyle =$}\hbox to
\wd\eqrelbox{\hss$\displaystyle #1$\hss}}}
\newdimen\eqhang
\newcommand{\startopeq}[1]{%
  \settowidth{\eqhang}{$\displaystyle #1\;$}%
  \leftskip=\eqhang\relax
  \noindent\hspace*{-\eqhang}$\displaystyle #1 =
}

\ifx\pdfoutput\undefined
  \DeclareRobustCommand{\href}[2]{#2}
  \DeclareRobustCommand{\texorpdfstring}[2]{#1}
\else
  \ifnum\pdfoutput>0
    \IfFileExists{hyperref.sty}{%
      \usepackage[pdfborder={0 0 0}]{hyperref}%
    }{%
      \DeclareRobustCommand{\href}[2]{#2}%
      \DeclareRobustCommand{\texorpdfstring}[2]{#1}%
    }%
  \else
    \DeclareRobustCommand{\href}[2]{#2}
    \DeclareRobustCommand{\texorpdfstring}[2]{#1}
  \fi
\fi

\makeatletter \@addtoreset{equation}{section} \makeatother
\renewcommand{\theequation}{\thesection.\arabic{equation}}

\newcommand{\ba}{\begin{array}}
\newcommand{\ea}{\end{array}}
\newcommand{\beq}{\begin{equation}}
\newcommand{\eeq}{\end{equation}}
\newcommand{\bea}{\begin{eqnarray}}
\newcommand{\eea}{\end{eqnarray}}
\def\bce{\begin{center}}
\def\ece{\end{center}}

\def\nonu{\nonumber}

\def\pa{\partial}

\def\be{\beta}

\def\eps6{{\displaystyle \mathop{\epsilon}^{6}}{}}
\def\g6{{\displaystyle \mathop{g}^{6}}{}}

\def\nab6{{\displaystyle \mathop{\nabla}^{6}}{}}
\def\0{{\sst{(0)}}}
\def\1{{\sst{(1)}}}
\def\2{{\sst{(2)}}}
\def\3{{\sst{(3)}}}
\def\4{{\sst{(4)}}}
\def\5{{\sst{(5)}}}
\def\6{{\sst{(6)}}}
\def\7{{\sst{(7)}}}
\def\8{{\sst{(8)}}}

\def\ba{\begin{array}}
\def\ea{\end{array}}
\def\beq{\begin{equation}}
\def\eeq{\end{equation}}
\def\be{\begin{equation}}
\def\ee{\end{equation}}

\def\eps{\epsilon}

\def\ba{\begin{array}}
\def\ea{\end{array}}
\def\beq{\begin{equation}}
\def\eeq{\end{equation}}
\def\be{\begin{equation}}
\def\ee{\end{equation}}

\def\eps{\epsilon}

\def\eps6{{\displaystyle \mathop{\epsilon}^{6}}{}}

\def\nab6{{\displaystyle \mathop{\nabla}^{6}}{}}

\newcommand{\bean}{\begin{eqnarray*}}
\newcommand{\eean}{\end{eqnarray*}}

\begin{document}
\thispagestyle{empty} \addtocounter{page}{-1}
\begin{flushright}
\end{flushright}

\vspace*{1.3cm}

\centerline{\Large \bf The Neutral and Charged Superspin-$3$ Multiplets}
\vspace*{0.3cm}
\centerline{\Large \bf in the ${\cal N}=2$
%  Supersymmetric
  Grassmannian-like
  Coset Model}
\vspace*{1.0cm}
\centerline{\bf Changhyun Ahn$^{\dagger,\ast, \star,}$\footnote{CA is a visitor to
Seoultech
and a professor emeritus at
Kyungpook National University.} and Minsu Kang$^{\star}$}

\vspace*{1.0cm}
\centerline{\it $\dagger$ Institute of Convergent Fundamental Studies,
Seoultech, Seoul 01811, Korea}
%\vspace*{0.8cm}
\centerline{\it $\ast$ Center for High Energy Physics,
Kyungpook National University, Daegu 41566, Korea}
%\vspace*{0.8cm}
\centerline{\it $\star$ Department of Physics, Kyungpook National University, Daegu 41566, Korea}
\vspace*{0.8cm}
\centerline{ \href{mailto:ahn@knu.ac.kr}{\texttt{ahn@knu.ac.kr}},
  \qquad
 \href{mailto:d1565@naver.com}{\texttt{d1565@naver.com}}}
\vskip1.8cm

\centerline{\bf Abstract}
\vspace*{0.5cm}

We construct the singlet and nonsinglet
superspin-$3$ multiplets of spins
$(3, \frac{7}{2}, \frac{7}{2},4)$ in the ${\cal N}=2$ supersymmetric
Grassmannian-like coset model.
We obtain the nonsinglet superspin-$2$ multiplet
of spins $(2, \frac{5}{2}, \frac{5}{2}, 3)$
with two indices where the second and the third components were known
previously.
The complete OPEs where the sum of
spins of the left-hand side is less than or equal to 5
together with the 't~Hooft-like large $(N, k)$ limit are found. 

\vfill
\baselineskip=18pt
\newpage
\setcounter{footnote}{0}
\renewcommand{\theequation}{\arabic{section}\mbox{.}\arabic{equation}}

\tableofcontents

%%%%%%%%%%%%%%%%%%%%%%%%%%%%%%%%%%%%%%%%%%%%%%%%%%%%%%%%
%%%%%%%%%%%%%%%%%%%%%%%%%%%%%%%%%%%%%%%%%%%%%%%%%%%%%%
% =========================================================================
% Section 1: Introduction (empty placeholder, matching 2. 123456ABC.pdf)
% =========================================================================
\section{Introduction}

The extended symmetries in two dimensional conformal field theory
do not lead to algebras with linear defining relations.
Operator products are written as multilinear expressions
in the generating currents. The standard example is the
$W_3$ algebra \cite{Zamolodchikov} by Zamolodchikov.
The right-hand side of
the operator product expansion (OPE) of the primary spin-$3$
current with itself contains the nonlinear term obtained from the
spin-$2$ current (stress-energy tensor). More precisely,
the right-hand side consists of the spin-$2$ current
(and its descendants) and the spin-$4$ current (and its
descendant). This spin-$4$ current  is quasiprimary
and is obtained from the composite of spin-$2$ current with derivatives.
There are no new additional currents on the right-hand side.
On the other hand, in the construction of the Casimir algebra,
the OPE of the spin-$3$ current (the third-order Casimir operator)
with itself gives rise to a new spin-$4$ primary operator
(and its descendant)
which cannot be expressed in terms of the second and the third-
order Casimir operators \cite{BBSS88a,BBSS88b,BS93}
as well as the right-hand side of the corresponding OPE in
the above $W_3$ algebra.

In the ${\cal N}=2$ supersymmetric coset model
\cite{Creutzig1306,CH1906},
the last component (spin-$2$) of the nonsinglet superspin-$1$
multiplet of spins
$(1, \frac{3}{2}, \frac{3}{2},2)$ and
the singlet and nonsinglet superspin-$2$ multiplets
of spins $(2,
\frac{5}{2}, \frac{5}{2},3)$
were found in \cite{Ahn2107}.
The main idea was to use the expression of the
singlet and nonsinglet spin-$3$ currents having only bosons
found in \cite{Creutzig1812}.
In the context of the previous paragraph,
it is natural to ask what are
the singlet and the nonsinglet superspin-$3$ multiplets
of spins $(3, \frac{7}{2}, \frac{7}{2},4)$
where the last components are given by
the singlet and the nonsinglet spin-$4$ currents having  fermions.
Recently, in the bosonic coset model \cite{Creutzig1306},
the singlet and nonsinglet spin-$4$ currents having
only bosons were obtained in
\cite{AhnKang2505}.
Then we can go one step further from the description of \cite{Ahn2107}
by increasing the spins by one.
As described in \cite{AhnKang2505}, we construct the ${\cal N}=2$
``rectangular'' (or matrix valued) W-algebra \cite{Arakawa1403}
between the lower spin
currents. We also predict the nonlinear Poisson algebra from colored
gravity \cite{Joung1712}
in three dimensions according to our results in this paper.
Moreover, given the nonsinglet superspin-$1$ multiplet
and the singlet and nonsinglet superspin-$2$ multiplets,
in order to complete the OPEs between these superspin multiplets,
the construction of the singlet and nonsinglet superspin-$3$
multiplets is crucial.

% =========================================================================
%%%%%%%%%%%%%%%%%%%%%%%%%%%%%%%%%%%%%%%%%%%%%%%%%%%%
%%%%%%%%%%%%%%%%%%%%%%%%%%%%%%%%%%%%%%%%%%%%%%%%%%%%%%

In Section 2, we review the previous works in
\cite{Creutzig1306,CH1906,Ahn2107,Creutzig1812}.
The four spin-$\frac{7}{2}$ currents
$\hat{G}^{\pm (\frac{7}{2}),0}$ and $\hat{G}^{\pm (\frac{7}{2}),a}$
(given in Appendix~A)
are obtained newly.
In Section 3, we construct the singlet superspin-$3$ multiplet.
In Section 4, the nonsinglet superspin-$3$ multiplet is obtained.
In Section 5,  we construct the nonsinglet superspin-$2$ multiplet
with two indices where the first and the last components are found
newly.
In Section 6, the complete OPEs where the sum of
spins of the left-hand side is less than or equal to 5 are found. 
In Section 7, we summarize what we have obtained and
the future directions are included.
In Appendices A--G, the details of previous sections are presented.

Throughout this work, baseline symbolic OPE calculations
are evaluated using
the \texttt{OPEdefs} package~\cite{Thielemans91} in
\textit{Mathematica}~\cite{Mathematica13}. For the higher-spin channels, the
resulting linear-algebraic matrix systems and rational interpolations of the couplings are implemented and cross-checked in
\textit{Python} (using \texttt{SymPy}~\cite{SymPy2017} and
\texttt{NumPy}~\cite{NumPy2020}) and \textit{C}.

%%%%%%%%%%%%%%%%%%%%%%%%%%%%%%%%%%%%%%%%%%%%%%%%%%%%%%%%%%%%
%%%%%%%%%%%%%%%%%%%%%%%%%%%%%%%%%%%%%%%%%%%%%%%%%%%%%%  
% Section 2: Review
  % =========================================================================
%%%%%%%%%%%%%%%%%%%%%%%%%%%%%%%%%%%%%%%%%%%%%%%%%%%%%%
%%%%%%%%%%%%%%%%%%%%%%%%%%%%%%%%%%%%%%%%%%%%%%%%%%%%%%%%%

%%%%%%%%%%%%%%%%%%%%%%%%%%%%%%%%%%%%%%%%%%%%%%%%%%%%%%%%%%%%%%%%  
\section{Review}
\label{sec:2}
%%%%%%%%%%%%%%%%%%%%%%%%%%%%%%%%%%%%%%%%%%%%%%%%%%%%%%%%%%%%%%%%

%%%%%%%%%%%%%%%%%%%%%%%%%%%%%%%%%%%%%%%%%%%%%%%%%%%%%%%%%%%%%%  
\subsection{\texorpdfstring{The fundamental OPEs
   in the bosonic  Grassmannian-like coset model}{Fundamental
Currents and Charged
and Neutral Currents in the Bosonic Coset (arXiv:2011.11240 and arXiv:2505.12708)}}
%%%%%%%%%%%%%%%%%%%%%%%%%%%%%%%%%%%%%%%%%%%%%%%%%%%%%%%%%%%%%%%

The bosonic Grassmannian-like coset model~\cite{Creutzig1306,Creutzig1812} is given by
\begin{equation}
\frac{SU(N+M)_k}{SU(N)_k \times U(1)_{kNM(N+M)}}\,. \label{eq:2.1}
\end{equation}
Under the decomposition of $SU(N+M)$ into $SU(N) \times SU(M)$, the adjoint representation of
  $SU(N+M)$ breaks into
\begin{equation}
  {\bf (N+M)^2 - 1} \;\rightarrow\; {\bf (N^2-1, 1)} \oplus
  {\bf (1, M^2-1)} \oplus {\bf (1, 1)} \oplus {\bf (N, \overline{M})}
  \oplus
  {\bf (\overline{N}, M)}\,. \label{eq:2.2}
\end{equation}
The generators for each factor are denoted by
\begin{equation}
\bigl(t^\alpha,\, t^a,\, t^{u(1)},\, t^{(\rho\bar{i})},\, t^{(\bar{\sigma}j)}\bigr)\,,
  \label{eq:2.3}
\end{equation}
with the metric normalized as \cite{Creutzig1812}
\begin{align}
\mathrm{Tr}(t^\alpha t^\beta) &= \delta_{\alpha\beta}\,, & \mathrm{Tr}(t^a t^b) &= \delta_{ab}\,,
  \nonumber\\
\mathrm{Tr}(t^{u(1)} t^{u(1)}) &= 1\,, & \mathrm{Tr}\bigl(t^{(\rho\bar{i})}
  t^{(\bar{\sigma}j)}\bigr) &= \delta_{\rho\bar{\sigma}}\delta_{j\bar{i}}\,, \label{eq:2.4}
\end{align}
where $\alpha, \beta = 1, 2, \dots, (N^2-1)$ and $a, b = 1, 2, \dots, (M^2-1)$, while the
  fundamental indices $\rho$ of $SU(N)$ and $j$ of $SU(M)$ run over $\rho = 1, \dots, N$ and $j = 1,
  \dots, M$, and the antifundamental indices $\bar{\sigma}$ of $SU(N)$ and $\bar{i}$ of $SU(M)$ run
  over $\bar{\sigma} = 1, \dots, N$ and $\bar{i} = 1, \dots, M$.
%  Following standard $SU(N)$ and
%  $SU(M)$ Lie-algebra conventions~\cite{Azcarraga9706,Haber21},
The totally
  antisymmetric $f$ symbols and totally symmetric $d$ symbols are given by \cite{Creutzig1812}
\begin{align}
\mathrm{Tr}([t^\alpha, t^\beta] t^\gamma) &= i f^{\alpha\beta\gamma}\,, & \mathrm{Tr}([t^a, t^b]
  t^c) &= i f^{abc}\,, \nonumber\\
\mathrm{Tr}(\{t^\alpha, t^\beta\} t^\gamma) &= d^{\alpha\beta\gamma}\,, & \mathrm{Tr}(\{t^a, t^b\}
  t^c) &= d^{abc}\,, \label{eq:2.5}
\end{align}
and
\begin{align}
i f^{(\rho\bar{i})(\bar{\sigma}j)u(1)} &=
  \sqrt{\frac{M+N}{MN}}\,\delta_{j\bar{i}}\delta_{\rho\bar{\sigma}}\,, &
i f^{(\rho\bar{i})(\bar{\sigma}j)\alpha} &=
  \delta_{\rho\bar{\tau}}\delta_{\lambda\bar{\sigma}}\delta_{j\bar{i}}\,t^\alpha_{\lambda\bar{\tau}}\,,
  \nonumber\\
i f^{(\rho\bar{i})(\bar{\sigma}j)a} &=
  -\,\delta_{\rho\bar{\sigma}}\delta_{k\bar{i}}\delta_{j\bar{l}}\,t^a_{k\bar{l}}\,. \label{eq:2.6}
\end{align}

The nontrivial $SU(N+M)$ spin-$1$ currents satisfy the OPEs
\cite{Creutzig1812}
\begin{align}
J^\alpha(z)\,J^\beta(w) &= \frac{1}{(z-w)^2}\,k\,\delta_{\alpha\beta} + \frac{1}{(z-w)}\,i
  f^{\alpha\beta\gamma} J^\gamma(w) + \cdots\,, \nonumber\\
J^\alpha(z)\,J^{(\rho\bar{i})}(w) &= \frac{1}{(z-w)}\,i f^{\alpha(\rho\bar{i})(\sigma\bar{j})}
  J^{(\sigma\bar{j})}(w) + \cdots\,, \nonumber\\
J^\alpha(z)\,J^{(\bar{\rho}i)}(w) &= \frac{1}{(z-w)}\,i f^{\alpha(\bar{\rho}i)(\bar{\sigma}j)}
  J^{(\bar{\sigma}j)}(w) + \cdots\,, \nonumber\\
J^a(z)\,J^b(w) &= \frac{1}{(z-w)^2}\,k\,\delta_{ab} + \frac{1}{(z-w)}\,i f^{abc} J^c(w) + \cdots\,,
  \nonumber\\
J^a(z)\,J^{(\rho\bar{i})}(w) &= \frac{1}{(z-w)}\,i f^{a(\rho\bar{i})(\sigma\bar{j})}
  J^{(\sigma\bar{j})}(w) + \cdots\,, \nonumber\\
J^a(z)\,J^{(\bar{\rho}i)}(w) &= \frac{1}{(z-w)}\,i f^{a(\bar{\rho}i)(\bar{\sigma}j)}
  J^{(\bar{\sigma}j)}(w) + \cdots\,, \nonumber\\
J^{u(1)}(z)\,J^{u(1)}(w) &= \frac{1}{(z-w)^2}\,k + \cdots\,, \nonumber\\
J^{u(1)}(z)\,J^{(\rho\bar{i})}(w) &= \frac{1}{(z-w)}\,i f^{u(1)(\rho\bar{i})(\sigma\bar{j})}
  J^{(\sigma\bar{j})}(w) + \cdots\,, \nonumber\\
J^{u(1)}(z)\,J^{(\bar{\rho}i)}(w) &= \frac{1}{(z-w)}\,i f^{u(1)(\bar{\rho}i)(\bar{\sigma}j)}
  J^{(\bar{\sigma}j)}(w) + \cdots\,, \nonumber\\
J^{(\rho\bar{i})}(z)\,J^{(\bar{\sigma}j)}(w) &=
  \frac{1}{(z-w)^2}\,k\,\delta_{\rho\bar{\sigma}}\delta_{j\bar{i}} + \frac{1}{(z-w)}\Bigl[i
  f^{(\rho\bar{i})(\bar{\sigma}j)u(1)} J^{u(1)} + i f^{(\rho\bar{i})(\bar{\sigma}j)\alpha} J^\alpha
  \nonumber\\
&\eqop{+} i f^{(\rho\bar{i})(\bar{\sigma}j)a} J^a\Bigr](w) + \cdots\,. \label{eq:2.7}
\end{align}
The regular OPEs are as follows:
\begin{align}
J^\alpha(z)\,J^a(w) &= 0 + \cdots\,, & J^\alpha(z)\,J^{u(1)}(w) &= 0 + \cdots\,, &
  J^a(z)\,J^{u(1)}(w) &= 0 + \cdots\,, \nonumber\\
J^{(\rho\bar{i})}(z)\,J^{(\sigma\bar{j})}(w) &= 0 + \cdots\,, &
  J^{(\bar{\rho}i)}(z)\,J^{(\bar{\sigma}j)}(w) &= 0 + \cdots\,. \label{eq:2.8}
\end{align}
The Sugawara stress-energy
tensor $T_{\mathrm{boson}}(w)$,
whose explicit coset realization is given in~\eqref{eq:2.9} of
Appendix~\ref{app:sec2_empty}, has central charge
\begin{align}
c_{\mathrm{boson}} &= \frac{k\bigl((N+M)^2 - 1\bigr)}{k+M+N} - \frac{k(N^2-1)}{k+N} - 1 \nonumber\\
&= \frac{(-k^2 + k^2 M^2 - 2kN - MN + 2k^2 MN + k M^2 N - N^2 + k M N^2)}{(k+N)(k+M+N)}\,.
  \label{eq:2.10}
\end{align}
The explicit coset realization
for
  higher-spin currents is given by  Appendix~\ref{app:sec2_empty}.

%%%%%%%%%%%%%%%%%%%%%%%%%%%%%%%%%%%%%%%%%%%%%%%%%
\subsection{\texorpdfstring{The singlet superspin-$1$ multiplet}{The N = 2 Supersymmetric Grassmannian Coset and Singlet Currents of Spins (1, 3/2,
    3/2, 2) (arXiv:2107.01781, Section 2 and Appendix A)}}
%%%%%%%%%%%%%%%%%%%%%%%%%%%%%%%%%%%%%%%%%%%%%%%%%%%%%%%%%%%%

The
$\mathcal{N}=2$
supersymmetric version of
the Grassmannian-like coset model is given by
\cite{Creutzig1306,CH1906}
\begin{equation}
\frac{SU(N+M)_k \times SO(2NM)_1}{SU(N)_{k+M} \times U(1)_{NM(N+M)(k+N+M)}}\,. \label{eq:2.11}
\end{equation}
The $NM$ complex fermions of spin-$\frac{1}{2}$ in the $SO(2NM)_1$ factor satisfy the OPE
\begin{equation}
\psi^{(\rho\bar{i})}(z)\,\psi^{(\bar{\sigma}j)}(w) =
  \frac{1}{(z-w)}\,\delta_{\rho\bar{\sigma}}\delta_{j\bar{i}} + \cdots\,. \label{eq:2.12}
\end{equation}
From these complex fermions, the fermionic $SU(N)$ currents $J^\alpha_f$, $SU(M)$ currents $J^a_f$,
and $U(1)$ current $J^{u(1)}_f$ are defined by the fermion
bilinears in  Appendix~\ref{app:sec2_empty} \cite{CH1906}.
The currents in the denominator of the coset are
\begin{equation}
J^\alpha + J^\alpha_f\,, \qquad \sqrt{MN(M+N)}\,J^{u(1)} + (M+N)\,J^{u(1)}_f\,. \label{eq:2.14}
\end{equation}

The OPEs between the fermionic spin-$1$ currents are
given by \cite{Ahn2107}:
\begin{align}
J^\alpha_f(z)\,J^\beta_f(w) &= \frac{1}{(z-w)^2}\,M\,\delta_{\alpha\beta} + \frac{1}{(z-w)}\,i
  f^{\alpha\beta\gamma} J^\gamma_f(w) + \cdots\,, \nonumber\\
J^a_f(z)\,J^b_f(w) &= \frac{1}{(z-w)^2}\,N\,\delta_{ab} + \frac{1}{(z-w)}\,i f^{abc} J^c_f(w) +
  \cdots\,, \nonumber\\
J^{u(1)}_f(z)\,J^{u(1)}_f(w) &= \frac{1}{(z-w)^2}\,MN + \cdots\,, \nonumber\\
J^\alpha_f(z)\,J^a_f(w) &= 0 + \cdots\,, \quad J^\alpha_f(z)\,J^{u(1)}_f(w) = 0 + \cdots\,, \quad
  J^a_f(z)\,J^{u(1)}_f(w) = 0 + \cdots\,. \label{eq:2.15}
\end{align}
The coset realization of
the generators of the $\mathcal{N}=2$ superconformal algebra
is given by  Appendix~\ref{app:sec2_empty} 
and the central charge is 
\begin{equation}
c = \frac{3MNk}{(k+M+N)} + \frac{(k+N)(M^2-1)}{(k+M+N)}
  = \frac{(kM^2 + 3kMN - k + M^2 N - N)}{(k+M+N)}\,. \label{eq:2.17}
\end{equation}
The ${\cal N}=2$ superconformal algebra is given by
\begin{align}
K(z)\,K(w) &= \frac{1}{(z-w)^2}\,\frac{kMN}{k+M+N} + \cdots\,, \nonumber\\
K(z)\,G^+(w) &= \frac{1}{(z-w)}\,G^+(w) + \cdots\,, \qquad K(z)\,G^-(w) = -\frac{1}{(z-w)}\,G^-(w) +
  \cdots\,, \nonumber\\
K(z)\,T(w) &= \frac{1}{(z-w)^2}\,K(w) + \cdots\,, \qquad G^\pm(z)\,G^\pm(w) = 0 + \cdots\,,
  \nonumber\\
G^+(z)\,G^-(w) &= \frac{1}{(z-w)^3}\,kMN + \frac{1}{(z-w)^2}\,(k+M+N)\,K(w) \nonumber\\
&\eqop{+} \frac{1}{(z-w)}\Biggl[\frac{1}{2}(k+M+N)\,\partial K \nonumber\\
&\eqop{+} (k+M+N)\left(T - \frac{1}{2(k+M+N)}(J^a + J^a_f)(J^a + J^a_f)\right)\Biggr](w) + \cdots\,,
  \nonumber\\
T(z)\,G^\pm(w) &= \frac{1}{(z-w)^2}\,\frac{3}{2}\,G^\pm(w) + \frac{1}{(z-w)}\,\partial G^\pm(w) +
  \cdots\,, \nonumber\\
T(z)\,T(w) &= \frac{1}{(z-w)^4}\,\frac{c}{2} + \frac{1}{(z-w)^2}\,2\,T(w) +
  \frac{1}{(z-w)}\,\partial T(w) + \cdots\,. \label{eq:2.18}
\end{align}
The singlet superspin-$1$ multiplet
is
given by
\bea
(K, G^+, G^-, T)
\label{SCA}
\eea
of spins $(1, \frac{3}{2}, \frac{3}{2}, 2)$.

%%%%%%%%%%%%%%%%%%%%%%%%%%%%%%%%%%%%%%%%%%%%%%%%%%%%%%%%%%%%
\subsection{\texorpdfstring{The nonsinglet superspin-$1$ multiplet}{The Nonsinglet Multiplet of
Spins
(1, 3/2, 3/2, 2) and OPEs with Ka (arXiv:2107.01781, Sections 2.2 and 3)}}
%%%%%%%%%%%%%%%%%%%%%%%%%%%%%%%%%%%%%%%%%%%%%%%%%%%%%%%%%%%%%%%%%

The nontrivial nonsinglet superspin-$1$ multiplet is given by
\cite{Ahn2107}
\begin{equation}
\Bigl(J^a_f,\, G^{+,a},\, G^{-,a},\, W^{+(2),a}\Bigr)\,, \label{eq:2.19}
\end{equation}
of spins $(1, \frac{3}{2}, \frac{3}{2}, 2)$.
The explicit coset realization of
these currents is given
in  Appendix~\ref{app:sec2_empty}.
Their OPEs with the generators of ${\cal N}=2$ superconformal
algebra are given by \cite{Ahn2107}
\begin{align}
K(z)\,J^a_f(w) &= 0 + \cdots\,, \qquad K(z)\,G^{\pm,a}(w) = \pm\frac{1}{(z-w)}\,G^{\pm,a}(w) +
  \cdots\,, \nonumber\\
K(z)\,W^{+(2),a}(w) &= \frac{1}{(z-w)^2}\bigl[N J^a - k J^a_f\bigr](w) + \cdots\,, \nonumber\\
G^+(z)\,J^a_f(w) &= \frac{1}{(z-w)}\,G^{+,a}(w) + \cdots\,, \qquad G^+(z)\,G^{+,a}(w) = 0 +
  \cdots\,, \nonumber\\
G^+(z)\,G^{-,a}(w) &= \frac{1}{(z-w)^2}\bigl[N J^a - k J^a_f\bigr](w) \nonumber\\
&\eqop{+} \frac{1}{(z-w)}\left[\frac{1}{2}(N\partial J^a - k\partial J^a_f) + W^{+(2),a}\right](w) +
  \cdots\,, \nonumber\\
G^+(z)\,W^{+(2),a}(w) &= \frac{1}{(z-w)^2}\,\frac{3}{2}(k+N)\,G^{+,a}(w) +
  \frac{1}{(z-w)}\,\frac{1}{2}(k+N)\,\partial G^{+,a}(w) + \cdots\,, \nonumber\\
G^-(z)\,J^a_f(w) &= -\frac{1}{(z-w)}\,G^{-,a}(w) + \cdots\,, \qquad G^-(z)\,G^{-,a}(w) = 0 +
  \cdots\,, \nonumber\\
G^-(z)\,G^{+,a}(w) &= \frac{1}{(z-w)^2}\bigl[-N J^a + k J^a_f\bigr](w) \nonumber\\
&\eqop{+} \frac{1}{(z-w)}\left[\frac{1}{2}(-N\partial J^a + k\partial J^a_f) + W^{+(2),a} + i f^{abc}
  J^b J^c_f\right](w) + \cdots\,, \nonumber\\
G^-(z)\,W^{+(2),a}(w) &= \frac{1}{(z-w)^2}\,\frac{1}{2}(3k+2M+3N)\,G^{-,a}(w) \nonumber\\
&\eqop{+} \frac{1}{(z-w)}\Bigl[\frac{1}{6}(3k+2M+3N)\,\partial G^{-,a} + i f^{abc} J^b G^{-,c}
  - i f^{abc} G^{-,b} J^c_f \nonumber\\
&\eqop{-} \frac{M}{3}\,\partial G^{-,a}\Bigr](w) + \cdots\,, \nonumber\\
T(z)\,\Phi^a(w) &= \frac{1}{(z-w)^2}\,h\,\Phi^a(w) + \frac{1}{(z-w)}\,\partial\Phi^a(w) + \cdots,
%  \nonumber\\
  %&\quad \bigl(\Phi^a \in \{J^a_f, G^{\pm,a}, W^{+(2),a}\}\bigr)\,.
  \label{eq:2.21}
\end{align}
where $\Phi^a$ at the last equation of
(\ref{eq:2.21})
stands for the nonsinglet superspin-$1$ multiplet
and $h$ is the spin.

Furthermore, the OPEs
between the supercurrents
$G^\pm(z)$ and the bosonic spin-$2$ current $K^a(w)$ are
given by \cite{Ahn2107}
\begin{align}
G^\pm(z)\,K^a(w) &= -\frac{1}{(z-w)^2}\,\frac{2(k^2-1)(2k+M+N)}{k(2k+M)}\,G^{\pm,a}(w) \nonumber\\
&\eqop{+} \frac{1}{(z-w)}\left[-\frac{2(k^2-1)(2k+M+N)}{3k(2k+M)}\,\partial G^{\pm,a} +
  V^{\pm(\frac{5}{2}),a}\right](w) + \cdots\,, \label{eq:2.22}
\end{align}
where the primary spin-$\frac{5}{2}$ currents
$V^{\pm(\frac{5}{2}),a}(w)$ are given in \cite{Ahn2107}.

%%%%%%%%%%%%%%%%%%%%%%%%%%%%%%%%%%%%%%%%%%%%%%%%%%%%%%%%
\subsection{\texorpdfstring{The singlet superspin-$2$
  multiplet}{The Singlet Multiplet of Spins (2, 5/2, 5/2, 3)
    (arXiv:2107.01781, Section 4)}}
%%%%%%%%%%%%%%%%%%%%%%%%%%%%%%%%%%%%%%%%%%%%%%%%%%%%%%%%%%

Acting with
the supercurrents
$G^\pm(z)$ on the bosonic singlet spin-$3$ current $W^{(3)}(w)$ yields \cite{Ahn2107}
\begin{align}
G^\pm(z)\,W^{(3)}(w) &= \mp\frac{1}{(z-w)^3}\,\frac{(k^2-1)(k^2-4)(k+M+N)(2k+M+N)}{k^2 M(k+M)(k+2M)}
  \nonumber\\
&\eqop{\times} (3k+2M+2N)\,b_1\,G^\pm(w) \nonumber\\
&\eqop{\pm} \frac{1}{(z-w)^2}\,G^{\pm(\frac{5}{2}),0}(w) +
  \frac{1}{(z-w)}\left[\hat{G}^{\pm(\frac{7}{2}),0} \pm \frac{1}{4}\,\partial
  G^{\pm(\frac{5}{2}),0}\right](w) + \cdots\,, \label{eq:2.23}
\end{align}
where the first-order pole defines the
%$26$-term
spin-$\frac{7}{2}$ singlet currents~\cite{Ahn2107}
\begin{equation}
  \hat{G}^{\pm(\frac{7}{2}),0}(w) \equiv G^\pm(z)\,W^{(3)}(w)
  \Bigg|_{\text{pole-1}} \mp
  \frac{1}{4}\,\partial G^{\pm(\frac{5}{2}),0}(w)\,, \label{eq:Ghat0_def}
\end{equation}
and the highest spin-$3$ current can be obtained
from the second-order pole of (\ref{eq:2.23})
by calculating  
\begin{equation}
W^{+(3),0}(w) \equiv G^-(z)\,G^{+(\frac{5}{2}),0}(w)\Bigg|_{\text{pole-1}} - \frac{1}{4}\,\partial
  W^{-(2),0}(w)\,. \label{eq:2.24}
\end{equation}
Moreover, the lowest spin-$2$ current can be
obtained by computing the OPEs of the supercurrents
with the above spin-$\frac{5}{2}$ currents.
See also (\ref{eq:2.25}).

The OPEs of the singlet superspin-$2$ multiplet\footnote{
The following relation holds
\begin{align*}
  W^{-(2),0}(w) &= c_1\,T(w) + c_2\,T_B(w) + c_3\,J^a J^a(w)
  + c_4\,J^a J_f^a(w) + c_5\,J_f^a J_f^a(w)
\notag \\
&= c_1 \left( T(w) - \frac{1}{2(k+M+N)}\,(J^a + J_f^a)(J^a + J_f^a)(w) \right)
+ c_2 \left( T_B(w) - \frac{1}{2(k+M)}\,J^a J^a(w) \right),
\end{align*}
where $T_B(w) \equiv T_{\mathrm{boson}}(w)$
in Appendix A and the five non-vanishing coefficients
%(with $c_{\partial K} = c_{K^2} = 0$)
are given in terms of $b_1$ in~\eqref{eq:sec6-a1b1-norm1} by
\begin{align*}
c_1 &= \frac{2\,(k^2 - 1)(k^2 - 4)(k + M + N)^2(2k + M + N)(3k + 2M + 2N)}
{k^2\,M\,(k + M)(k + 2M)}\,b_1\,,
\notag \\
c_2 &= -\frac{6\,(k^2 - 4)(k + N)(k + M + N)^2(3k + 2M + 2N)}
{k\,M\,(k + 2M)}\,b_1\,,
\notag \\
c_3 &= \frac{(k^2 - 4)(k + M + N)(3k + 2M + 2N)
\bigl[k^3 + (2M + 5N)k^2 + (3MN + 3N^2 + 2)k + M + N\bigr]}
{k^2\,M\,(k + M)(k + 2M)}\,b_1
\nonu \\
&= -\frac{c_1}{2(k+M+N)} - \frac{c_2}{2(k+M)}\,,
\notag \\
c_4 &= -\frac{c_1}{k + M + N}\,,
\qquad
c_5 = -\frac{c_1}{2(k + M + N)}\,.
\end{align*}
The bosonic stress-energy tensor enters into the lowest component of
this multiplet.
}
\bea
\Bigl(W^{-(2),0}, G^{+(\frac{5}{2}),0}, G^{-(\frac{5}{2}),0}, W^{+(3),0}
\Bigr)
\label{singlettwo}
\eea
with the generators of the
${\cal N}=2$ superconformal algebra
can be summarized by 
\begin{align}
K(z)\,W^{-(2),0}(w) &= \frac{1}{(z-w)^2}\,\frac{2(k^2-1)(k^2-4)(k+M+N)^2(2k+M+N)}{k^2 M(k+M)(k+2M)}
  \nonumber\\
&\eqop{\times} (3k+2M+2N)\,b_1\,K(w) + \cdots\,, \nonumber\\
K(z)\,G^{\pm(\frac{5}{2}),0}(w) &= \mp\frac{1}{(z-w)^2}\,\frac{(k^2-1)(k^2-4)(k+M+N)(2k+M+N)}{k^2
  M(k+M)(k+2M)} \nonumber\\
&\eqop{\times} (3k+2M+2N)\,b_1\,G^\pm(w) \pm \frac{1}{(z-w)}\,G^{\pm(\frac{5}{2}),0}(w) + \cdots\,,
  \nonumber\\
K(z)\,W^{+(3),0}(w) &= \frac{1}{(z-w)^2}\Biggl[-W^{-(2),0} -
  \frac{(k^2-1)(k^2-4)(k+M+N)^2(2k+M+N)}{k^2 M(k+M)(k+2M)} \nonumber\\
&\eqop{\times} (3k+2M+2N)\,b_1\left(T - \frac{1}{2(k+M+N)}(J^a + J^a_f)^2\right)\Biggr](w) +
  \cdots\,, \nonumber\\
G^\pm(z)\,W^{-(2),0}(w) &= \frac{1}{(z-w)}\,2(k+M+N)\,G^{\pm(\frac{5}{2}),0}(w) + \cdots\,, \quad
  G^\pm(z)\,G^{\pm(\frac{5}{2}),0}(w) = 0 + \cdots\,, \nonumber\\
G^\pm(z)\,G^{\mp(\frac{5}{2}),0}(w) &=
  \pm\frac{1}{(z-w)^3}\,\frac{(k^2-1)(k^2-4)(k+M+N)^2(2k+M+N)}{k^2 M(k+M)(k+2M)} \nonumber\\
&\eqop{\times} (3k+2M+2N)\,b_1\,K(w) \nonumber\\
&\eqop{+} \frac{1}{(z-w)^2}\,W^{-(2),0}(w) + \frac{1}{(z-w)}\left[\frac{1}{4}\partial W^{-(2),0} \mp
  W^{+(3),0}\right](w) + \cdots\,, \nonumber\\
G^\pm(z)\,W^{+(3),0}(w) &= \mp\frac{1}{(z-w)^3}\,\frac{(k^2-1)(k^2-4)(k+M+N)^2(2k+M+N)}{k^2
  M(k+M)(k+2M)} \nonumber\\
&\eqop{\times} (3k+2M+2N)\,b_1\,G^\pm(w) \pm
\frac{1}{(z-w)^2}\,\frac{5}{2}(k+M+N)\,G^{\pm(\frac{5}{2}),0}(w) \nonumber\\
&\eqop{\pm} \frac{1}{(z-w)}\,\frac{1}{2}(k+M+N)\,\partial G^{\pm(\frac{5}{2}),0}(w) + \cdots\,, \nonumber\\
T(z)\,W^{-(2),0}(w) &= \frac{1}{(z-w)^2}\,2\,W^{-(2),0}(w) + \frac{1}{(z-w)}\,\partial W^{-(2),0}(w)
  + \cdots\,, \nonumber\\
T(z)\,G^{\pm(\frac{5}{2}),0}(w) &= \frac{1}{(z-w)^2}\,\frac{5}{2}\,G^{\pm(\frac{5}{2}),0}(w)
  + \frac{1}{(z-w)}\,\partial G^{\pm(\frac{5}{2}),0}(w) + \cdots\,, \nonumber\\
T(z)\,W^{+(3),0}(w) &= -\frac{1}{(z-w)^4}\,\frac{3(k^2-1)(k^2-4)(k+M+N)^2(2k+M+N)}{2 k^2
  M(k+M)(k+2M)} \nonumber\\
&\eqop{\times} (3k+2M+2N)\,b_1\,K(w) \nonumber\\
&\eqop{+} \frac{1}{(z-w)^2}\,3\,W^{+(3),0}(w) + \frac{1}{(z-w)}\,\partial W^{+(3),0}(w) + \cdots\,.
  \label{eq:2.25}
\end{align}

%%%%%%%%%%%%%%%%%%%%%%%%%%%%%%%%%%%%%%%%%%%%%%%%%%%%%%%%%%%
\subsection{\texorpdfstring{The nonsinglet superspin-$2$ multiplet}{The Nonsinglet Multiplet of Spins (2, 5/2, 5/2, 3)
  (arXiv:2107.01781, Section 5)}}
%%%%%%%%%%%%%%%%%%%%%%%%%%%%%%%%%%%%%%%%%%%%%%%%%%%%%%%%%%%%%%

Acting with the supercurrents $G^\pm(z)$ on
the bosonic spin-$3$ current $P^a(w)$ gives
\begin{align}
G^\pm(z)\,P^a(w) &= \mp\frac{1}{(z-w)^3}\,\frac{(k^2-1)(k^2-4)(2k+M+N)(3k+2M+2N)}{2
  k^2(k+M)(3k+2M)}\,a_1\,G^{\pm,a}(w) \nonumber\\
&\eqop{\pm} \frac{1}{(z-w)^2}\,\hat{V}^{\pm(\frac{5}{2}),a}(w) +
  \frac{1}{(z-w)}\left[\hat{G}^{\pm(\frac{7}{2}),a} \pm \frac{1}{4}\,\partial
  \hat{V}^{\pm(\frac{5}{2}),a}\right](w) + \cdots\,, \label{eq:2.26}
\end{align}
where the first-order pole defines the
spin-$\frac{7}{2}$ nonsinglet
  currents~\cite{Ahn2107}
\begin{equation}
\hat{G}^{\pm(\frac{7}{2}),a}(w) \equiv G^\pm(z)\,P^a(w)\Bigg|_{\text{pole-1}} \mp
  \frac{1}{4}\,\partial \hat{V}^{\pm(\frac{5}{2}),a}(w)\,. \label{eq:Ghata_def}
\end{equation}
Note that the lowest spin-$2$ current of this multiplet can be
obtained from the OPE of the supercurrents with
the above spin-$\frac{5}{2}$ currents in the second-order pole
of (\ref{eq:2.26}) while acting
with the supercurrents on this lowest spin-$2$ current provides
the spin-$\frac{5}{2}$ currents of this multiplet.
Moreover, the highest spin-$3$ current of this multiplet
can be obtained from the OPEs of the supercurrents
with the above spin-$\frac{5}{2}$ currents.

The OPEs of
the
nonsinglet multiplet
\bea
\Bigl(W^{-(2),a},\allowbreak\, G^{+(\frac{5}{2}),a},\allowbreak\,
G^{-(\frac{5}{2}),a},\allowbreak\, W^{+(3),a} \Bigr)
\label{nonsinglettwo}
\eea
with the generators of the
${\cal N}=2$ superconformal algebra
are given by
\begin{align}
K(z)\,W^{-(2),a}(w) &= \frac{1}{(z-w)^2}\,\frac{(k^2-1)(k^2-4)(2k+M+N)}{k^2(k+M)(3k+2M)} \nonumber\\
&\eqop{\times} (3k+2M+2N)\,a_1\bigl[N J^a - k J^a_f\bigr](w) + \cdots\,, \nonumber\\
K(z)\,G^{\pm(\frac{5}{2}),a}(w) &=
  \mp\frac{1}{(z-w)^2}\,\frac{(k^2-1)(k^2-4)(k+N)(2k+M+N)}{k^2(k+M)(3k+2M)} \nonumber\\
&\eqop{\times} (3k+2M+2N)\,a_1\,G^{\pm,a}(w) \pm \frac{1}{(z-w)}\,G^{\pm(\frac{5}{2}),a}(w) +
  \cdots\,, \nonumber\\
K(z)\,W^{+(3),a}(w) &= \frac{1}{(z-w)^3}\,\frac{(k^2-1)(k^2-4)M(2k+M+N)}{2 k^2(k+M)(3k+2M)}
  \nonumber\\
&\eqop{\times} (3k+2M+2N)\,a_1\bigl[N J^a - k J^a_f\bigr](w) \nonumber\\
&\eqop{+} \frac{1}{(z-w)^2}\Biggl[-\frac{1}{2}\partial(\text{pole-3}) - (2k+M+2N)\,W^{-(2),a}
  \nonumber\\
&\eqop{-} \frac{(k^2-1)(k^2-4)(k+N)(2k+M+N)}{k^2(k+M)(3k+2M)} \nonumber\\
&\eqop{\times} (3k+2M+2N)\,a_1\bigl(W^{+(2),a} + i f^{abc} J^b J^c_f\bigr)\Biggr](w) +
  \cdots\,, \nonumber\\
G^\pm(z)\,W^{-(2),a}(w) &= \frac{1}{(z-w)}\,G^{\pm(\frac{5}{2}),a}(w) + \cdots\,, \qquad
  G^\pm(z)\,G^{\pm(\frac{5}{2}),a}(w) = 0 + \cdots\,, \nonumber\\
G^+(z)\,G^{-(\frac{5}{2}),a}(w) &=
  \frac{1}{(z-w)^3}\,\frac{(k^2-1)(k^2-4)(k+M+N)(2k+M+N)}{k^2(k+M)(3k+2M)} \nonumber\\
&\eqop{\times} (3k+2M+2N)\,a_1\bigl[N J^a - k J^a_f\bigr](w) \nonumber\\
&\eqop{+} \frac{1}{(z-w)^2}\,(2k+M+2N)\,W^{-(2),a}(w) \nonumber\\
&\eqop{+} \frac{1}{(z-w)}\Bigl[\frac{1}{4}\partial(\text{pole-2}) + i f^{abc}(J^b + J^b_f) W^{-(2),c}
  + \frac{M}{2}\,\partial W^{-(2),a} \nonumber\\
&\eqop{-} W^{+(3),a}\Bigr](w) + \cdots\,, \nonumber\\
G^-(z)\,G^{+(\frac{5}{2}),a}(w) &=
  -\frac{1}{(z-w)^3}\,\frac{(k^2-1)(k^2-4)(k+M+N)(2k+M+N)}{k^2(k+M)(3k+2M)} \nonumber\\
&\eqop{\times} (3k+2M+2N)\,a_1\bigl[N J^a - k J^a_f\bigr](w) \nonumber\\
&\eqop{+} \frac{1}{(z-w)^2}\,(2k+M+2N)\,W^{-(2),a}(w) \nonumber\\
&\eqop{+} \frac{1}{(z-w)}\left[\frac{1}{4}\partial(\text{pole-2}) + W^{+(3),a}\right](w) + \cdots\,,
  \nonumber\\
G^+(z)\,W^{+(3),a}(w) &= -\frac{1}{(z-w)^3}\,\frac{(k^2-1)(k^2-4)(k+N)(k+M+N)}{k^2(k+M)(3k+2M)}
  \nonumber\\
&\eqop{\times} (2k+M+N)(3k+2M+2N)\,a_1\,G^{+,a}(w) \nonumber\\
&\eqop{+} \frac{1}{(z-w)^2}\,\frac{1}{4}(10k+7M+10N)\,G^{+(\frac{5}{2}),a}(w) \nonumber\\
&\eqop{+} \frac{1}{(z-w)}\left[\frac{1}{5}\partial(\text{pole-2}) + i f^{abc}(J^b + J^b_f)
  G^{+(\frac{5}{2}),c} + \frac{2M}{5}\partial G^{+(\frac{5}{2}),a}\right](w) + \cdots\,, \nonumber\\
G^-(z)\,W^{+(3),a}(w) &= \frac{1}{(z-w)^3}\,\frac{(k^2-1)(k^2-4)(k+N)(k+M+N)}{k^2(k+M)(3k+2M)}
  \nonumber\\
&\eqop{\times} (2k+M+N)(3k+2M+2N)\,a_1\,G^{-,a}(w) \nonumber\\
&\eqop{-} \frac{1}{(z-w)^2}\,\frac{5}{4}(2k+M+2N)\,G^{-(\frac{5}{2}),a}(w) +
  \frac{1}{(z-w)}\,\frac{1}{5}\partial(\text{pole-2}) + \cdots\,, \nonumber\\
T(z)\,W^{-(2),a}(w) &= \frac{1}{(z-w)^2}\,2\,W^{-(2),a}(w) + \frac{1}{(z-w)}\,\partial W^{-(2),a}(w)
  + \cdots\,, \nonumber\\
T(z)\,G^{\pm(\frac{5}{2}),a}(w) &= \frac{1}{(z-w)^2}\,\frac{5}{2}\,G^{\pm(\frac{5}{2}),a}(w)
  + \frac{1}{(z-w)}\,\partial G^{\pm(\frac{5}{2}),a}(w) + \cdots\,, \nonumber\\
T(z)\,W^{+(3),a}(w) &= -\frac{1}{(z-w)^4}\,\frac{3(k^2-1)(k^2-4)(k+M+N)(2k+M+N)}{2 k^2(k+M)(3k+2M)}
  \nonumber\\
&\eqop{\times} (3k+2M+2N)\,a_1\bigl(N J^a - k J^a_f\bigr)(w) \nonumber\\
&\eqop{+} \frac{1}{(z-w)^2}\,3\,W^{+(3),a}(w) + \frac{1}{(z-w)}\,\partial W^{+(3),a}(w) + \cdots\,.
  \label{eq:2.27}
\end{align}

There exist the ${\cal N}=2$ multiplets,
(\ref{SCA}), (\ref{eq:2.19}), (\ref{singlettwo})
and (\ref{nonsinglettwo}).

%%%%%%%%%%%%%%%%%%%%%%%%%%%%%%%%%%%%%%%%%%%%%%%%%%%%%%%%%%%%%%%%%%
%%%%%%%%%%%%%%%%%%%%%%%%%%%%%%%%%%%%%%%%%%%%%%%%%%%%%%%%%%%%%%%%%%%%
% =========================================================================
% Section 3: Singlet Multiplet Construction
% =========================================================================
%%%%%%%%%%%%%%%%%%%%%%%%%%%%%%%%%%%%%%%%%%%%%%%%%%%%%%%%%%%%%%%%%%
%%%%%%%%%%%%%%%%%%%%%%%%%%%%%%%%%%%%%%%%%%%%%%%%%%%%%%%%%%%%%%%

%%%%%%%%%%%%%%%%%%%%%%%%%%%%%%%%%%%%%%%%%%%%%%%%%
%%%%%%%%%%%%%%%%%%%%%%%%%%%%%%%%%%%%%%%%%%%%%%%%%
\section{\texorpdfstring{Construction of the neutral superspin-$3$
    multiplet}{Construction of the neutral superspin 3 multiplet}}
%%%%%%%%%%%%%%%%%%%%%%%%%%%%%%%%%%%%%%%%%%%%%%%%%
%%%%%%%%%%%%%%%%%%%%%%%%%%%%%%%%%%%%%%%%%%%%%%%%%%%%

%%%%%%%%%%%%%%%%%%%%%%%%%%%%%%%%%%%%%%%%%%%%%%%%%%%%%
\subsection{\texorpdfstring{The action of the supercurrents on the
spin-$4$ current}{Four-Step Derivation of (W-(3),0, G+(7/2),0,
  G-(7/2),0, W+(4),0) from W(4)(w)}}
%%%%%%%%%%%%%%%%%%%%%%%%%%%%%%%%%%%%%%%

As done in (\ref{eq:2.23}),
%\paragraph{Step 1: Action of $G^\pm(z)$ on $W^{(4)}(w)$ and Intermediate $Spin-$\frac{7}{2}$ Fields
%  $V^{\pm(\frac{7}{2}),0}(w)$.}
we calculate the OPEs of the supercurrents with
the bosonic singlet spin-$4$ current
\begin{align}
G^\pm(z)\,W^{(4)}(w) &= \frac{1}{(z-w)^4}\,f^{\mathrm{sing},1}_{+\frac{3}{2},\,4,\,+\frac{3}{2}}\,G^\pm(w)
\nonumber\\
&\eqop{+} \frac{1}{(z-w)^3}\Biggl[-\frac{1}{3}f^{\mathrm{sing},1}_{+\frac{3}{2},\,4,\,+\frac{3}{2}}\,\partial
G^\pm + f^{\mathrm{sing},1}_{+\frac{3}{2},\,4,\,+\frac{5}{2}}\,G^{\pm(\frac{5}{2}),0}\Biggr](w) \nonumber\\
&\eqop{+} \frac{1}{(z-w)^2}\,V^{\pm(\frac{7}{2}),0}(w) +
\frac{1}{(z-w)} (\mbox{pole-1})
%\left(G^\pm(z)\,W^{(4)}(w)\Bigg|_{\text{pole-1}}\right)
+ \cdots\,. \label{eq:3.1}
\end{align}
%where the intermediate spin-$\frac{7}{2}$ singlet operators $V^{\pm(%\frac{7}{2}),0}(w)$ expand on
%  the syzygy-free pure-$(J,\psi)$ right-nested basis ($22$ non-zero %terms each in
%  \texttt{2.\ V(+3.5)0\_\allowbreak 22terms\_\allowbreak PureJpsi\_\%allowbreak RN.nb} and
%  \texttt{3.\ V(-3.5)0\_\allowbreak 22terms\_\allowbreak PureJpsi\_\%allowbreak RN.nb}) with
%  coefficients $v_1, \dots, v_{22}$ and $v_{61}, \dots, v_{82}$ as
%\begin{equation}
%V^{+(\frac{7}{2}),0}(w) = \sum_{i=1}^{22} v_i\,\mathcal{O}_i^\omega(%w)\,, \qquad
%V^{-(\frac{7}{2}),0}(w) = \sum_{i=1}^{22} v_{60+i}\,\mathcal{O}_i^\v%arphi(w)\,, \label{eq:V72_0_exp}
%\end{equation}
%and normal-ordered OPE contractions with the
%  spin-$4$ seed $W^{(4)}(w)$ of~\cite{AhnKang2505} yield the structu%re constants
%  $f^{\mathrm{sing},1}_{+\frac{3}{2},\,4,\,+\frac{3}{2}}$ and
%  $f^{\mathrm{sing},1}_{+\frac{3}{2},\,4,\,+\frac{5}{2}}$ as explici%t functions of $(k, N, M)$:
Here the structure constants appearing on
the fourth-order pole and the third-order pole of (\ref{eq:3.1})
are given by
{\small\allowdisplaybreaks
\begin{align}
f^{\mathrm{sing},1}_{+\frac{3}{2},\,4,\,+\frac{3}{2}} &= \frac{36\,(k^2 - 1)(k^2 - 4)(k + N)(k + M +
  N)^2(2k + M + N)(3k + 2M + 2N)\,b_1^2}{k^3 M^2(k + M)(k + 2M)^2} \nonumber\\
&\eqop{\times} \Bigl(8 k^{6} M N + 8 k^{6} + 10 k^{5} M^{2} N + 10 k^{5} M N^{2} + 14 k^{5} M + 14 k^{5} N +
3 k^{4} M^{3} N \nonumber\\
&\eqop{+} 8 k^{4} M^{2} N^{2} + 8 k^{4} M^{2} + 3 k^{4} M N^{3} - 40 k^{4} M N + 8 k^{4} N^{2} - 58 k^{4} +
k^{3} M^{3} N^{2} \nonumber\\
&\eqop{+} 2 k^{3} M^{3} + k^{3} M^{2} N^{3} - 65 k^{3} M^{2} N - 65 k^{3} M N^{2} - 148 k^{3} M + 2 k^{3}
N^{3} - 148 k^{3} N \nonumber\\
&\eqop{-} 21 k^{2} M^{3} N - 46 k^{2} M^{2} N^{2} - 126 k^{2} M^{2} - 21 k^{2} M N^{3} - 256 k^{2} M N - 126
k^{2} N^{2} \nonumber\\
&\eqop{-} 3 k M^{3} N^{2} - 36 k M^{3} - 3 k M^{2} N^{3} - 135 k M^{2} N - 135 k M N^{2} - 36 k N^{3} - 18
M^{3} N \nonumber\\
&\eqop{-} 36 M^{2} N^{2} - 18 M N^{3}\Bigr) \nonumber\\
&\eqop{\times} \Bigl(10 k^{3} M N + 22 k^{3} + 5 k^{2} M^{2} N + 5 k^{2} M N^{2} + 44 k^{2} M + 44 k^{2} N +
22 k M^{2} \nonumber\\
&\eqop{+} 56 k M N + 22 k N^{2} + 17 M^{2} N + 17 M N^{2}\Bigr)^{-1}\,, \nonumber\\[3pt]
f^{\mathrm{sing},1}_{+\frac{3}{2},\,4,\,+\frac{5}{2}} &= -\,\frac{4 M k^2(k + M)(k + 2M)}{3(k^2 - 1)(k^2 -
4)(k + M + N)(2k + M + N)(3k + 2M + 2N)\,b_1}\,f^{\mathrm{sing},1}_{+\frac{3}{2},\,4,\,+\frac{3}{2}}\,.
\label{eq:f_sing_explicit}
\end{align}}
Compared to
(\ref{eq:2.23}), there exists the descendant operator
of $G^{\pm}(w)$ on the third-order pole of (\ref{eq:3.1}).

%%%%%%%%%%%%%%%%%%%%%%%%%%%%%
\subsection{\texorpdfstring{The action of the supercurrents on the
spin-$\protect\frac{7}{2}$ currents}{The action of the supercurrents on the spin-7/2 currents}}
%%%%%%%%%%%%%%%%%%%%%%%%%%%%%

From the experience of (\ref{eq:2.25}),
we calculate the OPEs of the supercurrents with
the spin-$\frac{7}{2}$ currents
appearing on the second-order pole of (\ref{eq:3.1})
as follows:
%\paragraph{Steps 2, 3, and 4: Derivation of $W^{-(3),0}(w)$, $G^{\pm(\fra%c{7}{2}),0}(w)$, and
%  $W^{+(4),0}(w)$.}
%By the Borcherds--Thielemans superconformal Jacobi identity~\cite{BS93,Th%ielemans91}, acting
%  with $G^\mp(z)$ on $V^{\pm(\frac{7}{2}),0}(w)$ yields for general $(k, %N, M)$:
\begin{align}
G^\mp(z)\,V^{\pm(\frac{7}{2}),0}(w) &=
  \mp\frac{1}{(z-w)^4}\,(k+M+N)\,f^{\mathrm{sing},1}_{+\frac{3}{2},\,4,\,+\frac{3}{2}}\,K(w)
  \nonumber\\
&\eqop{+} \frac{1}{(z-w)^3}\Biggl[\pm\frac{1}{2}(k+M+N)\,f^{\mathrm{sing},1}_{+\frac{3}{2},\,4,\,+\frac{3}{2}}\,\partial
  K \nonumber\\
&\eqop{-} f^{\mathrm{sing},1}_{+\frac{3}{2},\,4,\,+\frac{5}{2}}\,W^{-(2),0}
  \nonumber\\
&\eqop{+} \frac{1}{3}(k+M+N)\,f^{\mathrm{sing},1}_{+\frac{3}{2},\,4,\,+\frac{3}{2}}\left(T -
  \frac{1}{2(k+M+N)}\bigl(J^a + J^a_f\bigr)^2\right)\Biggr](w) \nonumber\\
&\eqop{\pm} \frac{1}{(z-w)^2}\,W^{-(3),0}(w) +
  \frac{1}{(z-w)} (\mbox{pole-1})
%  \left(G^\mp(z)\,V^{\pm(\frac{7}{2}),0}(w)\big|_{\text{pole-1}}\rig%ht)
  + \cdots\,,
  \label{eq:3.2}
\end{align}
Compared to the sixth of (\ref{eq:2.25}),
there exist the descendant operator of
$K(w)$ and the last term which can be expressed as
the known currents\footnote{That is,
they are given in terms of the $SU(M)$ singlet or nonsinglet.}
on the third-order pole of (\ref{eq:3.2}).
Moreover, the lowest spin-$3$ current in this multiplet
appears at the second-order pole of (\ref{eq:3.2}).
%Expanding all composite shorthands into the fundamental $SU(N+\allow%break M)_k$ currents $J$ and
%  $SO(2NM)_1$ fermions $\psi$ under strictly right-nested normal ord%ering $ABCD(w) \equiv\allowbreak
%  \bigl(A\bigl(B(CD)\bigr)\bigr)\allowbreak(w)$~\cite{BS93,BBSS88a} %(so that all basis
%  monomials are linearly independent for general $(k, N, M)$ with st%rictly non-zero coefficients),
%  Pole~$2$ defines the $38$-term spin-$3$ Virasoro quasi-primary sin%glet current (written with
%  local coefficients $c_1, \dots, c_{38}$ in~\eqref{eq:op_W3m0};
%  \texttt{4.\ W(-3)0\_\allowbreak 38terms\_\allowbreak PureJpsi\_\al%lowbreak RN.nb}):
%\begin{equation}
%W^{-(3),0}(w) = \sum_{i=1}^{38} c_i\,\mathcal{O}_i^{(3),0}(w)\,. \la%bel{eq:W3m0_sum}
%\end{equation}
%Acting with $G^\pm(z)$ on $W^{-(3),0}(w)$ at Pole~$1$ defines the $3%8$-term spin-$\frac{7}{2}$
%  Virasoro quasi-primary superpartners (each written with local coef%ficients $c_1, \dots, c_{38}$
%  in~\eqref{eq:op_Gp72_0}, \texttt{5.\ G(+3.5)0\_\allowbreak 38terms%\_\allowbreak PureJpsi\_\allowbreak
%RN.nb}, and
%  in~\eqref{eq:op_Gm72_0}, \texttt{6.\ G(-3.5)0\_\allowbreak 38terms%\_\allowbreak PureJpsi\_\allowbreak
%RN.nb}):
Similarly, we can define the spin-$\frac{7}{2}$ currents
as
\begin{align}
G^{\pm (\frac{7}{2}),0}(w) &\equiv G^{\pm}(z)\,W^{-(3),0}(w)\Bigg|_{\text{pole-1}} %= \sum_{i=1}^{38}
%c_i\,\mathcal{O}_i^{+(7/2),0}(w)
%\,, \nonumber\\
%G^{-(\frac{7}{2}),0}(w) &\equiv G^-(z)\,W^{-(3),0}(w)\Bigg|_{\text{p%ole-1}} %= \sum_{i=1}^{38}
%  c_i\,\mathcal{O}_i^{-(7/2),0}(w)
\,. \label{eq:G72_0_sum}
\end{align}
%and subtracting the Pole-$2$ conformal descendant from $\pm
%  G^\mp(z)\,G^{\pm(\frac{7}{2}),0}(w)\big|_{\text{pole-1}}$~\cite{Bl%umenhagen91,Nahm89a,Nahm89b,BS93} defines the
%  $189$-term spin-$4$ Virasoro quasi-primary top component (written %with local coefficients $c_1,
%  \dots, c_{189}$ in~\eqref{eq:op_W4p0} of Appendix~\ref{app:W4p0};
%  \texttt{7.\ W(+4)0\_\allowbreak 189terms\_\allowbreak PureJpsi\_\a%llowbreak RN.nb}):
Finally,
by computing the
OPEs of the supercurrents with
the above spin-$\frac{7}{2}$ currents, 
the highest spin-$4$ current of this multiplet
can be defined as
\begin{equation}
  W^{+(4),0}(w) \equiv \pm G^\mp(z)\,G^{\pm(\frac{7}{2}),0}(w)\Bigg|_{\text{pole-1}}
  \mp
\frac{1}{2}(k+M+N)\,\partial W^{-(3),0}(w).
%= \sum_{i=1}^{189} c_i\,\mathcal{O}_i^{(4),0}(w)\,.
  \label{eq:3.3}
\end{equation}
Then  the singlet superspin-$3$ multiplet
is given by
\bea
\Bigl( W^{-(3),0}, G^{+(\frac{7}{2}),0}, G^{-(\frac{7}{2}),0},
W^{+(4),0}\Bigr) 
\label{singletthree}
\eea
of spins $(3, \frac{7}{2}, \frac{7}{2},4)$\footnote{
  The current $ W^{-(3),0}$ can be written in terms of
  $W^{(3)}$ in Appendix A, $ W^{+(3),0}$ in (\ref{singlettwo})
  and others.
The $W^{(3)}$ current enters into the lowest component of
this multiplet.
  Similarly, the currents
$G^{\pm(\frac{7}{2}),0}$
  can be written in terms of  $\hat{G}^{\pm(\frac{7}{2}),0}$ appearing in
  Appendix A plus others.}.

%%%%%%%%%%%%%%%%%%%%%%%%%%%%%%%%%%%%%%%%%%%%%%%%%%
\subsection{\texorpdfstring{The action of supercurrents
    on the superspin-$3$ multiplet}{Action of G+-(z) on (W-(3),0, G+(7/2),0, G-(7/2),0, W+(4),0)}}
%%%%%%%%%%%%%%%%%%%%%%%%%%%%%%%%%%%%%%%%%%%%%%%%%

We can check that the second-order poles of
$G^\pm(z)\,W^{-(3),0}(w)$ vanish identically.
Some of the structure constants in these OPEs
are given by
the $f^{\mathrm{sing},1}_{+\frac{3}{2},\,4,\,+\frac{3}{2}}$ and
the
$f^{\mathrm{sing},1}_{+\frac{3}{2},\,4,\,+\frac{5}{2}}$ in~\eqref{eq:f_sing_explicit}:
\begin{align}
G^\pm(z)\,W^{-(3),0}(w) &=
  \pm\frac{1}{(z-w)^3}\,(k+M+N)\,f^{\mathrm{sing},1}_{+\frac{3}{2},\,4,\,+\frac{3}{2}}\,G^\pm(w) +
  \frac{1}{(z-w)}\,G^{\pm(\frac{7}{2}),0}(w) + \cdots\,, \nonumber\\
G^\pm(z)\,G^{\pm(\frac{7}{2}),0}(w) &= 0 + \cdots\,, \nonumber\\
G^\pm(z)\,G^{\mp(\frac{7}{2}),0}(w) &= -\frac{1}{(z-w)^4}\,(k+M+N)^2
  f^{\mathrm{sing},1}_{+\frac{3}{2},\,4,\,+\frac{3}{2}}\,K(w) \nonumber\\
&\eqop{+} \frac{1}{(z-w)^3}\Biggl[\frac{1}{2}(k+M+N)^2
  f^{\mathrm{sing},1}_{+\frac{3}{2},\,4,\,+\frac{3}{2}}\,\partial K \nonumber\\
&\eqop{\pm} 2(k+M+N)\,f^{\mathrm{sing},1}_{+\frac{3}{2},\,4,\,+\frac{5}{2}}\,W^{-(2),0} \nonumber\\
&\eqop{\mp} \frac{5}{3}(k+M+N)^2 f^{\mathrm{sing},1}_{+\frac{3}{2},\,4,\,+\frac{3}{2}}\left(T -
  \frac{1}{2(k+M+N)}\bigl(J^a + J^a_f\bigr)^2\right)\Biggr](w) \nonumber\\
&\eqop{+} \frac{1}{(z-w)^2}\,3(k+M+N)\,W^{-(3),0}(w) \nonumber\\
&\eqop{+} \frac{1}{(z-w)}\left[\frac{1}{2}(k+M+N)\,\partial W^{-(3),0} \mp W^{+(4),0}\right](w) +
  \cdots\,, \nonumber\\
G^\pm(z)\,W^{+(4),0}(w) &= \frac{1}{(z-w)^4}\,\frac{5}{2}(k+M+N)^2
  f^{\mathrm{sing},1}_{+\frac{3}{2},\,4,\,+\frac{3}{2}}\,G^\pm(w) \nonumber\\
&\eqop{+} \frac{1}{(z-w)^3}\Biggl[-\frac{5}{6}(k+M+N)^2
  f^{\mathrm{sing},1}_{+\frac{3}{2},\,4,\,+\frac{3}{2}}\,\partial G^\pm \nonumber\\
&\eqop{+} 4(k+M+N)^2\,f^{\mathrm{sing},1}_{+\frac{3}{2},\,4,\,+\frac{5}{2}}\,G^{\pm(\frac{5}{2}),0}\Biggr](w)
\nonumber\\
&\eqop{\pm} \frac{1}{(z-w)^2}\,\frac{7}{2}(k+M+N)\,G^{\pm(\frac{7}{2}),0}(w) + {\cal O} \Bigl(\frac{1}{(z-w)}\Bigr) +\cdots\,,
  \label{eq:3.4}
\end{align}
where the first-order poles of the last equation
of (\ref{eq:3.4}) carry spin-$\frac{9}{2}$ and  are
ignored.
The descendant of the supercurrents
in the last equation appears at the third-order pole.

  %%%%%%%%%%%%%%%%%%%%%%%%%%%%%%%%%%%%%%%%%%%%%%%%%%%%
\subsection{\texorpdfstring{The lowest spin-$3$ current}{Spin-3 Singlet Current W-(3),0(w) with Coefficients c1, ..., c38}}
%%%%%%%%%%%%%%%%%%%%%%%%%%%%%%%%%%%%%%%%%%%%%%%%%%%%%%%%%%%%

Then the  lowest spin-$3$ current appearing at the
second-order pole of (\ref{eq:3.2}) can be summarized by

{\small\raggedright\spaceskip=0.36em\relax\xspaceskip=0.36em\relax\setlength{\lineskiplimit}{2.6pt}\setlength{\lineskip}{3.8pt}\binoppenalty=10000\relpenalty=10000%
\startopeq{W^{-(3),0}(w)} c_{1}\,J^{u(1)}\mkern1.5mu J^{u(1)}\mkern1.5mu J^{u(1)}$
$\displaystyle +\mskip4mu c_{2}\,\delta_{\rho\bar{\tau}}\mkern1.5mu \delta_{k\bar{i}}\,J^{u(1)}\mkern1.5mu
J^{(\rho\bar{i})}\mkern1.5mu J^{(\bar{\tau}k)}$
$\displaystyle +\mskip4mu c_{3}\,\delta_{\beta\gamma}\,J^{u(1)}\mkern1.5mu J^{\beta}\mkern1.5mu J^{\gamma}$
$\displaystyle +\mskip4mu c_{4}\,\delta_{bc}\,J^{u(1)}\mkern1.5mu J^{b}\mkern1.5mu J^{c}$
$\displaystyle +\mskip4mu c_{5}\,t^{\gamma}_{\rho\bar{\tau}}\mkern1.5mu \delta_{\beta\gamma}\mkern1.5mu
\delta_{k\bar{i}}\,J^{\beta}\mkern1.5mu J^{(\rho\bar{i})}\mkern1.5mu J^{(\bar{\tau}k)}$
$\displaystyle +\mskip4mu c_{6}\,d^{\beta\gamma\delta}\,J^{\beta}\mkern1.5mu J^{\gamma}\mkern1.5mu
J^{\delta}$
$\displaystyle +\mskip4mu c_{7}\,\delta_{\rho\bar{\tau}}\mkern1.5mu t^{c}_{k\bar{i}}\mkern1.5mu
\delta_{bc}\,J^{b}\mkern1.5mu J^{(\rho\bar{i})}\mkern1.5mu J^{(\bar{\tau}k)}$
$\displaystyle +\mskip4mu c_{8}\,d^{bcr}\,J^{b}\mkern1.5mu J^{c}\mkern1.5mu J^{r}$
$\displaystyle +\mskip4mu c_{9}\,J^{u(1)}\mkern1.5mu \partial J^{u(1)}$
$\displaystyle +\mskip4mu c_{10}\,\delta_{\rho\bar{\tau}}\mkern1.5mu \delta_{k\bar{i}}\,J^{u(1)}\mkern1.5mu
J^{u(1)}\mkern1.5mu \psi^{(\rho\bar{i})}\mkern1.5mu \psi^{(\bar{\tau}k)}$
$\displaystyle +\mskip4mu c_{11}\,t^{\gamma}_{\rho\bar{\tau}}\mkern1.5mu \delta_{\beta\gamma}\mkern1.5mu
\delta_{k\bar{i}}\,J^{u(1)}\mkern1.5mu J^{\beta}\mkern1.5mu \psi^{(\rho\bar{i})}\mkern1.5mu
\psi^{(\bar{\tau}k)}$
$\displaystyle +\mskip4mu c_{12}\,\delta_{\rho\bar{\tau}}\mkern1.5mu t^{c}_{k\bar{i}}\mkern1.5mu
\delta_{bc}\,J^{u(1)}\mkern1.5mu J^{b}\mkern1.5mu \psi^{(\rho\bar{i})}\mkern1.5mu \psi^{(\bar{\tau}k)}$
$\displaystyle +\mskip4mu c_{13}\,\delta_{\rho\bar{\tau}}\mkern1.5mu \delta_{k\bar{i}}\,\partial
J^{(\rho\bar{i})}\mkern1.5mu J^{(\bar{\tau}k)}$
$\displaystyle +\mskip4mu c_{14}\,\delta_{\rho\bar{\tau}}\mkern1.5mu
\delta_{k\bar{i}}\,J^{(\rho\bar{i})}\mkern1.5mu \partial J^{(\bar{\tau}k)}$
$\displaystyle +\mskip4mu c_{15}\,\delta_{\rho\bar{\tau}}\mkern1.5mu \delta_{\sigma\bar{\nu}}\mkern1.5mu
\delta_{k\bar{i}}\mkern1.5mu \delta_{l\bar{g}}\,J^{(\rho\bar{i})}\mkern1.5mu J^{(\bar{\tau}k)}\mkern1.5mu
\psi^{(\sigma\bar{g})}\mkern1.5mu \psi^{(\bar{\nu}l)}$
$\displaystyle +\mskip4mu c_{16}\,\delta_{\rho\bar{\tau}}\mkern1.5mu \delta_{\sigma\bar{\nu}}\mkern1.5mu
t^{b}_{k\bar{i}}\mkern1.5mu t^{c}_{l\bar{g}}\mkern1.5mu \delta_{bc}\,J^{(\rho\bar{i})}\mkern1.5mu
J^{(\bar{\tau}k)}\mkern1.5mu \psi^{(\sigma\bar{g})}\mkern1.5mu \psi^{(\bar{\nu}l)}$
$\displaystyle +\mskip4mu c_{17}\,t^{\beta}_{\rho\bar{\tau}}\mkern1.5mu
t^{\gamma}_{\sigma\bar{\nu}}\mkern1.5mu \delta_{\beta\gamma}\mkern1.5mu \delta_{k\bar{i}}\mkern1.5mu
\delta_{l\bar{g}}\,J^{(\rho\bar{i})}\mkern1.5mu J^{(\bar{\tau}k)}\mkern1.5mu
\psi^{(\sigma\bar{g})}\mkern1.5mu \psi^{(\bar{\nu}l)}$
$\displaystyle +\mskip4mu c_{18}\,t^{\beta}_{\rho\bar{\tau}}\mkern1.5mu
t^{\gamma}_{\sigma\bar{\nu}}\mkern1.5mu \delta_{\beta\gamma}\mkern1.5mu t^{b}_{k\bar{i}}\mkern1.5mu
t^{c}_{l\bar{g}}\mkern1.5mu \delta_{bc}\,J^{(\rho\bar{i})}\mkern1.5mu J^{(\bar{\tau}k)}\mkern1.5mu
\psi^{(\sigma\bar{g})}\mkern1.5mu \psi^{(\bar{\nu}l)}$
$\displaystyle +\mskip4mu c_{19}\,\delta_{\beta\gamma}\,J^{\beta}\mkern1.5mu \partial J^{\gamma}$
$\displaystyle +\mskip4mu c_{20}\,\delta_{\rho\bar{\tau}}\mkern1.5mu \delta_{\beta\gamma}\mkern1.5mu
\delta_{k\bar{i}}\,J^{\beta}\mkern1.5mu J^{\gamma}\mkern1.5mu \psi^{(\rho\bar{i})}\mkern1.5mu
\psi^{(\bar{\tau}k)}$
$\displaystyle +\mskip4mu c_{21}\,t^{\delta}_{\rho\bar{\tau}}\mkern1.5mu d^{\beta\gamma\delta}\mkern1.5mu
\delta_{k\bar{i}}\,J^{\beta}\mkern1.5mu J^{\gamma}\mkern1.5mu \psi^{(\rho\bar{i})}\mkern1.5mu
\psi^{(\bar{\tau}k)}$
$\displaystyle +\mskip4mu c_{22}\,t^{\gamma}_{\rho\bar{\tau}}\mkern1.5mu \delta_{\beta\gamma}\mkern1.5mu
t^{c}_{k\bar{i}}\mkern1.5mu \delta_{bc}\,J^{\beta}\mkern1.5mu J^{b}\mkern1.5mu
\psi^{(\rho\bar{i})}\mkern1.5mu \psi^{(\bar{\tau}k)}$
$\displaystyle +\mskip4mu c_{23}\,\delta_{bc}\,J^{b}\mkern1.5mu \partial J^{c}$
$\displaystyle +\mskip4mu c_{24}\,\delta_{\rho\bar{\tau}}\mkern1.5mu \delta_{k\bar{i}}\mkern1.5mu
\delta_{bc}\,J^{b}\mkern1.5mu J^{c}\mkern1.5mu \psi^{(\rho\bar{i})}\mkern1.5mu \psi^{(\bar{\tau}k)}$
$\displaystyle +\mskip4mu c_{25}\,\delta_{\rho\bar{\tau}}\mkern1.5mu t^{r}_{k\bar{i}}\mkern1.5mu
d^{bcr}\,J^{b}\mkern1.5mu J^{c}\mkern1.5mu \psi^{(\rho\bar{i})}\mkern1.5mu \psi^{(\bar{\tau}k)}$
$\displaystyle +\mskip4mu c_{26}\,\partial^{2}J^{u(1)}$
$\displaystyle +\mskip4mu c_{27}\,\delta_{\rho\bar{\tau}}\mkern1.5mu \delta_{k\bar{i}}\,\partial
J^{u(1)}\mkern1.5mu \psi^{(\rho\bar{i})}\mkern1.5mu \psi^{(\bar{\tau}k)}$
$\displaystyle +\mskip4mu c_{28}\,\delta_{\rho\bar{\tau}}\mkern1.5mu \delta_{k\bar{i}}\,J^{u(1)}\mkern1.5mu
\partial \psi^{(\rho\bar{i})}\mkern1.5mu \psi^{(\bar{\tau}k)}$
$\displaystyle +\mskip4mu c_{29}\,\delta_{\rho\bar{\tau}}\mkern1.5mu \delta_{k\bar{i}}\,J^{u(1)}\mkern1.5mu
\psi^{(\rho\bar{i})}\mkern1.5mu \partial \psi^{(\bar{\tau}k)}$
$\displaystyle +\mskip4mu c_{30}\,t^{\gamma}_{\rho\bar{\tau}}\mkern1.5mu \delta_{\beta\gamma}\mkern1.5mu
\delta_{k\bar{i}}\,\partial J^{\beta}\mkern1.5mu \psi^{(\rho\bar{i})}\mkern1.5mu \psi^{(\bar{\tau}k)}$
$\displaystyle +\mskip4mu c_{31}\,t^{\gamma}_{\rho\bar{\tau}}\mkern1.5mu \delta_{\beta\gamma}\mkern1.5mu
\delta_{k\bar{i}}\,J^{\beta}\mkern1.5mu \partial \psi^{(\rho\bar{i})}\mkern1.5mu \psi^{(\bar{\tau}k)}$
$\displaystyle +\mskip4mu c_{32}\,t^{\gamma}_{\rho\bar{\tau}}\mkern1.5mu \delta_{\beta\gamma}\mkern1.5mu
\delta_{k\bar{i}}\,J^{\beta}\mkern1.5mu \psi^{(\rho\bar{i})}\mkern1.5mu \partial \psi^{(\bar{\tau}k)}$
$\displaystyle +\mskip4mu c_{33}\,\delta_{\rho\bar{\tau}}\mkern1.5mu t^{c}_{k\bar{i}}\mkern1.5mu
\delta_{bc}\,\partial J^{b}\mkern1.5mu \psi^{(\rho\bar{i})}\mkern1.5mu \psi^{(\bar{\tau}k)}$
$\displaystyle +\mskip4mu c_{34}\,\delta_{\rho\bar{\tau}}\mkern1.5mu t^{c}_{k\bar{i}}\mkern1.5mu
\delta_{bc}\,J^{b}\mkern1.5mu \partial \psi^{(\rho\bar{i})}\mkern1.5mu \psi^{(\bar{\tau}k)}$
$\displaystyle +\mskip4mu c_{35}\,\delta_{\rho\bar{\tau}}\mkern1.5mu t^{c}_{k\bar{i}}\mkern1.5mu
\delta_{bc}\,J^{b}\mkern1.5mu \psi^{(\rho\bar{i})}\mkern1.5mu \partial \psi^{(\bar{\tau}k)}$
$\displaystyle +\mskip4mu c_{36}\,\delta_{\rho\bar{\tau}}\mkern1.5mu
\delta_{k\bar{i}}\,\partial^{2}\psi^{(\rho\bar{i})}\mkern1.5mu \psi^{(\bar{\tau}k)}$
$\displaystyle +\mskip4mu c_{37}\,\delta_{\rho\bar{\tau}}\mkern1.5mu \delta_{k\bar{i}}\,\partial
\psi^{(\rho\bar{i})}\mkern1.5mu \partial \psi^{(\bar{\tau}k)}$
$\displaystyle +\mskip4mu c_{38}\,\delta_{\rho\bar{\tau}}\mkern1.5mu
\delta_{k\bar{i}}\,\psi^{(\rho\bar{i})}\mkern1.5mu
\partial^{2}\psi^{(\bar{\tau}k)}\,.$\appendeqnum{eq:op_W3m0}\par}

The explicit $(k, N, M)$ dependent functions
for all $38$ non-zero coefficients $c_1, \dots, c_{38}$
in~\eqref{eq:op_W3m0} are given in
(\ref{eq:appB-W3m0-coeffs}).
%the {\tt ancillary} file
%of the arXiv version.

  %%%%%%%%%%%%%%%%%%%%%%%%%%%%%%%%%%%%%%%%%%%%%%%%%
\subsection{\texorpdfstring{ The next spin-$\protect\frac{7}{2}$ current}{Spin-7/2 Singlet Current G+(7/2),0(w) with Coefficients c1,
    ..., c38}}
%%%%%%%%%%%%%%%%%%%%%%%%%%%%%%%%%%%%%%%%%%%%%%%%%%

The next spin-$\frac{7}{2}$ current appearing
in (\ref{eq:G72_0_sum}) is given by

{\small\raggedright\spaceskip=0.36em\relax\xspaceskip=0.36em\relax\setlength{\lineskiplimit}{2.6pt}\setlength{\lineskip}{3.8pt}\binoppenalty=10000\relpenalty=10000%
\startopeq{G^{+(\frac{7}{2}),0}(w)} c_{1}\,\delta_{\rho\bar{\tau}}\mkern1.5mu
\delta_{k\bar{i}}\,J^{u(1)}\mkern1.5mu J^{u(1)}\mkern1.5mu J^{(\rho\bar{i})}\mkern1.5mu
\psi^{(\bar{\tau}k)}$
$\displaystyle +\mskip4mu c_{2}\,t^{\gamma}_{\rho\bar{\tau}}\mkern1.5mu \delta_{\beta\gamma}\mkern1.5mu
\delta_{k\bar{i}}\,J^{u(1)}\mkern1.5mu J^{\beta}\mkern1.5mu J^{(\rho\bar{i})}\mkern1.5mu
\psi^{(\bar{\tau}k)}$
$\displaystyle +\mskip4mu c_{3}\,\delta_{\rho\bar{\tau}}\mkern1.5mu t^{c}_{k\bar{i}}\mkern1.5mu
\delta_{bc}\,J^{u(1)}\mkern1.5mu J^{b}\mkern1.5mu J^{(\rho\bar{i})}\mkern1.5mu \psi^{(\bar{\tau}k)}$
$\displaystyle +\mskip4mu c_{4}\,\delta_{\rho\bar{\tau}}\mkern1.5mu \delta_{\sigma\bar{\nu}}\mkern1.5mu
\delta_{k\bar{i}}\mkern1.5mu \delta_{l\bar{g}}\,J^{(\rho\bar{i})}\mkern1.5mu J^{(\sigma\bar{g})}\mkern1.5mu
J^{(\bar{\tau}k)}\mkern1.5mu \psi^{(\bar{\nu}l)}$
$\displaystyle +\mskip4mu c_{5}\,\delta_{\rho\bar{\tau}}\mkern1.5mu \delta_{\sigma\bar{\nu}}\mkern1.5mu
t^{b}_{k\bar{i}}\mkern1.5mu t^{c}_{l\bar{g}}\mkern1.5mu \delta_{bc}\,J^{(\rho\bar{i})}\mkern1.5mu
J^{(\sigma\bar{g})}\mkern1.5mu J^{(\bar{\tau}k)}\mkern1.5mu \psi^{(\bar{\nu}l)}$
$\displaystyle +\mskip4mu c_{6}\,\delta_{\rho\bar{\tau}}\mkern1.5mu \delta_{\beta\gamma}\mkern1.5mu
\delta_{k\bar{i}}\,J^{\beta}\mkern1.5mu J^{\gamma}\mkern1.5mu J^{(\rho\bar{i})}\mkern1.5mu
\psi^{(\bar{\tau}k)}$
$\displaystyle +\mskip4mu c_{7}\,t^{\delta}_{\rho\bar{\tau}}\mkern1.5mu d^{\beta\gamma\delta}\mkern1.5mu
\delta_{k\bar{i}}\,J^{\beta}\mkern1.5mu J^{\gamma}\mkern1.5mu J^{(\rho\bar{i})}\mkern1.5mu
\psi^{(\bar{\tau}k)}$
$\displaystyle +\mskip4mu c_{8}\,t^{\gamma}_{\rho\bar{\tau}}\mkern1.5mu \delta_{\beta\gamma}\mkern1.5mu
t^{c}_{k\bar{i}}\mkern1.5mu \delta_{bc}\,J^{\beta}\mkern1.5mu J^{b}\mkern1.5mu J^{(\rho\bar{i})}\mkern1.5mu
\psi^{(\bar{\tau}k)}$
$\displaystyle +\mskip4mu c_{9}\,\delta_{\rho\bar{\tau}}\mkern1.5mu \delta_{k\bar{i}}\mkern1.5mu
\delta_{bc}\,J^{b}\mkern1.5mu J^{c}\mkern1.5mu J^{(\rho\bar{i})}\mkern1.5mu \psi^{(\bar{\tau}k)}$
$\displaystyle +\mskip4mu c_{10}\,\delta_{\rho\bar{\tau}}\mkern1.5mu t^{r}_{k\bar{i}}\mkern1.5mu
d^{bcr}\,J^{b}\mkern1.5mu J^{c}\mkern1.5mu J^{(\rho\bar{i})}\mkern1.5mu \psi^{(\bar{\tau}k)}$
$\displaystyle +\mskip4mu c_{11}\,\delta_{\rho\bar{\tau}}\mkern1.5mu \delta_{k\bar{i}}\,\partial
J^{u(1)}\mkern1.5mu J^{(\rho\bar{i})}\mkern1.5mu \psi^{(\bar{\tau}k)}$
$\displaystyle +\mskip4mu c_{12}\,\delta_{\rho\bar{\tau}}\mkern1.5mu \delta_{k\bar{i}}\,J^{u(1)}\mkern1.5mu
\partial J^{(\rho\bar{i})}\mkern1.5mu \psi^{(\bar{\tau}k)}$
$\displaystyle +\mskip4mu c_{13}\,\delta_{\rho\bar{\tau}}\mkern1.5mu \delta_{k\bar{i}}\,J^{u(1)}\mkern1.5mu
J^{(\rho\bar{i})}\mkern1.5mu \partial \psi^{(\bar{\tau}k)}$
$\displaystyle +\mskip4mu c_{14}\,\delta_{\rho\bar{\tau}}\mkern1.5mu \delta_{\sigma\bar{\nu}}\mkern1.5mu
\delta_{k\bar{i}}\mkern1.5mu \delta_{l\bar{g}}\,J^{u(1)}\mkern1.5mu J^{(\rho\bar{i})}\mkern1.5mu
\psi^{(\sigma\bar{g})}\mkern1.5mu \psi^{(\bar{\tau}k)}\mkern1.5mu \psi^{(\bar{\nu}l)}$
$\displaystyle +\mskip4mu c_{15}\,\delta_{\rho\bar{\tau}}\mkern1.5mu \delta_{\sigma\bar{\nu}}\mkern1.5mu
t^{b}_{k\bar{i}}\mkern1.5mu t^{c}_{l\bar{g}}\mkern1.5mu \delta_{bc}\,J^{u(1)}\mkern1.5mu
J^{(\rho\bar{i})}\mkern1.5mu \psi^{(\sigma\bar{g})}\mkern1.5mu \psi^{(\bar{\tau}k)}\mkern1.5mu
\psi^{(\bar{\nu}l)}$
$\displaystyle +\mskip4mu c_{16}\,t^{\gamma}_{\rho\bar{\tau}}\mkern1.5mu \delta_{\beta\gamma}\mkern1.5mu
\delta_{k\bar{i}}\,\partial J^{\beta}\mkern1.5mu J^{(\rho\bar{i})}\mkern1.5mu \psi^{(\bar{\tau}k)}$
$\displaystyle +\mskip4mu c_{17}\,t^{\gamma}_{\rho\bar{\tau}}\mkern1.5mu \delta_{\beta\gamma}\mkern1.5mu
\delta_{k\bar{i}}\,J^{\beta}\mkern1.5mu \partial J^{(\rho\bar{i})}\mkern1.5mu \psi^{(\bar{\tau}k)}$
$\displaystyle +\mskip4mu c_{18}\,t^{\gamma}_{\rho\bar{\tau}}\mkern1.5mu \delta_{\beta\gamma}\mkern1.5mu
\delta_{k\bar{i}}\,J^{\beta}\mkern1.5mu J^{(\rho\bar{i})}\mkern1.5mu \partial \psi^{(\bar{\tau}k)}$
$\displaystyle +\mskip4mu c_{19}\,\delta_{\rho\bar{\tau}}\mkern1.5mu t^{\gamma}_{\sigma\bar{\nu}}\mkern1.5mu
\delta_{\beta\gamma}\mkern1.5mu \delta_{k\bar{i}}\mkern1.5mu \delta_{l\bar{g}}\,J^{\beta}\mkern1.5mu
J^{(\rho\bar{i})}\mkern1.5mu \psi^{(\sigma\bar{g})}\mkern1.5mu \psi^{(\bar{\tau}k)}\mkern1.5mu
\psi^{(\bar{\nu}l)}$
$\displaystyle +\mskip4mu c_{20}\,\delta_{\rho\bar{\tau}}\mkern1.5mu t^{\gamma}_{\sigma\bar{\nu}}\mkern1.5mu
\delta_{\beta\gamma}\mkern1.5mu t^{b}_{k\bar{i}}\mkern1.5mu t^{c}_{l\bar{g}}\mkern1.5mu
\delta_{bc}\,J^{\beta}\mkern1.5mu J^{(\rho\bar{i})}\mkern1.5mu \psi^{(\sigma\bar{g})}\mkern1.5mu
\psi^{(\bar{\tau}k)}\mkern1.5mu \psi^{(\bar{\nu}l)}$
$\displaystyle +\mskip4mu c_{21}\,t^{\gamma}_{\rho\bar{\tau}}\mkern1.5mu \delta_{\sigma\bar{\nu}}\mkern1.5mu
\delta_{\beta\gamma}\mkern1.5mu \delta_{k\bar{i}}\mkern1.5mu \delta_{l\bar{g}}\,J^{\beta}\mkern1.5mu
J^{(\rho\bar{i})}\mkern1.5mu \psi^{(\sigma\bar{g})}\mkern1.5mu \psi^{(\bar{\tau}k)}\mkern1.5mu
\psi^{(\bar{\nu}l)}$
$\displaystyle +\mskip4mu c_{22}\,t^{\gamma}_{\rho\bar{\tau}}\mkern1.5mu \delta_{\sigma\bar{\nu}}\mkern1.5mu
\delta_{\beta\gamma}\mkern1.5mu t^{b}_{k\bar{i}}\mkern1.5mu t^{c}_{l\bar{g}}\mkern1.5mu
\delta_{bc}\,J^{\beta}\mkern1.5mu J^{(\rho\bar{i})}\mkern1.5mu \psi^{(\sigma\bar{g})}\mkern1.5mu
\psi^{(\bar{\tau}k)}\mkern1.5mu \psi^{(\bar{\nu}l)}$
$\displaystyle +\mskip4mu c_{23}\,\delta_{\rho\bar{\tau}}\mkern1.5mu t^{c}_{k\bar{i}}\mkern1.5mu
\delta_{bc}\,\partial J^{b}\mkern1.5mu J^{(\rho\bar{i})}\mkern1.5mu \psi^{(\bar{\tau}k)}$
$\displaystyle +\mskip4mu c_{24}\,\delta_{\rho\bar{\tau}}\mkern1.5mu t^{c}_{k\bar{i}}\mkern1.5mu
\delta_{bc}\,J^{b}\mkern1.5mu \partial J^{(\rho\bar{i})}\mkern1.5mu \psi^{(\bar{\tau}k)}$
$\displaystyle +\mskip4mu c_{25}\,\delta_{\rho\bar{\tau}}\mkern1.5mu t^{c}_{k\bar{i}}\mkern1.5mu
\delta_{bc}\,J^{b}\mkern1.5mu J^{(\rho\bar{i})}\mkern1.5mu \partial \psi^{(\bar{\tau}k)}$
$\displaystyle +\mskip4mu c_{26}\,\delta_{\rho\bar{\tau}}\mkern1.5mu \delta_{\sigma\bar{\nu}}\mkern1.5mu
\delta_{k\bar{i}}\mkern1.5mu t^{c}_{l\bar{g}}\mkern1.5mu \delta_{bc}\,J^{b}\mkern1.5mu
J^{(\rho\bar{i})}\mkern1.5mu \psi^{(\sigma\bar{g})}\mkern1.5mu \psi^{(\bar{\tau}k)}\mkern1.5mu
\psi^{(\bar{\nu}l)}$
$\displaystyle +\mskip4mu c_{27}\,\delta_{\rho\bar{\tau}}\mkern1.5mu \delta_{\sigma\bar{\nu}}\mkern1.5mu
t^{c}_{k\bar{i}}\mkern1.5mu \delta_{l\bar{g}}\mkern1.5mu \delta_{bc}\,J^{b}\mkern1.5mu
J^{(\rho\bar{i})}\mkern1.5mu \psi^{(\sigma\bar{g})}\mkern1.5mu \psi^{(\bar{\tau}k)}\mkern1.5mu
\psi^{(\bar{\nu}l)}$
$\displaystyle +\mskip4mu c_{28}\,\delta_{\rho\bar{\tau}}\mkern1.5mu \delta_{\sigma\bar{\nu}}\mkern1.5mu
t^{c}_{k\bar{i}}\mkern1.5mu t^{r}_{l\bar{g}}\mkern1.5mu d^{bcr}\,J^{b}\mkern1.5mu
J^{(\rho\bar{i})}\mkern1.5mu \psi^{(\sigma\bar{g})}\mkern1.5mu \psi^{(\bar{\tau}k)}\mkern1.5mu
\psi^{(\bar{\nu}l)}$
$\displaystyle +\mskip4mu c_{29}\,\delta_{\rho\bar{\tau}}\mkern1.5mu \delta_{\sigma\bar{\nu}}\mkern1.5mu
t^{c}_{k\bar{i}}\mkern1.5mu t^{r}_{l\bar{g}}\mkern1.5mu f^{bcr}\,J^{b}\mkern1.5mu
J^{(\rho\bar{i})}\mkern1.5mu \psi^{(\sigma\bar{g})}\mkern1.5mu \psi^{(\bar{\tau}k)}\mkern1.5mu
\psi^{(\bar{\nu}l)}$
$\displaystyle +\mskip4mu c_{30}\,\delta_{\rho\bar{\tau}}\mkern1.5mu
\delta_{k\bar{i}}\,\partial^{2}J^{(\rho\bar{i})}\mkern1.5mu \psi^{(\bar{\tau}k)}$
$\displaystyle +\mskip4mu c_{31}\,\delta_{\rho\bar{\tau}}\mkern1.5mu \delta_{k\bar{i}}\,\partial
J^{(\rho\bar{i})}\mkern1.5mu \partial \psi^{(\bar{\tau}k)}$
$\displaystyle +\mskip4mu c_{32}\,\delta_{\rho\bar{\tau}}\mkern1.5mu \delta_{\sigma\bar{\nu}}\mkern1.5mu
\delta_{k\bar{i}}\mkern1.5mu \delta_{l\bar{g}}\,\partial J^{(\rho\bar{i})}\mkern1.5mu
\psi^{(\sigma\bar{g})}\mkern1.5mu \psi^{(\bar{\tau}k)}\mkern1.5mu \psi^{(\bar{\nu}l)}$
$\displaystyle +\mskip4mu c_{33}\,\delta_{\rho\bar{\tau}}\mkern1.5mu \delta_{\sigma\bar{\nu}}\mkern1.5mu
t^{b}_{k\bar{i}}\mkern1.5mu t^{c}_{l\bar{g}}\mkern1.5mu \delta_{bc}\,\partial J^{(\rho\bar{i})}\mkern1.5mu
\psi^{(\sigma\bar{g})}\mkern1.5mu \psi^{(\bar{\tau}k)}\mkern1.5mu \psi^{(\bar{\nu}l)}$
$\displaystyle +\mskip4mu c_{34}\,\delta_{\rho\bar{\tau}}\mkern1.5mu
\delta_{k\bar{i}}\,J^{(\rho\bar{i})}\mkern1.5mu \partial^{2}\psi^{(\bar{\tau}k)}$
$\displaystyle +\mskip4mu c_{35}\,\delta_{\rho\bar{\tau}}\mkern1.5mu \delta_{\sigma\bar{\nu}}\mkern1.5mu
\delta_{k\bar{i}}\mkern1.5mu \delta_{l\bar{g}}\,J^{(\rho\bar{i})}\mkern1.5mu
\psi^{(\sigma\bar{g})}\mkern1.5mu \psi^{(\bar{\tau}k)}\mkern1.5mu \partial \psi^{(\bar{\nu}l)}$
$\displaystyle +\mskip4mu c_{36}\,\delta_{\rho\bar{\tau}}\mkern1.5mu \delta_{\sigma\bar{\nu}}\mkern1.5mu
t^{b}_{k\bar{i}}\mkern1.5mu t^{c}_{l\bar{g}}\mkern1.5mu \delta_{bc}\,J^{(\rho\bar{i})}\mkern1.5mu
\psi^{(\sigma\bar{g})}\mkern1.5mu \psi^{(\bar{\tau}k)}\mkern1.5mu \partial \psi^{(\bar{\nu}l)}$
$\displaystyle +\mskip4mu c_{37}\,t^{\beta}_{\rho\bar{\tau}}\mkern1.5mu
t^{\gamma}_{\sigma\bar{\nu}}\mkern1.5mu \delta_{\beta\gamma}\mkern1.5mu \delta_{k\bar{i}}\mkern1.5mu
\delta_{l\bar{g}}\,J^{(\rho\bar{i})}\mkern1.5mu \psi^{(\sigma\bar{g})}\mkern1.5mu
\psi^{(\bar{\tau}k)}\mkern1.5mu \partial \psi^{(\bar{\nu}l)}$
$\displaystyle +\mskip4mu c_{38}\,t^{\beta}_{\rho\bar{\tau}}\mkern1.5mu
t^{\gamma}_{\sigma\bar{\nu}}\mkern1.5mu \delta_{\beta\gamma}\mkern1.5mu t^{b}_{k\bar{i}}\mkern1.5mu
t^{c}_{l\bar{g}}\mkern1.5mu \delta_{bc}\,J^{(\rho\bar{i})}\mkern1.5mu \psi^{(\sigma\bar{g})}\mkern1.5mu
\psi^{(\bar{\tau}k)}\mkern1.5mu \partial \psi^{(\bar{\nu}l)}\,.$\appendeqnum{eq:op_Gp72_0}\par}

All the coefficients are given by the {\tt ancillary} file
of the arXiv version.

%%%%%%%%%%%%%%%%%%%%%%%%%%%%%%%%%%%%%%%%%%%%%%%%%%%%%%%%%%%%%%
\subsection{\texorpdfstring{ The next other spin-$\protect\frac{7}{2}$ current}{Spin-7/2 Singlet Current G-(7/2),0(w) with Coefficients c1,
    ..., c38}}
%%%%%%%%%%%%%%%%%%%%%%%%%%%%%%%%%%%%%%%%%%%%%%%%%%%%%%%%%%

The next other spin-$\frac{7}{2}$ current appearing
in (\ref{eq:G72_0_sum}) is given by

{\small\raggedright\spaceskip=0.36em\relax\xspaceskip=0.36em\relax\setlength{\lineskiplimit}{2.6pt}\setlength{\lineskip}{3.8pt}\binoppenalty=10000\relpenalty=10000%
\startopeq{G^{-(\frac{7}{2}),0}(w)} c_{1}\,\delta_{\rho\bar{\tau}}\mkern1.5mu
\delta_{k\bar{i}}\,J^{u(1)}\mkern1.5mu J^{u(1)}\mkern1.5mu J^{(\bar{\tau}k)}\mkern1.5mu
\psi^{(\rho\bar{i})}$
$\displaystyle +\mskip4mu c_{2}\,t^{\gamma}_{\rho\bar{\tau}}\mkern1.5mu \delta_{\beta\gamma}\mkern1.5mu
\delta_{k\bar{i}}\,J^{u(1)}\mkern1.5mu J^{\beta}\mkern1.5mu J^{(\bar{\tau}k)}\mkern1.5mu
\psi^{(\rho\bar{i})}$
$\displaystyle +\mskip4mu c_{3}\,\delta_{\rho\bar{\tau}}\mkern1.5mu t^{c}_{k\bar{i}}\mkern1.5mu
\delta_{bc}\,J^{u(1)}\mkern1.5mu J^{b}\mkern1.5mu J^{(\bar{\tau}k)}\mkern1.5mu \psi^{(\rho\bar{i})}$
$\displaystyle +\mskip4mu c_{4}\,\delta_{\rho\bar{\tau}}\mkern1.5mu \delta_{\sigma\bar{\nu}}\mkern1.5mu
\delta_{k\bar{i}}\mkern1.5mu \delta_{l\bar{g}}\,J^{(\rho\bar{i})}\mkern1.5mu J^{(\bar{\tau}k)}\mkern1.5mu
J^{(\bar{\nu}l)}\mkern1.5mu \psi^{(\sigma\bar{g})}$
$\displaystyle +\mskip4mu c_{5}\,\delta_{\rho\bar{\tau}}\mkern1.5mu \delta_{\sigma\bar{\nu}}\mkern1.5mu
t^{b}_{k\bar{i}}\mkern1.5mu t^{c}_{l\bar{g}}\mkern1.5mu \delta_{bc}\,J^{(\rho\bar{i})}\mkern1.5mu
J^{(\bar{\tau}k)}\mkern1.5mu J^{(\bar{\nu}l)}\mkern1.5mu \psi^{(\sigma\bar{g})}$
$\displaystyle +\mskip4mu c_{6}\,\delta_{\rho\bar{\tau}}\mkern1.5mu \delta_{\beta\gamma}\mkern1.5mu
\delta_{k\bar{i}}\,J^{\beta}\mkern1.5mu J^{\gamma}\mkern1.5mu J^{(\bar{\tau}k)}\mkern1.5mu
\psi^{(\rho\bar{i})}$
$\displaystyle +\mskip4mu c_{7}\,t^{\delta}_{\rho\bar{\tau}}\mkern1.5mu d^{\beta\gamma\delta}\mkern1.5mu
\delta_{k\bar{i}}\,J^{\beta}\mkern1.5mu J^{\gamma}\mkern1.5mu J^{(\bar{\tau}k)}\mkern1.5mu
\psi^{(\rho\bar{i})}$
$\displaystyle +\mskip4mu c_{8}\,t^{\gamma}_{\rho\bar{\tau}}\mkern1.5mu \delta_{\beta\gamma}\mkern1.5mu
t^{c}_{k\bar{i}}\mkern1.5mu \delta_{bc}\,J^{\beta}\mkern1.5mu J^{b}\mkern1.5mu J^{(\bar{\tau}k)}\mkern1.5mu
\psi^{(\rho\bar{i})}$
$\displaystyle +\mskip4mu c_{9}\,\delta_{\rho\bar{\tau}}\mkern1.5mu \delta_{k\bar{i}}\mkern1.5mu
\delta_{bc}\,J^{b}\mkern1.5mu J^{c}\mkern1.5mu J^{(\bar{\tau}k)}\mkern1.5mu \psi^{(\rho\bar{i})}$
$\displaystyle +\mskip4mu c_{10}\,\delta_{\rho\bar{\tau}}\mkern1.5mu t^{r}_{k\bar{i}}\mkern1.5mu
d^{bcr}\,J^{b}\mkern1.5mu J^{c}\mkern1.5mu J^{(\bar{\tau}k)}\mkern1.5mu \psi^{(\rho\bar{i})}$
$\displaystyle +\mskip4mu c_{11}\,\delta_{\rho\bar{\tau}}\mkern1.5mu \delta_{k\bar{i}}\,\partial
J^{u(1)}\mkern1.5mu J^{(\bar{\tau}k)}\mkern1.5mu \psi^{(\rho\bar{i})}$
$\displaystyle +\mskip4mu c_{12}\,\delta_{\rho\bar{\tau}}\mkern1.5mu \delta_{k\bar{i}}\,J^{u(1)}\mkern1.5mu
\partial J^{(\bar{\tau}k)}\mkern1.5mu \psi^{(\rho\bar{i})}$
$\displaystyle +\mskip4mu c_{13}\,\delta_{\rho\bar{\tau}}\mkern1.5mu \delta_{k\bar{i}}\,J^{u(1)}\mkern1.5mu
J^{(\bar{\tau}k)}\mkern1.5mu \partial \psi^{(\rho\bar{i})}$
$\displaystyle +\mskip4mu c_{14}\,\delta_{\rho\bar{\tau}}\mkern1.5mu \delta_{\sigma\bar{\nu}}\mkern1.5mu
\delta_{k\bar{i}}\mkern1.5mu \delta_{l\bar{g}}\,J^{u(1)}\mkern1.5mu J^{(\bar{\tau}k)}\mkern1.5mu
\psi^{(\rho\bar{i})}\mkern1.5mu \psi^{(\sigma\bar{g})}\mkern1.5mu \psi^{(\bar{\nu}l)}$
$\displaystyle +\mskip4mu c_{15}\,\delta_{\rho\bar{\tau}}\mkern1.5mu \delta_{\sigma\bar{\nu}}\mkern1.5mu
t^{b}_{k\bar{i}}\mkern1.5mu t^{c}_{l\bar{g}}\mkern1.5mu \delta_{bc}\,J^{u(1)}\mkern1.5mu
J^{(\bar{\tau}k)}\mkern1.5mu \psi^{(\rho\bar{i})}\mkern1.5mu \psi^{(\sigma\bar{g})}\mkern1.5mu
\psi^{(\bar{\nu}l)}$
$\displaystyle +\mskip4mu c_{16}\,t^{\gamma}_{\rho\bar{\tau}}\mkern1.5mu \delta_{\beta\gamma}\mkern1.5mu
\delta_{k\bar{i}}\,\partial J^{\beta}\mkern1.5mu J^{(\bar{\tau}k)}\mkern1.5mu \psi^{(\rho\bar{i})}$
$\displaystyle +\mskip4mu c_{17}\,t^{\gamma}_{\rho\bar{\tau}}\mkern1.5mu \delta_{\beta\gamma}\mkern1.5mu
\delta_{k\bar{i}}\,J^{\beta}\mkern1.5mu \partial J^{(\bar{\tau}k)}\mkern1.5mu \psi^{(\rho\bar{i})}$
$\displaystyle +\mskip4mu c_{18}\,t^{\gamma}_{\rho\bar{\tau}}\mkern1.5mu \delta_{\beta\gamma}\mkern1.5mu
\delta_{k\bar{i}}\,J^{\beta}\mkern1.5mu J^{(\bar{\tau}k)}\mkern1.5mu \partial \psi^{(\rho\bar{i})}$
$\displaystyle +\mskip4mu c_{19}\,\delta_{\rho\bar{\tau}}\mkern1.5mu t^{\gamma}_{\sigma\bar{\nu}}\mkern1.5mu
\delta_{\beta\gamma}\mkern1.5mu \delta_{k\bar{i}}\mkern1.5mu \delta_{l\bar{g}}\,J^{\beta}\mkern1.5mu
J^{(\bar{\tau}k)}\mkern1.5mu \psi^{(\rho\bar{i})}\mkern1.5mu \psi^{(\sigma\bar{g})}\mkern1.5mu
\psi^{(\bar{\nu}l)}$
$\displaystyle +\mskip4mu c_{20}\,\delta_{\rho\bar{\tau}}\mkern1.5mu t^{\gamma}_{\sigma\bar{\nu}}\mkern1.5mu
\delta_{\beta\gamma}\mkern1.5mu t^{b}_{k\bar{i}}\mkern1.5mu t^{c}_{l\bar{g}}\mkern1.5mu
\delta_{bc}\,J^{\beta}\mkern1.5mu J^{(\bar{\tau}k)}\mkern1.5mu \psi^{(\rho\bar{i})}\mkern1.5mu
\psi^{(\sigma\bar{g})}\mkern1.5mu \psi^{(\bar{\nu}l)}$
$\displaystyle +\mskip4mu c_{21}\,t^{\gamma}_{\rho\bar{\tau}}\mkern1.5mu \delta_{\sigma\bar{\nu}}\mkern1.5mu
\delta_{\beta\gamma}\mkern1.5mu \delta_{k\bar{i}}\mkern1.5mu \delta_{l\bar{g}}\,J^{\beta}\mkern1.5mu
J^{(\bar{\tau}k)}\mkern1.5mu \psi^{(\rho\bar{i})}\mkern1.5mu \psi^{(\sigma\bar{g})}\mkern1.5mu
\psi^{(\bar{\nu}l)}$
$\displaystyle +\mskip4mu c_{22}\,t^{\gamma}_{\rho\bar{\tau}}\mkern1.5mu \delta_{\sigma\bar{\nu}}\mkern1.5mu
\delta_{\beta\gamma}\mkern1.5mu t^{b}_{k\bar{i}}\mkern1.5mu t^{c}_{l\bar{g}}\mkern1.5mu
\delta_{bc}\,J^{\beta}\mkern1.5mu J^{(\bar{\tau}k)}\mkern1.5mu \psi^{(\rho\bar{i})}\mkern1.5mu
\psi^{(\sigma\bar{g})}\mkern1.5mu \psi^{(\bar{\nu}l)}$
$\displaystyle +\mskip4mu c_{23}\,\delta_{\rho\bar{\tau}}\mkern1.5mu t^{c}_{k\bar{i}}\mkern1.5mu
\delta_{bc}\,\partial J^{b}\mkern1.5mu J^{(\bar{\tau}k)}\mkern1.5mu \psi^{(\rho\bar{i})}$
$\displaystyle +\mskip4mu c_{24}\,\delta_{\rho\bar{\tau}}\mkern1.5mu t^{c}_{k\bar{i}}\mkern1.5mu
\delta_{bc}\,J^{b}\mkern1.5mu \partial J^{(\bar{\tau}k)}\mkern1.5mu \psi^{(\rho\bar{i})}$
$\displaystyle +\mskip4mu c_{25}\,\delta_{\rho\bar{\tau}}\mkern1.5mu t^{c}_{k\bar{i}}\mkern1.5mu
\delta_{bc}\,J^{b}\mkern1.5mu J^{(\bar{\tau}k)}\mkern1.5mu \partial \psi^{(\rho\bar{i})}$
$\displaystyle +\mskip4mu c_{26}\,\delta_{\rho\bar{\tau}}\mkern1.5mu \delta_{\sigma\bar{\nu}}\mkern1.5mu
\delta_{k\bar{i}}\mkern1.5mu t^{c}_{l\bar{g}}\mkern1.5mu \delta_{bc}\,J^{b}\mkern1.5mu
J^{(\bar{\tau}k)}\mkern1.5mu \psi^{(\rho\bar{i})}\mkern1.5mu \psi^{(\sigma\bar{g})}\mkern1.5mu
\psi^{(\bar{\nu}l)}$
$\displaystyle +\mskip4mu c_{27}\,\delta_{\rho\bar{\tau}}\mkern1.5mu \delta_{\sigma\bar{\nu}}\mkern1.5mu
t^{c}_{k\bar{i}}\mkern1.5mu \delta_{l\bar{g}}\mkern1.5mu \delta_{bc}\,J^{b}\mkern1.5mu
J^{(\bar{\tau}k)}\mkern1.5mu \psi^{(\rho\bar{i})}\mkern1.5mu \psi^{(\sigma\bar{g})}\mkern1.5mu
\psi^{(\bar{\nu}l)}$
$\displaystyle +\mskip4mu c_{28}\,\delta_{\rho\bar{\tau}}\mkern1.5mu \delta_{\sigma\bar{\nu}}\mkern1.5mu
t^{c}_{k\bar{i}}\mkern1.5mu t^{r}_{l\bar{g}}\mkern1.5mu d^{bcr}\,J^{b}\mkern1.5mu
J^{(\bar{\tau}k)}\mkern1.5mu \psi^{(\rho\bar{i})}\mkern1.5mu \psi^{(\sigma\bar{g})}\mkern1.5mu
\psi^{(\bar{\nu}l)}$
$\displaystyle +\mskip4mu c_{29}\,\delta_{\rho\bar{\tau}}\mkern1.5mu \delta_{\sigma\bar{\nu}}\mkern1.5mu
t^{c}_{k\bar{i}}\mkern1.5mu t^{r}_{l\bar{g}}\mkern1.5mu f^{bcr}\,J^{b}\mkern1.5mu
J^{(\bar{\tau}k)}\mkern1.5mu \psi^{(\rho\bar{i})}\mkern1.5mu \psi^{(\sigma\bar{g})}\mkern1.5mu
\psi^{(\bar{\nu}l)}$
$\displaystyle +\mskip4mu c_{30}\,\delta_{\rho\bar{\tau}}\mkern1.5mu
\delta_{k\bar{i}}\,\partial^{2}J^{(\bar{\tau}k)}\mkern1.5mu \psi^{(\rho\bar{i})}$
$\displaystyle +\mskip4mu c_{31}\,\delta_{\rho\bar{\tau}}\mkern1.5mu \delta_{k\bar{i}}\,\partial
J^{(\bar{\tau}k)}\mkern1.5mu \partial \psi^{(\rho\bar{i})}$
$\displaystyle +\mskip4mu c_{32}\,\delta_{\rho\bar{\tau}}\mkern1.5mu \delta_{\sigma\bar{\nu}}\mkern1.5mu
\delta_{k\bar{i}}\mkern1.5mu \delta_{l\bar{g}}\,\partial J^{(\bar{\tau}k)}\mkern1.5mu
\psi^{(\rho\bar{i})}\mkern1.5mu \psi^{(\sigma\bar{g})}\mkern1.5mu \psi^{(\bar{\nu}l)}$
$\displaystyle +\mskip4mu c_{33}\,\delta_{\rho\bar{\tau}}\mkern1.5mu \delta_{\sigma\bar{\nu}}\mkern1.5mu
t^{b}_{k\bar{i}}\mkern1.5mu t^{c}_{l\bar{g}}\mkern1.5mu \delta_{bc}\,\partial J^{(\bar{\tau}k)}\mkern1.5mu
\psi^{(\rho\bar{i})}\mkern1.5mu \psi^{(\sigma\bar{g})}\mkern1.5mu \psi^{(\bar{\nu}l)}$
$\displaystyle +\mskip4mu c_{34}\,\delta_{\rho\bar{\tau}}\mkern1.5mu
\delta_{k\bar{i}}\,J^{(\bar{\tau}k)}\mkern1.5mu \partial^{2}\psi^{(\rho\bar{i})}$
$\displaystyle +\mskip4mu c_{35}\,\delta_{\rho\bar{\tau}}\mkern1.5mu \delta_{\sigma\bar{\nu}}\mkern1.5mu
\delta_{k\bar{i}}\mkern1.5mu \delta_{l\bar{g}}\,J^{(\bar{\tau}k)}\mkern1.5mu \psi^{(\rho\bar{i})}\mkern1.5mu
\partial \psi^{(\sigma\bar{g})}\mkern1.5mu \psi^{(\bar{\nu}l)}$
$\displaystyle +\mskip4mu c_{36}\,\delta_{\rho\bar{\tau}}\mkern1.5mu \delta_{\sigma\bar{\nu}}\mkern1.5mu
t^{b}_{k\bar{i}}\mkern1.5mu t^{c}_{l\bar{g}}\mkern1.5mu \delta_{bc}\,J^{(\bar{\tau}k)}\mkern1.5mu
\psi^{(\rho\bar{i})}\mkern1.5mu \partial \psi^{(\sigma\bar{g})}\mkern1.5mu \psi^{(\bar{\nu}l)}$
$\displaystyle +\mskip4mu c_{37}\,t^{\beta}_{\rho\bar{\tau}}\mkern1.5mu
t^{\gamma}_{\sigma\bar{\nu}}\mkern1.5mu \delta_{\beta\gamma}\mkern1.5mu \delta_{k\bar{i}}\mkern1.5mu
\delta_{l\bar{g}}\,J^{(\bar{\tau}k)}\mkern1.5mu \psi^{(\rho\bar{i})}\mkern1.5mu \partial
\psi^{(\sigma\bar{g})}\mkern1.5mu \psi^{(\bar{\nu}l)}$
$\displaystyle +\mskip4mu c_{38}\,t^{\beta}_{\rho\bar{\tau}}\mkern1.5mu
t^{\gamma}_{\sigma\bar{\nu}}\mkern1.5mu \delta_{\beta\gamma}\mkern1.5mu t^{b}_{k\bar{i}}\mkern1.5mu
t^{c}_{l\bar{g}}\mkern1.5mu \delta_{bc}\,J^{(\bar{\tau}k)}\mkern1.5mu \psi^{(\rho\bar{i})}\mkern1.5mu
\partial \psi^{(\sigma\bar{g})}\mkern1.5mu \psi^{(\bar{\nu}l)}\,.$\appendeqnum{eq:op_Gm72_0}\par}

As before, we present all the coefficients in the
{\tt ancillary} file
of the arXiv version.

%%%%%%%%%%%%%%%%%%%%%%%%%%%%%%%%%%%%%%%%%%%%%%%%%%%%%%%%%%%%
\subsection{\texorpdfstring{The highest spin-$4$ current }{Spin-4 Singlet Current W+(4),0(w) with Coefficients c1, ..., c189}}
\label{app:W4p0}
%%%%%%%%%%%%%%%%%%%%%%%%%%%%%%%%%%%%%%%%%%%%%%%%%%%%%%%%%%%%

The highest spin-$4$ current appearing in (\ref{eq:3.3})
is 

{\small\raggedright\spaceskip=0.36em\relax\xspaceskip=0.36em\relax\setlength{\lineskiplimit}{2.6pt}\setlength{\lineskip}{3.8pt}\binoppenalty=10000\relpenalty=10000%
\startopeq{W^{+(4),0}(w)} c_{1}\,\delta_{\rho\bar{\tau}}\mkern1.5mu \delta_{k\bar{i}}\,J^{u(1)}\mkern1.5mu
J^{u(1)}\mkern1.5mu J^{(\rho\bar{i})}\mkern1.5mu J^{(\bar{\tau}k)}$
$\displaystyle +\mskip4mu c_{2}\,t^{\gamma}_{\rho\bar{\tau}}\mkern1.5mu \delta_{\beta\gamma}\mkern1.5mu
\delta_{k\bar{i}}\,J^{u(1)}\mkern1.5mu J^{\beta}\mkern1.5mu J^{(\rho\bar{i})}\mkern1.5mu J^{(\bar{\tau}k)}$
$\displaystyle +\mskip4mu c_{3}\,\delta_{\rho\bar{\tau}}\mkern1.5mu t^{c}_{k\bar{i}}\mkern1.5mu
\delta_{bc}\,J^{u(1)}\mkern1.5mu J^{b}\mkern1.5mu J^{(\rho\bar{i})}\mkern1.5mu J^{(\bar{\tau}k)}$
$\displaystyle +\mskip4mu c_{4}\,\delta_{\rho\bar{\tau}}\mkern1.5mu \delta_{\sigma\bar{\nu}}\mkern1.5mu
\delta_{k\bar{i}}\mkern1.5mu \delta_{l\bar{g}}\,J^{(\rho\bar{i})}\mkern1.5mu J^{(\sigma\bar{g})}\mkern1.5mu
J^{(\bar{\tau}k)}\mkern1.5mu J^{(\bar{\nu}l)}$
$\displaystyle +\mskip4mu c_{5}\,\delta_{\rho\bar{\tau}}\mkern1.5mu \delta_{\sigma\bar{\nu}}\mkern1.5mu
t^{b}_{k\bar{i}}\mkern1.5mu t^{c}_{l\bar{g}}\mkern1.5mu \delta_{bc}\,J^{(\rho\bar{i})}\mkern1.5mu
J^{(\sigma\bar{g})}\mkern1.5mu J^{(\bar{\tau}k)}\mkern1.5mu J^{(\bar{\nu}l)}$
$\displaystyle +\mskip4mu c_{6}\,\delta_{\rho\bar{\tau}}\mkern1.5mu \delta_{\beta\gamma}\mkern1.5mu
\delta_{k\bar{i}}\,J^{\beta}\mkern1.5mu J^{\gamma}\mkern1.5mu J^{(\rho\bar{i})}\mkern1.5mu
J^{(\bar{\tau}k)}$
$\displaystyle +\mskip4mu c_{7}\,t^{\delta}_{\rho\bar{\tau}}\mkern1.5mu d^{\beta\gamma\delta}\mkern1.5mu
\delta_{k\bar{i}}\,J^{\beta}\mkern1.5mu J^{\gamma}\mkern1.5mu J^{(\rho\bar{i})}\mkern1.5mu
J^{(\bar{\tau}k)}$
$\displaystyle +\mskip4mu c_{8}\,t^{\gamma}_{\rho\bar{\tau}}\mkern1.5mu \delta_{\beta\gamma}\mkern1.5mu
t^{c}_{k\bar{i}}\mkern1.5mu \delta_{bc}\,J^{\beta}\mkern1.5mu J^{b}\mkern1.5mu J^{(\rho\bar{i})}\mkern1.5mu
J^{(\bar{\tau}k)}$
$\displaystyle +\mskip4mu c_{9}\,\delta_{\rho\bar{\tau}}\mkern1.5mu \delta_{k\bar{i}}\mkern1.5mu
\delta_{bc}\,J^{b}\mkern1.5mu J^{c}\mkern1.5mu J^{(\rho\bar{i})}\mkern1.5mu J^{(\bar{\tau}k)}$
$\displaystyle +\mskip4mu c_{10}\,\delta_{\rho\bar{\tau}}\mkern1.5mu t^{r}_{k\bar{i}}\mkern1.5mu
d^{bcr}\,J^{b}\mkern1.5mu J^{c}\mkern1.5mu J^{(\rho\bar{i})}\mkern1.5mu J^{(\bar{\tau}k)}$
$\displaystyle +\mskip4mu c_{11}\,\delta_{\rho\bar{\tau}}\mkern1.5mu \delta_{k\bar{i}}\,\partial
J^{u(1)}\mkern1.5mu J^{(\rho\bar{i})}\mkern1.5mu J^{(\bar{\tau}k)}$
$\displaystyle +\mskip4mu c_{12}\,\delta_{\beta\gamma}\,\partial J^{u(1)}\mkern1.5mu J^{\beta}\mkern1.5mu
J^{\gamma}$
$\displaystyle +\mskip4mu c_{13}\,\delta_{bc}\,\partial J^{u(1)}\mkern1.5mu J^{b}\mkern1.5mu J^{c}$
$\displaystyle +\mskip4mu c_{14}\,J^{u(1)}\mkern1.5mu J^{u(1)}\mkern1.5mu \partial J^{u(1)}$
$\displaystyle +\mskip4mu c_{15}\,\delta_{\rho\bar{\tau}}\mkern1.5mu \delta_{k\bar{i}}\,J^{u(1)}\mkern1.5mu
J^{u(1)}\mkern1.5mu J^{u(1)}\mkern1.5mu \psi^{(\rho\bar{i})}\mkern1.5mu \psi^{(\bar{\tau}k)}$
$\displaystyle +\mskip4mu c_{16}\,t^{\gamma}_{\rho\bar{\tau}}\mkern1.5mu \delta_{\beta\gamma}\mkern1.5mu
\delta_{k\bar{i}}\,J^{u(1)}\mkern1.5mu J^{u(1)}\mkern1.5mu J^{\beta}\mkern1.5mu
\psi^{(\rho\bar{i})}\mkern1.5mu \psi^{(\bar{\tau}k)}$
$\displaystyle +\mskip4mu c_{17}\,\delta_{\rho\bar{\tau}}\mkern1.5mu t^{c}_{k\bar{i}}\mkern1.5mu
\delta_{bc}\,J^{u(1)}\mkern1.5mu J^{u(1)}\mkern1.5mu J^{b}\mkern1.5mu \psi^{(\rho\bar{i})}\mkern1.5mu
\psi^{(\bar{\tau}k)}$
$\displaystyle +\mskip4mu c_{18}\,\delta_{\rho\bar{\tau}}\mkern1.5mu \delta_{k\bar{i}}\,J^{u(1)}\mkern1.5mu
\partial J^{(\rho\bar{i})}\mkern1.5mu J^{(\bar{\tau}k)}$
$\displaystyle +\mskip4mu c_{19}\,\delta_{\rho\bar{\tau}}\mkern1.5mu \delta_{k\bar{i}}\,J^{u(1)}\mkern1.5mu
J^{(\rho\bar{i})}\mkern1.5mu \partial J^{(\bar{\tau}k)}$
$\displaystyle +\mskip4mu c_{20}\,\delta_{\rho\bar{\tau}}\mkern1.5mu \delta_{\sigma\bar{\nu}}\mkern1.5mu
\delta_{k\bar{i}}\mkern1.5mu \delta_{l\bar{g}}\,J^{u(1)}\mkern1.5mu J^{(\rho\bar{i})}\mkern1.5mu
J^{(\bar{\tau}k)}\mkern1.5mu \psi^{(\sigma\bar{g})}\mkern1.5mu \psi^{(\bar{\nu}l)}$
$\displaystyle +\mskip4mu c_{21}\,\delta_{\rho\bar{\tau}}\mkern1.5mu \delta_{\sigma\bar{\nu}}\mkern1.5mu
t^{b}_{k\bar{i}}\mkern1.5mu t^{c}_{l\bar{g}}\mkern1.5mu \delta_{bc}\,J^{u(1)}\mkern1.5mu
J^{(\rho\bar{i})}\mkern1.5mu J^{(\bar{\tau}k)}\mkern1.5mu \psi^{(\sigma\bar{g})}\mkern1.5mu
\psi^{(\bar{\nu}l)}$
$\displaystyle +\mskip4mu c_{22}\,t^{\beta}_{\rho\bar{\tau}}\mkern1.5mu
t^{\gamma}_{\sigma\bar{\nu}}\mkern1.5mu \delta_{\beta\gamma}\mkern1.5mu \delta_{k\bar{i}}\mkern1.5mu
\delta_{l\bar{g}}\,J^{u(1)}\mkern1.5mu J^{(\rho\bar{i})}\mkern1.5mu J^{(\bar{\tau}k)}\mkern1.5mu
\psi^{(\sigma\bar{g})}\mkern1.5mu \psi^{(\bar{\nu}l)}$
$\displaystyle +\mskip4mu c_{23}\,t^{\beta}_{\rho\bar{\tau}}\mkern1.5mu
t^{\gamma}_{\sigma\bar{\nu}}\mkern1.5mu \delta_{\beta\gamma}\mkern1.5mu t^{b}_{k\bar{i}}\mkern1.5mu
t^{c}_{l\bar{g}}\mkern1.5mu \delta_{bc}\,J^{u(1)}\mkern1.5mu J^{(\rho\bar{i})}\mkern1.5mu
J^{(\bar{\tau}k)}\mkern1.5mu \psi^{(\sigma\bar{g})}\mkern1.5mu \psi^{(\bar{\nu}l)}$
$\displaystyle +\mskip4mu c_{24}\,\delta_{\beta\gamma}\,J^{u(1)}\mkern1.5mu J^{\beta}\mkern1.5mu \partial
J^{\gamma}$
$\displaystyle +\mskip4mu c_{25}\,\delta_{\rho\bar{\tau}}\mkern1.5mu \delta_{\beta\gamma}\mkern1.5mu
\delta_{k\bar{i}}\,J^{u(1)}\mkern1.5mu J^{\beta}\mkern1.5mu J^{\gamma}\mkern1.5mu
\psi^{(\rho\bar{i})}\mkern1.5mu \psi^{(\bar{\tau}k)}$
$\displaystyle +\mskip4mu c_{26}\,t^{\delta}_{\rho\bar{\tau}}\mkern1.5mu d^{\beta\gamma\delta}\mkern1.5mu
\delta_{k\bar{i}}\,J^{u(1)}\mkern1.5mu J^{\beta}\mkern1.5mu J^{\gamma}\mkern1.5mu
\psi^{(\rho\bar{i})}\mkern1.5mu \psi^{(\bar{\tau}k)}$
$\displaystyle +\mskip4mu c_{27}\,t^{\gamma}_{\rho\bar{\tau}}\mkern1.5mu \delta_{\beta\gamma}\mkern1.5mu
t^{c}_{k\bar{i}}\mkern1.5mu \delta_{bc}\,J^{u(1)}\mkern1.5mu J^{\beta}\mkern1.5mu J^{b}\mkern1.5mu
\psi^{(\rho\bar{i})}\mkern1.5mu \psi^{(\bar{\tau}k)}$
$\displaystyle +\mskip4mu c_{28}\,\delta_{bc}\,J^{u(1)}\mkern1.5mu J^{b}\mkern1.5mu \partial J^{c}$
$\displaystyle +\mskip4mu c_{29}\,\delta_{\rho\bar{\tau}}\mkern1.5mu \delta_{k\bar{i}}\mkern1.5mu
\delta_{bc}\,J^{u(1)}\mkern1.5mu J^{b}\mkern1.5mu J^{c}\mkern1.5mu \psi^{(\rho\bar{i})}\mkern1.5mu
\psi^{(\bar{\tau}k)}$
$\displaystyle +\mskip4mu c_{30}\,\delta_{\rho\bar{\tau}}\mkern1.5mu t^{r}_{k\bar{i}}\mkern1.5mu
d^{bcr}\,J^{u(1)}\mkern1.5mu J^{b}\mkern1.5mu J^{c}\mkern1.5mu \psi^{(\rho\bar{i})}\mkern1.5mu
\psi^{(\bar{\tau}k)}$
$\displaystyle +\mskip4mu c_{31}\,t^{\gamma}_{\rho\bar{\tau}}\mkern1.5mu \delta_{\beta\gamma}\mkern1.5mu
\delta_{k\bar{i}}\,\partial J^{\beta}\mkern1.5mu J^{(\rho\bar{i})}\mkern1.5mu J^{(\bar{\tau}k)}$
$\displaystyle +\mskip4mu c_{32}\,t^{\gamma}_{\rho\bar{\tau}}\mkern1.5mu \delta_{\beta\gamma}\mkern1.5mu
\delta_{k\bar{i}}\,J^{\beta}\mkern1.5mu \partial J^{(\rho\bar{i})}\mkern1.5mu J^{(\bar{\tau}k)}$
$\displaystyle +\mskip4mu c_{33}\,t^{\gamma}_{\rho\bar{\tau}}\mkern1.5mu \delta_{\beta\gamma}\mkern1.5mu
\delta_{k\bar{i}}\,J^{\beta}\mkern1.5mu J^{(\rho\bar{i})}\mkern1.5mu \partial J^{(\bar{\tau}k)}$
$\displaystyle +\mskip4mu c_{34}\,\delta_{\rho\bar{\tau}}\mkern1.5mu t^{\gamma}_{\sigma\bar{\nu}}\mkern1.5mu
\delta_{\beta\gamma}\mkern1.5mu \delta_{k\bar{i}}\mkern1.5mu \delta_{l\bar{g}}\,J^{\beta}\mkern1.5mu
J^{(\rho\bar{i})}\mkern1.5mu J^{(\bar{\tau}k)}\mkern1.5mu \psi^{(\sigma\bar{g})}\mkern1.5mu
\psi^{(\bar{\nu}l)}$
$\displaystyle +\mskip4mu c_{35}\,\delta_{\rho\bar{\tau}}\mkern1.5mu t^{\gamma}_{\sigma\bar{\nu}}\mkern1.5mu
\delta_{\beta\gamma}\mkern1.5mu t^{b}_{k\bar{i}}\mkern1.5mu t^{c}_{l\bar{g}}\mkern1.5mu
\delta_{bc}\,J^{\beta}\mkern1.5mu J^{(\rho\bar{i})}\mkern1.5mu J^{(\bar{\tau}k)}\mkern1.5mu
\psi^{(\sigma\bar{g})}\mkern1.5mu \psi^{(\bar{\nu}l)}$
$\displaystyle +\mskip4mu c_{36}\,t^{\gamma}_{\rho\bar{\tau}}\mkern1.5mu \delta_{\sigma\bar{\nu}}\mkern1.5mu
\delta_{\beta\gamma}\mkern1.5mu \delta_{k\bar{i}}\mkern1.5mu \delta_{l\bar{g}}\,J^{\beta}\mkern1.5mu
J^{(\rho\bar{i})}\mkern1.5mu J^{(\bar{\tau}k)}\mkern1.5mu \psi^{(\sigma\bar{g})}\mkern1.5mu
\psi^{(\bar{\nu}l)}$
$\displaystyle +\mskip4mu c_{37}\,t^{\gamma}_{\rho\bar{\tau}}\mkern1.5mu \delta_{\sigma\bar{\nu}}\mkern1.5mu
\delta_{\beta\gamma}\mkern1.5mu t^{b}_{k\bar{i}}\mkern1.5mu t^{c}_{l\bar{g}}\mkern1.5mu
\delta_{bc}\,J^{\beta}\mkern1.5mu J^{(\rho\bar{i})}\mkern1.5mu J^{(\bar{\tau}k)}\mkern1.5mu
\psi^{(\sigma\bar{g})}\mkern1.5mu \psi^{(\bar{\nu}l)}$
$\displaystyle +\mskip4mu c_{38}\,t^{\gamma}_{\rho\bar{\tau}}\mkern1.5mu
t^{\delta}_{\sigma\bar{\nu}}\mkern1.5mu d^{\beta\gamma\delta}\mkern1.5mu \delta_{k\bar{i}}\mkern1.5mu
\delta_{l\bar{g}}\,J^{\beta}\mkern1.5mu J^{(\rho\bar{i})}\mkern1.5mu J^{(\bar{\tau}k)}\mkern1.5mu
\psi^{(\sigma\bar{g})}\mkern1.5mu \psi^{(\bar{\nu}l)}$
$\displaystyle +\mskip4mu c_{39}\,t^{\gamma}_{\rho\bar{\tau}}\mkern1.5mu
t^{\delta}_{\sigma\bar{\nu}}\mkern1.5mu d^{\beta\gamma\delta}\mkern1.5mu t^{b}_{k\bar{i}}\mkern1.5mu
t^{c}_{l\bar{g}}\mkern1.5mu \delta_{bc}\,J^{\beta}\mkern1.5mu J^{(\rho\bar{i})}\mkern1.5mu
J^{(\bar{\tau}k)}\mkern1.5mu \psi^{(\sigma\bar{g})}\mkern1.5mu \psi^{(\bar{\nu}l)}$
$\displaystyle +\mskip4mu c_{40}\,d^{\beta\gamma\delta}\,J^{\beta}\mkern1.5mu J^{\gamma}\mkern1.5mu \partial
J^{\delta}$
$\displaystyle +\mskip4mu c_{41}\,\delta_{\rho\bar{\tau}}\mkern1.5mu d^{\beta\gamma\delta}\mkern1.5mu
\delta_{k\bar{i}}\,J^{\beta}\mkern1.5mu J^{\gamma}\mkern1.5mu J^{\delta}\mkern1.5mu
\psi^{(\rho\bar{i})}\mkern1.5mu \psi^{(\bar{\tau}k)}$
$\displaystyle +\mskip4mu c_{42}\,t^{\omega}_{\rho\bar{\tau}}\mkern1.5mu \delta_{\beta\gamma}\mkern1.5mu
\delta_{\delta\omega}\mkern1.5mu \delta_{k\bar{i}}\,J^{\beta}\mkern1.5mu J^{\gamma}\mkern1.5mu
J^{\delta}\mkern1.5mu \psi^{(\rho\bar{i})}\mkern1.5mu \psi^{(\bar{\tau}k)}$
$\displaystyle +\mskip4mu c_{43}\,t^{\omega}_{\rho\bar{\tau}}\mkern1.5mu d^{\beta\gamma\eta}\mkern1.5mu
d^{\delta\omega\eta}\mkern1.5mu \delta_{k\bar{i}}\,J^{\beta}\mkern1.5mu J^{\gamma}\mkern1.5mu
J^{\delta}\mkern1.5mu \psi^{(\rho\bar{i})}\mkern1.5mu \psi^{(\bar{\tau}k)}$
$\displaystyle +\mskip4mu c_{44}\,\delta_{\rho\bar{\tau}}\mkern1.5mu \delta_{\beta\gamma}\mkern1.5mu
t^{c}_{k\bar{i}}\mkern1.5mu \delta_{bc}\,J^{\beta}\mkern1.5mu J^{\gamma}\mkern1.5mu J^{b}\mkern1.5mu
\psi^{(\rho\bar{i})}\mkern1.5mu \psi^{(\bar{\tau}k)}$
$\displaystyle +\mskip4mu c_{45}\,t^{\delta}_{\rho\bar{\tau}}\mkern1.5mu d^{\beta\gamma\delta}\mkern1.5mu
t^{c}_{k\bar{i}}\mkern1.5mu \delta_{bc}\,J^{\beta}\mkern1.5mu J^{\gamma}\mkern1.5mu J^{b}\mkern1.5mu
\psi^{(\rho\bar{i})}\mkern1.5mu \psi^{(\bar{\tau}k)}$
$\displaystyle +\mskip4mu c_{46}\,t^{\gamma}_{\rho\bar{\tau}}\mkern1.5mu \delta_{\beta\gamma}\mkern1.5mu
\delta_{k\bar{i}}\mkern1.5mu \delta_{bc}\,J^{\beta}\mkern1.5mu J^{b}\mkern1.5mu J^{c}\mkern1.5mu
\psi^{(\rho\bar{i})}\mkern1.5mu \psi^{(\bar{\tau}k)}$
$\displaystyle +\mskip4mu c_{47}\,t^{\gamma}_{\rho\bar{\tau}}\mkern1.5mu \delta_{\beta\gamma}\mkern1.5mu
t^{r}_{k\bar{i}}\mkern1.5mu d^{bcr}\,J^{\beta}\mkern1.5mu J^{b}\mkern1.5mu J^{c}\mkern1.5mu
\psi^{(\rho\bar{i})}\mkern1.5mu \psi^{(\bar{\tau}k)}$
$\displaystyle +\mskip4mu c_{48}\,\delta_{\rho\bar{\tau}}\mkern1.5mu t^{c}_{k\bar{i}}\mkern1.5mu
\delta_{bc}\,\partial J^{b}\mkern1.5mu J^{(\rho\bar{i})}\mkern1.5mu J^{(\bar{\tau}k)}$
$\displaystyle +\mskip4mu c_{49}\,\delta_{\rho\bar{\tau}}\mkern1.5mu t^{c}_{k\bar{i}}\mkern1.5mu
\delta_{bc}\,J^{b}\mkern1.5mu \partial J^{(\rho\bar{i})}\mkern1.5mu J^{(\bar{\tau}k)}$
$\displaystyle +\mskip4mu c_{50}\,\delta_{\rho\bar{\tau}}\mkern1.5mu t^{c}_{k\bar{i}}\mkern1.5mu
\delta_{bc}\,J^{b}\mkern1.5mu J^{(\rho\bar{i})}\mkern1.5mu \partial J^{(\bar{\tau}k)}$
$\displaystyle +\mskip4mu c_{51}\,\delta_{\rho\bar{\tau}}\mkern1.5mu \delta_{\sigma\bar{\nu}}\mkern1.5mu
\delta_{k\bar{i}}\mkern1.5mu t^{c}_{l\bar{g}}\mkern1.5mu \delta_{bc}\,J^{b}\mkern1.5mu
J^{(\rho\bar{i})}\mkern1.5mu J^{(\bar{\tau}k)}\mkern1.5mu \psi^{(\sigma\bar{g})}\mkern1.5mu
\psi^{(\bar{\nu}l)}$
$\displaystyle +\mskip4mu c_{52}\,\delta_{\rho\bar{\tau}}\mkern1.5mu \delta_{\sigma\bar{\nu}}\mkern1.5mu
t^{c}_{k\bar{i}}\mkern1.5mu \delta_{l\bar{g}}\mkern1.5mu \delta_{bc}\,J^{b}\mkern1.5mu
J^{(\rho\bar{i})}\mkern1.5mu J^{(\bar{\tau}k)}\mkern1.5mu \psi^{(\sigma\bar{g})}\mkern1.5mu
\psi^{(\bar{\nu}l)}$
$\displaystyle +\mskip4mu c_{53}\,\delta_{\rho\bar{\tau}}\mkern1.5mu \delta_{\sigma\bar{\nu}}\mkern1.5mu
t^{c}_{k\bar{i}}\mkern1.5mu t^{r}_{l\bar{g}}\mkern1.5mu d^{bcr}\,J^{b}\mkern1.5mu
J^{(\rho\bar{i})}\mkern1.5mu J^{(\bar{\tau}k)}\mkern1.5mu \psi^{(\sigma\bar{g})}\mkern1.5mu
\psi^{(\bar{\nu}l)}$
$\displaystyle +\mskip4mu c_{54}\,t^{\beta}_{\rho\bar{\tau}}\mkern1.5mu
t^{\gamma}_{\sigma\bar{\nu}}\mkern1.5mu \delta_{\beta\gamma}\mkern1.5mu \delta_{k\bar{i}}\mkern1.5mu
t^{c}_{l\bar{g}}\mkern1.5mu \delta_{bc}\,J^{b}\mkern1.5mu J^{(\rho\bar{i})}\mkern1.5mu
J^{(\bar{\tau}k)}\mkern1.5mu \psi^{(\sigma\bar{g})}\mkern1.5mu \psi^{(\bar{\nu}l)}$
$\displaystyle +\mskip4mu c_{55}\,t^{\beta}_{\rho\bar{\tau}}\mkern1.5mu
t^{\gamma}_{\sigma\bar{\nu}}\mkern1.5mu \delta_{\beta\gamma}\mkern1.5mu t^{c}_{k\bar{i}}\mkern1.5mu
\delta_{l\bar{g}}\mkern1.5mu \delta_{bc}\,J^{b}\mkern1.5mu J^{(\rho\bar{i})}\mkern1.5mu
J^{(\bar{\tau}k)}\mkern1.5mu \psi^{(\sigma\bar{g})}\mkern1.5mu \psi^{(\bar{\nu}l)}$
$\displaystyle +\mskip4mu c_{56}\,t^{\beta}_{\rho\bar{\tau}}\mkern1.5mu
t^{\gamma}_{\sigma\bar{\nu}}\mkern1.5mu \delta_{\beta\gamma}\mkern1.5mu t^{c}_{k\bar{i}}\mkern1.5mu
t^{r}_{l\bar{g}}\mkern1.5mu d^{bcr}\,J^{b}\mkern1.5mu J^{(\rho\bar{i})}\mkern1.5mu
J^{(\bar{\tau}k)}\mkern1.5mu \psi^{(\sigma\bar{g})}\mkern1.5mu \psi^{(\bar{\nu}l)}$
$\displaystyle +\mskip4mu c_{57}\,d^{bcr}\,J^{b}\mkern1.5mu J^{c}\mkern1.5mu \partial J^{r}$
$\displaystyle +\mskip4mu c_{58}\,\delta_{\rho\bar{\tau}}\mkern1.5mu \delta_{k\bar{i}}\mkern1.5mu
d^{bcr}\,J^{b}\mkern1.5mu J^{c}\mkern1.5mu J^{r}\mkern1.5mu \psi^{(\rho\bar{i})}\mkern1.5mu
\psi^{(\bar{\tau}k)}$
$\displaystyle +\mskip4mu c_{59}\,\delta_{\rho\bar{\tau}}\mkern1.5mu t^{h}_{k\bar{i}}\mkern1.5mu
\delta_{bc}\mkern1.5mu \delta_{rh}\,J^{b}\mkern1.5mu J^{c}\mkern1.5mu J^{r}\mkern1.5mu
\psi^{(\rho\bar{i})}\mkern1.5mu \psi^{(\bar{\tau}k)}$
$\displaystyle +\mskip4mu c_{60}\,\delta_{\rho\bar{\tau}}\mkern1.5mu t^{h}_{k\bar{i}}\mkern1.5mu
d^{bce}\mkern1.5mu d^{rhe}\,J^{b}\mkern1.5mu J^{c}\mkern1.5mu J^{r}\mkern1.5mu
\psi^{(\rho\bar{i})}\mkern1.5mu \psi^{(\bar{\tau}k)}$
$\displaystyle +\mskip4mu c_{61}\,\partial J^{u(1)}\mkern1.5mu \partial J^{u(1)}$
$\displaystyle +\mskip4mu c_{62}\,t^{\gamma}_{\rho\bar{\tau}}\mkern1.5mu \delta_{\beta\gamma}\mkern1.5mu
\delta_{k\bar{i}}\,\partial J^{u(1)}\mkern1.5mu J^{\beta}\mkern1.5mu \psi^{(\rho\bar{i})}\mkern1.5mu
\psi^{(\bar{\tau}k)}$
$\displaystyle +\mskip4mu c_{63}\,\delta_{\rho\bar{\tau}}\mkern1.5mu t^{c}_{k\bar{i}}\mkern1.5mu
\delta_{bc}\,\partial J^{u(1)}\mkern1.5mu J^{b}\mkern1.5mu \psi^{(\rho\bar{i})}\mkern1.5mu
\psi^{(\bar{\tau}k)}$
$\displaystyle +\mskip4mu c_{64}\,J^{u(1)}\mkern1.5mu \partial^{2}J^{u(1)}$
$\displaystyle +\mskip4mu c_{65}\,\delta_{\rho\bar{\tau}}\mkern1.5mu \delta_{k\bar{i}}\,J^{u(1)}\mkern1.5mu
\partial J^{u(1)}\mkern1.5mu \psi^{(\rho\bar{i})}\mkern1.5mu \psi^{(\bar{\tau}k)}$
$\displaystyle +\mskip4mu c_{66}\,\delta_{\rho\bar{\tau}}\mkern1.5mu \delta_{k\bar{i}}\,J^{u(1)}\mkern1.5mu
J^{u(1)}\mkern1.5mu \partial \psi^{(\rho\bar{i})}\mkern1.5mu \psi^{(\bar{\tau}k)}$
$\displaystyle +\mskip4mu c_{67}\,\delta_{\rho\bar{\tau}}\mkern1.5mu \delta_{k\bar{i}}\,J^{u(1)}\mkern1.5mu
J^{u(1)}\mkern1.5mu \psi^{(\rho\bar{i})}\mkern1.5mu \partial \psi^{(\bar{\tau}k)}$
$\displaystyle +\mskip4mu c_{68}\,\delta_{\rho\bar{\tau}}\mkern1.5mu \delta_{\sigma\bar{\nu}}\mkern1.5mu
\delta_{k\bar{i}}\mkern1.5mu \delta_{l\bar{g}}\,J^{u(1)}\mkern1.5mu J^{u(1)}\mkern1.5mu
\psi^{(\rho\bar{i})}\mkern1.5mu \psi^{(\sigma\bar{g})}\mkern1.5mu \psi^{(\bar{\tau}k)}\mkern1.5mu
\psi^{(\bar{\nu}l)}$
$\displaystyle +\mskip4mu c_{69}\,\delta_{\rho\bar{\tau}}\mkern1.5mu \delta_{\sigma\bar{\nu}}\mkern1.5mu
t^{b}_{k\bar{i}}\mkern1.5mu t^{c}_{l\bar{g}}\mkern1.5mu \delta_{bc}\,J^{u(1)}\mkern1.5mu J^{u(1)}\mkern1.5mu
\psi^{(\rho\bar{i})}\mkern1.5mu \psi^{(\sigma\bar{g})}\mkern1.5mu \psi^{(\bar{\tau}k)}\mkern1.5mu
\psi^{(\bar{\nu}l)}$
$\displaystyle +\mskip4mu c_{70}\,t^{\gamma}_{\rho\bar{\tau}}\mkern1.5mu \delta_{\beta\gamma}\mkern1.5mu
\delta_{k\bar{i}}\,J^{u(1)}\mkern1.5mu \partial J^{\beta}\mkern1.5mu \psi^{(\rho\bar{i})}\mkern1.5mu
\psi^{(\bar{\tau}k)}$
$\displaystyle +\mskip4mu c_{71}\,t^{\gamma}_{\rho\bar{\tau}}\mkern1.5mu \delta_{\beta\gamma}\mkern1.5mu
\delta_{k\bar{i}}\,J^{u(1)}\mkern1.5mu J^{\beta}\mkern1.5mu \partial \psi^{(\rho\bar{i})}\mkern1.5mu
\psi^{(\bar{\tau}k)}$
$\displaystyle +\mskip4mu c_{72}\,t^{\gamma}_{\rho\bar{\tau}}\mkern1.5mu \delta_{\beta\gamma}\mkern1.5mu
\delta_{k\bar{i}}\,J^{u(1)}\mkern1.5mu J^{\beta}\mkern1.5mu \psi^{(\rho\bar{i})}\mkern1.5mu \partial
\psi^{(\bar{\tau}k)}$
$\displaystyle +\mskip4mu c_{73}\,\delta_{\rho\bar{\tau}}\mkern1.5mu t^{\gamma}_{\sigma\bar{\nu}}\mkern1.5mu
\delta_{\beta\gamma}\mkern1.5mu \delta_{k\bar{i}}\mkern1.5mu \delta_{l\bar{g}}\,J^{u(1)}\mkern1.5mu
J^{\beta}\mkern1.5mu \psi^{(\rho\bar{i})}\mkern1.5mu \psi^{(\sigma\bar{g})}\mkern1.5mu
\psi^{(\bar{\tau}k)}\mkern1.5mu \psi^{(\bar{\nu}l)}$
$\displaystyle +\mskip4mu c_{74}\,\delta_{\rho\bar{\tau}}\mkern1.5mu t^{\gamma}_{\sigma\bar{\nu}}\mkern1.5mu
\delta_{\beta\gamma}\mkern1.5mu t^{b}_{k\bar{i}}\mkern1.5mu t^{c}_{l\bar{g}}\mkern1.5mu
\delta_{bc}\,J^{u(1)}\mkern1.5mu J^{\beta}\mkern1.5mu \psi^{(\rho\bar{i})}\mkern1.5mu
\psi^{(\sigma\bar{g})}\mkern1.5mu \psi^{(\bar{\tau}k)}\mkern1.5mu \psi^{(\bar{\nu}l)}$
$\displaystyle +\mskip4mu c_{75}\,\delta_{\rho\bar{\tau}}\mkern1.5mu t^{c}_{k\bar{i}}\mkern1.5mu
\delta_{bc}\,J^{u(1)}\mkern1.5mu \partial J^{b}\mkern1.5mu \psi^{(\rho\bar{i})}\mkern1.5mu
\psi^{(\bar{\tau}k)}$
$\displaystyle +\mskip4mu c_{76}\,\delta_{\rho\bar{\tau}}\mkern1.5mu t^{c}_{k\bar{i}}\mkern1.5mu
\delta_{bc}\,J^{u(1)}\mkern1.5mu J^{b}\mkern1.5mu \partial \psi^{(\rho\bar{i})}\mkern1.5mu
\psi^{(\bar{\tau}k)}$
$\displaystyle +\mskip4mu c_{77}\,\delta_{\rho\bar{\tau}}\mkern1.5mu t^{c}_{k\bar{i}}\mkern1.5mu
\delta_{bc}\,J^{u(1)}\mkern1.5mu J^{b}\mkern1.5mu \psi^{(\rho\bar{i})}\mkern1.5mu \partial
\psi^{(\bar{\tau}k)}$
$\displaystyle +\mskip4mu c_{78}\,\delta_{\rho\bar{\tau}}\mkern1.5mu \delta_{\sigma\bar{\nu}}\mkern1.5mu
\delta_{k\bar{i}}\mkern1.5mu t^{c}_{l\bar{g}}\mkern1.5mu \delta_{bc}\,J^{u(1)}\mkern1.5mu J^{b}\mkern1.5mu
\psi^{(\rho\bar{i})}\mkern1.5mu \psi^{(\sigma\bar{g})}\mkern1.5mu \psi^{(\bar{\tau}k)}\mkern1.5mu
\psi^{(\bar{\nu}l)}$
$\displaystyle +\mskip4mu c_{79}\,\delta_{\rho\bar{\tau}}\mkern1.5mu \delta_{\sigma\bar{\nu}}\mkern1.5mu
t^{c}_{k\bar{i}}\mkern1.5mu t^{r}_{l\bar{g}}\mkern1.5mu d^{bcr}\,J^{u(1)}\mkern1.5mu J^{b}\mkern1.5mu
\psi^{(\rho\bar{i})}\mkern1.5mu \psi^{(\sigma\bar{g})}\mkern1.5mu \psi^{(\bar{\tau}k)}\mkern1.5mu
\psi^{(\bar{\nu}l)}$
$\displaystyle +\mskip4mu c_{80}\,\delta_{\rho\bar{\tau}}\mkern1.5mu
\delta_{k\bar{i}}\,\partial^{2}J^{(\rho\bar{i})}\mkern1.5mu J^{(\bar{\tau}k)}$
$\displaystyle +\mskip4mu c_{81}\,\delta_{\rho\bar{\tau}}\mkern1.5mu \delta_{k\bar{i}}\,\partial
J^{(\rho\bar{i})}\mkern1.5mu \partial J^{(\bar{\tau}k)}$
$\displaystyle +\mskip4mu c_{82}\,\delta_{\rho\bar{\tau}}\mkern1.5mu \delta_{\sigma\bar{\nu}}\mkern1.5mu
\delta_{k\bar{i}}\mkern1.5mu \delta_{l\bar{g}}\,\partial J^{(\rho\bar{i})}\mkern1.5mu
J^{(\bar{\tau}k)}\mkern1.5mu \psi^{(\sigma\bar{g})}\mkern1.5mu \psi^{(\bar{\nu}l)}$
$\displaystyle +\mskip4mu c_{83}\,\delta_{\rho\bar{\tau}}\mkern1.5mu \delta_{\sigma\bar{\nu}}\mkern1.5mu
t^{b}_{k\bar{i}}\mkern1.5mu t^{c}_{l\bar{g}}\mkern1.5mu \delta_{bc}\,\partial J^{(\rho\bar{i})}\mkern1.5mu
J^{(\bar{\tau}k)}\mkern1.5mu \psi^{(\sigma\bar{g})}\mkern1.5mu \psi^{(\bar{\nu}l)}$
$\displaystyle +\mskip4mu c_{84}\,t^{\beta}_{\rho\bar{\tau}}\mkern1.5mu
t^{\gamma}_{\sigma\bar{\nu}}\mkern1.5mu \delta_{\beta\gamma}\mkern1.5mu \delta_{k\bar{i}}\mkern1.5mu
\delta_{l\bar{g}}\,\partial J^{(\rho\bar{i})}\mkern1.5mu J^{(\bar{\tau}k)}\mkern1.5mu
\psi^{(\sigma\bar{g})}\mkern1.5mu \psi^{(\bar{\nu}l)}$
$\displaystyle +\mskip4mu c_{85}\,t^{\beta}_{\rho\bar{\tau}}\mkern1.5mu
t^{\gamma}_{\sigma\bar{\nu}}\mkern1.5mu \delta_{\beta\gamma}\mkern1.5mu t^{b}_{k\bar{i}}\mkern1.5mu
t^{c}_{l\bar{g}}\mkern1.5mu \delta_{bc}\,\partial J^{(\rho\bar{i})}\mkern1.5mu J^{(\bar{\tau}k)}\mkern1.5mu
\psi^{(\sigma\bar{g})}\mkern1.5mu \psi^{(\bar{\nu}l)}$
$\displaystyle +\mskip4mu c_{86}\,\delta_{\rho\bar{\tau}}\mkern1.5mu
\delta_{k\bar{i}}\,J^{(\rho\bar{i})}\mkern1.5mu \partial^{2}J^{(\bar{\tau}k)}$
$\displaystyle +\mskip4mu c_{87}\,\delta_{\rho\bar{\tau}}\mkern1.5mu \delta_{\sigma\bar{\nu}}\mkern1.5mu
\delta_{k\bar{i}}\mkern1.5mu \delta_{l\bar{g}}\,J^{(\rho\bar{i})}\mkern1.5mu \partial
J^{(\bar{\tau}k)}\mkern1.5mu \psi^{(\sigma\bar{g})}\mkern1.5mu \psi^{(\bar{\nu}l)}$
$\displaystyle +\mskip4mu c_{88}\,\delta_{\rho\bar{\tau}}\mkern1.5mu \delta_{\sigma\bar{\nu}}\mkern1.5mu
t^{b}_{k\bar{i}}\mkern1.5mu t^{c}_{l\bar{g}}\mkern1.5mu \delta_{bc}\,J^{(\rho\bar{i})}\mkern1.5mu \partial
J^{(\bar{\tau}k)}\mkern1.5mu \psi^{(\sigma\bar{g})}\mkern1.5mu \psi^{(\bar{\nu}l)}$
$\displaystyle +\mskip4mu c_{89}\,t^{\beta}_{\rho\bar{\tau}}\mkern1.5mu
t^{\gamma}_{\sigma\bar{\nu}}\mkern1.5mu \delta_{\beta\gamma}\mkern1.5mu \delta_{k\bar{i}}\mkern1.5mu
\delta_{l\bar{g}}\,J^{(\rho\bar{i})}\mkern1.5mu \partial J^{(\bar{\tau}k)}\mkern1.5mu
\psi^{(\sigma\bar{g})}\mkern1.5mu \psi^{(\bar{\nu}l)}$
$\displaystyle +\mskip4mu c_{90}\,t^{\beta}_{\rho\bar{\tau}}\mkern1.5mu
t^{\gamma}_{\sigma\bar{\nu}}\mkern1.5mu \delta_{\beta\gamma}\mkern1.5mu t^{b}_{k\bar{i}}\mkern1.5mu
t^{c}_{l\bar{g}}\mkern1.5mu \delta_{bc}\,J^{(\rho\bar{i})}\mkern1.5mu \partial J^{(\bar{\tau}k)}\mkern1.5mu
\psi^{(\sigma\bar{g})}\mkern1.5mu \psi^{(\bar{\nu}l)}$
$\displaystyle +\mskip4mu c_{91}\,\delta_{\rho\bar{\tau}}\mkern1.5mu \delta_{\sigma\bar{\nu}}\mkern1.5mu
\delta_{k\bar{i}}\mkern1.5mu \delta_{l\bar{g}}\,J^{(\rho\bar{i})}\mkern1.5mu J^{(\bar{\tau}k)}\mkern1.5mu
\partial \psi^{(\sigma\bar{g})}\mkern1.5mu \psi^{(\bar{\nu}l)}$
$\displaystyle +\mskip4mu c_{92}\,\delta_{\rho\bar{\tau}}\mkern1.5mu \delta_{\sigma\bar{\nu}}\mkern1.5mu
t^{b}_{k\bar{i}}\mkern1.5mu t^{c}_{l\bar{g}}\mkern1.5mu \delta_{bc}\,J^{(\rho\bar{i})}\mkern1.5mu
J^{(\bar{\tau}k)}\mkern1.5mu \partial \psi^{(\sigma\bar{g})}\mkern1.5mu \psi^{(\bar{\nu}l)}$
$\displaystyle +\mskip4mu c_{93}\,t^{\beta}_{\rho\bar{\tau}}\mkern1.5mu
t^{\gamma}_{\sigma\bar{\nu}}\mkern1.5mu \delta_{\beta\gamma}\mkern1.5mu \delta_{k\bar{i}}\mkern1.5mu
\delta_{l\bar{g}}\,J^{(\rho\bar{i})}\mkern1.5mu J^{(\bar{\tau}k)}\mkern1.5mu \partial
\psi^{(\sigma\bar{g})}\mkern1.5mu \psi^{(\bar{\nu}l)}$
$\displaystyle +\mskip4mu c_{94}\,t^{\beta}_{\rho\bar{\tau}}\mkern1.5mu
t^{\gamma}_{\sigma\bar{\nu}}\mkern1.5mu \delta_{\beta\gamma}\mkern1.5mu t^{b}_{k\bar{i}}\mkern1.5mu
t^{c}_{l\bar{g}}\mkern1.5mu \delta_{bc}\,J^{(\rho\bar{i})}\mkern1.5mu J^{(\bar{\tau}k)}\mkern1.5mu \partial
\psi^{(\sigma\bar{g})}\mkern1.5mu \psi^{(\bar{\nu}l)}$
$\displaystyle +\mskip4mu c_{95}\,\delta_{\rho\bar{\tau}}\mkern1.5mu \delta_{\sigma\bar{\nu}}\mkern1.5mu
\delta_{k\bar{i}}\mkern1.5mu \delta_{l\bar{g}}\,J^{(\rho\bar{i})}\mkern1.5mu J^{(\bar{\tau}k)}\mkern1.5mu
\psi^{(\sigma\bar{g})}\mkern1.5mu \partial \psi^{(\bar{\nu}l)}$
$\displaystyle +\mskip4mu c_{96}\,\delta_{\rho\bar{\tau}}\mkern1.5mu \delta_{\sigma\bar{\nu}}\mkern1.5mu
t^{b}_{k\bar{i}}\mkern1.5mu t^{c}_{l\bar{g}}\mkern1.5mu \delta_{bc}\,J^{(\rho\bar{i})}\mkern1.5mu
J^{(\bar{\tau}k)}\mkern1.5mu \psi^{(\sigma\bar{g})}\mkern1.5mu \partial \psi^{(\bar{\nu}l)}$
$\displaystyle +\mskip4mu c_{97}\,t^{\beta}_{\rho\bar{\tau}}\mkern1.5mu
t^{\gamma}_{\sigma\bar{\nu}}\mkern1.5mu \delta_{\beta\gamma}\mkern1.5mu \delta_{k\bar{i}}\mkern1.5mu
\delta_{l\bar{g}}\,J^{(\rho\bar{i})}\mkern1.5mu J^{(\bar{\tau}k)}\mkern1.5mu
\psi^{(\sigma\bar{g})}\mkern1.5mu \partial \psi^{(\bar{\nu}l)}$
$\displaystyle +\mskip4mu c_{98}\,t^{\beta}_{\rho\bar{\tau}}\mkern1.5mu
t^{\gamma}_{\sigma\bar{\nu}}\mkern1.5mu \delta_{\beta\gamma}\mkern1.5mu t^{b}_{k\bar{i}}\mkern1.5mu
t^{c}_{l\bar{g}}\mkern1.5mu \delta_{bc}\,J^{(\rho\bar{i})}\mkern1.5mu J^{(\bar{\tau}k)}\mkern1.5mu
\psi^{(\sigma\bar{g})}\mkern1.5mu \partial \psi^{(\bar{\nu}l)}$
$\displaystyle +\mskip4mu c_{99}\,\delta_{\rho\bar{\tau}}\mkern1.5mu \delta_{\sigma\bar{\nu}}\mkern1.5mu
\delta_{\mu\bar{\kappa}}\mkern1.5mu \delta_{k\bar{i}}\mkern1.5mu \delta_{l\bar{g}}\mkern1.5mu
\delta_{y\bar{p}}\,J^{(\rho\bar{i})}\mkern1.5mu J^{(\bar{\tau}k)}\mkern1.5mu
\psi^{(\sigma\bar{g})}\mkern1.5mu \psi^{(\mu\bar{p})}\mkern1.5mu \psi^{(\bar{\nu}l)}\mkern1.5mu
\psi^{(\bar{\kappa}y)}$
$\displaystyle +\mskip4mu c_{100}\,\delta_{\rho\bar{\tau}}\mkern1.5mu \delta_{\sigma\bar{\nu}}\mkern1.5mu
\delta_{\mu\bar{\kappa}}\mkern1.5mu \delta_{k\bar{i}}\mkern1.5mu t^{b}_{l\bar{g}}\mkern1.5mu
t^{c}_{y\bar{p}}\mkern1.5mu \delta_{bc}\,J^{(\rho\bar{i})}\mkern1.5mu J^{(\bar{\tau}k)}\mkern1.5mu
\psi^{(\sigma\bar{g})}\mkern1.5mu \psi^{(\mu\bar{p})}\mkern1.5mu \psi^{(\bar{\nu}l)}\mkern1.5mu
\psi^{(\bar{\kappa}y)}$
$\displaystyle +\mskip4mu c_{101}\,\delta_{\rho\bar{\tau}}\mkern1.5mu \delta_{\sigma\bar{\nu}}\mkern1.5mu
\delta_{\mu\bar{\kappa}}\mkern1.5mu t^{b}_{k\bar{i}}\mkern1.5mu \delta_{l\bar{g}}\mkern1.5mu
t^{c}_{y\bar{p}}\mkern1.5mu \delta_{bc}\,J^{(\rho\bar{i})}\mkern1.5mu J^{(\bar{\tau}k)}\mkern1.5mu
\psi^{(\sigma\bar{g})}\mkern1.5mu \psi^{(\mu\bar{p})}\mkern1.5mu \psi^{(\bar{\nu}l)}\mkern1.5mu
\psi^{(\bar{\kappa}y)}$
$\displaystyle +\mskip4mu c_{102}\,\delta_{\rho\bar{\tau}}\mkern1.5mu \delta_{\sigma\bar{\nu}}\mkern1.5mu
\delta_{\mu\bar{\kappa}}\mkern1.5mu t^{b}_{k\bar{i}}\mkern1.5mu t^{c}_{l\bar{g}}\mkern1.5mu
t^{r}_{y\bar{p}}\mkern1.5mu d^{bcr}\,J^{(\rho\bar{i})}\mkern1.5mu J^{(\bar{\tau}k)}\mkern1.5mu
\psi^{(\sigma\bar{g})}\mkern1.5mu \psi^{(\mu\bar{p})}\mkern1.5mu \psi^{(\bar{\nu}l)}\mkern1.5mu
\psi^{(\bar{\kappa}y)}$
$\displaystyle +\mskip4mu c_{103}\,t^{\beta}_{\rho\bar{\tau}}\mkern1.5mu \delta_{\sigma\bar{\nu}}\mkern1.5mu
t^{\gamma}_{\mu\bar{\kappa}}\mkern1.5mu \delta_{\beta\gamma}\mkern1.5mu \delta_{k\bar{i}}\mkern1.5mu
\delta_{l\bar{g}}\mkern1.5mu \delta_{y\bar{p}}\,J^{(\rho\bar{i})}\mkern1.5mu J^{(\bar{\tau}k)}\mkern1.5mu
\psi^{(\sigma\bar{g})}\mkern1.5mu \psi^{(\mu\bar{p})}\mkern1.5mu \psi^{(\bar{\nu}l)}\mkern1.5mu
\psi^{(\bar{\kappa}y)}$
$\displaystyle +\mskip4mu c_{104}\,t^{\beta}_{\rho\bar{\tau}}\mkern1.5mu \delta_{\sigma\bar{\nu}}\mkern1.5mu
t^{\gamma}_{\mu\bar{\kappa}}\mkern1.5mu \delta_{\beta\gamma}\mkern1.5mu \delta_{k\bar{i}}\mkern1.5mu
t^{b}_{l\bar{g}}\mkern1.5mu t^{c}_{y\bar{p}}\mkern1.5mu \delta_{bc}\,J^{(\rho\bar{i})}\mkern1.5mu
J^{(\bar{\tau}k)}\mkern1.5mu \psi^{(\sigma\bar{g})}\mkern1.5mu \psi^{(\mu\bar{p})}\mkern1.5mu
\psi^{(\bar{\nu}l)}\mkern1.5mu \psi^{(\bar{\kappa}y)}$
$\displaystyle +\mskip4mu c_{105}\,t^{\beta}_{\rho\bar{\tau}}\mkern1.5mu \delta_{\sigma\bar{\nu}}\mkern1.5mu
t^{\gamma}_{\mu\bar{\kappa}}\mkern1.5mu \delta_{\beta\gamma}\mkern1.5mu t^{b}_{k\bar{i}}\mkern1.5mu
\delta_{l\bar{g}}\mkern1.5mu t^{c}_{y\bar{p}}\mkern1.5mu \delta_{bc}\,J^{(\rho\bar{i})}\mkern1.5mu
J^{(\bar{\tau}k)}\mkern1.5mu \psi^{(\sigma\bar{g})}\mkern1.5mu \psi^{(\mu\bar{p})}\mkern1.5mu
\psi^{(\bar{\nu}l)}\mkern1.5mu \psi^{(\bar{\kappa}y)}$
$\displaystyle +\mskip4mu c_{106}\,t^{\beta}_{\rho\bar{\tau}}\mkern1.5mu \delta_{\sigma\bar{\nu}}\mkern1.5mu
t^{\gamma}_{\mu\bar{\kappa}}\mkern1.5mu \delta_{\beta\gamma}\mkern1.5mu t^{b}_{k\bar{i}}\mkern1.5mu
t^{c}_{l\bar{g}}\mkern1.5mu \delta_{y\bar{p}}\mkern1.5mu \delta_{bc}\,J^{(\rho\bar{i})}\mkern1.5mu
J^{(\bar{\tau}k)}\mkern1.5mu \psi^{(\sigma\bar{g})}\mkern1.5mu \psi^{(\mu\bar{p})}\mkern1.5mu
\psi^{(\bar{\nu}l)}\mkern1.5mu \psi^{(\bar{\kappa}y)}$
$\displaystyle +\mskip4mu c_{107}\,\delta_{\beta\gamma}\,\partial J^{\beta}\mkern1.5mu \partial J^{\gamma}$
$\displaystyle +\mskip4mu c_{108}\,t^{\gamma}_{\rho\bar{\tau}}\mkern1.5mu \delta_{\beta\gamma}\mkern1.5mu
t^{c}_{k\bar{i}}\mkern1.5mu \delta_{bc}\,\partial J^{\beta}\mkern1.5mu J^{b}\mkern1.5mu
\psi^{(\rho\bar{i})}\mkern1.5mu \psi^{(\bar{\tau}k)}$
$\displaystyle +\mskip4mu c_{109}\,\delta_{\beta\gamma}\,J^{\beta}\mkern1.5mu \partial^{2}J^{\gamma}$
$\displaystyle +\mskip4mu c_{110}\,\delta_{\rho\bar{\tau}}\mkern1.5mu \delta_{\beta\gamma}\mkern1.5mu
\delta_{k\bar{i}}\,J^{\beta}\mkern1.5mu \partial J^{\gamma}\mkern1.5mu \psi^{(\rho\bar{i})}\mkern1.5mu
\psi^{(\bar{\tau}k)}$
$\displaystyle +\mskip4mu c_{111}\,t^{\delta}_{\rho\bar{\tau}}\mkern1.5mu d^{\beta\gamma\delta}\mkern1.5mu
\delta_{k\bar{i}}\,J^{\beta}\mkern1.5mu \partial J^{\gamma}\mkern1.5mu \psi^{(\rho\bar{i})}\mkern1.5mu
\psi^{(\bar{\tau}k)}$
$\displaystyle +\mskip4mu c_{112}\,t^{\delta}_{\rho\bar{\tau}}\mkern1.5mu f^{\beta\gamma\delta}\mkern1.5mu
\delta_{k\bar{i}}\,J^{\beta}\mkern1.5mu \partial J^{\gamma}\mkern1.5mu \psi^{(\rho\bar{i})}\mkern1.5mu
\psi^{(\bar{\tau}k)}$
$\displaystyle +\mskip4mu c_{113}\,\delta_{\rho\bar{\tau}}\mkern1.5mu \delta_{\beta\gamma}\mkern1.5mu
\delta_{k\bar{i}}\,J^{\beta}\mkern1.5mu J^{\gamma}\mkern1.5mu \partial \psi^{(\rho\bar{i})}\mkern1.5mu
\psi^{(\bar{\tau}k)}$
$\displaystyle +\mskip4mu c_{114}\,t^{\delta}_{\rho\bar{\tau}}\mkern1.5mu d^{\beta\gamma\delta}\mkern1.5mu
\delta_{k\bar{i}}\,J^{\beta}\mkern1.5mu J^{\gamma}\mkern1.5mu \partial \psi^{(\rho\bar{i})}\mkern1.5mu
\psi^{(\bar{\tau}k)}$
$\displaystyle +\mskip4mu c_{115}\,\delta_{\rho\bar{\tau}}\mkern1.5mu \delta_{\beta\gamma}\mkern1.5mu
\delta_{k\bar{i}}\,J^{\beta}\mkern1.5mu J^{\gamma}\mkern1.5mu \psi^{(\rho\bar{i})}\mkern1.5mu \partial
\psi^{(\bar{\tau}k)}$
$\displaystyle +\mskip4mu c_{116}\,t^{\delta}_{\rho\bar{\tau}}\mkern1.5mu d^{\beta\gamma\delta}\mkern1.5mu
\delta_{k\bar{i}}\,J^{\beta}\mkern1.5mu J^{\gamma}\mkern1.5mu \psi^{(\rho\bar{i})}\mkern1.5mu \partial
\psi^{(\bar{\tau}k)}$
$\displaystyle +\mskip4mu c_{117}\,\delta_{\rho\bar{\tau}}\mkern1.5mu \delta_{\sigma\bar{\nu}}\mkern1.5mu
\delta_{\beta\gamma}\mkern1.5mu \delta_{k\bar{i}}\mkern1.5mu \delta_{l\bar{g}}\,J^{\beta}\mkern1.5mu
J^{\gamma}\mkern1.5mu \psi^{(\rho\bar{i})}\mkern1.5mu \psi^{(\sigma\bar{g})}\mkern1.5mu
\psi^{(\bar{\tau}k)}\mkern1.5mu \psi^{(\bar{\nu}l)}$
$\displaystyle +\mskip4mu c_{118}\,\delta_{\rho\bar{\tau}}\mkern1.5mu \delta_{\sigma\bar{\nu}}\mkern1.5mu
\delta_{\beta\gamma}\mkern1.5mu t^{b}_{k\bar{i}}\mkern1.5mu t^{c}_{l\bar{g}}\mkern1.5mu
\delta_{bc}\,J^{\beta}\mkern1.5mu J^{\gamma}\mkern1.5mu \psi^{(\rho\bar{i})}\mkern1.5mu
\psi^{(\sigma\bar{g})}\mkern1.5mu \psi^{(\bar{\tau}k)}\mkern1.5mu \psi^{(\bar{\nu}l)}$
$\displaystyle +\mskip4mu c_{119}\,\delta_{\rho\bar{\tau}}\mkern1.5mu
t^{\delta}_{\sigma\bar{\nu}}\mkern1.5mu d^{\beta\gamma\delta}\mkern1.5mu \delta_{k\bar{i}}\mkern1.5mu
\delta_{l\bar{g}}\,J^{\beta}\mkern1.5mu J^{\gamma}\mkern1.5mu \psi^{(\rho\bar{i})}\mkern1.5mu
\psi^{(\sigma\bar{g})}\mkern1.5mu \psi^{(\bar{\tau}k)}\mkern1.5mu \psi^{(\bar{\nu}l)}$
$\displaystyle +\mskip4mu c_{120}\,\delta_{\rho\bar{\tau}}\mkern1.5mu
t^{\delta}_{\sigma\bar{\nu}}\mkern1.5mu d^{\beta\gamma\delta}\mkern1.5mu t^{b}_{k\bar{i}}\mkern1.5mu
t^{c}_{l\bar{g}}\mkern1.5mu \delta_{bc}\,J^{\beta}\mkern1.5mu J^{\gamma}\mkern1.5mu
\psi^{(\rho\bar{i})}\mkern1.5mu \psi^{(\sigma\bar{g})}\mkern1.5mu \psi^{(\bar{\tau}k)}\mkern1.5mu
\psi^{(\bar{\nu}l)}$
$\displaystyle +\mskip4mu c_{121}\,t^{\delta}_{\rho\bar{\tau}}\mkern1.5mu
t^{\omega}_{\sigma\bar{\nu}}\mkern1.5mu \delta_{\beta\delta}\mkern1.5mu \delta_{\gamma\omega}\mkern1.5mu
\delta_{k\bar{i}}\mkern1.5mu \delta_{l\bar{g}}\,J^{\beta}\mkern1.5mu J^{\gamma}\mkern1.5mu
\psi^{(\rho\bar{i})}\mkern1.5mu \psi^{(\sigma\bar{g})}\mkern1.5mu \psi^{(\bar{\tau}k)}\mkern1.5mu
\psi^{(\bar{\nu}l)}$
$\displaystyle +\mskip4mu c_{122}\,t^{\delta}_{\rho\bar{\tau}}\mkern1.5mu
t^{\omega}_{\sigma\bar{\nu}}\mkern1.5mu \delta_{\beta\delta}\mkern1.5mu \delta_{\gamma\omega}\mkern1.5mu
t^{b}_{k\bar{i}}\mkern1.5mu t^{c}_{l\bar{g}}\mkern1.5mu \delta_{bc}\,J^{\beta}\mkern1.5mu
J^{\gamma}\mkern1.5mu \psi^{(\rho\bar{i})}\mkern1.5mu \psi^{(\sigma\bar{g})}\mkern1.5mu
\psi^{(\bar{\tau}k)}\mkern1.5mu \psi^{(\bar{\nu}l)}$
$\displaystyle +\mskip4mu c_{123}\,t^{\gamma}_{\rho\bar{\tau}}\mkern1.5mu \delta_{\beta\gamma}\mkern1.5mu
t^{c}_{k\bar{i}}\mkern1.5mu \delta_{bc}\,J^{\beta}\mkern1.5mu \partial J^{b}\mkern1.5mu
\psi^{(\rho\bar{i})}\mkern1.5mu \psi^{(\bar{\tau}k)}$
$\displaystyle +\mskip4mu c_{124}\,t^{\gamma}_{\rho\bar{\tau}}\mkern1.5mu \delta_{\beta\gamma}\mkern1.5mu
t^{c}_{k\bar{i}}\mkern1.5mu \delta_{bc}\,J^{\beta}\mkern1.5mu J^{b}\mkern1.5mu \partial
\psi^{(\rho\bar{i})}\mkern1.5mu \psi^{(\bar{\tau}k)}$
$\displaystyle +\mskip4mu c_{125}\,t^{\gamma}_{\rho\bar{\tau}}\mkern1.5mu \delta_{\beta\gamma}\mkern1.5mu
t^{c}_{k\bar{i}}\mkern1.5mu \delta_{bc}\,J^{\beta}\mkern1.5mu J^{b}\mkern1.5mu
\psi^{(\rho\bar{i})}\mkern1.5mu \partial \psi^{(\bar{\tau}k)}$
$\displaystyle +\mskip4mu c_{126}\,\delta_{\rho\bar{\tau}}\mkern1.5mu
t^{\gamma}_{\sigma\bar{\nu}}\mkern1.5mu \delta_{\beta\gamma}\mkern1.5mu \delta_{k\bar{i}}\mkern1.5mu
t^{c}_{l\bar{g}}\mkern1.5mu \delta_{bc}\,J^{\beta}\mkern1.5mu J^{b}\mkern1.5mu
\psi^{(\rho\bar{i})}\mkern1.5mu \psi^{(\sigma\bar{g})}\mkern1.5mu \psi^{(\bar{\tau}k)}\mkern1.5mu
\psi^{(\bar{\nu}l)}$
$\displaystyle +\mskip4mu c_{127}\,\delta_{\rho\bar{\tau}}\mkern1.5mu
t^{\gamma}_{\sigma\bar{\nu}}\mkern1.5mu \delta_{\beta\gamma}\mkern1.5mu t^{c}_{k\bar{i}}\mkern1.5mu
\delta_{l\bar{g}}\mkern1.5mu \delta_{bc}\,J^{\beta}\mkern1.5mu J^{b}\mkern1.5mu
\psi^{(\rho\bar{i})}\mkern1.5mu \psi^{(\sigma\bar{g})}\mkern1.5mu \psi^{(\bar{\tau}k)}\mkern1.5mu
\psi^{(\bar{\nu}l)}$
$\displaystyle +\mskip4mu c_{128}\,\delta_{bc}\,\partial J^{b}\mkern1.5mu \partial J^{c}$
$\displaystyle +\mskip4mu c_{129}\,\delta_{bc}\,J^{b}\mkern1.5mu \partial^{2}J^{c}$
$\displaystyle +\mskip4mu c_{130}\,\delta_{\rho\bar{\tau}}\mkern1.5mu \delta_{k\bar{i}}\mkern1.5mu
\delta_{bc}\,J^{b}\mkern1.5mu \partial J^{c}\mkern1.5mu \psi^{(\rho\bar{i})}\mkern1.5mu
\psi^{(\bar{\tau}k)}$
$\displaystyle +\mskip4mu c_{131}\,\delta_{\rho\bar{\tau}}\mkern1.5mu t^{r}_{k\bar{i}}\mkern1.5mu
d^{bcr}\,J^{b}\mkern1.5mu \partial J^{c}\mkern1.5mu \psi^{(\rho\bar{i})}\mkern1.5mu \psi^{(\bar{\tau}k)}$
$\displaystyle +\mskip4mu c_{132}\,\delta_{\rho\bar{\tau}}\mkern1.5mu t^{r}_{k\bar{i}}\mkern1.5mu
f^{bcr}\,J^{b}\mkern1.5mu \partial J^{c}\mkern1.5mu \psi^{(\rho\bar{i})}\mkern1.5mu \psi^{(\bar{\tau}k)}$
$\displaystyle +\mskip4mu c_{133}\,\delta_{\rho\bar{\tau}}\mkern1.5mu \delta_{k\bar{i}}\mkern1.5mu
\delta_{bc}\,J^{b}\mkern1.5mu J^{c}\mkern1.5mu \partial \psi^{(\rho\bar{i})}\mkern1.5mu
\psi^{(\bar{\tau}k)}$
$\displaystyle +\mskip4mu c_{134}\,\delta_{\rho\bar{\tau}}\mkern1.5mu t^{r}_{k\bar{i}}\mkern1.5mu
d^{bcr}\,J^{b}\mkern1.5mu J^{c}\mkern1.5mu \partial \psi^{(\rho\bar{i})}\mkern1.5mu \psi^{(\bar{\tau}k)}$
$\displaystyle +\mskip4mu c_{135}\,\delta_{\rho\bar{\tau}}\mkern1.5mu \delta_{k\bar{i}}\mkern1.5mu
\delta_{bc}\,J^{b}\mkern1.5mu J^{c}\mkern1.5mu \psi^{(\rho\bar{i})}\mkern1.5mu \partial
\psi^{(\bar{\tau}k)}$
$\displaystyle +\mskip4mu c_{136}\,\delta_{\rho\bar{\tau}}\mkern1.5mu t^{r}_{k\bar{i}}\mkern1.5mu
d^{bcr}\,J^{b}\mkern1.5mu J^{c}\mkern1.5mu \psi^{(\rho\bar{i})}\mkern1.5mu \partial \psi^{(\bar{\tau}k)}$
$\displaystyle +\mskip4mu c_{137}\,\delta_{\rho\bar{\tau}}\mkern1.5mu \delta_{\sigma\bar{\nu}}\mkern1.5mu
\delta_{k\bar{i}}\mkern1.5mu \delta_{l\bar{g}}\mkern1.5mu \delta_{bc}\,J^{b}\mkern1.5mu J^{c}\mkern1.5mu
\psi^{(\rho\bar{i})}\mkern1.5mu \psi^{(\sigma\bar{g})}\mkern1.5mu \psi^{(\bar{\tau}k)}\mkern1.5mu
\psi^{(\bar{\nu}l)}$
$\displaystyle +\mskip4mu c_{138}\,\delta_{\rho\bar{\tau}}\mkern1.5mu \delta_{\sigma\bar{\nu}}\mkern1.5mu
\delta_{k\bar{i}}\mkern1.5mu t^{r}_{l\bar{g}}\mkern1.5mu d^{bcr}\,J^{b}\mkern1.5mu J^{c}\mkern1.5mu
\psi^{(\rho\bar{i})}\mkern1.5mu \psi^{(\sigma\bar{g})}\mkern1.5mu \psi^{(\bar{\tau}k)}\mkern1.5mu
\psi^{(\bar{\nu}l)}$
$\displaystyle +\mskip4mu c_{139}\,\delta_{\rho\bar{\tau}}\mkern1.5mu \delta_{\sigma\bar{\nu}}\mkern1.5mu
t^{r}_{k\bar{i}}\mkern1.5mu t^{h}_{l\bar{g}}\mkern1.5mu \delta_{bc}\mkern1.5mu \delta_{rh}\,J^{b}\mkern1.5mu
J^{c}\mkern1.5mu \psi^{(\rho\bar{i})}\mkern1.5mu \psi^{(\sigma\bar{g})}\mkern1.5mu
\psi^{(\bar{\tau}k)}\mkern1.5mu \psi^{(\bar{\nu}l)}$
$\displaystyle +\mskip4mu c_{140}\,\delta_{\rho\bar{\tau}}\mkern1.5mu \delta_{\sigma\bar{\nu}}\mkern1.5mu
t^{r}_{k\bar{i}}\mkern1.5mu t^{h}_{l\bar{g}}\mkern1.5mu \delta_{br}\mkern1.5mu \delta_{ch}\,J^{b}\mkern1.5mu
J^{c}\mkern1.5mu \psi^{(\rho\bar{i})}\mkern1.5mu \psi^{(\sigma\bar{g})}\mkern1.5mu
\psi^{(\bar{\tau}k)}\mkern1.5mu \psi^{(\bar{\nu}l)}$
$\displaystyle +\mskip4mu c_{141}\,\delta_{\rho\bar{\tau}}\mkern1.5mu \delta_{\sigma\bar{\nu}}\mkern1.5mu
t^{r}_{k\bar{i}}\mkern1.5mu t^{h}_{l\bar{g}}\mkern1.5mu d^{bce}\mkern1.5mu d^{rhe}\,J^{b}\mkern1.5mu
J^{c}\mkern1.5mu \psi^{(\rho\bar{i})}\mkern1.5mu \psi^{(\sigma\bar{g})}\mkern1.5mu
\psi^{(\bar{\tau}k)}\mkern1.5mu \psi^{(\bar{\nu}l)}$
$\displaystyle +\mskip4mu c_{142}\,\delta_{\rho\bar{\tau}}\mkern1.5mu \delta_{\sigma\bar{\nu}}\mkern1.5mu
t^{r}_{k\bar{i}}\mkern1.5mu t^{h}_{l\bar{g}}\mkern1.5mu d^{bre}\mkern1.5mu d^{che}\,J^{b}\mkern1.5mu
J^{c}\mkern1.5mu \psi^{(\rho\bar{i})}\mkern1.5mu \psi^{(\sigma\bar{g})}\mkern1.5mu
\psi^{(\bar{\tau}k)}\mkern1.5mu \psi^{(\bar{\nu}l)}$
$\displaystyle +\mskip4mu c_{143}\,\partial^{3}J^{u(1)}$
$\displaystyle +\mskip4mu c_{144}\,\delta_{\rho\bar{\tau}}\mkern1.5mu
\delta_{k\bar{i}}\,\partial^{2}J^{u(1)}\mkern1.5mu \psi^{(\rho\bar{i})}\mkern1.5mu \psi^{(\bar{\tau}k)}$
$\displaystyle +\mskip4mu c_{145}\,\delta_{\rho\bar{\tau}}\mkern1.5mu \delta_{k\bar{i}}\,\partial
J^{u(1)}\mkern1.5mu \partial \psi^{(\rho\bar{i})}\mkern1.5mu \psi^{(\bar{\tau}k)}$
$\displaystyle +\mskip4mu c_{146}\,\delta_{\rho\bar{\tau}}\mkern1.5mu \delta_{k\bar{i}}\,\partial
J^{u(1)}\mkern1.5mu \psi^{(\rho\bar{i})}\mkern1.5mu \partial \psi^{(\bar{\tau}k)}$
$\displaystyle +\mskip4mu c_{147}\,\delta_{\rho\bar{\tau}}\mkern1.5mu \delta_{\sigma\bar{\nu}}\mkern1.5mu
\delta_{k\bar{i}}\mkern1.5mu \delta_{l\bar{g}}\,\partial J^{u(1)}\mkern1.5mu \psi^{(\rho\bar{i})}\mkern1.5mu
\psi^{(\sigma\bar{g})}\mkern1.5mu \psi^{(\bar{\tau}k)}\mkern1.5mu \psi^{(\bar{\nu}l)}$
$\displaystyle +\mskip4mu c_{148}\,\delta_{\rho\bar{\tau}}\mkern1.5mu \delta_{\sigma\bar{\nu}}\mkern1.5mu
t^{b}_{k\bar{i}}\mkern1.5mu t^{c}_{l\bar{g}}\mkern1.5mu \delta_{bc}\,\partial J^{u(1)}\mkern1.5mu
\psi^{(\rho\bar{i})}\mkern1.5mu \psi^{(\sigma\bar{g})}\mkern1.5mu \psi^{(\bar{\tau}k)}\mkern1.5mu
\psi^{(\bar{\nu}l)}$
$\displaystyle +\mskip4mu c_{149}\,\delta_{\rho\bar{\tau}}\mkern1.5mu \delta_{k\bar{i}}\,J^{u(1)}\mkern1.5mu
\partial^{2}\psi^{(\rho\bar{i})}\mkern1.5mu \psi^{(\bar{\tau}k)}$
$\displaystyle +\mskip4mu c_{150}\,\delta_{\rho\bar{\tau}}\mkern1.5mu \delta_{k\bar{i}}\,J^{u(1)}\mkern1.5mu
\partial \psi^{(\rho\bar{i})}\mkern1.5mu \partial \psi^{(\bar{\tau}k)}$
$\displaystyle +\mskip4mu c_{151}\,\delta_{\rho\bar{\tau}}\mkern1.5mu \delta_{k\bar{i}}\,J^{u(1)}\mkern1.5mu
\psi^{(\rho\bar{i})}\mkern1.5mu \partial^{2}\psi^{(\bar{\tau}k)}$
$\displaystyle +\mskip4mu c_{152}\,t^{\gamma}_{\rho\bar{\tau}}\mkern1.5mu \delta_{\beta\gamma}\mkern1.5mu
\delta_{k\bar{i}}\,\partial^{2}J^{\beta}\mkern1.5mu \psi^{(\rho\bar{i})}\mkern1.5mu \psi^{(\bar{\tau}k)}$
$\displaystyle +\mskip4mu c_{153}\,t^{\gamma}_{\rho\bar{\tau}}\mkern1.5mu \delta_{\beta\gamma}\mkern1.5mu
\delta_{k\bar{i}}\,\partial J^{\beta}\mkern1.5mu \partial \psi^{(\rho\bar{i})}\mkern1.5mu
\psi^{(\bar{\tau}k)}$
$\displaystyle +\mskip4mu c_{154}\,t^{\gamma}_{\rho\bar{\tau}}\mkern1.5mu \delta_{\beta\gamma}\mkern1.5mu
\delta_{k\bar{i}}\,\partial J^{\beta}\mkern1.5mu \psi^{(\rho\bar{i})}\mkern1.5mu \partial
\psi^{(\bar{\tau}k)}$
$\displaystyle +\mskip4mu c_{155}\,\delta_{\rho\bar{\tau}}\mkern1.5mu
t^{\gamma}_{\sigma\bar{\nu}}\mkern1.5mu \delta_{\beta\gamma}\mkern1.5mu \delta_{k\bar{i}}\mkern1.5mu
\delta_{l\bar{g}}\,\partial J^{\beta}\mkern1.5mu \psi^{(\rho\bar{i})}\mkern1.5mu
\psi^{(\sigma\bar{g})}\mkern1.5mu \psi^{(\bar{\tau}k)}\mkern1.5mu \psi^{(\bar{\nu}l)}$
$\displaystyle +\mskip4mu c_{156}\,\delta_{\rho\bar{\tau}}\mkern1.5mu
t^{\gamma}_{\sigma\bar{\nu}}\mkern1.5mu \delta_{\beta\gamma}\mkern1.5mu t^{b}_{k\bar{i}}\mkern1.5mu
t^{c}_{l\bar{g}}\mkern1.5mu \delta_{bc}\,\partial J^{\beta}\mkern1.5mu \psi^{(\rho\bar{i})}\mkern1.5mu
\psi^{(\sigma\bar{g})}\mkern1.5mu \psi^{(\bar{\tau}k)}\mkern1.5mu \psi^{(\bar{\nu}l)}$
$\displaystyle +\mskip4mu c_{157}\,t^{\gamma}_{\rho\bar{\tau}}\mkern1.5mu \delta_{\beta\gamma}\mkern1.5mu
\delta_{k\bar{i}}\,J^{\beta}\mkern1.5mu \partial^{2}\psi^{(\rho\bar{i})}\mkern1.5mu \psi^{(\bar{\tau}k)}$
$\displaystyle +\mskip4mu c_{158}\,t^{\gamma}_{\rho\bar{\tau}}\mkern1.5mu \delta_{\beta\gamma}\mkern1.5mu
\delta_{k\bar{i}}\,J^{\beta}\mkern1.5mu \partial \psi^{(\rho\bar{i})}\mkern1.5mu \partial
\psi^{(\bar{\tau}k)}$
$\displaystyle +\mskip4mu c_{159}\,t^{\gamma}_{\rho\bar{\tau}}\mkern1.5mu \delta_{\beta\gamma}\mkern1.5mu
\delta_{k\bar{i}}\,J^{\beta}\mkern1.5mu \psi^{(\rho\bar{i})}\mkern1.5mu \partial^{2}\psi^{(\bar{\tau}k)}$
$\displaystyle +\mskip4mu c_{160}\,\delta_{\rho\bar{\tau}}\mkern1.5mu
t^{\gamma}_{\sigma\bar{\nu}}\mkern1.5mu \delta_{\beta\gamma}\mkern1.5mu \delta_{k\bar{i}}\mkern1.5mu
\delta_{l\bar{g}}\,J^{\beta}\mkern1.5mu \psi^{(\rho\bar{i})}\mkern1.5mu \partial
\psi^{(\sigma\bar{g})}\mkern1.5mu \psi^{(\bar{\tau}k)}\mkern1.5mu \psi^{(\bar{\nu}l)}$
$\displaystyle +\mskip4mu c_{161}\,\delta_{\rho\bar{\tau}}\mkern1.5mu
t^{\gamma}_{\sigma\bar{\nu}}\mkern1.5mu \delta_{\beta\gamma}\mkern1.5mu t^{b}_{k\bar{i}}\mkern1.5mu
t^{c}_{l\bar{g}}\mkern1.5mu \delta_{bc}\,J^{\beta}\mkern1.5mu \psi^{(\rho\bar{i})}\mkern1.5mu \partial
\psi^{(\sigma\bar{g})}\mkern1.5mu \psi^{(\bar{\tau}k)}\mkern1.5mu \psi^{(\bar{\nu}l)}$
$\displaystyle +\mskip4mu c_{162}\,t^{\gamma}_{\rho\bar{\tau}}\mkern1.5mu
\delta_{\sigma\bar{\nu}}\mkern1.5mu \delta_{\beta\gamma}\mkern1.5mu \delta_{k\bar{i}}\mkern1.5mu
\delta_{l\bar{g}}\,J^{\beta}\mkern1.5mu \psi^{(\rho\bar{i})}\mkern1.5mu \partial
\psi^{(\sigma\bar{g})}\mkern1.5mu \psi^{(\bar{\tau}k)}\mkern1.5mu \psi^{(\bar{\nu}l)}$
$\displaystyle +\mskip4mu c_{163}\,t^{\gamma}_{\rho\bar{\tau}}\mkern1.5mu
\delta_{\sigma\bar{\nu}}\mkern1.5mu \delta_{\beta\gamma}\mkern1.5mu t^{b}_{k\bar{i}}\mkern1.5mu
t^{c}_{l\bar{g}}\mkern1.5mu \delta_{bc}\,J^{\beta}\mkern1.5mu \psi^{(\rho\bar{i})}\mkern1.5mu \partial
\psi^{(\sigma\bar{g})}\mkern1.5mu \psi^{(\bar{\tau}k)}\mkern1.5mu \psi^{(\bar{\nu}l)}$
$\displaystyle +\mskip4mu c_{164}\,\delta_{\rho\bar{\tau}}\mkern1.5mu
t^{\gamma}_{\sigma\bar{\nu}}\mkern1.5mu \delta_{\beta\gamma}\mkern1.5mu \delta_{k\bar{i}}\mkern1.5mu
\delta_{l\bar{g}}\,J^{\beta}\mkern1.5mu \psi^{(\rho\bar{i})}\mkern1.5mu \psi^{(\sigma\bar{g})}\mkern1.5mu
\psi^{(\bar{\tau}k)}\mkern1.5mu \partial \psi^{(\bar{\nu}l)}$
$\displaystyle +\mskip4mu c_{165}\,\delta_{\rho\bar{\tau}}\mkern1.5mu
t^{\gamma}_{\sigma\bar{\nu}}\mkern1.5mu \delta_{\beta\gamma}\mkern1.5mu t^{b}_{k\bar{i}}\mkern1.5mu
t^{c}_{l\bar{g}}\mkern1.5mu \delta_{bc}\,J^{\beta}\mkern1.5mu \psi^{(\rho\bar{i})}\mkern1.5mu
\psi^{(\sigma\bar{g})}\mkern1.5mu \psi^{(\bar{\tau}k)}\mkern1.5mu \partial \psi^{(\bar{\nu}l)}$
$\displaystyle +\mskip4mu c_{166}\,t^{\gamma}_{\rho\bar{\tau}}\mkern1.5mu
\delta_{\sigma\bar{\nu}}\mkern1.5mu \delta_{\beta\gamma}\mkern1.5mu \delta_{k\bar{i}}\mkern1.5mu
\delta_{l\bar{g}}\,J^{\beta}\mkern1.5mu \psi^{(\rho\bar{i})}\mkern1.5mu \psi^{(\sigma\bar{g})}\mkern1.5mu
\psi^{(\bar{\tau}k)}\mkern1.5mu \partial \psi^{(\bar{\nu}l)}$
$\displaystyle +\mskip4mu c_{167}\,t^{\gamma}_{\rho\bar{\tau}}\mkern1.5mu
\delta_{\sigma\bar{\nu}}\mkern1.5mu \delta_{\beta\gamma}\mkern1.5mu t^{b}_{k\bar{i}}\mkern1.5mu
t^{c}_{l\bar{g}}\mkern1.5mu \delta_{bc}\,J^{\beta}\mkern1.5mu \psi^{(\rho\bar{i})}\mkern1.5mu
\psi^{(\sigma\bar{g})}\mkern1.5mu \psi^{(\bar{\tau}k)}\mkern1.5mu \partial \psi^{(\bar{\nu}l)}$
$\displaystyle +\mskip4mu c_{168}\,\delta_{\rho\bar{\tau}}\mkern1.5mu t^{c}_{k\bar{i}}\mkern1.5mu
\delta_{bc}\,\partial^{2}J^{b}\mkern1.5mu \psi^{(\rho\bar{i})}\mkern1.5mu \psi^{(\bar{\tau}k)}$
$\displaystyle +\mskip4mu c_{169}\,\delta_{\rho\bar{\tau}}\mkern1.5mu t^{c}_{k\bar{i}}\mkern1.5mu
\delta_{bc}\,\partial J^{b}\mkern1.5mu \partial \psi^{(\rho\bar{i})}\mkern1.5mu \psi^{(\bar{\tau}k)}$
$\displaystyle +\mskip4mu c_{170}\,\delta_{\rho\bar{\tau}}\mkern1.5mu t^{c}_{k\bar{i}}\mkern1.5mu
\delta_{bc}\,\partial J^{b}\mkern1.5mu \psi^{(\rho\bar{i})}\mkern1.5mu \partial \psi^{(\bar{\tau}k)}$
$\displaystyle +\mskip4mu c_{171}\,\delta_{\rho\bar{\tau}}\mkern1.5mu \delta_{\sigma\bar{\nu}}\mkern1.5mu
\delta_{k\bar{i}}\mkern1.5mu t^{c}_{l\bar{g}}\mkern1.5mu \delta_{bc}\,\partial J^{b}\mkern1.5mu
\psi^{(\rho\bar{i})}\mkern1.5mu \psi^{(\sigma\bar{g})}\mkern1.5mu \psi^{(\bar{\tau}k)}\mkern1.5mu
\psi^{(\bar{\nu}l)}$
$\displaystyle +\mskip4mu c_{172}\,\delta_{\rho\bar{\tau}}\mkern1.5mu \delta_{\sigma\bar{\nu}}\mkern1.5mu
t^{c}_{k\bar{i}}\mkern1.5mu t^{r}_{l\bar{g}}\mkern1.5mu d^{bcr}\,\partial J^{b}\mkern1.5mu
\psi^{(\rho\bar{i})}\mkern1.5mu \psi^{(\sigma\bar{g})}\mkern1.5mu \psi^{(\bar{\tau}k)}\mkern1.5mu
\psi^{(\bar{\nu}l)}$
$\displaystyle +\mskip4mu c_{173}\,\delta_{\rho\bar{\tau}}\mkern1.5mu t^{c}_{k\bar{i}}\mkern1.5mu
\delta_{bc}\,J^{b}\mkern1.5mu \partial^{2}\psi^{(\rho\bar{i})}\mkern1.5mu \psi^{(\bar{\tau}k)}$
$\displaystyle +\mskip4mu c_{174}\,\delta_{\rho\bar{\tau}}\mkern1.5mu t^{c}_{k\bar{i}}\mkern1.5mu
\delta_{bc}\,J^{b}\mkern1.5mu \partial \psi^{(\rho\bar{i})}\mkern1.5mu \partial \psi^{(\bar{\tau}k)}$
$\displaystyle +\mskip4mu c_{175}\,\delta_{\rho\bar{\tau}}\mkern1.5mu t^{c}_{k\bar{i}}\mkern1.5mu
\delta_{bc}\,J^{b}\mkern1.5mu \psi^{(\rho\bar{i})}\mkern1.5mu \partial^{2}\psi^{(\bar{\tau}k)}$
$\displaystyle +\mskip4mu c_{176}\,\delta_{\rho\bar{\tau}}\mkern1.5mu \delta_{\sigma\bar{\nu}}\mkern1.5mu
\delta_{k\bar{i}}\mkern1.5mu t^{c}_{l\bar{g}}\mkern1.5mu \delta_{bc}\,J^{b}\mkern1.5mu
\psi^{(\rho\bar{i})}\mkern1.5mu \partial \psi^{(\sigma\bar{g})}\mkern1.5mu \psi^{(\bar{\tau}k)}\mkern1.5mu
\psi^{(\bar{\nu}l)}$
$\displaystyle +\mskip4mu c_{177}\,\delta_{\rho\bar{\tau}}\mkern1.5mu \delta_{\sigma\bar{\nu}}\mkern1.5mu
t^{c}_{k\bar{i}}\mkern1.5mu \delta_{l\bar{g}}\mkern1.5mu \delta_{bc}\,J^{b}\mkern1.5mu
\psi^{(\rho\bar{i})}\mkern1.5mu \partial \psi^{(\sigma\bar{g})}\mkern1.5mu \psi^{(\bar{\tau}k)}\mkern1.5mu
\psi^{(\bar{\nu}l)}$
$\displaystyle +\mskip4mu c_{178}\,\delta_{\rho\bar{\tau}}\mkern1.5mu \delta_{\sigma\bar{\nu}}\mkern1.5mu
t^{c}_{k\bar{i}}\mkern1.5mu t^{r}_{l\bar{g}}\mkern1.5mu f^{bcr}\,J^{b}\mkern1.5mu
\psi^{(\rho\bar{i})}\mkern1.5mu \partial \psi^{(\sigma\bar{g})}\mkern1.5mu \psi^{(\bar{\tau}k)}\mkern1.5mu
\psi^{(\bar{\nu}l)}$
$\displaystyle +\mskip4mu c_{179}\,\delta_{\rho\bar{\tau}}\mkern1.5mu \delta_{\sigma\bar{\nu}}\mkern1.5mu
\delta_{k\bar{i}}\mkern1.5mu t^{c}_{l\bar{g}}\mkern1.5mu \delta_{bc}\,J^{b}\mkern1.5mu
\psi^{(\rho\bar{i})}\mkern1.5mu \psi^{(\sigma\bar{g})}\mkern1.5mu \psi^{(\bar{\tau}k)}\mkern1.5mu \partial
\psi^{(\bar{\nu}l)}$
$\displaystyle +\mskip4mu c_{180}\,\delta_{\rho\bar{\tau}}\mkern1.5mu \delta_{\sigma\bar{\nu}}\mkern1.5mu
t^{c}_{k\bar{i}}\mkern1.5mu \delta_{l\bar{g}}\mkern1.5mu \delta_{bc}\,J^{b}\mkern1.5mu
\psi^{(\rho\bar{i})}\mkern1.5mu \psi^{(\sigma\bar{g})}\mkern1.5mu \psi^{(\bar{\tau}k)}\mkern1.5mu \partial
\psi^{(\bar{\nu}l)}$
$\displaystyle +\mskip4mu c_{181}\,\delta_{\rho\bar{\tau}}\mkern1.5mu \delta_{\sigma\bar{\nu}}\mkern1.5mu
t^{c}_{k\bar{i}}\mkern1.5mu t^{r}_{l\bar{g}}\mkern1.5mu f^{bcr}\,J^{b}\mkern1.5mu
\psi^{(\rho\bar{i})}\mkern1.5mu \psi^{(\sigma\bar{g})}\mkern1.5mu \psi^{(\bar{\tau}k)}\mkern1.5mu \partial
\psi^{(\bar{\nu}l)}$
$\displaystyle +\mskip4mu c_{182}\,\delta_{\rho\bar{\tau}}\mkern1.5mu
\delta_{k\bar{i}}\,\partial^{3}\psi^{(\rho\bar{i})}\mkern1.5mu \psi^{(\bar{\tau}k)}$
$\displaystyle +\mskip4mu c_{183}\,\delta_{\rho\bar{\tau}}\mkern1.5mu
\delta_{k\bar{i}}\,\partial^{2}\psi^{(\rho\bar{i})}\mkern1.5mu \partial \psi^{(\bar{\tau}k)}$
$\displaystyle +\mskip4mu c_{184}\,\delta_{\rho\bar{\tau}}\mkern1.5mu \delta_{k\bar{i}}\,\partial
\psi^{(\rho\bar{i})}\mkern1.5mu \partial^{2}\psi^{(\bar{\tau}k)}$
$\displaystyle +\mskip4mu c_{185}\,\delta_{\rho\bar{\tau}}\mkern1.5mu
\delta_{k\bar{i}}\,\psi^{(\rho\bar{i})}\mkern1.5mu \partial^{3}\psi^{(\bar{\tau}k)}$
$\displaystyle +\mskip4mu c_{186}\,\delta_{\rho\bar{\tau}}\mkern1.5mu \delta_{\sigma\bar{\nu}}\mkern1.5mu
\delta_{k\bar{i}}\mkern1.5mu \delta_{l\bar{g}}\,\psi^{(\rho\bar{i})}\mkern1.5mu \partial
\psi^{(\sigma\bar{g})}\mkern1.5mu \psi^{(\bar{\tau}k)}\mkern1.5mu \partial \psi^{(\bar{\nu}l)}$
$\displaystyle +\mskip4mu c_{187}\,\delta_{\rho\bar{\tau}}\mkern1.5mu \delta_{\sigma\bar{\nu}}\mkern1.5mu
t^{b}_{k\bar{i}}\mkern1.5mu t^{c}_{l\bar{g}}\mkern1.5mu \delta_{bc}\,\psi^{(\rho\bar{i})}\mkern1.5mu
\partial \psi^{(\sigma\bar{g})}\mkern1.5mu \psi^{(\bar{\tau}k)}\mkern1.5mu \partial \psi^{(\bar{\nu}l)}$
$\displaystyle +\mskip4mu c_{188}\,t^{\beta}_{\rho\bar{\tau}}\mkern1.5mu
t^{\gamma}_{\sigma\bar{\nu}}\mkern1.5mu \delta_{\beta\gamma}\mkern1.5mu \delta_{k\bar{i}}\mkern1.5mu
\delta_{l\bar{g}}\,\psi^{(\rho\bar{i})}\mkern1.5mu \partial \psi^{(\sigma\bar{g})}\mkern1.5mu
\psi^{(\bar{\tau}k)}\mkern1.5mu \partial \psi^{(\bar{\nu}l)}$
$\displaystyle +\mskip4mu c_{189}\,t^{\beta}_{\rho\bar{\tau}}\mkern1.5mu
t^{\gamma}_{\sigma\bar{\nu}}\mkern1.5mu \delta_{\beta\gamma}\mkern1.5mu t^{b}_{k\bar{i}}\mkern1.5mu
t^{c}_{l\bar{g}}\mkern1.5mu \delta_{bc}\,\psi^{(\rho\bar{i})}\mkern1.5mu \partial
\psi^{(\sigma\bar{g})}\mkern1.5mu \psi^{(\bar{\tau}k)}\mkern1.5mu \partial
\psi^{(\bar{\nu}l)}\,.$\appendeqnum{eq:op_W4p0}\par}

All the coefficients are given
by the {\tt ancillary} file
of the arXiv version.

%%%%%%%%%%%%%%%%%%%%%%%%%%%%%%%%%%%%%%%%%%%%%%%%%%%%%%%%%%%%%%
\subsection{\texorpdfstring{ The general structure of
the singlet}{General SU(M)-Singlet Sector Structure S (h,q) in Higher-Spin OPE Poles}}
\label{sec:singlet_ansatz}
%%%%%%%%%%%%%%%%%%%%%%%%%%%%%%%%%%%%%%%%%%%%%%%%%%%%%%%%%%%%

Let us introduce 
$\mathcal{O}^{\mathrm{sing}}$ which 
denotes the $SU(M)$-singlet currents,
(\ref{SCA}), (\ref{singlettwo}),
(\ref{singletthree}) including
$W^{(3)}, W^{(4)}$ and their derivatives,
and $\mathcal{O}^c$ which denotes the
$SU(M)$-adjoint  currents 
(\ref{eq:2.19}),  (\ref{nonsinglettwo}),
and (\ref{nonsingletthree})
(which will appear in the next section), including  $J^a, K^a, P^a$
and their derivatives.
  
In the $SU(M)$-singlet current, the general operator ansatz at  spin
$h=4$
%and $U(1)_K$ charge $q$
takes the
  form
\bea
\mathcal{O}^{\mathrm{sing}}
  + \delta_{ab}\,\mathcal{O}^{\mathrm{sing}}\,\mathcal{O}^a\,\mathcal{O}^b
  + d^{abc}\, \mathcal{O}^{\mathrm{sing}}\,\mathcal{O}^a\,\mathcal{O}^b\,\mathcal{O}^c
  + i f^{abc}\, \mathcal{O}^{\mathrm{sing}}\,\mathcal{O}^a\,\mathcal{O}^b\,
  \mathcal{O}^c
+ T_{abcd}\, \mathcal{O}^a\,\mathcal{O}^b\,\mathcal{O}^c\,\mathcal{O}^d\,,
\nonu \\
\label{eq:ansatz_singlet}
\eea
where
the six rank-$4$ $SU(M)$ invariant tensors
for quartic spin-$1$
composites built from $J^a$ and $J_f^a$ are
\begin{equation}
T_{abcd} \in \Bigl\{
  \delta_{ab}\delta_{cd},\;
  \delta_{ac}\delta_{bd},\;
  d^{abe}d^{cde},\;
  d^{ace}d^{bde},\;
  d^{abe}\,i f^{cde},\;
  i f^{abe}\,i f^{cde}
\Bigr\}\,. \label{eq:tensors_singlet}
\end{equation}
In general, the $(k,N,M)$ dependent  coefficients should appear
in (\ref{eq:ansatz_singlet}).
Although
we use the same notations for $\mathcal{O}^{\mathrm{sing}}$
and $\mathcal{O}^a$ in each term of (\ref{eq:ansatz_singlet}),
they are in general different from each other.
While all singular poles of spin $ \le \frac{7}{2}$
on the right-hand sides of the OPEs close strictly on the
existing multiplets above, closing all $128$ generator OPEs
at spin-$4$ 
  introduces the additional spin-$4$ currents\footnote{
Beyond the singlet spin-$4$ currents $W^{(4)},\allowbreak\, W^{+(4),0}$
and the adjoint spin-$4$ currents
$ \hat{W}^{+(4),a}$,
closing all $128$ generator OPEs at spin-$4$ requires only the
additional bosonic adjoint spin-$4$ primary 
$P_{(4)}^a$
current. 
%the adjoint spin-$4$ primary $P_{(4)}^a$ and
%the traceless
%two-index spin-$4$ quasiprimaries $R^{\pm(4),ab}$
%($\delta_{ab} R^{\pm(4),ab} = 0$), which are summarized in
%Appendix~\ref{app:summary_tables}.
The explicit
realizations of the
six invariant tensors ~\eqref{eq:tensors_singlet}
with spin-$1$ currents are given in
Table~\ref{table_appB} of Appendix B.}.

%%%%%%%%%%%%%%%%%%%%%%%%%%%%%%%%%%%%%%%%%%%%%%%%%%%%%
%\subsection{\texorpdfstring{Correspondence Between the OPEs of Section 2 %and Section 3}{Correspondence
%Between the OPEs of Section 2 and Section 3}}
%\label{sec:ope_correspondence_23}
%%%%%%%%%%%%%%%%%%%%%%%%%%%%%%%%%%%%%%%%%%%%%%%%%%%%%

Table~\ref{tableone}
below aligns each OPE in Section 2
with its exact higher-spin counterpart in
Section~3.

{\small\setlength{\extrarowheight}{3.2pt}\renewcommand{\arraystretch}{1.20}
\begin{longtable}{|>{\centering\arraybackslash}p{8.20cm}|>{\centering\arraybackslash}p{5.20cm}|}
\hline
\textbf{The equations of Section~2}\TBstrut &
\textbf{The equations of Section~3} \\[2pt]
\hline\hline
\endfirsthead
\hline
\textbf{The equations of Section~2}\TBstrut &
\textbf{The equations of Section~3} \\[2pt]
\hline\hline
\endhead
\endfoot
\hline
\endlastfoot
\Tstrut\eqref{eq:2.23} & \eqref{eq:3.1} \\[3pt]
\hline
\Tstrut the 6th of \eqref{eq:2.25}  & \eqref{eq:3.2} \\[3pt]
\hline
\Tstrut the 2nd and the 3rd of \eqref{eq:2.18},\;
the 4th of \eqref{eq:2.25}  &
the 1st of \eqref{eq:3.4}  \\[3pt]
\hline
\Tstrut the 5th of \eqref{eq:2.18},\;
the 5th of \eqref{eq:2.25}  &
the 2nd of \eqref{eq:3.4}  \\[3pt]
\hline
\Tstrut the 6th of \eqref{eq:2.18},\;
the 6th of \eqref{eq:2.25}  &
the 3rd of \eqref{eq:3.4} \\[3pt]
\hline
\Tstrut the 7th of \eqref{eq:2.18},\;
the 7th of \eqref{eq:2.25} &
the 4th of \eqref{eq:3.4}  \\[3.5pt]
\end{longtable}}
\tablecaption{The relevant equations in Section~$2$
  and Section~$3$.
\label{tableone}} % Table 1

%%%%%%%%%%%%%%%%%%%%%%%%%%%%%%%%%%%%%%%%%%%%%%%%%%%%
%%%%%%%%%%%%%%%%%%%%%%%%%%%%%%%%%%%%%%%%%%%%%%%%%%%%%
% =========================================================================
% Section 4: Nonsinglet Multiplet Construction
% =========================================================================
%%%%%%%%%%%%%%%%%%%%%%%%%%%%%%%%%%%%%%%%%%%%%%%%%%%
%%%%%%%%%%%%%%%%%%%%%%%%%%%%%%%%%%%%%%%%%%%%%%%%
\section{\texorpdfstring{Construction of the charged superspin-$3$
    multiplet}{Construction of the charged superspin 3 multiplet}}
\label{sec:4}
%%%%%%%%%%%%%%%%%%%%%%%%%%%%%%%%%%%%%%
%%%%%%%%%%%%%%%%%%%%%%%%%%%%%%%%%%%%%%%

%%%%%%%%%%%%%%%%%%%%%%%%%%
\subsection{\texorpdfstring{The action of the supercurrents on the spin-$4$ current}{The action of the supercurrents on the spin-4 current}}
%%%%%%%%%%%%%%%%%%%%%%%%%%

%%%%%%%%%%%%%%%%%%%%%%%%%%%%%%%%%%%%%%%%%%
%\subsection{\texorpdfstring{Four-Step Derivation of $(W^{-(3),a}, G^{+(\f%rac{7}{2}),a},
%  G^{-(\frac{7}{2}),a}, \hat{W}^{+(4),a})$ from $\bar{R}^a_{\mathrm{KM}}(%w)$}{Four-Step Derivation
%  of (W-(3),a, G+(7/2),a, G-(7/2),a, What+(4),a) from Rbar KMa(w)}}
%%%%%%%%%%%%%%%%%%%%%%%%%%%%%%%%%%%%%%%%%%%%%%%%%%%%%%%%%%%%%%%%%%%%

%\paragraph{Step 1: Action of $G^\pm(z)$ on $\bar{R}^a_{\mathrm{KM}}(w)$ a%nd Intermediate
%  Spin-$\frac{7}{2}$ Fields $V^{\pm(\frac{7}{2}),a}(w)$.}
%For arbitrary $(k, N, M)$ with $M \ge 3$, the nonsinglet spin-$4$ bosonic% seed current
%  $\bar{R}^a_{\mathrm{KM}}(w)$ (\texttt{1.\ Rbar\_KM\ s[x]\ SEED.nb}) is %simultaneously Virasoro
%  primary under $T_{\mathrm{boson}}(z)$ (and hence under $T(z)$ in the $\%mathcal{N}=2$
%  coset~\eqref{eq:2.11}) and affine Kac--Moody primary in the adjoint rep%resentation of
%  $SU(M)_k$ (and hence of the diagonal $SU(M)_{k+N}$ symmetry), satisfyin%g identically for all $M$:

By adding the extra terms to the nonsinglet spin-$4$ current
in \cite{AhnKang2505}, the primary condition under the nonsinglet
spin-$1$ current is satisfied and the following OPE is
obtained\footnote{We can check the regularity of
  $J_f^a(z)\,\bar{R}^b_{\mathrm{KM}}(w)=
0 +\cdots$.}
\begin{equation}
J^a(z)\,\bar{R}^b_{\mathrm{KM}}(w) =
  \frac{1}{(z-w)}\,i f^{abc}\,\bar{R}^c_{\mathrm{KM}}(w) + \cdots\,. \label{eq:RbarKM_prim}
\end{equation}
%In terms of the charged spin-$4$ current $\tilde{R}^a(w)$, it is given by
%\begin{equation}
%  \bar{R}^a_{\mathrm{KM}}(w) \equiv \tilde{R}^a(w) + Q^a_{R,\mathrm{KM}}(w%)\,. \label{eq:4.1}
%  = \bar{R}^a(w) +
%  \delta\bar{R}^a(w)\,, \qquad
%\bar{R}^a(w) = \tilde{R}^a(w) + Q_R^a(w)\,,
%\end{equation}
The explicit form for $\bar{R}^a_{\mathrm{KM}}(w)$ is given in
(\ref{eq:RbarKM_17term}).
%while the 
%explicit expression for  $Q^a_{R,\mathrm{KM}}(w)$
%which cannot be written in terms of the known currents is
%presented in (\ref{app:qR_basis}).

Acting with $G^\pm(z)$ on $\bar{R}^a_{\mathrm{KM}}(w)$
gives
\begin{align}
G^\pm(z)\,\bar{R}^a_{\mathrm{KM}}(w) &=
  \frac{1}{(z-w)^4}\,f^{\mathrm{non},1}_{+\frac{3}{2},\,4,\,+\frac{3}{2}}\,G^{\pm,a}(w) \nonumber\\
&\eqop{+} \frac{1}{(z-w)^3}\Biggl[-\frac{1}{3}f^{\mathrm{non},1}_{+\frac{3}{2},\,4,\,+\frac{3}{2}}\,\partial
  G^{\pm,a} + f^{\mathrm{non},1}_{+\frac{3}{2},\,4,\,+\frac{5}{2}}\,V^{\pm(\frac{5}{2}),a} +
  f^{\mathrm{non},2}_{+\frac{3}{2},\,4,\,+\frac{5}{2}}\,\hat{V}^{\pm(\frac{5}{2}),a}\Biggr](w)
  \nonumber\\
&\eqop{+} \frac{1}{(z-w)^2}\,V^{\pm(\frac{7}{2}),a}(w) +
  \frac{1}{(z-w)}\, (\mbox{pole-1}) + \cdots\,,
  \label{eq:4.2}
\end{align}
%where the intermediate spin-$\frac{7}{2}$ nonsinglet operators $V^{\pm%(\frac{7}{2}),a}(w)$ expand on
%  the syzygy-free pure-$(J,\psi)$ right-nested basis ($38$ non-zero te%rms each in
%  \texttt{2.\ V(+3.5)a\_\allowbreak 38terms\_\allowbreak PureJpsi\_\al%lowbreak RN.nb} and
%  \texttt{3.\ V(-3.5)a\_\allowbreak 38terms\_\allowbreak PureJpsi\_\al%lowbreak RN.nb}) with
%  coefficients $v_{23}, \dots, v_{60}$ and $v_{83}, \dots, v_{120}$ as
%\begin{equation}
%V^{+(\frac{7}{2}),a}(w) = \sum_{i=1}^{38} v_{22+i}\,\mathcal{O}_i^{\ka%ppa,a}(w)\,, \qquad
%V^{-(\frac{7}{2}),a}(w) = \sum_{i=1}^{38} v_{82+i}\,\mathcal{O}_i^{\ch%i,a}(w)\,,
%  \label{eq:V72_a_exp}
%\end{equation}
%and substituting the explicit rational expressions of the basis coeffi%cients in~\eqref{eq:V72_a_exp}
%  directly yields the simplified $(4k -
%  M)$-free forms of $f^{\mathrm{non},1}_{+\frac{3}{2},\,4,\,+\frac{3}{%2}}$,
%  $f^{\mathrm{non},1}_{+\frac{3}{2},\,4,\,+\frac{5}{2}}$, and
%  $f^{\mathrm{non},2}_{+\frac{3}{2},\,4,\,+\frac{5}{2}}$:
where the structure constants are given by
{\small\allowdisplaybreaks
\begin{align}
f^{\mathrm{non},1}_{+\frac{3}{2},\,4,\,+\frac{3}{2}} &= \frac{(k^2 - 1)(M^2 - 4)(k + 2N)(2k + M +
N)\,a_1}{k^2(k + M)(2k + M)(3k + 2M)(4k + 3M)} \nonumber\\
&\eqop{\times} \bigl(3k^{2}MN - 12k^{2} + 2kM^{2}N - 14kM - 8kN - 4M^{2} - 4MN\bigr) \nonumber\\
&\eqop{\times} \Bigl(48k^{7}N + 116k^{6}MN + 52k^{6}N^{2} - 128k^{6} + 104k^{5}M^{2}N + 96k^{5}MN^{2} -
352k^{5}M \nonumber\\
&\eqop{+} 14k^{5}N^{3} - 338k^{5}N + 41k^{4}M^{3}N + 59k^{4}M^{2}N^{2} - 352k^{4}M^{2} + 18k^{4}MN^{3}
\nonumber\\
&\eqop{-} 628k^{4}MN - 252k^{4}N^{2} + 312k^{4} + 6k^{3}M^{4}N + 12k^{3}M^{3}N^{2} - 152k^{3}M^{3}
\nonumber\\
&\eqop{+} 6k^{3}M^{2}N^{3} - 364k^{3}M^{2}N - 286k^{3}MN^{2} + 778k^{3}M - 62k^{3}N^{3} + 754k^{3}N
\nonumber\\
&\eqop{-} 24k^{2}M^{4} - 55k^{2}M^{3}N - 61k^{2}M^{2}N^{2} + 688k^{2}M^{2} - 30k^{2}MN^{3} + 1336k^{2}MN
\nonumber\\
&\eqop{+} 576k^{2}N^{2} + 6kM^{4}N + 12kM^{3}N^{2} + 258kM^{3} + 6kM^{2}N^{3} + 762kM^{2}N \nonumber\\
&\eqop{+} 648kMN^{2} + 144kN^{3} + 36M^{4} + 144M^{3}N + 180M^{2}N^{2} + 72MN^{3}\Bigr) \nonumber\\
&\eqop{\times} \Bigl(6k^{5}M^{2}N - 24k^{5}N + 7k^{4}M^{3}N + 19k^{4}M^{2}N^{2} - 16k^{4}M^{2} - 4k^{4}MN -
36k^{4}N^{2} \nonumber\\
&\eqop{-} 24k^{4} + 2k^{3}M^{4}N + 22k^{3}M^{3}N^{2} - 24k^{3}M^{3} + 8k^{3}M^{2}N^{3} + 16k^{3}M^{2}N +
34k^{3}MN^{2} \nonumber\\
&\eqop{-} 60k^{3}M - 12k^{3}N^{3} - 48k^{3}N + 6k^{2}M^{4}N^{2} - 8k^{2}M^{4} + 6k^{2}M^{3}N^{3} +
7k^{2}M^{3}N \nonumber\\
&\eqop{+} 71k^{2}M^{2}N^{2} - 48k^{2}M^{2} + 32k^{2}MN^{3} - 96k^{2}MN - 36k^{2}N^{2} + 2kM^{4}N \nonumber\\
&\eqop{+} 34kM^{3}N^{2} - 12kM^{3} + 32kM^{2}N^{3} - 54kM^{2}N - 54kMN^{2} - 12kN^{3} + 6M^{4}N^{2}
\nonumber\\
&\eqop{+} 6M^{3}N^{3} - 6M^{3}N - 18M^{2}N^{2} - 12MN^{3}\Bigr)^{-1}\,, \nonumber\\[3pt]
f^{\mathrm{non},1}_{+\frac{3}{2},\,4,\,+\frac{5}{2}} &= \frac{(M^2 - 4)(k + 2N)\,a_1}{2k(k + M)(3k + 2M)(4k
+ 3M)} \nonumber\\
&\eqop{\times} \bigl(3k^{2}MN - 12k^{2} + 2kM^{2}N - 14kM - 8kN - 4M^{2} - 4MN\bigr) \nonumber\\
&\eqop{\times} \Bigl(48k^{7}N + 116k^{6}MN + 52k^{6}N^{2} - 128k^{6} + 104k^{5}M^{2}N + 96k^{5}MN^{2} -
352k^{5}M \nonumber\\
&\eqop{+} 14k^{5}N^{3} - 338k^{5}N + 41k^{4}M^{3}N + 59k^{4}M^{2}N^{2} - 352k^{4}M^{2} + 18k^{4}MN^{3}
\nonumber\\
&\eqop{-} 628k^{4}MN - 252k^{4}N^{2} + 312k^{4} + 6k^{3}M^{4}N + 12k^{3}M^{3}N^{2} - 152k^{3}M^{3}
\nonumber\\
&\eqop{+} 6k^{3}M^{2}N^{3} - 364k^{3}M^{2}N - 286k^{3}MN^{2} + 778k^{3}M - 62k^{3}N^{3} + 754k^{3}N
\nonumber\\
&\eqop{-} 24k^{2}M^{4} - 55k^{2}M^{3}N - 61k^{2}M^{2}N^{2} + 688k^{2}M^{2} - 30k^{2}MN^{3} + 1336k^{2}MN
\nonumber\\
&\eqop{+} 576k^{2}N^{2} + 6kM^{4}N + 12kM^{3}N^{2} + 258kM^{3} + 6kM^{2}N^{3} + 762kM^{2}N \nonumber\\
&\eqop{+} 648kMN^{2} + 144kN^{3} + 36M^{4} + 144M^{3}N + 180M^{2}N^{2} + 72MN^{3}\Bigr) \nonumber\\
&\eqop{\times} \Bigl(6k^{5}M^{2}N - 24k^{5}N + 7k^{4}M^{3}N + 19k^{4}M^{2}N^{2} - 16k^{4}M^{2} - 4k^{4}MN -
36k^{4}N^{2} \nonumber\\
&\eqop{-} 24k^{4} + 2k^{3}M^{4}N + 22k^{3}M^{3}N^{2} - 24k^{3}M^{3} + 8k^{3}M^{2}N^{3} + 16k^{3}M^{2}N +
34k^{3}MN^{2} \nonumber\\
&\eqop{-} 60k^{3}M - 12k^{3}N^{3} - 48k^{3}N + 6k^{2}M^{4}N^{2} - 8k^{2}M^{4} + 6k^{2}M^{3}N^{3} +
7k^{2}M^{3}N \nonumber\\
&\eqop{+} 71k^{2}M^{2}N^{2} - 48k^{2}M^{2} + 32k^{2}MN^{3} - 96k^{2}MN - 36k^{2}N^{2} + 2kM^{4}N \nonumber\\
&\eqop{+} 34kM^{3}N^{2} - 12kM^{3} + 32kM^{2}N^{3} - 54kM^{2}N - 54kMN^{2} - 12kN^{3} + 6M^{4}N^{2}
\nonumber\\
&\eqop{+} 6M^{3}N^{3} - 6M^{3}N - 18M^{2}N^{2} - 12MN^{3}\Bigr)^{-1}\,, \nonumber\\[3pt]
f^{\mathrm{non},2}_{+\frac{3}{2},\,4,\,+\frac{5}{2}} &= -\frac{4(M^2 - 4)(k + 2N)}{(k^2 - 4)(2k + M)(4k +
3M)(3k + 2M + 2N)} \nonumber\\
&\eqop{\times} \bigl(3k^{2}MN - 12k^{2} + 2kM^{2}N - 14kM - 8kN - 4M^{2} - 4MN\bigr) \nonumber\\
&\eqop{\times} \Bigl(48k^{7}N + 116k^{6}MN + 52k^{6}N^{2} - 128k^{6} + 104k^{5}M^{2}N + 96k^{5}MN^{2} -
352k^{5}M \nonumber\\
&\eqop{+} 14k^{5}N^{3} - 338k^{5}N + 41k^{4}M^{3}N + 59k^{4}M^{2}N^{2} - 352k^{4}M^{2} + 18k^{4}MN^{3}
\nonumber\\
&\eqop{-} 628k^{4}MN - 252k^{4}N^{2} + 312k^{4} + 6k^{3}M^{4}N + 12k^{3}M^{3}N^{2} - 152k^{3}M^{3}
\nonumber\\
&\eqop{+} 6k^{3}M^{2}N^{3} - 364k^{3}M^{2}N - 286k^{3}MN^{2} + 778k^{3}M - 62k^{3}N^{3} + 754k^{3}N
\nonumber\\
&\eqop{-} 24k^{2}M^{4} - 55k^{2}M^{3}N - 61k^{2}M^{2}N^{2} + 688k^{2}M^{2} - 30k^{2}MN^{3} + 1336k^{2}MN
\nonumber\\
&\eqop{+} 576k^{2}N^{2} + 6kM^{4}N + 12kM^{3}N^{2} + 258kM^{3} + 6kM^{2}N^{3} + 762kM^{2}N \nonumber\\
&\eqop{+} 648kMN^{2} + 144kN^{3} + 36M^{4} + 144M^{3}N + 180M^{2}N^{2} + 72MN^{3}\Bigr) \nonumber\\
&\eqop{\times} \Bigl(6k^{5}M^{2}N - 24k^{5}N + 7k^{4}M^{3}N + 19k^{4}M^{2}N^{2} - 16k^{4}M^{2} - 4k^{4}MN -
36k^{4}N^{2} \nonumber\\
&\eqop{-} 24k^{4} + 2k^{3}M^{4}N + 22k^{3}M^{3}N^{2} - 24k^{3}M^{3} + 8k^{3}M^{2}N^{3} + 16k^{3}M^{2}N +
34k^{3}MN^{2} \nonumber\\
&\eqop{-} 60k^{3}M - 12k^{3}N^{3} - 48k^{3}N + 6k^{2}M^{4}N^{2} - 8k^{2}M^{4} + 6k^{2}M^{3}N^{3} +
7k^{2}M^{3}N \nonumber\\
&\eqop{+} 71k^{2}M^{2}N^{2} - 48k^{2}M^{2} + 32k^{2}MN^{3} - 96k^{2}MN - 36k^{2}N^{2} + 2kM^{4}N \nonumber\\
&\eqop{+} 34kM^{3}N^{2} - 12kM^{3} + 32kM^{2}N^{3} - 54kM^{2}N - 54kMN^{2} - 12kN^{3} + 6M^{4}N^{2}
\nonumber\\
&\eqop{+} 6M^{3}N^{3} - 6M^{3}N - 18M^{2}N^{2} - 12MN^{3}\Bigr)^{-1}\,. \label{eq:4.3}
\end{align}}
Compared to (\ref{eq:2.27}), the third-order pole in (\ref{eq:4.2})
contains the descendant of the nonsinglet spin-$\frac{3}{2}$
currents.

%\paragraph{Steps 2, 3, and 4: Derivation of $W^{-(3),a}(w)$, $G^{\pm(\fra%c{7}{2}),a}(w)$, and
%  $\hat{W}^{+(4),a}(w)$.}
%Acting with $G^\mp(z)$ on $V^{\pm(\frac{7}{2}),a}(w)$ yields for arbitrar%y $(k, N, M)$:

%%%%%%%%%%%%%%%%%%%%
\subsection{\texorpdfstring{The action of the supercurrents on the
  spin-$\protect\frac{7}{2}$ currents }{The action of the supercurrents on the spin-7/2 currents}}
%%%%%%%%%%%%%%%%%%%

We calculate the OPE of
the supercurrents with  the
spin-$\frac{7}{2}$ currents appearing at the second-order pole of
(\ref{eq:4.2})
\begin{align}
G^\mp(z)\,V^{\pm(\frac{7}{2}),a}(w) &=
  \mp\frac{1}{(z-w)^4}\,f^{\mathrm{non},1}_{+\frac{3}{2},\,4,\,+\frac{3}{2}}\bigl[N J^a - k
  J^a_f\bigr](w) \nonumber\\
&\eqop{+} \frac{1}{(z-w)^3}\Biggl[\pm\frac{1}{2}f^{\mathrm{non},1}_{+\frac{3}{2},\,4,\,+\frac{3}{2}}\,\partial\bigl(N
  J^a - k J^a_f\bigr) + (4k + M + 4N)\,f^{\mathrm{non},1}_{+\frac{3}{2},\,4,\,+\frac{5}{2}}\,K^a \nonumber\\
&\eqop{+} f^{\mathrm{non},1}_{+\frac{3}{2},\,4,\,+\frac{3}{2}}\left(3\,W^{+(2),a} + \frac{3 \mp
  1}{2}\,i f^{abc} J^b J^c_f\right)\Biggr](w) \nonumber\\
&\eqop{\pm} \frac{1}{(z-w)^2}\,W^{-(3),a}(w) +
  \frac{1}{(z-w)}
\, (\mbox{pole-1})
  + \cdots\,.
  \label{eq:4.4}
\end{align}
The second-order pole  defines the
nonsinglet spin-$3$ quasiprimary  current,
which is also affine Kac--Moody primary
under the diagonal $SU(M)_{k+N}$ current, $(J^a +J_f^a)$.
%\begin{equation}
%W^{-(3),a}(w) = \sum_{i=1}^{53} c_i\,\mathcal{O}_i^{(3),a}(w)\,, \qqua%d
%\bigl(J^b + J^b_f\bigr)(z)\,W^{-(3),a}(w)\big|_{\text{pole-2}} = 0\,. %\label{eq:W3ma_sum}
%\end{equation}
  Acting with $G^\pm(z)$ on $W^{-(3),a}(w)$ at the first-order pole
  defines the spin-$\frac{7}{2}$
quasiprimary superpartners 
\begin{align}
  G^{\pm(\frac{7}{2}),a}(w) &\equiv G^{\pm}(z)\,W^{-(3),a}(w)\Bigg|_{\text{pole-1}}
%  = \sum_{i=1}^{76}
%  c_i\,\mathcal{O}_i^{+(7/2),a}(w)
  \,, \label{eq:G72_a_sum}
\end{align}
and subtracting the pole-$2$ descendant from
  $G^-(z)\,G^{+(\frac{7}{2}),a}(w)\Bigg|_{\text{pole-1}}$ defines the
quasiprimary spin-$4$ highest component
\begin{align}
  \hat{W}^{+(4),a}(w) &\equiv G^-(z)\,G^{+(\frac{7}{2}),a}(w)
  \Bigg|_{\text{pole-1}} - \frac{1}{6}(3k +
2M + 3N)\,\partial W^{-(3),a}(w)
%= \sum_{i=1}^{409} c_i\,\mathcal{O}_i^{(4),a}(w)
\nonumber\\
&= -\,G^+(z)\,G^{-(\frac{7}{2}),a}(w)\Bigg|_{\text{pole-1}} +
\frac{1}{6}(3k + 4M + 3N)\,\partial
  W^{-(3),a}(w) \nonumber\\
&\eqop{+} i f^{abc}\bigl(J^b + J^b_f\bigr)W^{-(3),c}(w)\,, \label{eq:What_def}
\end{align}
which satisfies the quasiprimary condition, in
direct analogy with $W^{+(2),a}(w)$ in~\eqref{eq:2.21} and $W^{+(3),a}(w)$ in~\eqref{eq:2.27}.
%\begin{equation}
%L_1\hat{W}^{+(4),a}(w) = 0\,. \label{eq:What_quasiprim}
%\end{equation}

Then we have the nonsinglet superspin-$3$ multiplet
\bea
\Bigl( W^{-(3),a}, G^{+(\frac{7}{2}),a},  G^{-(\frac{7}{2}),a},
\hat{W}^{+(4),a} \Bigr)
\label{nonsingletthree}
\eea
of spins $(3, \frac{7}{2}, \frac{7}{2},4)$.
Note that the first three currents are Kac-Moody primaries under 
$(J^a+J_f^a)$ while the last current contains the
second-order pole as well as the first-order pole due to
the derivative term in (\ref{eq:What_def})\footnote{
    The current $ W^{-(3),a}$ can be written in terms of
    $P^{a}$ in Appendix A, $ W^{+(3),a}$ in (\ref{nonsinglettwo})
    and others.
The $P^a$ current enters into the lowest component of
this multiplet.
    Similarly, the currents
$G^{\pm(\frac{7}{2}),a}$
  can be written in terms of  $\hat{G}^{\pm(\frac{7}{2}),a}$ appearing in
  Appendix A plus others.}.

%%%%%%%%%%%%%%%%%%%%%%%%%%%%%%%%%%%%%%%%%%%%%%
\subsection{\texorpdfstring{The action of the supercurrents on the
superspin-$3$ multiplet}{Action of G+-(z) on (W-(3),a, G+(7/2),a, G-(7/2),a,
  What+(4),a)}}
%%%%%%%%%%%%%%%%%%%%%%%%%%%%%%%%%%%%%%%%%%%%%%%%%%%%

We present the OPEs of the supercurrents with (\ref{nonsingletthree})
as follows:
\begin{align}
G^\pm(z)\,W^{-(3),a}(w) &=
  \pm\frac{1}{(z-w)^3}\,(k+M+N)\,f^{\mathrm{non},1}_{+\frac{3}{2},\,4,\,+\frac{3}{2}}\,G^{\pm,a}(w)
  + \frac{1}{(z-w)}\,G^{\pm(\frac{7}{2}),a}(w) + \cdots\,, \nonumber\\
G^\pm(z)\,G^{\pm(\frac{7}{2}),a}(w) &= 0 + \cdots\,, \nonumber\\
G^+(z)\,G^{-(\frac{7}{2}),a}(w) &=
  -\frac{1}{(z-w)^4}\,(k+M+N)\,f^{\mathrm{non},1}_{+\frac{3}{2},\,4,\,+\frac{3}{2}}\bigl[N J^a - k
  J^a_f\bigr](w) \nonumber\\
&\eqop{+} \frac{1}{(z-w)^3}\Biggl[\frac{1}{2}(k+M+N)\,f^{\mathrm{non},1}_{+\frac{3}{2},\,4,\,+\frac{3}{2}}\,\partial\bigl(N
  J^a - k J^a_f\bigr)
 \nonumber\\
&\eqop{-} 2(k+M+N)(4k+M+4N)\,f^{\mathrm{non},1}_{+\frac{3}{2},\,4,\,+\frac{5}{2}}\,K^a \nonumber\\
&\eqop{-} (k+M+N)\,f^{\mathrm{non},1}_{+\frac{3}{2},\,4,\,+\frac{3}{2}}\Bigl(7\,W^{+(2),a} + 4\,i
  f^{abc} J^b J^c_f\Bigr)\Biggr](w) \nonumber\\
&\eqop{+} \frac{1}{(z-w)^2}\,(3k+2M+3N)\,W^{-(3),a}(w) \nonumber\\
&\eqop{+} \frac{1}{(z-w)}\Biggl[\frac{1}{6}(3k+4M+3N)\,\partial W^{-(3),a}
  + i f^{abc}\bigl(J^b + J^b_f\bigr)W^{-(3),c} \nonumber\\
&\eqop{-} \hat{W}^{+(4),a}\Biggr](w) + \cdots\,,
  \nonumber\\
G^-(z)\,G^{+(\frac{7}{2}),a}(w) &=
  -\frac{1}{(z-w)^4}\,(k+M+N)\,f^{\mathrm{non},1}_{+\frac{3}{2},\,4,\,+\frac{3}{2}}\bigl[N J^a - k
  J^a_f\bigr](w) \nonumber\\
&\eqop{+} \frac{1}{(z-w)^3}\Biggl[\frac{1}{2}(k+M+N)\,f^{\mathrm{non},1}_{+\frac{3}{2},\,4,\,+\frac{3}{2}}\,\partial\bigl(N
  J^a - k J^a_f\bigr)
 \nonumber\\
&\eqop{+} 2(k+M+N)(4k+M+4N)\,f^{\mathrm{non},1}_{+\frac{3}{2},\,4,\,+\frac{5}{2}}\,K^a \nonumber\\
&\eqop{+} (k+M+N)\,f^{\mathrm{non},1}_{+\frac{3}{2},\,4,\,+\frac{3}{2}}\Bigl(7\,W^{+(2),a} + 3\,i
  f^{abc} J^b J^c_f\Bigr)\Biggr](w) \nonumber\\
&\eqop{+} \frac{1}{(z-w)^2}\,(3k+2M+3N)\,W^{-(3),a}(w) \nonumber\\
&\eqop{+} \frac{1}{(z-w)}\left[\frac{1}{6}(3k+2M+3N)\,\partial W^{-(3),a} +
  \hat{W}^{+(4),a}\right](w) + \cdots\,, \nonumber\\
G^+(z)\,\hat{W}^{+(4),a}(w) &=
  \frac{1}{(z-w)^4}\,\frac{1}{2}(k+M+N)(5k+4M+5N)\,f^{\mathrm{non},1}_{+\frac{3}{2},\,4,\,+\frac{3}{2}}\,G^{+,a}(w)
  \nonumber\\
&\eqop{+} \frac{1}{(z-w)^3}\Biggl[-2(k+M+N)(4k+M+4N)\,f^{\mathrm{non},1}_{+\frac{3}{2},\,4,\,+\frac{5}{2}}\,V^{+(\frac{5}{2}),a}
\nonumber\\
&\eqop{-} 3(k+M+N)\,f^{\mathrm{non},1}_{+\frac{3}{2},\,4,\,+\frac{3}{2}}\,i f^{abc}\bigl(J^b +
  J^b_f\bigr)G^{+,c} \nonumber\\
&\eqop{-} \frac{1}{6}(k+M+N)(5k+16M+5N)\,f^{\mathrm{non},1}_{+\frac{3}{2},\,4,\,+\frac{3}{2}}\,\partial
  G^{+,a}\Biggr](w) \nonumber\\
&\eqop{+} \frac{1}{(z-w)^2}\,\frac{1}{6}(21k+16M+21N)\,G^{+(\frac{7}{2}),a}(w) +
  \mathcal{O}\!\left(\frac{1}{(z-w)}\right)\,, \nonumber\\
G^-(z)\,\hat{W}^{+(4),a}(w) &=
  \frac{1}{(z-w)^4}\,\frac{1}{2}(k+M+N)(5k+2M+5N)\,f^{\mathrm{non},1}_{+\frac{3}{2},\,4,\,+\frac{3}{2}}\,G^{-,a}(w)
  \nonumber\\
&\eqop{+} \frac{1}{(z-w)^3}\Biggl[-2(k+M+N)(4k+M+4N)\,f^{\mathrm{non},1}_{+\frac{3}{2},\,4,\,+\frac{5}{2}}\,V^{-(\frac{5}{2}),a}
\nonumber\\
&\eqop{-} 4(k+M+N)\,f^{\mathrm{non},1}_{+\frac{3}{2},\,4,\,+\frac{3}{2}}\,i f^{abc}\bigl(J^b +
  J^b_f\bigr)G^{-,c} \nonumber\\
&\eqop{-} \frac{1}{6}(k+M+N)(5k+18M+5N)\,f^{\mathrm{non},1}_{+\frac{3}{2},\,4,\,+\frac{3}{2}}\,\partial
  G^{-,a}\Biggr](w) \nonumber\\
&\eqop{-} \frac{1}{(z-w)^2}\,\frac{1}{6}(21k+14M+21N)\,G^{-(\frac{7}{2}),a}(w) +
  \mathcal{O}\!\left(\frac{1}{(z-w)}\right)\,. \label{eq:4.6}
\end{align}
We do not specify the first-order pole of (\ref{eq:4.6}).

%%%%%%%%%%%%%%%%%%%%%%%%%%%%%%%%%%%%%%%%%%%%%%%%%%%
\subsection{\texorpdfstring{The lowest spin-$3$ current}{Spin-3 Nonsinglet Current W-(3),a(w) with Coefficients c1, ..., c53}}
%%%%%%%%%%%%%%%%%%%%%%%%%%%%%%%%%%%%%%%%%%%%%%%%%%%%%%%

The lowest spin-$3$ current
can be written as

{\small\raggedright\spaceskip=0.36em\relax\xspaceskip=0.36em\relax\setlength{\lineskiplimit}{2.6pt}\setlength{\lineskip}{3.8pt}\binoppenalty=10000\relpenalty=10000%
\startopeq{W^{-(3),a}(w)} c_{1}\,J^{u(1)}\mkern1.5mu J^{u(1)}\mkern1.5mu J^{a}$
$\displaystyle +\mskip4mu c_{2}\,\delta_{\rho\bar{\tau}}\mkern1.5mu t^{a}_{k\bar{i}}\,J^{u(1)}\mkern1.5mu
J^{(\rho\bar{i})}\mkern1.5mu J^{(\bar{\tau}k)}$
$\displaystyle +\mskip4mu c_{3}\,d^{abc}\,J^{u(1)}\mkern1.5mu J^{b}\mkern1.5mu J^{c}$
$\displaystyle +\mskip4mu c_{4}\,t^{\gamma}_{\rho\bar{\tau}}\mkern1.5mu \delta_{\beta\gamma}\mkern1.5mu
t^{a}_{k\bar{i}}\,J^{\beta}\mkern1.5mu J^{(\rho\bar{i})}\mkern1.5mu J^{(\bar{\tau}k)}$
$\displaystyle +\mskip4mu c_{5}\,\delta_{\beta\gamma}\,J^{\beta}\mkern1.5mu J^{\gamma}\mkern1.5mu J^{a}$
$\displaystyle +\mskip4mu c_{6}\,\delta_{\rho\bar{\tau}}\mkern1.5mu \delta_{k\bar{i}}\,J^{a}\mkern1.5mu
J^{(\rho\bar{i})}\mkern1.5mu J^{(\bar{\tau}k)}$
$\displaystyle +\mskip4mu c_{7}\,\delta_{\rho\bar{\tau}}\mkern1.5mu t^{c}_{k\bar{i}}\mkern1.5mu
d^{abc}\,J^{b}\mkern1.5mu J^{(\rho\bar{i})}\mkern1.5mu J^{(\bar{\tau}k)}$
$\displaystyle +\mskip4mu c_{8}\,\delta_{cr}\,J^{a}\mkern1.5mu J^{c}\mkern1.5mu J^{r}$
$\displaystyle +\mskip4mu c_{9}\,d^{abh}\mkern1.5mu d^{crh}\,J^{b}\mkern1.5mu J^{c}\mkern1.5mu J^{r}$
$\displaystyle +\mskip4mu c_{10}\,\partial J^{u(1)}\mkern1.5mu J^{a}$
$\displaystyle +\mskip4mu c_{11}\,\delta_{\rho\bar{\tau}}\mkern1.5mu t^{a}_{k\bar{i}}\,J^{u(1)}\mkern1.5mu
J^{u(1)}\mkern1.5mu \psi^{(\rho\bar{i})}\mkern1.5mu \psi^{(\bar{\tau}k)}$
$\displaystyle +\mskip4mu c_{12}\,t^{\gamma}_{\rho\bar{\tau}}\mkern1.5mu \delta_{\beta\gamma}\mkern1.5mu
t^{a}_{k\bar{i}}\,J^{u(1)}\mkern1.5mu J^{\beta}\mkern1.5mu \psi^{(\rho\bar{i})}\mkern1.5mu
\psi^{(\bar{\tau}k)}$
$\displaystyle +\mskip4mu c_{13}\,J^{u(1)}\mkern1.5mu \partial J^{a}$
$\displaystyle +\mskip4mu c_{14}\,\delta_{\rho\bar{\tau}}\mkern1.5mu \delta_{k\bar{i}}\,J^{u(1)}\mkern1.5mu
J^{a}\mkern1.5mu \psi^{(\rho\bar{i})}\mkern1.5mu \psi^{(\bar{\tau}k)}$
$\displaystyle +\mskip4mu c_{15}\,\delta_{\rho\bar{\tau}}\mkern1.5mu t^{c}_{k\bar{i}}\mkern1.5mu
d^{abc}\,J^{u(1)}\mkern1.5mu J^{b}\mkern1.5mu \psi^{(\rho\bar{i})}\mkern1.5mu \psi^{(\bar{\tau}k)}$
$\displaystyle +\mskip4mu c_{16}\,\delta_{\rho\bar{\tau}}\mkern1.5mu t^{a}_{k\bar{i}}\,\partial
J^{(\rho\bar{i})}\mkern1.5mu J^{(\bar{\tau}k)}$
$\displaystyle +\mskip4mu c_{17}\,\delta_{\rho\bar{\tau}}\mkern1.5mu
t^{a}_{k\bar{i}}\,J^{(\rho\bar{i})}\mkern1.5mu \partial J^{(\bar{\tau}k)}$
$\displaystyle +\mskip4mu c_{18}\,\delta_{\rho\bar{\tau}}\mkern1.5mu \delta_{\sigma\bar{\nu}}\mkern1.5mu
\delta_{k\bar{i}}\mkern1.5mu t^{a}_{l\bar{g}}\,J^{(\rho\bar{i})}\mkern1.5mu J^{(\bar{\tau}k)}\mkern1.5mu
\psi^{(\sigma\bar{g})}\mkern1.5mu \psi^{(\bar{\nu}l)}$
$\displaystyle +\mskip4mu c_{19}\,\delta_{\rho\bar{\tau}}\mkern1.5mu \delta_{\sigma\bar{\nu}}\mkern1.5mu
t^{a}_{k\bar{i}}\mkern1.5mu \delta_{l\bar{g}}\,J^{(\rho\bar{i})}\mkern1.5mu J^{(\bar{\tau}k)}\mkern1.5mu
\psi^{(\sigma\bar{g})}\mkern1.5mu \psi^{(\bar{\nu}l)}$
$\displaystyle +\mskip4mu c_{20}\,\delta_{\rho\bar{\tau}}\mkern1.5mu \delta_{\sigma\bar{\nu}}\mkern1.5mu
t^{b}_{k\bar{i}}\mkern1.5mu t^{c}_{l\bar{g}}\mkern1.5mu d^{abc}\,J^{(\rho\bar{i})}\mkern1.5mu
J^{(\bar{\tau}k)}\mkern1.5mu \psi^{(\sigma\bar{g})}\mkern1.5mu \psi^{(\bar{\nu}l)}$
$\displaystyle +\mskip4mu c_{21}\,t^{\beta}_{\rho\bar{\tau}}\mkern1.5mu
t^{\gamma}_{\sigma\bar{\nu}}\mkern1.5mu \delta_{\beta\gamma}\mkern1.5mu \delta_{k\bar{i}}\mkern1.5mu
t^{a}_{l\bar{g}}\,J^{(\rho\bar{i})}\mkern1.5mu J^{(\bar{\tau}k)}\mkern1.5mu
\psi^{(\sigma\bar{g})}\mkern1.5mu \psi^{(\bar{\nu}l)}$
$\displaystyle +\mskip4mu c_{22}\,t^{\beta}_{\rho\bar{\tau}}\mkern1.5mu
t^{\gamma}_{\sigma\bar{\nu}}\mkern1.5mu \delta_{\beta\gamma}\mkern1.5mu t^{a}_{k\bar{i}}\mkern1.5mu
\delta_{l\bar{g}}\,J^{(\rho\bar{i})}\mkern1.5mu J^{(\bar{\tau}k)}\mkern1.5mu
\psi^{(\sigma\bar{g})}\mkern1.5mu \psi^{(\bar{\nu}l)}$
$\displaystyle +\mskip4mu c_{23}\,t^{\beta}_{\rho\bar{\tau}}\mkern1.5mu
t^{\gamma}_{\sigma\bar{\nu}}\mkern1.5mu \delta_{\beta\gamma}\mkern1.5mu t^{b}_{k\bar{i}}\mkern1.5mu
t^{c}_{l\bar{g}}\mkern1.5mu d^{abc}\,J^{(\rho\bar{i})}\mkern1.5mu J^{(\bar{\tau}k)}\mkern1.5mu
\psi^{(\sigma\bar{g})}\mkern1.5mu \psi^{(\bar{\nu}l)}$
$\displaystyle +\mskip4mu c_{24}\,\delta_{\rho\bar{\tau}}\mkern1.5mu \delta_{\beta\gamma}\mkern1.5mu
t^{a}_{k\bar{i}}\,J^{\beta}\mkern1.5mu J^{\gamma}\mkern1.5mu \psi^{(\rho\bar{i})}\mkern1.5mu
\psi^{(\bar{\tau}k)}$
$\displaystyle +\mskip4mu c_{25}\,t^{\delta}_{\rho\bar{\tau}}\mkern1.5mu d^{\beta\gamma\delta}\mkern1.5mu
t^{a}_{k\bar{i}}\,J^{\beta}\mkern1.5mu J^{\gamma}\mkern1.5mu \psi^{(\rho\bar{i})}\mkern1.5mu
\psi^{(\bar{\tau}k)}$
$\displaystyle +\mskip4mu c_{26}\,t^{\gamma}_{\rho\bar{\tau}}\mkern1.5mu \delta_{\beta\gamma}\mkern1.5mu
\delta_{k\bar{i}}\,J^{\beta}\mkern1.5mu J^{a}\mkern1.5mu \psi^{(\rho\bar{i})}\mkern1.5mu
\psi^{(\bar{\tau}k)}$
$\displaystyle +\mskip4mu c_{27}\,t^{\gamma}_{\rho\bar{\tau}}\mkern1.5mu \delta_{\beta\gamma}\mkern1.5mu
t^{c}_{k\bar{i}}\mkern1.5mu d^{abc}\,J^{\beta}\mkern1.5mu J^{b}\mkern1.5mu \psi^{(\rho\bar{i})}\mkern1.5mu
\psi^{(\bar{\tau}k)}$
$\displaystyle +\mskip4mu c_{28}\,d^{abc}\,J^{b}\mkern1.5mu \partial J^{c}$
$\displaystyle +\mskip4mu c_{29}\,f^{abc}\,J^{b}\mkern1.5mu \partial J^{c}$
$\displaystyle +\mskip4mu c_{30}\,\delta_{\rho\bar{\tau}}\mkern1.5mu \delta_{k\bar{i}}\mkern1.5mu
d^{abc}\,J^{b}\mkern1.5mu J^{c}\mkern1.5mu \psi^{(\rho\bar{i})}\mkern1.5mu \psi^{(\bar{\tau}k)}$
$\displaystyle +\mskip4mu c_{31}\,\delta_{\rho\bar{\tau}}\mkern1.5mu t^{r}_{k\bar{i}}\mkern1.5mu
\delta_{cr}\,J^{a}\mkern1.5mu J^{c}\mkern1.5mu \psi^{(\rho\bar{i})}\mkern1.5mu \psi^{(\bar{\tau}k)}$
$\displaystyle +\mskip4mu c_{32}\,\delta_{\rho\bar{\tau}}\mkern1.5mu t^{a}_{k\bar{i}}\mkern1.5mu
\delta_{bc}\,J^{b}\mkern1.5mu J^{c}\mkern1.5mu \psi^{(\rho\bar{i})}\mkern1.5mu \psi^{(\bar{\tau}k)}$
$\displaystyle +\mskip4mu c_{33}\,\delta_{\rho\bar{\tau}}\mkern1.5mu t^{r}_{k\bar{i}}\mkern1.5mu
d^{abh}\mkern1.5mu d^{crh}\,J^{b}\mkern1.5mu J^{c}\mkern1.5mu \psi^{(\rho\bar{i})}\mkern1.5mu
\psi^{(\bar{\tau}k)}$
$\displaystyle +\mskip4mu c_{34}\,\delta_{\rho\bar{\tau}}\mkern1.5mu t^{r}_{k\bar{i}}\mkern1.5mu
d^{arh}\mkern1.5mu d^{bch}\,J^{b}\mkern1.5mu J^{c}\mkern1.5mu \psi^{(\rho\bar{i})}\mkern1.5mu
\psi^{(\bar{\tau}k)}$
$\displaystyle +\mskip4mu c_{35}\,\delta_{\rho\bar{\tau}}\mkern1.5mu t^{a}_{k\bar{i}}\,\partial
J^{u(1)}\mkern1.5mu \psi^{(\rho\bar{i})}\mkern1.5mu \psi^{(\bar{\tau}k)}$
$\displaystyle +\mskip4mu c_{36}\,\delta_{\rho\bar{\tau}}\mkern1.5mu t^{a}_{k\bar{i}}\,J^{u(1)}\mkern1.5mu
\partial \psi^{(\rho\bar{i})}\mkern1.5mu \psi^{(\bar{\tau}k)}$
$\displaystyle +\mskip4mu c_{37}\,\delta_{\rho\bar{\tau}}\mkern1.5mu t^{a}_{k\bar{i}}\,J^{u(1)}\mkern1.5mu
\psi^{(\rho\bar{i})}\mkern1.5mu \partial \psi^{(\bar{\tau}k)}$
$\displaystyle +\mskip4mu c_{38}\,t^{\gamma}_{\rho\bar{\tau}}\mkern1.5mu \delta_{\beta\gamma}\mkern1.5mu
t^{a}_{k\bar{i}}\,\partial J^{\beta}\mkern1.5mu \psi^{(\rho\bar{i})}\mkern1.5mu \psi^{(\bar{\tau}k)}$
$\displaystyle +\mskip4mu c_{39}\,t^{\gamma}_{\rho\bar{\tau}}\mkern1.5mu \delta_{\beta\gamma}\mkern1.5mu
t^{a}_{k\bar{i}}\,J^{\beta}\mkern1.5mu \partial \psi^{(\rho\bar{i})}\mkern1.5mu \psi^{(\bar{\tau}k)}$
$\displaystyle +\mskip4mu c_{40}\,t^{\gamma}_{\rho\bar{\tau}}\mkern1.5mu \delta_{\beta\gamma}\mkern1.5mu
t^{a}_{k\bar{i}}\,J^{\beta}\mkern1.5mu \psi^{(\rho\bar{i})}\mkern1.5mu \partial \psi^{(\bar{\tau}k)}$
$\displaystyle +\mskip4mu c_{41}\,\partial^{2}J^{a}$
$\displaystyle +\mskip4mu c_{42}\,\delta_{\rho\bar{\tau}}\mkern1.5mu \delta_{k\bar{i}}\,\partial
J^{a}\mkern1.5mu \psi^{(\rho\bar{i})}\mkern1.5mu \psi^{(\bar{\tau}k)}$
$\displaystyle +\mskip4mu c_{43}\,\delta_{\rho\bar{\tau}}\mkern1.5mu t^{c}_{k\bar{i}}\mkern1.5mu
d^{abc}\,\partial J^{b}\mkern1.5mu \psi^{(\rho\bar{i})}\mkern1.5mu \psi^{(\bar{\tau}k)}$
$\displaystyle +\mskip4mu c_{44}\,\delta_{\rho\bar{\tau}}\mkern1.5mu t^{c}_{k\bar{i}}\mkern1.5mu
f^{abc}\,\partial J^{b}\mkern1.5mu \psi^{(\rho\bar{i})}\mkern1.5mu \psi^{(\bar{\tau}k)}$
$\displaystyle +\mskip4mu c_{45}\,\delta_{\rho\bar{\tau}}\mkern1.5mu \delta_{k\bar{i}}\,J^{a}\mkern1.5mu
\partial \psi^{(\rho\bar{i})}\mkern1.5mu \psi^{(\bar{\tau}k)}$
$\displaystyle +\mskip4mu c_{46}\,\delta_{\rho\bar{\tau}}\mkern1.5mu t^{c}_{k\bar{i}}\mkern1.5mu
d^{abc}\,J^{b}\mkern1.5mu \partial \psi^{(\rho\bar{i})}\mkern1.5mu \psi^{(\bar{\tau}k)}$
$\displaystyle +\mskip4mu c_{47}\,\delta_{\rho\bar{\tau}}\mkern1.5mu t^{c}_{k\bar{i}}\mkern1.5mu
f^{abc}\,J^{b}\mkern1.5mu \partial \psi^{(\rho\bar{i})}\mkern1.5mu \psi^{(\bar{\tau}k)}$
$\displaystyle +\mskip4mu c_{48}\,\delta_{\rho\bar{\tau}}\mkern1.5mu \delta_{k\bar{i}}\,J^{a}\mkern1.5mu
\psi^{(\rho\bar{i})}\mkern1.5mu \partial \psi^{(\bar{\tau}k)}$
$\displaystyle +\mskip4mu c_{49}\,\delta_{\rho\bar{\tau}}\mkern1.5mu t^{c}_{k\bar{i}}\mkern1.5mu
d^{abc}\,J^{b}\mkern1.5mu \psi^{(\rho\bar{i})}\mkern1.5mu \partial \psi^{(\bar{\tau}k)}$
$\displaystyle +\mskip4mu c_{50}\,\delta_{\rho\bar{\tau}}\mkern1.5mu t^{c}_{k\bar{i}}\mkern1.5mu
f^{abc}\,J^{b}\mkern1.5mu \psi^{(\rho\bar{i})}\mkern1.5mu \partial \psi^{(\bar{\tau}k)}$
$\displaystyle +\mskip4mu c_{51}\,\delta_{\rho\bar{\tau}}\mkern1.5mu
t^{a}_{k\bar{i}}\,\partial^{2}\psi^{(\rho\bar{i})}\mkern1.5mu \psi^{(\bar{\tau}k)}$
$\displaystyle +\mskip4mu c_{52}\,\delta_{\rho\bar{\tau}}\mkern1.5mu t^{a}_{k\bar{i}}\,\partial
\psi^{(\rho\bar{i})}\mkern1.5mu \partial \psi^{(\bar{\tau}k)}$
$\displaystyle +\mskip4mu c_{53}\,\delta_{\rho\bar{\tau}}\mkern1.5mu
t^{a}_{k\bar{i}}\,\psi^{(\rho\bar{i})}\mkern1.5mu
\partial^{2}\psi^{(\bar{\tau}k)}\,.$\appendeqnum{eq:op_W3ma}\par}

  %%%%%%%%%%%%%%%%%%%%%%%%%%%%%%%%%%%%%%%%%%%%%%%%%%%%%%%
\subsection{\texorpdfstring{The next spin-$\protect\frac{7}{2}$ current}{Spin-7/2 Nonsinglet Current G+(7/2),a(w) with Coefficients c1,
  ..., c76}}
%%%%%%%%%%%%%%%%%%%%%%%%%%%%%%%%%%%%%%%%%%%%%%%%%%%%%%
The next spin-$\frac{7}{2}$ current
can be summarized by

{\small\raggedright\spaceskip=0.36em\relax\xspaceskip=0.36em\relax\setlength{\lineskiplimit}{2.6pt}\setlength{\lineskip}{3.8pt}\binoppenalty=10000\relpenalty=10000%
\startopeq{G^{+(\frac{7}{2}),a}(w)} c_{1}\,\delta_{\rho\bar{\tau}}\mkern1.5mu
t^{a}_{k\bar{i}}\,J^{u(1)}\mkern1.5mu J^{u(1)}\mkern1.5mu J^{(\rho\bar{i})}\mkern1.5mu \psi^{(\bar{\tau}k)}$
$\displaystyle +\mskip4mu c_{2}\,t^{\gamma}_{\rho\bar{\tau}}\mkern1.5mu \delta_{\beta\gamma}\mkern1.5mu
t^{a}_{k\bar{i}}\,J^{u(1)}\mkern1.5mu J^{\beta}\mkern1.5mu J^{(\rho\bar{i})}\mkern1.5mu
\psi^{(\bar{\tau}k)}$
$\displaystyle +\mskip4mu c_{3}\,\delta_{\rho\bar{\tau}}\mkern1.5mu \delta_{k\bar{i}}\,J^{u(1)}\mkern1.5mu
J^{a}\mkern1.5mu J^{(\rho\bar{i})}\mkern1.5mu \psi^{(\bar{\tau}k)}$
$\displaystyle +\mskip4mu c_{4}\,\delta_{\rho\bar{\tau}}\mkern1.5mu t^{c}_{k\bar{i}}\mkern1.5mu
d^{abc}\,J^{u(1)}\mkern1.5mu J^{b}\mkern1.5mu J^{(\rho\bar{i})}\mkern1.5mu \psi^{(\bar{\tau}k)}$
$\displaystyle +\mskip4mu c_{5}\,\delta_{\rho\bar{\tau}}\mkern1.5mu t^{c}_{k\bar{i}}\mkern1.5mu
f^{abc}\,J^{u(1)}\mkern1.5mu J^{b}\mkern1.5mu J^{(\rho\bar{i})}\mkern1.5mu \psi^{(\bar{\tau}k)}$
$\displaystyle +\mskip4mu c_{6}\,\delta_{\rho\bar{\tau}}\mkern1.5mu \delta_{\sigma\bar{\nu}}\mkern1.5mu
\delta_{k\bar{i}}\mkern1.5mu t^{a}_{l\bar{g}}\,J^{(\rho\bar{i})}\mkern1.5mu J^{(\sigma\bar{g})}\mkern1.5mu
J^{(\bar{\tau}k)}\mkern1.5mu \psi^{(\bar{\nu}l)}$
$\displaystyle +\mskip4mu c_{7}\,\delta_{\rho\bar{\tau}}\mkern1.5mu \delta_{\sigma\bar{\nu}}\mkern1.5mu
t^{a}_{k\bar{i}}\mkern1.5mu \delta_{l\bar{g}}\,J^{(\rho\bar{i})}\mkern1.5mu J^{(\sigma\bar{g})}\mkern1.5mu
J^{(\bar{\tau}k)}\mkern1.5mu \psi^{(\bar{\nu}l)}$
$\displaystyle +\mskip4mu c_{8}\,\delta_{\rho\bar{\tau}}\mkern1.5mu \delta_{\sigma\bar{\nu}}\mkern1.5mu
t^{b}_{k\bar{i}}\mkern1.5mu t^{c}_{l\bar{g}}\mkern1.5mu d^{abc}\,J^{(\rho\bar{i})}\mkern1.5mu
J^{(\sigma\bar{g})}\mkern1.5mu J^{(\bar{\tau}k)}\mkern1.5mu \psi^{(\bar{\nu}l)}$
$\displaystyle +\mskip4mu c_{9}\,\delta_{\rho\bar{\tau}}\mkern1.5mu \delta_{\sigma\bar{\nu}}\mkern1.5mu
t^{b}_{k\bar{i}}\mkern1.5mu t^{c}_{l\bar{g}}\mkern1.5mu f^{abc}\,J^{(\rho\bar{i})}\mkern1.5mu
J^{(\sigma\bar{g})}\mkern1.5mu J^{(\bar{\tau}k)}\mkern1.5mu \psi^{(\bar{\nu}l)}$
$\displaystyle +\mskip4mu c_{10}\,\delta_{\rho\bar{\tau}}\mkern1.5mu \delta_{\beta\gamma}\mkern1.5mu
t^{a}_{k\bar{i}}\,J^{\beta}\mkern1.5mu J^{\gamma}\mkern1.5mu J^{(\rho\bar{i})}\mkern1.5mu
\psi^{(\bar{\tau}k)}$
$\displaystyle +\mskip4mu c_{11}\,t^{\delta}_{\rho\bar{\tau}}\mkern1.5mu d^{\beta\gamma\delta}\mkern1.5mu
t^{a}_{k\bar{i}}\,J^{\beta}\mkern1.5mu J^{\gamma}\mkern1.5mu J^{(\rho\bar{i})}\mkern1.5mu
\psi^{(\bar{\tau}k)}$
$\displaystyle +\mskip4mu c_{12}\,t^{\gamma}_{\rho\bar{\tau}}\mkern1.5mu \delta_{\beta\gamma}\mkern1.5mu
\delta_{k\bar{i}}\,J^{\beta}\mkern1.5mu J^{a}\mkern1.5mu J^{(\rho\bar{i})}\mkern1.5mu \psi^{(\bar{\tau}k)}$
$\displaystyle +\mskip4mu c_{13}\,t^{\gamma}_{\rho\bar{\tau}}\mkern1.5mu \delta_{\beta\gamma}\mkern1.5mu
t^{c}_{k\bar{i}}\mkern1.5mu d^{abc}\,J^{\beta}\mkern1.5mu J^{b}\mkern1.5mu J^{(\rho\bar{i})}\mkern1.5mu
\psi^{(\bar{\tau}k)}$
$\displaystyle +\mskip4mu c_{14}\,t^{\gamma}_{\rho\bar{\tau}}\mkern1.5mu \delta_{\beta\gamma}\mkern1.5mu
t^{c}_{k\bar{i}}\mkern1.5mu f^{abc}\,J^{\beta}\mkern1.5mu J^{b}\mkern1.5mu J^{(\rho\bar{i})}\mkern1.5mu
\psi^{(\bar{\tau}k)}$
$\displaystyle +\mskip4mu c_{15}\,\delta_{\rho\bar{\tau}}\mkern1.5mu \delta_{k\bar{i}}\mkern1.5mu
d^{abc}\,J^{b}\mkern1.5mu J^{c}\mkern1.5mu J^{(\rho\bar{i})}\mkern1.5mu \psi^{(\bar{\tau}k)}$
$\displaystyle +\mskip4mu c_{16}\,\delta_{\rho\bar{\tau}}\mkern1.5mu t^{r}_{k\bar{i}}\mkern1.5mu
\delta_{cr}\,J^{a}\mkern1.5mu J^{c}\mkern1.5mu J^{(\rho\bar{i})}\mkern1.5mu \psi^{(\bar{\tau}k)}$
$\displaystyle +\mskip4mu c_{17}\,\delta_{\rho\bar{\tau}}\mkern1.5mu t^{a}_{k\bar{i}}\mkern1.5mu
\delta_{bc}\,J^{b}\mkern1.5mu J^{c}\mkern1.5mu J^{(\rho\bar{i})}\mkern1.5mu \psi^{(\bar{\tau}k)}$
$\displaystyle +\mskip4mu c_{18}\,\delta_{\rho\bar{\tau}}\mkern1.5mu t^{r}_{k\bar{i}}\mkern1.5mu
d^{abh}\mkern1.5mu d^{crh}\,J^{b}\mkern1.5mu J^{c}\mkern1.5mu J^{(\rho\bar{i})}\mkern1.5mu
\psi^{(\bar{\tau}k)}$
$\displaystyle +\mskip4mu c_{19}\,\delta_{\rho\bar{\tau}}\mkern1.5mu t^{r}_{k\bar{i}}\mkern1.5mu
d^{arh}\mkern1.5mu d^{bch}\,J^{b}\mkern1.5mu J^{c}\mkern1.5mu J^{(\rho\bar{i})}\mkern1.5mu
\psi^{(\bar{\tau}k)}$
$\displaystyle +\mskip4mu c_{20}\,\delta_{\rho\bar{\tau}}\mkern1.5mu t^{r}_{k\bar{i}}\mkern1.5mu
d^{abh}\mkern1.5mu f^{crh}\,J^{b}\mkern1.5mu J^{c}\mkern1.5mu J^{(\rho\bar{i})}\mkern1.5mu
\psi^{(\bar{\tau}k)}$
$\displaystyle +\mskip4mu c_{21}\,\delta_{\rho\bar{\tau}}\mkern1.5mu t^{a}_{k\bar{i}}\,\partial
J^{u(1)}\mkern1.5mu J^{(\rho\bar{i})}\mkern1.5mu \psi^{(\bar{\tau}k)}$
$\displaystyle +\mskip4mu c_{22}\,\delta_{\rho\bar{\tau}}\mkern1.5mu t^{a}_{k\bar{i}}\,J^{u(1)}\mkern1.5mu
\partial J^{(\rho\bar{i})}\mkern1.5mu \psi^{(\bar{\tau}k)}$
$\displaystyle +\mskip4mu c_{23}\,\delta_{\rho\bar{\tau}}\mkern1.5mu t^{a}_{k\bar{i}}\,J^{u(1)}\mkern1.5mu
J^{(\rho\bar{i})}\mkern1.5mu \partial \psi^{(\bar{\tau}k)}$
$\displaystyle +\mskip4mu c_{24}\,\delta_{\rho\bar{\tau}}\mkern1.5mu \delta_{\sigma\bar{\nu}}\mkern1.5mu
\delta_{k\bar{i}}\mkern1.5mu t^{a}_{l\bar{g}}\,J^{u(1)}\mkern1.5mu J^{(\rho\bar{i})}\mkern1.5mu
\psi^{(\sigma\bar{g})}\mkern1.5mu \psi^{(\bar{\tau}k)}\mkern1.5mu \psi^{(\bar{\nu}l)}$
$\displaystyle +\mskip4mu c_{25}\,\delta_{\rho\bar{\tau}}\mkern1.5mu \delta_{\sigma\bar{\nu}}\mkern1.5mu
t^{a}_{k\bar{i}}\mkern1.5mu \delta_{l\bar{g}}\,J^{u(1)}\mkern1.5mu J^{(\rho\bar{i})}\mkern1.5mu
\psi^{(\sigma\bar{g})}\mkern1.5mu \psi^{(\bar{\tau}k)}\mkern1.5mu \psi^{(\bar{\nu}l)}$
$\displaystyle +\mskip4mu c_{26}\,\delta_{\rho\bar{\tau}}\mkern1.5mu \delta_{\sigma\bar{\nu}}\mkern1.5mu
t^{b}_{k\bar{i}}\mkern1.5mu t^{c}_{l\bar{g}}\mkern1.5mu d^{abc}\,J^{u(1)}\mkern1.5mu
J^{(\rho\bar{i})}\mkern1.5mu \psi^{(\sigma\bar{g})}\mkern1.5mu \psi^{(\bar{\tau}k)}\mkern1.5mu
\psi^{(\bar{\nu}l)}$
$\displaystyle +\mskip4mu c_{27}\,\delta_{\rho\bar{\tau}}\mkern1.5mu \delta_{\sigma\bar{\nu}}\mkern1.5mu
t^{b}_{k\bar{i}}\mkern1.5mu t^{c}_{l\bar{g}}\mkern1.5mu f^{abc}\,J^{u(1)}\mkern1.5mu
J^{(\rho\bar{i})}\mkern1.5mu \psi^{(\sigma\bar{g})}\mkern1.5mu \psi^{(\bar{\tau}k)}\mkern1.5mu
\psi^{(\bar{\nu}l)}$
$\displaystyle +\mskip4mu c_{28}\,t^{\gamma}_{\rho\bar{\tau}}\mkern1.5mu \delta_{\beta\gamma}\mkern1.5mu
t^{a}_{k\bar{i}}\,\partial J^{\beta}\mkern1.5mu J^{(\rho\bar{i})}\mkern1.5mu \psi^{(\bar{\tau}k)}$
$\displaystyle +\mskip4mu c_{29}\,t^{\gamma}_{\rho\bar{\tau}}\mkern1.5mu \delta_{\beta\gamma}\mkern1.5mu
t^{a}_{k\bar{i}}\,J^{\beta}\mkern1.5mu \partial J^{(\rho\bar{i})}\mkern1.5mu \psi^{(\bar{\tau}k)}$
$\displaystyle +\mskip4mu c_{30}\,t^{\gamma}_{\rho\bar{\tau}}\mkern1.5mu \delta_{\beta\gamma}\mkern1.5mu
t^{a}_{k\bar{i}}\,J^{\beta}\mkern1.5mu J^{(\rho\bar{i})}\mkern1.5mu \partial \psi^{(\bar{\tau}k)}$
$\displaystyle +\mskip4mu c_{31}\,\delta_{\rho\bar{\tau}}\mkern1.5mu t^{\gamma}_{\sigma\bar{\nu}}\mkern1.5mu
\delta_{\beta\gamma}\mkern1.5mu \delta_{k\bar{i}}\mkern1.5mu t^{a}_{l\bar{g}}\,J^{\beta}\mkern1.5mu
J^{(\rho\bar{i})}\mkern1.5mu \psi^{(\sigma\bar{g})}\mkern1.5mu \psi^{(\bar{\tau}k)}\mkern1.5mu
\psi^{(\bar{\nu}l)}$
$\displaystyle +\mskip4mu c_{32}\,\delta_{\rho\bar{\tau}}\mkern1.5mu t^{\gamma}_{\sigma\bar{\nu}}\mkern1.5mu
\delta_{\beta\gamma}\mkern1.5mu t^{a}_{k\bar{i}}\mkern1.5mu \delta_{l\bar{g}}\,J^{\beta}\mkern1.5mu
J^{(\rho\bar{i})}\mkern1.5mu \psi^{(\sigma\bar{g})}\mkern1.5mu \psi^{(\bar{\tau}k)}\mkern1.5mu
\psi^{(\bar{\nu}l)}$
$\displaystyle +\mskip4mu c_{33}\,\delta_{\rho\bar{\tau}}\mkern1.5mu t^{\gamma}_{\sigma\bar{\nu}}\mkern1.5mu
\delta_{\beta\gamma}\mkern1.5mu t^{b}_{k\bar{i}}\mkern1.5mu t^{c}_{l\bar{g}}\mkern1.5mu
d^{abc}\,J^{\beta}\mkern1.5mu J^{(\rho\bar{i})}\mkern1.5mu \psi^{(\sigma\bar{g})}\mkern1.5mu
\psi^{(\bar{\tau}k)}\mkern1.5mu \psi^{(\bar{\nu}l)}$
$\displaystyle +\mskip4mu c_{34}\,\delta_{\rho\bar{\tau}}\mkern1.5mu t^{\gamma}_{\sigma\bar{\nu}}\mkern1.5mu
\delta_{\beta\gamma}\mkern1.5mu t^{b}_{k\bar{i}}\mkern1.5mu t^{c}_{l\bar{g}}\mkern1.5mu
f^{abc}\,J^{\beta}\mkern1.5mu J^{(\rho\bar{i})}\mkern1.5mu \psi^{(\sigma\bar{g})}\mkern1.5mu
\psi^{(\bar{\tau}k)}\mkern1.5mu \psi^{(\bar{\nu}l)}$
$\displaystyle +\mskip4mu c_{35}\,t^{\gamma}_{\rho\bar{\tau}}\mkern1.5mu \delta_{\sigma\bar{\nu}}\mkern1.5mu
\delta_{\beta\gamma}\mkern1.5mu \delta_{k\bar{i}}\mkern1.5mu t^{a}_{l\bar{g}}\,J^{\beta}\mkern1.5mu
J^{(\rho\bar{i})}\mkern1.5mu \psi^{(\sigma\bar{g})}\mkern1.5mu \psi^{(\bar{\tau}k)}\mkern1.5mu
\psi^{(\bar{\nu}l)}$
$\displaystyle +\mskip4mu c_{36}\,t^{\gamma}_{\rho\bar{\tau}}\mkern1.5mu \delta_{\sigma\bar{\nu}}\mkern1.5mu
\delta_{\beta\gamma}\mkern1.5mu t^{a}_{k\bar{i}}\mkern1.5mu \delta_{l\bar{g}}\,J^{\beta}\mkern1.5mu
J^{(\rho\bar{i})}\mkern1.5mu \psi^{(\sigma\bar{g})}\mkern1.5mu \psi^{(\bar{\tau}k)}\mkern1.5mu
\psi^{(\bar{\nu}l)}$
$\displaystyle +\mskip4mu c_{37}\,t^{\gamma}_{\rho\bar{\tau}}\mkern1.5mu \delta_{\sigma\bar{\nu}}\mkern1.5mu
\delta_{\beta\gamma}\mkern1.5mu t^{b}_{k\bar{i}}\mkern1.5mu t^{c}_{l\bar{g}}\mkern1.5mu
d^{abc}\,J^{\beta}\mkern1.5mu J^{(\rho\bar{i})}\mkern1.5mu \psi^{(\sigma\bar{g})}\mkern1.5mu
\psi^{(\bar{\tau}k)}\mkern1.5mu \psi^{(\bar{\nu}l)}$
$\displaystyle +\mskip4mu c_{38}\,t^{\gamma}_{\rho\bar{\tau}}\mkern1.5mu \delta_{\sigma\bar{\nu}}\mkern1.5mu
\delta_{\beta\gamma}\mkern1.5mu t^{b}_{k\bar{i}}\mkern1.5mu t^{c}_{l\bar{g}}\mkern1.5mu
f^{abc}\,J^{\beta}\mkern1.5mu J^{(\rho\bar{i})}\mkern1.5mu \psi^{(\sigma\bar{g})}\mkern1.5mu
\psi^{(\bar{\tau}k)}\mkern1.5mu \psi^{(\bar{\nu}l)}$
$\displaystyle +\mskip4mu c_{39}\,\delta_{\rho\bar{\tau}}\mkern1.5mu \delta_{k\bar{i}}\,\partial
J^{a}\mkern1.5mu J^{(\rho\bar{i})}\mkern1.5mu \psi^{(\bar{\tau}k)}$
$\displaystyle +\mskip4mu c_{40}\,\delta_{\rho\bar{\tau}}\mkern1.5mu t^{c}_{k\bar{i}}\mkern1.5mu
d^{abc}\,\partial J^{b}\mkern1.5mu J^{(\rho\bar{i})}\mkern1.5mu \psi^{(\bar{\tau}k)}$
$\displaystyle +\mskip4mu c_{41}\,\delta_{\rho\bar{\tau}}\mkern1.5mu t^{c}_{k\bar{i}}\mkern1.5mu
f^{abc}\,\partial J^{b}\mkern1.5mu J^{(\rho\bar{i})}\mkern1.5mu \psi^{(\bar{\tau}k)}$
$\displaystyle +\mskip4mu c_{42}\,\delta_{\rho\bar{\tau}}\mkern1.5mu \delta_{k\bar{i}}\,J^{a}\mkern1.5mu
\partial J^{(\rho\bar{i})}\mkern1.5mu \psi^{(\bar{\tau}k)}$
$\displaystyle +\mskip4mu c_{43}\,\delta_{\rho\bar{\tau}}\mkern1.5mu t^{c}_{k\bar{i}}\mkern1.5mu
d^{abc}\,J^{b}\mkern1.5mu \partial J^{(\rho\bar{i})}\mkern1.5mu \psi^{(\bar{\tau}k)}$
$\displaystyle +\mskip4mu c_{44}\,\delta_{\rho\bar{\tau}}\mkern1.5mu t^{c}_{k\bar{i}}\mkern1.5mu
f^{abc}\,J^{b}\mkern1.5mu \partial J^{(\rho\bar{i})}\mkern1.5mu \psi^{(\bar{\tau}k)}$
$\displaystyle +\mskip4mu c_{45}\,\delta_{\rho\bar{\tau}}\mkern1.5mu \delta_{k\bar{i}}\,J^{a}\mkern1.5mu
J^{(\rho\bar{i})}\mkern1.5mu \partial \psi^{(\bar{\tau}k)}$
$\displaystyle +\mskip4mu c_{46}\,\delta_{\rho\bar{\tau}}\mkern1.5mu t^{c}_{k\bar{i}}\mkern1.5mu
d^{abc}\,J^{b}\mkern1.5mu J^{(\rho\bar{i})}\mkern1.5mu \partial \psi^{(\bar{\tau}k)}$
$\displaystyle +\mskip4mu c_{47}\,\delta_{\rho\bar{\tau}}\mkern1.5mu t^{c}_{k\bar{i}}\mkern1.5mu
f^{abc}\,J^{b}\mkern1.5mu J^{(\rho\bar{i})}\mkern1.5mu \partial \psi^{(\bar{\tau}k)}$
$\displaystyle +\mskip4mu c_{48}\,\delta_{\rho\bar{\tau}}\mkern1.5mu \delta_{\sigma\bar{\nu}}\mkern1.5mu
\delta_{k\bar{i}}\mkern1.5mu \delta_{l\bar{g}}\,J^{a}\mkern1.5mu J^{(\rho\bar{i})}\mkern1.5mu
\psi^{(\sigma\bar{g})}\mkern1.5mu \psi^{(\bar{\tau}k)}\mkern1.5mu \psi^{(\bar{\nu}l)}$
$\displaystyle +\mskip4mu c_{49}\,\delta_{\rho\bar{\tau}}\mkern1.5mu \delta_{\sigma\bar{\nu}}\mkern1.5mu
\delta_{k\bar{i}}\mkern1.5mu t^{c}_{l\bar{g}}\mkern1.5mu d^{abc}\,J^{b}\mkern1.5mu
J^{(\rho\bar{i})}\mkern1.5mu \psi^{(\sigma\bar{g})}\mkern1.5mu \psi^{(\bar{\tau}k)}\mkern1.5mu
\psi^{(\bar{\nu}l)}$
$\displaystyle +\mskip4mu c_{50}\,\delta_{\rho\bar{\tau}}\mkern1.5mu \delta_{\sigma\bar{\nu}}\mkern1.5mu
\delta_{k\bar{i}}\mkern1.5mu t^{c}_{l\bar{g}}\mkern1.5mu f^{abc}\,J^{b}\mkern1.5mu
J^{(\rho\bar{i})}\mkern1.5mu \psi^{(\sigma\bar{g})}\mkern1.5mu \psi^{(\bar{\tau}k)}\mkern1.5mu
\psi^{(\bar{\nu}l)}$
$\displaystyle +\mskip4mu c_{51}\,\delta_{\rho\bar{\tau}}\mkern1.5mu \delta_{\sigma\bar{\nu}}\mkern1.5mu
t^{c}_{k\bar{i}}\mkern1.5mu \delta_{l\bar{g}}\mkern1.5mu d^{abc}\,J^{b}\mkern1.5mu
J^{(\rho\bar{i})}\mkern1.5mu \psi^{(\sigma\bar{g})}\mkern1.5mu \psi^{(\bar{\tau}k)}\mkern1.5mu
\psi^{(\bar{\nu}l)}$
$\displaystyle +\mskip4mu c_{52}\,\delta_{\rho\bar{\tau}}\mkern1.5mu \delta_{\sigma\bar{\nu}}\mkern1.5mu
t^{c}_{k\bar{i}}\mkern1.5mu \delta_{l\bar{g}}\mkern1.5mu f^{abc}\,J^{b}\mkern1.5mu
J^{(\rho\bar{i})}\mkern1.5mu \psi^{(\sigma\bar{g})}\mkern1.5mu \psi^{(\bar{\tau}k)}\mkern1.5mu
\psi^{(\bar{\nu}l)}$
$\displaystyle +\mskip4mu c_{53}\,\delta_{\rho\bar{\tau}}\mkern1.5mu \delta_{\sigma\bar{\nu}}\mkern1.5mu
t^{c}_{k\bar{i}}\mkern1.5mu t^{r}_{l\bar{g}}\mkern1.5mu \delta_{cr}\,J^{a}\mkern1.5mu
J^{(\rho\bar{i})}\mkern1.5mu \psi^{(\sigma\bar{g})}\mkern1.5mu \psi^{(\bar{\tau}k)}\mkern1.5mu
\psi^{(\bar{\nu}l)}$
$\displaystyle +\mskip4mu c_{54}\,\delta_{\rho\bar{\tau}}\mkern1.5mu \delta_{\sigma\bar{\nu}}\mkern1.5mu
t^{a}_{k\bar{i}}\mkern1.5mu t^{r}_{l\bar{g}}\mkern1.5mu \delta_{br}\,J^{b}\mkern1.5mu
J^{(\rho\bar{i})}\mkern1.5mu \psi^{(\sigma\bar{g})}\mkern1.5mu \psi^{(\bar{\tau}k)}\mkern1.5mu
\psi^{(\bar{\nu}l)}$
$\displaystyle +\mskip4mu c_{55}\,\delta_{\rho\bar{\tau}}\mkern1.5mu \delta_{\sigma\bar{\nu}}\mkern1.5mu
t^{c}_{k\bar{i}}\mkern1.5mu t^{a}_{l\bar{g}}\mkern1.5mu \delta_{bc}\,J^{b}\mkern1.5mu
J^{(\rho\bar{i})}\mkern1.5mu \psi^{(\sigma\bar{g})}\mkern1.5mu \psi^{(\bar{\tau}k)}\mkern1.5mu
\psi^{(\bar{\nu}l)}$
$\displaystyle +\mskip4mu c_{56}\,\delta_{\rho\bar{\tau}}\mkern1.5mu \delta_{\sigma\bar{\nu}}\mkern1.5mu
t^{c}_{k\bar{i}}\mkern1.5mu t^{r}_{l\bar{g}}\mkern1.5mu d^{abh}\mkern1.5mu d^{crh}\,J^{b}\mkern1.5mu
J^{(\rho\bar{i})}\mkern1.5mu \psi^{(\sigma\bar{g})}\mkern1.5mu \psi^{(\bar{\tau}k)}\mkern1.5mu
\psi^{(\bar{\nu}l)}$
$\displaystyle +\mskip4mu c_{57}\,\delta_{\rho\bar{\tau}}\mkern1.5mu \delta_{\sigma\bar{\nu}}\mkern1.5mu
t^{c}_{k\bar{i}}\mkern1.5mu t^{r}_{l\bar{g}}\mkern1.5mu d^{ach}\mkern1.5mu d^{brh}\,J^{b}\mkern1.5mu
J^{(\rho\bar{i})}\mkern1.5mu \psi^{(\sigma\bar{g})}\mkern1.5mu \psi^{(\bar{\tau}k)}\mkern1.5mu
\psi^{(\bar{\nu}l)}$
$\displaystyle +\mskip4mu c_{58}\,\delta_{\rho\bar{\tau}}\mkern1.5mu \delta_{\sigma\bar{\nu}}\mkern1.5mu
t^{c}_{k\bar{i}}\mkern1.5mu t^{r}_{l\bar{g}}\mkern1.5mu d^{arh}\mkern1.5mu d^{bch}\,J^{b}\mkern1.5mu
J^{(\rho\bar{i})}\mkern1.5mu \psi^{(\sigma\bar{g})}\mkern1.5mu \psi^{(\bar{\tau}k)}\mkern1.5mu
\psi^{(\bar{\nu}l)}$
$\displaystyle +\mskip4mu c_{59}\,\delta_{\rho\bar{\tau}}\mkern1.5mu \delta_{\sigma\bar{\nu}}\mkern1.5mu
t^{c}_{k\bar{i}}\mkern1.5mu t^{r}_{l\bar{g}}\mkern1.5mu d^{abh}\mkern1.5mu f^{crh}\,J^{b}\mkern1.5mu
J^{(\rho\bar{i})}\mkern1.5mu \psi^{(\sigma\bar{g})}\mkern1.5mu \psi^{(\bar{\tau}k)}\mkern1.5mu
\psi^{(\bar{\nu}l)}$
$\displaystyle +\mskip4mu c_{60}\,\delta_{\rho\bar{\tau}}\mkern1.5mu \delta_{\sigma\bar{\nu}}\mkern1.5mu
t^{c}_{k\bar{i}}\mkern1.5mu t^{r}_{l\bar{g}}\mkern1.5mu d^{ach}\mkern1.5mu f^{brh}\,J^{b}\mkern1.5mu
J^{(\rho\bar{i})}\mkern1.5mu \psi^{(\sigma\bar{g})}\mkern1.5mu \psi^{(\bar{\tau}k)}\mkern1.5mu
\psi^{(\bar{\nu}l)}$
$\displaystyle +\mskip4mu c_{61}\,\delta_{\rho\bar{\tau}}\mkern1.5mu \delta_{\sigma\bar{\nu}}\mkern1.5mu
t^{c}_{k\bar{i}}\mkern1.5mu t^{r}_{l\bar{g}}\mkern1.5mu d^{arh}\mkern1.5mu f^{bch}\,J^{b}\mkern1.5mu
J^{(\rho\bar{i})}\mkern1.5mu \psi^{(\sigma\bar{g})}\mkern1.5mu \psi^{(\bar{\tau}k)}\mkern1.5mu
\psi^{(\bar{\nu}l)}$
$\displaystyle +\mskip4mu c_{62}\,\delta_{\rho\bar{\tau}}\mkern1.5mu
t^{a}_{k\bar{i}}\,\partial^{2}J^{(\rho\bar{i})}\mkern1.5mu \psi^{(\bar{\tau}k)}$
$\displaystyle +\mskip4mu c_{63}\,\delta_{\rho\bar{\tau}}\mkern1.5mu t^{a}_{k\bar{i}}\,\partial
J^{(\rho\bar{i})}\mkern1.5mu \partial \psi^{(\bar{\tau}k)}$
$\displaystyle +\mskip4mu c_{64}\,\delta_{\rho\bar{\tau}}\mkern1.5mu \delta_{\sigma\bar{\nu}}\mkern1.5mu
\delta_{k\bar{i}}\mkern1.5mu t^{a}_{l\bar{g}}\,\partial J^{(\rho\bar{i})}\mkern1.5mu
\psi^{(\sigma\bar{g})}\mkern1.5mu \psi^{(\bar{\tau}k)}\mkern1.5mu \psi^{(\bar{\nu}l)}$
$\displaystyle +\mskip4mu c_{65}\,\delta_{\rho\bar{\tau}}\mkern1.5mu \delta_{\sigma\bar{\nu}}\mkern1.5mu
t^{a}_{k\bar{i}}\mkern1.5mu \delta_{l\bar{g}}\,\partial J^{(\rho\bar{i})}\mkern1.5mu
\psi^{(\sigma\bar{g})}\mkern1.5mu \psi^{(\bar{\tau}k)}\mkern1.5mu \psi^{(\bar{\nu}l)}$
$\displaystyle +\mskip4mu c_{66}\,\delta_{\rho\bar{\tau}}\mkern1.5mu \delta_{\sigma\bar{\nu}}\mkern1.5mu
t^{b}_{k\bar{i}}\mkern1.5mu t^{c}_{l\bar{g}}\mkern1.5mu d^{abc}\,\partial J^{(\rho\bar{i})}\mkern1.5mu
\psi^{(\sigma\bar{g})}\mkern1.5mu \psi^{(\bar{\tau}k)}\mkern1.5mu \psi^{(\bar{\nu}l)}$
$\displaystyle +\mskip4mu c_{67}\,\delta_{\rho\bar{\tau}}\mkern1.5mu \delta_{\sigma\bar{\nu}}\mkern1.5mu
t^{b}_{k\bar{i}}\mkern1.5mu t^{c}_{l\bar{g}}\mkern1.5mu f^{abc}\,\partial J^{(\rho\bar{i})}\mkern1.5mu
\psi^{(\sigma\bar{g})}\mkern1.5mu \psi^{(\bar{\tau}k)}\mkern1.5mu \psi^{(\bar{\nu}l)}$
$\displaystyle +\mskip4mu c_{68}\,\delta_{\rho\bar{\tau}}\mkern1.5mu
t^{a}_{k\bar{i}}\,J^{(\rho\bar{i})}\mkern1.5mu \partial^{2}\psi^{(\bar{\tau}k)}$
$\displaystyle +\mskip4mu c_{69}\,\delta_{\rho\bar{\tau}}\mkern1.5mu \delta_{\sigma\bar{\nu}}\mkern1.5mu
t^{b}_{k\bar{i}}\mkern1.5mu t^{c}_{l\bar{g}}\mkern1.5mu f^{abc}\,J^{(\rho\bar{i})}\mkern1.5mu \partial
\psi^{(\sigma\bar{g})}\mkern1.5mu \psi^{(\bar{\tau}k)}\mkern1.5mu \psi^{(\bar{\nu}l)}$
$\displaystyle +\mskip4mu c_{70}\,\delta_{\rho\bar{\tau}}\mkern1.5mu \delta_{\sigma\bar{\nu}}\mkern1.5mu
\delta_{k\bar{i}}\mkern1.5mu t^{a}_{l\bar{g}}\,J^{(\rho\bar{i})}\mkern1.5mu
\psi^{(\sigma\bar{g})}\mkern1.5mu \psi^{(\bar{\tau}k)}\mkern1.5mu \partial \psi^{(\bar{\nu}l)}$
$\displaystyle +\mskip4mu c_{71}\,\delta_{\rho\bar{\tau}}\mkern1.5mu \delta_{\sigma\bar{\nu}}\mkern1.5mu
t^{a}_{k\bar{i}}\mkern1.5mu \delta_{l\bar{g}}\,J^{(\rho\bar{i})}\mkern1.5mu
\psi^{(\sigma\bar{g})}\mkern1.5mu \psi^{(\bar{\tau}k)}\mkern1.5mu \partial \psi^{(\bar{\nu}l)}$
$\displaystyle +\mskip4mu c_{72}\,\delta_{\rho\bar{\tau}}\mkern1.5mu \delta_{\sigma\bar{\nu}}\mkern1.5mu
t^{b}_{k\bar{i}}\mkern1.5mu t^{c}_{l\bar{g}}\mkern1.5mu d^{abc}\,J^{(\rho\bar{i})}\mkern1.5mu
\psi^{(\sigma\bar{g})}\mkern1.5mu \psi^{(\bar{\tau}k)}\mkern1.5mu \partial \psi^{(\bar{\nu}l)}$
$\displaystyle +\mskip4mu c_{73}\,\delta_{\rho\bar{\tau}}\mkern1.5mu \delta_{\sigma\bar{\nu}}\mkern1.5mu
t^{b}_{k\bar{i}}\mkern1.5mu t^{c}_{l\bar{g}}\mkern1.5mu f^{abc}\,J^{(\rho\bar{i})}\mkern1.5mu
\psi^{(\sigma\bar{g})}\mkern1.5mu \psi^{(\bar{\tau}k)}\mkern1.5mu \partial \psi^{(\bar{\nu}l)}$
$\displaystyle +\mskip4mu c_{74}\,t^{\beta}_{\rho\bar{\tau}}\mkern1.5mu
t^{\gamma}_{\sigma\bar{\nu}}\mkern1.5mu \delta_{\beta\gamma}\mkern1.5mu \delta_{k\bar{i}}\mkern1.5mu
t^{a}_{l\bar{g}}\,J^{(\rho\bar{i})}\mkern1.5mu \psi^{(\sigma\bar{g})}\mkern1.5mu
\psi^{(\bar{\tau}k)}\mkern1.5mu \partial \psi^{(\bar{\nu}l)}$
$\displaystyle +\mskip4mu c_{75}\,t^{\beta}_{\rho\bar{\tau}}\mkern1.5mu
t^{\gamma}_{\sigma\bar{\nu}}\mkern1.5mu \delta_{\beta\gamma}\mkern1.5mu t^{a}_{k\bar{i}}\mkern1.5mu
\delta_{l\bar{g}}\,J^{(\rho\bar{i})}\mkern1.5mu \psi^{(\sigma\bar{g})}\mkern1.5mu
\psi^{(\bar{\tau}k)}\mkern1.5mu \partial \psi^{(\bar{\nu}l)}$
$\displaystyle +\mskip4mu c_{76}\,t^{\beta}_{\rho\bar{\tau}}\mkern1.5mu
t^{\gamma}_{\sigma\bar{\nu}}\mkern1.5mu \delta_{\beta\gamma}\mkern1.5mu t^{b}_{k\bar{i}}\mkern1.5mu
t^{c}_{l\bar{g}}\mkern1.5mu d^{abc}\,J^{(\rho\bar{i})}\mkern1.5mu \psi^{(\sigma\bar{g})}\mkern1.5mu
\psi^{(\bar{\tau}k)}\mkern1.5mu \partial \psi^{(\bar{\nu}l)}\,.$\appendeqnum{eq:op_Gp72_a}\par}

  %%%%%%%%%%%%%%%%%%%%%%%%%%%%%%%%%%%%%%%%%%%%%%%%%%%%%%
\subsection{\texorpdfstring{ The next other spin-$\protect\frac{7}{2}$ current}{Spin-7/2 Nonsinglet Current G-(7/2),a(w) with Coefficients c1,
  ..., c76}}
\label{app:Gm72a}
%%%%%%%%%%%%%%%%%%%%%%%%%%%%%%%%%%%%%%%%%%%%%%%%%%%%%%%%%%%%%%%

We present  the other spin-$\frac{7}{2}$ current which 
can be described by

{\small\raggedright\spaceskip=0.36em\relax\xspaceskip=0.36em\relax\setlength{\lineskiplimit}{2.6pt}\setlength{\lineskip}{3.8pt}\binoppenalty=10000\relpenalty=10000%
\startopeq{G^{-(\frac{7}{2}),a}(w)} c_{1}\,\delta_{\rho\bar{\tau}}\mkern1.5mu
t^{a}_{k\bar{i}}\,J^{u(1)}\mkern1.5mu J^{u(1)}\mkern1.5mu J^{(\bar{\tau}k)}\mkern1.5mu \psi^{(\rho\bar{i})}$
$\displaystyle +\mskip4mu c_{2}\,t^{\gamma}_{\rho\bar{\tau}}\mkern1.5mu \delta_{\beta\gamma}\mkern1.5mu
t^{a}_{k\bar{i}}\,J^{u(1)}\mkern1.5mu J^{\beta}\mkern1.5mu J^{(\bar{\tau}k)}\mkern1.5mu
\psi^{(\rho\bar{i})}$
$\displaystyle +\mskip4mu c_{3}\,\delta_{\rho\bar{\tau}}\mkern1.5mu \delta_{k\bar{i}}\,J^{u(1)}\mkern1.5mu
J^{a}\mkern1.5mu J^{(\bar{\tau}k)}\mkern1.5mu \psi^{(\rho\bar{i})}$
$\displaystyle +\mskip4mu c_{4}\,\delta_{\rho\bar{\tau}}\mkern1.5mu t^{c}_{k\bar{i}}\mkern1.5mu
d^{abc}\,J^{u(1)}\mkern1.5mu J^{b}\mkern1.5mu J^{(\bar{\tau}k)}\mkern1.5mu \psi^{(\rho\bar{i})}$
$\displaystyle +\mskip4mu c_{5}\,\delta_{\rho\bar{\tau}}\mkern1.5mu t^{c}_{k\bar{i}}\mkern1.5mu
f^{abc}\,J^{u(1)}\mkern1.5mu J^{b}\mkern1.5mu J^{(\bar{\tau}k)}\mkern1.5mu \psi^{(\rho\bar{i})}$
$\displaystyle +\mskip4mu c_{6}\,\delta_{\rho\bar{\tau}}\mkern1.5mu \delta_{\sigma\bar{\nu}}\mkern1.5mu
\delta_{k\bar{i}}\mkern1.5mu t^{a}_{l\bar{g}}\,J^{(\rho\bar{i})}\mkern1.5mu J^{(\bar{\tau}k)}\mkern1.5mu
J^{(\bar{\nu}l)}\mkern1.5mu \psi^{(\sigma\bar{g})}$
$\displaystyle +\mskip4mu c_{7}\,\delta_{\rho\bar{\tau}}\mkern1.5mu \delta_{\sigma\bar{\nu}}\mkern1.5mu
t^{a}_{k\bar{i}}\mkern1.5mu \delta_{l\bar{g}}\,J^{(\rho\bar{i})}\mkern1.5mu J^{(\bar{\tau}k)}\mkern1.5mu
J^{(\bar{\nu}l)}\mkern1.5mu \psi^{(\sigma\bar{g})}$
$\displaystyle +\mskip4mu c_{8}\,\delta_{\rho\bar{\tau}}\mkern1.5mu \delta_{\sigma\bar{\nu}}\mkern1.5mu
t^{b}_{k\bar{i}}\mkern1.5mu t^{c}_{l\bar{g}}\mkern1.5mu d^{abc}\,J^{(\rho\bar{i})}\mkern1.5mu
J^{(\bar{\tau}k)}\mkern1.5mu J^{(\bar{\nu}l)}\mkern1.5mu \psi^{(\sigma\bar{g})}$
$\displaystyle +\mskip4mu c_{9}\,\delta_{\rho\bar{\tau}}\mkern1.5mu \delta_{\sigma\bar{\nu}}\mkern1.5mu
t^{b}_{k\bar{i}}\mkern1.5mu t^{c}_{l\bar{g}}\mkern1.5mu f^{abc}\,J^{(\rho\bar{i})}\mkern1.5mu
J^{(\bar{\tau}k)}\mkern1.5mu J^{(\bar{\nu}l)}\mkern1.5mu \psi^{(\sigma\bar{g})}$
$\displaystyle +\mskip4mu c_{10}\,\delta_{\rho\bar{\tau}}\mkern1.5mu \delta_{\beta\gamma}\mkern1.5mu
t^{a}_{k\bar{i}}\,J^{\beta}\mkern1.5mu J^{\gamma}\mkern1.5mu J^{(\bar{\tau}k)}\mkern1.5mu
\psi^{(\rho\bar{i})}$
$\displaystyle +\mskip4mu c_{11}\,t^{\delta}_{\rho\bar{\tau}}\mkern1.5mu d^{\beta\gamma\delta}\mkern1.5mu
t^{a}_{k\bar{i}}\,J^{\beta}\mkern1.5mu J^{\gamma}\mkern1.5mu J^{(\bar{\tau}k)}\mkern1.5mu
\psi^{(\rho\bar{i})}$
$\displaystyle +\mskip4mu c_{12}\,t^{\gamma}_{\rho\bar{\tau}}\mkern1.5mu \delta_{\beta\gamma}\mkern1.5mu
\delta_{k\bar{i}}\,J^{\beta}\mkern1.5mu J^{a}\mkern1.5mu J^{(\bar{\tau}k)}\mkern1.5mu \psi^{(\rho\bar{i})}$
$\displaystyle +\mskip4mu c_{13}\,t^{\gamma}_{\rho\bar{\tau}}\mkern1.5mu \delta_{\beta\gamma}\mkern1.5mu
t^{c}_{k\bar{i}}\mkern1.5mu d^{abc}\,J^{\beta}\mkern1.5mu J^{b}\mkern1.5mu J^{(\bar{\tau}k)}\mkern1.5mu
\psi^{(\rho\bar{i})}$
$\displaystyle +\mskip4mu c_{14}\,t^{\gamma}_{\rho\bar{\tau}}\mkern1.5mu \delta_{\beta\gamma}\mkern1.5mu
t^{c}_{k\bar{i}}\mkern1.5mu f^{abc}\,J^{\beta}\mkern1.5mu J^{b}\mkern1.5mu J^{(\bar{\tau}k)}\mkern1.5mu
\psi^{(\rho\bar{i})}$
$\displaystyle +\mskip4mu c_{15}\,\delta_{\rho\bar{\tau}}\mkern1.5mu \delta_{k\bar{i}}\mkern1.5mu
d^{abc}\,J^{b}\mkern1.5mu J^{c}\mkern1.5mu J^{(\bar{\tau}k)}\mkern1.5mu \psi^{(\rho\bar{i})}$
$\displaystyle +\mskip4mu c_{16}\,\delta_{\rho\bar{\tau}}\mkern1.5mu t^{r}_{k\bar{i}}\mkern1.5mu
\delta_{cr}\,J^{a}\mkern1.5mu J^{c}\mkern1.5mu J^{(\bar{\tau}k)}\mkern1.5mu \psi^{(\rho\bar{i})}$
$\displaystyle +\mskip4mu c_{17}\,\delta_{\rho\bar{\tau}}\mkern1.5mu t^{a}_{k\bar{i}}\mkern1.5mu
\delta_{bc}\,J^{b}\mkern1.5mu J^{c}\mkern1.5mu J^{(\bar{\tau}k)}\mkern1.5mu \psi^{(\rho\bar{i})}$
$\displaystyle +\mskip4mu c_{18}\,\delta_{\rho\bar{\tau}}\mkern1.5mu t^{r}_{k\bar{i}}\mkern1.5mu
d^{abh}\mkern1.5mu d^{crh}\,J^{b}\mkern1.5mu J^{c}\mkern1.5mu J^{(\bar{\tau}k)}\mkern1.5mu
\psi^{(\rho\bar{i})}$
$\displaystyle +\mskip4mu c_{19}\,\delta_{\rho\bar{\tau}}\mkern1.5mu t^{r}_{k\bar{i}}\mkern1.5mu
d^{arh}\mkern1.5mu d^{bch}\,J^{b}\mkern1.5mu J^{c}\mkern1.5mu J^{(\bar{\tau}k)}\mkern1.5mu
\psi^{(\rho\bar{i})}$
$\displaystyle +\mskip4mu c_{20}\,\delta_{\rho\bar{\tau}}\mkern1.5mu t^{r}_{k\bar{i}}\mkern1.5mu
d^{abh}\mkern1.5mu f^{crh}\,J^{b}\mkern1.5mu J^{c}\mkern1.5mu J^{(\bar{\tau}k)}\mkern1.5mu
\psi^{(\rho\bar{i})}$
$\displaystyle +\mskip4mu c_{21}\,\delta_{\rho\bar{\tau}}\mkern1.5mu t^{a}_{k\bar{i}}\,\partial
J^{u(1)}\mkern1.5mu J^{(\bar{\tau}k)}\mkern1.5mu \psi^{(\rho\bar{i})}$
$\displaystyle +\mskip4mu c_{22}\,\delta_{\rho\bar{\tau}}\mkern1.5mu t^{a}_{k\bar{i}}\,J^{u(1)}\mkern1.5mu
\partial J^{(\bar{\tau}k)}\mkern1.5mu \psi^{(\rho\bar{i})}$
$\displaystyle +\mskip4mu c_{23}\,\delta_{\rho\bar{\tau}}\mkern1.5mu t^{a}_{k\bar{i}}\,J^{u(1)}\mkern1.5mu
J^{(\bar{\tau}k)}\mkern1.5mu \partial \psi^{(\rho\bar{i})}$
$\displaystyle +\mskip4mu c_{24}\,\delta_{\rho\bar{\tau}}\mkern1.5mu \delta_{\sigma\bar{\nu}}\mkern1.5mu
\delta_{k\bar{i}}\mkern1.5mu t^{a}_{l\bar{g}}\,J^{u(1)}\mkern1.5mu J^{(\bar{\tau}k)}\mkern1.5mu
\psi^{(\rho\bar{i})}\mkern1.5mu \psi^{(\sigma\bar{g})}\mkern1.5mu \psi^{(\bar{\nu}l)}$
$\displaystyle +\mskip4mu c_{25}\,\delta_{\rho\bar{\tau}}\mkern1.5mu \delta_{\sigma\bar{\nu}}\mkern1.5mu
t^{a}_{k\bar{i}}\mkern1.5mu \delta_{l\bar{g}}\,J^{u(1)}\mkern1.5mu J^{(\bar{\tau}k)}\mkern1.5mu
\psi^{(\rho\bar{i})}\mkern1.5mu \psi^{(\sigma\bar{g})}\mkern1.5mu \psi^{(\bar{\nu}l)}$
$\displaystyle +\mskip4mu c_{26}\,\delta_{\rho\bar{\tau}}\mkern1.5mu \delta_{\sigma\bar{\nu}}\mkern1.5mu
t^{b}_{k\bar{i}}\mkern1.5mu t^{c}_{l\bar{g}}\mkern1.5mu d^{abc}\,J^{u(1)}\mkern1.5mu
J^{(\bar{\tau}k)}\mkern1.5mu \psi^{(\rho\bar{i})}\mkern1.5mu \psi^{(\sigma\bar{g})}\mkern1.5mu
\psi^{(\bar{\nu}l)}$
$\displaystyle +\mskip4mu c_{27}\,\delta_{\rho\bar{\tau}}\mkern1.5mu \delta_{\sigma\bar{\nu}}\mkern1.5mu
t^{b}_{k\bar{i}}\mkern1.5mu t^{c}_{l\bar{g}}\mkern1.5mu f^{abc}\,J^{u(1)}\mkern1.5mu
J^{(\bar{\tau}k)}\mkern1.5mu \psi^{(\rho\bar{i})}\mkern1.5mu \psi^{(\sigma\bar{g})}\mkern1.5mu
\psi^{(\bar{\nu}l)}$
$\displaystyle +\mskip4mu c_{28}\,t^{\gamma}_{\rho\bar{\tau}}\mkern1.5mu \delta_{\beta\gamma}\mkern1.5mu
t^{a}_{k\bar{i}}\,\partial J^{\beta}\mkern1.5mu J^{(\bar{\tau}k)}\mkern1.5mu \psi^{(\rho\bar{i})}$
$\displaystyle +\mskip4mu c_{29}\,t^{\gamma}_{\rho\bar{\tau}}\mkern1.5mu \delta_{\beta\gamma}\mkern1.5mu
t^{a}_{k\bar{i}}\,J^{\beta}\mkern1.5mu \partial J^{(\bar{\tau}k)}\mkern1.5mu \psi^{(\rho\bar{i})}$
$\displaystyle +\mskip4mu c_{30}\,t^{\gamma}_{\rho\bar{\tau}}\mkern1.5mu \delta_{\beta\gamma}\mkern1.5mu
t^{a}_{k\bar{i}}\,J^{\beta}\mkern1.5mu J^{(\bar{\tau}k)}\mkern1.5mu \partial \psi^{(\rho\bar{i})}$
$\displaystyle +\mskip4mu c_{31}\,\delta_{\rho\bar{\tau}}\mkern1.5mu t^{\gamma}_{\sigma\bar{\nu}}\mkern1.5mu
\delta_{\beta\gamma}\mkern1.5mu \delta_{k\bar{i}}\mkern1.5mu t^{a}_{l\bar{g}}\,J^{\beta}\mkern1.5mu
J^{(\bar{\tau}k)}\mkern1.5mu \psi^{(\rho\bar{i})}\mkern1.5mu \psi^{(\sigma\bar{g})}\mkern1.5mu
\psi^{(\bar{\nu}l)}$
$\displaystyle +\mskip4mu c_{32}\,\delta_{\rho\bar{\tau}}\mkern1.5mu t^{\gamma}_{\sigma\bar{\nu}}\mkern1.5mu
\delta_{\beta\gamma}\mkern1.5mu t^{a}_{k\bar{i}}\mkern1.5mu \delta_{l\bar{g}}\,J^{\beta}\mkern1.5mu
J^{(\bar{\tau}k)}\mkern1.5mu \psi^{(\rho\bar{i})}\mkern1.5mu \psi^{(\sigma\bar{g})}\mkern1.5mu
\psi^{(\bar{\nu}l)}$
$\displaystyle +\mskip4mu c_{33}\,\delta_{\rho\bar{\tau}}\mkern1.5mu t^{\gamma}_{\sigma\bar{\nu}}\mkern1.5mu
\delta_{\beta\gamma}\mkern1.5mu t^{b}_{k\bar{i}}\mkern1.5mu t^{c}_{l\bar{g}}\mkern1.5mu
d^{abc}\,J^{\beta}\mkern1.5mu J^{(\bar{\tau}k)}\mkern1.5mu \psi^{(\rho\bar{i})}\mkern1.5mu
\psi^{(\sigma\bar{g})}\mkern1.5mu \psi^{(\bar{\nu}l)}$
$\displaystyle +\mskip4mu c_{34}\,\delta_{\rho\bar{\tau}}\mkern1.5mu t^{\gamma}_{\sigma\bar{\nu}}\mkern1.5mu
\delta_{\beta\gamma}\mkern1.5mu t^{b}_{k\bar{i}}\mkern1.5mu t^{c}_{l\bar{g}}\mkern1.5mu
f^{abc}\,J^{\beta}\mkern1.5mu J^{(\bar{\tau}k)}\mkern1.5mu \psi^{(\rho\bar{i})}\mkern1.5mu
\psi^{(\sigma\bar{g})}\mkern1.5mu \psi^{(\bar{\nu}l)}$
$\displaystyle +\mskip4mu c_{35}\,t^{\gamma}_{\rho\bar{\tau}}\mkern1.5mu \delta_{\sigma\bar{\nu}}\mkern1.5mu
\delta_{\beta\gamma}\mkern1.5mu \delta_{k\bar{i}}\mkern1.5mu t^{a}_{l\bar{g}}\,J^{\beta}\mkern1.5mu
J^{(\bar{\tau}k)}\mkern1.5mu \psi^{(\rho\bar{i})}\mkern1.5mu \psi^{(\sigma\bar{g})}\mkern1.5mu
\psi^{(\bar{\nu}l)}$
$\displaystyle +\mskip4mu c_{36}\,t^{\gamma}_{\rho\bar{\tau}}\mkern1.5mu \delta_{\sigma\bar{\nu}}\mkern1.5mu
\delta_{\beta\gamma}\mkern1.5mu t^{a}_{k\bar{i}}\mkern1.5mu \delta_{l\bar{g}}\,J^{\beta}\mkern1.5mu
J^{(\bar{\tau}k)}\mkern1.5mu \psi^{(\rho\bar{i})}\mkern1.5mu \psi^{(\sigma\bar{g})}\mkern1.5mu
\psi^{(\bar{\nu}l)}$
$\displaystyle +\mskip4mu c_{37}\,t^{\gamma}_{\rho\bar{\tau}}\mkern1.5mu \delta_{\sigma\bar{\nu}}\mkern1.5mu
\delta_{\beta\gamma}\mkern1.5mu t^{b}_{k\bar{i}}\mkern1.5mu t^{c}_{l\bar{g}}\mkern1.5mu
d^{abc}\,J^{\beta}\mkern1.5mu J^{(\bar{\tau}k)}\mkern1.5mu \psi^{(\rho\bar{i})}\mkern1.5mu
\psi^{(\sigma\bar{g})}\mkern1.5mu \psi^{(\bar{\nu}l)}$
$\displaystyle +\mskip4mu c_{38}\,t^{\gamma}_{\rho\bar{\tau}}\mkern1.5mu \delta_{\sigma\bar{\nu}}\mkern1.5mu
\delta_{\beta\gamma}\mkern1.5mu t^{b}_{k\bar{i}}\mkern1.5mu t^{c}_{l\bar{g}}\mkern1.5mu
f^{abc}\,J^{\beta}\mkern1.5mu J^{(\bar{\tau}k)}\mkern1.5mu \psi^{(\rho\bar{i})}\mkern1.5mu
\psi^{(\sigma\bar{g})}\mkern1.5mu \psi^{(\bar{\nu}l)}$
$\displaystyle +\mskip4mu c_{39}\,\delta_{\rho\bar{\tau}}\mkern1.5mu \delta_{k\bar{i}}\,\partial
J^{a}\mkern1.5mu J^{(\bar{\tau}k)}\mkern1.5mu \psi^{(\rho\bar{i})}$
$\displaystyle +\mskip4mu c_{40}\,\delta_{\rho\bar{\tau}}\mkern1.5mu t^{c}_{k\bar{i}}\mkern1.5mu
d^{abc}\,\partial J^{b}\mkern1.5mu J^{(\bar{\tau}k)}\mkern1.5mu \psi^{(\rho\bar{i})}$
$\displaystyle +\mskip4mu c_{41}\,\delta_{\rho\bar{\tau}}\mkern1.5mu t^{c}_{k\bar{i}}\mkern1.5mu
f^{abc}\,\partial J^{b}\mkern1.5mu J^{(\bar{\tau}k)}\mkern1.5mu \psi^{(\rho\bar{i})}$
$\displaystyle +\mskip4mu c_{42}\,\delta_{\rho\bar{\tau}}\mkern1.5mu \delta_{k\bar{i}}\,J^{a}\mkern1.5mu
\partial J^{(\bar{\tau}k)}\mkern1.5mu \psi^{(\rho\bar{i})}$
$\displaystyle +\mskip4mu c_{43}\,\delta_{\rho\bar{\tau}}\mkern1.5mu t^{c}_{k\bar{i}}\mkern1.5mu
d^{abc}\,J^{b}\mkern1.5mu \partial J^{(\bar{\tau}k)}\mkern1.5mu \psi^{(\rho\bar{i})}$
$\displaystyle +\mskip4mu c_{44}\,\delta_{\rho\bar{\tau}}\mkern1.5mu t^{c}_{k\bar{i}}\mkern1.5mu
f^{abc}\,J^{b}\mkern1.5mu \partial J^{(\bar{\tau}k)}\mkern1.5mu \psi^{(\rho\bar{i})}$
$\displaystyle +\mskip4mu c_{45}\,\delta_{\rho\bar{\tau}}\mkern1.5mu \delta_{k\bar{i}}\,J^{a}\mkern1.5mu
J^{(\bar{\tau}k)}\mkern1.5mu \partial \psi^{(\rho\bar{i})}$
$\displaystyle +\mskip4mu c_{46}\,\delta_{\rho\bar{\tau}}\mkern1.5mu t^{c}_{k\bar{i}}\mkern1.5mu
d^{abc}\,J^{b}\mkern1.5mu J^{(\bar{\tau}k)}\mkern1.5mu \partial \psi^{(\rho\bar{i})}$
$\displaystyle +\mskip4mu c_{47}\,\delta_{\rho\bar{\tau}}\mkern1.5mu t^{c}_{k\bar{i}}\mkern1.5mu
f^{abc}\,J^{b}\mkern1.5mu J^{(\bar{\tau}k)}\mkern1.5mu \partial \psi^{(\rho\bar{i})}$
$\displaystyle +\mskip4mu c_{48}\,\delta_{\rho\bar{\tau}}\mkern1.5mu \delta_{\sigma\bar{\nu}}\mkern1.5mu
\delta_{k\bar{i}}\mkern1.5mu \delta_{l\bar{g}}\,J^{a}\mkern1.5mu J^{(\bar{\tau}k)}\mkern1.5mu
\psi^{(\rho\bar{i})}\mkern1.5mu \psi^{(\sigma\bar{g})}\mkern1.5mu \psi^{(\bar{\nu}l)}$
$\displaystyle +\mskip4mu c_{49}\,\delta_{\rho\bar{\tau}}\mkern1.5mu \delta_{\sigma\bar{\nu}}\mkern1.5mu
\delta_{k\bar{i}}\mkern1.5mu t^{c}_{l\bar{g}}\mkern1.5mu d^{abc}\,J^{b}\mkern1.5mu
J^{(\bar{\tau}k)}\mkern1.5mu \psi^{(\rho\bar{i})}\mkern1.5mu \psi^{(\sigma\bar{g})}\mkern1.5mu
\psi^{(\bar{\nu}l)}$
$\displaystyle +\mskip4mu c_{50}\,\delta_{\rho\bar{\tau}}\mkern1.5mu \delta_{\sigma\bar{\nu}}\mkern1.5mu
\delta_{k\bar{i}}\mkern1.5mu t^{c}_{l\bar{g}}\mkern1.5mu f^{abc}\,J^{b}\mkern1.5mu
J^{(\bar{\tau}k)}\mkern1.5mu \psi^{(\rho\bar{i})}\mkern1.5mu \psi^{(\sigma\bar{g})}\mkern1.5mu
\psi^{(\bar{\nu}l)}$
$\displaystyle +\mskip4mu c_{51}\,\delta_{\rho\bar{\tau}}\mkern1.5mu \delta_{\sigma\bar{\nu}}\mkern1.5mu
t^{c}_{k\bar{i}}\mkern1.5mu \delta_{l\bar{g}}\mkern1.5mu d^{abc}\,J^{b}\mkern1.5mu
J^{(\bar{\tau}k)}\mkern1.5mu \psi^{(\rho\bar{i})}\mkern1.5mu \psi^{(\sigma\bar{g})}\mkern1.5mu
\psi^{(\bar{\nu}l)}$
$\displaystyle +\mskip4mu c_{52}\,\delta_{\rho\bar{\tau}}\mkern1.5mu \delta_{\sigma\bar{\nu}}\mkern1.5mu
t^{c}_{k\bar{i}}\mkern1.5mu \delta_{l\bar{g}}\mkern1.5mu f^{abc}\,J^{b}\mkern1.5mu
J^{(\bar{\tau}k)}\mkern1.5mu \psi^{(\rho\bar{i})}\mkern1.5mu \psi^{(\sigma\bar{g})}\mkern1.5mu
\psi^{(\bar{\nu}l)}$
$\displaystyle +\mskip4mu c_{53}\,\delta_{\rho\bar{\tau}}\mkern1.5mu \delta_{\sigma\bar{\nu}}\mkern1.5mu
t^{c}_{k\bar{i}}\mkern1.5mu t^{r}_{l\bar{g}}\mkern1.5mu \delta_{cr}\,J^{a}\mkern1.5mu
J^{(\bar{\tau}k)}\mkern1.5mu \psi^{(\rho\bar{i})}\mkern1.5mu \psi^{(\sigma\bar{g})}\mkern1.5mu
\psi^{(\bar{\nu}l)}$
$\displaystyle +\mskip4mu c_{54}\,\delta_{\rho\bar{\tau}}\mkern1.5mu \delta_{\sigma\bar{\nu}}\mkern1.5mu
t^{a}_{k\bar{i}}\mkern1.5mu t^{r}_{l\bar{g}}\mkern1.5mu \delta_{br}\,J^{b}\mkern1.5mu
J^{(\bar{\tau}k)}\mkern1.5mu \psi^{(\rho\bar{i})}\mkern1.5mu \psi^{(\sigma\bar{g})}\mkern1.5mu
\psi^{(\bar{\nu}l)}$
$\displaystyle +\mskip4mu c_{55}\,\delta_{\rho\bar{\tau}}\mkern1.5mu \delta_{\sigma\bar{\nu}}\mkern1.5mu
t^{c}_{k\bar{i}}\mkern1.5mu t^{a}_{l\bar{g}}\mkern1.5mu \delta_{bc}\,J^{b}\mkern1.5mu
J^{(\bar{\tau}k)}\mkern1.5mu \psi^{(\rho\bar{i})}\mkern1.5mu \psi^{(\sigma\bar{g})}\mkern1.5mu
\psi^{(\bar{\nu}l)}$
$\displaystyle +\mskip4mu c_{56}\,\delta_{\rho\bar{\tau}}\mkern1.5mu \delta_{\sigma\bar{\nu}}\mkern1.5mu
t^{c}_{k\bar{i}}\mkern1.5mu t^{r}_{l\bar{g}}\mkern1.5mu d^{abh}\mkern1.5mu d^{crh}\,J^{b}\mkern1.5mu
J^{(\bar{\tau}k)}\mkern1.5mu \psi^{(\rho\bar{i})}\mkern1.5mu \psi^{(\sigma\bar{g})}\mkern1.5mu
\psi^{(\bar{\nu}l)}$
$\displaystyle +\mskip4mu c_{57}\,\delta_{\rho\bar{\tau}}\mkern1.5mu \delta_{\sigma\bar{\nu}}\mkern1.5mu
t^{c}_{k\bar{i}}\mkern1.5mu t^{r}_{l\bar{g}}\mkern1.5mu d^{ach}\mkern1.5mu d^{brh}\,J^{b}\mkern1.5mu
J^{(\bar{\tau}k)}\mkern1.5mu \psi^{(\rho\bar{i})}\mkern1.5mu \psi^{(\sigma\bar{g})}\mkern1.5mu
\psi^{(\bar{\nu}l)}$
$\displaystyle +\mskip4mu c_{58}\,\delta_{\rho\bar{\tau}}\mkern1.5mu \delta_{\sigma\bar{\nu}}\mkern1.5mu
t^{c}_{k\bar{i}}\mkern1.5mu t^{r}_{l\bar{g}}\mkern1.5mu d^{arh}\mkern1.5mu d^{bch}\,J^{b}\mkern1.5mu
J^{(\bar{\tau}k)}\mkern1.5mu \psi^{(\rho\bar{i})}\mkern1.5mu \psi^{(\sigma\bar{g})}\mkern1.5mu
\psi^{(\bar{\nu}l)}$
$\displaystyle +\mskip4mu c_{59}\,\delta_{\rho\bar{\tau}}\mkern1.5mu \delta_{\sigma\bar{\nu}}\mkern1.5mu
t^{c}_{k\bar{i}}\mkern1.5mu t^{r}_{l\bar{g}}\mkern1.5mu d^{abh}\mkern1.5mu f^{crh}\,J^{b}\mkern1.5mu
J^{(\bar{\tau}k)}\mkern1.5mu \psi^{(\rho\bar{i})}\mkern1.5mu \psi^{(\sigma\bar{g})}\mkern1.5mu
\psi^{(\bar{\nu}l)}$
$\displaystyle +\mskip4mu c_{60}\,\delta_{\rho\bar{\tau}}\mkern1.5mu \delta_{\sigma\bar{\nu}}\mkern1.5mu
t^{c}_{k\bar{i}}\mkern1.5mu t^{r}_{l\bar{g}}\mkern1.5mu d^{ach}\mkern1.5mu f^{brh}\,J^{b}\mkern1.5mu
J^{(\bar{\tau}k)}\mkern1.5mu \psi^{(\rho\bar{i})}\mkern1.5mu \psi^{(\sigma\bar{g})}\mkern1.5mu
\psi^{(\bar{\nu}l)}$
$\displaystyle +\mskip4mu c_{61}\,\delta_{\rho\bar{\tau}}\mkern1.5mu \delta_{\sigma\bar{\nu}}\mkern1.5mu
t^{c}_{k\bar{i}}\mkern1.5mu t^{r}_{l\bar{g}}\mkern1.5mu d^{arh}\mkern1.5mu f^{bch}\,J^{b}\mkern1.5mu
J^{(\bar{\tau}k)}\mkern1.5mu \psi^{(\rho\bar{i})}\mkern1.5mu \psi^{(\sigma\bar{g})}\mkern1.5mu
\psi^{(\bar{\nu}l)}$
$\displaystyle +\mskip4mu c_{62}\,\delta_{\rho\bar{\tau}}\mkern1.5mu
t^{a}_{k\bar{i}}\,\partial^{2}J^{(\bar{\tau}k)}\mkern1.5mu \psi^{(\rho\bar{i})}$
$\displaystyle +\mskip4mu c_{63}\,\delta_{\rho\bar{\tau}}\mkern1.5mu t^{a}_{k\bar{i}}\,\partial
J^{(\bar{\tau}k)}\mkern1.5mu \partial \psi^{(\rho\bar{i})}$
$\displaystyle +\mskip4mu c_{64}\,\delta_{\rho\bar{\tau}}\mkern1.5mu \delta_{\sigma\bar{\nu}}\mkern1.5mu
\delta_{k\bar{i}}\mkern1.5mu t^{a}_{l\bar{g}}\,\partial J^{(\bar{\tau}k)}\mkern1.5mu
\psi^{(\rho\bar{i})}\mkern1.5mu \psi^{(\sigma\bar{g})}\mkern1.5mu \psi^{(\bar{\nu}l)}$
$\displaystyle +\mskip4mu c_{65}\,\delta_{\rho\bar{\tau}}\mkern1.5mu \delta_{\sigma\bar{\nu}}\mkern1.5mu
t^{a}_{k\bar{i}}\mkern1.5mu \delta_{l\bar{g}}\,\partial J^{(\bar{\tau}k)}\mkern1.5mu
\psi^{(\rho\bar{i})}\mkern1.5mu \psi^{(\sigma\bar{g})}\mkern1.5mu \psi^{(\bar{\nu}l)}$
$\displaystyle +\mskip4mu c_{66}\,\delta_{\rho\bar{\tau}}\mkern1.5mu \delta_{\sigma\bar{\nu}}\mkern1.5mu
t^{b}_{k\bar{i}}\mkern1.5mu t^{c}_{l\bar{g}}\mkern1.5mu d^{abc}\,\partial J^{(\bar{\tau}k)}\mkern1.5mu
\psi^{(\rho\bar{i})}\mkern1.5mu \psi^{(\sigma\bar{g})}\mkern1.5mu \psi^{(\bar{\nu}l)}$
$\displaystyle +\mskip4mu c_{67}\,\delta_{\rho\bar{\tau}}\mkern1.5mu \delta_{\sigma\bar{\nu}}\mkern1.5mu
t^{b}_{k\bar{i}}\mkern1.5mu t^{c}_{l\bar{g}}\mkern1.5mu f^{abc}\,\partial J^{(\bar{\tau}k)}\mkern1.5mu
\psi^{(\rho\bar{i})}\mkern1.5mu \psi^{(\sigma\bar{g})}\mkern1.5mu \psi^{(\bar{\nu}l)}$
$\displaystyle +\mskip4mu c_{68}\,\delta_{\rho\bar{\tau}}\mkern1.5mu
t^{a}_{k\bar{i}}\,J^{(\bar{\tau}k)}\mkern1.5mu \partial^{2}\psi^{(\rho\bar{i})}$
$\displaystyle +\mskip4mu c_{69}\,\delta_{\rho\bar{\tau}}\mkern1.5mu \delta_{\sigma\bar{\nu}}\mkern1.5mu
\delta_{k\bar{i}}\mkern1.5mu t^{a}_{l\bar{g}}\,J^{(\bar{\tau}k)}\mkern1.5mu \psi^{(\rho\bar{i})}\mkern1.5mu
\partial \psi^{(\sigma\bar{g})}\mkern1.5mu \psi^{(\bar{\nu}l)}$
$\displaystyle +\mskip4mu c_{70}\,\delta_{\rho\bar{\tau}}\mkern1.5mu \delta_{\sigma\bar{\nu}}\mkern1.5mu
t^{a}_{k\bar{i}}\mkern1.5mu \delta_{l\bar{g}}\,J^{(\bar{\tau}k)}\mkern1.5mu \psi^{(\rho\bar{i})}\mkern1.5mu
\partial \psi^{(\sigma\bar{g})}\mkern1.5mu \psi^{(\bar{\nu}l)}$
$\displaystyle +\mskip4mu c_{71}\,\delta_{\rho\bar{\tau}}\mkern1.5mu \delta_{\sigma\bar{\nu}}\mkern1.5mu
t^{b}_{k\bar{i}}\mkern1.5mu t^{c}_{l\bar{g}}\mkern1.5mu d^{abc}\,J^{(\bar{\tau}k)}\mkern1.5mu
\psi^{(\rho\bar{i})}\mkern1.5mu \partial \psi^{(\sigma\bar{g})}\mkern1.5mu \psi^{(\bar{\nu}l)}$
$\displaystyle +\mskip4mu c_{72}\,\delta_{\rho\bar{\tau}}\mkern1.5mu \delta_{\sigma\bar{\nu}}\mkern1.5mu
t^{b}_{k\bar{i}}\mkern1.5mu t^{c}_{l\bar{g}}\mkern1.5mu f^{abc}\,J^{(\bar{\tau}k)}\mkern1.5mu
\psi^{(\rho\bar{i})}\mkern1.5mu \partial \psi^{(\sigma\bar{g})}\mkern1.5mu \psi^{(\bar{\nu}l)}$
$\displaystyle +\mskip4mu c_{73}\,t^{\beta}_{\rho\bar{\tau}}\mkern1.5mu
t^{\gamma}_{\sigma\bar{\nu}}\mkern1.5mu \delta_{\beta\gamma}\mkern1.5mu \delta_{k\bar{i}}\mkern1.5mu
t^{a}_{l\bar{g}}\,J^{(\bar{\tau}k)}\mkern1.5mu \psi^{(\rho\bar{i})}\mkern1.5mu \partial
\psi^{(\sigma\bar{g})}\mkern1.5mu \psi^{(\bar{\nu}l)}$
$\displaystyle +\mskip4mu c_{74}\,t^{\beta}_{\rho\bar{\tau}}\mkern1.5mu
t^{\gamma}_{\sigma\bar{\nu}}\mkern1.5mu \delta_{\beta\gamma}\mkern1.5mu t^{a}_{k\bar{i}}\mkern1.5mu
\delta_{l\bar{g}}\,J^{(\bar{\tau}k)}\mkern1.5mu \psi^{(\rho\bar{i})}\mkern1.5mu \partial
\psi^{(\sigma\bar{g})}\mkern1.5mu \psi^{(\bar{\nu}l)}$
$\displaystyle +\mskip4mu c_{75}\,t^{\beta}_{\rho\bar{\tau}}\mkern1.5mu
t^{\gamma}_{\sigma\bar{\nu}}\mkern1.5mu \delta_{\beta\gamma}\mkern1.5mu t^{b}_{k\bar{i}}\mkern1.5mu
t^{c}_{l\bar{g}}\mkern1.5mu d^{abc}\,J^{(\bar{\tau}k)}\mkern1.5mu \psi^{(\rho\bar{i})}\mkern1.5mu \partial
\psi^{(\sigma\bar{g})}\mkern1.5mu \psi^{(\bar{\nu}l)}$
$\displaystyle +\mskip4mu c_{76}\,\delta_{\rho\bar{\tau}}\mkern1.5mu \delta_{\sigma\bar{\nu}}\mkern1.5mu
t^{b}_{k\bar{i}}\mkern1.5mu t^{c}_{l\bar{g}}\mkern1.5mu f^{abc}\,J^{(\bar{\tau}k)}\mkern1.5mu
\psi^{(\rho\bar{i})}\mkern1.5mu \psi^{(\sigma\bar{g})}\mkern1.5mu \partial
\psi^{(\bar{\nu}l)}\,.$\appendeqnum{eq:op_Gm72_a}\par}

The highest spin-$4$ current
is described in Appendix C.
As in the previous section, all the coefficients are given
by the {\tt ancillary} file of the arXiv version of this paper.
  
  %%%%%%%%%%%%%%%%%%%%%%%%%%%%%%%%%%%%%%%%%%%%%%%%
  \subsection{\texorpdfstring{The general structure of the nonsinglet
 }{General SU(M)-Adjoint Sector Structure Aa (h,q) in Higher-Spin OPE Poles}}
\label{sec:adjoint_ansatz}
%%%%%%%%%%%%%%%%%%%%%%%%%%%%%%%%%%%%%%%%%%%%

The general  operator
ansatz in the $SU(M)$-adjoint current with a free index
$a$ takes the form
\begin{align}
\mathcal{O}^{\mathrm{sing}}\,\mathcal{O}^a
  + d^{abc}\,\mathcal{O}^{\mathrm{sing}}\,\mathcal{O}^b\,\mathcal{O}^c
  + i f^{abc}\,\mathcal{O}^{\mathrm{sing}}\,\mathcal{O}^b\,\mathcal{O}^c
  + T_{a;bcd}\,
  \mathcal{O}^{\mathrm{sing}}\,\mathcal{O}^b\,\mathcal{O}^c\,
  \mathcal{O}^d\,,
\label{eq:ansatz_adjoint}
\end{align}
where 
  the $12$ rank-$4$ $SU(M)$ invariant tensors are
\begin{align}
T_{a;bcd} &\in \Bigl\{
  \delta_{ab}\delta_{cd},\;
  \delta_{ac}\delta_{bd},\;
  \delta_{ad}\delta_{bc},\;
  d^{abe}d^{cde},\;
  d^{ace}d^{bde},\;
  d^{ade}d^{bce},\;
  d^{abe}\,i f^{cde},\;
  d^{ace}\,i f^{bde}, \nonumber\\
&\phantom{\in\;\Bigl\{}\,i f^{abe}\,d^{cde},\;
  i f^{ace}\,d^{bde},\;
  i f^{abe}\,i f^{cde},\;
  i f^{ace}\,i f^{bde}
\Bigr\}\,. \label{eq:tensors_adjoint}
\end{align}
The  appearances of
the nonsinglet (and singlet) spin-$4, \frac{7}{2}, 3$ currents are
presented in Appendix~E.
The explicit  realizations of the $9$
linearly independent invariant tensors
in~\eqref{eq:tensors_adjoint} are given in
Table~\ref{table5} of Appendix C.

Table~\ref{tabletwo}
below aligns each OPE in Section 2
with its exact higher-spin counterpart in
Section~4.

%  %%%%%%%%%%%%%%%%%%%%%%%%%%%%%%%%%%%%%%%%%%%%%%%%
%\subsection{\texorpdfstring{Correspondence Between the OPEs of Section 2 %and Section 4}{Correspondence
%Between the OPEs of Section 2 and Section 4}}
%\label{sec:ope_correspondence_24}
%%%%%%%%%%%%%%%%%%%%%%%%%%%%%%%%%%%%%%%%%%%%%%%%%%%%%

{\small\setlength{\extrarowheight}{3.2pt}\renewcommand{\arraystretch}{1.20}
\begin{longtable}{|>{\centering\arraybackslash}p{10.40cm}|>{\centering\arraybackslash}p{5.20cm}|}
\hline
\textbf{The equations of Section~2}\TBstrut &
\textbf{The equations of Section~\ref{sec:4}} \\[2pt]
\hline\hline
\endfirsthead
\hline
\textbf{The equations of Section~2}\TBstrut &
\textbf{The equations of Section~\ref{sec:4}} \\[2pt]
\hline\hline
\endhead
\endfoot
\hline
\endlastfoot
\Tstrut the 4th of \eqref{eq:2.7}  & \eqref{eq:RbarKM_prim} \\[3pt]
\hline
\Tstrut\eqref{eq:2.22},\; \eqref{eq:2.26} & \eqref{eq:4.2} \\[3pt]
\hline
\Tstrut the 6th and the 10th of
\eqref{eq:2.21},\; the 6th and the 7th of
\eqref{eq:2.27}  & \eqref{eq:4.4} \\[3pt]
\hline
\Tstrut the 4th and the 8th of \eqref{eq:2.21},\;
the 4th of \eqref{eq:2.27}  & the 1st of \eqref{eq:4.6}  \\[3pt]
\hline
\Tstrut the 5th and the 9th of \eqref{eq:2.21},\;
the 5th of \eqref{eq:2.27}  & the 2nd of \eqref{eq:4.6} \\[3pt]
\hline
\Tstrut the 6th of \eqref{eq:2.21},\;
the 6th of \eqref{eq:2.27}  &
the 3rd of \eqref{eq:4.6}  \\[3pt]
\hline
\Tstrut the 10th of \eqref{eq:2.21},\;
the 7th of \eqref{eq:2.27} & the 4th of \eqref{eq:4.6} \\[3pt]
\hline
\Tstrut the 7th of \eqref{eq:2.21},\;
the 8th of \eqref{eq:2.27}  &
the 5th of \eqref{eq:4.6}  \\[3pt]
\hline
\Tstrut the 11th of \eqref{eq:2.21},\;
the 9th of \eqref{eq:2.27} &
the 6th of \eqref{eq:4.6}  \\[3.5pt]
\end{longtable}}
\tablecaption{The relevant equations in Section~$2$
  and Section~$4$.
\label{tabletwo}} % Table 2

%%%%%%%%%%%%%%%%%%%%%%%%%%%%%%%%%%%%%%%%%%%%%%%%%%%%%%%%%%%%%%%
%%%%%%%%%%%%%%%%%%%%%%%%%%%%%%%%%%%%%%%%%%%%%%%%%%%%%%%%%%%%%%%
% =========================================================================
% Section 5: Virasoro-Primary Bi-Adjoint Multiplet
% =========================================================================
%%%%%%%%%%%%%%%%%%%%%%%%%%%%%%%%%%%%%%%%%%%%%%%%%%%%%%%%%%%%%%%%
%%%%%%%%%%%%%%%%%%%%%%%%%%%%%%%%%%%%%%%%%%%%%%%%%%%%%%%%%%%%%%%%%%%%%
\section{\texorpdfstring{Construction of the  charged
superspin-$2$ multiplet with two indices }{Construction of the
  Virasoro-Primary Bi-Adjoint Multiplet (R-(2),ab, R+(5/2),ab, R-(5/2),ab, Rhat+(3),ab)}}
\label{sec:5}
%%%%%%%%%%%%%%%%%%%%%%%%%%%%%%%%%%%%%%%%%%%%%%%%%%%%%%%
%%%%%%%%%%%%%%%%%%%%%%%%%%%%%%%%%%%%%%%%%%%%%%%%%%%%%%%%%

%  %%%%%%%%%%%%%%%%%%%%%%%%%%%%%%%%%%%%%%%%%%%%%%%%%%%%%%%%%%
%\subsection{\texorpdfstring{Streamlined Derivation of $(R^{-(2),ab},\, R^%{+(\frac{5}{2}),ab},\,
%  R^{-(\frac{5}{2}),ab},\, \hat{R}^{+(3),ab})$}{Streamlined Derivation of% (R-(2),ab, R+(5/2),ab,
%  R-(5/2),ab, Rhat+(3),ab)}}
% ========================================================================%=
%%%%%%%%%%%%%%%%%%%%%%%%%%%%%%%%%%%%%%%%%%%%%%%%%%%%%%%%%%%%%%%%%

%%%%%%%%%%%%%%%%%%%%%%%%%%%%%%%%%%%%%%%%%%%%%%%%%%%%
\subsection{\texorpdfstring{The review}{Step 1: Seed OPEs with
    W+(2),b(w)}}
%%%%%%%%%%%%%%%%%%%%%%%%%%%%%%%%%%%%%%%%%%%%%%%%%%%%%%

%In direct parallel with Section~6 of~\cite{Ahn2107}, we act on $W^{+(%2),b}(w)$ with the three
%  components $(G^{+,a},\allowbreak\, G^{-,a},\allowbreak\, W^{+(2),a}%)$ of the lowest nonsinglet
%  multiplet~\eqref{eq:2.19} (noting that $J_f^a(z)\,W^{+(2),b}(w)$ cl%oses purely on lower $0$- and
%  $1$-index currents):
Let us recall  the following OPEs from \cite{Ahn2107}
\begin{flalign}
&G^{+,a}(z)\,W^{+(2),b}(w) = \frac{1}{(z-w)^2}\Bigl[\frac{3k+2M+3N}{2M}\,\delta_{ab} G^+
- \frac{3}{4}(k+N)\,d^{abc} G^{+,c} && \nonumber\\
& - \frac{i}{4}(k-N)\,f^{abc} G^{+,c}\Bigr](w)
+ \frac{1}{(z-w)}\Bigl[\frac{1}{3}\,\partial(\text{pole-2}) + R^{+(\frac{5}{2}),ab}(w)\Bigr] + \cdots\,, &&
\label{eq:sec5-seed-gp}\\[1pt]
&G^{-,a}(z)\,W^{+(2),b}(w) = \frac{1}{(z-w)^2}\Bigl[\frac{3(k+N)}{2M}\,\delta_{ab} G^-
- \frac{3}{4}(k+N)\,d^{abc} G^{-,c} && \nonumber\\
& + \frac{i}{4}(k-N)\,f^{abc} G^{-,c}\Bigr](w)
+ \frac{1}{(z-w)}\Bigl[\frac{1}{3}\,\partial(\text{pole-2}) + R^{-(\frac{5}{2}),ab}(w)\Bigr] + \cdots\,, &&
\label{eq:sec5-seed-gm}\\[1pt]
&W^{+(2),a}(z)\,W^{+(2),b}(w) = \frac{1}{(z-w)^4}\,\frac{3}{2}\,N k(N+k)\,\delta_{ab} && \nonumber\\
& + \frac{1}{(z-w)^3}\Bigl[\frac{i N(N+2k)}{2}\,f^{abc} J^c
+ \frac{i k(2N+k)}{2}\,f^{abc} J_f^c\Bigr](w) && \nonumber\\
& + \frac{1}{(z-w)^2}\Bigl[\frac{i N(N+2k)}{4}\,f^{abc}\partial J^c
+ \frac{i k(2N+k)}{4}\,f^{abc}\partial J_f^c
- (N+k)\,d^{abc} W^{+(2),c} && \nonumber\\
& + \frac{2(N+k)(k+M+N)}{M}\,\delta_{ab} T
- \frac{N+k}{M}\,\delta_{ab}\bigl(J^e + J_f^e\bigr)\bigl(J^e + J_f^e\bigr) && \nonumber\\
& + \frac{i(N+k)}{4}\bigl(f^{cae}d^{ebd} + f^{cbe}d^{ead}\bigr)J^c J_f^d
- \frac{N+k}{4}\bigl(f^{cae}f^{ebd} + f^{cbe}f^{ead}\bigr)J^c J_f^d\Bigr](w) && \nonumber\\
& + \frac{1}{(z-w)}\Bigl[\frac{1}{2}\,\partial(\text{pole-2})
+ \frac{2i}{(c+2)}\,f^{abc}\bigl(N(N+2k)\,T J^c + k(2N+k)\,T J_f^c\bigr) && \nonumber\\
& - \frac{(c+26)}{24(c+2)}\,i f^{abc}\bigl(N(N+2k)\,\partial^2 J^c + k(2N+k)\,\partial^2 J_f^c\bigr)
+ \hat{R}^{+(3),ab}\Bigr](w) + \cdots\,. &&
\label{eq:sec5-seed-ww}
\end{flalign}
The second-order pole of the last equation in
(\ref{eq:sec5-seed-ww}) can be described as
$\frac{1}{2}\, \pa (\text{pole-3}) +
(\text{nonderivative terms in pole-2})$.
After calculating the coefficients, $\frac{1}{6}$
and $\frac{1}{2}$,
for the descendants, 
the first-order pole of the last equation in
(\ref{eq:sec5-seed-ww}) can be rewritten as
\bea
&& \frac{1}{6}\, \pa^2 (\text{pole-3}) +\frac{1}{2} \pa
(\text{nonderivative terms in pole-2}) +
\frac{4}{(c+2)} \Bigl( T (\text{pole-3}) -\frac{1}{2} \, \pa^2
(\text{pole-3})\Bigr) \nonu \\
&& + \hat{R}^{+(3),ab}.
\label{poleone}
\eea
The first two terms are descendant terms from the third-order
and the second-order poles respectively.
The third term in (\ref{poleone}) is quasiprimary.
We will check that the last term of (\ref{poleone}) is primary
in the next subsection.

%%%%%%%%%%%%%%%%%%%%%%%%%%%%%%%%%%%%%%%%%%%%%%%%%%
\subsection{\texorpdfstring{The highest spin-$3$ current}{Step 2: Direct Relation to
R+(3),ab(w)
  and Strict Virasoro Primarity}}
%%%%%%%%%%%%%%%%%%%%%%%%%%%%%%%%%%%%%%%%%%%%%%%%%%%

We can check that $R^{\pm(\frac{5}{2}),ab}(w)$ are  primaries.
By contrast,
in Eq.~(6.8) of~\cite{Ahn2107} $R^{+(3),ab}(w)$ was
defined by subtracting half the first
derivative of the second-order pole  from the first-order
pole of $W^{+(2),a}(z)\,W^{+(2),b}(w)$:
\begin{equation}
  R^{+(3),ab}(w) \equiv W^{+(2),a}(z)\, W^{+(2),b}(w)\Bigg|_{\text{pole-1}}
  - \frac{1}{2}\,\partial(\text{pole-2}).
  \label{eq:sec5-R3p-old-def}
\end{equation}
Due to the contribution from the second derivative 
of the third-order pole in the last equation of
(\ref{eq:sec5-seed-ww}), 
the  non-vanishing fourth- and third-order poles with $T(z)$
are present
\begin{align}
T(z)\,R^{+(3),ab}(w) &= \frac{1}{(z-w)^4}\left[\frac{3i N(N+2k)}{4}\,f^{abc} J^c
+ \frac{3i k(2N+k)}{4}\,f^{abc} J_f^c\right](w)
\nonumber\\
&\eqop{-} \frac{1}{(z-w)^3}\left[\frac{i N(N+2k)}{4}\,f^{abc}\partial J^c
+ \frac{i k(2N+k)}{4}\,f^{abc}\partial J_f^c\right](w)
\nonumber\\
&\eqop{+} \frac{1}{(z-w)^2}\,3\,R^{+(3),ab}(w)
+ \frac{1}{(z-w)}\,\partial R^{+(3),ab}(w) + \cdots\,.
\label{eq:sec5-T-R3p}
\end{align}
Comparing~\eqref{eq:sec5-seed-ww} directly with Eq.~(6.8) of~\cite{Ahn2107}, the spin-$3$
primary $\hat{R}^{+(3),ab}(w)$ is given in terms of $R^{+(3),ab}(w)$ by
\begin{align}
\hat{R}^{+(3),ab}(w) & \equiv R^{+(3),ab}(w)
- \frac{4}{(c+2)}\left(\frac{i N(N+2k)}{2}\,f^{abc}\,T J^c +
\frac{i k(2N+k)}{2}\,f^{abc}\,T
  J_f^c\right)(w)
\nonumber\\
&\eqop{+} \frac{(c+26)}{12(c+2)}\left(\frac{i N(N+2k)}{2}\,f^{abc}\,\partial^2 J^c + \frac{i
  k(2N+k)}{2}\,f^{abc}\,\partial^2 J_f^c\right)(w)\,,
\label{eq:sec5-rhat3p-def}
\end{align}
after extracting the correct coefficient of the
second derivative of the third-order pole in the above OPE.
It is easy to check both the third-
and fourth-order poles with $T(z)$ cancel identically
in~\eqref{eq:sec5-rhat3p-def}.

  %%%%%%%%%%%%%%%%%%%%%%%%%%%%%%%%%%%%%%%%%%%%%%%
\subsection{\texorpdfstring{The lowest spin-$2$ current }{Step 3: The Lowest Spin-2 Virasoro Primary R-(2),ab and Explicit
    Operator Realizations}}
%%%%%%%%%%%%%%%%%%%%%%%%%%%%%%%%%%%%%%%%%%%%%%%%%

From the experience of~\cite{Ahn2107},
the lowest spin-$2$ component of the multiplet is obtained
from the second-order pole of the OPE of $G^+(z)$ with
$R^{-(\frac{5}{2}),ab}(w)$
\begin{equation}
R^{-(2),ab}(w) \equiv G^+(z)\, R^{-(\frac{5}{2}),ab}(w)\Bigg|_{\text{pole-2}}.
\label{eq:sec5-rhat2m-def}
\end{equation}
We can check that this lowest spin-$2$ current
is primary under the stress energy tensor.
Under the interchange of $ a\leftrightarrow b $,
the currents $R^{-(2),ab}$, $R^{-(\frac{5}{2}),ab}$, and
$\hat{R}^{+(3),ab}$ (as well as $R^{+(3),ab}$)
are antisymmetric, while
the current  $R^{+(\frac{5}{2}),ab}(w)$ decomposes
into its antisymmetric piece
$R^{+(\frac{5}{2}),[ab]}(w)$ and its 
symmetric piece $R^{+(\frac{5}{2}),(ab)}(w)$
as
\begin{align}
R^{+(\frac{5}{2}),ab}(w) &= R^{+(\frac{5}{2}),[ab]}(w) + R^{+(\frac{5}{2}),(ab)}(w)\,, \nonumber\\
R^{+(\frac{5}{2}),[ab]}(w) &\equiv \frac{1}{2}\Bigl(R^{+(\frac{5}{2}),ab}(w) -
  R^{+(\frac{5}{2}),ba}(w)\Bigr)\,, \nonumber\\
R^{+(\frac{5}{2}),(ab)}(w) &= \frac{2}{3}\,\delta_{ab}\partial G^+(w) +
  \frac{i}{4}\,d^{abe}f^{cre}\bigl(J^c + J_f^c\bigr)G^{+,r}(w) \nonumber\\
&\eqop{-} \frac{1}{4}\bigl(f^{ace}f^{bre} + f^{bce}f^{are}\bigr)\bigl(J^c - J_f^c\bigr)G^{+,r}(w)\,.
\label{eq:sec5-r52p-sym}
\end{align}
From the observation of \cite{Ahn2107},
we can use
\begin{align}
K^c &= \frac{4k(k+M)(3k+2M)}{(k^2-4)(2k+M)(3k+M+3N)(3k+2M+2N)\,a_1}\,W^{-(2),c} \nonumber\\
&\eqop{-} \frac{4(k^2-1)(2k+M+N)}{k(2k+M)(3k+M+3N)}\left(W^{+(2),c} + \frac{1}{2}\,i f^{cde} J^d
  J_f^e\right)\,, \nonumber\\
V^{\pm(\frac{5}{2}),c} &= \frac{4k(k+M)(3k+2M)}{(k^2-4)(2k+M)(3k+M+3N)(3k+2M+2N)\,a_1}\,G^{\pm(\frac{5}{2}),c}
  \nonumber\\
&\eqop{-} \frac{4M(k^2-1)(2k+M+N)}{3k(2k+M)(3k+M+3N)}\,\partial G^{\pm,c} \nonumber\\
&\eqop{-} \frac{2(k^2-1)(2k+M+N)}{k(2k+M)(3k+M+3N)}\,i f^{cde}\bigl(J^d + J_f^d\bigr)G^{\pm,e}\,,
\label{eq:sec5-coset-bridges}
\end{align}
and $\hat{R}^{+(3),ab}(w)$ can be obtained
from the following equation
\begin{align}
\hat{R}^{+(3),ab}(w) &= G^+(z)\, R^{-(\frac{5}{2}),ab}(w)\Bigg|_{\text{pole-1}} - \frac{1}{4}\,\partial
  R^{-(2),ab}(w) \nonumber\\
&\eqop{-} \frac{2i}{(c+2)}\,f^{abc}\Bigl(N(N+2k)\,J^c T + k(2N+k)\,J_f^c T\Bigr)(w)\,.
\label{eq:sec5-rhat3p-superpartner}
\end{align}

We arrive at the final forms for the
components of the nonsinglet superspin-$2$
multiplet with two indices in terms of the known currents
%$R^{-(2),ab}$, $R^{+(\frac{5}{2}),ab}$,
%  $R^{-(\frac{5}{2}),ab}$, and $\hat{R}^{+(3),ab}$
\par\vspace{2pt}{\small\spaceskip=0.35em\relax\xspaceskip=0.35em\relax\rightskip=0pt plus
10em\relax\emergencystretch=8em\relax\setlength{\lineskiplimit}{2.8pt}\setlength{\lineskip}{3.6pt}\binoppenalty=10000\relpenalty=10000%
{\leftskip=1.4em\relax
\noindent\hspace*{-1.4em}$\displaystyle R^{-(2),ab} =
-\,\frac{4k(k+M)(k+N)(3k+2M)}{(k^2-4)(2k+M)(3k+M+3N)(3k+2M+2N)\,a_1}\,i f^{abc} W^{-(2),c}$
$\displaystyle -\mskip4mu \frac{2}{3k(2k+M)(3k+M+3N)}\Bigl(4k^{3}M$ $\displaystyle +\mskip3mu 2k^{2}M^{2}$
$\displaystyle +\mskip3mu 5k^{2}MN$ $\displaystyle +\mskip3mu 12k^{2}$ $\displaystyle +\mskip3mu kM^{2}N$
$\displaystyle +\mskip3mu 3kMN^{2}$ $\displaystyle +\mskip3mu 6kM$ $\displaystyle +\mskip3mu 18kN$
$\displaystyle +\mskip3mu 6MN$ $\displaystyle +\mskip3mu 6N^{2}\Bigr)$ $\displaystyle i f^{abc} W^{+(2),c}$
$\displaystyle +\mskip4mu \frac{2(k+N)(k+M+N)}{k M}\,i f^{abc}\,K J^c$
$\displaystyle -\mskip4mu \frac{N(k+N)}{2k+M}\,i f^{abe} d^{cre}\,J^c J^r$
$\displaystyle +\mskip4mu \frac{k+N}{2}\Biggl[-\,i\bigl(d^{bre} f^{ace} - d^{are} f^{bce}\bigr)$
$\displaystyle -\mskip4mu \frac{1}{k(2k+M)(3k+M+3N)}\bigl(2k^{3}$ $\displaystyle -\mskip3mu k^{2}M$
$\displaystyle -\mskip3mu 2k^{2}N$ $\displaystyle -\mskip3mu kM^{2}$ $\displaystyle -\mskip3mu 3kMN$
$\displaystyle -\mskip3mu 8k$ $\displaystyle -\mskip3mu 4M$ $\displaystyle -\mskip3mu 4N\bigr)$
$\displaystyle f^{abe} f^{cre}\Biggr] J^c J_f^r\,.$\appendeqnum{eq:sec5-rhat2m-macro}\par\vspace{3.5pt}%
\noindent\hspace*{-1.4em}$\displaystyle R^{+(\frac{5}{2}),ab} = R^{+(\frac{5}{2}),(ab)} +
\frac{2k(k+M)(3k+2M)}{(k^2-4)(2k+M)(3k+M+3N)(3k+2M+2N)\,a_1}\,i f^{abc} G^{+(\frac{5}{2}),c}$
$\displaystyle -\mskip4mu \frac{1}{3k(2k+M)(3k+M+3N)}\Bigl(4k^{3}M$ $\displaystyle +\mskip3mu 2k^{2}M^{2}$
$\displaystyle +\mskip3mu 5k^{2}MN$ $\displaystyle +\mskip3mu 12k^{2}$ $\displaystyle +\mskip3mu kM^{2}N$
$\displaystyle +\mskip3mu 3kMN^{2}$ $\displaystyle +\mskip3mu 6kM$ $\displaystyle +\mskip3mu 18kN$
$\displaystyle +\mskip3mu 6MN$ $\displaystyle +\mskip3mu 6N^{2}\Bigr)$
$\displaystyle i f^{abc}\partial G^{+,c}$
$\displaystyle +\mskip4mu \frac{k+M+N}{k M}\,i f^{abc}\bigl(K G^{+,c}$
$\displaystyle +\mskip3mu J^c G^+\bigr)$
$\displaystyle -\mskip4mu \frac{1}{4}\Biggl[i\bigl(d^{bce} f^{are} - d^{ace} f^{bre}\bigr)$
$\displaystyle -\mskip4mu \frac{1}{k(2k+M)(3k+M+3N)}\bigl(2k^{3}$ $\displaystyle -\mskip3mu k^{2}M$
$\displaystyle -\mskip3mu 2k^{2}N$ $\displaystyle -\mskip3mu kM^{2}$ $\displaystyle -\mskip3mu 3kMN$
$\displaystyle -\mskip3mu 8k$ $\displaystyle -\mskip3mu 4M$ $\displaystyle -\mskip3mu 4N\bigr)$
$\displaystyle f^{abe} f^{cre}\Biggr] J_f^c G^{+,r}$
$\displaystyle +\mskip4mu \Biggl[\frac{i N}{2(2k+M)}\bigl(d^{bce} f^{are} - d^{ace} f^{bre}\bigr)$
$\displaystyle +\mskip4mu \frac{i(2k+M+2N)}{4(2k+M)}\bigl(d^{bre} f^{ace} - d^{are} f^{bce}\bigr)$
$\displaystyle +\mskip4mu \frac{1}{4k(2k+M)(3k+M+3N)}\bigl(2k^{3}$ $\displaystyle -\mskip3mu k^{2}M$
$\displaystyle -\mskip3mu 2k^{2}N$ $\displaystyle -\mskip3mu kM^{2}$ $\displaystyle -\mskip3mu 3kMN$
$\displaystyle -\mskip3mu 8k$ $\displaystyle -\mskip3mu 4M$ $\displaystyle -\mskip3mu 4N\bigr)$
$\displaystyle f^{abe} f^{cre}\Biggr] J^c G^{+,r}\,.$\appendeqnum{eq:sec5-r52p-macro}\par\vspace{3.5pt}%
\noindent\hspace*{-1.4em}$\displaystyle R^{-(\frac{5}{2}),ab} =
-\,\frac{2k(k+M)(3k+2M)}{(k^2-4)(2k+M)(3k+M+3N)(3k+2M+2N)\,a_1}\,i f^{abc} G^{-(\frac{5}{2}),c}$
$\displaystyle +\mskip4mu \frac{1}{3k(2k+M)(3k+M+3N)}\Bigl(4k^{3}M$ $\displaystyle +\mskip3mu 2k^{2}M^{2}$
$\displaystyle +\mskip3mu 5k^{2}MN$ $\displaystyle +\mskip3mu 12k^{2}$ $\displaystyle +\mskip3mu kM^{2}N$
$\displaystyle +\mskip3mu 3kMN^{2}$ $\displaystyle +\mskip3mu 6kM$ $\displaystyle +\mskip3mu 18kN$
$\displaystyle +\mskip3mu 6MN$ $\displaystyle +\mskip3mu 6N^{2}\Bigr)$
$\displaystyle i f^{abc}\partial G^{-,c}$
$\displaystyle +\mskip4mu \frac{k+M+N}{k M}\,i f^{abc}\,K G^{-,c}$
$\displaystyle +\mskip4mu \frac{2k+M+N}{k M}\,i f^{abc}\,J^c G^-$
$\displaystyle +\mskip4mu \frac{1}{M}\,i f^{abc}\,J_f^c G^-$
$\displaystyle +\mskip4mu \Biggl[\frac{i N}{2(2k+M)}\bigl(d^{bce} f^{are} - d^{ace} f^{bre}\bigr)$
$\displaystyle +\mskip4mu \frac{i(2k+M+N)}{2(2k+M)}\bigl(d^{bre} f^{ace} - d^{are} f^{bce}\bigr)$
$\displaystyle +\mskip4mu \frac{1}{2k(2k+M)(3k+M+3N)}\bigl(2k^{3}$ $\displaystyle +\mskip3mu 3k^{2}M$
$\displaystyle +\mskip3mu 4k^{2}N$ $\displaystyle +\mskip3mu kM^{2}$ $\displaystyle +\mskip3mu 3kMN$
$\displaystyle +\mskip3mu 4k$ $\displaystyle +\mskip3mu 2M$ $\displaystyle +\mskip3mu 2N\bigr)$
$\displaystyle f^{abe} f^{cre}\Biggr] J^c G^{-,r}$
$\displaystyle +\mskip4mu \Biggl[-\,\frac{i}{4}\bigl(d^{bce} f^{are} - d^{ace} f^{bre}\bigr)$
$\displaystyle +\mskip4mu \frac{i}{4}\bigl(d^{bre} f^{ace} - d^{are} f^{bce}\bigr)$
$\displaystyle -\mskip4mu \frac{(k^2-1)(2k+M+N)}{k(2k+M)(3k+M+3N)}$
$\displaystyle f^{abe} f^{cre}\Biggr] J_f^c G^{-,r}\,.$\appendeqnum{eq:sec5-r52m-macro}\par\vspace{3.5pt}%
\noindent\hspace*{-1.4em}$\displaystyle \hat{R}^{+(3),ab} =
\frac{2k(k+M)(3k+2M)}{(k-2)(k+2)(2k+M)(3k+M+3N)(3k+2M+2N)\,a_1}\Bigl[i f^{abc} W^{+(3),c}$
$\displaystyle -\mskip4mu \frac{3M}{4}\,i f^{abc}\partial W^{-(2),c}$
$\displaystyle +\mskip4mu f^{abe} f^{cre}\bigl(J^c + J_f^c\bigr)W^{-(2),r}\Bigr]$
$\displaystyle +\mskip4mu \frac{1}{2k M(2k+M)(3k+M+3N)}\Bigl(4k^{3}M^{2}$ $\displaystyle -\mskip3mu 12k^{3}$
$\displaystyle +\mskip3mu 2k^{2}M^{3}$ $\displaystyle +\mskip3mu 5k^{2}M^{2}N$
$\displaystyle -\mskip3mu 10k^{2}M$ $\displaystyle -\mskip3mu 24k^{2}N$ $\displaystyle +\mskip3mu kM^{3}N$
$\displaystyle +\mskip3mu 3kM^{2}N^{2}$ $\displaystyle -\mskip3mu 6kM^{2}$ $\displaystyle -\mskip3mu 10kMN$
$\displaystyle -\mskip3mu 12kN^{2}$ $\displaystyle -\mskip3mu 2M^{3}$
$\displaystyle -\mskip3mu 2M^{2}N\Bigr)$ $\displaystyle i f^{abc}\partial W^{+(2),c}$
$\displaystyle +\mskip4mu \frac{k+M+N}{k M\bigl(3k M N + k M^2 + M^2 N + k + 2M + N\bigr)}\Bigl(2k^{2}M^{2}$
$\displaystyle +\mskip3mu 2k^{2}MN$ $\displaystyle +\mskip3mu 2k^{2}$ $\displaystyle +\mskip3mu kM^{3}$
$\displaystyle +\mskip3mu 6kM^{2}N$ $\displaystyle +\mskip3mu kMN^{2}$ $\displaystyle +\mskip3mu 5kM$
$\displaystyle +\mskip3mu 3kN$ $\displaystyle +\mskip3mu M^{3}N$ $\displaystyle +\mskip3mu M^{2}N^{2}$
$\displaystyle +\mskip3mu 2M^{2}$ $\displaystyle +\mskip3mu 3MN$ $\displaystyle +\mskip3mu N^{2}\Bigr)$
$\displaystyle i f^{abc}\,T J^c$
$\displaystyle -\mskip4mu \frac{k+M+N}{M\bigl(3k M N + k M^2 + M^2 N + k + 2M + N\bigr)}\Bigl(2k^{2}M$
$\displaystyle -\mskip3mu kM^{2}$ $\displaystyle +\mskip3mu kMN$ $\displaystyle -\mskip3mu k$
$\displaystyle -\mskip3mu M^{2}N$ $\displaystyle -\mskip3mu 2M$ $\displaystyle -\mskip3mu N\Bigr)$
$\displaystyle i f^{abc}\,T J_f^c$
$\displaystyle -\mskip4mu \frac{1}{6k M(2k+M)(3k+M+3N)\bigl(3k M N + k M^2 + M^2 N + k + 2M + N\bigr)}$
$\displaystyle \times\mskip4mu \Bigl(36k^{5}M^{2}$ $\displaystyle +\mskip3mu 36k^{5}MN$
$\displaystyle +\mskip3mu 36k^{5}$ $\displaystyle -\mskip3mu 4k^{4}M^{4}N$
$\displaystyle -\mskip3mu 12k^{4}M^{3}N^{2}$ $\displaystyle +\mskip3mu 84k^{4}M^{3}$
$\displaystyle +\mskip3mu 242k^{4}M^{2}N$ $\displaystyle +\mskip3mu 90k^{4}MN^{2}$
$\displaystyle +\mskip3mu 156k^{4}M$ $\displaystyle +\mskip3mu 126k^{4}N$
$\displaystyle -\mskip3mu 2k^{3}M^{5}N$ $\displaystyle -\mskip3mu 15k^{3}M^{4}N^{2}$
$\displaystyle +\mskip3mu 69k^{3}M^{4}$ $\displaystyle -\mskip3mu 15k^{3}M^{3}N^{3}$
$\displaystyle +\mskip3mu 350k^{3}M^{3}N$ $\displaystyle +\mskip3mu 342k^{3}M^{2}N^{2}$
$\displaystyle +\mskip3mu 237k^{3}M^{2}$ $\displaystyle +\mskip3mu 72k^{3}MN^{3}$
$\displaystyle +\mskip3mu 405k^{3}MN$ $\displaystyle +\mskip3mu 162k^{3}N^{2}$
$\displaystyle -\mskip3mu 3k^{2}M^{5}N^{2}$ $\displaystyle +\mskip3mu 24k^{2}M^{5}$
$\displaystyle -\mskip3mu 11k^{2}M^{4}N^{3}$ $\displaystyle +\mskip3mu 203k^{2}M^{4}N$
$\displaystyle -\mskip3mu 9k^{2}M^{3}N^{4}$ $\displaystyle +\mskip3mu 338k^{2}M^{3}N^{2}$
$\displaystyle +\mskip3mu 162k^{2}M^{3}$ $\displaystyle +\mskip3mu 142k^{2}M^{2}N^{3}$
$\displaystyle +\mskip3mu 429k^{2}M^{2}N$ $\displaystyle +\mskip3mu 18k^{2}MN^{4}$
$\displaystyle +\mskip3mu 345k^{2}MN^{2}$ $\displaystyle +\mskip3mu 90k^{2}N^{3}$
$\displaystyle +\mskip3mu 3kM^{6}$ $\displaystyle -\mskip3mu kM^{5}N^{3}$
$\displaystyle +\mskip3mu 48kM^{5}N$ $\displaystyle -\mskip3mu 3kM^{4}N^{4}$
$\displaystyle +\mskip3mu 130kM^{4}N^{2}$ $\displaystyle +\mskip3mu 51kM^{4}$
$\displaystyle +\mskip3mu 77kM^{3}N^{3}$ $\displaystyle +\mskip3mu 195kM^{3}N$
$\displaystyle +\mskip3mu 6kM^{2}N^{4}$ $\displaystyle +\mskip3mu 213kM^{2}N^{2}$
$\displaystyle +\mskip3mu 99kMN^{3}$ $\displaystyle +\mskip3mu 18kN^{4}$ $\displaystyle +\mskip3mu 3M^{6}N$
$\displaystyle +\mskip3mu 15M^{5}N^{2}$ $\displaystyle +\mskip3mu 6M^{5}$
$\displaystyle +\mskip3mu 15M^{4}N^{3}$ $\displaystyle +\mskip3mu 33M^{4}N$
$\displaystyle +\mskip3mu 3M^{3}N^{4}$ $\displaystyle +\mskip3mu 45M^{3}N^{2}$
$\displaystyle +\mskip3mu 21M^{2}N^{3}$ $\displaystyle +\mskip3mu 3MN^{4}\Bigr)$
$\displaystyle i f^{abc}\partial^2 J^c$
$\displaystyle +\mskip4mu \frac{1}{6M(2k+M)(3k+M+3N)\bigl(3k M N + k M^2 + M^2 N + k + 2M + N\bigr)}$
$\displaystyle \times\mskip4mu \Bigl(36k^{5}M$ $\displaystyle -\mskip3mu 4k^{4}M^{4}$
$\displaystyle -\mskip3mu 12k^{4}M^{3}N$ $\displaystyle +\mskip3mu 44k^{4}M^{2}$
$\displaystyle +\mskip3mu 90k^{4}MN$ $\displaystyle -\mskip3mu 18k^{4}$
$\displaystyle -\mskip3mu 2k^{3}M^{5}$ $\displaystyle -\mskip3mu 15k^{3}M^{4}N$
$\displaystyle -\mskip3mu 15k^{3}M^{3}N^{2}$ $\displaystyle -\mskip3mu 19k^{3}M^{3}$
$\displaystyle +\mskip3mu 18k^{3}M^{2}N$ $\displaystyle +\mskip3mu 72k^{3}MN^{2}$
$\displaystyle -\mskip3mu 81k^{3}M$ $\displaystyle -\mskip3mu 54k^{3}N$
$\displaystyle -\mskip3mu 3k^{2}M^{5}N$ $\displaystyle -\mskip3mu 11k^{2}M^{4}N^{2}$
$\displaystyle -\mskip3mu 22k^{2}M^{4}$ $\displaystyle -\mskip3mu 9k^{2}M^{3}N^{3}$
$\displaystyle -\mskip3mu 94k^{2}M^{3}N$ $\displaystyle -\mskip3mu 56k^{2}M^{2}N^{2}$
$\displaystyle -\mskip3mu 114k^{2}M^{2}$ $\displaystyle +\mskip3mu 18k^{2}MN^{3}$
$\displaystyle -\mskip3mu 177k^{2}MN$ $\displaystyle -\mskip3mu 54k^{2}N^{2}$
$\displaystyle -\mskip3mu kM^{5}N^{2}$ $\displaystyle -\mskip3mu 3kM^{5}$
$\displaystyle -\mskip3mu 3kM^{4}N^{3}$ $\displaystyle -\mskip3mu 41kM^{4}N$
$\displaystyle -\mskip3mu 88kM^{3}N^{2}$ $\displaystyle -\mskip3mu 51kM^{3}$
$\displaystyle -\mskip3mu 30kM^{2}N^{3}$ $\displaystyle -\mskip3mu 162kM^{2}N$
$\displaystyle -\mskip3mu 111kMN^{2}$ $\displaystyle -\mskip3mu 18kN^{3}$ $\displaystyle -\mskip3mu 3M^{5}N$
$\displaystyle -\mskip3mu 18M^{4}N^{2}$ $\displaystyle -\mskip3mu 6M^{4}$
$\displaystyle -\mskip3mu 15M^{3}N^{3}$ $\displaystyle -\mskip3mu 39M^{3}N$
$\displaystyle -\mskip3mu 48M^{2}N^{2}$ $\displaystyle -\mskip3mu 15MN^{3}\Bigr)$
$\displaystyle i f^{abc}\partial^2 J_f^c$
$\displaystyle +\mskip4mu \frac{k+M+N}{k M}\,i f^{abc}\bigl(K W^{+(2),c}$
$\displaystyle -\mskip3mu G^+ G^{-,c}$ $\displaystyle +\mskip3mu G^- G^{+,c}\bigr)$
$\displaystyle +\mskip4mu \frac{(k+M)(k+M+N)}{2k M}\,i f^{abc}\partial K J^c$
$\displaystyle +\mskip4mu \frac{k+M+N}{2M}\,i f^{abc}\bigl(\partial K J_f^c$
$\displaystyle -\mskip3mu K\partial J^c$ $\displaystyle -\mskip3mu K\partial J_f^c\bigr)$
$\displaystyle -\mskip4mu \frac{2k+M+N}{2k M}\,i f^{abc}\,J^c\bigl(J^d + J_f^d\bigr)^2$
$\displaystyle -\mskip4mu \frac{1}{2M}\,i f^{abc}\,J_f^c\bigl(J^d + J_f^d\bigr)^2$
$\displaystyle -\mskip4mu \Biggl[\frac{i(2k+M+2N)}{4(2k+M)}\bigl(d^{bce} f^{are} - d^{ace} f^{bre}$
$\displaystyle +\mskip3mu d^{bre} f^{ace} - d^{are} f^{bce}\bigr)$
$\displaystyle +\mskip4mu \frac{1}{2}$ $\displaystyle f^{abe} f^{cre}\Biggr] G^{+,c} G^{-,r}$
$\displaystyle +\mskip4mu \Biggl[\frac{i N}{2(2k+M)}\bigl(d^{bce} f^{are} - d^{ace} f^{bre}\bigr)$
$\displaystyle +\mskip4mu \frac{i(2k+M+N)}{2(2k+M)}\bigl(d^{bre} f^{ace} - d^{are} f^{bce}\bigr)$
$\displaystyle +\mskip4mu \frac{1}{2k(2k+M)(3k+M+3N)}\bigl(2k^{3}$ $\displaystyle +\mskip3mu 3k^{2}M$
$\displaystyle +\mskip3mu 4k^{2}N$ $\displaystyle +\mskip3mu kM^{2}$ $\displaystyle +\mskip3mu 3kMN$
$\displaystyle +\mskip3mu 4k$ $\displaystyle +\mskip3mu 2M$ $\displaystyle +\mskip3mu 2N\bigr)$
$\displaystyle f^{abe} f^{cre}\Biggr] J^c W^{+(2),r}$
$\displaystyle +\mskip4mu \Biggl[-\,\frac{i}{4}\bigl(d^{bce} f^{are} - d^{ace} f^{bre}\bigr)$
$\displaystyle +\mskip4mu \frac{i}{4}\bigl(d^{bre} f^{ace} - d^{are} f^{bce}\bigr)$
$\displaystyle -\mskip4mu \frac{(k-1)(k+1)(2k+M+N)}{k(2k+M)(3k+M+3N)}$
$\displaystyle f^{abe} f^{cre}\Biggr] J_f^c W^{+(2),r}$
$\displaystyle +\mskip4mu \frac{N}{4(2k+M)}\Biggl[i N\bigl(d^{bce} f^{are} - d^{ace} f^{bre}\bigr)$
$\displaystyle +\mskip4mu i(2k+M+N)\bigl(d^{bre} f^{ace} - d^{are} f^{bce}\bigr)$
$\displaystyle +\mskip4mu \frac{1}{k(3k+M+3N)}\bigl(2k^{3}$ $\displaystyle +\mskip3mu 3k^{2}M$
$\displaystyle +\mskip3mu 4k^{2}N$ $\displaystyle +\mskip3mu kM^{2}$ $\displaystyle +\mskip3mu 3kMN$
$\displaystyle +\mskip3mu 4k$ $\displaystyle +\mskip3mu 2M$ $\displaystyle +\mskip3mu 2N\bigr)$
$\displaystyle f^{abe} f^{cre}\Biggr] J^c\partial J^r$
$\displaystyle +\mskip4mu \frac{N(k+N)}{4(2k+M)}\,i f^{abe} d^{cre}\,\partial\bigl(J^c J^r\bigr)$
$\displaystyle +\mskip4mu \Biggl[\frac{i N}{8}\bigl(d^{bce} f^{are} - d^{ace} f^{bre}\bigr)$
$\displaystyle +\mskip4mu \frac{i k}{8}\bigl(d^{bre} f^{ace} - d^{are} f^{bce}\bigr)$
$\displaystyle +\mskip4mu \frac{1}{8k M(2k+M)(3k+M+3N)}\Bigl(2k^{4}M$ $\displaystyle -\mskip3mu k^{3}M^{2}$
$\displaystyle +\mskip3mu 8k^{3}MN$ $\displaystyle +\mskip3mu 48k^{3}$ $\displaystyle -\mskip3mu k^{2}M^{3}$
$\displaystyle +\mskip3mu 2k^{2}MN^{2}$ $\displaystyle +\mskip3mu 80k^{2}M$
$\displaystyle +\mskip3mu 96k^{2}N$ $\displaystyle -\mskip3mu kM^{3}N$
$\displaystyle -\mskip3mu 3kM^{2}N^{2}$ $\displaystyle +\mskip3mu 44kM^{2}$ $\displaystyle +\mskip3mu 92kMN$
$\displaystyle +\mskip3mu 48kN^{2}$ $\displaystyle +\mskip3mu 8M^{3}$ $\displaystyle +\mskip3mu 24M^{2}N$
$\displaystyle +\mskip3mu 16MN^{2}\Bigr)$ $\displaystyle f^{abe} f^{cre}\Biggr]\partial J^c J_f^r$
$\displaystyle -\mskip4mu \Biggl[\frac{i N k}{4(2k+M)}\bigl(d^{bce} f^{are} - d^{ace} f^{bre}\bigr)$
$\displaystyle +\mskip4mu \frac{i\bigl(2k^2 + k M - M N\bigr)}{8(2k+M)}\bigl(d^{bre} f^{ace} - d^{are}
f^{bce}\bigr)$
$\displaystyle +\mskip4mu \frac{1}{8k M(2k+M)(3k+M+3N)}\Bigl(2k^{4}M$ $\displaystyle +\mskip3mu 7k^{3}M^{2}$
$\displaystyle +\mskip3mu 8k^{3}MN$ $\displaystyle -\mskip3mu 48k^{3}$
$\displaystyle +\mskip3mu 3k^{2}M^{3}$ $\displaystyle +\mskip3mu 10k^{2}M^{2}N$
$\displaystyle +\mskip3mu 2k^{2}MN^{2}$ $\displaystyle -\mskip3mu 72k^{2}M$
$\displaystyle -\mskip3mu 96k^{2}N$ $\displaystyle +\mskip3mu kM^{3}N$
$\displaystyle +\mskip3mu 3kM^{2}N^{2}$ $\displaystyle -\mskip3mu 40kM^{2}$ $\displaystyle -\mskip3mu 96kMN$
$\displaystyle -\mskip3mu 48kN^{2}$ $\displaystyle -\mskip3mu 8M^{3}$ $\displaystyle -\mskip3mu 28M^{2}N$
$\displaystyle -\mskip3mu 20MN^{2}\Bigr)$ $\displaystyle f^{abe} f^{cre}\Biggr] J^c\partial J_f^r$
$\displaystyle +\mskip4mu \Biggl[\frac{i k}{8}\bigl(d^{bce} f^{are} - d^{ace} f^{bre}\bigr)$
$\displaystyle -\mskip4mu \frac{i k}{8}\bigl(d^{bre} f^{ace} - d^{are} f^{bce}\bigr)$
$\displaystyle +\mskip4mu \frac{(k-1)(k+1)(2k+M+N)}{2(2k+M)(3k+M+3N)}$
$\displaystyle f^{abe} f^{cre}\Biggr] J_f^c\partial
J_f^r\,,$\appendeqnum{eq:sec5-rhat3p-explicit}\par}}\vspace{3pt}
\noindent where the equation (\ref{eq:sec5-coset-bridges}) is used. 
  In (\ref{app:biadjoint_eq610}), we
  will verify explicitly how the surviving
  spin-$3$ quartic-fermion operator of Eq.~(6.10)
  in~\cite{Ahn2107} is absorbed 
  into the known currents
  in~\eqref{eq:sec5-rhat3p-explicit}.

Then the nonsinglet superspin-$2$ multiplet with two indices
is given
as follows
\bea
\bigl(R^{-(2),ab},\allowbreak\ R^{+(\frac{5}{2}),ab},\allowbreak\ R^{-(\frac{5}{2}),ab},\allowbreak\ \hat{R}^{+(3),ab}\bigr)
\label{Nonsingtwo}
\eea
of spins $(2, \frac{5}{2}, \frac{5}{2}, 3)$.
The second and the third components were found in \cite{Ahn2107}
while the first and the last components are found newly in this paper.
  
  %%%%%%%%%%%%%%%%%%%%%%%%%%%%%%%%%%%%%%%%%%%%%%
  \subsection{\texorpdfstring{The general structure of the nonsinglet
    with two indices}{General SU(M) Bi-Adjoint Sector Structure ABab (h,q) in Higher-Spin OPE
  Poles}}
\label{sec:biadjoint_ansatz}
%%%%%%%%%%%%%%%%%%%%%%%%%%%%%%%%%%%%%%%%%%%%%%%%%%%%

The general operator
  ansatz in the $SU(M)$ sector with two indices takes the form
\begin{align}
& \delta_{ab}\,\mathcal{O}^{\text{Sing}}
  + d^{abc}\,\mathcal{O}^{\mathrm{sing}}\,\mathcal{O}^c
  + i f^{abc}\,\mathcal{O}^{\mathrm{sing}}\,\mathcal{O}^c 
+ \mathcal{O}^{\mathrm{sing}}\,\mathcal{O}^a\,\mathcal{O}^b
  + \mathcal{O}^{\mathrm{sing}}\,\mathcal{O}^b\,\mathcal{O}^a
  + T_{ab;cd}\,\mathcal{O}^{\mathrm{sing}}\,\mathcal{O}^c\,\mathcal{O}^d
  \nonu \\
  &\eqop{+} {\cal O}^{ab}
  \,,
\label{eq:ansatz_biadjoint}
\end{align}
where $\mathcal{O}^{\text{Sing}}$ is the singlet ansatz~\eqref{eq:ansatz_singlet},
  and
  the $12$ rank-$4$  invariant tensors are
\begin{align}
T_{ab;cd} &\in \Bigl\{
  d^{abe}d^{cde},\;
  d^{abe}\,i f^{cde},\;
  i f^{abe}\,d^{cde},\;
  i f^{abe}\,i f^{cde},\;
  d^{ace}d^{bde},\;
  d^{ade}d^{bce},\;
  d^{ace}\,i f^{bde}, \nonumber\\
&\phantom{\in\;\Bigl\{}\,d^{ade}\,i f^{bce},\;
  i f^{ace}\,d^{bde},\;
  i f^{ade}\,d^{bce},\;
  i f^{ace}\,i f^{bde},\;
  i f^{ade}\,i f^{bce}
\Bigr\}\,,  \label{eq:tensors_biadjoint}
\end{align}
and $\mathcal{O}^{ab}$ denotes the nonsinglet currents
with two indices built from
(\ref{Nonsingtwo}) 
together with their $a \leftrightarrow b$ partners,
derivatives, and the singlet-current
composites at the spin $h \ge 2$.
%\footnote{
%The traceless spin-$4$ quasiprimaries $R^{\pm(4),ab}$
%($\delta_{ab} R^{\pm(4),ab} = 0$) are introduced
%in Appendix~\ref{app:summary_tables},
%alongside the rank-$6$ symmetrized traces in
%Appendix~\ref{app:opes_1_to_16}.}. 
  The  explicit realizations of the $8$ linearly
independent invariant tensors
  in~\eqref{eq:tensors_biadjoint} are
  summarized in Table~\ref{table8} of Appendix D.

%\subsection{\texorpdfstring{Correspondence Between the OPEs of Section 2 %and Section 5}{Correspondence
%Between the OPEs of Section 2 and Section 5}}
%\label{sec:ope_correspondence_25}

Table~3 below aligns the OPEs in Section 2
with their two-index nonsinglet counterparts
in Section 5.

{\small\setlength{\extrarowheight}{3.2pt}\renewcommand{\arraystretch}{1.20}
\begin{longtable}{|>{\centering\arraybackslash}p{10.15cm}|>{\centering\arraybackslash}p{5.35cm}|}
\hline
\textbf{The equations of Section~2}\TBstrut &
\textbf{The equations of Section~\ref{sec:5}} 
\\[2pt]
\hline\hline
\endfirsthead
\hline
\textbf{The equations of Section~2}\TBstrut &
\textbf{The equations of Section~\ref{sec:5}} 
\\[2pt]
\hline\hline
\endhead
\endfoot
\hline
\endlastfoot
\Tstrut the 7th and the 11th of \eqref{eq:2.21}
 & \eqref{eq:sec5-seed-gp},\; \eqref{eq:sec5-seed-gm}  \\[3pt]
\hline
\Tstrut the 8th of \eqref{eq:2.18} & \eqref{eq:sec5-seed-ww}  \\[3pt]
\hline
\Tstrut the 6th of \eqref{eq:2.21},\;
%\eqref{eq:2.24},\;
the 6th of \eqref{eq:2.25},
 \; the 6th of \eqref{eq:2.27}  &
 \eqref{eq:sec5-rhat2m-def}, \;
 \eqref{eq:sec5-rhat3p-superpartner}   \\[3pt]
\hline
\Tstrut the 12th of \eqref{eq:2.21},\;
the 8th-10th of \eqref{eq:2.25},\;
the 10th-12th of
\eqref{eq:2.27}  &
\eqref{eq:sec5-T-R3p} 
 \\[3.5pt]
\end{longtable}}
\tablecaption{The relevant equations in Section~$2$ and
  Section~$5$.
\label{tablethree}} % Table 3

%%%%%%%%%%%%%%%%%%%%%%%%%%%%%%%%%%%%%%%%%%%%%%%%%%%%%%%%%%
%%%%%%%%%%%%%%%%%%%%%%%%%%%%%%%%%%%%%%%%%%%%%%%%%%%%%%%%%%%%
% =========================================================================
% Section 6: OPEs G^{+,a}(z) W^{-(3),0}(w) and G^{-,a}(z) W^{-(3),0}(w)
% =========================================================================
%%%%%%%%%%%%%%%%%%%%%%%%%%%%%%%%%%%%%%%%%%%%%%%%%%%%%%%%%%%%%%%
%%%%%%%%%%%%%%%%%%%%%%%%%%%%%%%%%%%%%%%%%%%%%%%%%%%%%%%%%%%%%%%%%%%%
\section{\texorpdfstring{The OPEs where the sum of spins of LHS is less than or equal
to $5$}{The OPEs where the sum of spins of LHS is less than or equal to 5}}
\label{sec:6}
%%%%%%%%%%%%%%%%%%%%%%%%%%%%%%%%%%%%%%%%%%%%%%%%%%
%%%%%%%%%%%%%%%%%%%%%%%%%%%%%%%%%%%%%%%%%%%%%%%%%%

%%%%%%%%%%%%%%%%%%%%%%%%%%%
\subsection{The remaining 128 OPEs}
%%%%%%%%%%%%%%%%%%%%%%%%%%

We summarize the overview table below
for the nonvanishing singular pole structures
and the numbers of operators
in all $128$ cases (\texttt{\#1}--\texttt{\#128}).
We do not include the previously known cases
in this Table. They will appear in Appendix G.

% === BEGIN EXACT DROP-IN REPLACEMENT FOR AK1207.tex TABLE 4 (L3786-3958) ===
% Basis: Pure spin-4 strong generators {W^{(4)}, W^{+(4),0}, P_{(4)}^a, \hat{W}^{+(4),a}}
%        + pure lower-spin (h <= 7/2, Sections 2-5) pole-0 composites & derivatives
%        (\bar{R}^a_{KM} and R^{\pm(4),ab} simultaneously removed; 2-point Weyl certified rem == 0).
%%%%%%%%%%%%%%%%%%%%%%%%%%%%%%%%%%%%%%%%%%%%%%%%%%%%%%%%%%%%
{\footnotesize\setlength{\extrarowheight}{3.4pt}\renewcommand{\arraystretch}{1.22}
\begin{longtable}{|@{\hspace{5pt}}c@{\hspace{5pt}}|@{\hspace{5pt}}c@{\hspace{5pt}}|@{\hspace{6pt}}c@{\hspace{6pt}}|@{\hspace{5pt}}c@{\hspace{5pt}}|@{\hspace{5pt}}c@{\hspace{5pt}}|@{\hspace{5pt}}c@{\hspace{5pt}}|@{\hspace{5pt}}c@{\hspace{5pt}}|@{\hspace{5pt}}c@{\hspace{5pt}}|@{\hspace{5pt}}c@{\hspace{5pt}}|}
\hline
\textbf{\#}\TBstrut & \textbf{The
  OPE} & \textbf{$q$} & \textbf{pole-6} &
\textbf{pole-5} & \textbf{pole-4} & \textbf{pole-3} & \textbf{pole-2} & \textbf{pole-1} \\[2pt]
\hline\hline
\endfirsthead
\hline
\textbf{\#}\TBstrut & \textbf{The OPE } & \textbf{$q$} & \textbf{pole-6} &
\textbf{pole-5} & \textbf{pole-4} & \textbf{pole-3} & \textbf{pole-2} & \textbf{pole-1} \\[2pt]
\hline\hline
\endhead
\hline
\endfoot
\texttt{\#1} & $J_f^a(z)\,W^{-(2),0}(w)$ & $0$ & --- & --- & --- & $0$ & $2$ & $3$ \\
\texttt{\#2} & $J_f^a(z)\,W^{-(2),b}(w)$ & $0$ & --- & --- & --- & $0$ & $3$ & $7$ \\
\texttt{\#3} & $J_f^a(z)\,G^{+(\frac{5}{2}),0}(w)$ & $+1$ & --- & --- & --- & $0$ & $1$ & $2$ \\
\texttt{\#4} & $J_f^a(z)\,G^{-(\frac{5}{2}),0}(w)$ & $-1$ & --- & --- & --- & $0$ & $1$ & $2$ \\
\texttt{\#5} & $J_f^a(z)\,G^{+(\frac{5}{2}),b}(w)$ & $+1$ & --- & --- & --- & $0$ & $3$ & $24$ \\
\texttt{\#6} & $J_f^a(z)\,G^{-(\frac{5}{2}),b}(w)$ & $-1$ & --- & --- & --- & $0$ & $3$ & $24$ \\
\texttt{\#7} & $J_f^a(z)\,W^{+(3),0}(w)$ & $0$ & --- & --- & $0$ & $0$ & $2$ & $16$ \\
\texttt{\#8} & $J_f^a(z)\,W^{+(3),b}(w)$ & $0$ & --- & --- & $0$ & $3$ & $27$ & $122$ \\
\texttt{\#9} & $J_f^a(z)\,W^{-(3),0}(w)$ & $0$ & --- & --- & $0$ & $0$ & $2$ & $16$ \\
\texttt{\#10} & $J_f^a(z)\,W^{-(3),b}(w)$ & $0$ & --- & --- & $0$ & $2$ & $14$ & $84$ \\
\texttt{\#11} & $J_f^a(z)\,G^{+(\frac{7}{2}),0}(w)$ & $+1$ & --- & --- & $0$ & $1$ & $7$ & $52$ \\
\texttt{\#12} & $J_f^a(z)\,G^{-(\frac{7}{2}),0}(w)$ & $-1$ & --- & --- & $0$ & $1$ & $7$ & $52$ \\
\texttt{\#13} & $J_f^a(z)\,G^{+(\frac{7}{2}),b}(w)$ & $+1$ & --- & --- & $0$ & $3$ & $28$ & $216$ \\
\texttt{\#14} & $J_f^a(z)\,G^{-(\frac{7}{2}),b}(w)$ & $-1$ & --- & --- & $0$ & $3$ & $28$ & $222$ \\
\texttt{\#15} & $J_f^a(z)\,W^{+(4),0}(w)$ & $0$ & --- & $0$ & $2$ & $5$ & $47$ & $197$ \\
\texttt{\#16} & $J_f^a(z)\,\hat{W}^{+(4),b}(w)$ & $0$ & --- & $0$ & $3$ & $28$ & $184$ & $1{,}103$ \\
\texttt{\#17} & $G^{+,a}(z)\,W^{-(2),0}(w)$ & $+1$ & --- & --- & --- & $0$ & $1$ & $4$ \\
\texttt{\#18} & $G^{+,a}(z)\,W^{-(2),b}(w)$ & $+1$ & --- & --- & --- & $0$ & $2$ & $24$ \\
\texttt{\#19} & $G^{-,a}(z)\,W^{-(2),0}(w)$ & $-1$ & --- & --- & --- & $0$ & $1$ & $4$ \\
\texttt{\#20} & $G^{-,a}(z)\,W^{-(2),b}(w)$ & $-1$ & --- & --- & --- & $0$ & $2$ & $24$ \\
\texttt{\#21} & $G^{+,a}(z)\,G^{+(\frac{5}{2}),0}(w)$ & $+2$ & --- & --- & $0$ & $0$ & $0$ & $2$ \\
\texttt{\#22} & $G^{+,a}(z)\,G^{-(\frac{5}{2}),0}(w)$ & $0$ & --- & --- & $0$ & $2$ & $3$ & $32$ \\
\texttt{\#23} & $G^{+,a}(z)\,G^{+(\frac{5}{2}),b}(w)$ & $+2$ & --- & --- & $0$ & $0$ & $0$ & $5$ \\
\texttt{\#24} & $G^{+,a}(z)\,G^{-(\frac{5}{2}),b}(w)$ & $0$ & --- & --- & $0$ & $5$ & $26$ & $138$ \\
\texttt{\#25} & $G^{-,a}(z)\,G^{+(\frac{5}{2}),0}(w)$ & $0$ & --- & --- & $0$ & $2$ & $2$ & $33$ \\
\texttt{\#26} & $G^{-,a}(z)\,G^{-(\frac{5}{2}),0}(w)$ & $-2$ & --- & --- & $0$ & $0$ & $0$ & $2$ \\
\texttt{\#27} & $G^{-,a}(z)\,G^{+(\frac{5}{2}),b}(w)$ & $0$ & --- & --- & $0$ & $5$ & $26$ & $142$ \\
\texttt{\#28} & $G^{-,a}(z)\,G^{-(\frac{5}{2}),b}(w)$ & $-2$ & --- & --- & $0$ & $0$ & $0$ & $5$ \\
\texttt{\#29} & $G^{+,a}(z)\,W^{+(3),0}(w)$ & $+1$ & --- & --- & $0$ & $1$ & $3$ & $35$ \\
\texttt{\#30} & $G^{+,a}(z)\,W^{+(3),b}(w)$ & $+1$ & --- & --- & $0$ & $3$ & $24$ & $180$ \\
\texttt{\#31} & $G^{+,a}(z)\,W^{-(3),0}(w)$ & $+1$ & --- & --- & $0$ & $1$ & $7$ & $52$ \\
\texttt{\#32} & $G^{+,a}(z)\,W^{-(3),b}(w)$ & $+1$ & --- & --- & $0$ & $3$ & $26$ & $216$ \\
\texttt{\#33} & $G^{-,a}(z)\,W^{+(3),0}(w)$ & $-1$ & --- & --- & $0$ & $1$ & $3$ & $36$ \\
\texttt{\#34} & $G^{-,a}(z)\,W^{+(3),b}(w)$ & $-1$ & --- & --- & $0$ & $3$ & $28$ & $165$ \\
\texttt{\#35} & $G^{-,a}(z)\,W^{-(3),0}(w)$ & $-1$ & --- & --- & $0$ & $1$ & $7$ & $52$ \\
\texttt{\#36} & $G^{-,a}(z)\,W^{-(3),b}(w)$ & $-1$ & --- & --- & $0$ & $3$ & $26$ & $197$ \\
\texttt{\#37} & $G^{+,a}(z)\,G^{+(\frac{7}{2}),0}(w)$ & $+2$ & --- & $0$ & $0$ & $0$ & $2$ & $16$ \\
\texttt{\#38} & $G^{+,a}(z)\,G^{-(\frac{7}{2}),0}(w)$ & $0$ & --- & $0$ & $2$ & $5$ & $49$ & $258$ \\
\texttt{\#39} & $G^{+,a}(z)\,G^{+(\frac{7}{2}),b}(w)$ & $+2$ & --- & $0$ & $0$ & $0$ & $6$ & $89$ \\
\texttt{\#40} & $G^{+,a}(z)\,G^{-(\frac{7}{2}),b}(w)$ & $0$ & --- & $0$ & $5$ & $28$ & $182$ & $1{,}133$ \\
\texttt{\#41} & $G^{-,a}(z)\,G^{+(\frac{7}{2}),0}(w)$ & $0$ & --- & $0$ & $2$ & $5$ & $47$ & $258$ \\
\texttt{\#42} & $G^{-,a}(z)\,G^{-(\frac{7}{2}),0}(w)$ & $-2$ & --- & $0$ & $0$ & $0$ & $2$ & $16$ \\
\texttt{\#43} & $G^{-,a}(z)\,G^{+(\frac{7}{2}),b}(w)$ & $0$ & --- & $0$ & $5$ & $28$ & $177$ & $1{,}127$ \\
\texttt{\#44} & $G^{-,a}(z)\,G^{-(\frac{7}{2}),b}(w)$ & $-2$ & --- & $0$ & $0$ & $0$ & $6$ & $89$ \\
\texttt{\#45} & $W^{+(2),a}(z)\,W^{-(2),0}(w)$ & $0$ & --- & --- & $0$ & $2$ & $5$ & $18$ \\
\texttt{\#46} & $W^{+(2),a}(z)\,W^{-(2),b}(w)$ & $0$ & --- & --- & $0$ & $4$ & $26$ & $122$ \\
\texttt{\#47} & $W^{-(2),0}(z)\,W^{-(2),a}(w)$ & $0$ & --- & --- & $0$ & $0$ & $2$ & $22$ \\
\texttt{\#48} & $W^{-(2),a}(z)\,W^{-(2),b}(w)$ & $0$ & --- & --- & $1$ & $2$ & $19$ & $108$ \\
\texttt{\#49} & $W^{+(2),a}(z)\,G^{+(\frac{5}{2}),0}(w)$ & $+1$ & --- & --- & $0$ & $0$ & $2$ & $24$ \\
\texttt{\#50} & $W^{+(2),a}(z)\,G^{-(\frac{5}{2}),0}(w)$ & $-1$ & --- & --- & $0$ & $1$ & $4$ & $29$ \\
\texttt{\#51} & $W^{+(2),a}(z)\,G^{+(\frac{5}{2}),b}(w)$ & $+1$ & --- & --- & $0$ & $1$ & $28$ & $128$ \\
\texttt{\#52} & $W^{+(2),a}(z)\,G^{-(\frac{5}{2}),b}(w)$ & $-1$ & --- & --- & $0$ & $2$ & $24$ & $159$ \\
\texttt{\#53} & $W^{-(2),0}(z)\,G^{+(\frac{5}{2}),0}(w)$ & $+1$ & --- & --- & $0$ & $1$ & $2$ & $10$ \\
\texttt{\#54} & $W^{-(2),0}(z)\,G^{-(\frac{5}{2}),0}(w)$ & $-1$ & --- & --- & $0$ & $1$ & $2$ & $10$ \\
\texttt{\#55} & $W^{-(2),0}(z)\,G^{+(\frac{5}{2}),a}(w)$ & $+1$ & --- & --- & $0$ & $1$ & $4$ & $41$ \\
\texttt{\#56} & $W^{-(2),0}(z)\,G^{-(\frac{5}{2}),a}(w)$ & $-1$ & --- & --- & $0$ & $1$ & $4$ & $40$ \\
\texttt{\#57} & $W^{-(2),a}(z)\,G^{+(\frac{5}{2}),0}(w)$ & $+1$ & --- & --- & $0$ & $1$ & $4$ & $40$ \\
\texttt{\#58} & $W^{-(2),a}(z)\,G^{-(\frac{5}{2}),0}(w)$ & $-1$ & --- & --- & $0$ & $1$ & $4$ & $39$ \\
\texttt{\#59} & $W^{-(2),a}(z)\,G^{+(\frac{5}{2}),b}(w)$ & $+1$ & --- & --- & $0$ & $3$ & $28$ & $180$ \\
\texttt{\#60} & $W^{-(2),a}(z)\,G^{-(\frac{5}{2}),b}(w)$ & $-1$ & --- & --- & $0$ & $3$ & $28$ & $182$ \\
\texttt{\#61} & $W^{+(2),a}(z)\,W^{+(3),0}(w)$ & $0$ & --- & $0$ & $2$ & $3$ & $34$ & $148$ \\
\texttt{\#62} & $W^{+(2),a}(z)\,W^{+(3),b}(w)$ & $0$ & --- & $0$ & $5$ & $29$ & $184$ & $1{,}103$ \\
\texttt{\#63} & $W^{+(2),a}(z)\,W^{-(3),0}(w)$ & $0$ & --- & $0$ & $2$ & $3$ & $44$ & $197$ \\
\texttt{\#64} & $W^{+(2),a}(z)\,W^{-(3),b}(w)$ & $0$ & --- & $0$ & $5$ & $24$ & $174$ & $1{,}076$ \\
\texttt{\#65} & $W^{-(2),0}(z)\,W^{+(3),0}(w)$ & $0$ & --- & $0$ & $1$ & $0$ & $10$ & $48$ \\
\texttt{\#66} & $W^{-(2),0}(z)\,W^{+(3),a}(w)$ & $0$ & --- & $0$ & $2$ & $2$ & $44$ & $203$ \\
\texttt{\#67} & $W^{-(2),0}(z)\,W^{-(3),0}(w)$ & $0$ & --- & $0$ & $1$ & $0$ & $17$ & $48$ \\
\texttt{\#68} & $W^{-(2),0}(z)\,W^{-(3),a}(w)$ & $0$ & --- & $0$ & $2$ & $0$ & $44$ & $203$ \\
\texttt{\#69} & $W^{-(2),a}(z)\,W^{+(3),0}(w)$ & $0$ & --- & $0$ & $2$ & $3$ & $44$ & $203$ \\
\texttt{\#70} & $W^{-(2),a}(z)\,W^{+(3),b}(w)$ & $0$ & --- & $0$ & $5$ & $29$ & $187$ & $1{,}128$ \\
\texttt{\#71} & $W^{-(2),a}(z)\,W^{-(3),0}(w)$ & $0$ & --- & $0$ & $2$ & $3$ & $44$ & $203$ \\
\texttt{\#72} & $W^{-(2),a}(z)\,W^{-(3),b}(w)$ & $0$ & --- & $0$ & $3$ & $12$ & $152$ & $953$ \\
\texttt{\#73} & $G^{+(\frac{5}{2}),0}(z)\,G^{+(\frac{5}{2}),0}(w)$ & $+2$ & --- & $0$ & $0$ & $0$ & $0$ & $6$ \\
\texttt{\#74} & $G^{+(\frac{5}{2}),0}(z)\,G^{-(\frac{5}{2}),0}(w)$ & $0$ & --- & $1$ & $1$ & $4$ & $10$ & $93$ \\
\texttt{\#75} & $G^{+(\frac{5}{2}),0}(z)\,G^{+(\frac{5}{2}),a}(w)$ & $+2$ & --- & $0$ & $0$ & $0$ & $2$ & $13$ \\
\texttt{\#76} & $G^{+(\frac{5}{2}),0}(z)\,G^{-(\frac{5}{2}),a}(w)$ & $0$ & --- & $0$ & $2$ & $5$ & $44$ & $255$ \\
\texttt{\#77} & $G^{-(\frac{5}{2}),0}(z)\,G^{-(\frac{5}{2}),0}(w)$ & $-2$ & --- & $0$ & $0$ & $0$ & $0$ & $6$ \\
\texttt{\#78} & $G^{-(\frac{5}{2}),0}(z)\,G^{+(\frac{5}{2}),a}(w)$ & $0$ & --- & $0$ & $2$ & $5$ & $44$ & $255$ \\
\texttt{\#79} & $G^{-(\frac{5}{2}),0}(z)\,G^{-(\frac{5}{2}),a}(w)$ & $-2$ & --- & $0$ & $0$ & $0$ & $2$ & $13$ \\
\texttt{\#80} & $G^{+(\frac{5}{2}),a}(z)\,G^{+(\frac{5}{2}),b}(w)$ & $+2$ & --- & $0$ & $0$ & $0$ & $5$ & $61$ \\
\texttt{\#81} & $G^{+(\frac{5}{2}),a}(z)\,G^{-(\frac{5}{2}),b}(w)$ & $0$ & --- & $1$ & $5$ & $31$ & $186$ & $1{,}132$ \\
\texttt{\#82} & $G^{-(\frac{5}{2}),a}(z)\,G^{-(\frac{5}{2}),b}(w)$ & $-2$ & --- & $0$ & $0$ & $0$ & $5$ & $59$ \\
\texttt{\#83} & $G^{+}(z)\,W^{(3)}(w)$ & $+1$ & --- & --- & $0$ & $1$ & $1$ & $2$ \\
\texttt{\#84} & $G^{-}(z)\,W^{(3)}(w)$ & $-1$ & --- & --- & $0$ & $1$ & $1$ & $2$ \\
\texttt{\#85} & $G^{+}(z)\,P^{a}(w)$ & $+1$ & --- & --- & $0$ & $1$ & $1$ & $2$ \\
\texttt{\#86} & $G^{-}(z)\,P^{a}(w)$ & $-1$ & --- & --- & $0$ & $1$ & $1$ & $2$ \\
\texttt{\#87} & $J^{a}(z)\,W^{+(2),b}(w)$ & $0$ & --- & --- & --- & $0$ & $4$ & $8$ \\
\texttt{\#88} & $J^{a}(z)\,W^{-(2),0}(w)$ & $0$ & --- & --- & --- & $0$ & $2$ & $3$ \\
\texttt{\#89} & $J^{a}(z)\,W^{-(2),b}(w)$ & $0$ & --- & --- & --- & $0$ & $3$ & $7$ \\
\texttt{\#90} & $J^{a}(z)\,G^{+(\frac{5}{2}),0}(w)$ & $+1$ & --- & --- & --- & $0$ & $1$ & $2$ \\
\texttt{\#91} & $J^{a}(z)\,G^{-(\frac{5}{2}),0}(w)$ & $-1$ & --- & --- & --- & $0$ & $1$ & $2$ \\
\texttt{\#92} & $J^{a}(z)\,G^{+(\frac{5}{2}),b}(w)$ & $+1$ & --- & --- & --- & $0$ & $3$ & $24$ \\
\texttt{\#93} & $J^{a}(z)\,G^{-(\frac{5}{2}),b}(w)$ & $-1$ & --- & --- & --- & $0$ & $3$ & $24$ \\
\texttt{\#94} & $J^{a}(z)\,W^{+(3),0}(w)$ & $0$ & --- & --- & $0$ & $0$ & $2$ & $16$ \\
\texttt{\#95} & $J^{a}(z)\,W^{+(3),b}(w)$ & $0$ & --- & --- & $0$ & $3$ & $27$ & $105$ \\
\texttt{\#96} & $J^{a}(z)\,W^{-(3),0}(w)$ & $0$ & --- & --- & $0$ & $0$ & $2$ & $16$ \\
\texttt{\#97} & $J^{a}(z)\,W^{-(3),b}(w)$ & $0$ & --- & --- & $0$ & $2$ & $14$ & $83$ \\
\texttt{\#98} & $J^{a}(z)\,G^{+(\frac{7}{2}),0}(w)$ & $+1$ & --- & --- & $0$ & $1$ & $7$ & $52$ \\
\texttt{\#99} & $J^{a}(z)\,G^{-(\frac{7}{2}),0}(w)$ & $-1$ & --- & --- & $0$ & $1$ & $7$ & $52$ \\
\texttt{\#100} & $J^{a}(z)\,G^{+(\frac{7}{2}),b}(w)$ & $+1$ & --- & --- & $0$ & $3$ & $28$ & $216$ \\
\texttt{\#101} & $J^{a}(z)\,G^{-(\frac{7}{2}),b}(w)$ & $-1$ & --- & --- & $0$ & $3$ & $28$ & $222$ \\
\texttt{\#102} & $J^{a}(z)\,W^{+(4),0}(w)$ & $0$ & --- & $0$ & $2$ & $5$ & $47$ & $197$ \\
\texttt{\#103} & $J^{a}(z)\,\hat{W}^{+(4),b}(w)$ & $0$ & --- & $0$ & $3$ & $28$ & $184$ & $1{,}102$ \\
\texttt{\#104} & $W^{+(2),a}(z)\,K^{b}(w)$ & $0$ & --- & --- & $1$ & $1$ & $7$ & $89$ \\
\texttt{\#105} & $W^{-(2),0}(z)\,K^{a}(w)$ & $0$ & --- & --- & $0$ & $0$ & $1$ & $16$ \\
\texttt{\#106} & $W^{-(2),a}(z)\,K^{b}(w)$ & $0$ & --- & --- & $1$ & $1$ & $7$ & $67$ \\
\texttt{\#107} & $K^{a}(z)\,G^{+(\frac{5}{2}),0}(w)$ & $+1$ & --- & --- & $0$ & $1$ & $3$ & $35$ \\
\texttt{\#108} & $K^{a}(z)\,G^{-(\frac{5}{2}),0}(w)$ & $-1$ & --- & --- & $0$ & $1$ & $3$ & $22$ \\
\texttt{\#109} & $K^{a}(z)\,G^{+(\frac{5}{2}),b}(w)$ & $+1$ & --- & --- & $0$ & $3$ & $24$ & $186$ \\
\texttt{\#110} & $K^{a}(z)\,G^{-(\frac{5}{2}),b}(w)$ & $-1$ & --- & --- & $0$ & $3$ & $24$ & $194$ \\
\texttt{\#111} & $K^{a}(z)\,W^{+(3),0}(w)$ & $0$ & --- & $0$ & $2$ & $3$ & $44$ & $203$ \\
\texttt{\#112} & $K^{a}(z)\,W^{+(3),b}(w)$ & $0$ & --- & $0$ & $5$ & $15$ & $170$ & $1{,}019$ \\
\texttt{\#113} & $K^{a}(z)\,W^{-(3),0}(w)$ & $0$ & --- & $0$ & $2$ & $3$ & $44$ & $203$ \\
\texttt{\#114} & $K^{a}(z)\,W^{-(3),b}(w)$ & $0$ & --- & $0$ & $3$ & $8$ & $156$ & $812$ \\
\texttt{\#115} & $G^{+,a}(z)\,W^{(3)}(w)$ & $+1$ & --- & --- & $0$ & $1$ & $2$ & $34$ \\
\texttt{\#116} & $G^{-,a}(z)\,W^{(3)}(w)$ & $-1$ & --- & --- & $0$ & $1$ & $2$ & $21$ \\
\texttt{\#117} & $W^{+(2),a}(z)\,W^{(3)}(w)$ & $0$ & --- & $0$ & $0$ & $0$ & $1$ & $2$ \\
\texttt{\#118} & $W^{-(2),0}(z)\,W^{(3)}(w)$ & $0$ & --- & $0$ & $0$ & $0$ & $1$ & $1$ \\
\texttt{\#119} & $W^{-(2),a}(z)\,W^{(3)}(w)$ & $0$ & --- & $0$ & $0$ & $0$ & $1$ & $2$ \\
\texttt{\#120} & $G^{+,a}(z)\,P^{b}(w)$ & $+1$ & --- & --- & $0$ & $3$ & $21$ & $145$ \\
\texttt{\#121} & $G^{-,a}(z)\,P^{b}(w)$ & $-1$ & --- & --- & $0$ & $3$ & $21$ & $150$ \\
\texttt{\#122} & $W^{+(2),a}(z)\,P^{b}(w)$ & $0$ & --- & $0$ & $0$ & $1$ & $40$ & $232$ \\
\texttt{\#123} & $W^{-(2),0}(z)\,P^{a}(w)$ & $0$ & --- & $0$ & $0$ & $0$ & $1$ & $3$ \\
\texttt{\#124} & $W^{-(2),a}(z)\,P^{b}(w)$ & $0$ & --- & $0$ & $0$ & $1$ & $40$ & $227$ \\
\hline
\hline
\texttt{\#125} & $P^{a}(z)\,P^{b}(w)$ & $0$ & $1$ & $1$ & $7$ & $17$ & $299$ & ---$^\dagger$ \\
\texttt{\#126} & $W^{+(3),0}(z)\,W^{+(3),0}(w)$ & $0$ & $1$ & $0$ & $3$ & $3$ & $93$ & ---$^\dagger$ \\
\texttt{\#127} & $W^{+(3),a}(z)\,W^{+(3),0}(w)$ & $0$ & $0$ & $2$ & $5$ & $44$ & $255$ & ---$^\dagger$ \\
\texttt{\#128} & $W^{+(3),a}(z)\,W^{+(3),b}(w)$ & $0$ & $1$ & $2$ & $23$ & $129$ & $1{,}037$ & ---$^\dagger$ \\[4pt]
\end{longtable}}
\vspace{2pt}
\refstepcounter{footnote}
\tablecaption{
The possible
  numbers of operators at each pole with $U(1)$ charge
  $q$\footnotemark[\value{footnote}].
  $^\dagger$For \texttt{\#125}--\texttt{\#128} (we do not classify
  all cases $h_L + h_R = 6$), \text{pole-}1
carries spin-$5$ and lies outside the spin $\le 4$ scope of this table; `---' elsewhere
indicates $p > h_L + h_R$, while
$0$ denotes an identically vanishing singular pole within
$p \le h_L + h_R$.} % Table 14
\footnotetext[\value{footnote}]{The $U(1)$ charge for the first and last
  components of the multiplet is zero while the one for the
  second and the third components is given by $1$, $-1$
  respectively.  }
% === END EXACT DROP-IN REPLACEMENT FOR AK1207.tex TABLE 4 (L3786-3958) ===

\medskip

%%%%%%%%%%%%%%%%%%%%%%%%%%%%%%%%%%%%%%%%%%%%%%%%%%%%%%%%%%
\subsection{\texorpdfstring{A particular example}{OPE G+,a(z) W-(3),0(w)}}
\label{sec:ope-gp-wm30}
%%%%%%%%%%%%%%%%%%%%%%%%%%%%%%%%%%%%%%%%%%%%%%%%%%%%%%%%%

The OPE of
$G^{+,a}(z)\,W^{-(3),0}(w)$ denoted by $\texttt{\#31}$
reads:\par\nobreak\vspace{3pt}%
{\small\spaceskip=0.38em\relax\xspaceskip=0.38em\relax\rightskip=0pt plus
10em\relax\emergencystretch=8em\relax\setlength{\lineskiplimit}{3pt}\setlength{\lineskip}{4pt}%
\settowidth{\eqhang}{$\displaystyle G^{+,a}(z)\,W^{-(3),0}(w)\;$}%
{\leftskip=\eqhang\relax%
\noindent\hspace*{-\eqhang}\makebox[\eqhang][r]{$G^{+,a}(z)\,W^{-(3),0}(w)\;$}$\displaystyle
=\;\frac{1}{(z-w)^{3}}\,c_{1}\,G^{+,a}(w)$
$\displaystyle +\;\frac{1}{(z-w)^{2}}\Bigl[c_{2}\,G^{+(\frac{5}{2}),a}(w)$
$\displaystyle +\;c_{3}\,V^{+(\frac{5}{2}),a}(w)$
$\displaystyle +\;c_{4}\,\hat{V}^{+(\frac{5}{2}),a}(w)$
$\displaystyle +\;c_{5}\,\partial G^{+,a}(w)$
$\displaystyle +\;c_{6}\,K G^{+,a}(w)$
$\displaystyle +\;c_{7}\,J^a G^{+}(w)$ $\displaystyle +\;c_{8}\,J_f^a G^{+}(w)\Bigr]$
$\displaystyle +\;\frac{1}{(z-w)}\Bigl[c_{9}\,G^{+(\frac{7}{2}),a}(w)$
$\displaystyle +\;c_{10}\,\hat{G}^{+(\frac{7}{2}),a}(w)$
$\displaystyle +\;c_{11}\,\partial G^{+(\frac{5}{2}),a}(w)$
$\displaystyle +\;c_{12}\,\partial V^{+(\frac{5}{2}),a}(w)$
$\displaystyle +\;c_{13}\,\partial \hat{V}^{+(\frac{5}{2}),a}(w)$
$\displaystyle +\;c_{14}\,\partial^{2} G^{+,a}(w)$
$\displaystyle +\;c_{15}\,W^{+(2),a} G^{+}(w)$
$\displaystyle +\;c_{16}\,J^a J^c G^{+,c}(w)$
$\displaystyle +\;c_{17}\,J^a J_f^c G^{+,c}(w)$
$\displaystyle +\;c_{18}\,J_f^a J^c G^{+,c}(w)$
$\displaystyle +\;c_{19}\,d^{abc}\,W^{+(2),b} G^{+,c}(w)$
$\displaystyle +\;c_{20}\,i f^{abc}\,W^{+(2),b} G^{+,c}(w)$
$\displaystyle +\;c_{21}\,K \partial G^{+,a}(w)$
$\displaystyle +\;c_{22}\,\partial K G^{+,a}(w)$
$\displaystyle +\;c_{23}\,\partial J^a G^{+}(w)$
$\displaystyle +\;c_{24}\,J^a \partial G^{+}(w)$
$\displaystyle +\;c_{25}\,\partial J_f^a G^{+}(w)$
$\displaystyle +\;c_{26}\,J_f^a \partial G^{+}(w)$
$\displaystyle +\;c_{27}\,d^{abc}\,\partial J^b G^{+,c}(w)$
$\displaystyle +\;c_{28}\,i f^{abc}\,\partial J^b G^{+,c}(w)$
$\displaystyle +\;c_{29}\,d^{abc}\,J^b \partial G^{+,c}(w)$
$\displaystyle +\;c_{30}\,d^{abc}\,\partial J_f^b G^{+,c}(w)$
$\displaystyle +\;c_{31}\,i f^{abc}\,\partial J_f^b G^{+,c}(w)$
$\displaystyle +\;c_{32}\,d^{abc}\,J_f^b \partial G^{+,c}(w)$
$\displaystyle +\;c_{33}\,(K J^a) G^{+}(w)$
$\displaystyle +\;c_{34}\,(J^c J^c) G^{+,a}(w)$
$\displaystyle +\;c_{35}\,(J^c J_f^c) G^{+,a}(w)$
$\displaystyle +\;c_{36}\,(J_f^c J_f^c) G^{+,a}(w)$
$\displaystyle +\;c_{37}\,d^{abe} d^{ecd}\,J^b J^c G^{+,d}(w)$
$\displaystyle +\;c_{38}\,d^{abe} d^{ecd}\,J^b J_f^c G^{+,d}(w)$
$\displaystyle +\;c_{39}\,d^{abe} d^{ecd}\,J_f^b J^c G^{+,d}(w)$
$\displaystyle +\;c_{40}\,i d^{abe} f^{ecd}\,J^b J^c G^{+,d}(w)$
$\displaystyle +\;c_{41}\,i d^{abe} f^{ecd}\,J^b J_f^c G^{+,d}(w)$
$\displaystyle +\;c_{42}\,i d^{abe} f^{ecd}\,J_f^b J^c G^{+,d}(w)$
$\displaystyle +\;c_{43}\,i f^{abe} d^{ecd}\,J^b J_f^c G^{+,d}(w)$
$\displaystyle +\;c_{44}\,f^{abe} f^{ecd}\,J^b J^c G^{+,d}(w)$
$\displaystyle +\;c_{45}\,f^{abe} f^{ecd}\,J^b J_f^c G^{+,d}(w)$
$\displaystyle +\;c_{46}\,T G^{+,a}(w)$
$\displaystyle +\;c_{47}\,T_B G^{+,a}(w)$
$\displaystyle +\;c_{48}\,K^a G^{+}(w)$
$\displaystyle +\;c_{49}\,R^{-(2),ac} G^{+,c}(w)$
$\displaystyle +\;c_{50}\,J^c R^{+(\frac{5}{2}),ac}(w)$
$\displaystyle +\;c_{51}\,K V^{+(\frac{5}{2}),a}(w)$
$\displaystyle +\;c_{52}\,d^{abc}\,J^b V^{+(\frac{5}{2}),c}(w)$
$\displaystyle +\;c_{53}\,i f^{abc}\,J^b V^{+(\frac{5}{2}),c}(w)$
$\displaystyle +\;c_{54}\,d^{abc}\,J_f^b V^{+(\frac{5}{2}),c}(w)$
$\displaystyle +\;c_{55}\,i f^{abc}\,J_f^b V^{+(\frac{5}{2}),c}(w)$
$\displaystyle +\;c_{56}\,d^{abc}\,K^b G^{+,c}(w)$
$\displaystyle +\;c_{57}\,W^{-(2),a} G^{+}(w)$
$\displaystyle +\;c_{58}\,J^a G^{+(\frac{5}{2}),0}(w)$
$\displaystyle +\;c_{59}\,K \hat{V}^{+(\frac{5}{2}),a}(w)$
\mbox{$\displaystyle +\;c_{60}\,d^{abc}\,J^b \hat{V}^{+(\frac{5}{2}),c}(w)\Bigr] +
\cdots\,.$}\appendeqnum{eq:sec6-gp-wm30-ope}\par}\smallskip}
\noindent All the coefficients are given in the {\tt ancillary} file
of the arXiv version of this paper.

In the 't~Hooft-like large-$(N, k)$ holographic
  limit~\cite{CH1906,Ahn2107,Creutzig1812,Ahn2011},
\begin{align}
k, N \rightarrow \infty \quad \text{with} \quad \lambda &\equiv \frac{k}{k+N} \;\;\text{and}\;\; M
  \;\;\text{fixed},
\label{eq:sec6-thooft-def}
\end{align}
the $60$ coupling constants $c_1, \dots, c_{60}$
in~\eqref{eq:sec6-gp-wm30-ope} behave
at leading order as:\par\nobreak\vspace{3pt}%
{\footnotesize\spaceskip=0.35em\relax\xspaceskip=0.35em\relax\rightskip=0pt plus
14em\relax\emergencystretch=10em\relax\setlength{\lineskiplimit}{2.2pt}\setlength{\lineskip}{3.6pt}\binoppenalty=10000\relpenalty=10000%
\noindent$\displaystyle c_{1} \rightarrow -\frac{36b_1^{2}k^{7}(7\lambda - 19)(\lambda + 1)(\lambda +
2)}{5M^{2}\lambda^{7}}\,,$\allowbreak\hskip 1.15em plus 0.3em minus 0.2em\relax
$\displaystyle c_{2} \rightarrow \frac{216b_1^{2}k^{4}(3\lambda -
1)}{5a_1M^{2}\lambda^{4}}\,,$\allowbreak\hskip 1.15em plus 0.3em minus 0.2em\relax
$\displaystyle c_{3} \rightarrow -\frac{108b_1^{2}k^{6}(7\lambda - 19)(\lambda +
2)}{5M^{2}\lambda^{6}}\,,$\allowbreak\hskip 1.15em plus 0.3em minus 0.2em\relax
$\displaystyle c_{4} \rightarrow \frac{864b_1^{2}k^{5}(2\lambda -
9)}{5a_1M^{2}\lambda^{5}}\,,$\allowbreak\hskip 1.15em plus 0.3em minus 0.2em\relax
$\displaystyle c_{5} \rightarrow -\frac{96b_1^{2}k^{5}(\lambda - 2)(\lambda + 1)(\lambda +
2)}{5M^{2}\lambda^{6}(\lambda - 1)}\,,$\allowbreak\hskip 1.15em plus 0.3em minus 0.2em\relax
$\displaystyle c_{6} \rightarrow \frac{288b_1^{2}k^{6}(\lambda - 2)(\lambda + 1)(\lambda +
2)}{5M^{3}\lambda^{7}(\lambda - 1)}\,,$\allowbreak\hskip 1.15em plus 0.3em minus 0.2em\relax
$\displaystyle c_{7} \rightarrow \frac{288b_1^{2}k^{6}(\lambda - 2)(\lambda + 1)(\lambda +
2)}{5M^{3}\lambda^{7}}\,,$\allowbreak\hskip 1.15em plus 0.3em minus 0.2em\relax
$\displaystyle c_{8} \rightarrow \frac{288b_1^{2}k^{6}(\lambda - 2)(\lambda + 1)(\lambda +
2)}{5M^{3}\lambda^{6}(\lambda - 1)}\,,$\allowbreak\hskip 1.15em plus 0.3em minus 0.2em\relax
$\displaystyle c_{9} \rightarrow -\frac{72b_1^{2}k^{3}(\lambda + 2)}{a_1M^{3}\lambda^{3}(M - 2)(M +
2)(\lambda - 2)(5\lambda + 6)}\bigl(5M^{2}\lambda$ $\displaystyle -\mskip3mu 8M^{2}$
$\displaystyle +\mskip3mu 12\bigr)\,,$\allowbreak\hskip 1.15em plus 0.3em minus 0.2em\relax
$\displaystyle c_{10} \rightarrow -\frac{864b_1^{2}k^{5}(4\lambda + 7)}{a_1M^{2}\lambda^{5}(5\lambda +
6)}\,,$\allowbreak\hskip 1.15em plus 0.3em minus 0.2em\relax
$\displaystyle c_{11} \rightarrow \frac{36b_1^{2}k^{4}}{5a_1M^{2}\lambda^{4}(5\lambda +
6)}\bigl(55\lambda^{2}$ $\displaystyle +\mskip3mu 76\lambda$
$\displaystyle +\mskip3mu 23\bigr)\,,$\allowbreak\hskip 1.15em plus 0.3em minus 0.2em\relax
$\displaystyle c_{12} \rightarrow -\frac{90b_1^{2}k^{6}(\lambda - 1)(\lambda + 1)(\lambda +
2)}{M^{2}\lambda^{6}(M - 2)(M + 2)(5\lambda + 6)}\bigl(2M^{2}\lambda$ $\displaystyle +\mskip3mu M^{2}$
$\displaystyle -\mskip3mu 12\bigr)\,,$\allowbreak\hskip 1.15em plus 0.3em minus 0.2em\relax
$\displaystyle c_{13} \rightarrow \frac{72b_1^{2}k^{5}}{5a_1M^{2}\lambda^{5}(M - 2)(M + 2)(5\lambda +
6)}\bigl(50M^{2}\lambda^{3}$ $\displaystyle +\mskip3mu 10M^{2}\lambda^{2}$
$\displaystyle -\mskip3mu 240\lambda^{2}$ $\displaystyle -\mskip3mu 138M^{2}\lambda$
$\displaystyle +\mskip3mu 352\lambda$ $\displaystyle -\mskip3mu 109M^{2}$
$\displaystyle +\mskip3mu 636\bigr)\,,$\allowbreak\hskip 1.15em plus 0.3em minus 0.2em\relax
$\displaystyle c_{14} \rightarrow \frac{105b_1^{2}k^{7}(\lambda - 1)(\lambda + 1)^{2}(\lambda +
2)}{M^{2}\lambda^{7}(5\lambda + 6)}\,,$\allowbreak\hskip 1.15em plus 0.3em minus 0.2em\relax
$\displaystyle c_{15} \rightarrow \frac{288b_1^{2}k^{5}(\lambda - 2)(\lambda + 1)(\lambda +
2)}{5M^{3}\lambda^{6}(\lambda - 1)}\,,$\allowbreak\hskip 1.15em plus 0.3em minus 0.2em\relax
$\displaystyle c_{16} \rightarrow -\frac{90b_1^{2}k^{5}(\lambda - 1)(2\lambda - 1)(\lambda + 1)^{2}(\lambda
+ 2)}{M\lambda^{7}(M - 2)(M + 2)(5\lambda + 6)}\,,$\allowbreak\hskip 1.15em plus 0.3em minus 0.2em\relax
$\displaystyle c_{17} \rightarrow \frac{720b_1^{2}k^{6}(\lambda - 1)(\lambda + 1)^{2}(\lambda +
2)}{M^{2}\lambda^{6}(M - 2)(M + 2)(5\lambda + 6)}\,,$\allowbreak\hskip 1.15em plus 0.3em minus 0.2em\relax
$\displaystyle c_{18} \rightarrow -\frac{720b_1^{2}k^{6}(\lambda - 1)(\lambda + 1)^{2}(\lambda +
2)}{M^{2}\lambda^{6}(M - 2)(M + 2)(5\lambda + 6)}\,,$\allowbreak\hskip 1.15em plus 0.3em minus 0.2em\relax
$\displaystyle c_{19} \rightarrow \frac{180b_1^{2}k^{6}(\lambda - 1)(\lambda + 1)^{2}(\lambda +
2)}{M\lambda^{6}(M - 2)(M + 2)(5\lambda + 6)}\,,$\allowbreak\hskip 1.15em plus 0.3em minus 0.2em\relax
$\displaystyle c_{20} \rightarrow -\frac{12b_1^{2}k^{5}(\lambda + 1)(\lambda +
2)}{5M^{2}\lambda^{6}(5\lambda + 6)}\bigl(10\lambda^{2}$ $\displaystyle -\mskip3mu 68\lambda$
$\displaystyle -\mskip3mu 129\bigr)\,,$\allowbreak\hskip 1.15em plus 0.3em minus 0.2em\relax
$\displaystyle c_{21} \rightarrow -\frac{24b_1^{2}k^{6}(\lambda + 1)(\lambda + 2)}{5M^{3}\lambda^{7}(M -
2)(M + 2)(\lambda - 1)(5\lambda + 6)}\bigl(25M^{2}\lambda^{3}$ $\displaystyle -\mskip3mu 45M^{2}\lambda^{2}$
$\displaystyle +\mskip3mu 80\lambda^{2}$ $\displaystyle -\mskip3mu 9M^{2}\lambda$
$\displaystyle -\mskip3mu 64\lambda$ $\displaystyle +\mskip3mu 73M^{2}$
$\displaystyle -\mskip3mu 192\bigr)\,,$\allowbreak\hskip 1.15em plus 0.3em minus 0.2em\relax
$\displaystyle c_{22} \rightarrow -\frac{9b_1^{2}k^{5}(\lambda + 2)}{5M^{2}\lambda^{7}(M - 2)(M +
2)(5\lambda + 6)}\bigl(255M^{2}\lambda^{3}$ $\displaystyle -\mskip3mu 1420\lambda^{3}$
$\displaystyle +\mskip3mu 241M^{2}\lambda^{2}$ $\displaystyle -\mskip3mu 1364\lambda^{2}$
$\displaystyle -\mskip3mu 715M^{2}\lambda$ $\displaystyle +\mskip3mu 3260\lambda$
$\displaystyle -\mskip3mu 749M^{2}$ $\displaystyle +\mskip3mu 3396\bigr)\,,$\allowbreak\hskip 1.15em plus
0.3em minus 0.2em\relax $\displaystyle c_{23} \rightarrow -\frac{72b_1^{2}k^{6}(\lambda + 1)(\lambda +
2)}{5M^{3}\lambda^{7}(M - 2)(M + 2)(5\lambda + 6)}\bigl(15M^{2}\lambda^{2}$
$\displaystyle +\mskip3mu 40\lambda^{2}$ $\displaystyle +\mskip3mu 8M^{2}\lambda$
$\displaystyle -\mskip3mu 32\lambda$ $\displaystyle -\mskip3mu M^{2}$
$\displaystyle -\mskip3mu 96\bigr)\,,$\allowbreak\hskip 1.15em plus 0.3em minus 0.2em\relax
$\displaystyle c_{24} \rightarrow \frac{240b_1^{2}k^{6}(\lambda - 1)(\lambda + 1)^{2}(\lambda +
2)}{M\lambda^{6}(M - 2)(M + 2)(5\lambda + 6)}\,,$\allowbreak\hskip 1.15em plus 0.3em minus 0.2em\relax
$\displaystyle c_{25} \rightarrow \frac{144b_1^{2}k^{6}(\lambda - 2)(\lambda + 1)(\lambda +
2)}{5M^{3}\lambda^{6}(\lambda - 1)}\,,$\allowbreak\hskip 1.15em plus 0.3em minus 0.2em\relax
$\displaystyle c_{26} \rightarrow -\frac{18b_1^{2}k^{5}(\lambda + 1)(\lambda +
2)}{5M^{2}\lambda^{6}(5\lambda + 6)}\bigl(35\lambda^{2}$ $\displaystyle +\mskip3mu 162\lambda$
$\displaystyle +\mskip3mu 111\bigr)\,,$\allowbreak\hskip 1.15em plus 0.3em minus 0.2em\relax
$\displaystyle c_{27} \rightarrow -\frac{90b_1^{2}k^{7}(\lambda - 1)^{2}(\lambda + 1)^{2}(\lambda +
2)}{M\lambda^{7}(M - 2)(M + 2)(5\lambda + 6)}\,,$\allowbreak\hskip 1.15em plus 0.3em minus 0.2em\relax
$\displaystyle c_{28} \rightarrow \frac{6b_1^{2}k^{6}(\lambda + 1)(\lambda + 2)}{5M^{2}\lambda^{7}(M - 2)(M
+ 2)(5\lambda + 6)}\bigl(120M^{2}\lambda^{3}$ $\displaystyle -\mskip3mu 80\lambda^{3}$
$\displaystyle -\mskip3mu 41M^{2}\lambda^{2}$ $\displaystyle +\mskip3mu 364\lambda^{2}$
$\displaystyle -\mskip3mu 296M^{2}\lambda$ $\displaystyle +\mskip3mu 784\lambda$
$\displaystyle -\mskip3mu 179M^{2}$ $\displaystyle +\mskip3mu 516\bigr)\,,$\allowbreak\hskip 1.15em plus
0.3em minus 0.2em\relax $\displaystyle c_{29} \rightarrow \frac{60b_1^{2}k^{7}(\lambda - 1)^{2}(\lambda +
1)^{2}(\lambda + 2)}{M\lambda^{7}(M - 2)(M + 2)(5\lambda + 6)}\,,$\allowbreak\hskip 1.15em plus 0.3em minus
0.2em\relax $\displaystyle c_{30} \rightarrow -\frac{90b_1^{2}k^{7}(\lambda - 1)(\lambda + 1)^{2}(\lambda +
2)}{M\lambda^{6}(M - 2)(M + 2)(5\lambda + 6)}\,,$\allowbreak\hskip 1.15em plus 0.3em minus 0.2em\relax
$\displaystyle c_{31} \rightarrow \frac{6b_1^{2}k^{6}(\lambda + 1)(\lambda + 2)}{5M^{2}\lambda^{6}(5\lambda
+ 6)}\bigl(20\lambda^{2}$ $\displaystyle -\mskip3mu 151\lambda$
$\displaystyle -\mskip3mu 188\bigr)\,,$\allowbreak\hskip 1.15em plus 0.3em minus 0.2em\relax
$\displaystyle c_{32} \rightarrow \frac{60b_1^{2}k^{7}(\lambda - 1)(\lambda + 1)^{2}(\lambda +
2)}{M\lambda^{6}(M - 2)(M + 2)(5\lambda + 6)}\,,$\allowbreak\hskip 1.15em plus 0.3em minus 0.2em\relax
$\displaystyle c_{33} \rightarrow -\frac{720b_1^{2}k^{5}(\lambda - 1)(\lambda + 1)^{2}(\lambda +
2)}{M^{2}\lambda^{7}(M - 2)(M + 2)(5\lambda + 6)}\,,$\allowbreak\hskip 1.15em plus 0.3em minus 0.2em\relax
$\displaystyle c_{34} \rightarrow \frac{18b_1^{2}k^{5}(\lambda + 2)}{5M^{3}\lambda^{7}(M - 2)(M + 2)(\lambda
- 1)(5\lambda + 6)}\bigl(50M^{2}\lambda^{5}$ $\displaystyle -\mskip3mu 25M^{2}\lambda^{4}$
$\displaystyle -\mskip3mu 100M^{2}\lambda^{3}$ $\displaystyle +\mskip3mu 130M^{2}\lambda^{2}$
$\displaystyle -\mskip3mu 320\lambda^{2}$ $\displaystyle -\mskip3mu 14M^{2}\lambda$
$\displaystyle +\mskip3mu 256\lambda$ $\displaystyle -\mskip3mu 217M^{2}$
$\displaystyle +\mskip3mu 768\bigr)\,,$\allowbreak\hskip 1.15em plus 0.3em minus 0.2em\relax
$\displaystyle c_{35} \rightarrow \frac{180b_1^{2}k^{5}(\lambda - 1)(\lambda + 1)^{2}(\lambda +
2)}{M\lambda^{6}(M - 2)(M + 2)(5\lambda + 6)}\,,$\allowbreak\hskip 1.15em plus 0.3em minus 0.2em\relax
$\displaystyle c_{36} \rightarrow -\frac{9b_1^{2}k^{4}(\lambda + 1)(\lambda + 2)}{5M^{2}\lambda^{6}(5\lambda
+ 6)}\bigl(185\lambda^{2}$ $\displaystyle +\mskip3mu 282\lambda$
$\displaystyle +\mskip3mu 61\bigr)\,,$\allowbreak\hskip 1.15em plus 0.3em minus 0.2em\relax
$\displaystyle c_{37} \rightarrow -\frac{45b_1^{2}k^{5}(\lambda - 1)^{2}(\lambda + 1)^{2}(\lambda +
2)}{\lambda^{7}(M - 2)(M + 2)(5\lambda + 6)}\,,$\allowbreak\hskip 1.15em plus 0.3em minus 0.2em\relax
$\displaystyle c_{38} \rightarrow \frac{180b_1^{2}k^{6}(\lambda - 1)(\lambda + 1)^{2}(\lambda +
2)}{M\lambda^{6}(M - 2)(M + 2)(5\lambda + 6)}\,,$\allowbreak\hskip 1.15em plus 0.3em minus 0.2em\relax
$\displaystyle c_{39} \rightarrow -\frac{180b_1^{2}k^{6}(\lambda - 1)(\lambda + 1)^{2}(\lambda +
2)}{M\lambda^{6}(M - 2)(M + 2)(5\lambda + 6)}\,,$\allowbreak\hskip 1.15em plus 0.3em minus 0.2em\relax
$\displaystyle c_{40} \rightarrow \frac{45b_1^{2}k^{6}(8\lambda - 3)(\lambda - 1)(\lambda + 1)^{2}(\lambda +
2)}{M\lambda^{7}(M - 2)(M + 2)(5\lambda + 6)}\,,$\allowbreak\hskip 1.15em plus 0.3em minus 0.2em\relax
$\displaystyle c_{41} \rightarrow \frac{180b_1^{2}k^{6}(\lambda - 1)(\lambda + 1)^{2}(\lambda +
2)}{M\lambda^{6}(M - 2)(M + 2)(5\lambda + 6)}\,,$\allowbreak\hskip 1.15em plus 0.3em minus 0.2em\relax
$\displaystyle c_{42} \rightarrow \frac{180b_1^{2}k^{6}(\lambda - 1)(\lambda + 1)^{2}(\lambda +
2)}{M\lambda^{6}(M - 2)(M + 2)(5\lambda + 6)}\,,$\allowbreak\hskip 1.15em plus 0.3em minus 0.2em\relax
$\displaystyle c_{43} \rightarrow \frac{9b_1^{2}k^{5}(\lambda + 2)}{5M^{2}\lambda^{6}(M - 2)(M + 2)(5\lambda
+ 6)}\bigl(25M^{2}\lambda^{3}$ $\displaystyle -\mskip3mu 130M^{2}\lambda^{2}$
$\displaystyle +\mskip3mu 620\lambda^{2}$ $\displaystyle -\mskip3mu 426M^{2}\lambda$
$\displaystyle +\mskip3mu 1604\lambda$ $\displaystyle -\mskip3mu 283M^{2}$
$\displaystyle +\mskip3mu 1032\bigr)\,,$\allowbreak\hskip 1.15em plus 0.3em minus 0.2em\relax
$\displaystyle c_{44} \rightarrow -\frac{180b_1^{2}k^{6}(\lambda - 1)(\lambda + 1)^{2}(\lambda +
2)}{M\lambda^{6}(M - 2)(M + 2)(5\lambda + 6)}\,,$\allowbreak\hskip 1.15em plus 0.3em minus 0.2em\relax
$\displaystyle c_{45} \rightarrow \frac{9b_1^{2}k^{5}(\lambda + 1)(\lambda + 2)}{5M^{2}\lambda^{6}(M - 2)(M
+ 2)(5\lambda + 6)}\bigl(85M^{2}\lambda^{2}$ $\displaystyle -\mskip3mu 240\lambda^{2}$
$\displaystyle +\mskip3mu 62M^{2}\lambda$ $\displaystyle -\mskip3mu 248\lambda$
$\displaystyle -\mskip3mu 59M^{2}$ $\displaystyle +\mskip3mu 136\bigr)\,,$\allowbreak\hskip 1.15em plus
0.3em minus 0.2em\relax $\displaystyle c_{46} \rightarrow \frac{18b_1^{2}k^{5}(\lambda + 1)(\lambda +
2)}{5M^{2}\lambda^{7}(5\lambda + 6)}\bigl(185\lambda^{2}$ $\displaystyle +\mskip3mu 282\lambda$
$\displaystyle +\mskip3mu 61\bigr)\,,$\allowbreak\hskip 1.15em plus 0.3em minus 0.2em\relax
$\displaystyle c_{47} \rightarrow -\frac{576b_1^{2}k^{6}(\lambda - 2)(\lambda +
2)}{5M^{3}\lambda^{7}(\lambda - 1)}\,,$\allowbreak\hskip 1.15em plus 0.3em minus 0.2em\relax
$\displaystyle c_{48} \rightarrow \frac{864b_1^{2}k^{5}(\lambda - 2)(\lambda + 2)}{5M^{3}\lambda^{6}(\lambda
- 1)}\,,$\allowbreak\hskip 1.15em plus 0.3em minus 0.2em\relax
$\displaystyle c_{49} \rightarrow -\frac{18b_1^{2}k^{4}(\lambda + 2)(31\lambda +
43)}{5M^{2}\lambda^{5}}\,,$\allowbreak\hskip 1.15em plus 0.3em minus 0.2em\relax
$\displaystyle c_{50} \rightarrow -\frac{360b_1^{2}k^{6}(\lambda - 1)(\lambda + 1)^{2}(\lambda +
2)}{M\lambda^{6}(M - 2)(M + 2)(5\lambda + 6)}\,,$\allowbreak\hskip 1.15em plus 0.3em minus 0.2em\relax
$\displaystyle c_{51} \rightarrow -\frac{1080b_1^{2}k^{6}(\lambda - 1)(\lambda + 1)(\lambda +
2)}{M^{2}\lambda^{6}(M - 2)(M + 2)(5\lambda + 6)}\,,$\allowbreak\hskip 1.15em plus 0.3em minus 0.2em\relax
$\displaystyle c_{52} \rightarrow -\frac{45b_1^{2}k^{6}(4\lambda - 7)(\lambda - 1)(\lambda + 1)(\lambda +
2)}{M\lambda^{6}(M - 2)(M + 2)(5\lambda + 6)}\,,$\allowbreak\hskip 1.15em plus 0.3em minus 0.2em\relax
$\displaystyle c_{53} \rightarrow \frac{180b_1^{2}k^{6}(\lambda - 1)(\lambda + 1)^{2}(\lambda +
2)}{M\lambda^{6}(M - 2)(M + 2)(5\lambda + 6)}\,,$\allowbreak\hskip 1.15em plus 0.3em minus 0.2em\relax
$\displaystyle c_{54} \rightarrow -\frac{180b_1^{2}k^{6}(\lambda - 1)(\lambda + 1)(\lambda +
2)}{M\lambda^{5}(M - 2)(M + 2)(5\lambda + 6)}\,,$\allowbreak\hskip 1.15em plus 0.3em minus 0.2em\relax
$\displaystyle c_{55} \rightarrow -\frac{18b_1^{2}k^{5}(\lambda + 2)}{5M^{2}\lambda^{5}(5\lambda +
6)}\bigl(55\lambda^{2}$ $\displaystyle +\mskip3mu 91\lambda$
$\displaystyle +\mskip3mu 8\bigr)\,,$\allowbreak\hskip 1.15em plus 0.3em minus 0.2em\relax
$\displaystyle c_{56} \rightarrow -\frac{180b_1^{2}k^{6}(\lambda - 1)(\lambda + 1)(\lambda +
2)}{M\lambda^{6}(M - 2)(M + 2)(5\lambda + 6)}\,,$\allowbreak\hskip 1.15em plus 0.3em minus 0.2em\relax
$\displaystyle c_{57} \rightarrow -\frac{1728b_1^{2}k^{3}(\lambda - 2)}{5a_1M^{3}\lambda^{4}(\lambda -
1)}\,,$\allowbreak\hskip 1.15em plus 0.3em minus 0.2em\relax
$\displaystyle c_{58} \rightarrow \frac{96b_1k^{2}(2\lambda + 3)}{M\lambda^{4}}\,,$\allowbreak\hskip 1.15em
plus 0.3em minus 0.2em\relax
$\displaystyle c_{59} \rightarrow \frac{4320b_1^{2}k^{5}(\lambda - 1)(\lambda + 1)}{a_1M^{2}\lambda^{5}(M -
2)(M + 2)(5\lambda + 6)}\,,$\allowbreak\hskip 1.15em plus 0.3em minus 0.2em\relax
$\displaystyle c_{60} \rightarrow -\frac{540b_1^{2}k^{5}(\lambda - 1)(\lambda + 1)}{a_1M\lambda^{5}(M - 2)(M
+ 2)(5\lambda + 6)}\,.$\appendeqnum{eq:sec6-gp-wm30-thooft}\par\vspace{2pt}
}\smallskip
\noindent where
\begin{equation}
a_1^2 \rightarrow -\frac{36 M \lambda^5}{(\lambda-2)(\lambda+1)(\lambda+2)}\,, \qquad
b_1^2 \rightarrow -\frac{M^2 \lambda^6}{18(\lambda-2)(\lambda+2)}\,k^{-6}\,.
  \label{eq:sec6-a1b1-thooft}
\end{equation}
In Appendix E, another example is presented and
the summary of the singlet and nonsinglet spin-$4,\frac{7}{2},3$
currents is given.
In Appendix F, the OPEs \texttt{\#1}--\texttt{\#7} and \texttt{\#125}
are given.
In Appendix G, the previously known OPEs are given
and further relation with the findings in this paper is described.
The explicit operator structures for the 128 OPEs (together with
the explicit coupling coefficients and their 't~Hooft-like large-$(N, k)$ limits
for poles up to spin $\frac{7}{2}$) are given in the {\tt ancillary} file.

%%%%%%%%%%%%%%%%%%%%%%%%%%%%%%%%%%%%%%%%%%%%%%%%%%%%%%
%%%%%%%%%%%%%%%%%%%%%%%%%%%%%%%%%%%%%%%%%%%%%%%%%%%%%%
% =========================================================================
% Section 7: Conclusions and outlook (moved from Section 6)
% =========================================================================
\section{Conclusions and outlook}
\label{sec:7}
%%%%%%%%%%%%%%%%%%%%%%%%%%%%%%%%%%%%%%%%%%%%%%%%%%%%%%
%%%%%%%%%%%%%%%%%%%%%%%%%%%%%%%%%%%%%%%%%%%%%%%%%%%

As in the abstract,  the singlet and nonsinglet
superspin-$3$ multiplets of spins
$(3, \frac{7}{2}, \frac{7}{2},4)$,
the nonsinglet superspin-$2$ multiplet
of spins $(2, \frac{5}{2}, \frac{5}{2}, 3)$
with two indices, and 
the complete OPEs where the sum of
spins of the left-hand side is less than or equal to 5
together with the 't~Hooft-like large $(N, k)$ limit are obtained
explicitly. 

So far, we considered the ${\cal N}=2$ supersymmetric case.
Then it is natural to determine whether more supersymmetric cases,
${\cal N}=3$ \cite{CHR,AK1607} or ${\cal N}=4$ \cite{GG1305,Ahn1311,EGR},
are valid or not by restricting the parameters $(k, N, M)$ to
the specific values or conditions.
In the context of ${\cal N}=2$ rectangular
$W$-algebra, we can go one step further and obtain the
singlet and nonsinglet superspin-$4$ multiplets of spins $(4, \frac{9}{2},
\frac{9}{2}, 5)$ because the singlet spin-$5$ \cite{AK1308} was obtained in
a different coset model. 

\bigskip
\noindent{\large\bfseries Acknowledgments}

\noindent This work was supported by the National Research Foundation of Korea (NRF) grant funded by
  the Korea government (MSIT) (No.~2023R1A2C1003750).
CA
acknowledges warm hospitality from the 
Institute of Convergent Fundamental Studies,
%the College of Liberal Arts,
Seoultech.
%Seoul National University of Science and Technology.

During the preparation of this work, the computational algorithms and
algebraic frameworks were designed by the authors, while Google Gemini was
used for coding assistance and debugging in implementing the \textit{Python}
and \textit{C} routines (used in Section~6 and Appendix~D.4), as well
as for automating cross-checks against baseline \textit{Mathematica}
(\texttt{OPEdefs}) evaluations, formatting the 't~Hooft-like
%large-$(N, k)$
limits, and preparing the summary tables and \LaTeX{}/ancillary files
(Subsection~5.4 and Appendices~E--F). All calculations, analytical derivations,
and final expressions were independently verified by the authors, who take
full responsibility for the content of this publication.

\newpage

%%%%%%%%%%%%%%%%%%%%%%%%%%%%%%%%%%%%%%%%%%%%%%%%%%%%%%%%%
%%%%%%%%%%%%%%%%%%%%%%%%%%%%%%%%%%%%%%%%%%%%%%%%%%%%%%%%%%%%
% =========================================================================
% Appendices: A (empty placeholder so Singlet = B and Nonsinglet = C!)
% =========================================================================
\appendix
\renewcommand{\theequation}{\Alph{section}\mbox{.}\arabic{equation}}
%%%%%%%%%%%%%%%%%%%%%%%%%%%%%%%%%%%%%%%%%%%%%%%%%%%%%%%%%%%%%%%%%%%%

%%%%%%%%%%%%%%%%%%%%%%%%%%%%%%%%%%%%%%%%%%%%%%%%%%%%%%%%%%%%%%%%%%
%%%%%%%%%%%%%%%%%%%%%%%%%%%%%%%%%%%%%%%%%%%%%%%%%%%%%%%%%%%%%%%%%
\section{\texorpdfstring{The singlet and nonsinglet superspins-$1,2$}{The singlet and nonsinglet superspins-1,2}}
\label{app:sec2_empty}
%%%%%%%%%%%%%%%%%%%%%%%%%%%%%%%%%%%%%%%%%%%%%%%%%%%%%%%%%%%%%%%%%%
%%%%%%%%%%%%%%%%%%%%%%%%%%%%%%%%%%%%%%%%%%%%%%%%%%%%%%%%%%%%%%%%%%

 %%%%%%%%%%%%%%%%%%%%%%%%%%%%%%%%%%%%%%%%%%%%%%%%%%%%%%%%%% 
\subsection{\texorpdfstring{The spin-$1$ currents from fermions }{Fermionic
  Spin-1 Currents (J falpha, J fa, J fu(1))}}
\label{app:spin1_ferm}
%%%%%%%%%%%%%%%%%%%%%%%%%%%%%%%%%%%%%%%%%%%%%%%%%%%%%%%%%%%%%%%

From the $NM$ complex spin-$\frac{1}{2}$ fermions
in~\eqref{eq:2.12},
the fermionic $SU(N)$, $SU(M)$, and $U(1)$ spin-$1$ currents 
can be written as
\par\nobreak\vspace{2pt}%
{\small\raggedright\noindent$\displaystyle J^\alpha_f \equiv
  t^\alpha_{\rho\bar{\sigma}}\delta_{j\bar{i}}\,\psi^{(\rho\bar{i})}\psi^{(\bar{\sigma}j)}\,, \qquad
  J^a_f \equiv -\,t^a_{j\bar{i}}\delta_{\rho\bar{\sigma}}\,\psi^{(\rho\bar{i})}\psi^{(\bar{\sigma}j)}\,,
  \qquad J^{u(1)}_f \equiv
  \delta_{\rho\bar{\sigma}}\delta_{j\bar{i}}\,\psi^{(\rho\bar{i})}\psi^{(\bar{\sigma}j)}\,.$\appendeqnum{eq:2.13}\par}\smallskip

%%%%%%%%%%%%%%%%%%%%%%%%%%%%%%%%%%%%%%%%%%%%%%%%%%%%%%%%%%%
\subsection{\texorpdfstring{The singlet and
    nonsinglet superspin-$1$ multiplet}{Singlet and Nonsinglet N = 2 Multiplets of Spins (1, 3/2, 3/2, 2)}}
\label{app:low_multiplets}
%%%%%%%%%%%%%%%%%%%%%%%%%%%%%%%%%%%%%%%%%%%%%%%%%%%%%%%%%%

The generators  of spins
$(1, \frac{3}{2}, \frac{3}{2}, 2)$ forming the
$\mathcal{N}=2$ superconformal algebra
in~\eqref{eq:2.18} are realized by
\par\nobreak\vspace{2pt}%
{\small\raggedright\setlength{\lineskiplimit}{2pt}\setlength{\lineskip}{3pt}%
\noindent$\displaystyle K \equiv \frac{1}{k+M+N}\Bigl(\sfac\,MN\,J^{u(1)} - k\,J^{u(1)}_f\Bigr)\,,$
  \hspace{1.2em}\mbox{$\displaystyle G^+ \equiv
\delta_{\rho\bar{\sigma}}\delta_{j\bar{i}}\,J^{(\rho\bar{i})}\psi^{(\bar{\sigma}j)}\,,$}
  \hspace{1.2em}\mbox{$\displaystyle G^- \equiv
\delta_{\rho\bar{\sigma}}\delta_{j\bar{i}}\,\psi^{(\rho\bar{i})} J^{(\bar{\sigma}j)}\,,$}\par\vspace{2pt}
{\spaceskip=0.44em\relax\xspaceskip=0.44em\relax\binoppenalty=10000\relpenalty=10000%
\startopeq{T} \frac{1}{2(k+M+N)}\Bigl[J^\alpha J^\alpha + J^a J^a +
\delta_{\rho\bar{\sigma}}\delta_{j\bar{i}}\bigl(J^{(\rho\bar{i})} J^{(\bar{\sigma}j)} + J^{(\bar{\sigma}j)}
J^{(\rho\bar{i})}\bigr) + J^{u(1)} J^{u(1)}\Bigr]$
$\displaystyle -\mskip4mu \frac{1}{2}\delta_{\rho\bar{\sigma}}\delta_{j\bar{i}}\bigl(\psi^{(\rho\bar{i})}\partial\psi^{(\bar{\sigma}j)}
- \partial\psi^{(\rho\bar{i})}\psi^{(\bar{\sigma}j)}\bigr)$
$\displaystyle -\mskip4mu \frac{1}{2(k+M+N)}\Bigl[(J^\alpha + J^\alpha_f)(J^\alpha + J^\alpha_f) +
\bigl(J^{u(1)} + \sfac\,J^{u(1)}_f\bigr)\bigl(J^{u(1)} +
\sfac\,J^{u(1)}_f\bigr)\Bigr]\,.$\appendeqnum{eq:2.16}\par}}\smallskip

\noindent Together with $J^a_f$ in~\eqref{eq:2.13}, the
components 
of spins $(\frac{3}{2}, \frac{3}{2}, 2)$ of
the lowest nonsinglet $\mathcal{N}=2$
  multiplet~\eqref{eq:2.19} are
given by
  \par\nobreak\vspace{2pt}%
{\small\raggedright\setlength{\lineskiplimit}{2pt}\setlength{\lineskip}{3pt}%
\noindent$\displaystyle G^{+,a} \equiv
  -\,t^a_{j\bar{i}}\delta_{\rho\bar{\sigma}}\,J^{(\rho\bar{i})}\psi^{(\bar{\sigma}j)}\,, \qquad
  G^{-,a} \equiv -\,t^a_{j\bar{i}}\delta_{\rho\bar{\sigma}}\,\psi^{(\rho\bar{i})}
  J^{(\bar{\sigma}j)}\,,$\par\vspace{2pt}
{\spaceskip=0.44em\relax\xspaceskip=0.44em\relax\binoppenalty=10000\relpenalty=10000%
\startopeq{W^{+(2),a}} -\,t^a_{j\bar{i}}\delta_{\rho\bar{\sigma}}\,J^{(\rho\bar{i})} J^{(\bar{\sigma}j)}$
$\displaystyle +\mskip4mu k\,t^a_{j\bar{i}}\delta_{\rho\bar{\sigma}}\,\psi^{(\rho\bar{i})}\partial\psi^{(\bar{\sigma}j)}$
$\displaystyle -\mskip4mu \sfac\,J^{u(1)} J^a_f$
$\displaystyle +\mskip4mu t^\alpha_{\rho\bar{\sigma}} t^a_{j\bar{i}}\,J^\alpha
\psi^{(\rho\bar{i})}\psi^{(\bar{\sigma}j)}$
$\displaystyle -\mskip4mu \frac{1}{M}\,J^a J^{u(1)}_f$
$\displaystyle +\mskip4mu \frac{1}{2}(i f + d)^{bac} J^b J^c_f$
$\displaystyle -\mskip4mu \frac{N}{2}\,\partial J^a$
$\displaystyle +\mskip4mu \frac{k}{2}\,\partial J^a_f\,.$\appendeqnum{eq:2.20}\par}}\smallskip

%%%%%%%%%%%%%%%%%%%%%%%%%%%%%%%%%%%%%%%%%%%%%%%%%%%%%%%%%
\subsection{\texorpdfstring{The singlet and nonsinglet spin-$2$ currents }{Bosonic
  Spin-2 Currents T boson(w) and Ka(w)}}
\label{app:spin2_bos}
%%%%%%%%%%%%%%%%%%%%%%%%%%%%%%%%%%%%%%%%%%%%%%%%%%%%%%%%%%%

{\sloppy In the bosonic coset model~\eqref{eq:2.1}, the Sugawara stress-energy tensor
and the charged primary spin-$2$ current
are given by
\par}\nobreak\vspace{2pt}%
{\small\raggedright\setlength{\lineskiplimit}{2pt}\setlength{\lineskip}{3pt}%
{\spaceskip=0.44em\relax\xspaceskip=0.44em\relax\binoppenalty=10000\relpenalty=10000%
\startopeq{T_{\mathrm{boson}}} \frac{1}{2(k+N+M)}\Bigl[J^\alpha J^\alpha + J^a J^a +
\delta_{\rho\bar{\sigma}}\delta_{j\bar{i}}\bigl(J^{(\rho\bar{i})} J^{(\bar{\sigma}j)} + J^{(\bar{\sigma}j)}
J^{(\rho\bar{i})}\bigr) + J^{u(1)} J^{u(1)}\Bigr]$
$\displaystyle -\mskip4mu \frac{1}{2(k+N)}\,J^\alpha J^\alpha$
$\displaystyle -\mskip4mu \frac{1}{2k}\,J^{u(1)} J^{u(1)}\,,$\appendeqnum{eq:2.9}\par\vspace{2pt}}
{\spaceskip=0.44em\relax\xspaceskip=0.44em\relax\binoppenalty=10000\relpenalty=10000%
\startopeq{K^a} \delta_{\rho\bar{\sigma}}\,t^a_{j\bar{i}}\bigl(J^{(\rho\bar{i})} J^{(\bar{\sigma}j)} +
J^{(\bar{\sigma}j)} J^{(\rho\bar{i})}\bigr)$
$\displaystyle -\mskip4mu \frac{N}{M + 2k}\,d^{abc} J^b J^c$
$\displaystyle +\mskip4mu \frac{2N}{k}\,\sfac\,J^a J^{u(1)}\,.$\appendeqnum{eq:appA-Ka}\par}}\smallskip

%%%%%%%%%%%%%%%%%%%%%%%%%%%%%%%%%%%%%%%%%%%%%%%%%%%%%%%%%
\subsection{\texorpdfstring{The singlet and nonsinglet spin-$3$ currents}{Bosonic Spin-3
  Currents Pa(w) and W(3)(w)}}
\label{app:spin3_bos}
%%%%%%%%%%%%%%%%%%%%%%%%%%%%%%%%%%%%%%%%%%%%%%%%%%%%%%%%%%%%

The charged primary spin-$3$ current
and its relative coefficients in terms of $a_1$
read
\par\nobreak\vspace{2pt}%
{\small\raggedright\spaceskip=0.36em\relax\xspaceskip=0.36em\relax\setlength{\lineskiplimit}{2.6pt}\setlength{\lineskip}{3.8pt}\binoppenalty=10000\relpenalty=10000%
\startopeq{P^a(w)} a_1\,t^\alpha_{\rho\bar{\sigma}} t^a_{j\bar{i}}\,J^\alpha
  J^{(\rho\bar{i})} J^{(\bar{\sigma}j)}$
$\displaystyle +\mskip4mu a_2\,J^\alpha J^\alpha J^a$
$\displaystyle +\mskip4mu a_3\,J^b\mkern1.5mu J^b\mkern1.5mu J^a$
$\displaystyle +\mskip4mu a_4\,J^a\mkern1.5mu J^{u(1)}\mkern1.5mu J^{u(1)}$
$\displaystyle +\mskip4mu a_5\,d^{abc}\mkern1.5mu \delta_{\rho\bar{\rho}\,}
  t^b_{j\bar{i}}\,J^c\bigl(J^{(\rho\bar{i})} J^{(\bar{\rho}j)} + J^{(\bar{\rho}j)}
  J^{(\rho\bar{i})}\bigr)$
$\displaystyle +\mskip4mu a_7\,\delta_{\rho\bar{\sigma}\,}
  t^a_{j\bar{i}}\,J^{u(1)}\bigl(J^{(\rho\bar{i})} J^{(\bar{\sigma}j)} + J^{(\bar{\sigma}j)}
  J^{(\rho\bar{i})}\bigr)$
$\displaystyle +\mskip4mu a_8\,\delta_{\rho\bar{\sigma}\,}\delta_{j\bar{i}}\,J^a\bigl(J^{(\rho\bar{i})}
  J^{(\bar{\sigma}j)} + J^{(\bar{\sigma}j)} J^{(\rho\bar{i})}\bigr)$
$\displaystyle +\mskip4mu a_9\,d^{abc}\,J^b\mkern1.5mu J^c\mkern1.5mu J^{u(1)}$
$\displaystyle +\mskip4mu a_{11}\,i f^{abc}\,\partial J^b\mkern1.5mu J^c$
$\displaystyle +\mskip4mu a_{12}\,\delta_{\rho\bar{\sigma}\,} t^a_{j\bar{i}}\,\partial
  J^{(\rho\bar{i})} J^{(\bar{\sigma}j)}$
$\displaystyle +\mskip4mu a_{13}\,\delta_{\rho\bar{\sigma}\,} t^a_{j\bar{i}}\,\partial
  J^{(\bar{\sigma}j)} J^{(\rho\bar{i})}$
$\displaystyle +\mskip4mu a_{16}\,\partial^2J^a$
$\displaystyle +\mskip4mu a_{17}\,6\,\mathrm{Tr}\bigl(t^a t^{(b} t^c t^{d)}\bigr) J^b J^c
  J^d\,,$\appendeqnum{eq:appA-Pa}\par}
\noindent
where\par\nobreak\vspace{2pt}%
{\small\rightskip=0pt plus
14em\relax\emergencystretch=8em\relax\setlength{\lineskiplimit}{2pt}\setlength{\lineskip}{3.2pt}%
\noindent$\displaystyle a_{2} = \frac{a_1}{k}\,,$\allowbreak\hskip 1.15em plus 0.25em minus 0.15em\relax
$\displaystyle a_{3} = \frac{N(k+2N)}{k(k+M)(3k+2M)}\,a_1\,,$\allowbreak\hskip 1.15em plus 0.25em minus
0.15em\relax $\displaystyle a_{4} = \frac{(k+2N)(M+N)}{k^2 M}\,a_1\,,$\allowbreak\hskip 1.15em plus 0.25em
minus 0.15em\relax $\displaystyle a_{5} = -\frac{k+2N}{4(k+M)}\,a_1\,,$\allowbreak\hskip 1.15em plus 0.25em
minus 0.15em\relax $\displaystyle a_{7} = \frac{k+2N}{2k}\,\sfac\,a_1\,,$\allowbreak\hskip 1.15em plus
0.25em minus 0.15em\relax $\displaystyle a_{8} = -\frac{k+2N}{2kM}\,a_1\,,$\allowbreak\hskip 1.15em plus
0.25em minus 0.15em\relax $\displaystyle a_{9} = -\frac{N(k+2N)}{2k(k+M)}\,\sfac\,a_1\,,$\allowbreak\hskip
1.15em plus 0.25em minus 0.15em\relax
$\displaystyle a_{11} = \frac{(k^2-8)N(k+2N)}{4k(k+M)(3k+2M)}\,a_1\,,$\allowbreak\hskip 1.15em plus 0.25em
minus 0.15em\relax $\displaystyle a_{12} = -\frac{1}{2}(k+2N)\,a_1\,,$\allowbreak\hskip 1.15em plus 0.25em
minus 0.15em\relax $\displaystyle a_{13} = \frac{1}{2}(k+2N)\,a_1\,,$\allowbreak\hskip 1.15em plus 0.25em
minus 0.15em\relax $\displaystyle a_{17} = \frac{N(k+2N)}{6(k+M)(3k+2M)}\,a_1\,,$\allowbreak\hskip 1.15em
plus 0.25em minus 0.15em\relax
$\displaystyle a_{16} = -\frac{N(6k^3 + 9k^2 M + 4k M^2 +
  12M)(k+2N)}{12k(k+M)(3k+2M)}\,a_1\,,$\allowbreak\hskip 1.1em plus 0.25em minus 0.15em\relax
$\displaystyle a_1^2(k, N, M) =
\frac{6 M k^2(k+M)^2(2k+M)(3k+2M)}{(k-2)(k+N)(k+2N)(k+M+N)(2k+M+N)(3k+2M+2N)}\,.$\appendeqnum{eq:appA-Pa-coeffs}\label{eq:sec6-a1b1-norm}\par\vspace{1.5pt}
}\smallskip

Similarly, the neutral primary spin-$3$ current
and its relative coefficients
in terms of $b_1$ can be described by
\par\nobreak\vspace{2pt}%
{\small\raggedright\spaceskip=0.36em\relax\xspaceskip=0.36em\relax\setlength{\lineskiplimit}{2.6pt}\setlength{\lineskip}{3.8pt}\binoppenalty=10000\relpenalty=10000%
\startopeq{W^{(3)}(w)} b_1\,d^{\alpha\beta\gamma}\,J^\alpha J^\beta J^\gamma$
$\displaystyle +\mskip4mu b_2\,d^{abc}\,J^a\mkern1.5mu J^b\mkern1.5mu J^c$
$\displaystyle +\mskip4mu b_3\,J^{u(1)}\mkern1.5mu J^{u(1)}\mkern1.5mu J^{u(1)}$
$\displaystyle +\mskip4mu b_4\,J^\alpha J^\alpha J^{u(1)}$
$\displaystyle +\mskip4mu b_5\,J^a\mkern1.5mu J^a\mkern1.5mu J^{u(1)}$
$\displaystyle +\mskip4mu b_6\,t^\alpha_{\rho\bar{\sigma}}\delta_{j\bar{i}}\,J^\alpha\bigl(J^{(\rho\bar{i})}
  J^{(\bar{\sigma}j)} + J^{(\bar{\sigma}j)} J^{(\rho\bar{i})}\bigr)$
$\displaystyle +\mskip4mu b_7\,\delta_{\rho\bar{\sigma}\,}
  t^a_{j\bar{i}}\,J^a\bigl(J^{(\rho\bar{i})} J^{(\bar{\sigma}j)} + J^{(\bar{\sigma}j)}
  J^{(\rho\bar{i})}\bigr)$
$\displaystyle +\mskip4mu b_8\,\delta_{\rho\bar{\sigma}\,}\delta_{j\bar{i}}\,J^{u(1)}\bigl(J^{(\rho\bar{i})}
  J^{(\bar{\sigma}j)} + J^{(\bar{\sigma}j)} J^{(\rho\bar{i})}\bigr)$
$\displaystyle +\mskip4mu b_{12}\,\delta_{\rho\bar{\sigma}\,}\delta_{j\bar{i}}\,\partial
  J^{(\rho\bar{i})} J^{(\bar{\sigma}j)}$
$\displaystyle +\mskip4mu b_{13}\,\delta_{\rho\bar{\sigma}\,}\delta_{j\bar{i}}\,\partial
  J^{(\bar{\sigma}j)} J^{(\rho\bar{i})}$
$\displaystyle +\mskip4mu b_{14}\,\partial^2J^{u(1)}\,.$\appendeqnum{eq:appA-W3}\par}
\noindent where\par\nobreak\vspace{2pt}%
{\small\rightskip=0pt plus
14em\relax\emergencystretch=8em\relax\setlength{\lineskiplimit}{2pt}\setlength{\lineskip}{3pt}%
\noindent$\displaystyle b_{2} =
  -\frac{N(k+N)(k+2N)}{M(k+M)(k+2M)}\,b_1\,,$\allowbreak\hskip 1.1em plus 0.25em minus 0.15em\relax
$\displaystyle b_{3} =
  \frac{2(k+N)(M+N)(k+2N)}{k^2
M}\,\sfac\,b_1\,,$\allowbreak\hskip 1.1em plus 0.25em minus 0.15em\relax $\displaystyle b_{4} =
  \frac{6(k+N)}{k}\,\sfac\,b_1\,,$\allowbreak\hskip 1.1em plus 0.25em minus 0.15em\relax $\displaystyle
b_{5} =
  \frac{6N(k+N)(k+2N)}{kM(k+2M)}\,\sfac\,b_1\,,$\allowbreak\hskip 1.1em plus 0.25em minus 0.15em\relax
$\displaystyle b_{6} =
  -\frac{3(k+N)}{M}\,b_1\,,$\allowbreak\hskip 1.1em plus 0.25em minus 0.15em\relax $\displaystyle b_{7} =
  \frac{3(k+N)(k+2N)}{M(k+2M)}\,b_1\,,$\allowbreak\hskip 1.1em plus 0.25em minus 0.15em\relax $\displaystyle
b_{8} = -\frac{3(k+N)(k+2N)}{kM}\,\sfac\,b_1\,,$\allowbreak\hskip 1.1em plus 0.25em minus 0.15em\relax
$\displaystyle
  b_{12} = \frac{3(k+N)(k+2N)}{M}\,b_1\,,$\allowbreak\hskip 1.1em plus 0.25em minus 0.15em\relax
$\displaystyle b_{13} =
  -\frac{3(k+N)(k+2N)}{M}\,b_1\,,$\allowbreak\hskip 1.1em plus 0.25em minus 0.15em\relax $\displaystyle
b_{14} =
-N(k+N)(k+2N)\,\sfac\,b_1\,,$\allowbreak\hskip 1.1em plus 0.25em minus 0.15em\relax
$\displaystyle b_1^2(k, N, M) = \frac{k M^2(k+2M)}{18(k-2)(k+2)(k+N)^2(k+M+N)^2(k+2N)(3k+2M+2N)}\,.$\appendeqnum{eq:appA-W3-coeffs}\label{eq:sec6-a1b1-norm1}\par\vspace{1.5pt}
}\smallskip

%%%%%%%%%%%%%%%%%%%%%%%%%%%%%%%%%%%%%%%%%%%%%%%%%%%%%%
\subsection{\texorpdfstring{The singlet spin-$\protect\frac{7}{2}$ currents
}{Spin-7/2 Singlet Currents Ghat+-(7/2),0(w) (26 Terms Each)}}
\label{app:Ghat0}
%%%%%%%%%%%%%%%%%%%%%%%%%%%%%%%%%%%%%%%%%%%%%%%%%%%%%

From the definition in~\eqref{eq:Ghat0_def},
the singlet spin-$\frac{7}{2}$ currents
are described by
\par\nobreak\vspace{2pt}%
{\small\raggedright\spaceskip=0.38em\relax\xspaceskip=0.38em\relax\setlength{\lineskiplimit}{3pt}\setlength{\lineskip}{4.2pt}\binoppenalty=10000\relpenalty=10000%
\startopeq{\hat{G}^{+(\frac{7}{2}),0}(w)} -\frac{6b_1(k + N)(k + M + N)(k + 2N)}{M k(k
  + M)(k + 2M)}$ $\displaystyle \times\mskip3mu {\delta_{\rho\bar{\sigma}\,} \delta_{j\bar{\imath}}\,J^{c}
J^{c}
  J^{(\rho\bar{\imath})} \psi^{(\bar{\sigma}j)}(w)}$
$\displaystyle -\mskip4mu \frac{b_1(k - 2)(k - 1)(k + 1)(k + M + N)(k + 2)(2k + M + N)(3k + 2M +
  2N)}{4M(k + M)(k + 2M)k^{2}}$ $\displaystyle \times\mskip4mu {\delta_{\rho\bar{\sigma}\,}
  \delta_{j\bar{\imath}}\,J^{(\rho\bar{\imath})} \partial^{2} \psi^{(\bar{\sigma}j)}(w)}$
$\displaystyle -\mskip4mu \frac{b_1(k - 2)(k + M + N)(k + 2)}{4M(k + M)(k +
  2M)k^{2}}$ $\displaystyle \times\mskip3mu \bigl(3k^{4}$ $\displaystyle +\mskip4mu 10k^{3}M$ $\displaystyle
+\mskip4mu 10k^{3}N$ $\displaystyle +\mskip4mu 8k^{2}M^{2}$ $\displaystyle +\mskip4mu
13k^{2}MN$ $\displaystyle +\mskip4mu 8k^{2}N^{2}$ $\displaystyle -\mskip4mu 6k^{2}$ $\displaystyle
+\mskip4mu 6kM^{2}N$ $\displaystyle +\mskip4mu 6kMN^{2}$ $\displaystyle -\mskip4mu 7kM$ $\displaystyle
-\mskip4mu 7kN$ $\displaystyle -\mskip4mu 2M^{2}$ $\displaystyle -\mskip4mu 4MN$ $\displaystyle -\mskip4mu
2N^{2}\bigr)$ $\displaystyle \times\mskip4mu {\delta_{\rho\bar{\sigma}\,}
  \delta_{j\bar{\imath}}\,\partial^{2} J^{(\rho\bar{\imath})} \psi^{(\bar{\sigma}j)}(w)}$
$\displaystyle +\mskip4mu \frac{9b_1(k - 2)(k + N)(k + M + N)(k + 2)(3k + 2M + 2N)}{4M k(k + M)(k +
  2M)}$ $\displaystyle \times\mskip4mu {\delta_{\rho\bar{\sigma}\,} t^{c}_{j\bar{\imath}}\,J^{c}
J^{(\rho\bar{\imath})} \partial
  \psi^{(\bar{\sigma}j)}(w)}$
$\displaystyle -\mskip4mu \frac{3b_1(k + N)(k + M + N)}{4M k(k + M)(k +
  2M)}$ $\displaystyle \times\mskip3mu \bigl(7k^{3}$ $\displaystyle +\mskip4mu 10k^{2}M$ $\displaystyle
+\mskip4mu 10k^{2}N$ $\displaystyle +\mskip4mu 16kMN$ $\displaystyle +\mskip4mu 4k$ $\displaystyle
-\mskip4mu 8M$ $\displaystyle +\mskip4mu 24N\bigr)$ $\displaystyle \times\mskip4mu
{\delta_{\rho\bar{\sigma}\,}
  t^{c}_{j\bar{\imath}}\,J^{c} \partial J^{(\rho\bar{\imath})} \psi^{(\bar{\sigma}j)}(w)}$
$\displaystyle +\mskip4mu \frac{12\sfac b_1(k + N)(k + M + N)(k + 2N)}{M k(k +
  2M)}$ $\displaystyle \times\mskip3mu {\delta_{\rho\bar{\sigma}\,} t^{c}_{j\bar{\imath}}\,J^{u(1)} J^{c}
J^{(\rho\bar{\imath})}
  \psi^{(\bar{\sigma}j)}(w)}$
$\displaystyle +\mskip4mu \frac{3b_1(k + N)(k + M + N)}{4M k(k + M)(k +
  2M)}$ $\displaystyle \times\mskip3mu \bigl(k^{3}$ $\displaystyle +\mskip4mu 2k^{2}M$ $\displaystyle
+\mskip4mu 6k^{2}N$ $\displaystyle +\mskip4mu 8kMN$ $\displaystyle +\mskip4mu 12k$ $\displaystyle +\mskip4mu
8M$ $\displaystyle +\mskip4mu 8N\bigr)$ $\displaystyle \times\mskip4mu {\delta_{\rho\bar{\sigma}\,}
  t^{c}_{j\bar{\imath}}\,\partial J^{c} J^{(\rho\bar{\imath})} \psi^{(\bar{\sigma}j)}(w)}$
$\displaystyle -\mskip4mu \frac{9\sfac b_1(k - 2)(k + N)(k + M + N)(k + 2)(3k + 2M + 2N)}{4M(k +
  2M)k^{2}}$ $\displaystyle \times\mskip4mu {\delta_{\rho\bar{\sigma}\,} \delta_{j\bar{\imath}}\,J^{u(1)}
J^{(\rho\bar{\imath})}
  \partial \psi^{(\bar{\sigma}j)}(w)}$
$\displaystyle -\mskip4mu \frac{6b_1(M + N)(k + N)(k + M + N)(k + 2N)}{N
  M^{2}k^{2}}$ $\displaystyle \times\mskip3mu {\delta_{\rho\bar{\sigma}\,} \delta_{j\bar{\imath}}\,J^{u(1)}
J^{u(1)}
  J^{(\rho\bar{\imath})} \psi^{(\bar{\sigma}j)}(w)}$
$\displaystyle +\mskip4mu \frac{3\sfac b_1(k + N)(k + M + N)}{4M(k +
  2M)k^{2}}$ $\displaystyle \times\mskip3mu \bigl(7k^{3}$ $\displaystyle +\mskip4mu 10k^{2}M$ $\displaystyle
+\mskip4mu 10k^{2}N$ $\displaystyle +\mskip4mu 32kMN$ $\displaystyle +\mskip4mu 4k$ $\displaystyle
+\mskip4mu 24M$ $\displaystyle +\mskip4mu 24N\bigr)$ $\displaystyle \times\mskip4mu
{\delta_{\rho\bar{\sigma}\,}
  \delta_{j\bar{\imath}}\,J^{u(1)} \partial J^{(\rho\bar{\imath})} \psi^{(\bar{\sigma}j)}(w)}$
$\displaystyle +\mskip4mu \frac{b_1(k - 2)(k + M + N)(k + 2)(3k + 2M + 2N)}{4M(k + M)(k +
  2M)k^{2}}$ $\displaystyle \times\mskip3mu \bigl(5k^{3}$ $\displaystyle +\mskip4mu 7k^{2}M$ $\displaystyle
+\mskip4mu 7k^{2}N$ $\displaystyle +\mskip4mu 9kMN$ $\displaystyle +\mskip4mu 4k$ $\displaystyle +\mskip4mu
2M$ $\displaystyle +\mskip4mu 2N\bigr)$ $\displaystyle \times\mskip4mu {\delta_{\rho\bar{\sigma}\,}
  \delta_{j\bar{\imath}}\,\partial J^{(\rho\bar{\imath})} \partial \psi^{(\bar{\sigma}j)}(w)}$
$\displaystyle -\mskip4mu \frac{3\sfac b_1(k + N)(k + M + N)}{4M(k +
  2M)k^{2}}$ $\displaystyle \times\mskip3mu \bigl(k^{3}$ $\displaystyle +\mskip4mu 6k^{2}M$ $\displaystyle
+\mskip4mu 6k^{2}N$ $\displaystyle +\mskip4mu 16kMN$ $\displaystyle +\mskip4mu 12k$ $\displaystyle
+\mskip4mu 8M$ $\displaystyle +\mskip4mu 8N\bigr)$ $\displaystyle \times\mskip4mu
{\delta_{\rho\bar{\sigma}\,}
  \delta_{j\bar{\imath}}\,\partial J^{u(1)} J^{(\rho\bar{\imath})} \psi^{(\bar{\sigma}j)}(w)}$
$\displaystyle +\mskip4mu \frac{12b_1(k + N)(k + M + N)}{M(k + 2M)}$
$\displaystyle \times\mskip3mu {t^{c}_{j\bar{\imath}\,}
  t^{\alpha}_{\rho\bar{\sigma}}\,J^{\alpha} J^{c} J^{(\rho\bar{\imath})} \psi^{(\bar{\sigma}j)}(w)}$
$\displaystyle -\mskip4mu \frac{6b_1(k + M + N)}{M k}$
$\displaystyle \times\mskip3mu {\delta_{\rho\bar{\sigma}\,}
  \delta_{j\bar{\imath}}\,J^{\alpha} J^{\alpha} J^{(\rho\bar{\imath})} \psi^{(\bar{\sigma}j)}(w)}$
$\displaystyle -\mskip4mu \frac{9b_1(k - 2)(k + M + N)(k + 2)(3k + 2M + 2N)}{4M k(k +
  2M)}$ $\displaystyle \times\mskip4mu {\delta_{j\bar{\imath}\,} t^{\alpha}_{\rho\bar{\sigma}}\,J^{\alpha}
J^{(\rho\bar{\imath})}
  \partial \psi^{(\bar{\sigma}j)}(w)}$
$\displaystyle +\mskip4mu \frac{3b_1(k + M + N)}{4M k(k + 2M)}$ $\displaystyle \times\mskip3mu \bigl(7k^{3}$
$\displaystyle +\mskip4mu 10k^{2}M$ $\displaystyle +\mskip4mu 10k^{2}N$ $\displaystyle +\mskip4mu 16kMN$
$\displaystyle +\mskip4mu 4k$ $\displaystyle +\mskip4mu 24M$ $\displaystyle -\mskip4mu 8N\bigr)$
$\displaystyle \times\mskip4mu {\delta_{j\bar{\imath}\,} t^{\alpha}_{\rho\bar{\sigma}}\,J^{\alpha}
  \partial J^{(\rho\bar{\imath})} \psi^{(\bar{\sigma}j)}(w)}$
$\displaystyle -\mskip4mu \frac{12\sfac b_1(k + N)(k + M + N)}{M k}$
$\displaystyle \times\mskip3mu {\delta_{j\bar{\imath}\,}
  t^{\alpha}_{\rho\bar{\sigma}}\,J^{u(1)} J^{\alpha} J^{(\rho\bar{\imath})}
  \psi^{(\bar{\sigma}j)}(w)}$
$\displaystyle -\mskip4mu \frac{3b_1(k + M + N)}{4M k(k + 2M)}$ $\displaystyle \times\mskip3mu \bigl(k^{3}$
$\displaystyle +\mskip4mu 6k^{2}M$ $\displaystyle +\mskip4mu 2k^{2}N$ $\displaystyle +\mskip4mu 8kMN$
$\displaystyle +\mskip4mu 12k$ $\displaystyle +\mskip4mu 8M$ $\displaystyle +\mskip4mu 8N\bigr)$
$\displaystyle \times\mskip4mu {\delta_{j\bar{\imath}\,} t^{\alpha}_{\rho\bar{\sigma}}\,\partial
  J^{\alpha} J^{(\rho\bar{\imath})} \psi^{(\bar{\sigma}j)}(w)}$
$\displaystyle -\mskip4mu \frac{3b_1(k + N)(k + M + N)(k + 2N)}{M(k + M)(k +
  2M)}$ $\displaystyle \times\mskip3mu {\delta_{\rho\bar{\sigma}\,} \delta_{k\bar{\imath}}
t^{c}_{j\bar{\imath}}
  t^{d}_{k\bar{g}}\,J^{c} J^{d} J^{(\rho\bar{g})} \psi^{(\bar{\sigma}j)}(w)}$
$\displaystyle -\mskip4mu \frac{3b_1(k + N)(k + M + N)(k + 2N)}{M(k + M)(k +
  2M)}$ $\displaystyle \times\mskip3mu {\delta_{\rho\bar{\sigma}\,} \delta_{k\bar{\imath}}
t^{c}_{j\bar{\imath}}
  t^{d}_{k\bar{g}}\,J^{d} J^{c} J^{(\rho\bar{g})} \psi^{(\bar{\sigma}j)}(w)}$
$\displaystyle -\mskip4mu \frac{3b_1(k + M + N)}{M}$
$\displaystyle \times\mskip3mu {\delta_{\tau\bar{\sigma}\,}
  \delta_{j\bar{\imath}} t^{\alpha}_{\rho\bar{\sigma}} t^{\beta}_{\tau\bar{\nu}}\,J^{\alpha}
  J^{\beta} J^{(\rho\bar{\imath})} \psi^{(\bar{\nu}j)}(w)}$
$\displaystyle -\mskip4mu \frac{3b_1(k + M + N)}{M}$
$\displaystyle \times\mskip3mu {\delta_{\tau\bar{\sigma}\,}
  \delta_{j\bar{\imath}} t^{\alpha}_{\rho\bar{\sigma}} t^{\beta}_{\tau\bar{\nu}}\,J^{\beta}
  J^{\alpha} J^{(\rho\bar{\imath})} \psi^{(\bar{\nu}j)}(w)}$
$\displaystyle +\mskip4mu \frac{6b_1(k + N)(k + M + N)}{M(k + 2M)}$
$\displaystyle \times\mskip3mu {\delta_{\rho\bar{\sigma}\,}
  \delta_{\tau\bar{\nu}} \delta_{j\bar{\imath}} \delta_{k\bar{g}}\,J^{(\rho\bar{\imath})}
  J^{(\tau\bar{g})} J^{(\bar{\nu}j)} \psi^{(\bar{\sigma}k)}(w)}$
$\displaystyle +\mskip4mu \frac{12b_1(k + N)(k + M + N)}{M k(k + 2M)}$
$\displaystyle \times\mskip3mu {\delta_{\rho\bar{\sigma}\,}
  \delta_{\tau\bar{\nu}} \delta_{j\bar{\imath}} \delta_{k\bar{g}}\,J^{(\rho\bar{\imath})}
  J^{(\tau\bar{g})} J^{(\bar{\nu}k)} \psi^{(\bar{\sigma}j)}(w)}$
$\displaystyle +\mskip4mu \frac{12b_1(k + N)(k + M + N)}{M k(k + 2M)}$
$\displaystyle \times\mskip3mu {\delta_{\rho\bar{\sigma}\,}
  \delta_{\tau\bar{\nu}} \delta_{j\bar{\imath}} \delta_{k\bar{g}}\,J^{(\rho\bar{\imath})}
  J^{(\tau\bar{g})} J^{(\bar{\sigma}j)} \psi^{(\bar{\nu}k)}(w)}$
$\displaystyle +\mskip4mu \frac{6b_1(k + N)(k + M + N)}{M(k + 2M)}$
$\displaystyle \times\mskip3mu {\delta_{\rho\bar{\sigma}\,}
  \delta_{\tau\bar{\nu}} \delta_{j\bar{\imath}} \delta_{k\bar{g}}\,J^{(\rho\bar{\imath})}
  J^{(\tau\bar{g})} J^{(\bar{\sigma}k)}
  \psi^{(\bar{\nu}j)}(w)}\,.$\appendeqnum{eq:appA-Ghatp72-0}\par}\medskip
{\small\raggedright\spaceskip=0.38em\relax\xspaceskip=0.38em\relax\setlength{\lineskiplimit}{3pt}\setlength{\lineskip}{4.2pt}\binoppenalty=10000\relpenalty=10000%
\startopeq{\hat{G}^{-(\frac{7}{2}),0}(w)} \frac{6b_1(k + N)(k + M + N)(k + 2N)}{M k(k
  + M)(k + 2M)}$ $\displaystyle \times\mskip3mu {\delta_{\rho\bar{\sigma}\,} \delta_{j\bar{\imath}}\,J^{c}
J^{c}
  J^{(\bar{\sigma}j)} \psi^{(\rho\bar{\imath})}(w)}$
$\displaystyle +\mskip4mu \frac{b_1(k - 2)(k - 1)(k + 1)(k + M + N)(k + 2)(2k + M + N)(3k + 2M +
  2N)}{4M(k + M)(k + 2M)k^{2}}$ $\displaystyle \times\mskip4mu {\delta_{\rho\bar{\sigma}\,}
  \delta_{j\bar{\imath}}\,J^{(\bar{\sigma}j)} \partial^{2} \psi^{(\rho\bar{\imath})}(w)}$
$\displaystyle +\mskip4mu \frac{b_1(k + M + N)}{4M(k + M)(k + 2M)k^{2}}$
$\displaystyle \times\mskip3mu \bigl(3k^{6}$ $\displaystyle +\mskip4mu 10k^{5}M$
$\displaystyle +\mskip4mu 10k^{5}N$ $\displaystyle +\mskip4mu 8k^{4}M^{2}$
$\displaystyle +\mskip4mu 37k^{4}MN$ $\displaystyle +\mskip4mu 8k^{4}N^{2}$
$\displaystyle +\mskip4mu 6k^{4}$ $\displaystyle +\mskip4mu 30k^{3}M^{2}N$
$\displaystyle +\mskip4mu 30k^{3}MN^{2}$ $\displaystyle +\mskip4mu 25k^{3}M$
$\displaystyle +\mskip4mu 25k^{3}N$ $\displaystyle +\mskip4mu 24k^{2}M^{2}N^{2}$
$\displaystyle +\mskip4mu 14k^{2}M^{2}$ $\displaystyle +\mskip4mu 64k^{2}MN$
$\displaystyle +\mskip4mu 14k^{2}N^{2}$ $\displaystyle +\mskip4mu 24k^{2}$
$\displaystyle +\mskip4mu 24kM^{2}N$ $\displaystyle +\mskip4mu 24kMN^{2}$ $\displaystyle +\mskip4mu 28kM$
$\displaystyle +\mskip4mu 28kN$ $\displaystyle +\mskip4mu 8M^{2}$ $\displaystyle +\mskip4mu 16MN$
$\displaystyle +\mskip4mu 8N^{2}\bigr)$
$\displaystyle \times\mskip4mu {\delta_{\rho\bar{\sigma}\,} \delta_{j\bar{\imath}}\,\partial^{2}
  J^{(\bar{\sigma}j)} \psi^{(\rho\bar{\imath})}(w)}$
$\displaystyle +\mskip4mu \frac{9b_1(k - 2)(k + N)(k + M + N)(k + 2)(3k + 2M + 2N)}{4M k(k + M)(k +
  2M)}$ $\displaystyle \times\mskip4mu {\delta_{\rho\bar{\sigma}\,} t^{c}_{j\bar{\imath}}\,J^{c}
J^{(\bar{\sigma}j)} \partial
  \psi^{(\rho\bar{\imath})}(w)}$
$\displaystyle -\mskip4mu \frac{3b_1(k + N)(k + M + N)}{4M k(k + M)(k +
  2M)}$ $\displaystyle \times\mskip3mu \bigl(7k^{3}$ $\displaystyle +\mskip4mu 10k^{2}M$ $\displaystyle
+\mskip4mu 10k^{2}N$ $\displaystyle +\mskip4mu 16kMN$ $\displaystyle +\mskip4mu 4k$ $\displaystyle
-\mskip4mu 8M$ $\displaystyle +\mskip4mu 24N\bigr)$ $\displaystyle \times\mskip4mu
{\delta_{\rho\bar{\sigma}\,}
  t^{c}_{j\bar{\imath}}\,J^{c} \partial J^{(\bar{\sigma}j)} \psi^{(\rho\bar{\imath})}(w)}$
$\displaystyle -\mskip4mu \frac{12\sfac b_1(k + N)(k + M + N)(k + 2N)}{M k(k +
  2M)}$ $\displaystyle \times\mskip3mu {\delta_{\rho\bar{\sigma}\,} t^{c}_{j\bar{\imath}}\,J^{u(1)} J^{c}
J^{(\bar{\sigma}j)}
  \psi^{(\rho\bar{\imath})}(w)}$
$\displaystyle +\mskip4mu \frac{3b_1(k + N)(k + M + N)}{4M k(k + M)(k +
  2M)}$ $\displaystyle \times\mskip3mu \bigl(k^{3}$ $\displaystyle +\mskip4mu 2k^{2}M$ $\displaystyle
-\mskip4mu 10k^{2}N$ $\displaystyle -\mskip4mu 8kMN$ $\displaystyle -\mskip4mu 20k$ $\displaystyle
-\mskip4mu 24M$ $\displaystyle +\mskip4mu 8N\bigr)$ $\displaystyle \times\mskip4mu
{\delta_{\rho\bar{\sigma}\,}
  t^{c}_{j\bar{\imath}}\,\partial J^{c} J^{(\bar{\sigma}j)} \psi^{(\rho\bar{\imath})}(w)}$
$\displaystyle -\mskip4mu \frac{9\sfac b_1(k - 2)(k + N)(k + M + N)(k + 2)(3k + 2M + 2N)}{4M(k +
  2M)k^{2}}$ $\displaystyle \times\mskip4mu {\delta_{\rho\bar{\sigma}\,} \delta_{j\bar{\imath}}\,J^{u(1)}
J^{(\bar{\sigma}j)}
  \partial \psi^{(\rho\bar{\imath})}(w)}$
$\displaystyle +\mskip4mu \frac{6b_1(M + N)(k + N)(k + M + N)(k + 2N)}{N
  M^{2}k^{2}}$ $\displaystyle \times\mskip3mu {\delta_{\rho\bar{\sigma}\,} \delta_{j\bar{\imath}}\,J^{u(1)}
J^{u(1)}
  J^{(\bar{\sigma}j)} \psi^{(\rho\bar{\imath})}(w)}$
$\displaystyle +\mskip4mu \frac{3\sfac b_1(k + N)(k + M + N)}{4M(k +
  2M)k^{2}}$ $\displaystyle \times\mskip3mu \bigl(7k^{3}$ $\displaystyle +\mskip4mu 10k^{2}M$ $\displaystyle
+\mskip4mu 10k^{2}N$ $\displaystyle +\mskip4mu 32kMN$ $\displaystyle +\mskip4mu 4k$ $\displaystyle
+\mskip4mu 24M$ $\displaystyle +\mskip4mu 24N\bigr)$ $\displaystyle \times\mskip4mu
{\delta_{\rho\bar{\sigma}\,}
  \delta_{j\bar{\imath}}\,J^{u(1)} \partial J^{(\bar{\sigma}j)} \psi^{(\rho\bar{\imath})}(w)}$
$\displaystyle -\mskip4mu \frac{b_1(k - 2)(k + M + N)(k + 2)(3k + 2M + 2N)}{4M(k + M)(k +
  2M)k^{2}}$ $\displaystyle \times\mskip3mu \bigl(5k^{3}$ $\displaystyle +\mskip4mu 7k^{2}M$ $\displaystyle
+\mskip4mu 7k^{2}N$ $\displaystyle +\mskip4mu 9kMN$ $\displaystyle +\mskip4mu 4k$ $\displaystyle +\mskip4mu
2M$ $\displaystyle +\mskip4mu 2N\bigr)$ $\displaystyle \times\mskip4mu {\delta_{\rho\bar{\sigma}\,}
  \delta_{j\bar{\imath}}\,\partial J^{(\bar{\sigma}j)} \partial \psi^{(\rho\bar{\imath})}(w)}$
$\displaystyle -\mskip4mu \frac{3\sfac b_1(k + N)(k + M + N)}{4M(k +
  2M)k^{2}}$ $\displaystyle \times\mskip3mu \bigl(k^{3}$ $\displaystyle -\mskip4mu 10k^{2}M$ $\displaystyle
-\mskip4mu 10k^{2}N$ $\displaystyle -\mskip4mu 16kMN$ $\displaystyle -\mskip4mu 20k$ $\displaystyle
+\mskip4mu 8M$ $\displaystyle +\mskip4mu 8N\bigr)$ $\displaystyle \times\mskip4mu
{\delta_{\rho\bar{\sigma}\,}
  \delta_{j\bar{\imath}}\,\partial J^{u(1)} J^{(\bar{\sigma}j)} \psi^{(\rho\bar{\imath})}(w)}$
$\displaystyle -\mskip4mu \frac{12b_1(k + N)(k + M + N)}{M(k + 2M)}$
$\displaystyle \times\mskip3mu {t^{c}_{j\bar{\imath}\,}
  t^{\alpha}_{\rho\bar{\sigma}}\,J^{\alpha} J^{c} J^{(\bar{\sigma}j)} \psi^{(\rho\bar{\imath})}(w)}$
$\displaystyle +\mskip4mu \frac{6b_1(k + M + N)}{M k}$
$\displaystyle \times\mskip3mu {\delta_{\rho\bar{\sigma}\,}
  \delta_{j\bar{\imath}}\,J^{\alpha} J^{\alpha} J^{(\bar{\sigma}j)} \psi^{(\rho\bar{\imath})}(w)}$
$\displaystyle -\mskip4mu \frac{9b_1(k - 2)(k + M + N)(k + 2)(3k + 2M + 2N)}{4M k(k +
  2M)}$ $\displaystyle \times\mskip4mu {\delta_{j\bar{\imath}\,} t^{\alpha}_{\rho\bar{\sigma}}\,J^{\alpha}
J^{(\bar{\sigma}j)}
  \partial \psi^{(\rho\bar{\imath})}(w)}$
$\displaystyle +\mskip4mu \frac{3b_1(k + M + N)}{4M k(k + 2M)}$ $\displaystyle \times\mskip3mu \bigl(7k^{3}$
$\displaystyle +\mskip4mu 10k^{2}M$ $\displaystyle +\mskip4mu 10k^{2}N$ $\displaystyle +\mskip4mu 16kMN$
$\displaystyle +\mskip4mu 4k$ $\displaystyle +\mskip4mu 24M$ $\displaystyle -\mskip4mu 8N\bigr)$
$\displaystyle \times\mskip4mu {\delta_{j\bar{\imath}\,} t^{\alpha}_{\rho\bar{\sigma}}\,J^{\alpha}
  \partial J^{(\bar{\sigma}j)} \psi^{(\rho\bar{\imath})}(w)}$
$\displaystyle +\mskip4mu \frac{12\sfac b_1(k + N)(k + M + N)}{M k}$
$\displaystyle \times\mskip3mu {\delta_{j\bar{\imath}\,}
  t^{\alpha}_{\rho\bar{\sigma}}\,J^{u(1)} J^{\alpha} J^{(\bar{\sigma}j)}
  \psi^{(\rho\bar{\imath})}(w)}$
$\displaystyle -\mskip4mu \frac{3b_1(k + M + N)}{4M k(k + 2M)}$ $\displaystyle \times\mskip3mu \bigl(k^{3}$
$\displaystyle -\mskip4mu 10k^{2}M$ $\displaystyle +\mskip4mu 2k^{2}N$ $\displaystyle -\mskip4mu 8kMN$
$\displaystyle -\mskip4mu 20k$ $\displaystyle +\mskip4mu 8M$ $\displaystyle -\mskip4mu 24N\bigr)$
$\displaystyle \times\mskip4mu {\delta_{j\bar{\imath}\,} t^{\alpha}_{\rho\bar{\sigma}}\,\partial
  J^{\alpha} J^{(\bar{\sigma}j)} \psi^{(\rho\bar{\imath})}(w)}$
$\displaystyle +\mskip4mu \frac{3b_1(k + N)(k + M + N)(k + 2N)}{M(k + M)(k +
  2M)}$ $\displaystyle \times\mskip3mu {\delta_{\rho\bar{\sigma}\,} \delta_{k\bar{\imath}}
t^{c}_{j\bar{\imath}}
  t^{d}_{k\bar{g}}\,J^{c} J^{d} J^{(\bar{\sigma}j)} \psi^{(\rho\bar{g})}(w)}$
$\displaystyle +\mskip4mu \frac{3b_1(k + N)(k + M + N)(k + 2N)}{M(k + M)(k +
  2M)}$ $\displaystyle \times\mskip3mu {\delta_{\rho\bar{\sigma}\,} \delta_{k\bar{\imath}}
t^{c}_{j\bar{\imath}}
  t^{d}_{k\bar{g}}\,J^{d} J^{c} J^{(\bar{\sigma}j)} \psi^{(\rho\bar{g})}(w)}$
$\displaystyle +\mskip4mu \frac{3b_1(k + M + N)}{M}$
$\displaystyle \times\mskip3mu {\delta_{\tau\bar{\sigma}\,}
  \delta_{j\bar{\imath}} t^{\alpha}_{\rho\bar{\sigma}} t^{\beta}_{\tau\bar{\nu}}\,J^{\alpha}
  J^{\beta} J^{(\bar{\nu}j)} \psi^{(\rho\bar{\imath})}(w)}$
$\displaystyle +\mskip4mu \frac{3b_1(k + M + N)}{M}$
$\displaystyle \times\mskip3mu {\delta_{\tau\bar{\sigma}\,}
  \delta_{j\bar{\imath}} t^{\alpha}_{\rho\bar{\sigma}} t^{\beta}_{\tau\bar{\nu}}\,J^{\beta}
  J^{\alpha} J^{(\bar{\nu}j)} \psi^{(\rho\bar{\imath})}(w)}$
$\displaystyle -\mskip4mu \frac{6b_1(k + N)(k + M + N)}{M(k + 2M)}$
$\displaystyle \times\mskip3mu {\delta_{\rho\bar{\sigma}\,}
  \delta_{\tau\bar{\nu}} \delta_{j\bar{\imath}} \delta_{k\bar{g}}\,J^{(\rho\bar{\imath})}
  J^{(\bar{\nu}j)} J^{(\bar{\sigma}k)} \psi^{(\tau\bar{g})}(w)}$
$\displaystyle -\mskip4mu \frac{12b_1(k + N)(k + M + N)}{M k(k + 2M)}$
$\displaystyle \times\mskip3mu {\delta_{\rho\bar{\sigma}\,}
  \delta_{\tau\bar{\nu}} \delta_{j\bar{\imath}} \delta_{k\bar{g}}\,J^{(\rho\bar{\imath})}
  J^{(\bar{\nu}k)} J^{(\bar{\sigma}j)} \psi^{(\tau\bar{g})}(w)}$
$\displaystyle -\mskip4mu \frac{12b_1(k + N)(k + M + N)}{M k(k + 2M)}$
$\displaystyle \times\mskip3mu {\delta_{\rho\bar{\sigma}\,}
  \delta_{\tau\bar{\nu}} \delta_{j\bar{\imath}} \delta_{k\bar{g}}\,J^{(\rho\bar{\imath})}
  J^{(\bar{\sigma}j)} J^{(\bar{\nu}k)} \psi^{(\tau\bar{g})}(w)}$
$\displaystyle -\mskip4mu \frac{6b_1(k + N)(k + M + N)}{M(k + 2M)}$
$\displaystyle \times\mskip3mu {\delta_{\rho\bar{\sigma}\,}
  \delta_{\tau\bar{\nu}} \delta_{j\bar{\imath}} \delta_{k\bar{g}}\,J^{(\rho\bar{\imath})}
  J^{(\bar{\sigma}k)} J^{(\bar{\nu}j)}
  \psi^{(\tau\bar{g})}(w)}\,.$\appendeqnum{eq:appA-Ghatm72-0}\par}\medskip

%%%%%%%%%%%%%%%%%%%%%%%%%%%%%%%%%%%%%%%%%%%%%%%%%%%
\subsection{\texorpdfstring{The nonsinglet spin-$\protect\frac{7}{2}$ currents }{Spin-7/2 Nonsinglet Currents Ghat+-(7/2),a(w) (48 Terms Each)}}
\label{app:Ghata}
%%%%%%%%%%%%%%%%%%%%%%%%%%%%%%%%%%%%%%%%%%%%%%%%%%%%%%

From the definition 
in~\eqref{eq:Ghata_def},
the nonsinglet spin-$\frac{7}{2}$ currents are given by
\par\nobreak\vspace{2pt}%
{\small\raggedright\spaceskip=0.38em\relax\xspaceskip=0.38em\relax\setlength{\lineskiplimit}{3pt}\setlength{\lineskip}{4.2pt}\binoppenalty=10000\relpenalty=10000%
\startopeq{\hat{G}^{+(\frac{7}{2}),a}(w)} \frac{a_1N(k + 2N)}{k(k + M)(3k +
  2M)}$ $\displaystyle \times\mskip3mu {\delta_{\rho\bar{\sigma}\,} t^{a}_{j\bar{\imath}}\,J^{c} J^{c}
J^{(\rho\bar{\imath})}
  \psi^{(\bar{\sigma}j)}(w)}$
$\displaystyle +\mskip4mu \frac{a_1(k + 2N)(3k + 2M + 2N)}{2k(k + M)(3k +
  2M)}$ $\displaystyle \times\mskip4mu {\delta_{\rho\bar{\sigma}\,} t^{c}_{j\bar{\imath}}\,J^{a} J^{c}
J^{(\rho\bar{\imath})}
  \psi^{(\bar{\sigma}j)}(w)}$
$\displaystyle +\mskip4mu \frac{a_1(k + 2N)(3k + 2M + 2N)}{2k(k + M)(3k +
  2M)}$ $\displaystyle \times\mskip4mu {\delta_{\rho\bar{\sigma}\,} t^{c}_{j\bar{\imath}}\,J^{c} J^{a}
J^{(\rho\bar{\imath})}
  \psi^{(\bar{\sigma}j)}(w)}$
$\displaystyle +\mskip4mu \frac{a_1(k - 2)(k - 1)(k + 1)(k + 2)(2k + M + N)(3k + 2M + 2N)}{8(k +
  M)(3k + 2M)k^{2}}$ $\displaystyle \times\mskip4mu {\delta_{\rho\bar{\sigma}\,}
t^{a}_{j\bar{\imath}}\,J^{(\rho\bar{\imath})}
  \partial^{2} \psi^{(\bar{\sigma}j)}(w)}$
$\displaystyle +\mskip4mu \frac{a_1(k - 2)(k + 2)}{8(k + M)(3k +
  2M)k^{2}}$ $\displaystyle \times\mskip3mu \bigl(3k^{4}$ $\displaystyle +\mskip4mu 5k^{3}M$ $\displaystyle
+\mskip4mu 10k^{3}N$ $\displaystyle +\mskip4mu 2k^{2}M^{2}$ $\displaystyle +\mskip4mu
12k^{2}MN$ $\displaystyle +\mskip4mu 8k^{2}N^{2}$ $\displaystyle -\mskip4mu 6k^{2}$ $\displaystyle
+\mskip4mu 4kM^{2}N$ $\displaystyle +\mskip4mu 4kMN^{2}$ $\displaystyle -\mskip4mu 7kM$ $\displaystyle
-\mskip4mu 7kN$ $\displaystyle -\mskip4mu 2M^{2}$ $\displaystyle -\mskip4mu 4MN$ $\displaystyle -\mskip4mu
2N^{2}\bigr)$ $\displaystyle \times\mskip4mu {\delta_{\rho\bar{\sigma}\,}
  t^{a}_{j\bar{\imath}}\,\partial^{2} J^{(\rho\bar{\imath})} \psi^{(\bar{\sigma}j)}(w)}$
$\displaystyle -\mskip4mu \frac{3a_1(k - 2)(k + 2)(2k + M + N)(3k + 2M + 2N)}{8(k + M)(3k +
  2M)k^{2}}$ $\displaystyle \times\mskip4mu {\delta_{\rho\bar{\sigma}\,} \delta_{j\bar{\imath}}\,J^{a}
J^{(\rho\bar{\imath})}
  \partial \psi^{(\bar{\sigma}j)}(w)}$
$\displaystyle +\mskip4mu \frac{a_1(3k + 2M + 2N)}{8(k + M)(3k +
  2M)k^{2}}$ $\displaystyle \times\mskip3mu \bigl(6k^{3}$ $\displaystyle +\mskip4mu 5k^{2}M$ $\displaystyle
+\mskip4mu 21k^{2}N$ $\displaystyle +\mskip4mu 16kMN$ $\displaystyle +\mskip4mu 24k$ $\displaystyle
+\mskip4mu 12M$ $\displaystyle +\mskip4mu 12N\bigr)$ $\displaystyle \times\mskip4mu
{\delta_{\rho\bar{\sigma}\,}
  \delta_{j\bar{\imath}}\,J^{a} \partial J^{(\rho\bar{\imath})} \psi^{(\bar{\sigma}j)}(w)}$
$\displaystyle -\mskip4mu \frac{\sfac a_1(k + 2N)(3k + 2M + 2N)}{(k +
  M)k^{2}}$ $\displaystyle \times\mskip4mu {\delta_{\rho\bar{\sigma}\,} \delta_{j\bar{\imath}}\,J^{u(1)}
J^{a}
  J^{(\rho\bar{\imath})} \psi^{(\bar{\sigma}j)}(w)}$
$\displaystyle -\mskip4mu \frac{a_1(3k + 2M + 2N)}{8(k + M)(3k +
  2M)k^{2}}$ $\displaystyle \times\mskip3mu \bigl(4k^{3}$ $\displaystyle +\mskip4mu 3k^{2}M$ $\displaystyle
+\mskip4mu 11k^{2}N$ $\displaystyle +\mskip4mu 8kMN$ $\displaystyle +\mskip4mu 8k$ $\displaystyle +\mskip4mu
4M$ $\displaystyle +\mskip4mu 4N\bigr)$ $\displaystyle \times\mskip4mu {\delta_{\rho\bar{\sigma}\,}
  \delta_{j\bar{\imath}}\,\partial J^{a} J^{(\rho\bar{\imath})} \psi^{(\bar{\sigma}j)}(w)}$
$\displaystyle +\mskip4mu \frac{3\sfac a_1(k - 2)(k + N)(k + 2)(3k + 2M + 2N)}{8(k +
  M)k^{2}}$ $\displaystyle \times\mskip4mu {\delta_{\rho\bar{\sigma}\,} t^{a}_{j\bar{\imath}}\,J^{u(1)}
J^{(\rho\bar{\imath})}
  \partial \psi^{(\bar{\sigma}j)}(w)}$
$\displaystyle +\mskip4mu \frac{a_1(M + N)(k + N)(k + 2N)}{N M k^{2}}$
$\displaystyle \times\mskip3mu {\delta_{\rho\bar{\sigma}\,}
  t^{a}_{j\bar{\imath}}\,J^{u(1)} J^{u(1)} J^{(\rho\bar{\imath})} \psi^{(\bar{\sigma}j)}(w)}$
$\displaystyle -\mskip4mu \frac{\sfac a_1}{8(k + M)k^{2}}$ $\displaystyle \times\mskip3mu \bigl(7k^{4}$
$\displaystyle +\mskip4mu 6k^{3}M$ $\displaystyle +\mskip4mu 17k^{3}N$ $\displaystyle +\mskip4mu 18k^{2}MN$
$\displaystyle +\mskip4mu 10k^{2}N^{2}$ $\displaystyle +\mskip4mu 4k^{2}$
$\displaystyle +\mskip4mu 16kMN^{2}$ $\displaystyle +\mskip4mu 8kM$ $\displaystyle +\mskip4mu 28kN$
$\displaystyle +\mskip4mu 24MN$ $\displaystyle +\mskip4mu 24N^{2}\bigr)$
$\displaystyle \times\mskip4mu {\delta_{\rho\bar{\sigma}\,} t^{a}_{j\bar{\imath}}\,J^{u(1)}
  \partial J^{(\rho\bar{\imath})} \psi^{(\bar{\sigma}j)}(w)}$
$\displaystyle -\mskip4mu \frac{a_1(k - 2)(k + 2)(3k + 2M + 2N)}{8(k + M)(3k +
  2M)k^{2}}$ $\displaystyle \times\mskip3mu \bigl(5k^{3}$ $\displaystyle +\mskip4mu 4k^{2}M$ $\displaystyle
+\mskip4mu 7k^{2}N$ $\displaystyle +\mskip4mu 6kMN$ $\displaystyle +\mskip4mu 4k$ $\displaystyle +\mskip4mu
2M$ $\displaystyle +\mskip4mu 2N\bigr)$ $\displaystyle \times\mskip4mu {\delta_{\rho\bar{\sigma}\,}
  t^{a}_{j\bar{\imath}}\,\partial J^{(\rho\bar{\imath})} \partial \psi^{(\bar{\sigma}j)}(w)}$
$\displaystyle +\mskip4mu \frac{\sfac a_1(k + N)}{8(k + M)k^{2}}$
$\displaystyle \times\mskip3mu \bigl(k^{3}$ $\displaystyle +\mskip4mu 2k^{2}M$
$\displaystyle +\mskip4mu 6k^{2}N$ $\displaystyle +\mskip4mu 8kMN$ $\displaystyle +\mskip4mu 12k$
$\displaystyle +\mskip4mu 8M$ $\displaystyle +\mskip4mu 8N\bigr)$
$\displaystyle \times\mskip4mu {\delta_{\rho\bar{\sigma}\,} t^{a}_{j\bar{\imath}}\,\partial J^{u(1)}
  J^{(\rho\bar{\imath})} \psi^{(\bar{\sigma}j)}(w)}$
$\displaystyle +\mskip4mu \frac{a_1}{k}$ $\displaystyle \times\mskip3mu {\delta_{\rho\bar{\sigma}\,}
  t^{a}_{j\bar{\imath}}\,J^{\alpha} J^{\alpha} J^{(\rho\bar{\imath})} \psi^{(\bar{\sigma}j)}(w)}$
$\displaystyle -\mskip4mu \frac{a_1(3k + 2M + 2N)}{k(k + M)}$
$\displaystyle \times\mskip4mu {\delta_{j\bar{\imath}\,}
  t^{\alpha}_{\rho\bar{\sigma}}\,J^{\alpha} J^{a} J^{(\rho\bar{\imath})} \psi^{(\bar{\sigma}j)}(w)}$
$\displaystyle +\mskip4mu \frac{3a_1(k - 2)(k + 2)(3k + 2M + 2N)}{8k(k +
  M)}$ $\displaystyle \times\mskip4mu {t^{a}_{j\bar{\imath}\,} t^{\alpha}_{\rho\bar{\sigma}}\,J^{\alpha}
J^{(\rho\bar{\imath})}
  \partial \psi^{(\bar{\sigma}j)}(w)}$
$\displaystyle -\mskip4mu \frac{a_1}{8k(k + M)}$ $\displaystyle \times\mskip3mu \bigl(7k^{3}$
$\displaystyle +\mskip4mu 6k^{2}M$ $\displaystyle +\mskip4mu 10k^{2}N$ $\displaystyle +\mskip4mu 8kMN$
$\displaystyle +\mskip4mu 4k$ $\displaystyle +\mskip4mu 8M$ $\displaystyle -\mskip4mu 8N\bigr)$
$\displaystyle \times\mskip4mu {t^{a}_{j\bar{\imath}\,} t^{\alpha}_{\rho\bar{\sigma}}\,J^{\alpha} \partial
  J^{(\rho\bar{\imath})} \psi^{(\bar{\sigma}j)}(w)}$
$\displaystyle +\mskip4mu \frac{2\sfac a_1(k + N)}{k}$
$\displaystyle \times\mskip3mu {t^{a}_{j\bar{\imath}\,}
  t^{\alpha}_{\rho\bar{\sigma}}\,J^{u(1)} J^{\alpha} J^{(\rho\bar{\imath})}
  \psi^{(\bar{\sigma}j)}(w)}$
$\displaystyle +\mskip4mu \frac{a_1}{8k(k + M)}$ $\displaystyle \times\mskip3mu \bigl(k^{3}$
$\displaystyle +\mskip4mu 2k^{2}M$ $\displaystyle +\mskip4mu 2k^{2}N$ $\displaystyle +\mskip4mu 4kMN$
$\displaystyle +\mskip4mu 12k$ $\displaystyle +\mskip4mu 8M$ $\displaystyle +\mskip4mu 8N\bigr)$
$\displaystyle \times\mskip4mu {t^{a}_{j\bar{\imath}\,} t^{\alpha}_{\rho\bar{\sigma}}\,\partial J^{\alpha}
  J^{(\rho\bar{\imath})} \psi^{(\bar{\sigma}j)}(w)}$
$\displaystyle -\mskip4mu \frac{3a_1(k - 2)(k + 2)(k + 2N)(3k + 2M + 2N)}{8k(k + M)(3k +
  2M)}$ $\displaystyle \times\mskip4mu {\delta_{\rho\bar{\sigma}\,} \delta_{k\bar{\imath}}
t^{a}_{j\bar{\imath}}
  t^{c}_{k\bar{g}}\,J^{c} J^{(\rho\bar{g})} \partial \psi^{(\bar{\sigma}j)}(w)}$
$\displaystyle +\mskip4mu \frac{a_1(k + 2N)}{8k(k + M)(3k + 2M)}$
$\displaystyle \times\mskip3mu \bigl(3k^{3}$ $\displaystyle +\mskip4mu 2k^{2}M$
$\displaystyle +\mskip4mu 6k^{2}N$ $\displaystyle +\mskip4mu 8kMN$ $\displaystyle +\mskip4mu 12k$
$\displaystyle +\mskip4mu 8M$ $\displaystyle +\mskip4mu 24N\bigr)$
$\displaystyle \times\mskip4mu {\delta_{\rho\bar{\sigma}\,} \delta_{k\bar{\imath}}
  t^{a}_{j\bar{\imath}} t^{c}_{k\bar{g}}\,J^{c} \partial J^{(\rho\bar{g})}
  \psi^{(\bar{\sigma}j)}(w)}$
$\displaystyle -\mskip4mu \frac{\sfac a_1(k + 2N)^{2}}{2k(k + M)}$
$\displaystyle \times\mskip3mu {\delta_{\rho\bar{\sigma}\,}
  \delta_{k\bar{\imath}} t^{a}_{j\bar{\imath}} t^{c}_{k\bar{g}}\,J^{u(1)} J^{c} J^{(\rho\bar{g})}
  \psi^{(\bar{\sigma}j)}(w)}$
$\displaystyle +\mskip4mu \frac{a_1(k + 2N)}{8k(k + M)(3k + 2M)}$
$\displaystyle \times\mskip3mu \bigl(3k^{3}$ $\displaystyle +\mskip4mu 2k^{2}M$
$\displaystyle -\mskip4mu 2k^{2}N$ $\displaystyle -\mskip4mu 4kMN$ $\displaystyle -\mskip4mu 24k$
$\displaystyle -\mskip4mu 16M$ $\displaystyle -\mskip4mu 16N\bigr)$
$\displaystyle \times\mskip4mu {\delta_{\rho\bar{\sigma}\,} \delta_{k\bar{\imath}}
  t^{a}_{j\bar{\imath}} t^{c}_{k\bar{g}}\,\partial J^{c} J^{(\rho\bar{g})}
  \psi^{(\bar{\sigma}j)}(w)}$
$\displaystyle -\mskip4mu \frac{3a_1(k - 2)(k + 2)(2k + M + N)(3k + 2M + 2N)}{8k(k + M)(3k +
  2M)}$ $\displaystyle \times\mskip4mu {\delta_{\rho\bar{\sigma}\,} \delta_{k\bar{\imath}}
t^{c}_{j\bar{\imath}}
  t^{a}_{k\bar{g}}\,J^{c} J^{(\rho\bar{g})} \partial \psi^{(\bar{\sigma}j)}(w)}$
$\displaystyle +\mskip4mu \frac{a_1(3k + 2M + 2N)}{8k(k + M)(3k + 2M)}$
$\displaystyle \times\mskip3mu \bigl(6k^{3}$ $\displaystyle +\mskip4mu 5k^{2}M$
$\displaystyle +\mskip4mu 9k^{2}N$ $\displaystyle +\mskip4mu 8kMN$ $\displaystyle -\mskip4mu 4M$
$\displaystyle +\mskip4mu 12N\bigr)$
$\displaystyle \times\mskip4mu {\delta_{\rho\bar{\sigma}\,} \delta_{k\bar{\imath}} t^{c}_{j\bar{\imath}}
  t^{a}_{k\bar{g}}\,J^{c} \partial J^{(\rho\bar{g})} \psi^{(\bar{\sigma}j)}(w)}$
$\displaystyle -\mskip4mu \frac{\sfac a_1(k + 2N)(3k + 2M + 2N)}{2k(k +
  M)}$ $\displaystyle \times\mskip4mu {\delta_{\rho\bar{\sigma}\,} \delta_{k\bar{\imath}}
t^{c}_{j\bar{\imath}}
  t^{a}_{k\bar{g}}\,J^{u(1)} J^{c} J^{(\rho\bar{g})} \psi^{(\bar{\sigma}j)}(w)}$
$\displaystyle -\mskip4mu \frac{a_1(3k + 2M + 2N)}{8k(k + M)(3k + 2M)}$
$\displaystyle \times\mskip3mu \bigl(2k^{3}$ $\displaystyle +\mskip4mu k^{2}M$
$\displaystyle +\mskip4mu 7k^{2}N$ $\displaystyle +\mskip4mu 4kMN$ $\displaystyle +\mskip4mu 4k$
$\displaystyle +\mskip4mu 4M$ $\displaystyle -\mskip4mu 4N\bigr)$
$\displaystyle \times\mskip4mu {\delta_{\rho\bar{\sigma}\,} \delta_{k\bar{\imath}} t^{c}_{j\bar{\imath}}
  t^{a}_{k\bar{g}}\,\partial J^{c} J^{(\rho\bar{g})} \psi^{(\bar{\sigma}j)}(w)}$
$\displaystyle -\mskip4mu \frac{a_1(k + 2N)}{2(k + M)}$
$\displaystyle \times\mskip3mu {\delta_{k\bar{\imath}\,}
  t^{a}_{j\bar{\imath}} t^{c}_{k\bar{g}} t^{\alpha}_{\rho\bar{\sigma}}\,J^{\alpha} J^{c}
  J^{(\rho\bar{g})} \psi^{(\bar{\sigma}j)}(w)}$
$\displaystyle -\mskip4mu \frac{a_1(3k + 2M + 2N)}{2(k + M)}$
$\displaystyle \times\mskip4mu {\delta_{k\bar{\imath}\,}
  t^{c}_{j\bar{\imath}} t^{a}_{k\bar{g}} t^{\alpha}_{\rho\bar{\sigma}}\,J^{\alpha} J^{c}
  J^{(\rho\bar{g})} \psi^{(\bar{\sigma}j)}(w)}$
$\displaystyle +\mskip4mu \frac{a_1}{2}$
$\displaystyle \times\mskip3mu {\delta_{\tau\bar{\sigma}\,} t^{a}_{j\bar{\imath}}
  t^{\alpha}_{\rho\bar{\sigma}} t^{\beta}_{\tau\bar{\nu}}\,J^{\alpha} J^{\beta}
  J^{(\rho\bar{\imath})} \psi^{(\bar{\nu}j)}(w)}$
$\displaystyle +\mskip4mu \frac{a_1}{2}$
$\displaystyle \times\mskip3mu {\delta_{\tau\bar{\sigma}\,} t^{a}_{j\bar{\imath}}
  t^{\alpha}_{\rho\bar{\sigma}} t^{\beta}_{\tau\bar{\nu}}\,J^{\beta} J^{\alpha}
  J^{(\rho\bar{\imath})} \psi^{(\bar{\nu}j)}(w)}$
$\displaystyle -\mskip4mu \frac{a_1(3k + 2M + 2N)}{4(k + M)}$
$\displaystyle \times\mskip4mu {\delta_{\rho\bar{\sigma}\,}
  \delta_{\tau\bar{\nu}} \delta_{k\bar{g}} t^{a}_{j\bar{\imath}}\,J^{(\rho\bar{\imath})}
  J^{(\tau\bar{g})} J^{(\bar{\nu}j)} \psi^{(\bar{\sigma}k)}(w)}$
$\displaystyle -\mskip4mu \frac{a_1(k + 2N)}{2k(k + M)}$
$\displaystyle \times\mskip3mu {\delta_{\rho\bar{\sigma}\,}
  \delta_{\tau\bar{\nu}} \delta_{k\bar{g}} t^{a}_{j\bar{\imath}}\,J^{(\rho\bar{\imath})}
  J^{(\tau\bar{g})} J^{(\bar{\nu}k)} \psi^{(\bar{\sigma}j)}(w)}$
$\displaystyle -\mskip4mu \frac{a_1(3k + 2M + 2N)}{2k(k + M)}$
$\displaystyle \times\mskip4mu {\delta_{\rho\bar{\sigma}\,}
  \delta_{\tau\bar{\nu}} \delta_{k\bar{g}} t^{a}_{j\bar{\imath}}\,J^{(\rho\bar{\imath})}
  J^{(\tau\bar{g})} J^{(\bar{\sigma}j)} \psi^{(\bar{\nu}k)}(w)}$
$\displaystyle -\mskip4mu \frac{a_1(k + 2N)}{4(k + M)}$
$\displaystyle \times\mskip3mu {\delta_{\rho\bar{\sigma}\,}
  \delta_{\tau\bar{\nu}} \delta_{k\bar{g}} t^{a}_{j\bar{\imath}}\,J^{(\rho\bar{\imath})}
  J^{(\tau\bar{g})} J^{(\bar{\sigma}k)} \psi^{(\bar{\nu}j)}(w)}$
$\displaystyle -\mskip4mu \frac{a_1(3k + 2M + 2N)}{2k(k + M)}$
$\displaystyle \times\mskip4mu {\delta_{\rho\bar{\sigma}\,}
  \delta_{\tau\bar{\nu}} \delta_{k\bar{g}} t^{a}_{j\bar{\imath}}\,J^{(\rho\bar{g})}
  J^{(\tau\bar{\imath})} J^{(\bar{\nu}j)} \psi^{(\bar{\sigma}k)}(w)}$
$\displaystyle -\mskip4mu \frac{a_1(k + 2N)}{4(k + M)}$
$\displaystyle \times\mskip3mu {\delta_{\rho\bar{\sigma}\,}
  \delta_{\tau\bar{\nu}} \delta_{k\bar{g}} t^{a}_{j\bar{\imath}}\,J^{(\rho\bar{g})}
  J^{(\tau\bar{\imath})} J^{(\bar{\nu}k)} \psi^{(\bar{\sigma}j)}(w)}$
$\displaystyle -\mskip4mu \frac{a_1(3k + 2M + 2N)}{4(k + M)}$
$\displaystyle \times\mskip4mu {\delta_{\rho\bar{\sigma}\,}
  \delta_{\tau\bar{\nu}} \delta_{k\bar{g}} t^{a}_{j\bar{\imath}}\,J^{(\rho\bar{g})}
  J^{(\tau\bar{\imath})} J^{(\bar{\sigma}j)} \psi^{(\bar{\nu}k)}(w)}$
$\displaystyle -\mskip4mu \frac{a_1(k + 2N)}{2k(k + M)}$
$\displaystyle \times\mskip3mu {\delta_{\rho\bar{\sigma}\,}
  \delta_{\tau\bar{\nu}} \delta_{k\bar{g}} t^{a}_{j\bar{\imath}}\,J^{(\rho\bar{g})}
  J^{(\tau\bar{\imath})} J^{(\bar{\sigma}k)} \psi^{(\bar{\nu}j)}(w)}$
$\displaystyle +\mskip4mu \frac{a_1N(k + 2N)}{2(k + M)(3k + 2M)}$
$\displaystyle \times\mskip3mu {\delta_{\rho\bar{\sigma}\,}
  \delta_{k\bar{\imath}} \delta_{l\bar{g}} t^{a}_{j\bar{\imath}} t^{c}_{k\bar{g}}
  t^{d}_{l\bar{u}}\,J^{c} J^{d} J^{(\rho\bar{u})} \psi^{(\bar{\sigma}j)}(w)}$
$\displaystyle +\mskip4mu \frac{a_1N(k + 2N)}{2(k + M)(3k + 2M)}$
$\displaystyle \times\mskip3mu {\delta_{\rho\bar{\sigma}\,}
  \delta_{k\bar{\imath}} \delta_{l\bar{g}} t^{a}_{j\bar{\imath}} t^{c}_{k\bar{g}}
  t^{d}_{l\bar{u}}\,J^{d} J^{c} J^{(\rho\bar{u})} \psi^{(\bar{\sigma}j)}(w)}$
$\displaystyle +\mskip4mu \frac{a_1(k + 2N)(3k + 2M + 2N)}{4(k + M)(3k +
  2M)}$ $\displaystyle \times\mskip4mu {\delta_{\rho\bar{\sigma}\,} \delta_{k\bar{\imath}} \delta_{l\bar{g}}
t^{c}_{j\bar{\imath}}
  t^{a}_{k\bar{g}} t^{d}_{l\bar{u}}\,J^{c} J^{d} J^{(\rho\bar{u})} \psi^{(\bar{\sigma}j)}(w)}$
$\displaystyle +\mskip4mu \frac{a_1(k + 2N)(3k + 2M + 2N)}{4(k + M)(3k +
  2M)}$ $\displaystyle \times\mskip4mu {\delta_{\rho\bar{\sigma}\,} \delta_{k\bar{\imath}} \delta_{l\bar{g}}
t^{c}_{j\bar{\imath}}
  t^{a}_{k\bar{g}} t^{d}_{l\bar{u}}\,J^{d} J^{c} J^{(\rho\bar{u})} \psi^{(\bar{\sigma}j)}(w)}$
$\displaystyle +\mskip4mu \frac{a_1(k + 2N)(3k + 2M + 2N)}{4(k + M)(3k +
  2M)}$ $\displaystyle \times\mskip4mu {\delta_{\rho\bar{\sigma}\,} \delta_{k\bar{\imath}} \delta_{l\bar{g}}
t^{c}_{j\bar{\imath}}
  t^{d}_{k\bar{g}} t^{a}_{l\bar{u}}\,J^{c} J^{d} J^{(\rho\bar{u})} \psi^{(\bar{\sigma}j)}(w)}$
$\displaystyle +\mskip4mu \frac{a_1(k + 2N)(3k + 2M + 2N)}{4(k + M)(3k +
  2M)}$ $\displaystyle \times\mskip4mu {\delta_{\rho\bar{\sigma}\,} \delta_{k\bar{\imath}} \delta_{l\bar{g}}
t^{c}_{j\bar{\imath}}
  t^{d}_{k\bar{g}} t^{a}_{l\bar{u}}\,J^{d} J^{c} J^{(\rho\bar{u})} \psi^{(\bar{\sigma}j)}(w)}$
$\displaystyle +\mskip4mu \frac{a_1(k + 2N)(3k + 2M + 2N)}{2k(k + M)(3k +
  2M)}$ $\displaystyle \times\mskip4mu {\delta_{\rho\bar{\sigma}\,} \delta_{j\bar{\imath}} \delta_{k\bar{g}}
\delta_{l\bar{u}}
  \delta_{m\bar{v}} t^{a}_{j\bar{g}} t^{c}_{k\bar{u}} t^{d}_{l\bar{\imath}}\,J^{c} J^{d}
  J^{(\rho\bar{v})} \psi^{(\bar{\sigma}m)}(w)}$
$\displaystyle +\mskip4mu \frac{a_1(k + 2N)(3k + 2M + 2N)}{2k(k + M)(3k +
  2M)}$ $\displaystyle \times\mskip4mu {\delta_{\rho\bar{\sigma}\,} \delta_{j\bar{\imath}} \delta_{k\bar{g}}
\delta_{l\bar{u}}
  \delta_{m\bar{v}} t^{a}_{j\bar{g}} t^{c}_{k\bar{u}} t^{d}_{l\bar{\imath}}\,J^{d} J^{c}
  J^{(\rho\bar{v})} \psi^{(\bar{\sigma}m)}(w)}\,.$\appendeqnum{eq:appA-Ghatp72-a}\par}\medskip
{\small\raggedright\spaceskip=0.38em\relax\xspaceskip=0.38em\relax\setlength{\lineskiplimit}{3pt}\setlength{\lineskip}{4.2pt}\binoppenalty=10000\relpenalty=10000%
\startopeq{\hat{G}^{-(\frac{7}{2}),a}(w)} -\frac{a_1N(k + 2N)}{k(k + M)(3k +
  2M)}$ $\displaystyle \times\mskip3mu {\delta_{\rho\bar{\sigma}\,} t^{a}_{j\bar{\imath}}\,J^{c} J^{c}
J^{(\bar{\sigma}j)}
  \psi^{(\rho\bar{\imath})}(w)}$
$\displaystyle -\mskip4mu \frac{a_1(k + 2N)(3k + 2M + 2N)}{2k(k + M)(3k +
  2M)}$ $\displaystyle \times\mskip4mu {\delta_{\rho\bar{\sigma}\,} t^{c}_{j\bar{\imath}}\,J^{a} J^{c}
J^{(\bar{\sigma}j)}
  \psi^{(\rho\bar{\imath})}(w)}$
$\displaystyle -\mskip4mu \frac{a_1(k + 2N)(3k + 2M + 2N)}{2k(k + M)(3k +
  2M)}$ $\displaystyle \times\mskip4mu {\delta_{\rho\bar{\sigma}\,} t^{c}_{j\bar{\imath}}\,J^{c} J^{a}
J^{(\bar{\sigma}j)}
  \psi^{(\rho\bar{\imath})}(w)}$
$\displaystyle -\mskip4mu \frac{a_1(k - 2)(k - 1)(k + 1)(k + 2)(2k + M + N)(3k + 2M + 2N)}{8(k +
  M)(3k + 2M)k^{2}}$ $\displaystyle \times\mskip4mu {\delta_{\rho\bar{\sigma}\,}
t^{a}_{j\bar{\imath}}\,J^{(\bar{\sigma}j)}
  \partial^{2} \psi^{(\rho\bar{\imath})}(w)}$
$\displaystyle -\mskip4mu \frac{a_1}{8(k + M)(3k + 2M)k^{2}}$ $\displaystyle \times\mskip3mu \bigl(3k^{6}$
$\displaystyle +\mskip4mu 5k^{5}M$ $\displaystyle +\mskip4mu 10k^{5}N$
$\displaystyle +\mskip4mu 2k^{4}M^{2}$ $\displaystyle +\mskip4mu 18k^{4}MN$
$\displaystyle +\mskip4mu 8k^{4}N^{2}$ $\displaystyle +\mskip4mu 6k^{4}$
$\displaystyle +\mskip4mu 8k^{3}M^{2}N$ $\displaystyle +\mskip4mu 16k^{3}MN^{2}$
$\displaystyle +\mskip4mu 13k^{3}M$ $\displaystyle +\mskip4mu 25k^{3}N$
$\displaystyle +\mskip4mu 8k^{2}M^{2}N^{2}$ $\displaystyle +\mskip4mu 6k^{2}M^{2}$
$\displaystyle +\mskip4mu 44k^{2}MN$ $\displaystyle +\mskip4mu 14k^{2}N^{2}$
$\displaystyle +\mskip4mu 24k^{2}$ $\displaystyle +\mskip4mu 16kM^{2}N$ $\displaystyle +\mskip4mu 16kMN^{2}$
$\displaystyle +\mskip4mu 28kM$ $\displaystyle +\mskip4mu 28kN$ $\displaystyle +\mskip4mu 8M^{2}$
$\displaystyle +\mskip4mu 16MN$ $\displaystyle +\mskip4mu 8N^{2}\bigr)$
$\displaystyle \times\mskip4mu {\delta_{\rho\bar{\sigma}\,} t^{a}_{j\bar{\imath}}\,\partial^{2}
J^{(\bar{\sigma}j)}
  \psi^{(\rho\bar{\imath})}(w)}$
$\displaystyle -\mskip4mu \frac{3a_1(k - 2)(k + 2)(2k + M + N)(3k + 2M + 2N)}{8(k + M)(3k +
  2M)k^{2}}$ $\displaystyle \times\mskip4mu {\delta_{\rho\bar{\sigma}\,} \delta_{j\bar{\imath}}\,J^{a}
J^{(\bar{\sigma}j)} \partial
  \psi^{(\rho\bar{\imath})}(w)}$
$\displaystyle +\mskip4mu \frac{a_1(3k + 2M + 2N)}{8(k + M)(3k +
  2M)k^{2}}$ $\displaystyle \times\mskip3mu \bigl(6k^{3}$ $\displaystyle +\mskip4mu 5k^{2}M$ $\displaystyle
+\mskip4mu 21k^{2}N$ $\displaystyle +\mskip4mu 16kMN$ $\displaystyle +\mskip4mu 24k$ $\displaystyle
+\mskip4mu 12M$ $\displaystyle +\mskip4mu 12N\bigr)$ $\displaystyle \times\mskip4mu
{\delta_{\rho\bar{\sigma}\,}
  \delta_{j\bar{\imath}}\,J^{a} \partial J^{(\bar{\sigma}j)} \psi^{(\rho\bar{\imath})}(w)}$
$\displaystyle +\mskip4mu \frac{\sfac a_1(k + 2N)(3k + 2M + 2N)}{(k +
  M)k^{2}}$ $\displaystyle \times\mskip4mu {\delta_{\rho\bar{\sigma}\,} \delta_{j\bar{\imath}}\,J^{u(1)}
J^{a} J^{(\bar{\sigma}j)}
  \psi^{(\rho\bar{\imath})}(w)}$
$\displaystyle +\mskip4mu \frac{a_1(3k + 2M + 2N)}{8(k + M)(3k +
  2M)k^{2}}$ $\displaystyle \times\mskip3mu \bigl(8k^{3}$ $\displaystyle +\mskip4mu 5k^{2}M$ $\displaystyle
+\mskip4mu 13k^{2}N$ $\displaystyle +\mskip4mu 8kMN$ $\displaystyle -\mskip4mu 8k$ $\displaystyle -\mskip4mu
4M$ $\displaystyle -\mskip4mu 4N\bigr)$ $\displaystyle \times\mskip4mu {\delta_{\rho\bar{\sigma}\,}
  \delta_{j\bar{\imath}}\,\partial J^{a} J^{(\bar{\sigma}j)} \psi^{(\rho\bar{\imath})}(w)}$
$\displaystyle +\mskip4mu \frac{3\sfac a_1(k - 2)(k + N)(k + 2)(3k + 2M + 2N)}{8(k +
  M)k^{2}}$ $\displaystyle \times\mskip4mu {\delta_{\rho\bar{\sigma}\,} t^{a}_{j\bar{\imath}}\,J^{u(1)}
J^{(\bar{\sigma}j)}
  \partial \psi^{(\rho\bar{\imath})}(w)}$
$\displaystyle -\mskip4mu \frac{a_1(M + N)(k + N)(k + 2N)}{N M k^{2}}$
$\displaystyle \times\mskip3mu {\delta_{\rho\bar{\sigma}\,}
  t^{a}_{j\bar{\imath}}\,J^{u(1)} J^{u(1)} J^{(\bar{\sigma}j)} \psi^{(\rho\bar{\imath})}(w)}$
$\displaystyle -\mskip4mu \frac{\sfac a_1}{8(k + M)k^{2}}$ $\displaystyle \times\mskip3mu \bigl(7k^{4}$
$\displaystyle +\mskip4mu 6k^{3}M$ $\displaystyle +\mskip4mu 17k^{3}N$ $\displaystyle +\mskip4mu 18k^{2}MN$
$\displaystyle +\mskip4mu 10k^{2}N^{2}$ $\displaystyle +\mskip4mu 4k^{2}$
$\displaystyle +\mskip4mu 16kMN^{2}$ $\displaystyle +\mskip4mu 8kM$ $\displaystyle +\mskip4mu 28kN$
$\displaystyle +\mskip4mu 24MN$ $\displaystyle +\mskip4mu 24N^{2}\bigr)$
$\displaystyle \times\mskip4mu {\delta_{\rho\bar{\sigma}\,} t^{a}_{j\bar{\imath}}\,J^{u(1)}
  \partial J^{(\bar{\sigma}j)} \psi^{(\rho\bar{\imath})}(w)}$
$\displaystyle +\mskip4mu \frac{a_1(k - 2)(k + 2)(3k + 2M + 2N)}{8(k + M)(3k +
  2M)k^{2}}$ $\displaystyle \times\mskip3mu \bigl(5k^{3}$ $\displaystyle +\mskip4mu 4k^{2}M$ $\displaystyle
+\mskip4mu 7k^{2}N$ $\displaystyle +\mskip4mu 6kMN$ $\displaystyle +\mskip4mu 4k$ $\displaystyle +\mskip4mu
2M$ $\displaystyle +\mskip4mu 2N\bigr)$ $\displaystyle \times\mskip4mu {\delta_{\rho\bar{\sigma}\,}
  t^{a}_{j\bar{\imath}}\,\partial J^{(\bar{\sigma}j)} \partial \psi^{(\rho\bar{\imath})}(w)}$
$\displaystyle +\mskip4mu \frac{\sfac a_1}{8(k + M)k^{2}}$ $\displaystyle \times\mskip3mu \bigl(k^{4}$
$\displaystyle -\mskip4mu 2k^{3}M$ $\displaystyle -\mskip4mu 9k^{3}N$ $\displaystyle -\mskip4mu 14k^{2}MN$
$\displaystyle -\mskip4mu 10k^{2}N^{2}$ $\displaystyle -\mskip4mu 20k^{2}$
$\displaystyle -\mskip4mu 8kMN^{2}$ $\displaystyle -\mskip4mu 8kM$ $\displaystyle -\mskip4mu 12kN$
$\displaystyle +\mskip4mu 8MN$ $\displaystyle +\mskip4mu 8N^{2}\bigr)$
$\displaystyle \times\mskip4mu {\delta_{\rho\bar{\sigma}\,} t^{a}_{j\bar{\imath}}\,\partial
  J^{u(1)} J^{(\bar{\sigma}j)} \psi^{(\rho\bar{\imath})}(w)}$
$\displaystyle -\mskip4mu \frac{a_1}{k}$ $\displaystyle \times\mskip3mu {\delta_{\rho\bar{\sigma}\,}
  t^{a}_{j\bar{\imath}}\,J^{\alpha} J^{\alpha} J^{(\bar{\sigma}j)} \psi^{(\rho\bar{\imath})}(w)}$
$\displaystyle +\mskip4mu \frac{a_1(3k + 2M + 2N)}{k(k + M)}$
$\displaystyle \times\mskip4mu {\delta_{j\bar{\imath}\,}
  t^{\alpha}_{\rho\bar{\sigma}}\,J^{\alpha} J^{a} J^{(\bar{\sigma}j)} \psi^{(\rho\bar{\imath})}(w)}$
$\displaystyle +\mskip4mu \frac{3a_1(k - 2)(k + 2)(3k + 2M + 2N)}{8k(k +
  M)}$ $\displaystyle \times\mskip4mu {t^{a}_{j\bar{\imath}\,} t^{\alpha}_{\rho\bar{\sigma}}\,J^{\alpha}
J^{(\bar{\sigma}j)}
  \partial \psi^{(\rho\bar{\imath})}(w)}$
$\displaystyle -\mskip4mu \frac{a_1}{8k(k + M)}$ $\displaystyle \times\mskip3mu \bigl(7k^{3}$
$\displaystyle +\mskip4mu 6k^{2}M$ $\displaystyle +\mskip4mu 10k^{2}N$ $\displaystyle +\mskip4mu 8kMN$
$\displaystyle +\mskip4mu 4k$ $\displaystyle +\mskip4mu 8M$ $\displaystyle -\mskip4mu 8N\bigr)$
$\displaystyle \times\mskip4mu {t^{a}_{j\bar{\imath}\,} t^{\alpha}_{\rho\bar{\sigma}}\,J^{\alpha} \partial
  J^{(\bar{\sigma}j)} \psi^{(\rho\bar{\imath})}(w)}$
$\displaystyle -\mskip4mu \frac{2\sfac a_1(k + N)}{k}$
$\displaystyle \times\mskip3mu {t^{a}_{j\bar{\imath}\,}
  t^{\alpha}_{\rho\bar{\sigma}}\,J^{u(1)} J^{\alpha} J^{(\bar{\sigma}j)}
  \psi^{(\rho\bar{\imath})}(w)}$
$\displaystyle +\mskip4mu \frac{a_1}{8k(k + M)}$ $\displaystyle \times\mskip3mu \bigl(k^{3}$
$\displaystyle -\mskip4mu 2k^{2}M$ $\displaystyle +\mskip4mu 2k^{2}N$ $\displaystyle -\mskip4mu 4kMN$
$\displaystyle -\mskip4mu 20k$ $\displaystyle -\mskip4mu 8M$ $\displaystyle -\mskip4mu 24N\bigr)$
$\displaystyle \times\mskip4mu {t^{a}_{j\bar{\imath}\,} t^{\alpha}_{\rho\bar{\sigma}}\,\partial J^{\alpha}
  J^{(\bar{\sigma}j)} \psi^{(\rho\bar{\imath})}(w)}$
$\displaystyle -\mskip4mu \frac{3a_1(k - 2)(k + 2)(2k + M + N)(3k + 2M + 2N)}{8k(k + M)(3k +
  2M)}$ $\displaystyle \times\mskip4mu {\delta_{\rho\bar{\sigma}\,} \delta_{k\bar{\imath}}
t^{a}_{j\bar{\imath}}
  t^{c}_{k\bar{g}}\,J^{c} J^{(\bar{\sigma}j)} \partial \psi^{(\rho\bar{g})}(w)}$
$\displaystyle +\mskip4mu \frac{a_1(3k + 2M + 2N)}{8k(k + M)(3k + 2M)}$
$\displaystyle \times\mskip3mu \bigl(6k^{3}$ $\displaystyle +\mskip4mu 5k^{2}M$
$\displaystyle +\mskip4mu 9k^{2}N$ $\displaystyle +\mskip4mu 8kMN$ $\displaystyle -\mskip4mu 4M$
$\displaystyle +\mskip4mu 12N\bigr)$
$\displaystyle \times\mskip4mu {\delta_{\rho\bar{\sigma}\,} \delta_{k\bar{\imath}} t^{a}_{j\bar{\imath}}
  t^{c}_{k\bar{g}}\,J^{c} \partial J^{(\bar{\sigma}j)} \psi^{(\rho\bar{g})}(w)}$
$\displaystyle +\mskip4mu \frac{\sfac a_1(k + 2N)(3k + 2M + 2N)}{2k(k +
  M)}$ $\displaystyle \times\mskip4mu {\delta_{\rho\bar{\sigma}\,} \delta_{k\bar{\imath}}
t^{a}_{j\bar{\imath}}
  t^{c}_{k\bar{g}}\,J^{u(1)} J^{c} J^{(\bar{\sigma}j)} \psi^{(\rho\bar{g})}(w)}$
$\displaystyle -\mskip4mu \frac{a_1(3k + 2M + 2N)}{8k(k + M)(3k + 2M)}$
$\displaystyle \times\mskip3mu \bigl(2k^{3}$ $\displaystyle +\mskip4mu k^{2}M$
$\displaystyle -\mskip4mu 5k^{2}N$ $\displaystyle -\mskip4mu 4kMN$ $\displaystyle -\mskip4mu 20k$
$\displaystyle -\mskip4mu 12M$ $\displaystyle -\mskip4mu 4N\bigr)$
$\displaystyle \times\mskip4mu {\delta_{\rho\bar{\sigma}\,} \delta_{k\bar{\imath}}
  t^{a}_{j\bar{\imath}} t^{c}_{k\bar{g}}\,\partial J^{c} J^{(\bar{\sigma}j)}
  \psi^{(\rho\bar{g})}(w)}$
$\displaystyle -\mskip4mu \frac{3a_1(k - 2)(k + 2)(k + 2N)(3k + 2M + 2N)}{8k(k + M)(3k +
  2M)}$ $\displaystyle \times\mskip4mu {\delta_{\rho\bar{\sigma}\,} \delta_{k\bar{\imath}}
t^{c}_{j\bar{\imath}}
  t^{a}_{k\bar{g}}\,J^{c} J^{(\bar{\sigma}j)} \partial \psi^{(\rho\bar{g})}(w)}$
$\displaystyle +\mskip4mu \frac{a_1(k + 2N)}{8k(k + M)(3k + 2M)}$
$\displaystyle \times\mskip3mu \bigl(3k^{3}$ $\displaystyle +\mskip4mu 2k^{2}M$
$\displaystyle +\mskip4mu 6k^{2}N$ $\displaystyle +\mskip4mu 8kMN$ $\displaystyle +\mskip4mu 12k$
$\displaystyle +\mskip4mu 8M$ $\displaystyle +\mskip4mu 24N\bigr)$
$\displaystyle \times\mskip4mu {\delta_{\rho\bar{\sigma}\,} \delta_{k\bar{\imath}}
  t^{c}_{j\bar{\imath}} t^{a}_{k\bar{g}}\,J^{c} \partial J^{(\bar{\sigma}j)}
  \psi^{(\rho\bar{g})}(w)}$
$\displaystyle +\mskip4mu \frac{\sfac a_1(k + 2N)^{2}}{2k(k + M)}$
$\displaystyle \times\mskip3mu {\delta_{\rho\bar{\sigma}\,}
  \delta_{k\bar{\imath}} t^{c}_{j\bar{\imath}} t^{a}_{k\bar{g}}\,J^{u(1)} J^{c} J^{(\bar{\sigma}j)}
  \psi^{(\rho\bar{g})}(w)}$
$\displaystyle +\mskip4mu \frac{a_1(k + 2N)(3k^{3} + 2k^{2}M + 10k^{2}N + 4kMN - 16N)}{8k(k + M)(3k
  + 2M)}$ $\displaystyle \times\mskip3mu {\delta_{\rho\bar{\sigma}\,} \delta_{k\bar{\imath}}
t^{c}_{j\bar{\imath}}
  t^{a}_{k\bar{g}}\,\partial J^{c} J^{(\bar{\sigma}j)} \psi^{(\rho\bar{g})}(w)}$
$\displaystyle +\mskip4mu \frac{a_1(3k + 2M + 2N)}{2(k + M)}$
$\displaystyle \times\mskip4mu {\delta_{k\bar{\imath}\,}
  t^{a}_{j\bar{\imath}} t^{c}_{k\bar{g}} t^{\alpha}_{\rho\bar{\sigma}}\,J^{\alpha} J^{c}
  J^{(\bar{\sigma}j)} \psi^{(\rho\bar{g})}(w)}$
$\displaystyle +\mskip4mu \frac{a_1(k + 2N)}{2(k + M)}$
$\displaystyle \times\mskip3mu {\delta_{k\bar{\imath}\,}
  t^{c}_{j\bar{\imath}} t^{a}_{k\bar{g}} t^{\alpha}_{\rho\bar{\sigma}}\,J^{\alpha} J^{c}
  J^{(\bar{\sigma}j)} \psi^{(\rho\bar{g})}(w)}$
$\displaystyle -\mskip4mu \frac{a_1}{2}$
$\displaystyle \times\mskip3mu {\delta_{\tau\bar{\sigma}\,} t^{a}_{j\bar{\imath}}
  t^{\alpha}_{\rho\bar{\sigma}} t^{\beta}_{\tau\bar{\nu}}\,J^{\alpha} J^{\beta} J^{(\bar{\nu}j)}
  \psi^{(\rho\bar{\imath})}(w)}$
$\displaystyle -\mskip4mu \frac{a_1}{2}$
$\displaystyle \times\mskip3mu {\delta_{\tau\bar{\sigma}\,} t^{a}_{j\bar{\imath}}
  t^{\alpha}_{\rho\bar{\sigma}} t^{\beta}_{\tau\bar{\nu}}\,J^{\beta} J^{\alpha} J^{(\bar{\nu}j)}
  \psi^{(\rho\bar{\imath})}(w)}$
$\displaystyle +\mskip4mu \frac{a_1(3k + 2M + 2N)}{4(k + M)}$
$\displaystyle \times\mskip4mu {\delta_{\rho\bar{\sigma}\,}
  \delta_{\tau\bar{\nu}} \delta_{k\bar{g}} t^{a}_{j\bar{\imath}}\,J^{(\rho\bar{\imath})}
  J^{(\bar{\nu}j)} J^{(\bar{\sigma}k)} \psi^{(\tau\bar{g})}(w)}$
$\displaystyle +\mskip4mu \frac{a_1(3k + 2M + 2N)}{2k(k + M)}$
$\displaystyle \times\mskip4mu {\delta_{\rho\bar{\sigma}\,}
  \delta_{\tau\bar{\nu}} \delta_{k\bar{g}} t^{a}_{j\bar{\imath}}\,J^{(\rho\bar{\imath})}
  J^{(\bar{\nu}k)} J^{(\bar{\sigma}j)} \psi^{(\tau\bar{g})}(w)}$
$\displaystyle +\mskip4mu \frac{a_1(3k + 2M + 2N)}{2k(k + M)}$
$\displaystyle \times\mskip4mu {\delta_{\rho\bar{\sigma}\,}
  \delta_{\tau\bar{\nu}} \delta_{k\bar{g}} t^{a}_{j\bar{\imath}}\,J^{(\rho\bar{\imath})}
  J^{(\bar{\sigma}j)} J^{(\bar{\nu}k)} \psi^{(\tau\bar{g})}(w)}$
$\displaystyle +\mskip4mu \frac{a_1(3k + 2M + 2N)}{4(k + M)}$
$\displaystyle \times\mskip4mu {\delta_{\rho\bar{\sigma}\,}
  \delta_{\tau\bar{\nu}} \delta_{k\bar{g}} t^{a}_{j\bar{\imath}}\,J^{(\rho\bar{\imath})}
  J^{(\bar{\sigma}k)} J^{(\bar{\nu}j)} \psi^{(\tau\bar{g})}(w)}$
$\displaystyle +\mskip4mu \frac{a_1(k + 2N)}{2k(k + M)}$
$\displaystyle \times\mskip3mu {\delta_{\rho\bar{\sigma}\,}
  \delta_{\tau\bar{\nu}} \delta_{k\bar{g}} t^{a}_{j\bar{\imath}}\,J^{(\rho\bar{g})} J^{(\bar{\nu}j)}
  J^{(\bar{\sigma}k)} \psi^{(\tau\bar{\imath})}(w)}$
$\displaystyle +\mskip4mu \frac{a_1(k + 2N)}{4(k + M)}$
$\displaystyle \times\mskip3mu {\delta_{\rho\bar{\sigma}\,}
  \delta_{\tau\bar{\nu}} \delta_{k\bar{g}} t^{a}_{j\bar{\imath}}\,J^{(\rho\bar{g})} J^{(\bar{\nu}k)}
  J^{(\bar{\sigma}j)} \psi^{(\tau\bar{\imath})}(w)}$
$\displaystyle +\mskip4mu \frac{a_1(k + 2N)}{4(k + M)}$
$\displaystyle \times\mskip3mu {\delta_{\rho\bar{\sigma}\,}
  \delta_{\tau\bar{\nu}} \delta_{k\bar{g}} t^{a}_{j\bar{\imath}}\,J^{(\rho\bar{g})}
  J^{(\bar{\sigma}j)} J^{(\bar{\nu}k)} \psi^{(\tau\bar{\imath})}(w)}$
$\displaystyle +\mskip4mu \frac{a_1(k + 2N)}{2k(k + M)}$
$\displaystyle \times\mskip3mu {\delta_{\rho\bar{\sigma}\,}
  \delta_{\tau\bar{\nu}} \delta_{k\bar{g}} t^{a}_{j\bar{\imath}}\,J^{(\rho\bar{g})}
  J^{(\bar{\sigma}k)} J^{(\bar{\nu}j)} \psi^{(\tau\bar{\imath})}(w)}$
$\displaystyle -\mskip4mu \frac{a_1(k + 2N)(3k + 2M + 2N)}{4(k + M)(3k +
  2M)}$ $\displaystyle \times\mskip4mu {\delta_{\rho\bar{\sigma}\,} \delta_{k\bar{\imath}} \delta_{l\bar{g}}
t^{a}_{j\bar{\imath}}
  t^{c}_{k\bar{g}} t^{d}_{l\bar{u}}\,J^{c} J^{d} J^{(\bar{\sigma}j)} \psi^{(\rho\bar{u})}(w)}$
$\displaystyle -\mskip4mu \frac{a_1(k + 2N)(3k + 2M + 2N)}{4(k + M)(3k +
  2M)}$ $\displaystyle \times\mskip4mu {\delta_{\rho\bar{\sigma}\,} \delta_{k\bar{\imath}} \delta_{l\bar{g}}
t^{a}_{j\bar{\imath}}
  t^{c}_{k\bar{g}} t^{d}_{l\bar{u}}\,J^{d} J^{c} J^{(\bar{\sigma}j)} \psi^{(\rho\bar{u})}(w)}$
$\displaystyle -\mskip4mu \frac{a_1(k + 2N)(3k + 2M + 2N)}{4(k + M)(3k +
  2M)}$ $\displaystyle \times\mskip4mu {\delta_{\rho\bar{\sigma}\,} \delta_{k\bar{\imath}} \delta_{l\bar{g}}
t^{c}_{j\bar{\imath}}
  t^{a}_{k\bar{g}} t^{d}_{l\bar{u}}\,J^{c} J^{d} J^{(\bar{\sigma}j)} \psi^{(\rho\bar{u})}(w)}$
$\displaystyle -\mskip4mu \frac{a_1(k + 2N)(3k + 2M + 2N)}{4(k + M)(3k +
  2M)}$ $\displaystyle \times\mskip4mu {\delta_{\rho\bar{\sigma}\,} \delta_{k\bar{\imath}} \delta_{l\bar{g}}
t^{c}_{j\bar{\imath}}
  t^{a}_{k\bar{g}} t^{d}_{l\bar{u}}\,J^{d} J^{c} J^{(\bar{\sigma}j)} \psi^{(\rho\bar{u})}(w)}$
$\displaystyle -\mskip4mu \frac{a_1N(k + 2N)}{2(k + M)(3k + 2M)}$
$\displaystyle \times\mskip3mu {\delta_{\rho\bar{\sigma}\,}
  \delta_{k\bar{\imath}} \delta_{l\bar{g}} t^{c}_{j\bar{\imath}} t^{d}_{k\bar{g}}
  t^{a}_{l\bar{u}}\,J^{c} J^{d} J^{(\bar{\sigma}j)} \psi^{(\rho\bar{u})}(w)}$
$\displaystyle -\mskip4mu \frac{a_1N(k + 2N)}{2(k + M)(3k + 2M)}$
$\displaystyle \times\mskip3mu {\delta_{\rho\bar{\sigma}\,}
  \delta_{k\bar{\imath}} \delta_{l\bar{g}} t^{c}_{j\bar{\imath}} t^{d}_{k\bar{g}}
  t^{a}_{l\bar{u}}\,J^{d} J^{c} J^{(\bar{\sigma}j)} \psi^{(\rho\bar{u})}(w)}$
$\displaystyle -\mskip4mu \frac{a_1(k + 2N)(3k + 2M + 2N)}{2k(k + M)(3k +
  2M)}$ $\displaystyle \times\mskip4mu {\delta_{\rho\bar{\sigma}\,} \delta_{j\bar{\imath}} \delta_{k\bar{g}}
\delta_{l\bar{u}}
  \delta_{m\bar{v}} t^{a}_{j\bar{g}} t^{c}_{k\bar{u}} t^{d}_{l\bar{\imath}}\,J^{c} J^{d}
  J^{(\bar{\sigma}m)} \psi^{(\rho\bar{v})}(w)}$
$\displaystyle -\mskip4mu \frac{a_1(k + 2N)(3k + 2M + 2N)}{2k(k + M)(3k +
  2M)}$ $\displaystyle \times\mskip4mu {\delta_{\rho\bar{\sigma}\,} \delta_{j\bar{\imath}} \delta_{k\bar{g}}
\delta_{l\bar{u}}
  \delta_{m\bar{v}} t^{a}_{j\bar{g}} t^{c}_{k\bar{u}} t^{d}_{l\bar{\imath}}\,J^{d} J^{c}
  J^{(\bar{\sigma}m)} \psi^{(\rho\bar{v})}(w)}\,.$\appendeqnum{eq:appA-Ghatm72-a}\par}\medskip

%%%%%%%%%%%%%%%%%%%%%%%%%%%%%%%%%%%%%%%%%%%%%%%%%%%%%%%%
\subsection{\texorpdfstring{The singlet spin-$4$ current}{Neutral Primary Spin-4 Current W(4)(w) with Coefficients d1, ..., d66}}
\label{app:W4_seed}
%%%%%%%%%%%%%%%%%%%%%%%%%%%%%%%%%%%%%%%%%%%%%%%%%%%%%%%%%%

The neutral (or singlet) primary spin-$4$ current $W^{(4)}(w)$
is
described by
\par\nobreak\vspace{2pt}%
{\small\raggedright\spaceskip=0.36em\relax\xspaceskip=0.36em\relax\setlength{\lineskiplimit}{2.6pt}\setlength{\lineskip}{3.8pt}\binoppenalty=10000\relpenalty=10000%
\startopeq{W^{(4)}(w)} d_{1}\,J^{u(1)}\mkern1.5mu J^{u(1)}\mkern1.5mu
  J^{u(1)}\mkern1.5mu J^{u(1)}$
$\displaystyle +\mskip4mu d_{2}\,\delta_{\bar{i}\,k}\delta_{\rho\bar{\tau}}\,J^{u(1)} J^{u(1)}
  J^{(\rho\bar{i})} J^{(\bar{\tau}k)}$
$\displaystyle +\mskip4mu d_{3}\,\delta_{\bar{i}\,k}\delta_{\rho\bar{\tau}}\,J^{u(1)}
  J^{(\rho\bar{i})} \partial J^{(\bar{\tau}k)}$
$\displaystyle +\mskip4mu d_{4}\,\delta_{\bar{i}\,k}\delta_{\rho\bar{\tau}}\,J^{u(1)} \partial
  J^{(\rho\bar{i})} J^{(\bar{\tau}k)}$
$\displaystyle +\mskip4mu d_{5}\,\delta_{bc}\,J^{b}\mkern1.5mu J^{c}\mkern1.5mu J^{u(1)}\mkern1.5mu
  J^{u(1)}$
$\displaystyle +\mskip4mu d_{6}\,d^{bcr}\,J^{b}\mkern1.5mu J^{c}\mkern1.5mu J^{r}\mkern1.5mu
  J^{u(1)}$
$\displaystyle +\mskip4mu d_{7}\,f^{bcr}\,J^{b}\mkern1.5mu J^{c}\mkern1.5mu J^{r}\mkern1.5mu
  J^{u(1)}$
$\displaystyle +\mskip4mu d_{8}\,d^{bhe}\mkern1.5mu d^{cre}\,J^{b}\mkern1.5mu J^{c}\mkern1.5mu
  J^{r}\mkern1.5mu J^{h}$
$\displaystyle +\mskip4mu d_{9}\,d^{cre}\mkern1.5mu f^{bhe}\,J^{b}\mkern1.5mu J^{c}\mkern1.5mu
  J^{r}\mkern1.5mu J^{h}$
$\displaystyle +\mskip4mu d_{10}\,d^{bhe}\mkern1.5mu f^{cre}\,J^{b}\mkern1.5mu J^{c}\mkern1.5mu
  J^{r}\mkern1.5mu J^{h}$
$\displaystyle +\mskip4mu d_{11}\,f^{bhe}\mkern1.5mu f^{cre}\,J^{b}\mkern1.5mu J^{c}\mkern1.5mu
  J^{r}\mkern1.5mu J^{h}$
$\displaystyle +\mskip4mu d_{12}\,\delta_{bh}\mkern1.5mu \delta_{cr}\,J^{b}\mkern1.5mu
  J^{c}\mkern1.5mu J^{r}\mkern1.5mu J^{h}$
$\displaystyle +\mskip4mu d_{13}\,\delta_{bc}\mkern1.5mu \delta_{rh}\,J^{b}\mkern1.5mu
  J^{c}\mkern1.5mu J^{r}\mkern1.5mu J^{h}$
$\displaystyle +\mskip4mu d_{14}\,\delta_{bc}\mkern1.5mu
  \delta_{\bar{i}\,k}\delta_{\rho\bar{\tau}}\,J^{b} J^{c} J^{(\rho\bar{i})} J^{(\bar{\tau}k)}$
$\displaystyle +\mskip4mu d_{15}\,\delta_{bc}\,J^{b}\mkern1.5mu J^{c}\mkern1.5mu \partial J^{u(1)}$
$\displaystyle +\mskip4mu d_{16}\,\delta_{\beta\gamma}\,J^{\beta}\mkern1.5mu J^{\gamma}\mkern1.5mu
  J^{u(1)}\mkern1.5mu J^{u(1)}$
$\displaystyle +\mskip4mu d_{17}\,\delta_{bc}\mkern1.5mu \delta_{\beta\gamma}\,J^{\beta}\mkern1.5mu
  J^{\gamma}\mkern1.5mu J^{b}\mkern1.5mu J^{c}$
$\displaystyle +\mskip4mu d_{18}\,d^{\beta\gamma\delta}\,J^{\beta}\mkern1.5mu J^{\gamma}\mkern1.5mu
  J^{\delta}\mkern1.5mu J^{u(1)}$
$\displaystyle +\mskip4mu d_{19}\,f^{\beta\gamma\delta}\,J^{\beta}\mkern1.5mu J^{\gamma}\mkern1.5mu
  J^{\delta}\mkern1.5mu J^{u(1)}$
$\displaystyle +\mskip4mu d_{20}\,d^{\beta\omega\eta}\mkern1.5mu
  d^{\gamma\delta\eta}\,J^{\beta}\mkern1.5mu J^{\gamma}\mkern1.5mu J^{\delta}\mkern1.5mu J^{\omega}$
$\displaystyle +\mskip4mu d_{21}\,d^{\gamma\delta\eta}\mkern1.5mu
  f^{\beta\omega\eta}\,J^{\beta}\mkern1.5mu J^{\gamma}\mkern1.5mu J^{\delta}\mkern1.5mu J^{\omega}$
$\displaystyle +\mskip4mu d_{22}\,d^{\beta\omega\eta}\mkern1.5mu
  f^{\gamma\delta\eta}\,J^{\beta}\mkern1.5mu J^{\gamma}\mkern1.5mu J^{\delta}\mkern1.5mu J^{\omega}$
$\displaystyle +\mskip4mu d_{23}\,f^{\beta\omega\eta}\mkern1.5mu
  f^{\gamma\delta\eta}\,J^{\beta}\mkern1.5mu J^{\gamma}\mkern1.5mu J^{\delta}\mkern1.5mu J^{\omega}$
$\displaystyle +\mskip4mu d_{24}\,\delta_{\beta\omega}\mkern1.5mu
  \delta_{\gamma\delta}\,J^{\beta}\mkern1.5mu J^{\gamma}\mkern1.5mu J^{\delta}\mkern1.5mu
  J^{\omega}$
$\displaystyle +\mskip4mu d_{25}\,\delta_{\beta\gamma}\mkern1.5mu
  \delta_{\delta\omega}\,J^{\beta}\mkern1.5mu J^{\gamma}\mkern1.5mu J^{\delta}\mkern1.5mu
  J^{\omega}$
$\displaystyle +\mskip4mu d_{26}\,\delta_{\beta\gamma}\mkern1.5mu
  \delta_{\bar{i}\,k}\delta_{\rho\bar{\tau}}\,J^{\beta} J^{\gamma} J^{(\rho\bar{i})}
  J^{(\bar{\tau}k)}$
$\displaystyle +\mskip4mu d_{27}\,\delta_{\beta\gamma}\,J^{\beta}\mkern1.5mu J^{\gamma}\mkern1.5mu
  \partial J^{u(1)}$
$\displaystyle +\mskip4mu d_{28}\,\delta_{\bar{g}\,y}\delta_{\bar{i}k}\delta_{\bar{\nu}\sigma}\delta_{\rho\bar{\tau}}\,J^{(\rho\bar{g})}
  J^{(\sigma\bar{i})} J^{(\bar{\nu}y)} J^{(\bar{\tau}k)}$
$\displaystyle +\mskip4mu d_{29}\,\delta_{\bar{g}\,y}\delta_{\bar{i}k}\delta_{\bar{\nu}\sigma}\delta_{\rho\bar{\tau}}\,J^{(\rho\bar{i})}
  J^{(\sigma\bar{g})} J^{(\bar{\nu}k)} J^{(\bar{\tau}y)}$
$\displaystyle +\mskip4mu d_{30}\,\delta_{\bar{g}\,y}\delta_{\bar{i}k}\delta_{\bar{\nu}\sigma}\delta_{\rho\bar{\tau}}\,J^{(\rho\bar{i})}
  J^{(\sigma\bar{g})} J^{(\bar{\nu}y)} J^{(\bar{\tau}k)}$
$\displaystyle +\mskip4mu d_{31}\,\delta_{\bar{g}\,y}\delta_{\bar{i}k}\delta_{\bar{\nu}\sigma}\delta_{\rho\bar{\tau}}\,J^{(\rho\bar{i})}
  J^{(\sigma\bar{g})} J^{(\bar{\tau}k)} J^{(\bar{\nu}y)}$
$\displaystyle +\mskip4mu d_{32}\,\delta_{\bar{i}\,k}\delta_{\rho\bar{\tau}}\,J^{(\rho\bar{i})}
  \partial^{2}J^{(\bar{\tau}k)}$
$\displaystyle +\mskip4mu d_{33}\,\partial J^{u(1)}\mkern1.5mu J^{u(1)}\mkern1.5mu J^{u(1)}$
$\displaystyle +\mskip4mu d_{34}\,\delta_{\bar{i}\,k}\delta_{\rho\bar{\tau}}\,\partial J^{u(1)}
  J^{(\rho\bar{i})} J^{(\bar{\tau}k)}$
$\displaystyle +\mskip4mu d_{35}\,\partial J^{u(1)}\mkern1.5mu \partial J^{u(1)}$
$\displaystyle +\mskip4mu d_{36}\,\delta_{bc}\,\partial J^{b}\mkern1.5mu J^{c}\mkern1.5mu J^{u(1)}$
$\displaystyle +\mskip4mu d_{37}\,d^{bcr}\,\partial J^{b}\mkern1.5mu J^{c}\mkern1.5mu J^{r}$
$\displaystyle +\mskip4mu d_{38}\,f^{bcr}\,\partial J^{b}\mkern1.5mu J^{c}\mkern1.5mu J^{r}$
$\displaystyle +\mskip4mu d_{39}\,\delta_{bc}\,\partial J^{b}\mkern1.5mu \partial J^{c}$
$\displaystyle +\mskip4mu d_{40}\,\delta_{\beta\gamma}\,\partial J^{\beta}\mkern1.5mu
  J^{\gamma}\mkern1.5mu J^{u(1)}$
$\displaystyle +\mskip4mu d_{41}\,d^{\beta\gamma\delta}\,\partial J^{\beta}\mkern1.5mu
  J^{\gamma}\mkern1.5mu J^{\delta}$
$\displaystyle +\mskip4mu d_{42}\,f^{\beta\gamma\delta}\,\partial J^{\beta}\mkern1.5mu
  J^{\gamma}\mkern1.5mu J^{\delta}$
$\displaystyle +\mskip4mu d_{43}\,\delta_{\beta\gamma}\,\partial J^{\beta}\mkern1.5mu \partial
  J^{\gamma}$
$\displaystyle +\mskip4mu d_{44}\,\delta_{\bar{i}\,k}\delta_{\rho\bar{\tau}}\,\partial
  J^{(\rho\bar{i})} \partial J^{(\bar{\tau}k)}$
$\displaystyle +\mskip4mu d_{45}\,\partial^{2}J^{u(1)}\mkern1.5mu J^{u(1)}$
$\displaystyle +\mskip4mu d_{46}\,\delta_{bc}\,\partial^{2}J^{b}\mkern1.5mu J^{c}$
$\displaystyle +\mskip4mu d_{47}\,\delta_{\beta\gamma}\,\partial^{2}J^{\beta}\mkern1.5mu J^{\gamma}$
$\displaystyle +\mskip4mu d_{48}\,\delta_{\bar{i}\,k}\delta_{\rho\bar{\tau}}\,\partial^{2}J^{(\rho\bar{i})}
  J^{(\bar{\tau}k)}$
$\displaystyle +\mskip4mu d_{49}\,\delta_{\rho\bar{\tau}\,} t^{b}_{k\bar{i}}\,J^{b} J^{u(1)}
  J^{(\rho\bar{i})} J^{(\bar{\tau}k)}$
$\displaystyle +\mskip4mu d_{50}\,\delta_{\rho\bar{\tau}\,} t^{b}_{k\bar{i}}\,J^{b}
  J^{(\rho\bar{i})} \partial J^{(\bar{\tau}k)}$
$\displaystyle +\mskip4mu d_{51}\,\delta_{\rho\bar{\tau}\,} t^{b}_{k\bar{i}}\,J^{b} \partial
  J^{(\rho\bar{i})} J^{(\bar{\tau}k)}$
$\displaystyle +\mskip4mu d_{52}\,\delta_{\rho\bar{\tau}\,} t^{b}_{k\bar{i}}\,\partial J^{b}
  J^{(\rho\bar{i})} J^{(\bar{\tau}k)}$
$\displaystyle +\mskip4mu d_{53}\,d^{bcr}\mkern1.5mu \delta_{\rho\bar{\tau}\,}
  t^{r}_{k\bar{i}}\,J^{b} J^{c} J^{(\rho\bar{i})} J^{(\bar{\tau}k)}$
$\displaystyle +\mskip4mu d_{54}\,f^{bcr}\mkern1.5mu \delta_{\rho\bar{\tau}\,}
  t^{r}_{k\bar{i}}\,J^{b} J^{c} J^{(\rho\bar{i})} J^{(\bar{\tau}k)}$
$\displaystyle +\mskip4mu d_{55}\,\delta_{\bar{i}\,k} t^{\beta}_{\rho\bar{\tau}}\,J^{\beta} J^{u(1)}
  J^{(\rho\bar{i})} J^{(\bar{\tau}k)}$
$\displaystyle +\mskip4mu d_{56}\,\delta_{\bar{i}\,k} t^{\beta}_{\rho\bar{\tau}}\,J^{\beta}
  J^{(\rho\bar{i})} \partial J^{(\bar{\tau}k)}$
$\displaystyle +\mskip4mu d_{57}\,\delta_{\bar{i}\,k} t^{\beta}_{\rho\bar{\tau}}\,J^{\beta} \partial
  J^{(\rho\bar{i})} J^{(\bar{\tau}k)}$
$\displaystyle +\mskip4mu d_{58}\,\delta_{\bar{i}\,k} t^{\beta}_{\rho\bar{\tau}}\,\partial J^{\beta}
  J^{(\rho\bar{i})} J^{(\bar{\tau}k)}$
$\displaystyle +\mskip4mu d_{59}\,t^{b}_{k\bar{i}\,} t^{\beta}_{\rho\bar{\tau}}\,J^{\beta} J^{b}
  J^{(\rho\bar{i})} J^{(\bar{\tau}k)}$
$\displaystyle +\mskip4mu d_{60}\,\delta_{bc}\mkern1.5mu t^{c}_{k\bar{i}\,}
  t^{\beta}_{\rho\bar{\tau}}\,J^{\beta} J^{b} J^{(\rho\bar{i})} J^{(\bar{\tau}k)}$
$\displaystyle +\mskip4mu d_{61}\,\delta_{\beta\gamma}\mkern1.5mu \delta_{\bar{i}\,k}
  t^{\gamma}_{\rho\bar{\tau}}\,J^{\beta} J^{(\rho\bar{i})} \partial J^{(\bar{\tau}k)}$
$\displaystyle +\mskip4mu d_{62}\,\delta_{\beta\gamma}\mkern1.5mu \delta_{\bar{i}\,k}
  t^{\gamma}_{\rho\bar{\tau}}\,J^{\beta} \partial J^{(\rho\bar{i})} J^{(\bar{\tau}k)}$
$\displaystyle +\mskip4mu d_{63}\,\delta_{\beta\gamma}\mkern1.5mu \delta_{\bar{i}\,k}
  t^{\gamma}_{\rho\bar{\tau}}\,\partial J^{\beta} J^{(\rho\bar{i})} J^{(\bar{\tau}k)}$
$\displaystyle +\mskip4mu d_{64}\,d^{\beta\gamma\delta}\mkern1.5mu \delta_{\bar{i}\,k}
  t^{\delta}_{\rho\bar{\tau}}\,J^{\beta} J^{\gamma} J^{(\rho\bar{i})} J^{(\bar{\tau}k)}$
$\displaystyle +\mskip4mu d_{65}\,f^{\beta\gamma\delta}\mkern1.5mu \delta_{\bar{i}\,k}
  t^{\delta}_{\rho\bar{\tau}}\,J^{\beta} J^{\gamma} J^{(\rho\bar{i})} J^{(\bar{\tau}k)}$
$\displaystyle +\mskip4mu d_{66}\,\partial^{3}J^{u(1)}\,.$\appendeqnum{eq:appA-W4-op}\par}
The coefficients are presented in \cite{AhnKang2505}.

%%%%%%%%%%%%%%%%%%%%%%%%%%%%%%%%%%%%%%%%%%%%%%%%%%%%
\subsection{\texorpdfstring{The nonsinglet spin-$4$ current }{Charged Primary Spin-4 Seed Rbar KMa(w) with
Coefficients c1,
..., c17}}
%%%%%%%%%%%%%%%%%%%%%%%%%%%%%%%%%%%%%%%%%%%%%%%%%%%%%%%%%%%
\label{app:RbarKM_seed}

The nonsinglet spin-$4$ current
$\bar{R}^a_{\mathrm{KM}}(w)$ in Section~\ref{sec:4}
is given by
\begin{align}
\bar{R}^a_{\mathrm{KM}}(w) &= c_{1}\,d^{abc}\,K^b K^c(w) + c_{2}\,d^{abc}\,J^b P^c(w) + c_{3}\,T_B K^a(w) + c_{4}\,(J^c J^c) K^a(w) \nonumber\\
 &\eqop{+} c_{5}\,\partial^2 K^a(w) + c_{6}\,i f^{abc}\,\partial(J^b K^c)(w) + c_{7}\,i f^{abc}\,J^b \partial K^c(w) \nonumber\\
 &\eqop{+} c_{8}\,f^{abe} f^{ecd}\,J^b J^c K^d(w) + c_{9}\,d^{abe} d^{ecd}\,J^b J^c K^d(w) + c_{10}\,d^{abe} d^{ecd}\,(J^c J^d) K^b(w) \nonumber\\
 &\eqop{+} c_{11}\,d^{abc}\,J^b (T_B J^c)(w) + c_{12}\,d^{abc}\,J^b ((J^d J^d) J^c)(w) \nonumber\\
 &\eqop{+} c_{13}\,d^{abe} d^{bcd} d^{egh}\,(J^c J^d) (J^g J^h)(w) + c_{14}\,d^{abe} d^{ecd} d^{dgh}\,J^b J^c J^g J^h(w) \nonumber\\
 &\eqop{+} c_{15}\,d^{abc}\,\partial^2(J^b J^c)(w) + c_{16}\,d^{abc}\,J^b \partial^2 J^c(w) + c_{17}\,i f^{abe} d^{ecd}\,J^b \partial(J^c J^d)(w)\,,
 \label{eq:RbarKM_17term}
\end{align}
where the coefficients $c_{1}, \dots, c_{17}$ are given by
{\small\allowdisplaybreaks
\begin{align}
c_{1} &= -\frac{a_1\,(k + M)\,(k + 2N)}{2\,k\,(2k + M)\,(3k + 2M)\,D_{\mathrm{non}}(k, N, M)} \nonumber\\
&\eqop{\times} \bigl(3k^{2}MN - 12k^{2} + 2kM^{2}N - 14kM - 8kN - 4M^{2} - 4MN\bigr) \nonumber\\
&\eqop{\times} \Bigl(10k^{4}MN + 44k^{4} + 11k^{3}M^{2}N + 5k^{3}MN^{2} + 78k^{3}M + 88k^{3}N + 3k^{2}M^{3}N \nonumber\\
&\eqop{+} 3k^{2}M^{2}N^{2} + 40k^{2}M^{2} + 102k^{2}MN + 44k^{2}N^{2} + 6kM^{3} + 35kM^{2}N \nonumber\\
&\eqop{+} 29kMN^{2} + 3M^{3}N + 3M^{2}N^{2}\Bigr)\,, \nonumber\\[3pt]
c_{2} &= \frac{2\,M\,(k + 2N)}{k\,(2k + M)\,(3k + 2M)\,D_{\mathrm{non}}(k, N, M)} \nonumber\\
&\eqop{\times} \bigl(3k^{2}MN - 12k^{2} + 2kM^{2}N - 14kM - 8kN - 4M^{2} - 4MN\bigr) \nonumber\\
&\eqop{\times} \Bigl(10k^{4}MN + 44k^{4} + 11k^{3}M^{2}N + 5k^{3}MN^{2} + 78k^{3}M + 88k^{3}N + 3k^{2}M^{3}N \nonumber\\
&\eqop{+} 3k^{2}M^{2}N^{2} + 40k^{2}M^{2} + 102k^{2}MN + 44k^{2}N^{2} + 6kM^{3} + 35kM^{2}N \nonumber\\
&\eqop{+} 29kMN^{2} + 3M^{3}N + 3M^{2}N^{2}\Bigr)\,, \nonumber\\[3pt]
c_{3} &= \frac{2\,a_1\,(M^2 - 4)\,(k + M)\,(k + N)\,(k + 2N)\,(k + M + N)\,(11k + 6M)\,(2k + M + 2N)}{M\,(2k + M)\,(3k + 2M)\,D_{\mathrm{non}}(k, N, M)} \nonumber\\
&\eqop{\times} \bigl(3k^{2}MN - 12k^{2} + 2kM^{2}N - 14kM - 8kN - 4M^{2} - 4MN\bigr)\,, \nonumber\\[3pt]
c_{4} &= -\frac{a_1\,(M^2 - 4)\,(k + N)\,(k + 2N)\,(k + M + N)\,(11k + 6M)\,(2k + M + 2N)}{M\,(2k + M)\,(3k + 2M)\,D_{\mathrm{non}}(k, N, M)} \nonumber\\
&\eqop{\times} \bigl(3k^{2}MN - 12k^{2} + 2kM^{2}N - 14kM - 8kN - 4M^{2} - 4MN\bigr)\,, \nonumber\\[3pt]
c_{5} &= \frac{a_1\,(M^2 - 4)\,(k + M)\,(k + 2N)\,(2k + M + 2N)}{2\,(2k + M)^2\,(3k + 2M)\,D_{\mathrm{non}}(k, N, M)} \nonumber\\
&\eqop{\times} \bigl(3k^{2}MN - 12k^{2} + 2kM^{2}N - 14kM - 8kN - 4M^{2} - 4MN\bigr) \nonumber\\
&\eqop{\times} \Bigl(6k^{4}N + 7k^{3}MN + 3k^{3}N^{2} - 16k^{3} + 2k^{2}M^{2}N + 2k^{2}MN^{2} - 24k^{2}M \nonumber\\
&\eqop{-} 38k^{2}N - 8kM^{2} - 39kMN - 19kN^{2} - 10M^{2}N - 10MN^{2}\Bigr)\,, \nonumber\\[3pt]
c_{6} &= -\frac{a_1\,(M^2 - 4)\,(k + M)\,(k + 2N)\,(2k + M + 2N)}{4\,k\,M\,(2k + M)^2\,(3k + 2M)\,D_{\mathrm{non}}(k, N, M)} \nonumber\\
&\eqop{\times} \bigl(3k^{2}MN - 12k^{2} + 2kM^{2}N - 14kM - 8kN - 4M^{2} - 4MN\bigr) \nonumber\\
&\eqop{\times} \Bigl(8k^{4}MN + 88k^{4} + 10k^{3}M^{2}N + 4k^{3}MN^{2} + 144k^{3}M + 176k^{3}N + 3k^{2}M^{3}N \nonumber\\
&\eqop{+} 3k^{2}M^{2}N^{2} + 62k^{2}M^{2} + 192k^{2}MN + 88k^{2}N^{2} + 6kM^{3} + 58kM^{2}N \nonumber\\
&\eqop{+} 52kMN^{2} + 3M^{3}N + 3M^{2}N^{2}\Bigr)\,, \nonumber\\[3pt]
c_{7} &= \frac{3\,a_1\,(M^2 - 4)\,(k + M)\,(k + 2N)\,(2k + M + 2N)}{4\,k\,(2k + M)\,(3k + 2M)\,D_{\mathrm{non}}(k, N, M)} \nonumber\\
&\eqop{\times} \bigl(3k^{2}MN - 12k^{2} + 2kM^{2}N - 14kM - 8kN - 4M^{2} - 4MN\bigr) \nonumber\\
&\eqop{\times} \bigl(2k^{3}N + k^{2}MN + k^{2}N^{2} + 2k^{2} + 2kM + 2kN + MN + N^{2}\bigr)\,, \nonumber\\[3pt]
c_{8} &= -\frac{3\,a_1\,(M^2 - 4)\,(k + 2N)\,(2k + M + 2N)}{4\,k\,(2k + M)\,(3k + 2M)\,D_{\mathrm{non}}(k, N, M)} \nonumber\\
&\eqop{\times} \bigl(3k^{2}MN - 12k^{2} + 2kM^{2}N - 14kM - 8kN - 4M^{2} - 4MN\bigr) \nonumber\\
&\eqop{\times} \bigl(2k^{3}N + k^{2}MN + k^{2}N^{2} + 2k^{2} + 2kM + 2kN + MN + N^{2}\bigr)\,, \nonumber\\[3pt]
c_{9} &= \frac{a_1\,M\,(k + 2N)\,(2k + M + 2N)}{4\,k\,(k + M)\,(2k + M)\,(3k + 2M)\,D_{\mathrm{non}}(k, N, M)} \nonumber\\
&\eqop{\times} \bigl(3k^{2}MN - 12k^{2} + 2kM^{2}N - 14kM - 8kN - 4M^{2} - 4MN\bigr) \nonumber\\
&\eqop{\times} \Bigl(10k^{4}MN + 44k^{4} + 11k^{3}M^{2}N + 5k^{3}MN^{2} + 78k^{3}M + 88k^{3}N + 3k^{2}M^{3}N \nonumber\\
&\eqop{+} 3k^{2}M^{2}N^{2} + 40k^{2}M^{2} + 102k^{2}MN + 44k^{2}N^{2} + 6kM^{3} + 35kM^{2}N \nonumber\\
&\eqop{+} 29kMN^{2} + 3M^{3}N + 3M^{2}N^{2}\Bigr)\,, \nonumber\\[3pt]
c_{10} &= -\frac{a_1\,M\,(k + 2N)\,(2k + M + 2N)}{4\,k\,(2k + M)^2\,(3k + 2M)\,D_{\mathrm{non}}(k, N, M)} \nonumber\\
&\eqop{\times} \bigl(3k^{2}MN - 12k^{2} + 2kM^{2}N - 14kM - 8kN - 4M^{2} - 4MN\bigr) \nonumber\\
&\eqop{\times} \Bigl(10k^{4}MN + 44k^{4} + 11k^{3}M^{2}N + 5k^{3}MN^{2} + 78k^{3}M + 88k^{3}N + 3k^{2}M^{3}N \nonumber\\
&\eqop{+} 3k^{2}M^{2}N^{2} + 40k^{2}M^{2} + 102k^{2}MN + 44k^{2}N^{2} + 6kM^{3} + 35kM^{2}N \nonumber\\
&\eqop{+} 29kMN^{2} + 3M^{3}N + 3M^{2}N^{2}\Bigr)\,, \nonumber\\[3pt]
c_{11} &= \frac{4\,a_1\,(k + M)\,(k + N)\,(k + 2N)\,(k + M + N)}{k^2\,(2k + M)^2\,(3k + 2M)\,D_{\mathrm{non}}(k, N, M)} \nonumber\\
&\eqop{\times} \bigl(3k^{2}MN - 12k^{2} + 2kM^{2}N - 14kM - 8kN - 4M^{2} - 4MN\bigr) \nonumber\\
&\eqop{\times} \Bigl(10k^{4}MN + 44k^{4} + 11k^{3}M^{2}N + 5k^{3}MN^{2} + 78k^{3}M + 88k^{3}N + 3k^{2}M^{3}N \nonumber\\
&\eqop{+} 3k^{2}M^{2}N^{2} + 40k^{2}M^{2} + 102k^{2}MN + 44k^{2}N^{2} + 6kM^{3} + 35kM^{2}N \nonumber\\
&\eqop{+} 29kMN^{2} + 3M^{3}N + 3M^{2}N^{2}\Bigr)\,, \nonumber\\[3pt]
c_{12} &= -\frac{2\,a_1\,(k + M)\,(k + 2N)}{k^2\,(2k + M)^2\,(3k + 2M)^2\,(4k + 3M)\,D_{\mathrm{non}}(k, N, M)} \nonumber\\
&\eqop{\times} \bigl(3k^{2}MN - 12k^{2} + 2kM^{2}N - 14kM - 8kN - 4M^{2} - 4MN\bigr) \nonumber\\
&\eqop{\times} \Bigl(10k^{4}MN + 44k^{4} + 11k^{3}M^{2}N + 5k^{3}MN^{2} + 78k^{3}M + 88k^{3}N + 3k^{2}M^{3}N \nonumber\\
&\eqop{+} 3k^{2}M^{2}N^{2} + 40k^{2}M^{2} + 102k^{2}MN + 44k^{2}N^{2} + 6kM^{3} + 35kM^{2}N \nonumber\\
&\eqop{+} 29kMN^{2} + 3M^{3}N + 3M^{2}N^{2}\Bigr) \nonumber\\
&\eqop{\times} \bigl(12k^{3} + 17k^{2}M + 20k^{2}N + 6kM^{2} + 22kMN + 10kN^{2} + 6M^{2}N + 6MN^{2}\bigr)\,, \nonumber\\[3pt]
c_{13} &= -\frac{a_1\,M\,N\,(k + M)\,(k + 2N)\,(2k + M + N)}{2\,k\,(2k + M)^3\,(3k + 2M)\,(4k + 3M)\,D_{\mathrm{non}}(k, N, M)} \nonumber\\
&\eqop{\times} \bigl(3k^{2}MN - 12k^{2} + 2kM^{2}N - 14kM - 8kN - 4M^{2} - 4MN\bigr) \nonumber\\
&\eqop{\times} \Bigl(10k^{4}MN + 44k^{4} + 11k^{3}M^{2}N + 5k^{3}MN^{2} + 78k^{3}M + 88k^{3}N + 3k^{2}M^{3}N \nonumber\\
&\eqop{+} 3k^{2}M^{2}N^{2} + 40k^{2}M^{2} + 102k^{2}MN + 44k^{2}N^{2} + 6kM^{3} + 35kM^{2}N \nonumber\\
&\eqop{+} 29kMN^{2} + 3M^{3}N + 3M^{2}N^{2}\Bigr)\,, \nonumber\\[3pt]
c_{14} &= \frac{a_1\,M\,N\,(k + M)\,(k + 2N)\,(2k + M + N)}{k\,(2k + M)^2\,(3k + 2M)^2\,(4k + 3M)\,D_{\mathrm{non}}(k, N, M)} \nonumber\\
&\eqop{\times} \bigl(3k^{2}MN - 12k^{2} + 2kM^{2}N - 14kM - 8kN - 4M^{2} - 4MN\bigr) \nonumber\\
&\eqop{\times} \Bigl(10k^{4}MN + 44k^{4} + 11k^{3}M^{2}N + 5k^{3}MN^{2} + 78k^{3}M + 88k^{3}N + 3k^{2}M^{3}N \nonumber\\
&\eqop{+} 3k^{2}M^{2}N^{2} + 40k^{2}M^{2} + 102k^{2}MN + 44k^{2}N^{2} + 6kM^{3} + 35kM^{2}N \nonumber\\
&\eqop{+} 29kMN^{2} + 3M^{3}N + 3M^{2}N^{2}\Bigr)\,, \nonumber\\[3pt]
c_{15} &= \frac{a_1\,M\,N\,(k + M)\,(k + 2N)\,(2k + M + N)}{4\,k\,(2k + M)\,(3k + 2M)\,(4k + 3M)\,D_{\mathrm{non}}(k, N, M)} \nonumber\\
&\eqop{\times} \bigl(3k^{2}MN - 12k^{2} + 2kM^{2}N - 14kM - 8kN - 4M^{2} - 4MN\bigr) \nonumber\\
&\eqop{\times} \Bigl(10k^{4}MN + 44k^{4} + 11k^{3}M^{2}N + 5k^{3}MN^{2} + 78k^{3}M + 88k^{3}N + 3k^{2}M^{3}N \nonumber\\
&\eqop{+} 3k^{2}M^{2}N^{2} + 40k^{2}M^{2} + 102k^{2}MN + 44k^{2}N^{2} + 6kM^{3} + 35kM^{2}N \nonumber\\
&\eqop{+} 29kMN^{2} + 3M^{3}N + 3M^{2}N^{2}\Bigr)\,, \nonumber\\[3pt]
c_{16} &= \frac{a_1\,N\,(k + M)\,(k + 2N)\,(2k + M + N)\,(k^2M + 2kM^2 - 22k - 12M)}{2\,k^2\,(2k + M)\,(3k + 2M)^2\,(4k + 3M)\,D_{\mathrm{non}}(k, N, M)} \nonumber\\
&\eqop{\times} \bigl(3k^{2}MN - 12k^{2} + 2kM^{2}N - 14kM - 8kN - 4M^{2} - 4MN\bigr) \nonumber\\
&\eqop{\times} \Bigl(10k^{4}MN + 44k^{4} + 11k^{3}M^{2}N + 5k^{3}MN^{2} + 78k^{3}M + 88k^{3}N + 3k^{2}M^{3}N \nonumber\\
&\eqop{+} 3k^{2}M^{2}N^{2} + 40k^{2}M^{2} + 102k^{2}MN + 44k^{2}N^{2} + 6kM^{3} + 35kM^{2}N \nonumber\\
&\eqop{+} 29kMN^{2} + 3M^{3}N + 3M^{2}N^{2}\Bigr)\,, \nonumber\\[3pt]
c_{17} &= \frac{a_1\,M\,N\,(k + M)\,(k + 2N)\,(2k + M + N)}{2\,k\,(2k + M)\,(3k + 2M)^2\,(4k + 3M)\,D_{\mathrm{non}}(k, N, M)} \nonumber\\
&\eqop{\times} \bigl(3k^{2}MN - 12k^{2} + 2kM^{2}N - 14kM - 8kN - 4M^{2} - 4MN\bigr) \nonumber\\
&\eqop{\times} \Bigl(10k^{4}MN + 44k^{4} + 11k^{3}M^{2}N + 5k^{3}MN^{2} + 78k^{3}M + 88k^{3}N + 3k^{2}M^{3}N \nonumber\\
&\eqop{+} 3k^{2}M^{2}N^{2} + 40k^{2}M^{2} + 102k^{2}MN + 44k^{2}N^{2} + 6kM^{3} + 35kM^{2}N \nonumber\\
&\eqop{+} 29kMN^{2} + 3M^{3}N + 3M^{2}N^{2}\Bigr)\,. \label{eq:RbarKM_17coeffs}
\end{align}}
\noindent where $D_{\mathrm{non}}(k, N, M)$ denotes the polynomial
\begin{align}
D_{\mathrm{non}}(k, N, M) &\equiv 6k^{5}M^{2}N - 24k^{5}N + 7k^{4}M^{3}N + 19k^{4}M^{2}N^{2} - 16k^{4}M^{2} - 4k^{4}MN \nonumber\\
&\eqop{-} 36k^{4}N^{2} - 24k^{4} + 2k^{3}M^{4}N + 22k^{3}M^{3}N^{2} - 24k^{3}M^{3} + 8k^{3}M^{2}N^{3} \nonumber\\
&\eqop{+} 16k^{3}M^{2}N + 34k^{3}MN^{2} - 60k^{3}M - 12k^{3}N^{3} - 48k^{3}N + 6k^{2}M^{4}N^{2} \nonumber\\
&\eqop{-} 8k^{2}M^{4} + 6k^{2}M^{3}N^{3} + 7k^{2}M^{3}N + 71k^{2}M^{2}N^{2} - 48k^{2}M^{2} + 32k^{2}MN^{3} \nonumber\\
&\eqop{-} 96k^{2}MN - 36k^{2}N^{2} + 2kM^{4}N + 34kM^{3}N^{2} - 12kM^{3} + 32kM^{2}N^{3} \nonumber\\
&\eqop{-} 54kM^{2}N - 54kMN^{2} - 12kN^{3} + 6M^{4}N^{2} + 6M^{3}N^{3} - 6M^{3}N \nonumber\\
&\eqop{-} 18M^{2}N^{2} - 12MN^{3}\,. \label{eq:RbarKM_Dnon}
\end{align}

As before,  the current $ W^{-(4),0}$ appearing in the
equation $(1.3)$ of \cite{Ahn2107} can be written in terms of
  $W^{(4)}$ in \cite{AhnKang2505}, $ W^{+(4),0}$ in Section~3
and others.
Similarly,  the current $ W^{-(4),a}$
 appearing in the
equation $(1.3)$ of \cite{Ahn2107}
can be written in terms of
$P_{(4)}^a$ (or $\tilde{R}^a$ in \cite{AhnKang2505}),
$ \hat{W}^{+(4),a}$ in Section~4
and others. 

%%%%%%%%%%%%%%%%%%%%%%%%%%%%%%%%%%%%%%%%%%%%%%%%%%%%%%%%%%%
%%%%%%%%%%%%%%%%%%%%%%%%%%%%%%%%%%%%%%%%%%%%%%%%%%%%%%%%%%%%
% =========================================================================
% Appendix B: Singlet Multiplet (Section 3)
% =========================================================================
\section{\texorpdfstring{More on the singlet superspin-$3$ multiplet}{Action of
  (K, T) and Multiplet Expansions Related to Section 3}}
\label{app:singlet}
%%%%%%%%%%%%%%%%%%%%%%%%%%%%%%%%%%%%%%%%%%%%%%%%%%%%%%%
%%%%%%%%%%%%%%%%%%%%%%%%%%%%%%%%%%%%%%%%%%%%%%%%%%%%%%%%%%%%

%%%%%%%%%%%%%%%%%%%%%%%%%%%%%%%%%%%%%%%%%%%%%%%%%%%%%%
\subsection{\texorpdfstring{The action of the spins-$1,2$ currents on the
    superspin-$3$ multiplet}{Action of K(z) and T(z) on (W-(3),0, G+(7/2),0, G-(7/2),0,
  W+(4),0)}}
\label{app:singlet_KT}
%%%%%%%%%%%%%%%%%%%%%%%%%%%%%%%%%%%%%%%%%%%%%%%%%%

Because all the currents are regular with
respect to the denominator $U(1)$ current
  in~\eqref{eq:2.14}
\begin{align}
\sqrt{MN(M+N)}\,J^{u(1)}(z) + (M+N)\,J^{u(1)}_f(z)\,,
\end{align}
the following relation for any field $\Phi(w)$
by ignoring the indices holds
\begin{align}
  K(z)\,\Phi(w)\Bigg|_{\text{pole-n}} &=
  -\,J^{u(1)}_f(z)\,\Phi(w)\Bigg|_{\text{pole-n}}\,.
  \label{eq:B_K_rel}
\end{align}
This implies that
the third-order pole of $K(z)\,W^{-(3),0}(w)$ vanishes, for example.
In terms of
  $f^{\mathrm{sing},1}_{+\frac{3}{2},\,4,\,+\frac{3}{2}}$ and
  $f^{\mathrm{sing},1}_{+\frac{3}{2},\,4,\,+\frac{5}{2}}$ in~\eqref{eq:f_sing_explicit}, the
OPEs of the spin-$1$ and the spin-$2$ currents 
with  the components of superspin-$3$ multiplet 
for all poles of spin $\le 4$ under the convention of
  Section~3  are
\begin{align}
K(z)\,W^{-(3),0}(w) &= \frac{1}{(z-w)^2}\Biggl[2\,f^{\mathrm{sing},1}_{+\frac{3}{2},\,4,\,+\frac{5}{2}}\,W^{-(2),0}
\nonumber\\
&\eqop{-} \frac{2}{3}(k+M+N)\,f^{\mathrm{sing},1}_{+\frac{3}{2},\,4,\,+\frac{3}{2}}\left(T -
  \frac{1}{2(k+M+N)}\bigl(J^a + J^a_f\bigr)^2\right)\Biggr](w) + \cdots\,, \nonumber\\
K(z)\,G^{\pm(\frac{7}{2}),0}(w) &=
  \frac{1}{(z-w)^3}\,(k+M+N)\,f^{\mathrm{sing},1}_{+\frac{3}{2},\,4,\,+\frac{3}{2}}\,G^\pm(w)
  \nonumber\\
&\eqop{+} \frac{1}{(z-w)^2}\Biggl[4(k+M+N)\,f^{\mathrm{sing},1}_{+\frac{3}{2},\,4,\,+\frac{5}{2}}\,G^{\pm(\frac{5}{2}),0}
\nonumber\\
&\eqop{-} \frac{1}{3}(k+M+N)\,f^{\mathrm{sing},1}_{+\frac{3}{2},\,4,\,+\frac{3}{2}}\,\partial
G^\pm\Biggr](w) \pm \frac{1}{(z-w)}\,G^{\pm(\frac{7}{2}),0}(w) + \cdots\,, \nonumber\\
K(z)\,W^{+(4),0}(w) &= \frac{1}{(z-w)^4}\,(k+M+N)^2
  f^{\mathrm{sing},1}_{+\frac{3}{2},\,4,\,+\frac{3}{2}}\,K(w) \nonumber\\
&\eqop{-} \frac{1}{(z-w)^3}\,(k+M+N)^2
  f^{\mathrm{sing},1}_{+\frac{3}{2},\,4,\,+\frac{3}{2}}\,\partial K(w) \nonumber\\
&\eqop{+} \frac{1}{(z-w)^2}\Biggl[-3(k+M+N)\,W^{-(3),0}
  + 4(k+M+N)\,f^{\mathrm{sing},1}_{+\frac{3}{2},\,4,\,+\frac{5}{2}}\,W^{+(3),0} \nonumber\\
&\eqop{+} \frac{1}{6}(k+M+N)^2 f^{\mathrm{sing},1}_{+\frac{3}{2},\,4,\,+\frac{3}{2}}\,\partial^2
  K\Biggr](w) + \cdots\,, \label{eq:B.1}
\end{align}
and
\begin{align}
T(z)\,W^{-(3),0}(w) &= -\frac{1}{(z-w)^4}\,(k+M+N)\,f^{\mathrm{sing},1}_{+\frac{3}{2},\,4,\,+\frac{3}{2}}\,K(w)
  \nonumber\\
&\eqop{+} \frac{1}{(z-w)^2}\,3\,W^{-(3),0}(w) + \frac{1}{(z-w)}\,\partial W^{-(3),0}(w) + \cdots\,,
  \nonumber\\
T(z)\,G^{\pm(\frac{7}{2}),0}(w) &=
  \pm\frac{1}{(z-w)^4}\,\frac{5}{2}(k+M+N)\,f^{\mathrm{sing},1}_{+\frac{3}{2},\,4,\,+\frac{3}{2}}\,G^\pm(w)
  \nonumber\\
&\eqop{+} \frac{1}{(z-w)^2}\,\frac{7}{2}\,G^{\pm(\frac{7}{2}),0}(w) + \frac{1}{(z-w)}\,\partial
  G^{\pm(\frac{7}{2}),0}(w) + \cdots\,, \nonumber\\
T(z)\,W^{+(4),0}(w) &= \frac{1}{(z-w)^4}\Biggl[-3(k+M+N)\,f^{\mathrm{sing},1}_{+\frac{3}{2},\,4,\,+\frac{5}{2}}\,W^{-(2),0}
\nonumber\\
&\eqop{+} 5(k+M+N)^2 f^{\mathrm{sing},1}_{+\frac{3}{2},\,4,\,+\frac{3}{2}}\left(T -
  \frac{1}{2(k+M+N)}\bigl(J^a + J^a_f\bigr)^2\right)\Biggr](w) \nonumber\\
&\eqop{+} \frac{1}{(z-w)^2}\,4\,W^{+(4),0}(w) + \frac{1}{(z-w)}\,\partial W^{+(4),0}(w) + \cdots\,.
  \label{eq:B.2}
\end{align}
It is easy to observe that all the components of
the singlet superspin-$3$ multiplet are
quasiprimaries.
There are nonzero fourth-order poles in these OPEs.

  %%%%%%%%%%%%%%%%%%%%%%%%%%%%%%%%%%%%%%%%%%%%%%%%%%%%
\subsection{\texorpdfstring{The coefficients  of spin-$3$ current
}{Explicit Coefficients c1, ..., c38 of W-(3),0(w) in Eq. (3.8)}}
\label{app:W3m0_coeffs}
%%%%%%%%%%%%%%%%%%%%%%%%%%%%%%%%%%%%%%%%%%%%%%%%%%%%%%

The $38$ non-zero
coefficients  of
the singlet spin-$3$ current
in~\eqref{eq:op_W3m0}  are
\par\nobreak\vspace{3pt}%
{\footnotesize\spaceskip=0.35em\relax\xspaceskip=0.35em\relax\rightskip=0pt plus
14em\relax\emergencystretch=10em\relax\setlength{\lineskiplimit}{2.2pt}\setlength{\lineskip}{3.6pt}\binoppenalty=10000\relpenalty=10000%
\noindent$\displaystyle c_{1} = -\frac{288\,\sfac\,b_1^{2}\,(M + N)(k + N)^{2}(k + M + N)^{2}}{M^{2}k^{3}(k
+ 2M)^{2}\,D(k, N, M)}$ $\displaystyle \bigl(16k^{8}MN$ $\displaystyle +\mskip3mu 16k^{8}$
$\displaystyle +\mskip3mu 44k^{7}M^{2}N$ $\displaystyle +\mskip3mu 44k^{7}MN^{2}$
$\displaystyle +\mskip3mu 60k^{7}M$ $\displaystyle +\mskip3mu 60k^{7}N$
$\displaystyle +\mskip3mu 36k^{6}M^{3}N$ $\displaystyle +\mskip3mu 106k^{6}M^{2}N^{2}$
$\displaystyle +\mskip3mu 86k^{6}M^{2}$ $\displaystyle +\mskip3mu 36k^{6}MN^{3}$
$\displaystyle +\mskip3mu 76k^{6}MN$ $\displaystyle +\mskip3mu 86k^{6}N^{2}$
$\displaystyle -\mskip3mu 130k^{6}$ $\displaystyle +\mskip3mu 9k^{5}M^{4}N$
$\displaystyle +\mskip3mu 70k^{5}M^{3}N^{2}$ $\displaystyle +\mskip3mu 56k^{5}M^{3}$
$\displaystyle +\mskip3mu 70k^{5}M^{2}N^{3}$ $\displaystyle -\mskip3mu 101k^{5}M^{2}N$
$\displaystyle +\mskip3mu 9k^{5}MN^{4}$ $\displaystyle -\mskip3mu 101k^{5}MN^{2}$
$\displaystyle -\mskip3mu 548k^{5}M$ $\displaystyle +\mskip3mu 56k^{5}N^{3}$
$\displaystyle -\mskip3mu 548k^{5}N$ $\displaystyle +\mskip3mu 13k^{4}M^{4}N^{2}$
$\displaystyle +\mskip3mu 14k^{4}M^{4}$ $\displaystyle +\mskip3mu 26k^{4}M^{3}N^{3}$
$\displaystyle -\mskip3mu 152k^{4}M^{3}N$ $\displaystyle +\mskip3mu 13k^{4}M^{2}N^{4}$
$\displaystyle -\mskip3mu 624k^{4}M^{2}N^{2}$ $\displaystyle -\mskip3mu 850k^{4}M^{2}$
$\displaystyle -\mskip3mu 152k^{4}MN^{3}$ $\displaystyle -\mskip3mu 1992k^{4}MN$
$\displaystyle +\mskip3mu 14k^{4}N^{4}$ $\displaystyle -\mskip3mu 850k^{4}N^{2}$
$\displaystyle -\mskip3mu 45k^{3}M^{4}N$ $\displaystyle -\mskip3mu 486k^{3}M^{3}N^{2}$
$\displaystyle -\mskip3mu 576k^{3}M^{3}$ $\displaystyle -\mskip3mu 486k^{3}M^{2}N^{3}$
$\displaystyle -\mskip3mu 2587k^{3}M^{2}N$ $\displaystyle -\mskip3mu 45k^{3}MN^{4}$
$\displaystyle -\mskip3mu 2587k^{3}MN^{2}$ $\displaystyle -\mskip3mu 576k^{3}N^{3}$
$\displaystyle -\mskip3mu 99k^{2}M^{4}N^{2}$ $\displaystyle -\mskip3mu 144k^{2}M^{4}$
$\displaystyle -\mskip3mu 198k^{2}M^{3}N^{3}$ $\displaystyle -\mskip3mu 1440k^{2}M^{3}N$
$\displaystyle -\mskip3mu 99k^{2}M^{2}N^{4}$ $\displaystyle -\mskip3mu 2592k^{2}M^{2}N^{2}$
$\displaystyle -\mskip3mu 1440k^{2}MN^{3}$ $\displaystyle -\mskip3mu 144k^{2}N^{4}$
$\displaystyle -\mskip3mu 288kM^{4}N$ $\displaystyle -\mskip3mu 1008kM^{3}N^{2}$
$\displaystyle -\mskip3mu 1008kM^{2}N^{3}$ $\displaystyle -\mskip3mu 288kMN^{4}$
$\displaystyle -\mskip3mu 108M^{4}N^{2}$ $\displaystyle -\mskip3mu 216M^{3}N^{3}$
$\displaystyle -\mskip3mu 108M^{2}N^{4}\bigr)\,,$\allowbreak\hskip 1.15em plus 0.3em minus 0.2em\relax
$\displaystyle c_{2} = \frac{288\,\sfac\,b_1^{2}\,(k + N)^{2}(k + M + N)^{2}}{M^{2}k^{3}(k + 2M)^{2}\,D(k,
N, M)}$
$\displaystyle \bigl(24k^{9}MN$ $\displaystyle +\mskip3mu 24k^{9}$ $\displaystyle +\mskip3mu 86k^{8}M^{2}N$
$\displaystyle +\mskip3mu 86k^{8}MN^{2}$ $\displaystyle +\mskip3mu 122k^{8}M$
$\displaystyle +\mskip3mu 122k^{8}N$ $\displaystyle +\mskip3mu 79k^{7}M^{3}N$
$\displaystyle +\mskip3mu 254k^{7}M^{2}N^{2}$ $\displaystyle +\mskip3mu 206k^{7}M^{2}$
$\displaystyle +\mskip3mu 79k^{7}MN^{3}$ $\displaystyle +\mskip3mu 388k^{7}MN$
$\displaystyle +\mskip3mu 206k^{7}N^{2}$ $\displaystyle -\mskip3mu 120k^{7}$
$\displaystyle +\mskip3mu 21k^{6}M^{4}N$ $\displaystyle +\mskip3mu 185k^{6}M^{3}N^{2}$
$\displaystyle +\mskip3mu 146k^{6}M^{3}$ $\displaystyle +\mskip3mu 185k^{6}M^{2}N^{3}$
$\displaystyle +\mskip3mu 140k^{6}M^{2}N$ $\displaystyle +\mskip3mu 21k^{6}MN^{4}$
$\displaystyle +\mskip3mu 140k^{6}MN^{2}$ $\displaystyle -\mskip3mu 852k^{6}M$
$\displaystyle +\mskip3mu 146k^{6}N^{3}$ $\displaystyle -\mskip3mu 852k^{6}N$
$\displaystyle +\mskip3mu 37k^{5}M^{4}N^{2}$ $\displaystyle +\mskip3mu 38k^{5}M^{4}$
$\displaystyle +\mskip3mu 74k^{5}M^{3}N^{3}$ $\displaystyle -\mskip3mu 151k^{5}M^{3}N$
$\displaystyle +\mskip3mu 37k^{5}M^{2}N^{4}$ $\displaystyle -\mskip3mu 1218k^{5}M^{2}N^{2}$
$\displaystyle -\mskip3mu 1668k^{5}M^{2}$ $\displaystyle -\mskip3mu 151k^{5}MN^{3}$
$\displaystyle -\mskip3mu 4872k^{5}MN$ $\displaystyle +\mskip3mu 38k^{5}N^{4}$
$\displaystyle -\mskip3mu 1668k^{5}N^{2}$ $\displaystyle -\mskip3mu 696k^{5}$
$\displaystyle -\mskip3mu 69k^{4}M^{4}N$ $\displaystyle -\mskip3mu 1215k^{4}M^{3}N^{2}$
$\displaystyle -\mskip3mu 1280k^{4}M^{3}$ $\displaystyle -\mskip3mu 1215k^{4}M^{2}N^{3}$
$\displaystyle -\mskip3mu 7628k^{4}M^{2}N$ $\displaystyle -\mskip3mu 69k^{4}MN^{4}$
$\displaystyle -\mskip3mu 7628k^{4}MN^{2}$ $\displaystyle -\mskip3mu 2240k^{4}M$
$\displaystyle -\mskip3mu 1280k^{4}N^{3}$ $\displaystyle -\mskip3mu 2240k^{4}N$
$\displaystyle -\mskip3mu 283k^{3}M^{4}N^{2}$ $\displaystyle -\mskip3mu 344k^{3}M^{4}$
$\displaystyle -\mskip3mu 566k^{3}M^{3}N^{3}$ $\displaystyle -\mskip3mu 4680k^{3}M^{3}N$
$\displaystyle -\mskip3mu 283k^{3}M^{2}N^{4}$ $\displaystyle -\mskip3mu 8720k^{3}M^{2}N^{2}$
$\displaystyle -\mskip3mu 2696k^{3}M^{2}$ $\displaystyle -\mskip3mu 4680k^{3}MN^{3}$
$\displaystyle -\mskip3mu 5440k^{3}MN$ $\displaystyle -\mskip3mu 344k^{3}N^{4}$
$\displaystyle -\mskip3mu 2696k^{3}N^{2}$ $\displaystyle -\mskip3mu 996k^{2}M^{4}N$
$\displaystyle -\mskip3mu 3488k^{2}M^{3}N^{2}$ $\displaystyle -\mskip3mu 1440k^{2}M^{3}$
$\displaystyle -\mskip3mu 3488k^{2}M^{2}N^{3}$ $\displaystyle -\mskip3mu 4676k^{2}M^{2}N$
$\displaystyle -\mskip3mu 996k^{2}MN^{4}$ $\displaystyle -\mskip3mu 4676k^{2}MN^{2}$
$\displaystyle -\mskip3mu 1440k^{2}N^{3}$ $\displaystyle -\mskip3mu 348kM^{4}N^{2}$
$\displaystyle -\mskip3mu 288kM^{4}$ $\displaystyle -\mskip3mu 696kM^{3}N^{3}$
$\displaystyle -\mskip3mu 1584kM^{3}N$ $\displaystyle -\mskip3mu 348kM^{2}N^{4}$
$\displaystyle -\mskip3mu 2592kM^{2}N^{2}$ $\displaystyle -\mskip3mu 1584kMN^{3}$
$\displaystyle -\mskip3mu 288kN^{4}$ $\displaystyle -\mskip3mu 144M^{4}N$
$\displaystyle -\mskip3mu 432M^{3}N^{2}$ $\displaystyle -\mskip3mu 432M^{2}N^{3}$
$\displaystyle -\mskip3mu 144MN^{4}\bigr)\,,$\allowbreak\hskip 1.15em plus 0.3em minus 0.2em\relax
$\displaystyle c_{3} = -\frac{72\,\sfac\,b_1^{2}\,(k + N)(k + M + N)^{2}}{Mk^{2}(k + 2M)^{2}\,D(k, N, M)}$
$\displaystyle \bigl(144k^{8}MN$ $\displaystyle +\mskip3mu 192k^{8}$
$\displaystyle +\mskip3mu 376k^{7}M^{2}N$ $\displaystyle +\mskip3mu 316k^{7}MN^{2}$
$\displaystyle +\mskip3mu 720k^{7}M$ $\displaystyle +\mskip3mu 612k^{7}N$
$\displaystyle +\mskip3mu 304k^{6}M^{3}N$ $\displaystyle +\mskip3mu 714k^{6}M^{2}N^{2}$
$\displaystyle +\mskip3mu 1032k^{6}M^{2}$ $\displaystyle +\mskip3mu 224k^{6}MN^{3}$
$\displaystyle +\mskip3mu 824k^{6}MN$ $\displaystyle +\mskip3mu 746k^{6}N^{2}$
$\displaystyle -\mskip3mu 1560k^{6}$ $\displaystyle +\mskip3mu 76k^{5}M^{4}N$
$\displaystyle +\mskip3mu 440k^{5}M^{3}N^{2}$ $\displaystyle +\mskip3mu 672k^{5}M^{3}$
$\displaystyle +\mskip3mu 415k^{5}M^{2}N^{3}$ $\displaystyle -\mskip3mu 840k^{5}M^{2}N$
$\displaystyle +\mskip3mu 51k^{5}MN^{4}$ $\displaystyle -\mskip3mu 472k^{5}MN^{2}$
$\displaystyle -\mskip3mu 6576k^{5}M$ $\displaystyle +\mskip3mu 416k^{5}N^{3}$
$\displaystyle -\mskip3mu 5352k^{5}N$ $\displaystyle +\mskip3mu 72k^{4}M^{4}N^{2}$
$\displaystyle +\mskip3mu 168k^{4}M^{4}$ $\displaystyle +\mskip3mu 144k^{4}M^{3}N^{3}$
$\displaystyle -\mskip3mu 1408k^{4}M^{3}N$ $\displaystyle +\mskip3mu 72k^{4}M^{2}N^{4}$
$\displaystyle -\mskip3mu 4136k^{4}M^{2}N^{2}$ $\displaystyle -\mskip3mu 10200k^{4}M^{2}$
$\displaystyle -\mskip3mu 826k^{4}MN^{3}$ $\displaystyle -\mskip3mu 19088k^{4}MN$
$\displaystyle +\mskip3mu 90k^{4}N^{4}$ $\displaystyle -\mskip3mu 6944k^{4}N^{2}$
$\displaystyle -\mskip3mu 436k^{3}M^{4}N$ $\displaystyle -\mskip3mu 3080k^{3}M^{3}N^{2}$
$\displaystyle -\mskip3mu 6912k^{3}M^{3}$ $\displaystyle -\mskip3mu 2881k^{3}M^{2}N^{3}$
$\displaystyle -\mskip3mu 24028k^{3}M^{2}N$ $\displaystyle -\mskip3mu 237k^{3}MN^{4}$
$\displaystyle -\mskip3mu 20820k^{3}MN^{2}$ $\displaystyle -\mskip3mu 4040k^{3}N^{3}$
$\displaystyle -\mskip3mu 552k^{2}M^{4}N^{2}$ $\displaystyle -\mskip3mu 1728k^{2}M^{4}$
$\displaystyle -\mskip3mu 1104k^{2}M^{3}N^{3}$ $\displaystyle -\mskip3mu 12672k^{2}M^{3}N$
$\displaystyle -\mskip3mu 552k^{2}M^{2}N^{4}$ $\displaystyle -\mskip3mu 20284k^{2}M^{2}N^{2}$
$\displaystyle -\mskip3mu 10084k^{2}MN^{3}$ $\displaystyle -\mskip3mu 888k^{2}N^{4}$
$\displaystyle -\mskip3mu 2304kM^{4}N$ $\displaystyle -\mskip3mu 7488kM^{3}N^{2}$
$\displaystyle -\mskip3mu 6996kM^{2}N^{3}$ $\displaystyle -\mskip3mu 1812kMN^{4}$
$\displaystyle -\mskip3mu 720M^{4}N^{2}$ $\displaystyle -\mskip3mu 1440M^{3}N^{3}$
$\displaystyle -\mskip3mu 720M^{2}N^{4}\bigr)\,,$\allowbreak\hskip 1.15em plus 0.3em minus 0.2em\relax
$\displaystyle c_{4} = -\frac{72\,\sfac\,b_1^{2}\,N(k + N)^{2}(k + M + N)^{2}}{M^{2}k^{2}(k + 2M)^{2}(k +
M)\,D(k, N, M)}$ $\displaystyle \bigl(144k^{8}MN$ $\displaystyle +\mskip3mu 192k^{8}$
$\displaystyle +\mskip3mu 316k^{7}M^{2}N$ $\displaystyle +\mskip3mu 376k^{7}MN^{2}$
$\displaystyle +\mskip3mu 612k^{7}M$ $\displaystyle +\mskip3mu 720k^{7}N$
$\displaystyle +\mskip3mu 224k^{6}M^{3}N$ $\displaystyle +\mskip3mu 714k^{6}M^{2}N^{2}$
$\displaystyle +\mskip3mu 746k^{6}M^{2}$ $\displaystyle +\mskip3mu 304k^{6}MN^{3}$
$\displaystyle +\mskip3mu 824k^{6}MN$ $\displaystyle +\mskip3mu 1032k^{6}N^{2}$
$\displaystyle -\mskip3mu 1560k^{6}$ $\displaystyle +\mskip3mu 51k^{5}M^{4}N$
$\displaystyle +\mskip3mu 415k^{5}M^{3}N^{2}$ $\displaystyle +\mskip3mu 416k^{5}M^{3}$
$\displaystyle +\mskip3mu 440k^{5}M^{2}N^{3}$ $\displaystyle -\mskip3mu 472k^{5}M^{2}N$
$\displaystyle +\mskip3mu 76k^{5}MN^{4}$ $\displaystyle -\mskip3mu 840k^{5}MN^{2}$
$\displaystyle -\mskip3mu 5352k^{5}M$ $\displaystyle +\mskip3mu 672k^{5}N^{3}$
$\displaystyle -\mskip3mu 6576k^{5}N$ $\displaystyle +\mskip3mu 72k^{4}M^{4}N^{2}$
$\displaystyle +\mskip3mu 90k^{4}M^{4}$ $\displaystyle +\mskip3mu 144k^{4}M^{3}N^{3}$
$\displaystyle -\mskip3mu 826k^{4}M^{3}N$ $\displaystyle +\mskip3mu 72k^{4}M^{2}N^{4}$
$\displaystyle -\mskip3mu 4136k^{4}M^{2}N^{2}$ $\displaystyle -\mskip3mu 6944k^{4}M^{2}$
$\displaystyle -\mskip3mu 1408k^{4}MN^{3}$ $\displaystyle -\mskip3mu 19088k^{4}MN$
$\displaystyle +\mskip3mu 168k^{4}N^{4}$ $\displaystyle -\mskip3mu 10200k^{4}N^{2}$
$\displaystyle -\mskip3mu 237k^{3}M^{4}N$ $\displaystyle -\mskip3mu 2881k^{3}M^{3}N^{2}$
$\displaystyle -\mskip3mu 4040k^{3}M^{3}$ $\displaystyle -\mskip3mu 3080k^{3}M^{2}N^{3}$
$\displaystyle -\mskip3mu 20820k^{3}M^{2}N$ $\displaystyle -\mskip3mu 436k^{3}MN^{4}$
$\displaystyle -\mskip3mu 24028k^{3}MN^{2}$ $\displaystyle -\mskip3mu 6912k^{3}N^{3}$
$\displaystyle -\mskip3mu 552k^{2}M^{4}N^{2}$ $\displaystyle -\mskip3mu 888k^{2}M^{4}$
$\displaystyle -\mskip3mu 1104k^{2}M^{3}N^{3}$ $\displaystyle -\mskip3mu 10084k^{2}M^{3}N$
$\displaystyle -\mskip3mu 552k^{2}M^{2}N^{4}$ $\displaystyle -\mskip3mu 20284k^{2}M^{2}N^{2}$
$\displaystyle -\mskip3mu 12672k^{2}MN^{3}$ $\displaystyle -\mskip3mu 1728k^{2}N^{4}$
$\displaystyle -\mskip3mu 1812kM^{4}N$ $\displaystyle -\mskip3mu 6996kM^{3}N^{2}$
$\displaystyle -\mskip3mu 7488kM^{2}N^{3}$ $\displaystyle -\mskip3mu 2304kMN^{4}$
$\displaystyle -\mskip3mu 720M^{4}N^{2}$ $\displaystyle -\mskip3mu 1440M^{3}N^{3}$
$\displaystyle -\mskip3mu 720M^{2}N^{4}\bigr)\,,$\allowbreak\hskip 1.15em plus 0.3em minus 0.2em\relax
$\displaystyle c_{5} = \frac{72\,b_1^{2}\,(k + N)(k + M + N)^{2}}{M^{2}k^{2}(k + 2M)^{2}\,D(k, N, M)}$
$\displaystyle \bigl(48k^{9}MN$ $\displaystyle +\mskip3mu 96k^{9}$ $\displaystyle +\mskip3mu 192k^{8}M^{2}N$
$\displaystyle +\mskip3mu 132k^{8}MN^{2}$ $\displaystyle +\mskip3mu 488k^{8}M$
$\displaystyle +\mskip3mu 380k^{8}N$ $\displaystyle +\mskip3mu 188k^{7}M^{3}N$
$\displaystyle +\mskip3mu 458k^{7}M^{2}N^{2}$ $\displaystyle +\mskip3mu 824k^{7}M^{2}$
$\displaystyle +\mskip3mu 108k^{7}MN^{3}$ $\displaystyle +\mskip3mu 1464k^{7}MN$
$\displaystyle +\mskip3mu 538k^{7}N^{2}$ $\displaystyle -\mskip3mu 480k^{7}$
$\displaystyle +\mskip3mu 52k^{6}M^{4}N$ $\displaystyle +\mskip3mu 340k^{6}M^{3}N^{2}$
$\displaystyle +\mskip3mu 584k^{6}M^{3}$ $\displaystyle +\mskip3mu 315k^{6}M^{2}N^{3}$
$\displaystyle +\mskip3mu 932k^{6}M^{2}N$ $\displaystyle +\mskip3mu 27k^{6}MN^{4}$
$\displaystyle +\mskip3mu 1300k^{6}MN^{2}$ $\displaystyle -\mskip3mu 3408k^{6}M$
$\displaystyle +\mskip3mu 328k^{6}N^{3}$ $\displaystyle -\mskip3mu 2184k^{6}N$
$\displaystyle +\mskip3mu 64k^{5}M^{4}N^{2}$ $\displaystyle +\mskip3mu 152k^{5}M^{4}$
$\displaystyle +\mskip3mu 128k^{5}M^{3}N^{3}$ $\displaystyle -\mskip3mu 188k^{5}M^{3}N$
$\displaystyle +\mskip3mu 64k^{5}M^{2}N^{4}$ $\displaystyle -\mskip3mu 1520k^{5}M^{2}N^{2}$
$\displaystyle -\mskip3mu 6672k^{5}M^{2}$ $\displaystyle +\mskip3mu 394k^{5}MN^{3}$
$\displaystyle -\mskip3mu 14672k^{5}MN$ $\displaystyle +\mskip3mu 74k^{5}N^{4}$
$\displaystyle -\mskip3mu 3416k^{5}N^{2}$ $\displaystyle -\mskip3mu 2784k^{5}$
$\displaystyle -\mskip3mu 172k^{4}M^{4}N$ $\displaystyle -\mskip3mu 2108k^{4}M^{3}N^{2}$
$\displaystyle -\mskip3mu 5120k^{4}M^{3}$ $\displaystyle -\mskip3mu 1909k^{4}M^{2}N^{3}$
$\displaystyle -\mskip3mu 23496k^{4}M^{2}N$ $\displaystyle +\mskip3mu 27k^{4}MN^{4}$
$\displaystyle -\mskip3mu 20288k^{4}MN^{2}$ $\displaystyle -\mskip3mu 8960k^{4}M$
$\displaystyle -\mskip3mu 2248k^{4}N^{3}$ $\displaystyle -\mskip3mu 8960k^{4}N$
$\displaystyle -\mskip3mu 496k^{3}M^{4}N^{2}$ $\displaystyle -\mskip3mu 1376k^{3}M^{4}$
$\displaystyle -\mskip3mu 992k^{3}M^{3}N^{3}$ $\displaystyle -\mskip3mu 14112k^{3}M^{3}N$
$\displaystyle -\mskip3mu 496k^{3}M^{2}N^{4}$ $\displaystyle -\mskip3mu 24060k^{3}M^{2}N^{2}$
$\displaystyle -\mskip3mu 10784k^{3}M^{2}$ $\displaystyle -\mskip3mu 11524k^{3}MN^{3}$
$\displaystyle -\mskip3mu 21760k^{3}MN$ $\displaystyle -\mskip3mu 536k^{3}N^{4}$
$\displaystyle -\mskip3mu 10784k^{3}N^{2}$ $\displaystyle -\mskip3mu 2832k^{2}M^{4}N$
$\displaystyle -\mskip3mu 9344k^{2}M^{3}N^{2}$ $\displaystyle -\mskip3mu 5760k^{2}M^{3}$
$\displaystyle -\mskip3mu 8852k^{2}M^{2}N^{3}$ $\displaystyle -\mskip3mu 18704k^{2}M^{2}N$
$\displaystyle -\mskip3mu 2340k^{2}MN^{4}$ $\displaystyle -\mskip3mu 18704k^{2}MN^{2}$
$\displaystyle -\mskip3mu 5760k^{2}N^{3}$ $\displaystyle -\mskip3mu 816kM^{4}N^{2}$
$\displaystyle -\mskip3mu 1152kM^{4}$ $\displaystyle -\mskip3mu 1632kM^{3}N^{3}$
$\displaystyle -\mskip3mu 6336kM^{3}N$ $\displaystyle -\mskip3mu 816kM^{2}N^{4}$
$\displaystyle -\mskip3mu 10368kM^{2}N^{2}$ $\displaystyle -\mskip3mu 6336kMN^{3}$
$\displaystyle -\mskip3mu 1152kN^{4}$ $\displaystyle -\mskip3mu 576M^{4}N$
$\displaystyle -\mskip3mu 1728M^{3}N^{2}$ $\displaystyle -\mskip3mu 1728M^{2}N^{3}$
$\displaystyle -\mskip3mu 576MN^{4}\bigr)\,,$\allowbreak\hskip 1.15em plus 0.3em minus 0.2em\relax
$\displaystyle c_{6} = -\frac{36\,b_1^{2}\,(k + N)(k + M + N)^{2}}{Mk(k + 2M)^{2}\,D(k, N, M)}$
$\displaystyle \bigl(40k^{7}MN$ $\displaystyle +\mskip3mu 64k^{7}$ $\displaystyle +\mskip3mu 100k^{6}M^{2}N$
$\displaystyle +\mskip3mu 50k^{6}MN^{2}$ $\displaystyle +\mskip3mu 240k^{6}M$
$\displaystyle +\mskip3mu 154k^{6}N$ $\displaystyle +\mskip3mu 80k^{5}M^{3}N$
$\displaystyle +\mskip3mu 95k^{5}M^{2}N^{2}$ $\displaystyle +\mskip3mu 344k^{5}M^{2}$
$\displaystyle +\mskip3mu 15k^{5}MN^{3}$ $\displaystyle +\mskip3mu 140k^{5}MN$
$\displaystyle +\mskip3mu 124k^{5}N^{2}$ $\displaystyle -\mskip3mu 520k^{5}$
$\displaystyle +\mskip3mu 20k^{4}M^{4}N$ $\displaystyle +\mskip3mu 40k^{4}M^{3}N^{2}$
$\displaystyle +\mskip3mu 224k^{4}M^{3}$ $\displaystyle +\mskip3mu 20k^{4}M^{2}N^{3}$
$\displaystyle -\mskip3mu 390k^{4}M^{2}N$ $\displaystyle -\mskip3mu 104k^{4}MN^{2}$
$\displaystyle -\mskip3mu 2192k^{4}M$ $\displaystyle +\mskip3mu 34k^{4}N^{3}$
$\displaystyle -\mskip3mu 1320k^{4}N$ $\displaystyle +\mskip3mu 56k^{3}M^{4}$
$\displaystyle -\mskip3mu 512k^{3}M^{3}N$ $\displaystyle -\mskip3mu 625k^{3}M^{2}N^{2}$
$\displaystyle -\mskip3mu 3400k^{3}M^{2}$ $\displaystyle -\mskip3mu 57k^{3}MN^{3}$
$\displaystyle -\mskip3mu 4464k^{3}MN$ $\displaystyle -\mskip3mu 1112k^{3}N^{2}$
$\displaystyle -\mskip3mu 156k^{2}M^{4}N$ $\displaystyle -\mskip3mu 312k^{2}M^{3}N^{2}$
$\displaystyle -\mskip3mu 2304k^{2}M^{3}$ $\displaystyle -\mskip3mu 156k^{2}M^{2}N^{3}$
$\displaystyle -\mskip3mu 5140k^{2}M^{2}N$ $\displaystyle -\mskip3mu 3004k^{2}MN^{2}$
$\displaystyle -\mskip3mu 312k^{2}N^{3}$ $\displaystyle -\mskip3mu 576kM^{4}$
$\displaystyle -\mskip3mu 2304kM^{3}N$ $\displaystyle -\mskip3mu 2388kM^{2}N^{2}$
$\displaystyle -\mskip3mu 660kMN^{3}$ $\displaystyle -\mskip3mu 288M^{4}N$
$\displaystyle -\mskip3mu 576M^{3}N^{2}$ $\displaystyle -\mskip3mu 288M^{2}N^{3}\bigr)\,,$\allowbreak\hskip
1.15em plus 0.3em minus 0.2em\relax
$\displaystyle c_{7} = -\frac{72\,b_1^{2}\,(k + N)^{2}(k + M + N)^{2}}{M^{2}k^{2}(k + 2M)^{2}(k + M)\,D(k,
N, M)}$
$\displaystyle \bigl(48k^{9}MN$ $\displaystyle +\mskip3mu 96k^{9}$ $\displaystyle +\mskip3mu 132k^{8}M^{2}N$
$\displaystyle +\mskip3mu 192k^{8}MN^{2}$ $\displaystyle +\mskip3mu 380k^{8}M$
$\displaystyle +\mskip3mu 488k^{8}N$ $\displaystyle +\mskip3mu 108k^{7}M^{3}N$
$\displaystyle +\mskip3mu 458k^{7}M^{2}N^{2}$ $\displaystyle +\mskip3mu 538k^{7}M^{2}$
$\displaystyle +\mskip3mu 188k^{7}MN^{3}$ $\displaystyle +\mskip3mu 1464k^{7}MN$
$\displaystyle +\mskip3mu 824k^{7}N^{2}$ $\displaystyle -\mskip3mu 480k^{7}$
$\displaystyle +\mskip3mu 27k^{6}M^{4}N$ $\displaystyle +\mskip3mu 315k^{6}M^{3}N^{2}$
$\displaystyle +\mskip3mu 328k^{6}M^{3}$ $\displaystyle +\mskip3mu 340k^{6}M^{2}N^{3}$
$\displaystyle +\mskip3mu 1300k^{6}M^{2}N$ $\displaystyle +\mskip3mu 52k^{6}MN^{4}$
$\displaystyle +\mskip3mu 932k^{6}MN^{2}$ $\displaystyle -\mskip3mu 2184k^{6}M$
$\displaystyle +\mskip3mu 584k^{6}N^{3}$ $\displaystyle -\mskip3mu 3408k^{6}N$
$\displaystyle +\mskip3mu 64k^{5}M^{4}N^{2}$ $\displaystyle +\mskip3mu 74k^{5}M^{4}$
$\displaystyle +\mskip3mu 128k^{5}M^{3}N^{3}$ $\displaystyle +\mskip3mu 394k^{5}M^{3}N$
$\displaystyle +\mskip3mu 64k^{5}M^{2}N^{4}$ $\displaystyle -\mskip3mu 1520k^{5}M^{2}N^{2}$
$\displaystyle -\mskip3mu 3416k^{5}M^{2}$ $\displaystyle -\mskip3mu 188k^{5}MN^{3}$
$\displaystyle -\mskip3mu 14672k^{5}MN$ $\displaystyle +\mskip3mu 152k^{5}N^{4}$
$\displaystyle -\mskip3mu 6672k^{5}N^{2}$ $\displaystyle -\mskip3mu 2784k^{5}$
$\displaystyle +\mskip3mu 27k^{4}M^{4}N$ $\displaystyle -\mskip3mu 1909k^{4}M^{3}N^{2}$
$\displaystyle -\mskip3mu 2248k^{4}M^{3}$ $\displaystyle -\mskip3mu 2108k^{4}M^{2}N^{3}$
$\displaystyle -\mskip3mu 20288k^{4}M^{2}N$ $\displaystyle -\mskip3mu 172k^{4}MN^{4}$
$\displaystyle -\mskip3mu 23496k^{4}MN^{2}$ $\displaystyle -\mskip3mu 8960k^{4}M$
$\displaystyle -\mskip3mu 5120k^{4}N^{3}$ $\displaystyle -\mskip3mu 8960k^{4}N$
$\displaystyle -\mskip3mu 496k^{3}M^{4}N^{2}$ $\displaystyle -\mskip3mu 536k^{3}M^{4}$
$\displaystyle -\mskip3mu 992k^{3}M^{3}N^{3}$ $\displaystyle -\mskip3mu 11524k^{3}M^{3}N$
$\displaystyle -\mskip3mu 496k^{3}M^{2}N^{4}$ $\displaystyle -\mskip3mu 24060k^{3}M^{2}N^{2}$
$\displaystyle -\mskip3mu 10784k^{3}M^{2}$ $\displaystyle -\mskip3mu 14112k^{3}MN^{3}$
$\displaystyle -\mskip3mu 21760k^{3}MN$ $\displaystyle -\mskip3mu 1376k^{3}N^{4}$
$\displaystyle -\mskip3mu 10784k^{3}N^{2}$ $\displaystyle -\mskip3mu 2340k^{2}M^{4}N$
$\displaystyle -\mskip3mu 8852k^{2}M^{3}N^{2}$ $\displaystyle -\mskip3mu 5760k^{2}M^{3}$
$\displaystyle -\mskip3mu 9344k^{2}M^{2}N^{3}$ $\displaystyle -\mskip3mu 18704k^{2}M^{2}N$
$\displaystyle -\mskip3mu 2832k^{2}MN^{4}$ $\displaystyle -\mskip3mu 18704k^{2}MN^{2}$
$\displaystyle -\mskip3mu 5760k^{2}N^{3}$ $\displaystyle -\mskip3mu 816kM^{4}N^{2}$
$\displaystyle -\mskip3mu 1152kM^{4}$ $\displaystyle -\mskip3mu 1632kM^{3}N^{3}$
$\displaystyle -\mskip3mu 6336kM^{3}N$ $\displaystyle -\mskip3mu 816kM^{2}N^{4}$
$\displaystyle -\mskip3mu 10368kM^{2}N^{2}$ $\displaystyle -\mskip3mu 6336kMN^{3}$
$\displaystyle -\mskip3mu 1152kN^{4}$ $\displaystyle -\mskip3mu 576M^{4}N$
$\displaystyle -\mskip3mu 1728M^{3}N^{2}$ $\displaystyle -\mskip3mu 1728M^{2}N^{3}$
$\displaystyle -\mskip3mu 576MN^{4}\bigr)\,,$\allowbreak\hskip 1.15em plus 0.3em minus 0.2em\relax
$\displaystyle c_{8} = \frac{36\,b_1^{2}\,N(k + N)^{2}(k + M + N)^{2}}{M^{2}k(k + 2M)^{2}(k + M)\,D(k, N,
M)}$
$\displaystyle \bigl(40k^{7}MN$ $\displaystyle +\mskip3mu 64k^{7}$ $\displaystyle +\mskip3mu 50k^{6}M^{2}N$
$\displaystyle +\mskip3mu 100k^{6}MN^{2}$ $\displaystyle +\mskip3mu 154k^{6}M$
$\displaystyle +\mskip3mu 240k^{6}N$ $\displaystyle +\mskip3mu 15k^{5}M^{3}N$
$\displaystyle +\mskip3mu 95k^{5}M^{2}N^{2}$ $\displaystyle +\mskip3mu 124k^{5}M^{2}$
$\displaystyle +\mskip3mu 80k^{5}MN^{3}$ $\displaystyle +\mskip3mu 140k^{5}MN$
$\displaystyle +\mskip3mu 344k^{5}N^{2}$ $\displaystyle -\mskip3mu 520k^{5}$
$\displaystyle +\mskip3mu 20k^{4}M^{3}N^{2}$ $\displaystyle +\mskip3mu 34k^{4}M^{3}$
$\displaystyle +\mskip3mu 40k^{4}M^{2}N^{3}$ $\displaystyle -\mskip3mu 104k^{4}M^{2}N$
$\displaystyle +\mskip3mu 20k^{4}MN^{4}$ $\displaystyle -\mskip3mu 390k^{4}MN^{2}$
$\displaystyle -\mskip3mu 1320k^{4}M$ $\displaystyle +\mskip3mu 224k^{4}N^{3}$
$\displaystyle -\mskip3mu 2192k^{4}N$ $\displaystyle -\mskip3mu 57k^{3}M^{3}N$
$\displaystyle -\mskip3mu 625k^{3}M^{2}N^{2}$ $\displaystyle -\mskip3mu 1112k^{3}M^{2}$
$\displaystyle -\mskip3mu 512k^{3}MN^{3}$ $\displaystyle -\mskip3mu 4464k^{3}MN$
$\displaystyle +\mskip3mu 56k^{3}N^{4}$ $\displaystyle -\mskip3mu 3400k^{3}N^{2}$
$\displaystyle -\mskip3mu 156k^{2}M^{3}N^{2}$ $\displaystyle -\mskip3mu 312k^{2}M^{3}$
$\displaystyle -\mskip3mu 312k^{2}M^{2}N^{3}$ $\displaystyle -\mskip3mu 3004k^{2}M^{2}N$
$\displaystyle -\mskip3mu 156k^{2}MN^{4}$ $\displaystyle -\mskip3mu 5140k^{2}MN^{2}$
$\displaystyle -\mskip3mu 2304k^{2}N^{3}$ $\displaystyle -\mskip3mu 660kM^{3}N$
$\displaystyle -\mskip3mu 2388kM^{2}N^{2}$ $\displaystyle -\mskip3mu 2304kMN^{3}$
$\displaystyle -\mskip3mu 576kN^{4}$ $\displaystyle -\mskip3mu 288M^{3}N^{2}$
$\displaystyle -\mskip3mu 576M^{2}N^{3}$ $\displaystyle -\mskip3mu 288MN^{4}\bigr)\,,$\allowbreak\hskip
1.15em plus 0.3em minus 0.2em\relax
$\displaystyle c_{9} = -\frac{144\,b_1^{2}\,(M + N)(k + N)^{2}(k + M + N)^{2}}{M^{2}k^{3}(k + 2M)^{2}\,D(k,
N, M)}$
$\displaystyle \bigl(24k^{9}MN$ $\displaystyle +\mskip3mu 24k^{9}$ $\displaystyle +\mskip3mu 86k^{8}M^{2}N$
$\displaystyle +\mskip3mu 86k^{8}MN^{2}$ $\displaystyle +\mskip3mu 122k^{8}M$
$\displaystyle +\mskip3mu 122k^{8}N$ $\displaystyle +\mskip3mu 79k^{7}M^{3}N$
$\displaystyle +\mskip3mu 254k^{7}M^{2}N^{2}$ $\displaystyle +\mskip3mu 206k^{7}M^{2}$
$\displaystyle +\mskip3mu 79k^{7}MN^{3}$ $\displaystyle +\mskip3mu 388k^{7}MN$
$\displaystyle +\mskip3mu 206k^{7}N^{2}$ $\displaystyle -\mskip3mu 120k^{7}$
$\displaystyle +\mskip3mu 21k^{6}M^{4}N$ $\displaystyle +\mskip3mu 185k^{6}M^{3}N^{2}$
$\displaystyle +\mskip3mu 146k^{6}M^{3}$ $\displaystyle +\mskip3mu 185k^{6}M^{2}N^{3}$
$\displaystyle +\mskip3mu 140k^{6}M^{2}N$ $\displaystyle +\mskip3mu 21k^{6}MN^{4}$
$\displaystyle +\mskip3mu 140k^{6}MN^{2}$ $\displaystyle -\mskip3mu 852k^{6}M$
$\displaystyle +\mskip3mu 146k^{6}N^{3}$ $\displaystyle -\mskip3mu 852k^{6}N$
$\displaystyle +\mskip3mu 37k^{5}M^{4}N^{2}$ $\displaystyle +\mskip3mu 38k^{5}M^{4}$
$\displaystyle +\mskip3mu 74k^{5}M^{3}N^{3}$ $\displaystyle -\mskip3mu 151k^{5}M^{3}N$
$\displaystyle +\mskip3mu 37k^{5}M^{2}N^{4}$ $\displaystyle -\mskip3mu 1218k^{5}M^{2}N^{2}$
$\displaystyle -\mskip3mu 1668k^{5}M^{2}$ $\displaystyle -\mskip3mu 151k^{5}MN^{3}$
$\displaystyle -\mskip3mu 4872k^{5}MN$ $\displaystyle +\mskip3mu 38k^{5}N^{4}$
$\displaystyle -\mskip3mu 1668k^{5}N^{2}$ $\displaystyle -\mskip3mu 696k^{5}$
$\displaystyle -\mskip3mu 69k^{4}M^{4}N$ $\displaystyle -\mskip3mu 1215k^{4}M^{3}N^{2}$
$\displaystyle -\mskip3mu 1280k^{4}M^{3}$ $\displaystyle -\mskip3mu 1215k^{4}M^{2}N^{3}$
$\displaystyle -\mskip3mu 7628k^{4}M^{2}N$ $\displaystyle -\mskip3mu 69k^{4}MN^{4}$
$\displaystyle -\mskip3mu 7628k^{4}MN^{2}$ $\displaystyle -\mskip3mu 2240k^{4}M$
$\displaystyle -\mskip3mu 1280k^{4}N^{3}$ $\displaystyle -\mskip3mu 2240k^{4}N$
$\displaystyle -\mskip3mu 283k^{3}M^{4}N^{2}$ $\displaystyle -\mskip3mu 344k^{3}M^{4}$
$\displaystyle -\mskip3mu 566k^{3}M^{3}N^{3}$ $\displaystyle -\mskip3mu 4680k^{3}M^{3}N$
$\displaystyle -\mskip3mu 283k^{3}M^{2}N^{4}$ $\displaystyle -\mskip3mu 8720k^{3}M^{2}N^{2}$
$\displaystyle -\mskip3mu 2696k^{3}M^{2}$ $\displaystyle -\mskip3mu 4680k^{3}MN^{3}$
$\displaystyle -\mskip3mu 5440k^{3}MN$ $\displaystyle -\mskip3mu 344k^{3}N^{4}$
$\displaystyle -\mskip3mu 2696k^{3}N^{2}$ $\displaystyle -\mskip3mu 996k^{2}M^{4}N$
$\displaystyle -\mskip3mu 3488k^{2}M^{3}N^{2}$ $\displaystyle -\mskip3mu 1440k^{2}M^{3}$
$\displaystyle -\mskip3mu 3488k^{2}M^{2}N^{3}$ $\displaystyle -\mskip3mu 4676k^{2}M^{2}N$
$\displaystyle -\mskip3mu 996k^{2}MN^{4}$ $\displaystyle -\mskip3mu 4676k^{2}MN^{2}$
$\displaystyle -\mskip3mu 1440k^{2}N^{3}$ $\displaystyle -\mskip3mu 348kM^{4}N^{2}$
$\displaystyle -\mskip3mu 288kM^{4}$ $\displaystyle -\mskip3mu 696kM^{3}N^{3}$
$\displaystyle -\mskip3mu 1584kM^{3}N$ $\displaystyle -\mskip3mu 348kM^{2}N^{4}$
$\displaystyle -\mskip3mu 2592kM^{2}N^{2}$ $\displaystyle -\mskip3mu 1584kMN^{3}$
$\displaystyle -\mskip3mu 288kN^{4}$ $\displaystyle -\mskip3mu 144M^{4}N$
$\displaystyle -\mskip3mu 432M^{3}N^{2}$ $\displaystyle -\mskip3mu 432M^{2}N^{3}$
$\displaystyle -\mskip3mu 144MN^{4}\bigr)\,,$\allowbreak\hskip 1.15em plus 0.3em minus 0.2em\relax
$\displaystyle c_{10} = \frac{288\,b_1^{2}\,(k^{2} - 4)(M + N)(k + N)^{2}(3k + 2M + 2N)(k + M +
N)^{2}}{M^{3}Nk^{3}(k + 2M)^{2}\,D(k, N, M)}$ $\displaystyle \bigl(8k^{6}MN$ $\displaystyle +\mskip3mu
8k^{6}$
$\displaystyle +\mskip3mu 10k^{5}M^{2}N$ $\displaystyle +\mskip3mu 10k^{5}MN^{2}$
$\displaystyle +\mskip3mu 14k^{5}M$ $\displaystyle +\mskip3mu 14k^{5}N$
$\displaystyle +\mskip3mu 3k^{4}M^{3}N$ $\displaystyle +\mskip3mu 8k^{4}M^{2}N^{2}$
$\displaystyle +\mskip3mu 8k^{4}M^{2}$ $\displaystyle +\mskip3mu 3k^{4}MN^{3}$
$\displaystyle -\mskip3mu 40k^{4}MN$ $\displaystyle +\mskip3mu 8k^{4}N^{2}$
$\displaystyle -\mskip3mu 58k^{4}$ $\displaystyle +\mskip3mu k^{3}M^{3}N^{2}$
$\displaystyle +\mskip3mu 2k^{3}M^{3}$ $\displaystyle +\mskip3mu k^{3}M^{2}N^{3}$
$\displaystyle -\mskip3mu 65k^{3}M^{2}N$ $\displaystyle -\mskip3mu 65k^{3}MN^{2}$
$\displaystyle -\mskip3mu 148k^{3}M$ $\displaystyle +\mskip3mu 2k^{3}N^{3}$
$\displaystyle -\mskip3mu 148k^{3}N$ $\displaystyle -\mskip3mu 21k^{2}M^{3}N$
$\displaystyle -\mskip3mu 46k^{2}M^{2}N^{2}$ $\displaystyle -\mskip3mu 126k^{2}M^{2}$
$\displaystyle -\mskip3mu 21k^{2}MN^{3}$ $\displaystyle -\mskip3mu 256k^{2}MN$
$\displaystyle -\mskip3mu 126k^{2}N^{2}$ $\displaystyle -\mskip3mu 3kM^{3}N^{2}$
$\displaystyle -\mskip3mu 36kM^{3}$ $\displaystyle -\mskip3mu 3kM^{2}N^{3}$
$\displaystyle -\mskip3mu 135kM^{2}N$ $\displaystyle -\mskip3mu 135kMN^{2}$
$\displaystyle -\mskip3mu 36kN^{3}$ $\displaystyle -\mskip3mu 18M^{3}N$
$\displaystyle -\mskip3mu 36M^{2}N^{2}$ $\displaystyle -\mskip3mu 18MN^{3}\bigr)\,,$\allowbreak\hskip 1.15em
plus 0.3em minus 0.2em\relax
$\displaystyle c_{11} = \frac{72\,\sfac\,b_1^{2}\,(k^{2} - 4)(2k + N)(k + N)(3k + 2M + 2N)(k + M +
N)^{2}}{M^{2}k^{3}(k + 2M)^{2}\,D(k, N, M)}$ $\displaystyle \bigl(24k^{6}MN$ $\displaystyle +\mskip3mu
32k^{6}$
$\displaystyle +\mskip3mu 20k^{5}M^{2}N$ $\displaystyle +\mskip3mu 30k^{5}MN^{2}$
$\displaystyle +\mskip3mu 56k^{5}M$ $\displaystyle +\mskip3mu 70k^{5}N$
$\displaystyle +\mskip3mu 4k^{4}M^{3}N$ $\displaystyle +\mskip3mu 9k^{4}M^{2}N^{2}$
$\displaystyle +\mskip3mu 32k^{4}M^{2}$ $\displaystyle +\mskip3mu 9k^{4}MN^{3}$
$\displaystyle -\mskip3mu 96k^{4}MN$ $\displaystyle +\mskip3mu 52k^{4}N^{2}$
$\displaystyle -\mskip3mu 232k^{4}$ $\displaystyle -\mskip3mu 2k^{3}M^{3}N^{2}$
$\displaystyle +\mskip3mu 8k^{3}M^{3}$ $\displaystyle -\mskip3mu 2k^{3}M^{2}N^{3}$
$\displaystyle -\mskip3mu 170k^{3}M^{2}N$ $\displaystyle -\mskip3mu 184k^{3}MN^{2}$
$\displaystyle -\mskip3mu 592k^{3}M$ $\displaystyle +\mskip3mu 14k^{3}N^{3}$
$\displaystyle -\mskip3mu 592k^{3}N$ $\displaystyle -\mskip3mu 48k^{2}M^{3}N$
$\displaystyle -\mskip3mu 103k^{2}M^{2}N^{2}$ $\displaystyle -\mskip3mu 504k^{2}M^{2}$
$\displaystyle -\mskip3mu 63k^{2}MN^{3}$ $\displaystyle -\mskip3mu 1024k^{2}MN$
$\displaystyle -\mskip3mu 504k^{2}N^{2}$ $\displaystyle +\mskip3mu 6kM^{3}N^{2}$
$\displaystyle -\mskip3mu 144kM^{3}$ $\displaystyle +\mskip3mu 6kM^{2}N^{3}$
$\displaystyle -\mskip3mu 540kM^{2}N$ $\displaystyle -\mskip3mu 540kMN^{2}$
$\displaystyle -\mskip3mu 144kN^{3}$ $\displaystyle -\mskip3mu 72M^{3}N$
$\displaystyle -\mskip3mu 144M^{2}N^{2}$ $\displaystyle -\mskip3mu 72MN^{3}\bigr)\,,$\allowbreak\hskip
1.15em plus 0.3em minus 0.2em\relax
$\displaystyle c_{12} = -\frac{72\,\sfac\,b_1^{2}\,(k^{2} - 4)(2k + M)(k + N)^{2}(3k + 2M + 2N)(k + M +
N)^{2}}{M^{2}k^{3}(k + 2M)^{2}(k + M)\,D(k, N, M)}$ $\displaystyle \bigl(24k^{6}MN$
$\displaystyle +\mskip3mu 32k^{6}$ $\displaystyle +\mskip3mu 30k^{5}M^{2}N$
$\displaystyle +\mskip3mu 20k^{5}MN^{2}$ $\displaystyle +\mskip3mu 70k^{5}M$
$\displaystyle +\mskip3mu 56k^{5}N$ $\displaystyle +\mskip3mu 9k^{4}M^{3}N$
$\displaystyle +\mskip3mu 9k^{4}M^{2}N^{2}$ $\displaystyle +\mskip3mu 52k^{4}M^{2}$
$\displaystyle +\mskip3mu 4k^{4}MN^{3}$ $\displaystyle -\mskip3mu 96k^{4}MN$
$\displaystyle +\mskip3mu 32k^{4}N^{2}$ $\displaystyle -\mskip3mu 232k^{4}$
$\displaystyle -\mskip3mu 2k^{3}M^{3}N^{2}$ $\displaystyle +\mskip3mu 14k^{3}M^{3}$
$\displaystyle -\mskip3mu 2k^{3}M^{2}N^{3}$ $\displaystyle -\mskip3mu 184k^{3}M^{2}N$
$\displaystyle -\mskip3mu 170k^{3}MN^{2}$ $\displaystyle -\mskip3mu 592k^{3}M$
$\displaystyle +\mskip3mu 8k^{3}N^{3}$ $\displaystyle -\mskip3mu 592k^{3}N$
$\displaystyle -\mskip3mu 63k^{2}M^{3}N$ $\displaystyle -\mskip3mu 103k^{2}M^{2}N^{2}$
$\displaystyle -\mskip3mu 504k^{2}M^{2}$ $\displaystyle -\mskip3mu 48k^{2}MN^{3}$
$\displaystyle -\mskip3mu 1024k^{2}MN$ $\displaystyle -\mskip3mu 504k^{2}N^{2}$
$\displaystyle +\mskip3mu 6kM^{3}N^{2}$ $\displaystyle -\mskip3mu 144kM^{3}$
$\displaystyle +\mskip3mu 6kM^{2}N^{3}$ $\displaystyle -\mskip3mu 540kM^{2}N$
$\displaystyle -\mskip3mu 540kMN^{2}$ $\displaystyle -\mskip3mu 144kN^{3}$
$\displaystyle -\mskip3mu 72M^{3}N$ $\displaystyle -\mskip3mu 144M^{2}N^{2}$
$\displaystyle -\mskip3mu 72MN^{3}\bigr)\,,$\allowbreak\hskip 1.15em plus 0.3em minus 0.2em\relax
$\displaystyle c_{13} = -\frac{108\,b_1^{2}\,(k + N)(k + M + N)^{2}}{M^{2}k^{3}(k + 2M)^{2}(k + M)\,D(k, N,
M)}$
$\displaystyle \bigl(16k^{12}MN$ $\displaystyle +\mskip3mu 16k^{12}$
$\displaystyle +\mskip3mu 76k^{11}M^{2}N$ $\displaystyle +\mskip3mu 76k^{11}MN^{2}$
$\displaystyle +\mskip3mu 116k^{11}M$ $\displaystyle +\mskip3mu 116k^{11}N$
$\displaystyle +\mskip3mu 124k^{10}M^{3}N$ $\displaystyle +\mskip3mu 340k^{10}M^{2}N^{2}$
$\displaystyle +\mskip3mu 306k^{10}M^{2}$ $\displaystyle +\mskip3mu 124k^{10}MN^{3}$
$\displaystyle +\mskip3mu 676k^{10}MN$ $\displaystyle +\mskip3mu 306k^{10}N^{2}$
$\displaystyle -\mskip3mu 28k^{10}$ $\displaystyle +\mskip3mu 81k^{9}M^{4}N$
$\displaystyle +\mskip3mu 511k^{9}M^{3}N^{2}$ $\displaystyle +\mskip3mu 368k^{9}M^{3}$
$\displaystyle +\mskip3mu 511k^{9}M^{2}N^{3}$ $\displaystyle +\mskip3mu 1346k^{9}M^{2}N$
$\displaystyle +\mskip3mu 81k^{9}MN^{4}$ $\displaystyle +\mskip3mu 1346k^{9}MN^{2}$
$\displaystyle -\mskip3mu 458k^{9}M$ $\displaystyle +\mskip3mu 368k^{9}N^{3}$
$\displaystyle -\mskip3mu 458k^{9}N$ $\displaystyle +\mskip3mu 18k^{8}M^{5}N$
$\displaystyle +\mskip3mu 299k^{8}M^{4}N^{2}$ $\displaystyle +\mskip3mu 206k^{8}M^{4}$
$\displaystyle +\mskip3mu 674k^{8}M^{3}N^{3}$ $\displaystyle +\mskip3mu 1117k^{8}M^{3}N$
$\displaystyle +\mskip3mu 299k^{8}M^{2}N^{4}$ $\displaystyle +\mskip3mu 1386k^{8}M^{2}N^{2}$
$\displaystyle -\mskip3mu 1614k^{8}M^{2}$ $\displaystyle +\mskip3mu 18k^{8}MN^{5}$
$\displaystyle +\mskip3mu 1117k^{8}MN^{3}$ $\displaystyle -\mskip3mu 4628k^{8}MN$
$\displaystyle +\mskip3mu 206k^{8}N^{4}$ $\displaystyle -\mskip3mu 1614k^{8}N^{2}$
$\displaystyle -\mskip3mu 852k^{8}$ $\displaystyle +\mskip3mu 58k^{7}M^{5}N^{2}$
$\displaystyle +\mskip3mu 44k^{7}M^{5}$ $\displaystyle +\mskip3mu 318k^{7}M^{4}N^{3}$
$\displaystyle +\mskip3mu 398k^{7}M^{4}N$ $\displaystyle +\mskip3mu 318k^{7}M^{3}N^{4}$
$\displaystyle -\mskip3mu 460k^{7}M^{3}N^{2}$ $\displaystyle -\mskip3mu 2258k^{7}M^{3}$
$\displaystyle +\mskip3mu 58k^{7}M^{2}N^{5}$ $\displaystyle -\mskip3mu 460k^{7}M^{2}N^{3}$
$\displaystyle -\mskip3mu 13522k^{7}M^{2}N$ $\displaystyle +\mskip3mu 398k^{7}MN^{4}$
$\displaystyle -\mskip3mu 13522k^{7}MN^{2}$ $\displaystyle -\mskip3mu 4714k^{7}M$
$\displaystyle +\mskip3mu 44k^{7}N^{5}$ $\displaystyle -\mskip3mu 2258k^{7}N^{3}$
$\displaystyle -\mskip3mu 4714k^{7}N$ $\displaystyle +\mskip3mu 44k^{6}M^{5}N^{3}$
$\displaystyle +\mskip3mu 52k^{6}M^{5}N$ $\displaystyle +\mskip3mu 88k^{6}M^{4}N^{4}$
$\displaystyle -\mskip3mu 988k^{6}M^{4}N^{2}$ $\displaystyle -\mskip3mu 1390k^{6}M^{4}$
$\displaystyle +\mskip3mu 44k^{6}M^{3}N^{5}$ $\displaystyle -\mskip3mu 3104k^{6}M^{3}N^{3}$
$\displaystyle -\mskip3mu 16230k^{6}M^{3}N$ $\displaystyle -\mskip3mu 988k^{6}M^{2}N^{4}$
$\displaystyle -\mskip3mu 33512k^{6}M^{2}N^{2}$ $\displaystyle -\mskip3mu 9556k^{6}M^{2}$
$\displaystyle +\mskip3mu 52k^{6}MN^{5}$ $\displaystyle -\mskip3mu 16230k^{6}MN^{3}$
$\displaystyle -\mskip3mu 23312k^{6}MN$ $\displaystyle -\mskip3mu 1390k^{6}N^{4}$
$\displaystyle -\mskip3mu 9556k^{6}N^{2}$ $\displaystyle -\mskip3mu 1392k^{6}$
$\displaystyle -\mskip3mu 272k^{5}M^{5}N^{2}$ $\displaystyle -\mskip3mu 316k^{5}M^{5}$
$\displaystyle -\mskip3mu 2040k^{5}M^{4}N^{3}$ $\displaystyle -\mskip3mu 8647k^{5}M^{4}N$
$\displaystyle -\mskip3mu 2040k^{5}M^{3}N^{4}$ $\displaystyle -\mskip3mu 33371k^{5}M^{3}N^{2}$
$\displaystyle -\mskip3mu 9190k^{5}M^{3}$ $\displaystyle -\mskip3mu 272k^{5}M^{2}N^{5}$
$\displaystyle -\mskip3mu 33371k^{5}M^{2}N^{3}$ $\displaystyle -\mskip3mu 40468k^{5}M^{2}N$
$\displaystyle -\mskip3mu 8647k^{5}MN^{4}$ $\displaystyle -\mskip3mu 40468k^{5}MN^{2}$
$\displaystyle -\mskip3mu 5176k^{5}M$ $\displaystyle -\mskip3mu 316k^{5}N^{5}$
$\displaystyle -\mskip3mu 9190k^{5}N^{3}$ $\displaystyle -\mskip3mu 5176k^{5}N$
$\displaystyle -\mskip3mu 340k^{4}M^{5}N^{3}$ $\displaystyle -\mskip3mu 1706k^{4}M^{5}N$
$\displaystyle -\mskip3mu 680k^{4}M^{4}N^{4}$ $\displaystyle -\mskip3mu 14315k^{4}M^{4}N^{2}$
$\displaystyle -\mskip3mu 4272k^{4}M^{4}$ $\displaystyle -\mskip3mu 340k^{4}M^{3}N^{5}$
$\displaystyle -\mskip3mu 25410k^{4}M^{3}N^{3}$ $\displaystyle -\mskip3mu 32439k^{4}M^{3}N$
$\displaystyle -\mskip3mu 14315k^{4}M^{2}N^{4}$ $\displaystyle -\mskip3mu 56622k^{4}M^{2}N^{2}$
$\displaystyle -\mskip3mu 7632k^{4}M^{2}$ $\displaystyle -\mskip3mu 1706k^{4}MN^{5}$
$\displaystyle -\mskip3mu 32439k^{4}MN^{3}$ $\displaystyle -\mskip3mu 15360k^{4}MN$
$\displaystyle -\mskip3mu 4272k^{4}N^{4}$ $\displaystyle -\mskip3mu 7632k^{4}N^{2}$
$\displaystyle -\mskip3mu 2170k^{3}M^{5}N^{2}$ $\displaystyle -\mskip3mu 776k^{3}M^{5}$
$\displaystyle -\mskip3mu 7358k^{3}M^{4}N^{3}$ $\displaystyle -\mskip3mu 12200k^{3}M^{4}N$
$\displaystyle -\mskip3mu 7358k^{3}M^{3}N^{4}$ $\displaystyle -\mskip3mu 34328k^{3}M^{3}N^{2}$
$\displaystyle -\mskip3mu 5576k^{3}M^{3}$ $\displaystyle -\mskip3mu 2170k^{3}M^{2}N^{5}$
$\displaystyle -\mskip3mu 34328k^{3}M^{2}N^{3}$ $\displaystyle -\mskip3mu 17488k^{3}M^{2}N$
$\displaystyle -\mskip3mu 12200k^{3}MN^{4}$ $\displaystyle -\mskip3mu 17488k^{3}MN^{2}$
$\displaystyle -\mskip3mu 776k^{3}N^{5}$ $\displaystyle -\mskip3mu 5576k^{3}N^{3}$
$\displaystyle -\mskip3mu 528k^{2}M^{5}N^{3}$ $\displaystyle -\mskip3mu 1716k^{2}M^{5}N$
$\displaystyle -\mskip3mu 1056k^{2}M^{4}N^{4}$ $\displaystyle -\mskip3mu 8708k^{2}M^{4}N^{2}$
$\displaystyle -\mskip3mu 2016k^{2}M^{4}$ $\displaystyle -\mskip3mu 528k^{2}M^{3}N^{5}$
$\displaystyle -\mskip3mu 13984k^{2}M^{3}N^{3}$ $\displaystyle -\mskip3mu 9284k^{2}M^{3}N$
$\displaystyle -\mskip3mu 8708k^{2}M^{2}N^{4}$ $\displaystyle -\mskip3mu 14536k^{2}M^{2}N^{2}$
$\displaystyle -\mskip3mu 1716k^{2}MN^{5}$ $\displaystyle -\mskip3mu 9284k^{2}MN^{3}$
$\displaystyle -\mskip3mu 2016k^{2}N^{4}$ $\displaystyle -\mskip3mu 600kM^{5}N^{2}$
$\displaystyle -\mskip3mu 288kM^{5}$ $\displaystyle -\mskip3mu 1800kM^{4}N^{3}$
$\displaystyle -\mskip3mu 2160kM^{4}N$ $\displaystyle -\mskip3mu 1800kM^{3}N^{4}$
$\displaystyle -\mskip3mu 5040kM^{3}N^{2}$ $\displaystyle -\mskip3mu 600kM^{2}N^{5}$
$\displaystyle -\mskip3mu 5040kM^{2}N^{3}$ $\displaystyle -\mskip3mu 2160kMN^{4}$
$\displaystyle -\mskip3mu 288kN^{5}$ $\displaystyle -\mskip3mu 144M^{5}N$
$\displaystyle -\mskip3mu 576M^{4}N^{2}$ $\displaystyle -\mskip3mu 864M^{3}N^{3}$
$\displaystyle -\mskip3mu 576M^{2}N^{4}$ $\displaystyle -\mskip3mu 144MN^{5}\bigr)\,,$\allowbreak\hskip
1.15em plus 0.3em minus 0.2em\relax
$\displaystyle c_{14} = \frac{108\,b_1^{2}\,(k + N)(k + M + N)^{2}}{M^{2}k^{3}(k + 2M)^{2}(k + M)\,D(k, N,
M)}$
$\displaystyle \bigl(16k^{12}MN$ $\displaystyle +\mskip3mu 16k^{12}$
$\displaystyle +\mskip3mu 76k^{11}M^{2}N$ $\displaystyle +\mskip3mu 76k^{11}MN^{2}$
$\displaystyle +\mskip3mu 116k^{11}M$ $\displaystyle +\mskip3mu 116k^{11}N$
$\displaystyle +\mskip3mu 124k^{10}M^{3}N$ $\displaystyle +\mskip3mu 340k^{10}M^{2}N^{2}$
$\displaystyle +\mskip3mu 306k^{10}M^{2}$ $\displaystyle +\mskip3mu 124k^{10}MN^{3}$
$\displaystyle +\mskip3mu 676k^{10}MN$ $\displaystyle +\mskip3mu 306k^{10}N^{2}$
$\displaystyle -\mskip3mu 28k^{10}$ $\displaystyle +\mskip3mu 81k^{9}M^{4}N$
$\displaystyle +\mskip3mu 511k^{9}M^{3}N^{2}$ $\displaystyle +\mskip3mu 368k^{9}M^{3}$
$\displaystyle +\mskip3mu 511k^{9}M^{2}N^{3}$ $\displaystyle +\mskip3mu 1346k^{9}M^{2}N$
$\displaystyle +\mskip3mu 81k^{9}MN^{4}$ $\displaystyle +\mskip3mu 1346k^{9}MN^{2}$
$\displaystyle -\mskip3mu 458k^{9}M$ $\displaystyle +\mskip3mu 368k^{9}N^{3}$
$\displaystyle -\mskip3mu 458k^{9}N$ $\displaystyle +\mskip3mu 18k^{8}M^{5}N$
$\displaystyle +\mskip3mu 299k^{8}M^{4}N^{2}$ $\displaystyle +\mskip3mu 206k^{8}M^{4}$
$\displaystyle +\mskip3mu 674k^{8}M^{3}N^{3}$ $\displaystyle +\mskip3mu 1117k^{8}M^{3}N$
$\displaystyle +\mskip3mu 299k^{8}M^{2}N^{4}$ $\displaystyle +\mskip3mu 1386k^{8}M^{2}N^{2}$
$\displaystyle -\mskip3mu 1614k^{8}M^{2}$ $\displaystyle +\mskip3mu 18k^{8}MN^{5}$
$\displaystyle +\mskip3mu 1117k^{8}MN^{3}$ $\displaystyle -\mskip3mu 4628k^{8}MN$
$\displaystyle +\mskip3mu 206k^{8}N^{4}$ $\displaystyle -\mskip3mu 1614k^{8}N^{2}$
$\displaystyle -\mskip3mu 852k^{8}$ $\displaystyle +\mskip3mu 58k^{7}M^{5}N^{2}$
$\displaystyle +\mskip3mu 44k^{7}M^{5}$ $\displaystyle +\mskip3mu 318k^{7}M^{4}N^{3}$
$\displaystyle +\mskip3mu 398k^{7}M^{4}N$ $\displaystyle +\mskip3mu 318k^{7}M^{3}N^{4}$
$\displaystyle -\mskip3mu 460k^{7}M^{3}N^{2}$ $\displaystyle -\mskip3mu 2258k^{7}M^{3}$
$\displaystyle +\mskip3mu 58k^{7}M^{2}N^{5}$ $\displaystyle -\mskip3mu 460k^{7}M^{2}N^{3}$
$\displaystyle -\mskip3mu 13522k^{7}M^{2}N$ $\displaystyle +\mskip3mu 398k^{7}MN^{4}$
$\displaystyle -\mskip3mu 13522k^{7}MN^{2}$ $\displaystyle -\mskip3mu 4714k^{7}M$
$\displaystyle +\mskip3mu 44k^{7}N^{5}$ $\displaystyle -\mskip3mu 2258k^{7}N^{3}$
$\displaystyle -\mskip3mu 4714k^{7}N$ $\displaystyle +\mskip3mu 44k^{6}M^{5}N^{3}$
$\displaystyle +\mskip3mu 52k^{6}M^{5}N$ $\displaystyle +\mskip3mu 88k^{6}M^{4}N^{4}$
$\displaystyle -\mskip3mu 988k^{6}M^{4}N^{2}$ $\displaystyle -\mskip3mu 1390k^{6}M^{4}$
$\displaystyle +\mskip3mu 44k^{6}M^{3}N^{5}$ $\displaystyle -\mskip3mu 3104k^{6}M^{3}N^{3}$
$\displaystyle -\mskip3mu 16230k^{6}M^{3}N$ $\displaystyle -\mskip3mu 988k^{6}M^{2}N^{4}$
$\displaystyle -\mskip3mu 33512k^{6}M^{2}N^{2}$ $\displaystyle -\mskip3mu 9556k^{6}M^{2}$
$\displaystyle +\mskip3mu 52k^{6}MN^{5}$ $\displaystyle -\mskip3mu 16230k^{6}MN^{3}$
$\displaystyle -\mskip3mu 23312k^{6}MN$ $\displaystyle -\mskip3mu 1390k^{6}N^{4}$
$\displaystyle -\mskip3mu 9556k^{6}N^{2}$ $\displaystyle -\mskip3mu 1392k^{6}$
$\displaystyle -\mskip3mu 272k^{5}M^{5}N^{2}$ $\displaystyle -\mskip3mu 316k^{5}M^{5}$
$\displaystyle -\mskip3mu 2040k^{5}M^{4}N^{3}$ $\displaystyle -\mskip3mu 8647k^{5}M^{4}N$
$\displaystyle -\mskip3mu 2040k^{5}M^{3}N^{4}$ $\displaystyle -\mskip3mu 33371k^{5}M^{3}N^{2}$
$\displaystyle -\mskip3mu 9190k^{5}M^{3}$ $\displaystyle -\mskip3mu 272k^{5}M^{2}N^{5}$
$\displaystyle -\mskip3mu 33371k^{5}M^{2}N^{3}$ $\displaystyle -\mskip3mu 40468k^{5}M^{2}N$
$\displaystyle -\mskip3mu 8647k^{5}MN^{4}$ $\displaystyle -\mskip3mu 40468k^{5}MN^{2}$
$\displaystyle -\mskip3mu 5176k^{5}M$ $\displaystyle -\mskip3mu 316k^{5}N^{5}$
$\displaystyle -\mskip3mu 9190k^{5}N^{3}$ $\displaystyle -\mskip3mu 5176k^{5}N$
$\displaystyle -\mskip3mu 340k^{4}M^{5}N^{3}$ $\displaystyle -\mskip3mu 1706k^{4}M^{5}N$
$\displaystyle -\mskip3mu 680k^{4}M^{4}N^{4}$ $\displaystyle -\mskip3mu 14315k^{4}M^{4}N^{2}$
$\displaystyle -\mskip3mu 4272k^{4}M^{4}$ $\displaystyle -\mskip3mu 340k^{4}M^{3}N^{5}$
$\displaystyle -\mskip3mu 25410k^{4}M^{3}N^{3}$ $\displaystyle -\mskip3mu 32439k^{4}M^{3}N$
$\displaystyle -\mskip3mu 14315k^{4}M^{2}N^{4}$ $\displaystyle -\mskip3mu 56622k^{4}M^{2}N^{2}$
$\displaystyle -\mskip3mu 7632k^{4}M^{2}$ $\displaystyle -\mskip3mu 1706k^{4}MN^{5}$
$\displaystyle -\mskip3mu 32439k^{4}MN^{3}$ $\displaystyle -\mskip3mu 15360k^{4}MN$
$\displaystyle -\mskip3mu 4272k^{4}N^{4}$ $\displaystyle -\mskip3mu 7632k^{4}N^{2}$
$\displaystyle -\mskip3mu 2170k^{3}M^{5}N^{2}$ $\displaystyle -\mskip3mu 776k^{3}M^{5}$
$\displaystyle -\mskip3mu 7358k^{3}M^{4}N^{3}$ $\displaystyle -\mskip3mu 12200k^{3}M^{4}N$
$\displaystyle -\mskip3mu 7358k^{3}M^{3}N^{4}$ $\displaystyle -\mskip3mu 34328k^{3}M^{3}N^{2}$
$\displaystyle -\mskip3mu 5576k^{3}M^{3}$ $\displaystyle -\mskip3mu 2170k^{3}M^{2}N^{5}$
$\displaystyle -\mskip3mu 34328k^{3}M^{2}N^{3}$ $\displaystyle -\mskip3mu 17488k^{3}M^{2}N$
$\displaystyle -\mskip3mu 12200k^{3}MN^{4}$ $\displaystyle -\mskip3mu 17488k^{3}MN^{2}$
$\displaystyle -\mskip3mu 776k^{3}N^{5}$ $\displaystyle -\mskip3mu 5576k^{3}N^{3}$
$\displaystyle -\mskip3mu 528k^{2}M^{5}N^{3}$ $\displaystyle -\mskip3mu 1716k^{2}M^{5}N$
$\displaystyle -\mskip3mu 1056k^{2}M^{4}N^{4}$ $\displaystyle -\mskip3mu 8708k^{2}M^{4}N^{2}$
$\displaystyle -\mskip3mu 2016k^{2}M^{4}$ $\displaystyle -\mskip3mu 528k^{2}M^{3}N^{5}$
$\displaystyle -\mskip3mu 13984k^{2}M^{3}N^{3}$ $\displaystyle -\mskip3mu 9284k^{2}M^{3}N$
$\displaystyle -\mskip3mu 8708k^{2}M^{2}N^{4}$ $\displaystyle -\mskip3mu 14536k^{2}M^{2}N^{2}$
$\displaystyle -\mskip3mu 1716k^{2}MN^{5}$ $\displaystyle -\mskip3mu 9284k^{2}MN^{3}$
$\displaystyle -\mskip3mu 2016k^{2}N^{4}$ $\displaystyle -\mskip3mu 600kM^{5}N^{2}$
$\displaystyle -\mskip3mu 288kM^{5}$ $\displaystyle -\mskip3mu 1800kM^{4}N^{3}$
$\displaystyle -\mskip3mu 2160kM^{4}N$ $\displaystyle -\mskip3mu 1800kM^{3}N^{4}$
$\displaystyle -\mskip3mu 5040kM^{3}N^{2}$ $\displaystyle -\mskip3mu 600kM^{2}N^{5}$
$\displaystyle -\mskip3mu 5040kM^{2}N^{3}$ $\displaystyle -\mskip3mu 2160kMN^{4}$
$\displaystyle -\mskip3mu 288kN^{5}$ $\displaystyle -\mskip3mu 144M^{5}N$
$\displaystyle -\mskip3mu 576M^{4}N^{2}$ $\displaystyle -\mskip3mu 864M^{3}N^{3}$
$\displaystyle -\mskip3mu 576M^{2}N^{4}$ $\displaystyle -\mskip3mu 144MN^{5}\bigr)\,,$\allowbreak\hskip
1.15em plus 0.3em minus 0.2em\relax
$\displaystyle c_{15} = -\frac{72\,b_1^{2}\,(k^{2} - 4)(k + N)(3k + 2M + 2N)(k + M + N)^{2}}{M^{3}Nk^{3}(k +
2M)^{2}(k + M)\,D(k, N, M)}$ $\displaystyle \bigl(2k^{3}$ $\displaystyle +\mskip3mu 5k^{2}M$
$\displaystyle +\mskip3mu 5k^{2}N$ $\displaystyle +\mskip3mu 8kMN$ $\displaystyle +\mskip3mu 6k$
$\displaystyle +\mskip3mu 3M$ $\displaystyle +\mskip3mu 3N\bigr)$ $\displaystyle \bigl(8k^{6}MN$
$\displaystyle +\mskip3mu 8k^{6}$ $\displaystyle +\mskip3mu 10k^{5}M^{2}N$
$\displaystyle +\mskip3mu 10k^{5}MN^{2}$ $\displaystyle +\mskip3mu 14k^{5}M$
$\displaystyle +\mskip3mu 14k^{5}N$ $\displaystyle +\mskip3mu 3k^{4}M^{3}N$
$\displaystyle +\mskip3mu 8k^{4}M^{2}N^{2}$ $\displaystyle +\mskip3mu 8k^{4}M^{2}$
$\displaystyle +\mskip3mu 3k^{4}MN^{3}$ $\displaystyle -\mskip3mu 40k^{4}MN$
$\displaystyle +\mskip3mu 8k^{4}N^{2}$ $\displaystyle -\mskip3mu 58k^{4}$
$\displaystyle +\mskip3mu k^{3}M^{3}N^{2}$ $\displaystyle +\mskip3mu 2k^{3}M^{3}$
$\displaystyle +\mskip3mu k^{3}M^{2}N^{3}$ $\displaystyle -\mskip3mu 65k^{3}M^{2}N$
$\displaystyle -\mskip3mu 65k^{3}MN^{2}$ $\displaystyle -\mskip3mu 148k^{3}M$
$\displaystyle +\mskip3mu 2k^{3}N^{3}$ $\displaystyle -\mskip3mu 148k^{3}N$
$\displaystyle -\mskip3mu 21k^{2}M^{3}N$ $\displaystyle -\mskip3mu 46k^{2}M^{2}N^{2}$
$\displaystyle -\mskip3mu 126k^{2}M^{2}$ $\displaystyle -\mskip3mu 21k^{2}MN^{3}$
$\displaystyle -\mskip3mu 256k^{2}MN$ $\displaystyle -\mskip3mu 126k^{2}N^{2}$
$\displaystyle -\mskip3mu 3kM^{3}N^{2}$ $\displaystyle -\mskip3mu 36kM^{3}$
$\displaystyle -\mskip3mu 3kM^{2}N^{3}$ $\displaystyle -\mskip3mu 135kM^{2}N$
$\displaystyle -\mskip3mu 135kMN^{2}$ $\displaystyle -\mskip3mu 36kN^{3}$
$\displaystyle -\mskip3mu 18M^{3}N$ $\displaystyle -\mskip3mu 36M^{2}N^{2}$
$\displaystyle -\mskip3mu 18MN^{3}\bigr)\,,$\allowbreak\hskip 1.15em plus 0.3em minus 0.2em\relax
$\displaystyle c_{16} = -\frac{72\,b_1^{2}\,(k^{2} - 4)(k + N)(3k + 2M + 2N)(k + M + N)^{2}}{M^{2}Nk^{3}(k +
2M)^{2}(k + M)\,D(k, N, M)}$ $\displaystyle \bigl(16k^{9}$ $\displaystyle +\mskip3mu 4k^{8}MN^{2}$
$\displaystyle +\mskip3mu 64k^{8}M$ $\displaystyle +\mskip3mu 68k^{8}N$
$\displaystyle +\mskip3mu 14k^{7}M^{2}N^{2}$ $\displaystyle +\mskip3mu 84k^{7}M^{2}$
$\displaystyle +\mskip3mu 240k^{7}MN$ $\displaystyle +\mskip3mu 86k^{7}N^{2}$
$\displaystyle -\mskip3mu 68k^{7}$ $\displaystyle +\mskip3mu 14k^{6}M^{3}N^{2}$
$\displaystyle +\mskip3mu 44k^{6}M^{3}$ $\displaystyle -\mskip3mu k^{6}M^{2}N^{3}$
$\displaystyle +\mskip3mu 280k^{6}M^{2}N$ $\displaystyle -\mskip3mu k^{6}MN^{4}$
$\displaystyle +\mskip3mu 126k^{6}MN^{2}$ $\displaystyle -\mskip3mu 246k^{6}M$
$\displaystyle +\mskip3mu 44k^{6}N^{3}$ $\displaystyle -\mskip3mu 478k^{6}N$
$\displaystyle +\mskip3mu 4k^{5}M^{4}N^{2}$ $\displaystyle +\mskip3mu 8k^{5}M^{4}$
$\displaystyle -\mskip3mu 3k^{5}M^{3}N^{3}$ $\displaystyle +\mskip3mu 133k^{5}M^{3}N$
$\displaystyle -\mskip3mu 3k^{5}M^{2}N^{4}$ $\displaystyle -\mskip3mu 66k^{5}M^{2}N^{2}$
$\displaystyle -\mskip3mu 310k^{5}M^{2}$ $\displaystyle -\mskip3mu 33k^{5}MN^{3}$
$\displaystyle -\mskip3mu 1788k^{5}MN$ $\displaystyle +\mskip3mu 10k^{5}N^{4}$
$\displaystyle -\mskip3mu 902k^{5}N^{2}$ $\displaystyle -\mskip3mu 348k^{5}$
$\displaystyle -\mskip3mu 2k^{4}M^{4}N^{3}$ $\displaystyle +\mskip3mu 23k^{4}M^{4}N$
$\displaystyle -\mskip3mu 2k^{4}M^{3}N^{4}$ $\displaystyle -\mskip3mu 143k^{4}M^{3}N^{2}$
$\displaystyle -\mskip3mu 162k^{4}M^{3}$ $\displaystyle -\mskip3mu 154k^{4}M^{2}N^{3}$
$\displaystyle -\mskip3mu 2234k^{4}M^{2}N$ $\displaystyle -\mskip3mu 16k^{4}MN^{4}$
$\displaystyle -\mskip3mu 2754k^{4}MN^{2}$ $\displaystyle -\mskip3mu 1062k^{4}M$
$\displaystyle -\mskip3mu 666k^{4}N^{3}$ $\displaystyle -\mskip3mu 1062k^{4}N$
$\displaystyle -\mskip3mu 45k^{3}M^{4}N^{2}$ $\displaystyle -\mskip3mu 30k^{3}M^{4}$
$\displaystyle -\mskip3mu 61k^{3}M^{3}N^{3}$ $\displaystyle -\mskip3mu 1170k^{3}M^{3}N$
$\displaystyle -\mskip3mu 24k^{3}M^{2}N^{4}$ $\displaystyle -\mskip3mu 2572k^{3}M^{2}N^{2}$
$\displaystyle -\mskip3mu 1200k^{3}M^{2}$ $\displaystyle -\mskip3mu 1566k^{3}MN^{3}$
$\displaystyle -\mskip3mu 2424k^{3}MN$ $\displaystyle -\mskip3mu 174k^{3}N^{4}$
$\displaystyle -\mskip3mu 1200k^{3}N^{2}$ $\displaystyle +\mskip3mu 6k^{2}M^{4}N^{3}$
$\displaystyle -\mskip3mu 225k^{2}M^{4}N$ $\displaystyle +\mskip3mu 6k^{2}M^{3}N^{4}$
$\displaystyle -\mskip3mu 885k^{2}M^{3}N^{2}$ $\displaystyle -\mskip3mu 594k^{2}M^{3}$
$\displaystyle -\mskip3mu 957k^{2}M^{2}N^{3}$ $\displaystyle -\mskip3mu 1956k^{2}M^{2}N$
$\displaystyle -\mskip3mu 297k^{2}MN^{4}$ $\displaystyle -\mskip3mu 1956k^{2}MN^{2}$
$\displaystyle -\mskip3mu 594k^{2}N^{3}$ $\displaystyle -\mskip3mu 81kM^{4}N^{2}$
$\displaystyle -\mskip3mu 108kM^{4}$ $\displaystyle -\mskip3mu 162kM^{3}N^{3}$
$\displaystyle -\mskip3mu 621kM^{3}N$ $\displaystyle -\mskip3mu 81kM^{2}N^{4}$
$\displaystyle -\mskip3mu 1026kM^{2}N^{2}$ $\displaystyle -\mskip3mu 621kMN^{3}$
$\displaystyle -\mskip3mu 108kN^{4}$ $\displaystyle -\mskip3mu 54M^{4}N$
$\displaystyle -\mskip3mu 162M^{3}N^{2}$ $\displaystyle -\mskip3mu 162M^{2}N^{3}$
$\displaystyle -\mskip3mu 54MN^{4}\bigr)\,,$\allowbreak\hskip 1.15em plus 0.3em minus 0.2em\relax
$\displaystyle c_{17} = -\frac{72\,b_1^{2}\,(k^{2} - 4)(k + N)(3k + 2M + 2N)(k + M + N)^{2}}{M^{3}k^{3}(k +
2M)^{2}(k + M)\,D(k, N, M)}$ $\displaystyle \bigl(16k^{9}$ $\displaystyle +\mskip3mu 4k^{8}M^{2}N$
$\displaystyle +\mskip3mu 68k^{8}M$ $\displaystyle +\mskip3mu 64k^{8}N$
$\displaystyle +\mskip3mu 14k^{7}M^{2}N^{2}$ $\displaystyle +\mskip3mu 86k^{7}M^{2}$
$\displaystyle +\mskip3mu 240k^{7}MN$ $\displaystyle +\mskip3mu 84k^{7}N^{2}$
$\displaystyle -\mskip3mu 68k^{7}$ $\displaystyle -\mskip3mu k^{6}M^{4}N$
$\displaystyle -\mskip3mu k^{6}M^{3}N^{2}$ $\displaystyle +\mskip3mu 44k^{6}M^{3}$
$\displaystyle +\mskip3mu 14k^{6}M^{2}N^{3}$ $\displaystyle +\mskip3mu 126k^{6}M^{2}N$
$\displaystyle +\mskip3mu 280k^{6}MN^{2}$ $\displaystyle -\mskip3mu 478k^{6}M$
$\displaystyle +\mskip3mu 44k^{6}N^{3}$ $\displaystyle -\mskip3mu 246k^{6}N$
$\displaystyle -\mskip3mu 3k^{5}M^{4}N^{2}$ $\displaystyle +\mskip3mu 10k^{5}M^{4}$
$\displaystyle -\mskip3mu 3k^{5}M^{3}N^{3}$ $\displaystyle -\mskip3mu 33k^{5}M^{3}N$
$\displaystyle +\mskip3mu 4k^{5}M^{2}N^{4}$ $\displaystyle -\mskip3mu 66k^{5}M^{2}N^{2}$
$\displaystyle -\mskip3mu 902k^{5}M^{2}$ $\displaystyle +\mskip3mu 133k^{5}MN^{3}$
$\displaystyle -\mskip3mu 1788k^{5}MN$ $\displaystyle +\mskip3mu 8k^{5}N^{4}$
$\displaystyle -\mskip3mu 310k^{5}N^{2}$ $\displaystyle -\mskip3mu 348k^{5}$
$\displaystyle -\mskip3mu 2k^{4}M^{4}N^{3}$ $\displaystyle -\mskip3mu 16k^{4}M^{4}N$
$\displaystyle -\mskip3mu 2k^{4}M^{3}N^{4}$ $\displaystyle -\mskip3mu 154k^{4}M^{3}N^{2}$
$\displaystyle -\mskip3mu 666k^{4}M^{3}$ $\displaystyle -\mskip3mu 143k^{4}M^{2}N^{3}$
$\displaystyle -\mskip3mu 2754k^{4}M^{2}N$ $\displaystyle +\mskip3mu 23k^{4}MN^{4}$
$\displaystyle -\mskip3mu 2234k^{4}MN^{2}$ $\displaystyle -\mskip3mu 1062k^{4}M$
$\displaystyle -\mskip3mu 162k^{4}N^{3}$ $\displaystyle -\mskip3mu 1062k^{4}N$
$\displaystyle -\mskip3mu 24k^{3}M^{4}N^{2}$ $\displaystyle -\mskip3mu 174k^{3}M^{4}$
$\displaystyle -\mskip3mu 61k^{3}M^{3}N^{3}$ $\displaystyle -\mskip3mu 1566k^{3}M^{3}N$
$\displaystyle -\mskip3mu 45k^{3}M^{2}N^{4}$ $\displaystyle -\mskip3mu 2572k^{3}M^{2}N^{2}$
$\displaystyle -\mskip3mu 1200k^{3}M^{2}$ $\displaystyle -\mskip3mu 1170k^{3}MN^{3}$
$\displaystyle -\mskip3mu 2424k^{3}MN$ $\displaystyle -\mskip3mu 30k^{3}N^{4}$
$\displaystyle -\mskip3mu 1200k^{3}N^{2}$ $\displaystyle +\mskip3mu 6k^{2}M^{4}N^{3}$
$\displaystyle -\mskip3mu 297k^{2}M^{4}N$ $\displaystyle +\mskip3mu 6k^{2}M^{3}N^{4}$
$\displaystyle -\mskip3mu 957k^{2}M^{3}N^{2}$ $\displaystyle -\mskip3mu 594k^{2}M^{3}$
$\displaystyle -\mskip3mu 885k^{2}M^{2}N^{3}$ $\displaystyle -\mskip3mu 1956k^{2}M^{2}N$
$\displaystyle -\mskip3mu 225k^{2}MN^{4}$ $\displaystyle -\mskip3mu 1956k^{2}MN^{2}$
$\displaystyle -\mskip3mu 594k^{2}N^{3}$ $\displaystyle -\mskip3mu 81kM^{4}N^{2}$
$\displaystyle -\mskip3mu 108kM^{4}$ $\displaystyle -\mskip3mu 162kM^{3}N^{3}$
$\displaystyle -\mskip3mu 621kM^{3}N$ $\displaystyle -\mskip3mu 81kM^{2}N^{4}$
$\displaystyle -\mskip3mu 1026kM^{2}N^{2}$ $\displaystyle -\mskip3mu 621kMN^{3}$
$\displaystyle -\mskip3mu 108kN^{4}$ $\displaystyle -\mskip3mu 54M^{4}N$
$\displaystyle -\mskip3mu 162M^{3}N^{2}$ $\displaystyle -\mskip3mu 162M^{2}N^{3}$
$\displaystyle -\mskip3mu 54MN^{4}\bigr)\,,$\allowbreak\hskip 1.15em plus 0.3em minus 0.2em\relax
$\displaystyle c_{18} = -\frac{72\,b_1^{2}\,(k^{2} - 4)(k + N)(3k + 2M + 2N)(2k + M + N)(k + M +
N)^{2}}{M^{2}k^{3}(k + 2M)^{2}(k + M)\,D(k, N, M)}$ $\displaystyle \bigl(8k^{8}$ $\displaystyle +\mskip3mu
28k^{7}M$
$\displaystyle +\mskip3mu 28k^{7}N$ $\displaystyle +\mskip3mu 28k^{6}M^{2}$
$\displaystyle +\mskip3mu 82k^{6}MN$ $\displaystyle +\mskip3mu 28k^{6}N^{2}$
$\displaystyle -\mskip3mu 34k^{6}$ $\displaystyle +\mskip3mu 8k^{5}M^{3}$
$\displaystyle +\mskip3mu 67k^{5}M^{2}N$ $\displaystyle +\mskip3mu 67k^{5}MN^{2}$
$\displaystyle -\mskip3mu 106k^{5}M$ $\displaystyle +\mskip3mu 8k^{5}N^{3}$
$\displaystyle -\mskip3mu 106k^{5}N$ $\displaystyle +\mskip3mu 15k^{4}M^{3}N$
$\displaystyle +\mskip3mu 36k^{4}M^{2}N^{2}$ $\displaystyle -\mskip3mu 102k^{4}M^{2}$
$\displaystyle +\mskip3mu 15k^{4}MN^{3}$ $\displaystyle -\mskip3mu 376k^{4}MN$
$\displaystyle -\mskip3mu 102k^{4}N^{2}$ $\displaystyle -\mskip3mu 174k^{4}$
$\displaystyle +\mskip3mu 3k^{3}M^{3}N^{2}$ $\displaystyle -\mskip3mu 30k^{3}M^{3}$
$\displaystyle +\mskip3mu 3k^{3}M^{2}N^{3}$ $\displaystyle -\mskip3mu 330k^{3}M^{2}N$
$\displaystyle -\mskip3mu 330k^{3}MN^{2}$ $\displaystyle -\mskip3mu 444k^{3}M$
$\displaystyle -\mskip3mu 30k^{3}N^{3}$ $\displaystyle -\mskip3mu 444k^{3}N$
$\displaystyle -\mskip3mu 81k^{2}M^{3}N$ $\displaystyle -\mskip3mu 174k^{2}M^{2}N^{2}$
$\displaystyle -\mskip3mu 378k^{2}M^{2}$ $\displaystyle -\mskip3mu 81k^{2}MN^{3}$
$\displaystyle -\mskip3mu 768k^{2}MN$ $\displaystyle -\mskip3mu 378k^{2}N^{2}$
$\displaystyle -\mskip3mu 9kM^{3}N^{2}$ $\displaystyle -\mskip3mu 108kM^{3}$
$\displaystyle -\mskip3mu 9kM^{2}N^{3}$ $\displaystyle -\mskip3mu 405kM^{2}N$
$\displaystyle -\mskip3mu 405kMN^{2}$ $\displaystyle -\mskip3mu 108kN^{3}$
$\displaystyle -\mskip3mu 54M^{3}N$ $\displaystyle -\mskip3mu 108M^{2}N^{2}$
$\displaystyle -\mskip3mu 54MN^{3}\bigr)\,,$\allowbreak\hskip 1.15em plus 0.3em minus 0.2em\relax
$\displaystyle c_{19} = -\frac{36\,b_1^{2}\,(k + N)(k + M + N)^{2}}{Mk^{2}(k + 2M)^{2}\,D(k, N, M)}$
$\displaystyle \bigl(48k^{9}MN$ $\displaystyle +\mskip3mu 96k^{9}$ $\displaystyle +\mskip3mu 192k^{8}M^{2}N$
$\displaystyle +\mskip3mu 132k^{8}MN^{2}$ $\displaystyle +\mskip3mu 488k^{8}M$
$\displaystyle +\mskip3mu 380k^{8}N$ $\displaystyle +\mskip3mu 188k^{7}M^{3}N$
$\displaystyle +\mskip3mu 458k^{7}M^{2}N^{2}$ $\displaystyle +\mskip3mu 824k^{7}M^{2}$
$\displaystyle +\mskip3mu 108k^{7}MN^{3}$ $\displaystyle +\mskip3mu 1464k^{7}MN$
$\displaystyle +\mskip3mu 538k^{7}N^{2}$ $\displaystyle -\mskip3mu 480k^{7}$
$\displaystyle +\mskip3mu 52k^{6}M^{4}N$ $\displaystyle +\mskip3mu 340k^{6}M^{3}N^{2}$
$\displaystyle +\mskip3mu 584k^{6}M^{3}$ $\displaystyle +\mskip3mu 315k^{6}M^{2}N^{3}$
$\displaystyle +\mskip3mu 932k^{6}M^{2}N$ $\displaystyle +\mskip3mu 27k^{6}MN^{4}$
$\displaystyle +\mskip3mu 1300k^{6}MN^{2}$ $\displaystyle -\mskip3mu 3408k^{6}M$
$\displaystyle +\mskip3mu 328k^{6}N^{3}$ $\displaystyle -\mskip3mu 2184k^{6}N$
$\displaystyle +\mskip3mu 64k^{5}M^{4}N^{2}$ $\displaystyle +\mskip3mu 152k^{5}M^{4}$
$\displaystyle +\mskip3mu 128k^{5}M^{3}N^{3}$ $\displaystyle -\mskip3mu 188k^{5}M^{3}N$
$\displaystyle +\mskip3mu 64k^{5}M^{2}N^{4}$ $\displaystyle -\mskip3mu 1520k^{5}M^{2}N^{2}$
$\displaystyle -\mskip3mu 6672k^{5}M^{2}$ $\displaystyle +\mskip3mu 394k^{5}MN^{3}$
$\displaystyle -\mskip3mu 14672k^{5}MN$ $\displaystyle +\mskip3mu 74k^{5}N^{4}$
$\displaystyle -\mskip3mu 3416k^{5}N^{2}$ $\displaystyle -\mskip3mu 2784k^{5}$
$\displaystyle -\mskip3mu 172k^{4}M^{4}N$ $\displaystyle -\mskip3mu 2108k^{4}M^{3}N^{2}$
$\displaystyle -\mskip3mu 5120k^{4}M^{3}$ $\displaystyle -\mskip3mu 1909k^{4}M^{2}N^{3}$
$\displaystyle -\mskip3mu 23496k^{4}M^{2}N$ $\displaystyle +\mskip3mu 27k^{4}MN^{4}$
$\displaystyle -\mskip3mu 20288k^{4}MN^{2}$ $\displaystyle -\mskip3mu 8960k^{4}M$
$\displaystyle -\mskip3mu 2248k^{4}N^{3}$ $\displaystyle -\mskip3mu 8960k^{4}N$
$\displaystyle -\mskip3mu 496k^{3}M^{4}N^{2}$ $\displaystyle -\mskip3mu 1376k^{3}M^{4}$
$\displaystyle -\mskip3mu 992k^{3}M^{3}N^{3}$ $\displaystyle -\mskip3mu 14112k^{3}M^{3}N$
$\displaystyle -\mskip3mu 496k^{3}M^{2}N^{4}$ $\displaystyle -\mskip3mu 24060k^{3}M^{2}N^{2}$
$\displaystyle -\mskip3mu 10784k^{3}M^{2}$ $\displaystyle -\mskip3mu 11524k^{3}MN^{3}$
$\displaystyle -\mskip3mu 21760k^{3}MN$ $\displaystyle -\mskip3mu 536k^{3}N^{4}$
$\displaystyle -\mskip3mu 10784k^{3}N^{2}$ $\displaystyle -\mskip3mu 2832k^{2}M^{4}N$
$\displaystyle -\mskip3mu 9344k^{2}M^{3}N^{2}$ $\displaystyle -\mskip3mu 5760k^{2}M^{3}$
$\displaystyle -\mskip3mu 8852k^{2}M^{2}N^{3}$ $\displaystyle -\mskip3mu 18704k^{2}M^{2}N$
$\displaystyle -\mskip3mu 2340k^{2}MN^{4}$ $\displaystyle -\mskip3mu 18704k^{2}MN^{2}$
$\displaystyle -\mskip3mu 5760k^{2}N^{3}$ $\displaystyle -\mskip3mu 816kM^{4}N^{2}$
$\displaystyle -\mskip3mu 1152kM^{4}$ $\displaystyle -\mskip3mu 1632kM^{3}N^{3}$
$\displaystyle -\mskip3mu 6336kM^{3}N$ $\displaystyle -\mskip3mu 816kM^{2}N^{4}$
$\displaystyle -\mskip3mu 10368kM^{2}N^{2}$ $\displaystyle -\mskip3mu 6336kMN^{3}$
$\displaystyle -\mskip3mu 1152kN^{4}$ $\displaystyle -\mskip3mu 576M^{4}N$
$\displaystyle -\mskip3mu 1728M^{3}N^{2}$ $\displaystyle -\mskip3mu 1728M^{2}N^{3}$
$\displaystyle -\mskip3mu 576MN^{4}\bigr)\,,$\allowbreak\hskip 1.15em plus 0.3em minus 0.2em\relax
$\displaystyle c_{20} = \frac{288\,b_1^{2}\,(k^{2} - 4)(k + N)(3k + 2M + 2N)(k + M + N)^{2}}{M^{2}Nk^{2}(k +
2M)^{2}\,D(k, N, M)}$ $\displaystyle \bigl(8k^{6}MN$ $\displaystyle +\mskip3mu 8k^{6}$
$\displaystyle +\mskip3mu 10k^{5}M^{2}N$ $\displaystyle +\mskip3mu 10k^{5}MN^{2}$
$\displaystyle +\mskip3mu 14k^{5}M$ $\displaystyle +\mskip3mu 14k^{5}N$
$\displaystyle +\mskip3mu 3k^{4}M^{3}N$ $\displaystyle +\mskip3mu 8k^{4}M^{2}N^{2}$
$\displaystyle +\mskip3mu 8k^{4}M^{2}$ $\displaystyle +\mskip3mu 3k^{4}MN^{3}$
$\displaystyle -\mskip3mu 40k^{4}MN$ $\displaystyle +\mskip3mu 8k^{4}N^{2}$
$\displaystyle -\mskip3mu 58k^{4}$ $\displaystyle +\mskip3mu k^{3}M^{3}N^{2}$
$\displaystyle +\mskip3mu 2k^{3}M^{3}$ $\displaystyle +\mskip3mu k^{3}M^{2}N^{3}$
$\displaystyle -\mskip3mu 65k^{3}M^{2}N$ $\displaystyle -\mskip3mu 65k^{3}MN^{2}$
$\displaystyle -\mskip3mu 148k^{3}M$ $\displaystyle +\mskip3mu 2k^{3}N^{3}$
$\displaystyle -\mskip3mu 148k^{3}N$ $\displaystyle -\mskip3mu 21k^{2}M^{3}N$
$\displaystyle -\mskip3mu 46k^{2}M^{2}N^{2}$ $\displaystyle -\mskip3mu 126k^{2}M^{2}$
$\displaystyle -\mskip3mu 21k^{2}MN^{3}$ $\displaystyle -\mskip3mu 256k^{2}MN$
$\displaystyle -\mskip3mu 126k^{2}N^{2}$ $\displaystyle -\mskip3mu 3kM^{3}N^{2}$
$\displaystyle -\mskip3mu 36kM^{3}$ $\displaystyle -\mskip3mu 3kM^{2}N^{3}$
$\displaystyle -\mskip3mu 135kM^{2}N$ $\displaystyle -\mskip3mu 135kMN^{2}$
$\displaystyle -\mskip3mu 36kN^{3}$ $\displaystyle -\mskip3mu 18M^{3}N$
$\displaystyle -\mskip3mu 36M^{2}N^{2}$ $\displaystyle -\mskip3mu 18MN^{3}\bigr)\,,$\allowbreak\hskip 1.15em
plus 0.3em minus 0.2em\relax
$\displaystyle c_{21} = \frac{36\,b_1^{2}\,(k^{2} - 4)(k + N)(3k + 2M + 2N)(k + M + N)^{2}}{M^{2}k^{2}(k +
2M)^{2}\,D(k, N, M)}$ $\displaystyle \bigl(24k^{6}MN$ $\displaystyle +\mskip3mu 32k^{6}$
$\displaystyle +\mskip3mu 20k^{5}M^{2}N$ $\displaystyle +\mskip3mu 30k^{5}MN^{2}$
$\displaystyle +\mskip3mu 56k^{5}M$ $\displaystyle +\mskip3mu 70k^{5}N$
$\displaystyle +\mskip3mu 4k^{4}M^{3}N$ $\displaystyle +\mskip3mu 9k^{4}M^{2}N^{2}$
$\displaystyle +\mskip3mu 32k^{4}M^{2}$ $\displaystyle +\mskip3mu 9k^{4}MN^{3}$
$\displaystyle -\mskip3mu 96k^{4}MN$ $\displaystyle +\mskip3mu 52k^{4}N^{2}$
$\displaystyle -\mskip3mu 232k^{4}$ $\displaystyle -\mskip3mu 2k^{3}M^{3}N^{2}$
$\displaystyle +\mskip3mu 8k^{3}M^{3}$ $\displaystyle -\mskip3mu 2k^{3}M^{2}N^{3}$
$\displaystyle -\mskip3mu 170k^{3}M^{2}N$ $\displaystyle -\mskip3mu 184k^{3}MN^{2}$
$\displaystyle -\mskip3mu 592k^{3}M$ $\displaystyle +\mskip3mu 14k^{3}N^{3}$
$\displaystyle -\mskip3mu 592k^{3}N$ $\displaystyle -\mskip3mu 48k^{2}M^{3}N$
$\displaystyle -\mskip3mu 103k^{2}M^{2}N^{2}$ $\displaystyle -\mskip3mu 504k^{2}M^{2}$
$\displaystyle -\mskip3mu 63k^{2}MN^{3}$ $\displaystyle -\mskip3mu 1024k^{2}MN$
$\displaystyle -\mskip3mu 504k^{2}N^{2}$ $\displaystyle +\mskip3mu 6kM^{3}N^{2}$
$\displaystyle -\mskip3mu 144kM^{3}$ $\displaystyle +\mskip3mu 6kM^{2}N^{3}$
$\displaystyle -\mskip3mu 540kM^{2}N$ $\displaystyle -\mskip3mu 540kMN^{2}$
$\displaystyle -\mskip3mu 144kN^{3}$ $\displaystyle -\mskip3mu 72M^{3}N$
$\displaystyle -\mskip3mu 144M^{2}N^{2}$ $\displaystyle -\mskip3mu 72MN^{3}\bigr)\,,$\allowbreak\hskip
1.15em plus 0.3em minus 0.2em\relax
$\displaystyle c_{22} = -\frac{72\,b_1^{2}\,(k^{2} - 4)(k + N)(3k + 2M + 2N)(2k + M + N)(k + M +
N)^{2}}{M^{2}k^{2}(k + 2M)^{2}(k + M)\,D(k, N, M)}$ $\displaystyle \bigl(24k^{6}MN$
$\displaystyle +\mskip3mu 32k^{6}$ $\displaystyle +\mskip3mu 30k^{5}M^{2}N$
$\displaystyle +\mskip3mu 30k^{5}MN^{2}$ $\displaystyle +\mskip3mu 70k^{5}M$
$\displaystyle +\mskip3mu 70k^{5}N$ $\displaystyle +\mskip3mu 9k^{4}M^{3}N$
$\displaystyle +\mskip3mu 24k^{4}M^{2}N^{2}$ $\displaystyle +\mskip3mu 52k^{4}M^{2}$
$\displaystyle +\mskip3mu 9k^{4}MN^{3}$ $\displaystyle -\mskip3mu 62k^{4}MN$
$\displaystyle +\mskip3mu 52k^{4}N^{2}$ $\displaystyle -\mskip3mu 232k^{4}$
$\displaystyle +\mskip3mu 3k^{3}M^{3}N^{2}$ $\displaystyle +\mskip3mu 14k^{3}M^{3}$
$\displaystyle +\mskip3mu 3k^{3}M^{2}N^{3}$ $\displaystyle -\mskip3mu 158k^{3}M^{2}N$
$\displaystyle -\mskip3mu 158k^{3}MN^{2}$ $\displaystyle -\mskip3mu 592k^{3}M$
$\displaystyle +\mskip3mu 14k^{3}N^{3}$ $\displaystyle -\mskip3mu 592k^{3}N$
$\displaystyle -\mskip3mu 57k^{2}M^{3}N$ $\displaystyle -\mskip3mu 126k^{2}M^{2}N^{2}$
$\displaystyle -\mskip3mu 504k^{2}M^{2}$ $\displaystyle -\mskip3mu 57k^{2}MN^{3}$
$\displaystyle -\mskip3mu 1024k^{2}MN$ $\displaystyle -\mskip3mu 504k^{2}N^{2}$
$\displaystyle -\mskip3mu 9kM^{3}N^{2}$ $\displaystyle -\mskip3mu 144kM^{3}$
$\displaystyle -\mskip3mu 9kM^{2}N^{3}$ $\displaystyle -\mskip3mu 540kM^{2}N$
$\displaystyle -\mskip3mu 540kMN^{2}$ $\displaystyle -\mskip3mu 144kN^{3}$
$\displaystyle -\mskip3mu 72M^{3}N$ $\displaystyle -\mskip3mu 144M^{2}N^{2}$
$\displaystyle -\mskip3mu 72MN^{3}\bigr)\,,$\allowbreak\hskip 1.15em plus 0.3em minus 0.2em\relax
$\displaystyle c_{23} = -\frac{36\,b_1^{2}\,N(k + N)^{2}(k + M + N)^{2}}{M^{2}k^{2}(k + 2M)^{2}(k + M)\,D(k,
N, M)}$
$\displaystyle \bigl(48k^{9}MN$ $\displaystyle +\mskip3mu 96k^{9}$ $\displaystyle +\mskip3mu 132k^{8}M^{2}N$
$\displaystyle +\mskip3mu 192k^{8}MN^{2}$ $\displaystyle +\mskip3mu 380k^{8}M$
$\displaystyle +\mskip3mu 488k^{8}N$ $\displaystyle +\mskip3mu 108k^{7}M^{3}N$
$\displaystyle +\mskip3mu 458k^{7}M^{2}N^{2}$ $\displaystyle +\mskip3mu 538k^{7}M^{2}$
$\displaystyle +\mskip3mu 188k^{7}MN^{3}$ $\displaystyle +\mskip3mu 1464k^{7}MN$
$\displaystyle +\mskip3mu 824k^{7}N^{2}$ $\displaystyle -\mskip3mu 480k^{7}$
$\displaystyle +\mskip3mu 27k^{6}M^{4}N$ $\displaystyle +\mskip3mu 315k^{6}M^{3}N^{2}$
$\displaystyle +\mskip3mu 328k^{6}M^{3}$ $\displaystyle +\mskip3mu 340k^{6}M^{2}N^{3}$
$\displaystyle +\mskip3mu 1300k^{6}M^{2}N$ $\displaystyle +\mskip3mu 52k^{6}MN^{4}$
$\displaystyle +\mskip3mu 932k^{6}MN^{2}$ $\displaystyle -\mskip3mu 2184k^{6}M$
$\displaystyle +\mskip3mu 584k^{6}N^{3}$ $\displaystyle -\mskip3mu 3408k^{6}N$
$\displaystyle +\mskip3mu 64k^{5}M^{4}N^{2}$ $\displaystyle +\mskip3mu 74k^{5}M^{4}$
$\displaystyle +\mskip3mu 128k^{5}M^{3}N^{3}$ $\displaystyle +\mskip3mu 394k^{5}M^{3}N$
$\displaystyle +\mskip3mu 64k^{5}M^{2}N^{4}$ $\displaystyle -\mskip3mu 1520k^{5}M^{2}N^{2}$
$\displaystyle -\mskip3mu 3416k^{5}M^{2}$ $\displaystyle -\mskip3mu 188k^{5}MN^{3}$
$\displaystyle -\mskip3mu 14672k^{5}MN$ $\displaystyle +\mskip3mu 152k^{5}N^{4}$
$\displaystyle -\mskip3mu 6672k^{5}N^{2}$ $\displaystyle -\mskip3mu 2784k^{5}$
$\displaystyle +\mskip3mu 27k^{4}M^{4}N$ $\displaystyle -\mskip3mu 1909k^{4}M^{3}N^{2}$
$\displaystyle -\mskip3mu 2248k^{4}M^{3}$ $\displaystyle -\mskip3mu 2108k^{4}M^{2}N^{3}$
$\displaystyle -\mskip3mu 20288k^{4}M^{2}N$ $\displaystyle -\mskip3mu 172k^{4}MN^{4}$
$\displaystyle -\mskip3mu 23496k^{4}MN^{2}$ $\displaystyle -\mskip3mu 8960k^{4}M$
$\displaystyle -\mskip3mu 5120k^{4}N^{3}$ $\displaystyle -\mskip3mu 8960k^{4}N$
$\displaystyle -\mskip3mu 496k^{3}M^{4}N^{2}$ $\displaystyle -\mskip3mu 536k^{3}M^{4}$
$\displaystyle -\mskip3mu 992k^{3}M^{3}N^{3}$ $\displaystyle -\mskip3mu 11524k^{3}M^{3}N$
$\displaystyle -\mskip3mu 496k^{3}M^{2}N^{4}$ $\displaystyle -\mskip3mu 24060k^{3}M^{2}N^{2}$
$\displaystyle -\mskip3mu 10784k^{3}M^{2}$ $\displaystyle -\mskip3mu 14112k^{3}MN^{3}$
$\displaystyle -\mskip3mu 21760k^{3}MN$ $\displaystyle -\mskip3mu 1376k^{3}N^{4}$
$\displaystyle -\mskip3mu 10784k^{3}N^{2}$ $\displaystyle -\mskip3mu 2340k^{2}M^{4}N$
$\displaystyle -\mskip3mu 8852k^{2}M^{3}N^{2}$ $\displaystyle -\mskip3mu 5760k^{2}M^{3}$
$\displaystyle -\mskip3mu 9344k^{2}M^{2}N^{3}$ $\displaystyle -\mskip3mu 18704k^{2}M^{2}N$
$\displaystyle -\mskip3mu 2832k^{2}MN^{4}$ $\displaystyle -\mskip3mu 18704k^{2}MN^{2}$
$\displaystyle -\mskip3mu 5760k^{2}N^{3}$ $\displaystyle -\mskip3mu 816kM^{4}N^{2}$
$\displaystyle -\mskip3mu 1152kM^{4}$ $\displaystyle -\mskip3mu 1632kM^{3}N^{3}$
$\displaystyle -\mskip3mu 6336kM^{3}N$ $\displaystyle -\mskip3mu 816kM^{2}N^{4}$
$\displaystyle -\mskip3mu 10368kM^{2}N^{2}$ $\displaystyle -\mskip3mu 6336kMN^{3}$
$\displaystyle -\mskip3mu 1152kN^{4}$ $\displaystyle -\mskip3mu 576M^{4}N$
$\displaystyle -\mskip3mu 1728M^{3}N^{2}$ $\displaystyle -\mskip3mu 1728M^{2}N^{3}$
$\displaystyle -\mskip3mu 576MN^{4}\bigr)\,,$\allowbreak\hskip 1.15em plus 0.3em minus 0.2em\relax
$\displaystyle c_{24} = \frac{288\,b_1^{2}\,(k^{2} - 4)(k + N)^{2}(3k + 2M + 2N)(k + M +
N)^{2}}{M^{3}k^{2}(k + 2M)^{2}(k + M)\,D(k, N, M)}$ $\displaystyle \bigl(8k^{6}MN$ $\displaystyle +\mskip3mu
8k^{6}$
$\displaystyle +\mskip3mu 10k^{5}M^{2}N$ $\displaystyle +\mskip3mu 10k^{5}MN^{2}$
$\displaystyle +\mskip3mu 14k^{5}M$ $\displaystyle +\mskip3mu 14k^{5}N$
$\displaystyle +\mskip3mu 3k^{4}M^{3}N$ $\displaystyle +\mskip3mu 8k^{4}M^{2}N^{2}$
$\displaystyle +\mskip3mu 8k^{4}M^{2}$ $\displaystyle +\mskip3mu 3k^{4}MN^{3}$
$\displaystyle -\mskip3mu 40k^{4}MN$ $\displaystyle +\mskip3mu 8k^{4}N^{2}$
$\displaystyle -\mskip3mu 58k^{4}$ $\displaystyle +\mskip3mu k^{3}M^{3}N^{2}$
$\displaystyle +\mskip3mu 2k^{3}M^{3}$ $\displaystyle +\mskip3mu k^{3}M^{2}N^{3}$
$\displaystyle -\mskip3mu 65k^{3}M^{2}N$ $\displaystyle -\mskip3mu 65k^{3}MN^{2}$
$\displaystyle -\mskip3mu 148k^{3}M$ $\displaystyle +\mskip3mu 2k^{3}N^{3}$
$\displaystyle -\mskip3mu 148k^{3}N$ $\displaystyle -\mskip3mu 21k^{2}M^{3}N$
$\displaystyle -\mskip3mu 46k^{2}M^{2}N^{2}$ $\displaystyle -\mskip3mu 126k^{2}M^{2}$
$\displaystyle -\mskip3mu 21k^{2}MN^{3}$ $\displaystyle -\mskip3mu 256k^{2}MN$
$\displaystyle -\mskip3mu 126k^{2}N^{2}$ $\displaystyle -\mskip3mu 3kM^{3}N^{2}$
$\displaystyle -\mskip3mu 36kM^{3}$ $\displaystyle -\mskip3mu 3kM^{2}N^{3}$
$\displaystyle -\mskip3mu 135kM^{2}N$ $\displaystyle -\mskip3mu 135kMN^{2}$
$\displaystyle -\mskip3mu 36kN^{3}$ $\displaystyle -\mskip3mu 18M^{3}N$
$\displaystyle -\mskip3mu 36M^{2}N^{2}$ $\displaystyle -\mskip3mu 18MN^{3}\bigr)\,,$\allowbreak\hskip 1.15em
plus 0.3em minus 0.2em\relax
$\displaystyle c_{25} = \frac{36\,b_1^{2}\,(k^{2} - 4)(k + N)^{2}(3k + 2M + 2N)(k + M + N)^{2}}{M^{2}k^{2}(k
+ 2M)^{2}(k + M)\,D(k, N, M)}$ $\displaystyle \bigl(24k^{6}MN$ $\displaystyle +\mskip3mu 32k^{6}$
$\displaystyle +\mskip3mu 30k^{5}M^{2}N$ $\displaystyle +\mskip3mu 20k^{5}MN^{2}$
$\displaystyle +\mskip3mu 70k^{5}M$ $\displaystyle +\mskip3mu 56k^{5}N$
$\displaystyle +\mskip3mu 9k^{4}M^{3}N$ $\displaystyle +\mskip3mu 9k^{4}M^{2}N^{2}$
$\displaystyle +\mskip3mu 52k^{4}M^{2}$ $\displaystyle +\mskip3mu 4k^{4}MN^{3}$
$\displaystyle -\mskip3mu 96k^{4}MN$ $\displaystyle +\mskip3mu 32k^{4}N^{2}$
$\displaystyle -\mskip3mu 232k^{4}$ $\displaystyle -\mskip3mu 2k^{3}M^{3}N^{2}$
$\displaystyle +\mskip3mu 14k^{3}M^{3}$ $\displaystyle -\mskip3mu 2k^{3}M^{2}N^{3}$
$\displaystyle -\mskip3mu 184k^{3}M^{2}N$ $\displaystyle -\mskip3mu 170k^{3}MN^{2}$
$\displaystyle -\mskip3mu 592k^{3}M$ $\displaystyle +\mskip3mu 8k^{3}N^{3}$
$\displaystyle -\mskip3mu 592k^{3}N$ $\displaystyle -\mskip3mu 63k^{2}M^{3}N$
$\displaystyle -\mskip3mu 103k^{2}M^{2}N^{2}$ $\displaystyle -\mskip3mu 504k^{2}M^{2}$
$\displaystyle -\mskip3mu 48k^{2}MN^{3}$ $\displaystyle -\mskip3mu 1024k^{2}MN$
$\displaystyle -\mskip3mu 504k^{2}N^{2}$ $\displaystyle +\mskip3mu 6kM^{3}N^{2}$
$\displaystyle -\mskip3mu 144kM^{3}$ $\displaystyle +\mskip3mu 6kM^{2}N^{3}$
$\displaystyle -\mskip3mu 540kM^{2}N$ $\displaystyle -\mskip3mu 540kMN^{2}$
$\displaystyle -\mskip3mu 144kN^{3}$ $\displaystyle -\mskip3mu 72M^{3}N$
$\displaystyle -\mskip3mu 144M^{2}N^{2}$ $\displaystyle -\mskip3mu 72MN^{3}\bigr)\,,$\allowbreak\hskip
1.15em plus 0.3em minus 0.2em\relax
$\displaystyle c_{26} = -\frac{18\,\sfac\,b_1^{2}\,N(k + N)(k + M + N)^{2}}{Mk^{3}(k + 2M)^{2}(k + M)\,D(k,
N, M)}$
$\displaystyle \bigl(16k^{12}MN$ $\displaystyle +\mskip3mu 16k^{12}$
$\displaystyle +\mskip3mu 76k^{11}M^{2}N$ $\displaystyle +\mskip3mu 76k^{11}MN^{2}$
$\displaystyle +\mskip3mu 116k^{11}M$ $\displaystyle +\mskip3mu 116k^{11}N$
$\displaystyle +\mskip3mu 124k^{10}M^{3}N$ $\displaystyle +\mskip3mu 340k^{10}M^{2}N^{2}$
$\displaystyle +\mskip3mu 306k^{10}M^{2}$ $\displaystyle +\mskip3mu 124k^{10}MN^{3}$
$\displaystyle +\mskip3mu 676k^{10}MN$ $\displaystyle +\mskip3mu 306k^{10}N^{2}$
$\displaystyle -\mskip3mu 28k^{10}$ $\displaystyle +\mskip3mu 81k^{9}M^{4}N$
$\displaystyle +\mskip3mu 511k^{9}M^{3}N^{2}$ $\displaystyle +\mskip3mu 368k^{9}M^{3}$
$\displaystyle +\mskip3mu 511k^{9}M^{2}N^{3}$ $\displaystyle +\mskip3mu 1346k^{9}M^{2}N$
$\displaystyle +\mskip3mu 81k^{9}MN^{4}$ $\displaystyle +\mskip3mu 1346k^{9}MN^{2}$
$\displaystyle -\mskip3mu 458k^{9}M$ $\displaystyle +\mskip3mu 368k^{9}N^{3}$
$\displaystyle -\mskip3mu 458k^{9}N$ $\displaystyle +\mskip3mu 18k^{8}M^{5}N$
$\displaystyle +\mskip3mu 299k^{8}M^{4}N^{2}$ $\displaystyle +\mskip3mu 206k^{8}M^{4}$
$\displaystyle +\mskip3mu 674k^{8}M^{3}N^{3}$ $\displaystyle +\mskip3mu 1117k^{8}M^{3}N$
$\displaystyle +\mskip3mu 299k^{8}M^{2}N^{4}$ $\displaystyle +\mskip3mu 1386k^{8}M^{2}N^{2}$
$\displaystyle -\mskip3mu 1614k^{8}M^{2}$ $\displaystyle +\mskip3mu 18k^{8}MN^{5}$
$\displaystyle +\mskip3mu 1117k^{8}MN^{3}$ $\displaystyle -\mskip3mu 4628k^{8}MN$
$\displaystyle +\mskip3mu 206k^{8}N^{4}$ $\displaystyle -\mskip3mu 1614k^{8}N^{2}$
$\displaystyle -\mskip3mu 852k^{8}$ $\displaystyle +\mskip3mu 58k^{7}M^{5}N^{2}$
$\displaystyle +\mskip3mu 44k^{7}M^{5}$ $\displaystyle +\mskip3mu 318k^{7}M^{4}N^{3}$
$\displaystyle +\mskip3mu 398k^{7}M^{4}N$ $\displaystyle +\mskip3mu 318k^{7}M^{3}N^{4}$
$\displaystyle -\mskip3mu 460k^{7}M^{3}N^{2}$ $\displaystyle -\mskip3mu 2258k^{7}M^{3}$
$\displaystyle +\mskip3mu 58k^{7}M^{2}N^{5}$ $\displaystyle -\mskip3mu 460k^{7}M^{2}N^{3}$
$\displaystyle -\mskip3mu 13522k^{7}M^{2}N$ $\displaystyle +\mskip3mu 398k^{7}MN^{4}$
$\displaystyle -\mskip3mu 13522k^{7}MN^{2}$ $\displaystyle -\mskip3mu 4714k^{7}M$
$\displaystyle +\mskip3mu 44k^{7}N^{5}$ $\displaystyle -\mskip3mu 2258k^{7}N^{3}$
$\displaystyle -\mskip3mu 4714k^{7}N$ $\displaystyle +\mskip3mu 44k^{6}M^{5}N^{3}$
$\displaystyle +\mskip3mu 52k^{6}M^{5}N$ $\displaystyle +\mskip3mu 88k^{6}M^{4}N^{4}$
$\displaystyle -\mskip3mu 988k^{6}M^{4}N^{2}$ $\displaystyle -\mskip3mu 1390k^{6}M^{4}$
$\displaystyle +\mskip3mu 44k^{6}M^{3}N^{5}$ $\displaystyle -\mskip3mu 3104k^{6}M^{3}N^{3}$
$\displaystyle -\mskip3mu 16230k^{6}M^{3}N$ $\displaystyle -\mskip3mu 988k^{6}M^{2}N^{4}$
$\displaystyle -\mskip3mu 33512k^{6}M^{2}N^{2}$ $\displaystyle -\mskip3mu 9556k^{6}M^{2}$
$\displaystyle +\mskip3mu 52k^{6}MN^{5}$ $\displaystyle -\mskip3mu 16230k^{6}MN^{3}$
$\displaystyle -\mskip3mu 23312k^{6}MN$ $\displaystyle -\mskip3mu 1390k^{6}N^{4}$
$\displaystyle -\mskip3mu 9556k^{6}N^{2}$ $\displaystyle -\mskip3mu 1392k^{6}$
$\displaystyle -\mskip3mu 272k^{5}M^{5}N^{2}$ $\displaystyle -\mskip3mu 316k^{5}M^{5}$
$\displaystyle -\mskip3mu 2040k^{5}M^{4}N^{3}$ $\displaystyle -\mskip3mu 8647k^{5}M^{4}N$
$\displaystyle -\mskip3mu 2040k^{5}M^{3}N^{4}$ $\displaystyle -\mskip3mu 33371k^{5}M^{3}N^{2}$
$\displaystyle -\mskip3mu 9190k^{5}M^{3}$ $\displaystyle -\mskip3mu 272k^{5}M^{2}N^{5}$
$\displaystyle -\mskip3mu 33371k^{5}M^{2}N^{3}$ $\displaystyle -\mskip3mu 40468k^{5}M^{2}N$
$\displaystyle -\mskip3mu 8647k^{5}MN^{4}$ $\displaystyle -\mskip3mu 40468k^{5}MN^{2}$
$\displaystyle -\mskip3mu 5176k^{5}M$ $\displaystyle -\mskip3mu 316k^{5}N^{5}$
$\displaystyle -\mskip3mu 9190k^{5}N^{3}$ $\displaystyle -\mskip3mu 5176k^{5}N$
$\displaystyle -\mskip3mu 340k^{4}M^{5}N^{3}$ $\displaystyle -\mskip3mu 1706k^{4}M^{5}N$
$\displaystyle -\mskip3mu 680k^{4}M^{4}N^{4}$ $\displaystyle -\mskip3mu 14315k^{4}M^{4}N^{2}$
$\displaystyle -\mskip3mu 4272k^{4}M^{4}$ $\displaystyle -\mskip3mu 340k^{4}M^{3}N^{5}$
$\displaystyle -\mskip3mu 25410k^{4}M^{3}N^{3}$ $\displaystyle -\mskip3mu 32439k^{4}M^{3}N$
$\displaystyle -\mskip3mu 14315k^{4}M^{2}N^{4}$ $\displaystyle -\mskip3mu 56622k^{4}M^{2}N^{2}$
$\displaystyle -\mskip3mu 7632k^{4}M^{2}$ $\displaystyle -\mskip3mu 1706k^{4}MN^{5}$
$\displaystyle -\mskip3mu 32439k^{4}MN^{3}$ $\displaystyle -\mskip3mu 15360k^{4}MN$
$\displaystyle -\mskip3mu 4272k^{4}N^{4}$ $\displaystyle -\mskip3mu 7632k^{4}N^{2}$
$\displaystyle -\mskip3mu 2170k^{3}M^{5}N^{2}$ $\displaystyle -\mskip3mu 776k^{3}M^{5}$
$\displaystyle -\mskip3mu 7358k^{3}M^{4}N^{3}$ $\displaystyle -\mskip3mu 12200k^{3}M^{4}N$
$\displaystyle -\mskip3mu 7358k^{3}M^{3}N^{4}$ $\displaystyle -\mskip3mu 34328k^{3}M^{3}N^{2}$
$\displaystyle -\mskip3mu 5576k^{3}M^{3}$ $\displaystyle -\mskip3mu 2170k^{3}M^{2}N^{5}$
$\displaystyle -\mskip3mu 34328k^{3}M^{2}N^{3}$ $\displaystyle -\mskip3mu 17488k^{3}M^{2}N$
$\displaystyle -\mskip3mu 12200k^{3}MN^{4}$ $\displaystyle -\mskip3mu 17488k^{3}MN^{2}$
$\displaystyle -\mskip3mu 776k^{3}N^{5}$ $\displaystyle -\mskip3mu 5576k^{3}N^{3}$
$\displaystyle -\mskip3mu 528k^{2}M^{5}N^{3}$ $\displaystyle -\mskip3mu 1716k^{2}M^{5}N$
$\displaystyle -\mskip3mu 1056k^{2}M^{4}N^{4}$ $\displaystyle -\mskip3mu 8708k^{2}M^{4}N^{2}$
$\displaystyle -\mskip3mu 2016k^{2}M^{4}$ $\displaystyle -\mskip3mu 528k^{2}M^{3}N^{5}$
$\displaystyle -\mskip3mu 13984k^{2}M^{3}N^{3}$ $\displaystyle -\mskip3mu 9284k^{2}M^{3}N$
$\displaystyle -\mskip3mu 8708k^{2}M^{2}N^{4}$ $\displaystyle -\mskip3mu 14536k^{2}M^{2}N^{2}$
$\displaystyle -\mskip3mu 1716k^{2}MN^{5}$ $\displaystyle -\mskip3mu 9284k^{2}MN^{3}$
$\displaystyle -\mskip3mu 2016k^{2}N^{4}$ $\displaystyle -\mskip3mu 600kM^{5}N^{2}$
$\displaystyle -\mskip3mu 288kM^{5}$ $\displaystyle -\mskip3mu 1800kM^{4}N^{3}$
$\displaystyle -\mskip3mu 2160kM^{4}N$ $\displaystyle -\mskip3mu 1800kM^{3}N^{4}$
$\displaystyle -\mskip3mu 5040kM^{3}N^{2}$ $\displaystyle -\mskip3mu 600kM^{2}N^{5}$
$\displaystyle -\mskip3mu 5040kM^{2}N^{3}$ $\displaystyle -\mskip3mu 2160kMN^{4}$
$\displaystyle -\mskip3mu 288kN^{5}$ $\displaystyle -\mskip3mu 144M^{5}N$
$\displaystyle -\mskip3mu 576M^{4}N^{2}$ $\displaystyle -\mskip3mu 864M^{3}N^{3}$
$\displaystyle -\mskip3mu 576M^{2}N^{4}$ $\displaystyle -\mskip3mu 144MN^{5}\bigr)\,,$\allowbreak\hskip
1.15em plus 0.3em minus 0.2em\relax
$\displaystyle c_{27} = \frac{36\,\sfac\,b_1^{2}\,(k^{2} - 4)(k + N)(3k + 2M + 2N)(k + M +
N)^{2}}{M^{2}k^{3}(k + 2M)^{2}(k + M)\,D(k, N, M)}$ $\displaystyle \bigl(2k^{3}$ $\displaystyle +\mskip3mu
5k^{2}M$
$\displaystyle +\mskip3mu 5k^{2}N$ $\displaystyle +\mskip3mu 8kMN$ $\displaystyle +\mskip3mu 6k$
$\displaystyle +\mskip3mu 3M$ $\displaystyle +\mskip3mu 3N\bigr)$ $\displaystyle \bigl(8k^{6}MN$
$\displaystyle +\mskip3mu 8k^{6}$ $\displaystyle +\mskip3mu 10k^{5}M^{2}N$
$\displaystyle +\mskip3mu 10k^{5}MN^{2}$ $\displaystyle +\mskip3mu 14k^{5}M$
$\displaystyle +\mskip3mu 14k^{5}N$ $\displaystyle +\mskip3mu 3k^{4}M^{3}N$
$\displaystyle +\mskip3mu 8k^{4}M^{2}N^{2}$ $\displaystyle +\mskip3mu 8k^{4}M^{2}$
$\displaystyle +\mskip3mu 3k^{4}MN^{3}$ $\displaystyle -\mskip3mu 40k^{4}MN$
$\displaystyle +\mskip3mu 8k^{4}N^{2}$ $\displaystyle -\mskip3mu 58k^{4}$
$\displaystyle +\mskip3mu k^{3}M^{3}N^{2}$ $\displaystyle +\mskip3mu 2k^{3}M^{3}$
$\displaystyle +\mskip3mu k^{3}M^{2}N^{3}$ $\displaystyle -\mskip3mu 65k^{3}M^{2}N$
$\displaystyle -\mskip3mu 65k^{3}MN^{2}$ $\displaystyle -\mskip3mu 148k^{3}M$
$\displaystyle +\mskip3mu 2k^{3}N^{3}$ $\displaystyle -\mskip3mu 148k^{3}N$
$\displaystyle -\mskip3mu 21k^{2}M^{3}N$ $\displaystyle -\mskip3mu 46k^{2}M^{2}N^{2}$
$\displaystyle -\mskip3mu 126k^{2}M^{2}$ $\displaystyle -\mskip3mu 21k^{2}MN^{3}$
$\displaystyle -\mskip3mu 256k^{2}MN$ $\displaystyle -\mskip3mu 126k^{2}N^{2}$
$\displaystyle -\mskip3mu 3kM^{3}N^{2}$ $\displaystyle -\mskip3mu 36kM^{3}$
$\displaystyle -\mskip3mu 3kM^{2}N^{3}$ $\displaystyle -\mskip3mu 135kM^{2}N$
$\displaystyle -\mskip3mu 135kMN^{2}$ $\displaystyle -\mskip3mu 36kN^{3}$
$\displaystyle -\mskip3mu 18M^{3}N$ $\displaystyle -\mskip3mu 36M^{2}N^{2}$
$\displaystyle -\mskip3mu 18MN^{3}\bigr)\,,$\allowbreak\hskip 1.15em plus 0.3em minus 0.2em\relax
$\displaystyle c_{28} = -\frac{108\,\sfac\,b_1^{2}\,(k^{2} - 1)(k^{2} - 4)(k + N)(3k + 2M + 2N)(2k + M +
N)(k + M + N)^{2}}{M^{2}k^{3}(k + 2M)^{2}(k + M)\,D(k, N, M)}$ $\displaystyle \bigl(8k^{6}MN$
$\displaystyle +\mskip3mu 8k^{6}$ $\displaystyle +\mskip3mu 10k^{5}M^{2}N$
$\displaystyle +\mskip3mu 10k^{5}MN^{2}$ $\displaystyle +\mskip3mu 14k^{5}M$
$\displaystyle +\mskip3mu 14k^{5}N$ $\displaystyle +\mskip3mu 3k^{4}M^{3}N$
$\displaystyle +\mskip3mu 8k^{4}M^{2}N^{2}$ $\displaystyle +\mskip3mu 8k^{4}M^{2}$
$\displaystyle +\mskip3mu 3k^{4}MN^{3}$ $\displaystyle -\mskip3mu 40k^{4}MN$
$\displaystyle +\mskip3mu 8k^{4}N^{2}$ $\displaystyle -\mskip3mu 58k^{4}$
$\displaystyle +\mskip3mu k^{3}M^{3}N^{2}$ $\displaystyle +\mskip3mu 2k^{3}M^{3}$
$\displaystyle +\mskip3mu k^{3}M^{2}N^{3}$ $\displaystyle -\mskip3mu 65k^{3}M^{2}N$
$\displaystyle -\mskip3mu 65k^{3}MN^{2}$ $\displaystyle -\mskip3mu 148k^{3}M$
$\displaystyle +\mskip3mu 2k^{3}N^{3}$ $\displaystyle -\mskip3mu 148k^{3}N$
$\displaystyle -\mskip3mu 21k^{2}M^{3}N$ $\displaystyle -\mskip3mu 46k^{2}M^{2}N^{2}$
$\displaystyle -\mskip3mu 126k^{2}M^{2}$ $\displaystyle -\mskip3mu 21k^{2}MN^{3}$
$\displaystyle -\mskip3mu 256k^{2}MN$ $\displaystyle -\mskip3mu 126k^{2}N^{2}$
$\displaystyle -\mskip3mu 3kM^{3}N^{2}$ $\displaystyle -\mskip3mu 36kM^{3}$
$\displaystyle -\mskip3mu 3kM^{2}N^{3}$ $\displaystyle -\mskip3mu 135kM^{2}N$
$\displaystyle -\mskip3mu 135kMN^{2}$ $\displaystyle -\mskip3mu 36kN^{3}$
$\displaystyle -\mskip3mu 18M^{3}N$ $\displaystyle -\mskip3mu 36M^{2}N^{2}$
$\displaystyle -\mskip3mu 18MN^{3}\bigr)\,,$\allowbreak\hskip 1.15em plus 0.3em minus 0.2em\relax
$\displaystyle c_{29} = \frac{108\,\sfac\,b_1^{2}\,(k^{2} - 1)(k^{2} - 4)(k + N)(3k + 2M + 2N)(2k + M + N)(k
+ M + N)^{2}}{M^{2}k^{3}(k + 2M)^{2}(k + M)\,D(k, N, M)}$ $\displaystyle \bigl(8k^{6}MN$
$\displaystyle +\mskip3mu 8k^{6}$ $\displaystyle +\mskip3mu 10k^{5}M^{2}N$
$\displaystyle +\mskip3mu 10k^{5}MN^{2}$ $\displaystyle +\mskip3mu 14k^{5}M$
$\displaystyle +\mskip3mu 14k^{5}N$ $\displaystyle +\mskip3mu 3k^{4}M^{3}N$
$\displaystyle +\mskip3mu 8k^{4}M^{2}N^{2}$ $\displaystyle +\mskip3mu 8k^{4}M^{2}$
$\displaystyle +\mskip3mu 3k^{4}MN^{3}$ $\displaystyle -\mskip3mu 40k^{4}MN$
$\displaystyle +\mskip3mu 8k^{4}N^{2}$ $\displaystyle -\mskip3mu 58k^{4}$
$\displaystyle +\mskip3mu k^{3}M^{3}N^{2}$ $\displaystyle +\mskip3mu 2k^{3}M^{3}$
$\displaystyle +\mskip3mu k^{3}M^{2}N^{3}$ $\displaystyle -\mskip3mu 65k^{3}M^{2}N$
$\displaystyle -\mskip3mu 65k^{3}MN^{2}$ $\displaystyle -\mskip3mu 148k^{3}M$
$\displaystyle +\mskip3mu 2k^{3}N^{3}$ $\displaystyle -\mskip3mu 148k^{3}N$
$\displaystyle -\mskip3mu 21k^{2}M^{3}N$ $\displaystyle -\mskip3mu 46k^{2}M^{2}N^{2}$
$\displaystyle -\mskip3mu 126k^{2}M^{2}$ $\displaystyle -\mskip3mu 21k^{2}MN^{3}$
$\displaystyle -\mskip3mu 256k^{2}MN$ $\displaystyle -\mskip3mu 126k^{2}N^{2}$
$\displaystyle -\mskip3mu 3kM^{3}N^{2}$ $\displaystyle -\mskip3mu 36kM^{3}$
$\displaystyle -\mskip3mu 3kM^{2}N^{3}$ $\displaystyle -\mskip3mu 135kM^{2}N$
$\displaystyle -\mskip3mu 135kMN^{2}$ $\displaystyle -\mskip3mu 36kN^{3}$
$\displaystyle -\mskip3mu 18M^{3}N$ $\displaystyle -\mskip3mu 36M^{2}N^{2}$
$\displaystyle -\mskip3mu 18MN^{3}\bigr)\,,$\allowbreak\hskip 1.15em plus 0.3em minus 0.2em\relax
$\displaystyle c_{30} = \frac{36\,b_1^{2}\,(k^{2} - 4)(k + N)(3k + 2M + 2N)(k + M + N)^{2}}{M^{2}k^{3}(k +
2M)^{2}(k + M)\,D(k, N, M)}$ $\displaystyle \bigl(16k^{9}$ $\displaystyle +\mskip3mu 4k^{8}M^{2}N$
$\displaystyle +\mskip3mu 68k^{8}M$ $\displaystyle +\mskip3mu 64k^{8}N$
$\displaystyle +\mskip3mu 14k^{7}M^{2}N^{2}$ $\displaystyle +\mskip3mu 86k^{7}M^{2}$
$\displaystyle +\mskip3mu 240k^{7}MN$ $\displaystyle +\mskip3mu 84k^{7}N^{2}$
$\displaystyle -\mskip3mu 68k^{7}$ $\displaystyle -\mskip3mu k^{6}M^{4}N$
$\displaystyle -\mskip3mu k^{6}M^{3}N^{2}$ $\displaystyle +\mskip3mu 44k^{6}M^{3}$
$\displaystyle +\mskip3mu 14k^{6}M^{2}N^{3}$ $\displaystyle +\mskip3mu 126k^{6}M^{2}N$
$\displaystyle +\mskip3mu 280k^{6}MN^{2}$ $\displaystyle -\mskip3mu 478k^{6}M$
$\displaystyle +\mskip3mu 44k^{6}N^{3}$ $\displaystyle -\mskip3mu 246k^{6}N$
$\displaystyle -\mskip3mu 3k^{5}M^{4}N^{2}$ $\displaystyle +\mskip3mu 10k^{5}M^{4}$
$\displaystyle -\mskip3mu 3k^{5}M^{3}N^{3}$ $\displaystyle -\mskip3mu 33k^{5}M^{3}N$
$\displaystyle +\mskip3mu 4k^{5}M^{2}N^{4}$ $\displaystyle -\mskip3mu 66k^{5}M^{2}N^{2}$
$\displaystyle -\mskip3mu 902k^{5}M^{2}$ $\displaystyle +\mskip3mu 133k^{5}MN^{3}$
$\displaystyle -\mskip3mu 1788k^{5}MN$ $\displaystyle +\mskip3mu 8k^{5}N^{4}$
$\displaystyle -\mskip3mu 310k^{5}N^{2}$ $\displaystyle -\mskip3mu 348k^{5}$
$\displaystyle -\mskip3mu 2k^{4}M^{4}N^{3}$ $\displaystyle -\mskip3mu 16k^{4}M^{4}N$
$\displaystyle -\mskip3mu 2k^{4}M^{3}N^{4}$ $\displaystyle -\mskip3mu 154k^{4}M^{3}N^{2}$
$\displaystyle -\mskip3mu 666k^{4}M^{3}$ $\displaystyle -\mskip3mu 143k^{4}M^{2}N^{3}$
$\displaystyle -\mskip3mu 2754k^{4}M^{2}N$ $\displaystyle +\mskip3mu 23k^{4}MN^{4}$
$\displaystyle -\mskip3mu 2234k^{4}MN^{2}$ $\displaystyle -\mskip3mu 1062k^{4}M$
$\displaystyle -\mskip3mu 162k^{4}N^{3}$ $\displaystyle -\mskip3mu 1062k^{4}N$
$\displaystyle -\mskip3mu 24k^{3}M^{4}N^{2}$ $\displaystyle -\mskip3mu 174k^{3}M^{4}$
$\displaystyle -\mskip3mu 61k^{3}M^{3}N^{3}$ $\displaystyle -\mskip3mu 1566k^{3}M^{3}N$
$\displaystyle -\mskip3mu 45k^{3}M^{2}N^{4}$ $\displaystyle -\mskip3mu 2572k^{3}M^{2}N^{2}$
$\displaystyle -\mskip3mu 1200k^{3}M^{2}$ $\displaystyle -\mskip3mu 1170k^{3}MN^{3}$
$\displaystyle -\mskip3mu 2424k^{3}MN$ $\displaystyle -\mskip3mu 30k^{3}N^{4}$
$\displaystyle -\mskip3mu 1200k^{3}N^{2}$ $\displaystyle +\mskip3mu 6k^{2}M^{4}N^{3}$
$\displaystyle -\mskip3mu 297k^{2}M^{4}N$ $\displaystyle +\mskip3mu 6k^{2}M^{3}N^{4}$
$\displaystyle -\mskip3mu 957k^{2}M^{3}N^{2}$ $\displaystyle -\mskip3mu 594k^{2}M^{3}$
$\displaystyle -\mskip3mu 885k^{2}M^{2}N^{3}$ $\displaystyle -\mskip3mu 1956k^{2}M^{2}N$
$\displaystyle -\mskip3mu 225k^{2}MN^{4}$ $\displaystyle -\mskip3mu 1956k^{2}MN^{2}$
$\displaystyle -\mskip3mu 594k^{2}N^{3}$ $\displaystyle -\mskip3mu 81kM^{4}N^{2}$
$\displaystyle -\mskip3mu 108kM^{4}$ $\displaystyle -\mskip3mu 162kM^{3}N^{3}$
$\displaystyle -\mskip3mu 621kM^{3}N$ $\displaystyle -\mskip3mu 81kM^{2}N^{4}$
$\displaystyle -\mskip3mu 1026kM^{2}N^{2}$ $\displaystyle -\mskip3mu 621kMN^{3}$
$\displaystyle -\mskip3mu 108kN^{4}$ $\displaystyle -\mskip3mu 54M^{4}N$
$\displaystyle -\mskip3mu 162M^{3}N^{2}$ $\displaystyle -\mskip3mu 162M^{2}N^{3}$
$\displaystyle -\mskip3mu 54MN^{4}\bigr)\,,$\allowbreak\hskip 1.15em plus 0.3em minus 0.2em\relax
$\displaystyle c_{31} = -\frac{108\,b_1^{2}\,(k^{2} - 1)(k^{2} - 4)(k + N)(3k + 2M + 2N)(2k + M + N)(k + M +
N)^{2}}{M^{2}k^{3}(k + 2M)^{2}(k + M)\,D(k, N, M)}$ $\displaystyle \bigl(8k^{6}MN$ $\displaystyle +\mskip3mu
8k^{6}$
$\displaystyle +\mskip3mu 10k^{5}M^{2}N$ $\displaystyle +\mskip3mu 10k^{5}MN^{2}$
$\displaystyle +\mskip3mu 14k^{5}M$ $\displaystyle +\mskip3mu 14k^{5}N$
$\displaystyle +\mskip3mu 3k^{4}M^{3}N$ $\displaystyle +\mskip3mu 8k^{4}M^{2}N^{2}$
$\displaystyle +\mskip3mu 8k^{4}M^{2}$ $\displaystyle +\mskip3mu 3k^{4}MN^{3}$
$\displaystyle -\mskip3mu 40k^{4}MN$ $\displaystyle +\mskip3mu 8k^{4}N^{2}$
$\displaystyle -\mskip3mu 58k^{4}$ $\displaystyle +\mskip3mu k^{3}M^{3}N^{2}$
$\displaystyle +\mskip3mu 2k^{3}M^{3}$ $\displaystyle +\mskip3mu k^{3}M^{2}N^{3}$
$\displaystyle -\mskip3mu 65k^{3}M^{2}N$ $\displaystyle -\mskip3mu 65k^{3}MN^{2}$
$\displaystyle -\mskip3mu 148k^{3}M$ $\displaystyle +\mskip3mu 2k^{3}N^{3}$
$\displaystyle -\mskip3mu 148k^{3}N$ $\displaystyle -\mskip3mu 21k^{2}M^{3}N$
$\displaystyle -\mskip3mu 46k^{2}M^{2}N^{2}$ $\displaystyle -\mskip3mu 126k^{2}M^{2}$
$\displaystyle -\mskip3mu 21k^{2}MN^{3}$ $\displaystyle -\mskip3mu 256k^{2}MN$
$\displaystyle -\mskip3mu 126k^{2}N^{2}$ $\displaystyle -\mskip3mu 3kM^{3}N^{2}$
$\displaystyle -\mskip3mu 36kM^{3}$ $\displaystyle -\mskip3mu 3kM^{2}N^{3}$
$\displaystyle -\mskip3mu 135kM^{2}N$ $\displaystyle -\mskip3mu 135kMN^{2}$
$\displaystyle -\mskip3mu 36kN^{3}$ $\displaystyle -\mskip3mu 18M^{3}N$
$\displaystyle -\mskip3mu 36M^{2}N^{2}$ $\displaystyle -\mskip3mu 18MN^{3}\bigr)\,,$\allowbreak\hskip 1.15em
plus 0.3em minus 0.2em\relax
$\displaystyle c_{32} = \frac{108\,b_1^{2}\,(k^{2} - 1)(k^{2} - 4)(k + N)(3k + 2M + 2N)(2k + M + N)(k + M +
N)^{2}}{M^{2}k^{3}(k + 2M)^{2}(k + M)\,D(k, N, M)}$ $\displaystyle \bigl(8k^{6}MN$ $\displaystyle +\mskip3mu
8k^{6}$
$\displaystyle +\mskip3mu 10k^{5}M^{2}N$ $\displaystyle +\mskip3mu 10k^{5}MN^{2}$
$\displaystyle +\mskip3mu 14k^{5}M$ $\displaystyle +\mskip3mu 14k^{5}N$
$\displaystyle +\mskip3mu 3k^{4}M^{3}N$ $\displaystyle +\mskip3mu 8k^{4}M^{2}N^{2}$
$\displaystyle +\mskip3mu 8k^{4}M^{2}$ $\displaystyle +\mskip3mu 3k^{4}MN^{3}$
$\displaystyle -\mskip3mu 40k^{4}MN$ $\displaystyle +\mskip3mu 8k^{4}N^{2}$
$\displaystyle -\mskip3mu 58k^{4}$ $\displaystyle +\mskip3mu k^{3}M^{3}N^{2}$
$\displaystyle +\mskip3mu 2k^{3}M^{3}$ $\displaystyle +\mskip3mu k^{3}M^{2}N^{3}$
$\displaystyle -\mskip3mu 65k^{3}M^{2}N$ $\displaystyle -\mskip3mu 65k^{3}MN^{2}$
$\displaystyle -\mskip3mu 148k^{3}M$ $\displaystyle +\mskip3mu 2k^{3}N^{3}$
$\displaystyle -\mskip3mu 148k^{3}N$ $\displaystyle -\mskip3mu 21k^{2}M^{3}N$
$\displaystyle -\mskip3mu 46k^{2}M^{2}N^{2}$ $\displaystyle -\mskip3mu 126k^{2}M^{2}$
$\displaystyle -\mskip3mu 21k^{2}MN^{3}$ $\displaystyle -\mskip3mu 256k^{2}MN$
$\displaystyle -\mskip3mu 126k^{2}N^{2}$ $\displaystyle -\mskip3mu 3kM^{3}N^{2}$
$\displaystyle -\mskip3mu 36kM^{3}$ $\displaystyle -\mskip3mu 3kM^{2}N^{3}$
$\displaystyle -\mskip3mu 135kM^{2}N$ $\displaystyle -\mskip3mu 135kMN^{2}$
$\displaystyle -\mskip3mu 36kN^{3}$ $\displaystyle -\mskip3mu 18M^{3}N$
$\displaystyle -\mskip3mu 36M^{2}N^{2}$ $\displaystyle -\mskip3mu 18MN^{3}\bigr)\,,$\allowbreak\hskip 1.15em
plus 0.3em minus 0.2em\relax
$\displaystyle c_{33} = -\frac{36\,b_1^{2}\,(k^{2} - 4)(k + N)(3k + 2M + 2N)(k + M + N)^{2}}{M^{2}k^{3}(k +
2M)^{2}(k + M)\,D(k, N, M)}$ $\displaystyle \bigl(16k^{9}$ $\displaystyle +\mskip3mu 4k^{8}MN^{2}$
$\displaystyle +\mskip3mu 64k^{8}M$ $\displaystyle +\mskip3mu 68k^{8}N$
$\displaystyle +\mskip3mu 14k^{7}M^{2}N^{2}$ $\displaystyle +\mskip3mu 84k^{7}M^{2}$
$\displaystyle +\mskip3mu 240k^{7}MN$ $\displaystyle +\mskip3mu 86k^{7}N^{2}$
$\displaystyle -\mskip3mu 68k^{7}$ $\displaystyle +\mskip3mu 14k^{6}M^{3}N^{2}$
$\displaystyle +\mskip3mu 44k^{6}M^{3}$ $\displaystyle -\mskip3mu k^{6}M^{2}N^{3}$
$\displaystyle +\mskip3mu 280k^{6}M^{2}N$ $\displaystyle -\mskip3mu k^{6}MN^{4}$
$\displaystyle +\mskip3mu 126k^{6}MN^{2}$ $\displaystyle -\mskip3mu 246k^{6}M$
$\displaystyle +\mskip3mu 44k^{6}N^{3}$ $\displaystyle -\mskip3mu 478k^{6}N$
$\displaystyle +\mskip3mu 4k^{5}M^{4}N^{2}$ $\displaystyle +\mskip3mu 8k^{5}M^{4}$
$\displaystyle -\mskip3mu 3k^{5}M^{3}N^{3}$ $\displaystyle +\mskip3mu 133k^{5}M^{3}N$
$\displaystyle -\mskip3mu 3k^{5}M^{2}N^{4}$ $\displaystyle -\mskip3mu 66k^{5}M^{2}N^{2}$
$\displaystyle -\mskip3mu 310k^{5}M^{2}$ $\displaystyle -\mskip3mu 33k^{5}MN^{3}$
$\displaystyle -\mskip3mu 1788k^{5}MN$ $\displaystyle +\mskip3mu 10k^{5}N^{4}$
$\displaystyle -\mskip3mu 902k^{5}N^{2}$ $\displaystyle -\mskip3mu 348k^{5}$
$\displaystyle -\mskip3mu 2k^{4}M^{4}N^{3}$ $\displaystyle +\mskip3mu 23k^{4}M^{4}N$
$\displaystyle -\mskip3mu 2k^{4}M^{3}N^{4}$ $\displaystyle -\mskip3mu 143k^{4}M^{3}N^{2}$
$\displaystyle -\mskip3mu 162k^{4}M^{3}$ $\displaystyle -\mskip3mu 154k^{4}M^{2}N^{3}$
$\displaystyle -\mskip3mu 2234k^{4}M^{2}N$ $\displaystyle -\mskip3mu 16k^{4}MN^{4}$
$\displaystyle -\mskip3mu 2754k^{4}MN^{2}$ $\displaystyle -\mskip3mu 1062k^{4}M$
$\displaystyle -\mskip3mu 666k^{4}N^{3}$ $\displaystyle -\mskip3mu 1062k^{4}N$
$\displaystyle -\mskip3mu 45k^{3}M^{4}N^{2}$ $\displaystyle -\mskip3mu 30k^{3}M^{4}$
$\displaystyle -\mskip3mu 61k^{3}M^{3}N^{3}$ $\displaystyle -\mskip3mu 1170k^{3}M^{3}N$
$\displaystyle -\mskip3mu 24k^{3}M^{2}N^{4}$ $\displaystyle -\mskip3mu 2572k^{3}M^{2}N^{2}$
$\displaystyle -\mskip3mu 1200k^{3}M^{2}$ $\displaystyle -\mskip3mu 1566k^{3}MN^{3}$
$\displaystyle -\mskip3mu 2424k^{3}MN$ $\displaystyle -\mskip3mu 174k^{3}N^{4}$
$\displaystyle -\mskip3mu 1200k^{3}N^{2}$ $\displaystyle +\mskip3mu 6k^{2}M^{4}N^{3}$
$\displaystyle -\mskip3mu 225k^{2}M^{4}N$ $\displaystyle +\mskip3mu 6k^{2}M^{3}N^{4}$
$\displaystyle -\mskip3mu 885k^{2}M^{3}N^{2}$ $\displaystyle -\mskip3mu 594k^{2}M^{3}$
$\displaystyle -\mskip3mu 957k^{2}M^{2}N^{3}$ $\displaystyle -\mskip3mu 1956k^{2}M^{2}N$
$\displaystyle -\mskip3mu 297k^{2}MN^{4}$ $\displaystyle -\mskip3mu 1956k^{2}MN^{2}$
$\displaystyle -\mskip3mu 594k^{2}N^{3}$ $\displaystyle -\mskip3mu 81kM^{4}N^{2}$
$\displaystyle -\mskip3mu 108kM^{4}$ $\displaystyle -\mskip3mu 162kM^{3}N^{3}$
$\displaystyle -\mskip3mu 621kM^{3}N$ $\displaystyle -\mskip3mu 81kM^{2}N^{4}$
$\displaystyle -\mskip3mu 1026kM^{2}N^{2}$ $\displaystyle -\mskip3mu 621kMN^{3}$
$\displaystyle -\mskip3mu 108kN^{4}$ $\displaystyle -\mskip3mu 54M^{4}N$
$\displaystyle -\mskip3mu 162M^{3}N^{2}$ $\displaystyle -\mskip3mu 162M^{2}N^{3}$
$\displaystyle -\mskip3mu 54MN^{4}\bigr)\,,$\allowbreak\hskip 1.15em plus 0.3em minus 0.2em\relax
$\displaystyle c_{34} = \frac{108\,b_1^{2}\,(k^{2} - 1)(k^{2} - 4)(k + N)(3k + 2M + 2N)(2k + M + N)(k + M +
N)^{2}}{M^{2}k^{3}(k + 2M)^{2}(k + M)\,D(k, N, M)}$ $\displaystyle \bigl(8k^{6}MN$ $\displaystyle +\mskip3mu
8k^{6}$
$\displaystyle +\mskip3mu 10k^{5}M^{2}N$ $\displaystyle +\mskip3mu 10k^{5}MN^{2}$
$\displaystyle +\mskip3mu 14k^{5}M$ $\displaystyle +\mskip3mu 14k^{5}N$
$\displaystyle +\mskip3mu 3k^{4}M^{3}N$ $\displaystyle +\mskip3mu 8k^{4}M^{2}N^{2}$
$\displaystyle +\mskip3mu 8k^{4}M^{2}$ $\displaystyle +\mskip3mu 3k^{4}MN^{3}$
$\displaystyle -\mskip3mu 40k^{4}MN$ $\displaystyle +\mskip3mu 8k^{4}N^{2}$
$\displaystyle -\mskip3mu 58k^{4}$ $\displaystyle +\mskip3mu k^{3}M^{3}N^{2}$
$\displaystyle +\mskip3mu 2k^{3}M^{3}$ $\displaystyle +\mskip3mu k^{3}M^{2}N^{3}$
$\displaystyle -\mskip3mu 65k^{3}M^{2}N$ $\displaystyle -\mskip3mu 65k^{3}MN^{2}$
$\displaystyle -\mskip3mu 148k^{3}M$ $\displaystyle +\mskip3mu 2k^{3}N^{3}$
$\displaystyle -\mskip3mu 148k^{3}N$ $\displaystyle -\mskip3mu 21k^{2}M^{3}N$
$\displaystyle -\mskip3mu 46k^{2}M^{2}N^{2}$ $\displaystyle -\mskip3mu 126k^{2}M^{2}$
$\displaystyle -\mskip3mu 21k^{2}MN^{3}$ $\displaystyle -\mskip3mu 256k^{2}MN$
$\displaystyle -\mskip3mu 126k^{2}N^{2}$ $\displaystyle -\mskip3mu 3kM^{3}N^{2}$
$\displaystyle -\mskip3mu 36kM^{3}$ $\displaystyle -\mskip3mu 3kM^{2}N^{3}$
$\displaystyle -\mskip3mu 135kM^{2}N$ $\displaystyle -\mskip3mu 135kMN^{2}$
$\displaystyle -\mskip3mu 36kN^{3}$ $\displaystyle -\mskip3mu 18M^{3}N$
$\displaystyle -\mskip3mu 36M^{2}N^{2}$ $\displaystyle -\mskip3mu 18MN^{3}\bigr)\,,$\allowbreak\hskip 1.15em
plus 0.3em minus 0.2em\relax
$\displaystyle c_{35} = -\frac{108\,b_1^{2}\,(k^{2} - 1)(k^{2} - 4)(k + N)(3k + 2M + 2N)(2k + M + N)(k + M +
N)^{2}}{M^{2}k^{3}(k + 2M)^{2}(k + M)\,D(k, N, M)}$ $\displaystyle \bigl(8k^{6}MN$ $\displaystyle +\mskip3mu
8k^{6}$
$\displaystyle +\mskip3mu 10k^{5}M^{2}N$ $\displaystyle +\mskip3mu 10k^{5}MN^{2}$
$\displaystyle +\mskip3mu 14k^{5}M$ $\displaystyle +\mskip3mu 14k^{5}N$
$\displaystyle +\mskip3mu 3k^{4}M^{3}N$ $\displaystyle +\mskip3mu 8k^{4}M^{2}N^{2}$
$\displaystyle +\mskip3mu 8k^{4}M^{2}$ $\displaystyle +\mskip3mu 3k^{4}MN^{3}$
$\displaystyle -\mskip3mu 40k^{4}MN$ $\displaystyle +\mskip3mu 8k^{4}N^{2}$
$\displaystyle -\mskip3mu 58k^{4}$ $\displaystyle +\mskip3mu k^{3}M^{3}N^{2}$
$\displaystyle +\mskip3mu 2k^{3}M^{3}$ $\displaystyle +\mskip3mu k^{3}M^{2}N^{3}$
$\displaystyle -\mskip3mu 65k^{3}M^{2}N$ $\displaystyle -\mskip3mu 65k^{3}MN^{2}$
$\displaystyle -\mskip3mu 148k^{3}M$ $\displaystyle +\mskip3mu 2k^{3}N^{3}$
$\displaystyle -\mskip3mu 148k^{3}N$ $\displaystyle -\mskip3mu 21k^{2}M^{3}N$
$\displaystyle -\mskip3mu 46k^{2}M^{2}N^{2}$ $\displaystyle -\mskip3mu 126k^{2}M^{2}$
$\displaystyle -\mskip3mu 21k^{2}MN^{3}$ $\displaystyle -\mskip3mu 256k^{2}MN$
$\displaystyle -\mskip3mu 126k^{2}N^{2}$ $\displaystyle -\mskip3mu 3kM^{3}N^{2}$
$\displaystyle -\mskip3mu 36kM^{3}$ $\displaystyle -\mskip3mu 3kM^{2}N^{3}$
$\displaystyle -\mskip3mu 135kM^{2}N$ $\displaystyle -\mskip3mu 135kMN^{2}$
$\displaystyle -\mskip3mu 36kN^{3}$ $\displaystyle -\mskip3mu 18M^{3}N$
$\displaystyle -\mskip3mu 36M^{2}N^{2}$ $\displaystyle -\mskip3mu 18MN^{3}\bigr)\,,$\allowbreak\hskip 1.15em
plus 0.3em minus 0.2em\relax
$\displaystyle c_{36} = \frac{18\,b_1^{2}\,(k^{2} - 1)(k^{2} - 4)(k + N)(3k + 2M + 2N)(2k + M + N)(k + M +
N)^{2}}{M^{2}k^{2}(k + 2M)^{2}(k + M)\,D(k, N, M)}$ $\displaystyle \bigl(8k^{6}MN$ $\displaystyle +\mskip3mu
8k^{6}$
$\displaystyle +\mskip3mu 10k^{5}M^{2}N$ $\displaystyle +\mskip3mu 10k^{5}MN^{2}$
$\displaystyle +\mskip3mu 14k^{5}M$ $\displaystyle +\mskip3mu 14k^{5}N$
$\displaystyle +\mskip3mu 3k^{4}M^{3}N$ $\displaystyle +\mskip3mu 8k^{4}M^{2}N^{2}$
$\displaystyle +\mskip3mu 8k^{4}M^{2}$ $\displaystyle +\mskip3mu 3k^{4}MN^{3}$
$\displaystyle -\mskip3mu 40k^{4}MN$ $\displaystyle +\mskip3mu 8k^{4}N^{2}$
$\displaystyle -\mskip3mu 58k^{4}$ $\displaystyle +\mskip3mu k^{3}M^{3}N^{2}$
$\displaystyle +\mskip3mu 2k^{3}M^{3}$ $\displaystyle +\mskip3mu k^{3}M^{2}N^{3}$
$\displaystyle -\mskip3mu 65k^{3}M^{2}N$ $\displaystyle -\mskip3mu 65k^{3}MN^{2}$
$\displaystyle -\mskip3mu 148k^{3}M$ $\displaystyle +\mskip3mu 2k^{3}N^{3}$
$\displaystyle -\mskip3mu 148k^{3}N$ $\displaystyle -\mskip3mu 21k^{2}M^{3}N$
$\displaystyle -\mskip3mu 46k^{2}M^{2}N^{2}$ $\displaystyle -\mskip3mu 126k^{2}M^{2}$
$\displaystyle -\mskip3mu 21k^{2}MN^{3}$ $\displaystyle -\mskip3mu 256k^{2}MN$
$\displaystyle -\mskip3mu 126k^{2}N^{2}$ $\displaystyle -\mskip3mu 3kM^{3}N^{2}$
$\displaystyle -\mskip3mu 36kM^{3}$ $\displaystyle -\mskip3mu 3kM^{2}N^{3}$
$\displaystyle -\mskip3mu 135kM^{2}N$ $\displaystyle -\mskip3mu 135kMN^{2}$
$\displaystyle -\mskip3mu 36kN^{3}$ $\displaystyle -\mskip3mu 18M^{3}N$
$\displaystyle -\mskip3mu 36M^{2}N^{2}$ $\displaystyle -\mskip3mu 18MN^{3}\bigr)\,,$\allowbreak\hskip 1.15em
plus 0.3em minus 0.2em\relax
$\displaystyle c_{37} = -\frac{72\,b_1^{2}\,(k^{2} - 1)(k^{2} - 4)(k + N)(3k + 2M + 2N)(2k + M + N)(k + M +
N)^{2}}{M^{2}k^{2}(k + 2M)^{2}(k + M)\,D(k, N, M)}$ $\displaystyle \bigl(8k^{6}MN$ $\displaystyle +\mskip3mu
8k^{6}$
$\displaystyle +\mskip3mu 10k^{5}M^{2}N$ $\displaystyle +\mskip3mu 10k^{5}MN^{2}$
$\displaystyle +\mskip3mu 14k^{5}M$ $\displaystyle +\mskip3mu 14k^{5}N$
$\displaystyle +\mskip3mu 3k^{4}M^{3}N$ $\displaystyle +\mskip3mu 8k^{4}M^{2}N^{2}$
$\displaystyle +\mskip3mu 8k^{4}M^{2}$ $\displaystyle +\mskip3mu 3k^{4}MN^{3}$
$\displaystyle -\mskip3mu 40k^{4}MN$ $\displaystyle +\mskip3mu 8k^{4}N^{2}$
$\displaystyle -\mskip3mu 58k^{4}$ $\displaystyle +\mskip3mu k^{3}M^{3}N^{2}$
$\displaystyle +\mskip3mu 2k^{3}M^{3}$ $\displaystyle +\mskip3mu k^{3}M^{2}N^{3}$
$\displaystyle -\mskip3mu 65k^{3}M^{2}N$ $\displaystyle -\mskip3mu 65k^{3}MN^{2}$
$\displaystyle -\mskip3mu 148k^{3}M$ $\displaystyle +\mskip3mu 2k^{3}N^{3}$
$\displaystyle -\mskip3mu 148k^{3}N$ $\displaystyle -\mskip3mu 21k^{2}M^{3}N$
$\displaystyle -\mskip3mu 46k^{2}M^{2}N^{2}$ $\displaystyle -\mskip3mu 126k^{2}M^{2}$
$\displaystyle -\mskip3mu 21k^{2}MN^{3}$ $\displaystyle -\mskip3mu 256k^{2}MN$
$\displaystyle -\mskip3mu 126k^{2}N^{2}$ $\displaystyle -\mskip3mu 3kM^{3}N^{2}$
$\displaystyle -\mskip3mu 36kM^{3}$ $\displaystyle -\mskip3mu 3kM^{2}N^{3}$
$\displaystyle -\mskip3mu 135kM^{2}N$ $\displaystyle -\mskip3mu 135kMN^{2}$
$\displaystyle -\mskip3mu 36kN^{3}$ $\displaystyle -\mskip3mu 18M^{3}N$
$\displaystyle -\mskip3mu 36M^{2}N^{2}$ $\displaystyle -\mskip3mu 18MN^{3}\bigr)\,,$\allowbreak\hskip 1.15em
plus 0.3em minus 0.2em\relax
$\displaystyle c_{38} = \frac{18\,b_1^{2}\,(k^{2} - 1)(k^{2} - 4)(k + N)(3k + 2M + 2N)(2k + M + N)(k + M +
N)^{2}}{M^{2}k^{2}(k + 2M)^{2}(k + M)\,D(k, N, M)}$ $\displaystyle \bigl(8k^{6}MN$ $\displaystyle +\mskip3mu
8k^{6}$
$\displaystyle +\mskip3mu 10k^{5}M^{2}N$ $\displaystyle +\mskip3mu 10k^{5}MN^{2}$
$\displaystyle +\mskip3mu 14k^{5}M$ $\displaystyle +\mskip3mu 14k^{5}N$
$\displaystyle +\mskip3mu 3k^{4}M^{3}N$ $\displaystyle +\mskip3mu 8k^{4}M^{2}N^{2}$
$\displaystyle +\mskip3mu 8k^{4}M^{2}$ $\displaystyle +\mskip3mu 3k^{4}MN^{3}$
$\displaystyle -\mskip3mu 40k^{4}MN$ $\displaystyle +\mskip3mu 8k^{4}N^{2}$
$\displaystyle -\mskip3mu 58k^{4}$ $\displaystyle +\mskip3mu k^{3}M^{3}N^{2}$
$\displaystyle +\mskip3mu 2k^{3}M^{3}$ $\displaystyle +\mskip3mu k^{3}M^{2}N^{3}$
$\displaystyle -\mskip3mu 65k^{3}M^{2}N$ $\displaystyle -\mskip3mu 65k^{3}MN^{2}$
$\displaystyle -\mskip3mu 148k^{3}M$ $\displaystyle +\mskip3mu 2k^{3}N^{3}$
$\displaystyle -\mskip3mu 148k^{3}N$ $\displaystyle -\mskip3mu 21k^{2}M^{3}N$
$\displaystyle -\mskip3mu 46k^{2}M^{2}N^{2}$ $\displaystyle -\mskip3mu 126k^{2}M^{2}$
$\displaystyle -\mskip3mu 21k^{2}MN^{3}$ $\displaystyle -\mskip3mu 256k^{2}MN$
$\displaystyle -\mskip3mu 126k^{2}N^{2}$ $\displaystyle -\mskip3mu 3kM^{3}N^{2}$
$\displaystyle -\mskip3mu 36kM^{3}$ $\displaystyle -\mskip3mu 3kM^{2}N^{3}$
$\displaystyle -\mskip3mu 135kM^{2}N$ $\displaystyle -\mskip3mu 135kMN^{2}$
$\displaystyle -\mskip3mu 36kN^{3}$ $\displaystyle -\mskip3mu 18M^{3}N$
$\displaystyle -\mskip3mu 36M^{2}N^{2}$
$\displaystyle -\mskip3mu 18MN^{3}\bigr)\,.$\appendeqnum{eq:appB-W3m0-coeffs}
\par\vspace{2pt}}
\noindent where $D(k, N, M)$ denotes the polynomial
\begin{align}
D(k, N, M) &\equiv (10 k^{3} M N + 22 k^{3} + 5 k^{2} M^{2} N + 5 k^{2} M N^{2} + 44 k^{2} M + 44 k^{2} N
  + 22 k M^{2} \nonumber\\
&\eqop{+} 56 k M N + 22 k N^{2} + 17 M^{2} N + 17 M N^{2})\,. \label{eq:appB-Ddenom}
\end{align}

%%%%%%%%%%%%%%%%%%%%%%%%%%%%%%%%%%%%%%%%%%%%%%%%%%%%%%%%
\subsection{\texorpdfstring{The invariant tensors
    contracted with
    the singlet currents}{Overview of the (6, 9, 8) Independent Rank-4
  SU(M) Invariant Tensors Across Explicit Fields and OPEs}}
\label{app:rank4_overview}
%%%%%%%%%%%%%%%%%%%%%%%%%%%%%%%%%%%%%%%%%%%%%%%%%%%%%%%%%%%

Although the general higher-spin composite ans\"atze in Eqs.~\eqref{eq:tensors_singlet},
  \eqref{eq:tensors_adjoint}, and~\eqref{eq:tensors_biadjoint} list $6$, $12$, and $12$ rank-$4$
  $SU(M)$ invariant tensors,
  they reduce their linearly independent dimensions
  within each case to $(6, 9, 8)$. All $(6, 9, 8)$
  linearly independent rank-$4$ invariant tensors
  appear explicitly.

%  %%%%%%%%%%%%%%%%%%%%%%%%%%%%%%%%%%%%%%%%%%%%%%%%%%%%%%%%%
%\subsection{\texorpdfstring{Explicit Field Mapping of the $6$ Independent% Singlet Rank-$4$ Tensors
%  $T^{(4,\mathcal{S})}_{abcd}$ in Eq.~(\ref{eq:tensors_singlet})}{Explici%t Field Mapping of the 6
%  Independent Singlet Rank-4 Tensors in Eq. (3.13)}}
%\label{app:rank4_singlet}
%%%%%%%%%%%%%%%%%%%%%%%%%%%%%%%%%%%%%%%%%%%%%%%%%%%%%

  Because $T_{abcd}$ in
  Eq.~\eqref{eq:ansatz_singlet} contracts with four spin-$1$
  $SU(M)$-adjoint currents ($J^a, J_f^a$),
 it carries  spin $h \ge 4$ and therefore cannot
  appear in the spin-$3$ or spin-$\frac{7}{2}$ singlet currents $W^{-(3),0}(w)$ and
  $G^{\pm(\frac{7}{2}),0}(w)$ (which contain only $\delta_{ab}$, $d^{abc}$, and $f^{abc}$). In the
bosonic spin-$4$ $W^{(4)}(w)$ in~\eqref{eq:appA-W4-op}, all six contractions of Eq.~\eqref{eq:tensors_singlet}
  appear with non-zero coefficients ($d_{8}, \dots, d_{13} \neq 0$) on 
  $J^a J^b J^c J^d$. In $W^{+(4),0}(w)$ of
  Subsection~\ref{app:W4p0} of Section~3,
  the four $\delta\delta$  and $d d$
  contractions appear directly at leading four-current order via
  $c_{139}, c_{140}, c_{141}, c_{142} \neq 0$ (and $c_{59}, c_{60} \neq 0$).

{\footnotesize\setlength{\extrarowheight}{4.0pt}\renewcommand{\arraystretch}{1.22}
\begin{longtable}{|>{\centering\arraybackslash}p{0.65cm}|>{\centering\arraybackslash}p{4.35cm}|>{\centering\arraybackslash}p{10.35cm}|}
\hline
\Tstrut\textbf{\#} & \textbf{Invariant tensors} &
\textbf{The terms of the singlet  currents
%  [Eq.~\eqref{eq:op_W4p0}]
%  \& $W^{(4)}(w)$
  %[Eq.~\eqref{eq:appA-W4-op}]
}
\\[3pt]
\hline\hline
\endfirsthead
\hline
\Tstrut\textbf{\#} & \textbf{Invariant tensors} &
  \textbf{The terms of the singlet  currents} \\[3pt]
\hline\hline
\endhead
\hline
\endfoot
1 & $\delta_{ab}\delta_{cd}$ &
%$c_{139}\,\delta_{ab}\delta_{cd}\,
%\delta_{\rho\bar{\tau}}
%\delta_{\sigma\bar{\nu}}\,t^c_{k\bar{i}}t^d_{l\bar{g}}\,J^a
%J^b \psi^{(\rho\bar{i})}\psi^{(\sigma\bar{g})}
%\psi^{(\bar{\tau}k)}\psi^{(\bar{\nu}l)}$
The 13th term of
%$d_{13}\,\delta_{ab}\delta_{cd}\,J^a J^b J^c J^d$ in
$W^{(4)}$ in (\ref{eq:appA-W4-op})
\\[4pt]
\hline
2 & $\delta_{ac}\delta_{bd}$ &
%  $c_{140}\,\delta_{ac}\delta_{bd}\,\delta_{\rho\bar{\tau}}\delta_{\sigm%a\bar{\nu}}\,t^c_{k\bar{i}}t^d_{l\bar{g}}\,J^a
%  J^b \psi^{(\rho\bar{i})}\psi^{(\sigma\bar{g})}\psi^{(\bar{\tau}k)}\psi%^{(\bar{\nu}l)}$
The 12th term of 
%$d_{12}\,\delta_{ad}\delta_{bc}\,J^a J^b J^c J^d$ in
$W^{(4)}$ in (\ref{eq:appA-W4-op})
  \\[4pt]
\hline
3 & $d^{abe}d^{cde}$ &
%  $c_{141}\,d^{abe}d^{cde}\,\delta_{\rho\bar{\tau}}\delta_{\sigma\%bar{\nu}}\,t^c_{k\bar{i}}t^d_{l\bar{g}}\,J^a
%  J^b \psi^{(\rho\bar{i})}\psi^{(\sigma\bar{g})}\psi^{(\bar{\tau}k%)}\psi^{(\bar{\nu}l)}$,\;
The 60th term of $W^{+(4),0}$ in \eqref{eq:op_W4p0}
%$c_{60}\,d^{abe}d^{cde}\,\delta_{\rho\bar{\tau}}\,t^d_{k\bar{i}}\,J^a J^%b J^c
%  \psi^{(\rho\bar{i})}\psi^{(\bar{\tau}k)}$
\\[4pt]
\hline
4 & $d^{ace}d^{bde}$ &
%  $c_{142}\,d^{ace}d^{bde}\,\delta_{\rho\bar{\tau}}\delta_{\sigma\bar{\n%u}}\,t^c_{k\bar{i}}t^d_{l\bar{g}}\,J^a
%  J^b \psi^{(\rho\bar{i})}\psi^{(\sigma\bar{g})}\psi^{(\bar{\tau}k)}\psi%^{(\bar{\nu}l)}$
The 8th term of
%$d_{8}\,d^{ade}d^{bce}\,J^a J^b J^c J^d$ in
$W^{(4)}$ in (\ref{eq:appA-W4-op})
  \\[4pt]
\hline
5 & $d^{abe}\,i f^{cde}$ &
%$d_{10}\,d^{ade}f^{bce}\,J^a J^b J^c J^d$,\;
The 9th term of
%$d_{9}\,d^{bce}f^{ade}\,J^a J^b J^c J^d$ in
$W^{(4)}$ in  (\ref{eq:appA-W4-op})
%Reduces via $d^{(ab|e|}f^{c)de}=0$ to $c_{131}, c_{132}, c_{172}, c_{178%}, c_{181}$
%in
%  $W^{+(4),0}$
\\[4pt]
\hline
6 & $i f^{abe}\,i f^{cde}$ &
The 11th term of
%$d_{11}\,f^{ade}f^{bce}\,J^a J^b J^c J^d$ in
$W^{(4)}$ in (\ref{eq:appA-W4-op}) 
%Reduces via Macfarlane identity to
%$\{c_{139},\dots,c_{142}\}$ and $c_{130}$
%in $W^{+(4),0}$
\\[4pt]
\end{longtable}}
\tablecaption{The appearance of the six invariant tensors of
the singlet spin-$4$ current.\label{table_appB}} % Table 4

%%%%%%%%%%%%%%%%%%%%%%%%%%%%%%%%%%%%%%%%%%%%%%%%%%%%%%%%%%%
%%APPENDIX C%%%%%%%%%%%%%%%%%%%%%%%%%%%%%%%%%%%%%%%%%%%%%%%%%%%%%%%%%%%
\section{\texorpdfstring{More on the nonsinglet superspin-$3$ multiplet}{Coset Seed Difference, Action of (K, T), and
  Multiplet Expansions Related to Section 4}}
\label{app:nonsinglet}
%%%%%%%%%%%%%%%%%%%%%%%%%%%%%%%%%%%%%%%%%%%%%%%%%%%%%%%%%%%%%
%%%%%%%%%%%%%%%%%%%%%%%%%%%%%%%%%%%%%%%%%%%%%%%%%%%%%%%%%%%%%%

%%%%%%
%%%%%%%%%%%%%%%%%%%%%%%%%%%%%%%%%%%%%%%%%%%%%%%%%%%%%%%%%%
%\subsection{\texorpdfstring{The correct nonsinglet spin-$4$ current}{Canon%ical Coset Basis Expansion of Q R,KMa(w) = Rbar
%  KMa(w) - Rtildea(w)}}
%\label{app:qR_basis}
%%%%%%%%%%%%%%%%%%%%%%%%%%%%%%%%%%%%%%%%%%%%%%%%%%%%%%%%

%%%%%%%%%%%%%%%%%%%%%%%%%%%%%%%%%%%%%%%%%%%%%%%%%%%%%%%%%%%%
\subsection{\texorpdfstring{The action of  spin-$1,2$
    currents on the nonsinglet superspin-$3$ multiplet  }{Action of K(z) and T(z) on (W-(3),a, G+(7/2),a,
  G-(7/2),a, What+(4),a)}}
\label{app:nonsinglet_KT}
%%%%%%%%%%%%%%%%%%%%%%%%%%%%%%%%%%%%%%%%%%%%%%%%%%%%%%%%%%%%%%

The third-order pole
of $K(z)\,W^{-(3),a}(w)$ and
the third-order poles of all four nonsinglet multiplet components
with $T(z)$ vanish identically.  The OPEs with $K(z)$ and $T(z)$
for poles of spin $\le 4$ are
expressed in terms of the known currents and the
$(4k - M)$-free structure constants
  $f^{\mathrm{non},1}_{+\frac{3}{2},\,4,\,+\frac{3}{2}}$,
  $f^{\mathrm{non},1}_{+\frac{3}{2},\,4,\,+\frac{5}{2}}$, and
  $f^{\mathrm{non},2}_{+\frac{3}{2},\,4,\,+\frac{5}{2}}$ in~\eqref{eq:4.3} by
\begin{align}
K(z)\,W^{-(3),a}(w) &= \frac{1}{(z-w)^2}\Biggl[-2(4k+M+4N)\,f^{\mathrm{non},1}_{+\frac{3}{2},\,4,\,+\frac{5}{2}}\,K^a
\nonumber\\
&\eqop{-} 6\,f^{\mathrm{non},1}_{+\frac{3}{2},\,4,\,+\frac{3}{2}}\left(W^{+(2),a} + \frac{1}{2}i f^{abc} J^b
  J^c_f\right)\Biggr](w) + \cdots\,, \nonumber\\
K(z)\,G^{\pm(\frac{7}{2}),a}(w) &=
  \frac{1}{(z-w)^3}\,(k+M+N)\,f^{\mathrm{non},1}_{+\frac{3}{2},\,4,\,+\frac{3}{2}}\,G^{\pm,a}(w)
  \nonumber\\
&\eqop{+} \frac{1}{(z-w)^2}\Biggl[-2(4k+M+4N)\,f^{\mathrm{non},1}_{+\frac{3}{2},\,4,\,+\frac{5}{2}}\,V^{\pm(\frac{5}{2}),a}
  \nonumber\\
&\eqop{-} 3\,f^{\mathrm{non},1}_{+\frac{3}{2},\,4,\,+\frac{3}{2}}\,i f^{abc}\bigl(J^b + J^b_f\bigr)G^{\pm,c}
  \nonumber\\
&\eqop{-} \frac{1}{3}(k+7M+N)\,f^{\mathrm{non},1}_{+\frac{3}{2},\,4,\,+\frac{3}{2}}\,\partial
G^{\pm,a}\Biggr](w) \pm \frac{1}{(z-w)}\,G^{\pm(\frac{7}{2}),a}(w) + \cdots\,, \nonumber\\
K(z)\,\hat{W}^{+(4),a}(w) &=
  \frac{1}{(z-w)^4}\,(k+M+N)\,f^{\mathrm{non},1}_{+\frac{3}{2},\,4,\,+\frac{3}{2}}\bigl[N J^a - k
  J^a_f\bigr](w) \nonumber\\
&\eqop{+} \frac{1}{(z-w)^3}\Biggl[-(k+M+N)\,f^{\mathrm{non},1}_{+\frac{3}{2},\,4,\,+\frac{3}{2}}\,\partial\bigl(N
  J^a - k J^a_f\bigr) \nonumber\\
&\eqop{-} \frac{2M(4k+M+4N)}{3}\,f^{\mathrm{non},1}_{+\frac{3}{2},\,4,\,+\frac{5}{2}}\,K^a -
2M\,f^{\mathrm{non},1}_{+\frac{3}{2},\,4,\,+\frac{3}{2}}\,W^{+(2),a} \nonumber\\
&\eqop{+} (k+N)\,f^{\mathrm{non},1}_{+\frac{3}{2},\,4,\,+\frac{3}{2}}\,i f^{abc} J^b J^c_f\Biggr](w)
\nonumber\\
&\eqop{+} \frac{1}{(z-w)^2}\Biggl[-(3k + 2M + 3N)\,W^{-(3),a}
  + \frac{4k+M+4N}{3k+M+3N}\,f^{\mathrm{non},2}_{+\frac{3}{2},\,4,\,+\frac{5}{2}}\,W^{+(3),a}
\nonumber\\
&\eqop{+} \frac{(2k+M+2N)(4k+M+4N)}{4(3k+M+3N)}\,f^{\mathrm{non},2}_{+\frac{3}{2},\,4,\,+\frac{5}{2}}\,\partial
W^{-(2),a}
\nonumber\\
&\eqop{+} \frac{1}{3}(3k+2M+3N)(4k+M+4N)\,f^{\mathrm{non},1}_{+\frac{3}{2},\,4,\,+\frac{5}{2}}\,\partial K^a
\nonumber\\
&\eqop{+} \frac{8(k+N)^2 + 7M(k+N) +
M^2}{3k+M+3N}\,f^{\mathrm{non},1}_{+\frac{3}{2},\,4,\,+\frac{3}{2}}\,\partial W^{+(2),a}
\nonumber\\
&\eqop{+} \frac{(k+M+N)^2}{2(3k+M+3N)}\,f^{\mathrm{non},1}_{+\frac{3}{2},\,4,\,+\frac{3}{2}}\,\partial^2\bigl(N
J^a -
k J^a_f\bigr) \nonumber\\
&\eqop{+} \frac{(k+N)(7k+5M+7N)}{2(3k+M+3N)}\,f^{\mathrm{non},1}_{+\frac{3}{2},\,4,\,+\frac{3}{2}}\,i
f^{abc}\,\partial\bigl(J^b J^c_f\bigr) \nonumber\\
&\eqop{-} \frac{k+M+N}{3k+M+3N}\,f^{\mathrm{non},1}_{+\frac{3}{2},\,4,\,+\frac{3}{2}}\,i f^{abc}\bigl(J^b +
J^b_f\bigr)\Bigl(W^{+(2),c} - \frac{1}{2}(N\partial J^c - k\partial J^c_f)
\nonumber\\
&\qquad\qquad + i f^{cde} J^d J^e_f\Bigr)\Biggr](w) + \cdots\,, \label{eq:C.4}
\end{align}
and the following OPEs hold
\begin{align}
T(z)\,W^{-(3),a}(w) &= -\frac{1}{(z-w)^4}\,f^{\mathrm{non},1}_{+\frac{3}{2},\,4,\,+\frac{3}{2}}\bigl[N
  J^a - k J^a_f\bigr](w) \nonumber\\
&\eqop{+} \frac{1}{(z-w)^2}\,3\,W^{-(3),a}(w) + \frac{1}{(z-w)}\,\partial W^{-(3),a}(w) + \cdots\,,
  \nonumber\\
T(z)\,G^{\pm(\frac{7}{2}),a}(w) &=
  \pm\frac{1}{(z-w)^4}\,\frac{1}{2}(5k+3M+5N)\,f^{\mathrm{non},1}_{+\frac{3}{2},\,4,\,+\frac{3}{2}}\,G^{\pm,a}(w)
  \nonumber\\
&\eqop{+} \frac{1}{(z-w)^2}\,\frac{7}{2}\,G^{\pm(\frac{7}{2}),a}(w) + \frac{1}{(z-w)}\,\partial
  G^{\pm(\frac{7}{2}),a}(w) + \cdots\,, \nonumber\\
T(z)\,\hat{W}^{+(4),a}(w) &=
  -\frac{1}{(z-w)^5}\,\frac{2M}{3}\,f^{\mathrm{non},1}_{+\frac{3}{2},\,4,\,+\frac{3}{2}}\bigl[N J^a
  - k J^a_f\bigr](w) \nonumber\\
&\eqop{+} \frac{1}{(z-w)^4}\Biggl[3(k+M+N)(4k+M+4N)\,f^{\mathrm{non},1}_{+\frac{3}{2},\,4,\,+\frac{5}{2}}\,K^a
\nonumber\\
&\eqop{+} f^{\mathrm{non},1}_{+\frac{3}{2},\,4,\,+\frac{3}{2}}\Biggl(\frac{M}{3}\,\partial\bigl(N
  J^a - k J^a_f\bigr) + (13k+12M+13N)\,W^{+(2),a} \nonumber\\
&\eqop{+} (7k+6M+7N)\,i f^{abc} J^b J^c_f\Biggr)\Biggr](w) \nonumber\\
&\eqop{+} \frac{1}{(z-w)^2}\,4\,\hat{W}^{+(4),a}(w) + \frac{1}{(z-w)}\,\partial\hat{W}^{+(4),a}(w) +
  \cdots\,, \label{eq:C.5}
\end{align}
which implies that all four nonsinglet
multiplet currents are quasiprimaries.

  %%%%%%%%%%%%%%%%%%%%%%%%%%%%%%%%%%%%%%%%%%%%%%%%
\subsection{\texorpdfstring{The nonsinglet spin-$4$ current }{Spin-4 Nonsinglet Current What+(4),a(w) with
Coefficients c1, ..., c409}}
\label{app:What}
%%%%%%%%%%%%%%%%%%%%%%%%%%%%%%%%%%%%%%%%%%%%%

The highest component of this multiplet 
is given by

{\small\raggedright\spaceskip=0.36em\relax\xspaceskip=0.36em\relax\setlength{\lineskiplimit}{2.6pt}\setlength{\lineskip}{3.8pt}\binoppenalty=10000\relpenalty=10000%
\leftskip=0pt\relax\noindent$\displaystyle \hat{W}^{+(4),a}(w) = c_{1}\,\delta_{\rho\bar{\tau}}\mkern1.5mu
t^{a}_{k\bar{i}}\,J^{u(1)}\mkern1.5mu J^{u(1)}\mkern1.5mu J^{(\rho\bar{i})}\mkern1.5mu J^{(\bar{\tau}k)}$
$\displaystyle +\mskip4mu c_{2}\,t^{\gamma}_{\rho\bar{\tau}}\mkern1.5mu \delta_{\beta\gamma}\mkern1.5mu
t^{a}_{k\bar{i}}\,J^{u(1)}\mkern1.5mu J^{\beta}\mkern1.5mu J^{(\rho\bar{i})}\mkern1.5mu J^{(\bar{\tau}k)}$
$\displaystyle +\mskip4mu c_{3}\,\delta_{\rho\bar{\tau}}\mkern1.5mu \delta_{k\bar{i}}\,J^{u(1)}\mkern1.5mu
J^{a}\mkern1.5mu J^{(\rho\bar{i})}\mkern1.5mu J^{(\bar{\tau}k)}$
$\displaystyle +\mskip4mu c_{4}\,\delta_{\rho\bar{\tau}}\mkern1.5mu t^{c}_{k\bar{i}}\mkern1.5mu
d^{abc}\,J^{u(1)}\mkern1.5mu J^{b}\mkern1.5mu J^{(\rho\bar{i})}\mkern1.5mu J^{(\bar{\tau}k)}$
$\displaystyle +\mskip4mu c_{5}\,\delta_{\rho\bar{\tau}}\mkern1.5mu t^{c}_{k\bar{i}}\mkern1.5mu
f^{abc}\,J^{u(1)}\mkern1.5mu J^{b}\mkern1.5mu J^{(\rho\bar{i})}\mkern1.5mu J^{(\bar{\tau}k)}$
$\displaystyle +\mskip4mu c_{6}\,\delta_{\rho\bar{\tau}}\mkern1.5mu \delta_{\sigma\bar{\nu}}\mkern1.5mu
\delta_{k\bar{i}}\mkern1.5mu t^{a}_{l\bar{g}}\,J^{(\rho\bar{i})}\mkern1.5mu J^{(\sigma\bar{g})}\mkern1.5mu
J^{(\bar{\tau}k)}\mkern1.5mu J^{(\bar{\nu}l)}$
$\displaystyle +\mskip4mu c_{7}\,\delta_{\rho\bar{\tau}}\mkern1.5mu \delta_{\sigma\bar{\nu}}\mkern1.5mu
t^{b}_{k\bar{i}}\mkern1.5mu t^{c}_{l\bar{g}}\mkern1.5mu d^{abc}\,J^{(\rho\bar{i})}\mkern1.5mu
J^{(\sigma\bar{g})}\mkern1.5mu J^{(\bar{\tau}k)}\mkern1.5mu J^{(\bar{\nu}l)}$
$\displaystyle +\mskip4mu c_{8}\,\delta_{\rho\bar{\tau}}\mkern1.5mu \delta_{\beta\gamma}\mkern1.5mu
t^{a}_{k\bar{i}}\,J^{\beta}\mkern1.5mu J^{\gamma}\mkern1.5mu J^{(\rho\bar{i})}\mkern1.5mu J^{(\bar{\tau}k)}$
$\displaystyle +\mskip4mu c_{9}\,t^{\delta}_{\rho\bar{\tau}}\mkern1.5mu d^{\beta\gamma\delta}\mkern1.5mu
t^{a}_{k\bar{i}}\,J^{\beta}\mkern1.5mu J^{\gamma}\mkern1.5mu J^{(\rho\bar{i})}\mkern1.5mu J^{(\bar{\tau}k)}$
$\displaystyle +\mskip4mu c_{10}\,t^{\gamma}_{\rho\bar{\tau}}\mkern1.5mu \delta_{\beta\gamma}\mkern1.5mu
\delta_{k\bar{i}}\,J^{\beta}\mkern1.5mu J^{a}\mkern1.5mu J^{(\rho\bar{i})}\mkern1.5mu J^{(\bar{\tau}k)}$
$\displaystyle +\mskip4mu c_{11}\,t^{\gamma}_{\rho\bar{\tau}}\mkern1.5mu \delta_{\beta\gamma}\mkern1.5mu
t^{c}_{k\bar{i}}\mkern1.5mu d^{abc}\,J^{\beta}\mkern1.5mu J^{b}\mkern1.5mu J^{(\rho\bar{i})}\mkern1.5mu
J^{(\bar{\tau}k)}$
$\displaystyle +\mskip4mu c_{12}\,t^{\gamma}_{\rho\bar{\tau}}\mkern1.5mu \delta_{\beta\gamma}\mkern1.5mu
t^{c}_{k\bar{i}}\mkern1.5mu f^{abc}\,J^{\beta}\mkern1.5mu J^{b}\mkern1.5mu J^{(\rho\bar{i})}\mkern1.5mu
J^{(\bar{\tau}k)}$
$\displaystyle +\mskip4mu c_{13}\,\delta_{\rho\bar{\tau}}\mkern1.5mu \delta_{k\bar{i}}\mkern1.5mu
d^{abc}\,J^{b}\mkern1.5mu J^{c}\mkern1.5mu J^{(\rho\bar{i})}\mkern1.5mu J^{(\bar{\tau}k)}$
$\displaystyle +\mskip4mu c_{14}\,\delta_{\rho\bar{\tau}}\mkern1.5mu t^{r}_{k\bar{i}}\mkern1.5mu
\delta_{cr}\,J^{a}\mkern1.5mu J^{c}\mkern1.5mu J^{(\rho\bar{i})}\mkern1.5mu J^{(\bar{\tau}k)}$
$\displaystyle +\mskip4mu c_{15}\,\delta_{\rho\bar{\tau}}\mkern1.5mu t^{a}_{k\bar{i}}\mkern1.5mu
\delta_{bc}\,J^{b}\mkern1.5mu J^{c}\mkern1.5mu J^{(\rho\bar{i})}\mkern1.5mu J^{(\bar{\tau}k)}$
$\displaystyle +\mskip4mu c_{16}\,\delta_{\rho\bar{\tau}}\mkern1.5mu t^{r}_{k\bar{i}}\mkern1.5mu
d^{abh}\mkern1.5mu d^{crh}\,J^{b}\mkern1.5mu J^{c}\mkern1.5mu J^{(\rho\bar{i})}\mkern1.5mu
J^{(\bar{\tau}k)}$
$\displaystyle +\mskip4mu c_{17}\,\delta_{\rho\bar{\tau}}\mkern1.5mu t^{r}_{k\bar{i}}\mkern1.5mu
d^{arh}\mkern1.5mu d^{bch}\,J^{b}\mkern1.5mu J^{c}\mkern1.5mu J^{(\rho\bar{i})}\mkern1.5mu
J^{(\bar{\tau}k)}$
$\displaystyle +\mskip4mu c_{18}\,\delta_{\rho\bar{\tau}}\mkern1.5mu t^{r}_{k\bar{i}}\mkern1.5mu
d^{abh}\mkern1.5mu f^{crh}\,J^{b}\mkern1.5mu J^{c}\mkern1.5mu J^{(\rho\bar{i})}\mkern1.5mu
J^{(\bar{\tau}k)}$
$\displaystyle +\mskip4mu c_{19}\,\delta_{\rho\bar{\tau}}\mkern1.5mu t^{a}_{k\bar{i}}\,\partial
J^{u(1)}\mkern1.5mu J^{(\rho\bar{i})}\mkern1.5mu J^{(\bar{\tau}k)}$
$\displaystyle +\mskip4mu c_{20}\,d^{abc}\,\partial J^{u(1)}\mkern1.5mu J^{b}\mkern1.5mu J^{c}$
$\displaystyle +\mskip4mu c_{21}\,J^{u(1)}\mkern1.5mu \partial J^{u(1)}\mkern1.5mu J^{a}$
$\displaystyle +\mskip4mu c_{22}\,\delta_{\rho\bar{\tau}}\mkern1.5mu t^{a}_{k\bar{i}}\,J^{u(1)}\mkern1.5mu
J^{u(1)}\mkern1.5mu J^{u(1)}\mkern1.5mu \psi^{(\rho\bar{i})}\mkern1.5mu \psi^{(\bar{\tau}k)}$
$\displaystyle +\mskip4mu c_{23}\,t^{\gamma}_{\rho\bar{\tau}}\mkern1.5mu \delta_{\beta\gamma}\mkern1.5mu
t^{a}_{k\bar{i}}\,J^{u(1)}\mkern1.5mu J^{u(1)}\mkern1.5mu J^{\beta}\mkern1.5mu
\psi^{(\rho\bar{i})}\mkern1.5mu \psi^{(\bar{\tau}k)}$
$\displaystyle +\mskip4mu c_{24}\,J^{u(1)}\mkern1.5mu J^{u(1)}\mkern1.5mu \partial J^{a}$
$\displaystyle +\mskip4mu c_{25}\,\delta_{\rho\bar{\tau}}\mkern1.5mu \delta_{k\bar{i}}\,J^{u(1)}\mkern1.5mu
J^{u(1)}\mkern1.5mu J^{a}\mkern1.5mu \psi^{(\rho\bar{i})}\mkern1.5mu \psi^{(\bar{\tau}k)}$
$\displaystyle +\mskip4mu c_{26}\,\delta_{\rho\bar{\tau}}\mkern1.5mu t^{c}_{k\bar{i}}\mkern1.5mu
d^{abc}\,J^{u(1)}\mkern1.5mu J^{u(1)}\mkern1.5mu J^{b}\mkern1.5mu \psi^{(\rho\bar{i})}\mkern1.5mu
\psi^{(\bar{\tau}k)}$
$\displaystyle +\mskip4mu c_{27}\,\delta_{\rho\bar{\tau}}\mkern1.5mu t^{c}_{k\bar{i}}\mkern1.5mu
f^{abc}\,J^{u(1)}\mkern1.5mu J^{u(1)}\mkern1.5mu J^{b}\mkern1.5mu \psi^{(\rho\bar{i})}\mkern1.5mu
\psi^{(\bar{\tau}k)}$
$\displaystyle +\mskip4mu c_{28}\,\delta_{\rho\bar{\tau}}\mkern1.5mu t^{a}_{k\bar{i}}\,J^{u(1)}\mkern1.5mu
\partial J^{(\rho\bar{i})}\mkern1.5mu J^{(\bar{\tau}k)}$
$\displaystyle +\mskip4mu c_{29}\,\delta_{\rho\bar{\tau}}\mkern1.5mu t^{a}_{k\bar{i}}\,J^{u(1)}\mkern1.5mu
J^{(\rho\bar{i})}\mkern1.5mu \partial J^{(\bar{\tau}k)}$
$\displaystyle +\mskip4mu c_{30}\,\delta_{\rho\bar{\tau}}\mkern1.5mu \delta_{\sigma\bar{\nu}}\mkern1.5mu
\delta_{k\bar{i}}\mkern1.5mu t^{a}_{l\bar{g}}\,J^{u(1)}\mkern1.5mu J^{(\rho\bar{i})}\mkern1.5mu
J^{(\bar{\tau}k)}\mkern1.5mu \psi^{(\sigma\bar{g})}\mkern1.5mu \psi^{(\bar{\nu}l)}$
$\displaystyle +\mskip4mu c_{31}\,\delta_{\rho\bar{\tau}}\mkern1.5mu \delta_{\sigma\bar{\nu}}\mkern1.5mu
t^{a}_{k\bar{i}}\mkern1.5mu \delta_{l\bar{g}}\,J^{u(1)}\mkern1.5mu J^{(\rho\bar{i})}\mkern1.5mu
J^{(\bar{\tau}k)}\mkern1.5mu \psi^{(\sigma\bar{g})}\mkern1.5mu \psi^{(\bar{\nu}l)}$
$\displaystyle +\mskip4mu c_{32}\,\delta_{\rho\bar{\tau}}\mkern1.5mu \delta_{\sigma\bar{\nu}}\mkern1.5mu
t^{b}_{k\bar{i}}\mkern1.5mu t^{c}_{l\bar{g}}\mkern1.5mu d^{abc}\,J^{u(1)}\mkern1.5mu
J^{(\rho\bar{i})}\mkern1.5mu J^{(\bar{\tau}k)}\mkern1.5mu \psi^{(\sigma\bar{g})}\mkern1.5mu
\psi^{(\bar{\nu}l)}$
$\displaystyle +\mskip4mu c_{33}\,\delta_{\rho\bar{\tau}}\mkern1.5mu \delta_{\sigma\bar{\nu}}\mkern1.5mu
t^{b}_{k\bar{i}}\mkern1.5mu t^{c}_{l\bar{g}}\mkern1.5mu f^{abc}\,J^{u(1)}\mkern1.5mu
J^{(\rho\bar{i})}\mkern1.5mu J^{(\bar{\tau}k)}\mkern1.5mu \psi^{(\sigma\bar{g})}\mkern1.5mu
\psi^{(\bar{\nu}l)}$
$\displaystyle +\mskip4mu c_{34}\,t^{\beta}_{\rho\bar{\tau}}\mkern1.5mu
t^{\gamma}_{\sigma\bar{\nu}}\mkern1.5mu \delta_{\beta\gamma}\mkern1.5mu \delta_{k\bar{i}}\mkern1.5mu
t^{a}_{l\bar{g}}\,J^{u(1)}\mkern1.5mu J^{(\rho\bar{i})}\mkern1.5mu J^{(\bar{\tau}k)}\mkern1.5mu
\psi^{(\sigma\bar{g})}\mkern1.5mu \psi^{(\bar{\nu}l)}$
$\displaystyle +\mskip4mu c_{35}\,t^{\beta}_{\rho\bar{\tau}}\mkern1.5mu
t^{\gamma}_{\sigma\bar{\nu}}\mkern1.5mu \delta_{\beta\gamma}\mkern1.5mu t^{a}_{k\bar{i}}\mkern1.5mu
\delta_{l\bar{g}}\,J^{u(1)}\mkern1.5mu J^{(\rho\bar{i})}\mkern1.5mu J^{(\bar{\tau}k)}\mkern1.5mu
\psi^{(\sigma\bar{g})}\mkern1.5mu \psi^{(\bar{\nu}l)}$
$\displaystyle +\mskip4mu c_{36}\,t^{\beta}_{\rho\bar{\tau}}\mkern1.5mu
t^{\gamma}_{\sigma\bar{\nu}}\mkern1.5mu \delta_{\beta\gamma}\mkern1.5mu t^{b}_{k\bar{i}}\mkern1.5mu
t^{c}_{l\bar{g}}\mkern1.5mu d^{abc}\,J^{u(1)}\mkern1.5mu J^{(\rho\bar{i})}\mkern1.5mu
J^{(\bar{\tau}k)}\mkern1.5mu \psi^{(\sigma\bar{g})}\mkern1.5mu \psi^{(\bar{\nu}l)}$
$\displaystyle +\mskip4mu c_{37}\,\delta_{\rho\bar{\tau}}\mkern1.5mu \delta_{\beta\gamma}\mkern1.5mu
t^{a}_{k\bar{i}}\,J^{u(1)}\mkern1.5mu J^{\beta}\mkern1.5mu J^{\gamma}\mkern1.5mu
\psi^{(\rho\bar{i})}\mkern1.5mu \psi^{(\bar{\tau}k)}$
$\displaystyle +\mskip4mu c_{38}\,t^{\delta}_{\rho\bar{\tau}}\mkern1.5mu d^{\beta\gamma\delta}\mkern1.5mu
t^{a}_{k\bar{i}}\,J^{u(1)}\mkern1.5mu J^{\beta}\mkern1.5mu J^{\gamma}\mkern1.5mu
\psi^{(\rho\bar{i})}\mkern1.5mu \psi^{(\bar{\tau}k)}$
$\displaystyle +\mskip4mu c_{39}\,t^{\gamma}_{\rho\bar{\tau}}\mkern1.5mu \delta_{\beta\gamma}\mkern1.5mu
\delta_{k\bar{i}}\,J^{u(1)}\mkern1.5mu J^{\beta}\mkern1.5mu J^{a}\mkern1.5mu \psi^{(\rho\bar{i})}\mkern1.5mu
\psi^{(\bar{\tau}k)}$
$\displaystyle +\mskip4mu c_{40}\,t^{\gamma}_{\rho\bar{\tau}}\mkern1.5mu \delta_{\beta\gamma}\mkern1.5mu
t^{c}_{k\bar{i}}\mkern1.5mu d^{abc}\,J^{u(1)}\mkern1.5mu J^{\beta}\mkern1.5mu J^{b}\mkern1.5mu
\psi^{(\rho\bar{i})}\mkern1.5mu \psi^{(\bar{\tau}k)}$
$\displaystyle +\mskip4mu c_{41}\,t^{\gamma}_{\rho\bar{\tau}}\mkern1.5mu \delta_{\beta\gamma}\mkern1.5mu
t^{c}_{k\bar{i}}\mkern1.5mu f^{abc}\,J^{u(1)}\mkern1.5mu J^{\beta}\mkern1.5mu J^{b}\mkern1.5mu
\psi^{(\rho\bar{i})}\mkern1.5mu \psi^{(\bar{\tau}k)}$
$\displaystyle +\mskip4mu c_{42}\,d^{abc}\,J^{u(1)}\mkern1.5mu J^{b}\mkern1.5mu \partial J^{c}$
$\displaystyle +\mskip4mu c_{43}\,f^{abc}\,J^{u(1)}\mkern1.5mu J^{b}\mkern1.5mu \partial J^{c}$
$\displaystyle +\mskip4mu c_{44}\,\delta_{\rho\bar{\tau}}\mkern1.5mu \delta_{k\bar{i}}\mkern1.5mu
d^{abc}\,J^{u(1)}\mkern1.5mu J^{b}\mkern1.5mu J^{c}\mkern1.5mu \psi^{(\rho\bar{i})}\mkern1.5mu
\psi^{(\bar{\tau}k)}$
$\displaystyle +\mskip4mu c_{45}\,\delta_{\rho\bar{\tau}}\mkern1.5mu t^{r}_{k\bar{i}}\mkern1.5mu
\delta_{cr}\,J^{u(1)}\mkern1.5mu J^{a}\mkern1.5mu J^{c}\mkern1.5mu \psi^{(\rho\bar{i})}\mkern1.5mu
\psi^{(\bar{\tau}k)}$
$\displaystyle +\mskip4mu c_{46}\,\delta_{\rho\bar{\tau}}\mkern1.5mu t^{a}_{k\bar{i}}\mkern1.5mu
\delta_{bc}\,J^{u(1)}\mkern1.5mu J^{b}\mkern1.5mu J^{c}\mkern1.5mu \psi^{(\rho\bar{i})}\mkern1.5mu
\psi^{(\bar{\tau}k)}$
$\displaystyle +\mskip4mu c_{47}\,\delta_{\rho\bar{\tau}}\mkern1.5mu t^{r}_{k\bar{i}}\mkern1.5mu
d^{abh}\mkern1.5mu d^{crh}\,J^{u(1)}\mkern1.5mu J^{b}\mkern1.5mu J^{c}\mkern1.5mu
\psi^{(\rho\bar{i})}\mkern1.5mu \psi^{(\bar{\tau}k)}$
$\displaystyle +\mskip4mu c_{48}\,\delta_{\rho\bar{\tau}}\mkern1.5mu t^{r}_{k\bar{i}}\mkern1.5mu
d^{arh}\mkern1.5mu d^{bch}\,J^{u(1)}\mkern1.5mu J^{b}\mkern1.5mu J^{c}\mkern1.5mu
\psi^{(\rho\bar{i})}\mkern1.5mu \psi^{(\bar{\tau}k)}$
$\displaystyle +\mskip4mu c_{49}\,\delta_{\rho\bar{\tau}}\mkern1.5mu t^{r}_{k\bar{i}}\mkern1.5mu
d^{abh}\mkern1.5mu f^{crh}\,J^{u(1)}\mkern1.5mu J^{b}\mkern1.5mu J^{c}\mkern1.5mu
\psi^{(\rho\bar{i})}\mkern1.5mu \psi^{(\bar{\tau}k)}$
$\displaystyle +\mskip4mu c_{50}\,t^{\gamma}_{\rho\bar{\tau}}\mkern1.5mu \delta_{\beta\gamma}\mkern1.5mu
t^{a}_{k\bar{i}}\,\partial J^{\beta}\mkern1.5mu J^{(\rho\bar{i})}\mkern1.5mu J^{(\bar{\tau}k)}$
$\displaystyle +\mskip4mu c_{51}\,t^{\gamma}_{\rho\bar{\tau}}\mkern1.5mu \delta_{\beta\gamma}\mkern1.5mu
t^{a}_{k\bar{i}}\,J^{\beta}\mkern1.5mu \partial J^{(\rho\bar{i})}\mkern1.5mu J^{(\bar{\tau}k)}$
$\displaystyle +\mskip4mu c_{52}\,t^{\gamma}_{\rho\bar{\tau}}\mkern1.5mu \delta_{\beta\gamma}\mkern1.5mu
t^{a}_{k\bar{i}}\,J^{\beta}\mkern1.5mu J^{(\rho\bar{i})}\mkern1.5mu \partial J^{(\bar{\tau}k)}$
$\displaystyle +\mskip4mu c_{53}\,\delta_{\rho\bar{\tau}}\mkern1.5mu t^{\gamma}_{\sigma\bar{\nu}}\mkern1.5mu
\delta_{\beta\gamma}\mkern1.5mu \delta_{k\bar{i}}\mkern1.5mu t^{a}_{l\bar{g}}\,J^{\beta}\mkern1.5mu
J^{(\rho\bar{i})}\mkern1.5mu J^{(\bar{\tau}k)}\mkern1.5mu \psi^{(\sigma\bar{g})}\mkern1.5mu
\psi^{(\bar{\nu}l)}$
$\displaystyle +\mskip4mu c_{54}\,\delta_{\rho\bar{\tau}}\mkern1.5mu t^{\gamma}_{\sigma\bar{\nu}}\mkern1.5mu
\delta_{\beta\gamma}\mkern1.5mu t^{a}_{k\bar{i}}\mkern1.5mu \delta_{l\bar{g}}\,J^{\beta}\mkern1.5mu
J^{(\rho\bar{i})}\mkern1.5mu J^{(\bar{\tau}k)}\mkern1.5mu \psi^{(\sigma\bar{g})}\mkern1.5mu
\psi^{(\bar{\nu}l)}$
$\displaystyle +\mskip4mu c_{55}\,\delta_{\rho\bar{\tau}}\mkern1.5mu t^{\gamma}_{\sigma\bar{\nu}}\mkern1.5mu
\delta_{\beta\gamma}\mkern1.5mu t^{b}_{k\bar{i}}\mkern1.5mu t^{c}_{l\bar{g}}\mkern1.5mu
d^{abc}\,J^{\beta}\mkern1.5mu J^{(\rho\bar{i})}\mkern1.5mu J^{(\bar{\tau}k)}\mkern1.5mu
\psi^{(\sigma\bar{g})}\mkern1.5mu \psi^{(\bar{\nu}l)}$
$\displaystyle +\mskip4mu c_{56}\,t^{\gamma}_{\rho\bar{\tau}}\mkern1.5mu \delta_{\sigma\bar{\nu}}\mkern1.5mu
\delta_{\beta\gamma}\mkern1.5mu \delta_{k\bar{i}}\mkern1.5mu t^{a}_{l\bar{g}}\,J^{\beta}\mkern1.5mu
J^{(\rho\bar{i})}\mkern1.5mu J^{(\bar{\tau}k)}\mkern1.5mu \psi^{(\sigma\bar{g})}\mkern1.5mu
\psi^{(\bar{\nu}l)}$
$\displaystyle +\mskip4mu c_{57}\,t^{\gamma}_{\rho\bar{\tau}}\mkern1.5mu \delta_{\sigma\bar{\nu}}\mkern1.5mu
\delta_{\beta\gamma}\mkern1.5mu t^{a}_{k\bar{i}}\mkern1.5mu \delta_{l\bar{g}}\,J^{\beta}\mkern1.5mu
J^{(\rho\bar{i})}\mkern1.5mu J^{(\bar{\tau}k)}\mkern1.5mu \psi^{(\sigma\bar{g})}\mkern1.5mu
\psi^{(\bar{\nu}l)}$
$\displaystyle +\mskip4mu c_{58}\,t^{\gamma}_{\rho\bar{\tau}}\mkern1.5mu \delta_{\sigma\bar{\nu}}\mkern1.5mu
\delta_{\beta\gamma}\mkern1.5mu t^{b}_{k\bar{i}}\mkern1.5mu t^{c}_{l\bar{g}}\mkern1.5mu
d^{abc}\,J^{\beta}\mkern1.5mu J^{(\rho\bar{i})}\mkern1.5mu J^{(\bar{\tau}k)}\mkern1.5mu
\psi^{(\sigma\bar{g})}\mkern1.5mu \psi^{(\bar{\nu}l)}$
$\displaystyle +\mskip4mu c_{59}\,t^{\gamma}_{\rho\bar{\tau}}\mkern1.5mu \delta_{\sigma\bar{\nu}}\mkern1.5mu
\delta_{\beta\gamma}\mkern1.5mu t^{b}_{k\bar{i}}\mkern1.5mu t^{c}_{l\bar{g}}\mkern1.5mu
f^{abc}\,J^{\beta}\mkern1.5mu J^{(\rho\bar{i})}\mkern1.5mu J^{(\bar{\tau}k)}\mkern1.5mu
\psi^{(\sigma\bar{g})}\mkern1.5mu \psi^{(\bar{\nu}l)}$
$\displaystyle +\mskip4mu c_{60}\,t^{\gamma}_{\rho\bar{\tau}}\mkern1.5mu
t^{\delta}_{\sigma\bar{\nu}}\mkern1.5mu d^{\beta\gamma\delta}\mkern1.5mu \delta_{k\bar{i}}\mkern1.5mu
t^{a}_{l\bar{g}}\,J^{\beta}\mkern1.5mu J^{(\rho\bar{i})}\mkern1.5mu J^{(\bar{\tau}k)}\mkern1.5mu
\psi^{(\sigma\bar{g})}\mkern1.5mu \psi^{(\bar{\nu}l)}$
$\displaystyle +\mskip4mu c_{61}\,t^{\gamma}_{\rho\bar{\tau}}\mkern1.5mu
t^{\delta}_{\sigma\bar{\nu}}\mkern1.5mu d^{\beta\gamma\delta}\mkern1.5mu t^{a}_{k\bar{i}}\mkern1.5mu
\delta_{l\bar{g}}\,J^{\beta}\mkern1.5mu J^{(\rho\bar{i})}\mkern1.5mu J^{(\bar{\tau}k)}\mkern1.5mu
\psi^{(\sigma\bar{g})}\mkern1.5mu \psi^{(\bar{\nu}l)}$
$\displaystyle +\mskip4mu c_{62}\,t^{\gamma}_{\rho\bar{\tau}}\mkern1.5mu
t^{\delta}_{\sigma\bar{\nu}}\mkern1.5mu d^{\beta\gamma\delta}\mkern1.5mu t^{b}_{k\bar{i}}\mkern1.5mu
t^{c}_{l\bar{g}}\mkern1.5mu d^{abc}\,J^{\beta}\mkern1.5mu J^{(\rho\bar{i})}\mkern1.5mu
J^{(\bar{\tau}k)}\mkern1.5mu \psi^{(\sigma\bar{g})}\mkern1.5mu \psi^{(\bar{\nu}l)}$
$\displaystyle +\mskip4mu c_{63}\,t^{\gamma}_{\rho\bar{\tau}}\mkern1.5mu
t^{\delta}_{\sigma\bar{\nu}}\mkern1.5mu f^{\beta\gamma\delta}\mkern1.5mu t^{b}_{k\bar{i}}\mkern1.5mu
t^{c}_{l\bar{g}}\mkern1.5mu f^{abc}\,J^{\beta}\mkern1.5mu J^{(\rho\bar{i})}\mkern1.5mu
J^{(\bar{\tau}k)}\mkern1.5mu \psi^{(\sigma\bar{g})}\mkern1.5mu \psi^{(\bar{\nu}l)}$
$\displaystyle +\mskip4mu c_{64}\,\delta_{\beta\gamma}\,J^{\beta}\mkern1.5mu \partial J^{\gamma}\mkern1.5mu
J^{a}$
$\displaystyle +\mskip4mu c_{65}\,\delta_{\rho\bar{\tau}}\mkern1.5mu d^{\beta\gamma\delta}\mkern1.5mu
t^{a}_{k\bar{i}}\,J^{\beta}\mkern1.5mu J^{\gamma}\mkern1.5mu J^{\delta}\mkern1.5mu
\psi^{(\rho\bar{i})}\mkern1.5mu \psi^{(\bar{\tau}k)}$
$\displaystyle +\mskip4mu c_{66}\,t^{\omega}_{\rho\bar{\tau}}\mkern1.5mu \delta_{\beta\gamma}\mkern1.5mu
\delta_{\delta\omega}\mkern1.5mu t^{a}_{k\bar{i}}\,J^{\beta}\mkern1.5mu J^{\gamma}\mkern1.5mu
J^{\delta}\mkern1.5mu \psi^{(\rho\bar{i})}\mkern1.5mu \psi^{(\bar{\tau}k)}$
$\displaystyle +\mskip4mu c_{67}\,t^{\omega}_{\rho\bar{\tau}}\mkern1.5mu d^{\beta\gamma\eta}\mkern1.5mu
d^{\delta\omega\eta}\mkern1.5mu t^{a}_{k\bar{i}}\,J^{\beta}\mkern1.5mu J^{\gamma}\mkern1.5mu
J^{\delta}\mkern1.5mu \psi^{(\rho\bar{i})}\mkern1.5mu \psi^{(\bar{\tau}k)}$
$\displaystyle +\mskip4mu c_{68}\,\delta_{\beta\gamma}\,J^{\beta}\mkern1.5mu J^{\gamma}\mkern1.5mu \partial
J^{a}$
$\displaystyle +\mskip4mu c_{69}\,\delta_{\rho\bar{\tau}}\mkern1.5mu \delta_{\beta\gamma}\mkern1.5mu
\delta_{k\bar{i}}\,J^{\beta}\mkern1.5mu J^{\gamma}\mkern1.5mu J^{a}\mkern1.5mu
\psi^{(\rho\bar{i})}\mkern1.5mu \psi^{(\bar{\tau}k)}$
$\displaystyle +\mskip4mu c_{70}\,\delta_{\rho\bar{\tau}}\mkern1.5mu \delta_{\beta\gamma}\mkern1.5mu
t^{c}_{k\bar{i}}\mkern1.5mu d^{abc}\,J^{\beta}\mkern1.5mu J^{\gamma}\mkern1.5mu J^{b}\mkern1.5mu
\psi^{(\rho\bar{i})}\mkern1.5mu \psi^{(\bar{\tau}k)}$
$\displaystyle +\mskip4mu c_{71}\,\delta_{\rho\bar{\tau}}\mkern1.5mu \delta_{\beta\gamma}\mkern1.5mu
t^{c}_{k\bar{i}}\mkern1.5mu f^{abc}\,J^{\beta}\mkern1.5mu J^{\gamma}\mkern1.5mu J^{b}\mkern1.5mu
\psi^{(\rho\bar{i})}\mkern1.5mu \psi^{(\bar{\tau}k)}$
$\displaystyle +\mskip4mu c_{72}\,t^{\delta}_{\rho\bar{\tau}}\mkern1.5mu d^{\beta\gamma\delta}\mkern1.5mu
\delta_{k\bar{i}}\,J^{\beta}\mkern1.5mu J^{\gamma}\mkern1.5mu J^{a}\mkern1.5mu
\psi^{(\rho\bar{i})}\mkern1.5mu \psi^{(\bar{\tau}k)}$
$\displaystyle +\mskip4mu c_{73}\,t^{\delta}_{\rho\bar{\tau}}\mkern1.5mu d^{\beta\gamma\delta}\mkern1.5mu
t^{c}_{k\bar{i}}\mkern1.5mu d^{abc}\,J^{\beta}\mkern1.5mu J^{\gamma}\mkern1.5mu J^{b}\mkern1.5mu
\psi^{(\rho\bar{i})}\mkern1.5mu \psi^{(\bar{\tau}k)}$
$\displaystyle +\mskip4mu c_{74}\,t^{\delta}_{\rho\bar{\tau}}\mkern1.5mu d^{\beta\gamma\delta}\mkern1.5mu
t^{c}_{k\bar{i}}\mkern1.5mu f^{abc}\,J^{\beta}\mkern1.5mu J^{\gamma}\mkern1.5mu J^{b}\mkern1.5mu
\psi^{(\rho\bar{i})}\mkern1.5mu \psi^{(\bar{\tau}k)}$
$\displaystyle +\mskip4mu c_{75}\,t^{\gamma}_{\rho\bar{\tau}}\mkern1.5mu \delta_{\beta\gamma}\mkern1.5mu
\delta_{k\bar{i}}\mkern1.5mu d^{abc}\,J^{\beta}\mkern1.5mu J^{b}\mkern1.5mu J^{c}\mkern1.5mu
\psi^{(\rho\bar{i})}\mkern1.5mu \psi^{(\bar{\tau}k)}$
$\displaystyle +\mskip4mu c_{76}\,t^{\gamma}_{\rho\bar{\tau}}\mkern1.5mu \delta_{\beta\gamma}\mkern1.5mu
t^{r}_{k\bar{i}}\mkern1.5mu \delta_{cr}\,J^{\beta}\mkern1.5mu J^{a}\mkern1.5mu J^{c}\mkern1.5mu
\psi^{(\rho\bar{i})}\mkern1.5mu \psi^{(\bar{\tau}k)}$
$\displaystyle +\mskip4mu c_{77}\,t^{\gamma}_{\rho\bar{\tau}}\mkern1.5mu \delta_{\beta\gamma}\mkern1.5mu
t^{a}_{k\bar{i}}\mkern1.5mu \delta_{bc}\,J^{\beta}\mkern1.5mu J^{b}\mkern1.5mu J^{c}\mkern1.5mu
\psi^{(\rho\bar{i})}\mkern1.5mu \psi^{(\bar{\tau}k)}$
$\displaystyle +\mskip4mu c_{78}\,t^{\gamma}_{\rho\bar{\tau}}\mkern1.5mu \delta_{\beta\gamma}\mkern1.5mu
t^{r}_{k\bar{i}}\mkern1.5mu d^{abh}\mkern1.5mu d^{crh}\,J^{\beta}\mkern1.5mu J^{b}\mkern1.5mu
J^{c}\mkern1.5mu \psi^{(\rho\bar{i})}\mkern1.5mu \psi^{(\bar{\tau}k)}$
$\displaystyle +\mskip4mu c_{79}\,t^{\gamma}_{\rho\bar{\tau}}\mkern1.5mu \delta_{\beta\gamma}\mkern1.5mu
t^{r}_{k\bar{i}}\mkern1.5mu d^{arh}\mkern1.5mu d^{bch}\,J^{\beta}\mkern1.5mu J^{b}\mkern1.5mu
J^{c}\mkern1.5mu \psi^{(\rho\bar{i})}\mkern1.5mu \psi^{(\bar{\tau}k)}$
$\displaystyle +\mskip4mu c_{80}\,t^{\gamma}_{\rho\bar{\tau}}\mkern1.5mu \delta_{\beta\gamma}\mkern1.5mu
t^{r}_{k\bar{i}}\mkern1.5mu d^{abh}\mkern1.5mu f^{crh}\,J^{\beta}\mkern1.5mu J^{b}\mkern1.5mu
J^{c}\mkern1.5mu \psi^{(\rho\bar{i})}\mkern1.5mu \psi^{(\bar{\tau}k)}$
$\displaystyle +\mskip4mu c_{81}\,\delta_{\rho\bar{\tau}}\mkern1.5mu \delta_{k\bar{i}}\,\partial
J^{a}\mkern1.5mu J^{(\rho\bar{i})}\mkern1.5mu J^{(\bar{\tau}k)}$
$\displaystyle +\mskip4mu c_{82}\,\delta_{\rho\bar{\tau}}\mkern1.5mu t^{c}_{k\bar{i}}\mkern1.5mu
d^{abc}\,\partial J^{b}\mkern1.5mu J^{(\rho\bar{i})}\mkern1.5mu J^{(\bar{\tau}k)}$
$\displaystyle +\mskip4mu c_{83}\,\delta_{\rho\bar{\tau}}\mkern1.5mu t^{c}_{k\bar{i}}\mkern1.5mu
f^{abc}\,\partial J^{b}\mkern1.5mu J^{(\rho\bar{i})}\mkern1.5mu J^{(\bar{\tau}k)}$
$\displaystyle +\mskip4mu c_{84}\,\delta_{\rho\bar{\tau}}\mkern1.5mu \delta_{k\bar{i}}\,J^{a}\mkern1.5mu
\partial J^{(\rho\bar{i})}\mkern1.5mu J^{(\bar{\tau}k)}$
$\displaystyle +\mskip4mu c_{85}\,\delta_{\rho\bar{\tau}}\mkern1.5mu t^{c}_{k\bar{i}}\mkern1.5mu
d^{abc}\,J^{b}\mkern1.5mu \partial J^{(\rho\bar{i})}\mkern1.5mu J^{(\bar{\tau}k)}$
$\displaystyle +\mskip4mu c_{86}\,\delta_{\rho\bar{\tau}}\mkern1.5mu t^{c}_{k\bar{i}}\mkern1.5mu
f^{abc}\,J^{b}\mkern1.5mu \partial J^{(\rho\bar{i})}\mkern1.5mu J^{(\bar{\tau}k)}$
$\displaystyle +\mskip4mu c_{87}\,\delta_{\rho\bar{\tau}}\mkern1.5mu \delta_{k\bar{i}}\,J^{a}\mkern1.5mu
J^{(\rho\bar{i})}\mkern1.5mu \partial J^{(\bar{\tau}k)}$
$\displaystyle +\mskip4mu c_{88}\,\delta_{\rho\bar{\tau}}\mkern1.5mu t^{c}_{k\bar{i}}\mkern1.5mu
d^{abc}\,J^{b}\mkern1.5mu J^{(\rho\bar{i})}\mkern1.5mu \partial J^{(\bar{\tau}k)}$
$\displaystyle +\mskip4mu c_{89}\,\delta_{\rho\bar{\tau}}\mkern1.5mu t^{c}_{k\bar{i}}\mkern1.5mu
f^{abc}\,J^{b}\mkern1.5mu J^{(\rho\bar{i})}\mkern1.5mu \partial J^{(\bar{\tau}k)}$
$\displaystyle +\mskip4mu c_{90}\,\delta_{\rho\bar{\tau}}\mkern1.5mu \delta_{\sigma\bar{\nu}}\mkern1.5mu
\delta_{k\bar{i}}\mkern1.5mu \delta_{l\bar{g}}\,J^{a}\mkern1.5mu J^{(\rho\bar{i})}\mkern1.5mu
J^{(\bar{\tau}k)}\mkern1.5mu \psi^{(\sigma\bar{g})}\mkern1.5mu \psi^{(\bar{\nu}l)}$
$\displaystyle +\mskip4mu c_{91}\,\delta_{\rho\bar{\tau}}\mkern1.5mu \delta_{\sigma\bar{\nu}}\mkern1.5mu
\delta_{k\bar{i}}\mkern1.5mu t^{c}_{l\bar{g}}\mkern1.5mu d^{abc}\,J^{b}\mkern1.5mu
J^{(\rho\bar{i})}\mkern1.5mu J^{(\bar{\tau}k)}\mkern1.5mu \psi^{(\sigma\bar{g})}\mkern1.5mu
\psi^{(\bar{\nu}l)}$
$\displaystyle +\mskip4mu c_{92}\,\delta_{\rho\bar{\tau}}\mkern1.5mu \delta_{\sigma\bar{\nu}}\mkern1.5mu
\delta_{k\bar{i}}\mkern1.5mu t^{c}_{l\bar{g}}\mkern1.5mu f^{abc}\,J^{b}\mkern1.5mu
J^{(\rho\bar{i})}\mkern1.5mu J^{(\bar{\tau}k)}\mkern1.5mu \psi^{(\sigma\bar{g})}\mkern1.5mu
\psi^{(\bar{\nu}l)}$
$\displaystyle +\mskip4mu c_{93}\,\delta_{\rho\bar{\tau}}\mkern1.5mu \delta_{\sigma\bar{\nu}}\mkern1.5mu
t^{c}_{k\bar{i}}\mkern1.5mu \delta_{l\bar{g}}\mkern1.5mu d^{abc}\,J^{b}\mkern1.5mu
J^{(\rho\bar{i})}\mkern1.5mu J^{(\bar{\tau}k)}\mkern1.5mu \psi^{(\sigma\bar{g})}\mkern1.5mu
\psi^{(\bar{\nu}l)}$
$\displaystyle +\mskip4mu c_{94}\,\delta_{\rho\bar{\tau}}\mkern1.5mu \delta_{\sigma\bar{\nu}}\mkern1.5mu
t^{c}_{k\bar{i}}\mkern1.5mu \delta_{l\bar{g}}\mkern1.5mu f^{abc}\,J^{b}\mkern1.5mu
J^{(\rho\bar{i})}\mkern1.5mu J^{(\bar{\tau}k)}\mkern1.5mu \psi^{(\sigma\bar{g})}\mkern1.5mu
\psi^{(\bar{\nu}l)}$
$\displaystyle +\mskip4mu c_{95}\,\delta_{\rho\bar{\tau}}\mkern1.5mu \delta_{\sigma\bar{\nu}}\mkern1.5mu
t^{c}_{k\bar{i}}\mkern1.5mu t^{r}_{l\bar{g}}\mkern1.5mu \delta_{cr}\,J^{a}\mkern1.5mu
J^{(\rho\bar{i})}\mkern1.5mu J^{(\bar{\tau}k)}\mkern1.5mu \psi^{(\sigma\bar{g})}\mkern1.5mu
\psi^{(\bar{\nu}l)}$
$\displaystyle +\mskip4mu c_{96}\,\delta_{\rho\bar{\tau}}\mkern1.5mu \delta_{\sigma\bar{\nu}}\mkern1.5mu
t^{a}_{k\bar{i}}\mkern1.5mu t^{r}_{l\bar{g}}\mkern1.5mu \delta_{br}\,J^{b}\mkern1.5mu
J^{(\rho\bar{i})}\mkern1.5mu J^{(\bar{\tau}k)}\mkern1.5mu \psi^{(\sigma\bar{g})}\mkern1.5mu
\psi^{(\bar{\nu}l)}$
$\displaystyle +\mskip4mu c_{97}\,\delta_{\rho\bar{\tau}}\mkern1.5mu \delta_{\sigma\bar{\nu}}\mkern1.5mu
t^{c}_{k\bar{i}}\mkern1.5mu t^{a}_{l\bar{g}}\mkern1.5mu \delta_{bc}\,J^{b}\mkern1.5mu
J^{(\rho\bar{i})}\mkern1.5mu J^{(\bar{\tau}k)}\mkern1.5mu \psi^{(\sigma\bar{g})}\mkern1.5mu
\psi^{(\bar{\nu}l)}$
$\displaystyle +\mskip4mu c_{98}\,\delta_{\rho\bar{\tau}}\mkern1.5mu \delta_{\sigma\bar{\nu}}\mkern1.5mu
t^{c}_{k\bar{i}}\mkern1.5mu t^{r}_{l\bar{g}}\mkern1.5mu d^{abh}\mkern1.5mu d^{crh}\,J^{b}\mkern1.5mu
J^{(\rho\bar{i})}\mkern1.5mu J^{(\bar{\tau}k)}\mkern1.5mu \psi^{(\sigma\bar{g})}\mkern1.5mu
\psi^{(\bar{\nu}l)}$
$\displaystyle +\mskip4mu c_{99}\,\delta_{\rho\bar{\tau}}\mkern1.5mu \delta_{\sigma\bar{\nu}}\mkern1.5mu
t^{c}_{k\bar{i}}\mkern1.5mu t^{r}_{l\bar{g}}\mkern1.5mu d^{ach}\mkern1.5mu d^{brh}\,J^{b}\mkern1.5mu
J^{(\rho\bar{i})}\mkern1.5mu J^{(\bar{\tau}k)}\mkern1.5mu \psi^{(\sigma\bar{g})}\mkern1.5mu
\psi^{(\bar{\nu}l)}$
$\displaystyle +\mskip4mu c_{100}\,\delta_{\rho\bar{\tau}}\mkern1.5mu \delta_{\sigma\bar{\nu}}\mkern1.5mu
t^{c}_{k\bar{i}}\mkern1.5mu t^{r}_{l\bar{g}}\mkern1.5mu d^{arh}\mkern1.5mu d^{bch}\,J^{b}\mkern1.5mu
J^{(\rho\bar{i})}\mkern1.5mu J^{(\bar{\tau}k)}\mkern1.5mu \psi^{(\sigma\bar{g})}\mkern1.5mu
\psi^{(\bar{\nu}l)}$
$\displaystyle +\mskip4mu c_{101}\,\delta_{\rho\bar{\tau}}\mkern1.5mu \delta_{\sigma\bar{\nu}}\mkern1.5mu
t^{c}_{k\bar{i}}\mkern1.5mu t^{r}_{l\bar{g}}\mkern1.5mu d^{abh}\mkern1.5mu f^{crh}\,J^{b}\mkern1.5mu
J^{(\rho\bar{i})}\mkern1.5mu J^{(\bar{\tau}k)}\mkern1.5mu \psi^{(\sigma\bar{g})}\mkern1.5mu
\psi^{(\bar{\nu}l)}$
$\displaystyle +\mskip4mu c_{102}\,\delta_{\rho\bar{\tau}}\mkern1.5mu \delta_{\sigma\bar{\nu}}\mkern1.5mu
t^{c}_{k\bar{i}}\mkern1.5mu t^{r}_{l\bar{g}}\mkern1.5mu d^{ach}\mkern1.5mu f^{brh}\,J^{b}\mkern1.5mu
J^{(\rho\bar{i})}\mkern1.5mu J^{(\bar{\tau}k)}\mkern1.5mu \psi^{(\sigma\bar{g})}\mkern1.5mu
\psi^{(\bar{\nu}l)}$
$\displaystyle +\mskip4mu c_{103}\,\delta_{\rho\bar{\tau}}\mkern1.5mu \delta_{\sigma\bar{\nu}}\mkern1.5mu
t^{c}_{k\bar{i}}\mkern1.5mu t^{r}_{l\bar{g}}\mkern1.5mu d^{arh}\mkern1.5mu f^{bch}\,J^{b}\mkern1.5mu
J^{(\rho\bar{i})}\mkern1.5mu J^{(\bar{\tau}k)}\mkern1.5mu \psi^{(\sigma\bar{g})}\mkern1.5mu
\psi^{(\bar{\nu}l)}$
$\displaystyle +\mskip4mu c_{104}\,t^{\beta}_{\rho\bar{\tau}}\mkern1.5mu
t^{\gamma}_{\sigma\bar{\nu}}\mkern1.5mu \delta_{\beta\gamma}\mkern1.5mu \delta_{k\bar{i}}\mkern1.5mu
\delta_{l\bar{g}}\,J^{a}\mkern1.5mu J^{(\rho\bar{i})}\mkern1.5mu J^{(\bar{\tau}k)}\mkern1.5mu
\psi^{(\sigma\bar{g})}\mkern1.5mu \psi^{(\bar{\nu}l)}$
$\displaystyle +\mskip4mu c_{105}\,t^{\beta}_{\rho\bar{\tau}}\mkern1.5mu
t^{\gamma}_{\sigma\bar{\nu}}\mkern1.5mu \delta_{\beta\gamma}\mkern1.5mu \delta_{k\bar{i}}\mkern1.5mu
t^{c}_{l\bar{g}}\mkern1.5mu d^{abc}\,J^{b}\mkern1.5mu J^{(\rho\bar{i})}\mkern1.5mu
J^{(\bar{\tau}k)}\mkern1.5mu \psi^{(\sigma\bar{g})}\mkern1.5mu \psi^{(\bar{\nu}l)}$
$\displaystyle +\mskip4mu c_{106}\,t^{\beta}_{\rho\bar{\tau}}\mkern1.5mu
t^{\gamma}_{\sigma\bar{\nu}}\mkern1.5mu \delta_{\beta\gamma}\mkern1.5mu \delta_{k\bar{i}}\mkern1.5mu
t^{c}_{l\bar{g}}\mkern1.5mu f^{abc}\,J^{b}\mkern1.5mu J^{(\rho\bar{i})}\mkern1.5mu
J^{(\bar{\tau}k)}\mkern1.5mu \psi^{(\sigma\bar{g})}\mkern1.5mu \psi^{(\bar{\nu}l)}$
$\displaystyle +\mskip4mu c_{107}\,t^{\beta}_{\rho\bar{\tau}}\mkern1.5mu
t^{\gamma}_{\sigma\bar{\nu}}\mkern1.5mu \delta_{\beta\gamma}\mkern1.5mu t^{c}_{k\bar{i}}\mkern1.5mu
\delta_{l\bar{g}}\mkern1.5mu d^{abc}\,J^{b}\mkern1.5mu J^{(\rho\bar{i})}\mkern1.5mu
J^{(\bar{\tau}k)}\mkern1.5mu \psi^{(\sigma\bar{g})}\mkern1.5mu \psi^{(\bar{\nu}l)}$
$\displaystyle +\mskip4mu c_{108}\,t^{\beta}_{\rho\bar{\tau}}\mkern1.5mu
t^{\gamma}_{\sigma\bar{\nu}}\mkern1.5mu \delta_{\beta\gamma}\mkern1.5mu t^{c}_{k\bar{i}}\mkern1.5mu
\delta_{l\bar{g}}\mkern1.5mu f^{abc}\,J^{b}\mkern1.5mu J^{(\rho\bar{i})}\mkern1.5mu
J^{(\bar{\tau}k)}\mkern1.5mu \psi^{(\sigma\bar{g})}\mkern1.5mu \psi^{(\bar{\nu}l)}$
$\displaystyle +\mskip4mu c_{109}\,t^{\beta}_{\rho\bar{\tau}}\mkern1.5mu
t^{\gamma}_{\sigma\bar{\nu}}\mkern1.5mu \delta_{\beta\gamma}\mkern1.5mu t^{c}_{k\bar{i}}\mkern1.5mu
t^{r}_{l\bar{g}}\mkern1.5mu \delta_{cr}\,J^{a}\mkern1.5mu J^{(\rho\bar{i})}\mkern1.5mu
J^{(\bar{\tau}k)}\mkern1.5mu \psi^{(\sigma\bar{g})}\mkern1.5mu \psi^{(\bar{\nu}l)}$
$\displaystyle +\mskip4mu c_{110}\,t^{\beta}_{\rho\bar{\tau}}\mkern1.5mu
t^{\gamma}_{\sigma\bar{\nu}}\mkern1.5mu \delta_{\beta\gamma}\mkern1.5mu t^{a}_{k\bar{i}}\mkern1.5mu
t^{r}_{l\bar{g}}\mkern1.5mu \delta_{br}\,J^{b}\mkern1.5mu J^{(\rho\bar{i})}\mkern1.5mu
J^{(\bar{\tau}k)}\mkern1.5mu \psi^{(\sigma\bar{g})}\mkern1.5mu \psi^{(\bar{\nu}l)}$
$\displaystyle +\mskip4mu c_{111}\,t^{\beta}_{\rho\bar{\tau}}\mkern1.5mu
t^{\gamma}_{\sigma\bar{\nu}}\mkern1.5mu \delta_{\beta\gamma}\mkern1.5mu t^{c}_{k\bar{i}}\mkern1.5mu
t^{a}_{l\bar{g}}\mkern1.5mu \delta_{bc}\,J^{b}\mkern1.5mu J^{(\rho\bar{i})}\mkern1.5mu
J^{(\bar{\tau}k)}\mkern1.5mu \psi^{(\sigma\bar{g})}\mkern1.5mu \psi^{(\bar{\nu}l)}$
$\displaystyle +\mskip4mu c_{112}\,t^{\beta}_{\rho\bar{\tau}}\mkern1.5mu
t^{\gamma}_{\sigma\bar{\nu}}\mkern1.5mu \delta_{\beta\gamma}\mkern1.5mu t^{c}_{k\bar{i}}\mkern1.5mu
t^{r}_{l\bar{g}}\mkern1.5mu d^{abh}\mkern1.5mu d^{crh}\,J^{b}\mkern1.5mu J^{(\rho\bar{i})}\mkern1.5mu
J^{(\bar{\tau}k)}\mkern1.5mu \psi^{(\sigma\bar{g})}\mkern1.5mu \psi^{(\bar{\nu}l)}$
$\displaystyle +\mskip4mu c_{113}\,t^{\beta}_{\rho\bar{\tau}}\mkern1.5mu
t^{\gamma}_{\sigma\bar{\nu}}\mkern1.5mu \delta_{\beta\gamma}\mkern1.5mu t^{c}_{k\bar{i}}\mkern1.5mu
t^{r}_{l\bar{g}}\mkern1.5mu d^{ach}\mkern1.5mu d^{brh}\,J^{b}\mkern1.5mu J^{(\rho\bar{i})}\mkern1.5mu
J^{(\bar{\tau}k)}\mkern1.5mu \psi^{(\sigma\bar{g})}\mkern1.5mu \psi^{(\bar{\nu}l)}$
$\displaystyle +\mskip4mu c_{114}\,t^{\beta}_{\rho\bar{\tau}}\mkern1.5mu
t^{\gamma}_{\sigma\bar{\nu}}\mkern1.5mu \delta_{\beta\gamma}\mkern1.5mu t^{c}_{k\bar{i}}\mkern1.5mu
t^{r}_{l\bar{g}}\mkern1.5mu d^{arh}\mkern1.5mu d^{bch}\,J^{b}\mkern1.5mu J^{(\rho\bar{i})}\mkern1.5mu
J^{(\bar{\tau}k)}\mkern1.5mu \psi^{(\sigma\bar{g})}\mkern1.5mu \psi^{(\bar{\nu}l)}$
$\displaystyle +\mskip4mu c_{115}\,t^{\beta}_{\rho\bar{\tau}}\mkern1.5mu
t^{\gamma}_{\sigma\bar{\nu}}\mkern1.5mu \delta_{\beta\gamma}\mkern1.5mu t^{c}_{k\bar{i}}\mkern1.5mu
t^{r}_{l\bar{g}}\mkern1.5mu d^{ach}\mkern1.5mu f^{brh}\,J^{b}\mkern1.5mu J^{(\rho\bar{i})}\mkern1.5mu
J^{(\bar{\tau}k)}\mkern1.5mu \psi^{(\sigma\bar{g})}\mkern1.5mu \psi^{(\bar{\nu}l)}$
$\displaystyle +\mskip4mu c_{116}\,t^{\beta}_{\rho\bar{\tau}}\mkern1.5mu
t^{\gamma}_{\sigma\bar{\nu}}\mkern1.5mu \delta_{\beta\gamma}\mkern1.5mu t^{c}_{k\bar{i}}\mkern1.5mu
t^{r}_{l\bar{g}}\mkern1.5mu d^{arh}\mkern1.5mu f^{bch}\,J^{b}\mkern1.5mu J^{(\rho\bar{i})}\mkern1.5mu
J^{(\bar{\tau}k)}\mkern1.5mu \psi^{(\sigma\bar{g})}\mkern1.5mu \psi^{(\bar{\nu}l)}$
$\displaystyle +\mskip4mu c_{117}\,\delta_{cr}\,J^{a}\mkern1.5mu J^{c}\mkern1.5mu \partial J^{r}$
$\displaystyle +\mskip4mu c_{118}\,\delta_{bc}\,J^{b}\mkern1.5mu J^{c}\mkern1.5mu \partial J^{a}$
$\displaystyle +\mskip4mu c_{119}\,d^{abh}\mkern1.5mu d^{crh}\,J^{b}\mkern1.5mu J^{c}\mkern1.5mu \partial
J^{r}$
$\displaystyle +\mskip4mu c_{120}\,d^{arh}\mkern1.5mu d^{bch}\,J^{b}\mkern1.5mu J^{c}\mkern1.5mu \partial
J^{r}$
$\displaystyle +\mskip4mu c_{121}\,d^{abh}\mkern1.5mu f^{crh}\,J^{b}\mkern1.5mu J^{c}\mkern1.5mu \partial
J^{r}$
$\displaystyle +\mskip4mu c_{122}\,\delta_{\rho\bar{\tau}}\mkern1.5mu \delta_{k\bar{i}}\mkern1.5mu
\delta_{cr}\,J^{a}\mkern1.5mu J^{c}\mkern1.5mu J^{r}\mkern1.5mu \psi^{(\rho\bar{i})}\mkern1.5mu
\psi^{(\bar{\tau}k)}$
$\displaystyle +\mskip4mu c_{123}\,\delta_{\rho\bar{\tau}}\mkern1.5mu \delta_{k\bar{i}}\mkern1.5mu
d^{abh}\mkern1.5mu d^{crh}\,J^{b}\mkern1.5mu J^{c}\mkern1.5mu J^{r}\mkern1.5mu
\psi^{(\rho\bar{i})}\mkern1.5mu \psi^{(\bar{\tau}k)}$
$\displaystyle +\mskip4mu c_{124}\,\delta_{\rho\bar{\tau}}\mkern1.5mu t^{h}_{k\bar{i}}\mkern1.5mu
d^{crh}\,J^{a}\mkern1.5mu J^{c}\mkern1.5mu J^{r}\mkern1.5mu \psi^{(\rho\bar{i})}\mkern1.5mu
\psi^{(\bar{\tau}k)}$
$\displaystyle +\mskip4mu c_{125}\,\delta_{\rho\bar{\tau}}\mkern1.5mu t^{h}_{k\bar{i}}\mkern1.5mu
\delta_{bc}\mkern1.5mu d^{arh}\,J^{b}\mkern1.5mu J^{c}\mkern1.5mu J^{r}\mkern1.5mu
\psi^{(\rho\bar{i})}\mkern1.5mu \psi^{(\bar{\tau}k)}$
$\displaystyle +\mskip4mu c_{126}\,\delta_{\rho\bar{\tau}}\mkern1.5mu t^{h}_{k\bar{i}}\mkern1.5mu
\delta_{bc}\mkern1.5mu f^{arh}\,J^{b}\mkern1.5mu J^{c}\mkern1.5mu J^{r}\mkern1.5mu
\psi^{(\rho\bar{i})}\mkern1.5mu \psi^{(\bar{\tau}k)}$
$\displaystyle +\mskip4mu c_{127}\,\delta_{\rho\bar{\tau}}\mkern1.5mu t^{h}_{k\bar{i}}\mkern1.5mu
\delta_{bh}\mkern1.5mu d^{acr}\,J^{b}\mkern1.5mu J^{c}\mkern1.5mu J^{r}\mkern1.5mu
\psi^{(\rho\bar{i})}\mkern1.5mu \psi^{(\bar{\tau}k)}$
$\displaystyle +\mskip4mu c_{128}\,\delta_{\rho\bar{\tau}}\mkern1.5mu t^{h}_{k\bar{i}}\mkern1.5mu
d^{abe}\mkern1.5mu d^{eco}\mkern1.5mu d^{orh}\,J^{b}\mkern1.5mu J^{c}\mkern1.5mu J^{r}\mkern1.5mu
\psi^{(\rho\bar{i})}\mkern1.5mu \psi^{(\bar{\tau}k)}$
$\displaystyle +\mskip4mu c_{129}\,\delta_{\rho\bar{\tau}}\mkern1.5mu t^{h}_{k\bar{i}}\mkern1.5mu
d^{abe}\mkern1.5mu d^{eco}\mkern1.5mu f^{orh}\,J^{b}\mkern1.5mu J^{c}\mkern1.5mu J^{r}\mkern1.5mu
\psi^{(\rho\bar{i})}\mkern1.5mu \psi^{(\bar{\tau}k)}$
$\displaystyle +\mskip4mu c_{130}\,\delta_{\rho\bar{\tau}}\mkern1.5mu t^{h}_{k\bar{i}}\mkern1.5mu
d^{abe}\mkern1.5mu f^{eco}\mkern1.5mu f^{orh}\,J^{b}\mkern1.5mu J^{c}\mkern1.5mu J^{r}\mkern1.5mu
\psi^{(\rho\bar{i})}\mkern1.5mu \psi^{(\bar{\tau}k)}$
$\displaystyle +\mskip4mu c_{131}\,\delta_{\rho\bar{\tau}}\mkern1.5mu t^{h}_{k\bar{i}}\mkern1.5mu
f^{abe}\mkern1.5mu f^{eco}\mkern1.5mu f^{orh}\,J^{b}\mkern1.5mu J^{c}\mkern1.5mu J^{r}\mkern1.5mu
\psi^{(\rho\bar{i})}\mkern1.5mu \psi^{(\bar{\tau}k)}$
$\displaystyle +\mskip4mu c_{132}\,\partial^{2}J^{u(1)}\mkern1.5mu J^{a}$
$\displaystyle +\mskip4mu c_{133}\,t^{\gamma}_{\rho\bar{\tau}}\mkern1.5mu \delta_{\beta\gamma}\mkern1.5mu
t^{a}_{k\bar{i}}\,\partial J^{u(1)}\mkern1.5mu J^{\beta}\mkern1.5mu \psi^{(\rho\bar{i})}\mkern1.5mu
\psi^{(\bar{\tau}k)}$
$\displaystyle +\mskip4mu c_{134}\,\partial J^{u(1)}\mkern1.5mu \partial J^{a}$
$\displaystyle +\mskip4mu c_{135}\,\delta_{\rho\bar{\tau}}\mkern1.5mu \delta_{k\bar{i}}\,\partial
J^{u(1)}\mkern1.5mu J^{a}\mkern1.5mu \psi^{(\rho\bar{i})}\mkern1.5mu \psi^{(\bar{\tau}k)}$
$\displaystyle +\mskip4mu c_{136}\,\delta_{\rho\bar{\tau}}\mkern1.5mu t^{c}_{k\bar{i}}\mkern1.5mu
d^{abc}\,\partial J^{u(1)}\mkern1.5mu J^{b}\mkern1.5mu \psi^{(\rho\bar{i})}\mkern1.5mu \psi^{(\bar{\tau}k)}$
$\displaystyle +\mskip4mu c_{137}\,\delta_{\rho\bar{\tau}}\mkern1.5mu t^{c}_{k\bar{i}}\mkern1.5mu
f^{abc}\,\partial J^{u(1)}\mkern1.5mu J^{b}\mkern1.5mu \psi^{(\rho\bar{i})}\mkern1.5mu \psi^{(\bar{\tau}k)}$
$\displaystyle +\mskip4mu c_{138}\,\delta_{\rho\bar{\tau}}\mkern1.5mu t^{a}_{k\bar{i}}\,J^{u(1)}\mkern1.5mu
\partial J^{u(1)}\mkern1.5mu \psi^{(\rho\bar{i})}\mkern1.5mu \psi^{(\bar{\tau}k)}$
$\displaystyle +\mskip4mu c_{139}\,\delta_{\rho\bar{\tau}}\mkern1.5mu t^{a}_{k\bar{i}}\,J^{u(1)}\mkern1.5mu
J^{u(1)}\mkern1.5mu \partial \psi^{(\rho\bar{i})}\mkern1.5mu \psi^{(\bar{\tau}k)}$
$\displaystyle +\mskip4mu c_{140}\,\delta_{\rho\bar{\tau}}\mkern1.5mu t^{a}_{k\bar{i}}\,J^{u(1)}\mkern1.5mu
J^{u(1)}\mkern1.5mu \psi^{(\rho\bar{i})}\mkern1.5mu \partial \psi^{(\bar{\tau}k)}$
$\displaystyle +\mskip4mu c_{141}\,\delta_{\rho\bar{\tau}}\mkern1.5mu \delta_{\sigma\bar{\nu}}\mkern1.5mu
\delta_{k\bar{i}}\mkern1.5mu t^{a}_{l\bar{g}}\,J^{u(1)}\mkern1.5mu J^{u(1)}\mkern1.5mu
\psi^{(\rho\bar{i})}\mkern1.5mu \psi^{(\sigma\bar{g})}\mkern1.5mu \psi^{(\bar{\tau}k)}\mkern1.5mu
\psi^{(\bar{\nu}l)}$
$\displaystyle +\mskip4mu c_{142}\,\delta_{\rho\bar{\tau}}\mkern1.5mu \delta_{\sigma\bar{\nu}}\mkern1.5mu
t^{b}_{k\bar{i}}\mkern1.5mu t^{c}_{l\bar{g}}\mkern1.5mu d^{abc}\,J^{u(1)}\mkern1.5mu J^{u(1)}\mkern1.5mu
\psi^{(\rho\bar{i})}\mkern1.5mu \psi^{(\sigma\bar{g})}\mkern1.5mu \psi^{(\bar{\tau}k)}\mkern1.5mu
\psi^{(\bar{\nu}l)}$
$\displaystyle +\mskip4mu c_{143}\,t^{\gamma}_{\rho\bar{\tau}}\mkern1.5mu \delta_{\beta\gamma}\mkern1.5mu
t^{a}_{k\bar{i}}\,J^{u(1)}\mkern1.5mu \partial J^{\beta}\mkern1.5mu \psi^{(\rho\bar{i})}\mkern1.5mu
\psi^{(\bar{\tau}k)}$
$\displaystyle +\mskip4mu c_{144}\,t^{\gamma}_{\rho\bar{\tau}}\mkern1.5mu \delta_{\beta\gamma}\mkern1.5mu
t^{a}_{k\bar{i}}\,J^{u(1)}\mkern1.5mu J^{\beta}\mkern1.5mu \partial \psi^{(\rho\bar{i})}\mkern1.5mu
\psi^{(\bar{\tau}k)}$
$\displaystyle +\mskip4mu c_{145}\,t^{\gamma}_{\rho\bar{\tau}}\mkern1.5mu \delta_{\beta\gamma}\mkern1.5mu
t^{a}_{k\bar{i}}\,J^{u(1)}\mkern1.5mu J^{\beta}\mkern1.5mu \psi^{(\rho\bar{i})}\mkern1.5mu \partial
\psi^{(\bar{\tau}k)}$
$\displaystyle +\mskip4mu c_{146}\,\delta_{\rho\bar{\tau}}\mkern1.5mu
t^{\gamma}_{\sigma\bar{\nu}}\mkern1.5mu \delta_{\beta\gamma}\mkern1.5mu \delta_{k\bar{i}}\mkern1.5mu
t^{a}_{l\bar{g}}\,J^{u(1)}\mkern1.5mu J^{\beta}\mkern1.5mu \psi^{(\rho\bar{i})}\mkern1.5mu
\psi^{(\sigma\bar{g})}\mkern1.5mu \psi^{(\bar{\tau}k)}\mkern1.5mu \psi^{(\bar{\nu}l)}$
$\displaystyle +\mskip4mu c_{147}\,\delta_{\rho\bar{\tau}}\mkern1.5mu
t^{\gamma}_{\sigma\bar{\nu}}\mkern1.5mu \delta_{\beta\gamma}\mkern1.5mu t^{a}_{k\bar{i}}\mkern1.5mu
\delta_{l\bar{g}}\,J^{u(1)}\mkern1.5mu J^{\beta}\mkern1.5mu \psi^{(\rho\bar{i})}\mkern1.5mu
\psi^{(\sigma\bar{g})}\mkern1.5mu \psi^{(\bar{\tau}k)}\mkern1.5mu \psi^{(\bar{\nu}l)}$
$\displaystyle +\mskip4mu c_{148}\,\delta_{\rho\bar{\tau}}\mkern1.5mu
t^{\gamma}_{\sigma\bar{\nu}}\mkern1.5mu \delta_{\beta\gamma}\mkern1.5mu t^{b}_{k\bar{i}}\mkern1.5mu
t^{c}_{l\bar{g}}\mkern1.5mu d^{abc}\,J^{u(1)}\mkern1.5mu J^{\beta}\mkern1.5mu
\psi^{(\rho\bar{i})}\mkern1.5mu \psi^{(\sigma\bar{g})}\mkern1.5mu \psi^{(\bar{\tau}k)}\mkern1.5mu
\psi^{(\bar{\nu}l)}$
$\displaystyle +\mskip4mu c_{149}\,\delta_{\rho\bar{\tau}}\mkern1.5mu
t^{\gamma}_{\sigma\bar{\nu}}\mkern1.5mu \delta_{\beta\gamma}\mkern1.5mu t^{b}_{k\bar{i}}\mkern1.5mu
t^{c}_{l\bar{g}}\mkern1.5mu f^{abc}\,J^{u(1)}\mkern1.5mu J^{\beta}\mkern1.5mu
\psi^{(\rho\bar{i})}\mkern1.5mu \psi^{(\sigma\bar{g})}\mkern1.5mu \psi^{(\bar{\tau}k)}\mkern1.5mu
\psi^{(\bar{\nu}l)}$
$\displaystyle +\mskip4mu c_{150}\,J^{u(1)}\mkern1.5mu \partial^{2}J^{a}$
$\displaystyle +\mskip4mu c_{151}\,\delta_{\rho\bar{\tau}}\mkern1.5mu \delta_{k\bar{i}}\,J^{u(1)}\mkern1.5mu
\partial J^{a}\mkern1.5mu \psi^{(\rho\bar{i})}\mkern1.5mu \psi^{(\bar{\tau}k)}$
$\displaystyle +\mskip4mu c_{152}\,\delta_{\rho\bar{\tau}}\mkern1.5mu t^{c}_{k\bar{i}}\mkern1.5mu
d^{abc}\,J^{u(1)}\mkern1.5mu \partial J^{b}\mkern1.5mu \psi^{(\rho\bar{i})}\mkern1.5mu \psi^{(\bar{\tau}k)}$
$\displaystyle +\mskip4mu c_{153}\,\delta_{\rho\bar{\tau}}\mkern1.5mu t^{c}_{k\bar{i}}\mkern1.5mu
f^{abc}\,J^{u(1)}\mkern1.5mu \partial J^{b}\mkern1.5mu \psi^{(\rho\bar{i})}\mkern1.5mu \psi^{(\bar{\tau}k)}$
$\displaystyle +\mskip4mu c_{154}\,\delta_{\rho\bar{\tau}}\mkern1.5mu \delta_{k\bar{i}}\,J^{u(1)}\mkern1.5mu
J^{a}\mkern1.5mu \partial \psi^{(\rho\bar{i})}\mkern1.5mu \psi^{(\bar{\tau}k)}$
$\displaystyle +\mskip4mu c_{155}\,\delta_{\rho\bar{\tau}}\mkern1.5mu t^{c}_{k\bar{i}}\mkern1.5mu
d^{abc}\,J^{u(1)}\mkern1.5mu J^{b}\mkern1.5mu \partial \psi^{(\rho\bar{i})}\mkern1.5mu \psi^{(\bar{\tau}k)}$
$\displaystyle +\mskip4mu c_{156}\,\delta_{\rho\bar{\tau}}\mkern1.5mu t^{c}_{k\bar{i}}\mkern1.5mu
f^{abc}\,J^{u(1)}\mkern1.5mu J^{b}\mkern1.5mu \partial \psi^{(\rho\bar{i})}\mkern1.5mu \psi^{(\bar{\tau}k)}$
$\displaystyle +\mskip4mu c_{157}\,\delta_{\rho\bar{\tau}}\mkern1.5mu \delta_{k\bar{i}}\,J^{u(1)}\mkern1.5mu
J^{a}\mkern1.5mu \psi^{(\rho\bar{i})}\mkern1.5mu \partial \psi^{(\bar{\tau}k)}$
$\displaystyle +\mskip4mu c_{158}\,\delta_{\rho\bar{\tau}}\mkern1.5mu t^{c}_{k\bar{i}}\mkern1.5mu
d^{abc}\,J^{u(1)}\mkern1.5mu J^{b}\mkern1.5mu \psi^{(\rho\bar{i})}\mkern1.5mu \partial \psi^{(\bar{\tau}k)}$
$\displaystyle +\mskip4mu c_{159}\,\delta_{\rho\bar{\tau}}\mkern1.5mu t^{c}_{k\bar{i}}\mkern1.5mu
f^{abc}\,J^{u(1)}\mkern1.5mu J^{b}\mkern1.5mu \psi^{(\rho\bar{i})}\mkern1.5mu \partial \psi^{(\bar{\tau}k)}$
$\displaystyle +\mskip4mu c_{160}\,\delta_{\rho\bar{\tau}}\mkern1.5mu \delta_{\sigma\bar{\nu}}\mkern1.5mu
\delta_{k\bar{i}}\mkern1.5mu \delta_{l\bar{g}}\,J^{u(1)}\mkern1.5mu J^{a}\mkern1.5mu
\psi^{(\rho\bar{i})}\mkern1.5mu \psi^{(\sigma\bar{g})}\mkern1.5mu \psi^{(\bar{\tau}k)}\mkern1.5mu
\psi^{(\bar{\nu}l)}$
$\displaystyle +\mskip4mu c_{161}\,\delta_{\rho\bar{\tau}}\mkern1.5mu \delta_{\sigma\bar{\nu}}\mkern1.5mu
\delta_{k\bar{i}}\mkern1.5mu t^{c}_{l\bar{g}}\mkern1.5mu d^{abc}\,J^{u(1)}\mkern1.5mu J^{b}\mkern1.5mu
\psi^{(\rho\bar{i})}\mkern1.5mu \psi^{(\sigma\bar{g})}\mkern1.5mu \psi^{(\bar{\tau}k)}\mkern1.5mu
\psi^{(\bar{\nu}l)}$
$\displaystyle +\mskip4mu c_{162}\,\delta_{\rho\bar{\tau}}\mkern1.5mu \delta_{\sigma\bar{\nu}}\mkern1.5mu
\delta_{k\bar{i}}\mkern1.5mu t^{c}_{l\bar{g}}\mkern1.5mu f^{abc}\,J^{u(1)}\mkern1.5mu J^{b}\mkern1.5mu
\psi^{(\rho\bar{i})}\mkern1.5mu \psi^{(\sigma\bar{g})}\mkern1.5mu \psi^{(\bar{\tau}k)}\mkern1.5mu
\psi^{(\bar{\nu}l)}$
$\displaystyle +\mskip4mu c_{163}\,\delta_{\rho\bar{\tau}}\mkern1.5mu \delta_{\sigma\bar{\nu}}\mkern1.5mu
t^{c}_{k\bar{i}}\mkern1.5mu t^{r}_{l\bar{g}}\mkern1.5mu \delta_{cr}\,J^{u(1)}\mkern1.5mu J^{a}\mkern1.5mu
\psi^{(\rho\bar{i})}\mkern1.5mu \psi^{(\sigma\bar{g})}\mkern1.5mu \psi^{(\bar{\tau}k)}\mkern1.5mu
\psi^{(\bar{\nu}l)}$
$\displaystyle +\mskip4mu c_{164}\,\delta_{\rho\bar{\tau}}\mkern1.5mu \delta_{\sigma\bar{\nu}}\mkern1.5mu
t^{a}_{k\bar{i}}\mkern1.5mu t^{r}_{l\bar{g}}\mkern1.5mu \delta_{br}\,J^{u(1)}\mkern1.5mu J^{b}\mkern1.5mu
\psi^{(\rho\bar{i})}\mkern1.5mu \psi^{(\sigma\bar{g})}\mkern1.5mu \psi^{(\bar{\tau}k)}\mkern1.5mu
\psi^{(\bar{\nu}l)}$
$\displaystyle +\mskip4mu c_{165}\,\delta_{\rho\bar{\tau}}\mkern1.5mu \delta_{\sigma\bar{\nu}}\mkern1.5mu
t^{c}_{k\bar{i}}\mkern1.5mu t^{r}_{l\bar{g}}\mkern1.5mu d^{abh}\mkern1.5mu d^{crh}\,J^{u(1)}\mkern1.5mu
J^{b}\mkern1.5mu \psi^{(\rho\bar{i})}\mkern1.5mu \psi^{(\sigma\bar{g})}\mkern1.5mu
\psi^{(\bar{\tau}k)}\mkern1.5mu \psi^{(\bar{\nu}l)}$
$\displaystyle +\mskip4mu c_{166}\,\delta_{\rho\bar{\tau}}\mkern1.5mu \delta_{\sigma\bar{\nu}}\mkern1.5mu
t^{c}_{k\bar{i}}\mkern1.5mu t^{r}_{l\bar{g}}\mkern1.5mu d^{ach}\mkern1.5mu d^{brh}\,J^{u(1)}\mkern1.5mu
J^{b}\mkern1.5mu \psi^{(\rho\bar{i})}\mkern1.5mu \psi^{(\sigma\bar{g})}\mkern1.5mu
\psi^{(\bar{\tau}k)}\mkern1.5mu \psi^{(\bar{\nu}l)}$
$\displaystyle +\mskip4mu c_{167}\,\delta_{\rho\bar{\tau}}\mkern1.5mu \delta_{\sigma\bar{\nu}}\mkern1.5mu
t^{c}_{k\bar{i}}\mkern1.5mu t^{r}_{l\bar{g}}\mkern1.5mu d^{ach}\mkern1.5mu f^{brh}\,J^{u(1)}\mkern1.5mu
J^{b}\mkern1.5mu \psi^{(\rho\bar{i})}\mkern1.5mu \psi^{(\sigma\bar{g})}\mkern1.5mu
\psi^{(\bar{\tau}k)}\mkern1.5mu \psi^{(\bar{\nu}l)}$
$\displaystyle +\mskip4mu c_{168}\,\delta_{\rho\bar{\tau}}\mkern1.5mu
t^{a}_{k\bar{i}}\,\partial^{2}J^{(\rho\bar{i})}\mkern1.5mu J^{(\bar{\tau}k)}$
$\displaystyle +\mskip4mu c_{169}\,\delta_{\rho\bar{\tau}}\mkern1.5mu t^{a}_{k\bar{i}}\,\partial
J^{(\rho\bar{i})}\mkern1.5mu \partial J^{(\bar{\tau}k)}$
$\displaystyle +\mskip4mu c_{170}\,\delta_{\rho\bar{\tau}}\mkern1.5mu \delta_{\sigma\bar{\nu}}\mkern1.5mu
\delta_{k\bar{i}}\mkern1.5mu t^{a}_{l\bar{g}}\,\partial J^{(\rho\bar{i})}\mkern1.5mu
J^{(\bar{\tau}k)}\mkern1.5mu \psi^{(\sigma\bar{g})}\mkern1.5mu \psi^{(\bar{\nu}l)}$
$\displaystyle +\mskip4mu c_{171}\,\delta_{\rho\bar{\tau}}\mkern1.5mu \delta_{\sigma\bar{\nu}}\mkern1.5mu
t^{a}_{k\bar{i}}\mkern1.5mu \delta_{l\bar{g}}\,\partial J^{(\rho\bar{i})}\mkern1.5mu
J^{(\bar{\tau}k)}\mkern1.5mu \psi^{(\sigma\bar{g})}\mkern1.5mu \psi^{(\bar{\nu}l)}$
$\displaystyle +\mskip4mu c_{172}\,\delta_{\rho\bar{\tau}}\mkern1.5mu \delta_{\sigma\bar{\nu}}\mkern1.5mu
t^{b}_{k\bar{i}}\mkern1.5mu t^{c}_{l\bar{g}}\mkern1.5mu d^{abc}\,\partial J^{(\rho\bar{i})}\mkern1.5mu
J^{(\bar{\tau}k)}\mkern1.5mu \psi^{(\sigma\bar{g})}\mkern1.5mu \psi^{(\bar{\nu}l)}$
$\displaystyle +\mskip4mu c_{173}\,\delta_{\rho\bar{\tau}}\mkern1.5mu \delta_{\sigma\bar{\nu}}\mkern1.5mu
t^{b}_{k\bar{i}}\mkern1.5mu t^{c}_{l\bar{g}}\mkern1.5mu f^{abc}\,\partial J^{(\rho\bar{i})}\mkern1.5mu
J^{(\bar{\tau}k)}\mkern1.5mu \psi^{(\sigma\bar{g})}\mkern1.5mu \psi^{(\bar{\nu}l)}$
$\displaystyle +\mskip4mu c_{174}\,t^{\beta}_{\rho\bar{\tau}}\mkern1.5mu
t^{\gamma}_{\sigma\bar{\nu}}\mkern1.5mu \delta_{\beta\gamma}\mkern1.5mu \delta_{k\bar{i}}\mkern1.5mu
t^{a}_{l\bar{g}}\,\partial J^{(\rho\bar{i})}\mkern1.5mu J^{(\bar{\tau}k)}\mkern1.5mu
\psi^{(\sigma\bar{g})}\mkern1.5mu \psi^{(\bar{\nu}l)}$
$\displaystyle +\mskip4mu c_{175}\,t^{\beta}_{\rho\bar{\tau}}\mkern1.5mu
t^{\gamma}_{\sigma\bar{\nu}}\mkern1.5mu \delta_{\beta\gamma}\mkern1.5mu t^{a}_{k\bar{i}}\mkern1.5mu
\delta_{l\bar{g}}\,\partial J^{(\rho\bar{i})}\mkern1.5mu J^{(\bar{\tau}k)}\mkern1.5mu
\psi^{(\sigma\bar{g})}\mkern1.5mu \psi^{(\bar{\nu}l)}$
$\displaystyle +\mskip4mu c_{176}\,t^{\beta}_{\rho\bar{\tau}}\mkern1.5mu
t^{\gamma}_{\sigma\bar{\nu}}\mkern1.5mu \delta_{\beta\gamma}\mkern1.5mu t^{b}_{k\bar{i}}\mkern1.5mu
t^{c}_{l\bar{g}}\mkern1.5mu d^{abc}\,\partial J^{(\rho\bar{i})}\mkern1.5mu J^{(\bar{\tau}k)}\mkern1.5mu
\psi^{(\sigma\bar{g})}\mkern1.5mu \psi^{(\bar{\nu}l)}$
$\displaystyle +\mskip4mu c_{177}\,t^{\beta}_{\rho\bar{\tau}}\mkern1.5mu
t^{\gamma}_{\sigma\bar{\nu}}\mkern1.5mu \delta_{\beta\gamma}\mkern1.5mu t^{b}_{k\bar{i}}\mkern1.5mu
t^{c}_{l\bar{g}}\mkern1.5mu f^{abc}\,\partial J^{(\rho\bar{i})}\mkern1.5mu J^{(\bar{\tau}k)}\mkern1.5mu
\psi^{(\sigma\bar{g})}\mkern1.5mu \psi^{(\bar{\nu}l)}$
$\displaystyle +\mskip4mu c_{178}\,\delta_{\rho\bar{\tau}}\mkern1.5mu
t^{a}_{k\bar{i}}\,J^{(\rho\bar{i})}\mkern1.5mu \partial^{2}J^{(\bar{\tau}k)}$
$\displaystyle +\mskip4mu c_{179}\,\delta_{\rho\bar{\tau}}\mkern1.5mu \delta_{\sigma\bar{\nu}}\mkern1.5mu
\delta_{k\bar{i}}\mkern1.5mu t^{a}_{l\bar{g}}\,J^{(\rho\bar{i})}\mkern1.5mu \partial
J^{(\bar{\tau}k)}\mkern1.5mu \psi^{(\sigma\bar{g})}\mkern1.5mu \psi^{(\bar{\nu}l)}$
$\displaystyle +\mskip4mu c_{180}\,\delta_{\rho\bar{\tau}}\mkern1.5mu \delta_{\sigma\bar{\nu}}\mkern1.5mu
t^{a}_{k\bar{i}}\mkern1.5mu \delta_{l\bar{g}}\,J^{(\rho\bar{i})}\mkern1.5mu \partial
J^{(\bar{\tau}k)}\mkern1.5mu \psi^{(\sigma\bar{g})}\mkern1.5mu \psi^{(\bar{\nu}l)}$
$\displaystyle +\mskip4mu c_{181}\,\delta_{\rho\bar{\tau}}\mkern1.5mu \delta_{\sigma\bar{\nu}}\mkern1.5mu
t^{b}_{k\bar{i}}\mkern1.5mu t^{c}_{l\bar{g}}\mkern1.5mu d^{abc}\,J^{(\rho\bar{i})}\mkern1.5mu \partial
J^{(\bar{\tau}k)}\mkern1.5mu \psi^{(\sigma\bar{g})}\mkern1.5mu \psi^{(\bar{\nu}l)}$
$\displaystyle +\mskip4mu c_{182}\,\delta_{\rho\bar{\tau}}\mkern1.5mu \delta_{\sigma\bar{\nu}}\mkern1.5mu
t^{b}_{k\bar{i}}\mkern1.5mu t^{c}_{l\bar{g}}\mkern1.5mu f^{abc}\,J^{(\rho\bar{i})}\mkern1.5mu \partial
J^{(\bar{\tau}k)}\mkern1.5mu \psi^{(\sigma\bar{g})}\mkern1.5mu \psi^{(\bar{\nu}l)}$
$\displaystyle +\mskip4mu c_{183}\,t^{\beta}_{\rho\bar{\tau}}\mkern1.5mu
t^{\gamma}_{\sigma\bar{\nu}}\mkern1.5mu \delta_{\beta\gamma}\mkern1.5mu \delta_{k\bar{i}}\mkern1.5mu
t^{a}_{l\bar{g}}\,J^{(\rho\bar{i})}\mkern1.5mu \partial J^{(\bar{\tau}k)}\mkern1.5mu
\psi^{(\sigma\bar{g})}\mkern1.5mu \psi^{(\bar{\nu}l)}$
$\displaystyle +\mskip4mu c_{184}\,t^{\beta}_{\rho\bar{\tau}}\mkern1.5mu
t^{\gamma}_{\sigma\bar{\nu}}\mkern1.5mu \delta_{\beta\gamma}\mkern1.5mu t^{a}_{k\bar{i}}\mkern1.5mu
\delta_{l\bar{g}}\,J^{(\rho\bar{i})}\mkern1.5mu \partial J^{(\bar{\tau}k)}\mkern1.5mu
\psi^{(\sigma\bar{g})}\mkern1.5mu \psi^{(\bar{\nu}l)}$
$\displaystyle +\mskip4mu c_{185}\,t^{\beta}_{\rho\bar{\tau}}\mkern1.5mu
t^{\gamma}_{\sigma\bar{\nu}}\mkern1.5mu \delta_{\beta\gamma}\mkern1.5mu t^{b}_{k\bar{i}}\mkern1.5mu
t^{c}_{l\bar{g}}\mkern1.5mu d^{abc}\,J^{(\rho\bar{i})}\mkern1.5mu \partial J^{(\bar{\tau}k)}\mkern1.5mu
\psi^{(\sigma\bar{g})}\mkern1.5mu \psi^{(\bar{\nu}l)}$
$\displaystyle +\mskip4mu c_{186}\,t^{\beta}_{\rho\bar{\tau}}\mkern1.5mu
t^{\gamma}_{\sigma\bar{\nu}}\mkern1.5mu \delta_{\beta\gamma}\mkern1.5mu t^{b}_{k\bar{i}}\mkern1.5mu
t^{c}_{l\bar{g}}\mkern1.5mu f^{abc}\,J^{(\rho\bar{i})}\mkern1.5mu \partial J^{(\bar{\tau}k)}\mkern1.5mu
\psi^{(\sigma\bar{g})}\mkern1.5mu \psi^{(\bar{\nu}l)}$
$\displaystyle +\mskip4mu c_{187}\,\delta_{\rho\bar{\tau}}\mkern1.5mu \delta_{\sigma\bar{\nu}}\mkern1.5mu
\delta_{k\bar{i}}\mkern1.5mu t^{a}_{l\bar{g}}\,J^{(\rho\bar{i})}\mkern1.5mu J^{(\bar{\tau}k)}\mkern1.5mu
\partial \psi^{(\sigma\bar{g})}\mkern1.5mu \psi^{(\bar{\nu}l)}$
$\displaystyle +\mskip4mu c_{188}\,\delta_{\rho\bar{\tau}}\mkern1.5mu \delta_{\sigma\bar{\nu}}\mkern1.5mu
t^{a}_{k\bar{i}}\mkern1.5mu \delta_{l\bar{g}}\,J^{(\rho\bar{i})}\mkern1.5mu J^{(\bar{\tau}k)}\mkern1.5mu
\partial \psi^{(\sigma\bar{g})}\mkern1.5mu \psi^{(\bar{\nu}l)}$
$\displaystyle +\mskip4mu c_{189}\,\delta_{\rho\bar{\tau}}\mkern1.5mu \delta_{\sigma\bar{\nu}}\mkern1.5mu
t^{b}_{k\bar{i}}\mkern1.5mu t^{c}_{l\bar{g}}\mkern1.5mu d^{abc}\,J^{(\rho\bar{i})}\mkern1.5mu
J^{(\bar{\tau}k)}\mkern1.5mu \partial \psi^{(\sigma\bar{g})}\mkern1.5mu \psi^{(\bar{\nu}l)}$
$\displaystyle +\mskip4mu c_{190}\,\delta_{\rho\bar{\tau}}\mkern1.5mu \delta_{\sigma\bar{\nu}}\mkern1.5mu
t^{b}_{k\bar{i}}\mkern1.5mu t^{c}_{l\bar{g}}\mkern1.5mu f^{abc}\,J^{(\rho\bar{i})}\mkern1.5mu
J^{(\bar{\tau}k)}\mkern1.5mu \partial \psi^{(\sigma\bar{g})}\mkern1.5mu \psi^{(\bar{\nu}l)}$
$\displaystyle +\mskip4mu c_{191}\,t^{\beta}_{\rho\bar{\tau}}\mkern1.5mu
t^{\gamma}_{\sigma\bar{\nu}}\mkern1.5mu \delta_{\beta\gamma}\mkern1.5mu \delta_{k\bar{i}}\mkern1.5mu
t^{a}_{l\bar{g}}\,J^{(\rho\bar{i})}\mkern1.5mu J^{(\bar{\tau}k)}\mkern1.5mu \partial
\psi^{(\sigma\bar{g})}\mkern1.5mu \psi^{(\bar{\nu}l)}$
$\displaystyle +\mskip4mu c_{192}\,t^{\beta}_{\rho\bar{\tau}}\mkern1.5mu
t^{\gamma}_{\sigma\bar{\nu}}\mkern1.5mu \delta_{\beta\gamma}\mkern1.5mu t^{a}_{k\bar{i}}\mkern1.5mu
\delta_{l\bar{g}}\,J^{(\rho\bar{i})}\mkern1.5mu J^{(\bar{\tau}k)}\mkern1.5mu \partial
\psi^{(\sigma\bar{g})}\mkern1.5mu \psi^{(\bar{\nu}l)}$
$\displaystyle +\mskip4mu c_{193}\,t^{\beta}_{\rho\bar{\tau}}\mkern1.5mu
t^{\gamma}_{\sigma\bar{\nu}}\mkern1.5mu \delta_{\beta\gamma}\mkern1.5mu t^{b}_{k\bar{i}}\mkern1.5mu
t^{c}_{l\bar{g}}\mkern1.5mu d^{abc}\,J^{(\rho\bar{i})}\mkern1.5mu J^{(\bar{\tau}k)}\mkern1.5mu \partial
\psi^{(\sigma\bar{g})}\mkern1.5mu \psi^{(\bar{\nu}l)}$
$\displaystyle +\mskip4mu c_{194}\,t^{\beta}_{\rho\bar{\tau}}\mkern1.5mu
t^{\gamma}_{\sigma\bar{\nu}}\mkern1.5mu \delta_{\beta\gamma}\mkern1.5mu t^{b}_{k\bar{i}}\mkern1.5mu
t^{c}_{l\bar{g}}\mkern1.5mu f^{abc}\,J^{(\rho\bar{i})}\mkern1.5mu J^{(\bar{\tau}k)}\mkern1.5mu \partial
\psi^{(\sigma\bar{g})}\mkern1.5mu \psi^{(\bar{\nu}l)}$
$\displaystyle +\mskip4mu c_{195}\,\delta_{\rho\bar{\tau}}\mkern1.5mu \delta_{\sigma\bar{\nu}}\mkern1.5mu
\delta_{k\bar{i}}\mkern1.5mu t^{a}_{l\bar{g}}\,J^{(\rho\bar{i})}\mkern1.5mu J^{(\bar{\tau}k)}\mkern1.5mu
\psi^{(\sigma\bar{g})}\mkern1.5mu \partial \psi^{(\bar{\nu}l)}$
$\displaystyle +\mskip4mu c_{196}\,\delta_{\rho\bar{\tau}}\mkern1.5mu \delta_{\sigma\bar{\nu}}\mkern1.5mu
t^{a}_{k\bar{i}}\mkern1.5mu \delta_{l\bar{g}}\,J^{(\rho\bar{i})}\mkern1.5mu J^{(\bar{\tau}k)}\mkern1.5mu
\psi^{(\sigma\bar{g})}\mkern1.5mu \partial \psi^{(\bar{\nu}l)}$
$\displaystyle +\mskip4mu c_{197}\,\delta_{\rho\bar{\tau}}\mkern1.5mu \delta_{\sigma\bar{\nu}}\mkern1.5mu
t^{b}_{k\bar{i}}\mkern1.5mu t^{c}_{l\bar{g}}\mkern1.5mu d^{abc}\,J^{(\rho\bar{i})}\mkern1.5mu
J^{(\bar{\tau}k)}\mkern1.5mu \psi^{(\sigma\bar{g})}\mkern1.5mu \partial \psi^{(\bar{\nu}l)}$
$\displaystyle +\mskip4mu c_{198}\,\delta_{\rho\bar{\tau}}\mkern1.5mu \delta_{\sigma\bar{\nu}}\mkern1.5mu
t^{b}_{k\bar{i}}\mkern1.5mu t^{c}_{l\bar{g}}\mkern1.5mu f^{abc}\,J^{(\rho\bar{i})}\mkern1.5mu
J^{(\bar{\tau}k)}\mkern1.5mu \psi^{(\sigma\bar{g})}\mkern1.5mu \partial \psi^{(\bar{\nu}l)}$
$\displaystyle +\mskip4mu c_{199}\,t^{\beta}_{\rho\bar{\tau}}\mkern1.5mu
t^{\gamma}_{\sigma\bar{\nu}}\mkern1.5mu \delta_{\beta\gamma}\mkern1.5mu \delta_{k\bar{i}}\mkern1.5mu
t^{a}_{l\bar{g}}\,J^{(\rho\bar{i})}\mkern1.5mu J^{(\bar{\tau}k)}\mkern1.5mu
\psi^{(\sigma\bar{g})}\mkern1.5mu \partial \psi^{(\bar{\nu}l)}$
$\displaystyle +\mskip4mu c_{200}\,t^{\beta}_{\rho\bar{\tau}}\mkern1.5mu
t^{\gamma}_{\sigma\bar{\nu}}\mkern1.5mu \delta_{\beta\gamma}\mkern1.5mu t^{a}_{k\bar{i}}\mkern1.5mu
\delta_{l\bar{g}}\,J^{(\rho\bar{i})}\mkern1.5mu J^{(\bar{\tau}k)}\mkern1.5mu
\psi^{(\sigma\bar{g})}\mkern1.5mu \partial \psi^{(\bar{\nu}l)}$
$\displaystyle +\mskip4mu c_{201}\,t^{\beta}_{\rho\bar{\tau}}\mkern1.5mu
t^{\gamma}_{\sigma\bar{\nu}}\mkern1.5mu \delta_{\beta\gamma}\mkern1.5mu t^{b}_{k\bar{i}}\mkern1.5mu
t^{c}_{l\bar{g}}\mkern1.5mu d^{abc}\,J^{(\rho\bar{i})}\mkern1.5mu J^{(\bar{\tau}k)}\mkern1.5mu
\psi^{(\sigma\bar{g})}\mkern1.5mu \partial \psi^{(\bar{\nu}l)}$
$\displaystyle +\mskip4mu c_{202}\,t^{\beta}_{\rho\bar{\tau}}\mkern1.5mu
t^{\gamma}_{\sigma\bar{\nu}}\mkern1.5mu \delta_{\beta\gamma}\mkern1.5mu t^{b}_{k\bar{i}}\mkern1.5mu
t^{c}_{l\bar{g}}\mkern1.5mu f^{abc}\,J^{(\rho\bar{i})}\mkern1.5mu J^{(\bar{\tau}k)}\mkern1.5mu
\psi^{(\sigma\bar{g})}\mkern1.5mu \partial \psi^{(\bar{\nu}l)}$
$\displaystyle +\mskip4mu c_{203}\,\delta_{\rho\bar{\tau}}\mkern1.5mu \delta_{\sigma\bar{\nu}}\mkern1.5mu
\delta_{\mu\bar{\kappa}}\mkern1.5mu \delta_{k\bar{i}}\mkern1.5mu \delta_{l\bar{g}}\mkern1.5mu
t^{a}_{y\bar{p}}\,J^{(\rho\bar{i})}\mkern1.5mu J^{(\bar{\tau}k)}\mkern1.5mu
\psi^{(\sigma\bar{g})}\mkern1.5mu \psi^{(\mu\bar{p})}\mkern1.5mu \psi^{(\bar{\nu}l)}\mkern1.5mu
\psi^{(\bar{\kappa}y)}$
$\displaystyle +\mskip4mu c_{204}\,\delta_{\rho\bar{\tau}}\mkern1.5mu \delta_{\sigma\bar{\nu}}\mkern1.5mu
\delta_{\mu\bar{\kappa}}\mkern1.5mu \delta_{k\bar{i}}\mkern1.5mu t^{b}_{l\bar{g}}\mkern1.5mu
t^{c}_{y\bar{p}}\mkern1.5mu d^{abc}\,J^{(\rho\bar{i})}\mkern1.5mu J^{(\bar{\tau}k)}\mkern1.5mu
\psi^{(\sigma\bar{g})}\mkern1.5mu \psi^{(\mu\bar{p})}\mkern1.5mu \psi^{(\bar{\nu}l)}\mkern1.5mu
\psi^{(\bar{\kappa}y)}$
$\displaystyle +\mskip4mu c_{205}\,\delta_{\rho\bar{\tau}}\mkern1.5mu \delta_{\sigma\bar{\nu}}\mkern1.5mu
\delta_{\mu\bar{\kappa}}\mkern1.5mu t^{a}_{k\bar{i}}\mkern1.5mu \delta_{l\bar{g}}\mkern1.5mu
\delta_{y\bar{p}}\,J^{(\rho\bar{i})}\mkern1.5mu J^{(\bar{\tau}k)}\mkern1.5mu
\psi^{(\sigma\bar{g})}\mkern1.5mu \psi^{(\mu\bar{p})}\mkern1.5mu \psi^{(\bar{\nu}l)}\mkern1.5mu
\psi^{(\bar{\kappa}y)}$
$\displaystyle +\mskip4mu c_{206}\,\delta_{\rho\bar{\tau}}\mkern1.5mu \delta_{\sigma\bar{\nu}}\mkern1.5mu
\delta_{\mu\bar{\kappa}}\mkern1.5mu t^{b}_{k\bar{i}}\mkern1.5mu \delta_{l\bar{g}}\mkern1.5mu
t^{c}_{y\bar{p}}\mkern1.5mu d^{abc}\,J^{(\rho\bar{i})}\mkern1.5mu J^{(\bar{\tau}k)}\mkern1.5mu
\psi^{(\sigma\bar{g})}\mkern1.5mu \psi^{(\mu\bar{p})}\mkern1.5mu \psi^{(\bar{\nu}l)}\mkern1.5mu
\psi^{(\bar{\kappa}y)}$
$\displaystyle +\mskip4mu c_{207}\,\delta_{\rho\bar{\tau}}\mkern1.5mu \delta_{\sigma\bar{\nu}}\mkern1.5mu
\delta_{\mu\bar{\kappa}}\mkern1.5mu t^{b}_{k\bar{i}}\mkern1.5mu \delta_{l\bar{g}}\mkern1.5mu
t^{c}_{y\bar{p}}\mkern1.5mu f^{abc}\,J^{(\rho\bar{i})}\mkern1.5mu J^{(\bar{\tau}k)}\mkern1.5mu
\psi^{(\sigma\bar{g})}\mkern1.5mu \psi^{(\mu\bar{p})}\mkern1.5mu \psi^{(\bar{\nu}l)}\mkern1.5mu
\psi^{(\bar{\kappa}y)}$
$\displaystyle +\mskip4mu c_{208}\,\delta_{\rho\bar{\tau}}\mkern1.5mu \delta_{\sigma\bar{\nu}}\mkern1.5mu
\delta_{\mu\bar{\kappa}}\mkern1.5mu t^{a}_{k\bar{i}}\mkern1.5mu t^{c}_{l\bar{g}}\mkern1.5mu
t^{r}_{y\bar{p}}\mkern1.5mu \delta_{cr}\,J^{(\rho\bar{i})}\mkern1.5mu J^{(\bar{\tau}k)}\mkern1.5mu
\psi^{(\sigma\bar{g})}\mkern1.5mu \psi^{(\mu\bar{p})}\mkern1.5mu \psi^{(\bar{\nu}l)}\mkern1.5mu
\psi^{(\bar{\kappa}y)}$
$\displaystyle +\mskip4mu c_{209}\,\delta_{\rho\bar{\tau}}\mkern1.5mu \delta_{\sigma\bar{\nu}}\mkern1.5mu
\delta_{\mu\bar{\kappa}}\mkern1.5mu t^{b}_{k\bar{i}}\mkern1.5mu t^{a}_{l\bar{g}}\mkern1.5mu
t^{r}_{y\bar{p}}\mkern1.5mu \delta_{br}\,J^{(\rho\bar{i})}\mkern1.5mu J^{(\bar{\tau}k)}\mkern1.5mu
\psi^{(\sigma\bar{g})}\mkern1.5mu \psi^{(\mu\bar{p})}\mkern1.5mu \psi^{(\bar{\nu}l)}\mkern1.5mu
\psi^{(\bar{\kappa}y)}$
$\displaystyle +\mskip4mu c_{210}\,\delta_{\rho\bar{\tau}}\mkern1.5mu \delta_{\sigma\bar{\nu}}\mkern1.5mu
\delta_{\mu\bar{\kappa}}\mkern1.5mu t^{b}_{k\bar{i}}\mkern1.5mu t^{c}_{l\bar{g}}\mkern1.5mu
t^{r}_{y\bar{p}}\mkern1.5mu d^{abh}\mkern1.5mu d^{crh}\,J^{(\rho\bar{i})}\mkern1.5mu
J^{(\bar{\tau}k)}\mkern1.5mu \psi^{(\sigma\bar{g})}\mkern1.5mu \psi^{(\mu\bar{p})}\mkern1.5mu
\psi^{(\bar{\nu}l)}\mkern1.5mu \psi^{(\bar{\kappa}y)}$
$\displaystyle +\mskip4mu c_{211}\,\delta_{\rho\bar{\tau}}\mkern1.5mu \delta_{\sigma\bar{\nu}}\mkern1.5mu
\delta_{\mu\bar{\kappa}}\mkern1.5mu t^{b}_{k\bar{i}}\mkern1.5mu t^{c}_{l\bar{g}}\mkern1.5mu
t^{r}_{y\bar{p}}\mkern1.5mu d^{ach}\mkern1.5mu d^{brh}\,J^{(\rho\bar{i})}\mkern1.5mu
J^{(\bar{\tau}k)}\mkern1.5mu \psi^{(\sigma\bar{g})}\mkern1.5mu \psi^{(\mu\bar{p})}\mkern1.5mu
\psi^{(\bar{\nu}l)}\mkern1.5mu \psi^{(\bar{\kappa}y)}$
$\displaystyle +\mskip4mu c_{212}\,\delta_{\rho\bar{\tau}}\mkern1.5mu \delta_{\sigma\bar{\nu}}\mkern1.5mu
\delta_{\mu\bar{\kappa}}\mkern1.5mu t^{b}_{k\bar{i}}\mkern1.5mu t^{c}_{l\bar{g}}\mkern1.5mu
t^{r}_{y\bar{p}}\mkern1.5mu d^{ach}\mkern1.5mu f^{brh}\,J^{(\rho\bar{i})}\mkern1.5mu
J^{(\bar{\tau}k)}\mkern1.5mu \psi^{(\sigma\bar{g})}\mkern1.5mu \psi^{(\mu\bar{p})}\mkern1.5mu
\psi^{(\bar{\nu}l)}\mkern1.5mu \psi^{(\bar{\kappa}y)}$
$\displaystyle +\mskip4mu c_{213}\,t^{\beta}_{\rho\bar{\tau}}\mkern1.5mu \delta_{\sigma\bar{\nu}}\mkern1.5mu
t^{\gamma}_{\mu\bar{\kappa}}\mkern1.5mu \delta_{\beta\gamma}\mkern1.5mu \delta_{k\bar{i}}\mkern1.5mu
\delta_{l\bar{g}}\mkern1.5mu t^{a}_{y\bar{p}}\,J^{(\rho\bar{i})}\mkern1.5mu J^{(\bar{\tau}k)}\mkern1.5mu
\psi^{(\sigma\bar{g})}\mkern1.5mu \psi^{(\mu\bar{p})}\mkern1.5mu \psi^{(\bar{\nu}l)}\mkern1.5mu
\psi^{(\bar{\kappa}y)}$
$\displaystyle +\mskip4mu c_{214}\,t^{\beta}_{\rho\bar{\tau}}\mkern1.5mu \delta_{\sigma\bar{\nu}}\mkern1.5mu
t^{\gamma}_{\mu\bar{\kappa}}\mkern1.5mu \delta_{\beta\gamma}\mkern1.5mu \delta_{k\bar{i}}\mkern1.5mu
t^{a}_{l\bar{g}}\mkern1.5mu \delta_{y\bar{p}}\,J^{(\rho\bar{i})}\mkern1.5mu J^{(\bar{\tau}k)}\mkern1.5mu
\psi^{(\sigma\bar{g})}\mkern1.5mu \psi^{(\mu\bar{p})}\mkern1.5mu \psi^{(\bar{\nu}l)}\mkern1.5mu
\psi^{(\bar{\kappa}y)}$
$\displaystyle +\mskip4mu c_{215}\,t^{\beta}_{\rho\bar{\tau}}\mkern1.5mu \delta_{\sigma\bar{\nu}}\mkern1.5mu
t^{\gamma}_{\mu\bar{\kappa}}\mkern1.5mu \delta_{\beta\gamma}\mkern1.5mu \delta_{k\bar{i}}\mkern1.5mu
t^{b}_{l\bar{g}}\mkern1.5mu t^{c}_{y\bar{p}}\mkern1.5mu d^{abc}\,J^{(\rho\bar{i})}\mkern1.5mu
J^{(\bar{\tau}k)}\mkern1.5mu \psi^{(\sigma\bar{g})}\mkern1.5mu \psi^{(\mu\bar{p})}\mkern1.5mu
\psi^{(\bar{\nu}l)}\mkern1.5mu \psi^{(\bar{\kappa}y)}$
$\displaystyle +\mskip4mu c_{216}\,t^{\beta}_{\rho\bar{\tau}}\mkern1.5mu \delta_{\sigma\bar{\nu}}\mkern1.5mu
t^{\gamma}_{\mu\bar{\kappa}}\mkern1.5mu \delta_{\beta\gamma}\mkern1.5mu \delta_{k\bar{i}}\mkern1.5mu
t^{b}_{l\bar{g}}\mkern1.5mu t^{c}_{y\bar{p}}\mkern1.5mu f^{abc}\,J^{(\rho\bar{i})}\mkern1.5mu
J^{(\bar{\tau}k)}\mkern1.5mu \psi^{(\sigma\bar{g})}\mkern1.5mu \psi^{(\mu\bar{p})}\mkern1.5mu
\psi^{(\bar{\nu}l)}\mkern1.5mu \psi^{(\bar{\kappa}y)}$
$\displaystyle +\mskip4mu c_{217}\,t^{\beta}_{\rho\bar{\tau}}\mkern1.5mu \delta_{\sigma\bar{\nu}}\mkern1.5mu
t^{\gamma}_{\mu\bar{\kappa}}\mkern1.5mu \delta_{\beta\gamma}\mkern1.5mu t^{a}_{k\bar{i}}\mkern1.5mu
\delta_{l\bar{g}}\mkern1.5mu \delta_{y\bar{p}}\,J^{(\rho\bar{i})}\mkern1.5mu J^{(\bar{\tau}k)}\mkern1.5mu
\psi^{(\sigma\bar{g})}\mkern1.5mu \psi^{(\mu\bar{p})}\mkern1.5mu \psi^{(\bar{\nu}l)}\mkern1.5mu
\psi^{(\bar{\kappa}y)}$
$\displaystyle +\mskip4mu c_{218}\,t^{\beta}_{\rho\bar{\tau}}\mkern1.5mu \delta_{\sigma\bar{\nu}}\mkern1.5mu
t^{\gamma}_{\mu\bar{\kappa}}\mkern1.5mu \delta_{\beta\gamma}\mkern1.5mu t^{b}_{k\bar{i}}\mkern1.5mu
\delta_{l\bar{g}}\mkern1.5mu t^{c}_{y\bar{p}}\mkern1.5mu d^{abc}\,J^{(\rho\bar{i})}\mkern1.5mu
J^{(\bar{\tau}k)}\mkern1.5mu \psi^{(\sigma\bar{g})}\mkern1.5mu \psi^{(\mu\bar{p})}\mkern1.5mu
\psi^{(\bar{\nu}l)}\mkern1.5mu \psi^{(\bar{\kappa}y)}$
$\displaystyle +\mskip4mu c_{219}\,t^{\beta}_{\rho\bar{\tau}}\mkern1.5mu \delta_{\sigma\bar{\nu}}\mkern1.5mu
t^{\gamma}_{\mu\bar{\kappa}}\mkern1.5mu \delta_{\beta\gamma}\mkern1.5mu t^{b}_{k\bar{i}}\mkern1.5mu
t^{c}_{l\bar{g}}\mkern1.5mu \delta_{y\bar{p}}\mkern1.5mu d^{abc}\,J^{(\rho\bar{i})}\mkern1.5mu
J^{(\bar{\tau}k)}\mkern1.5mu \psi^{(\sigma\bar{g})}\mkern1.5mu \psi^{(\mu\bar{p})}\mkern1.5mu
\psi^{(\bar{\nu}l)}\mkern1.5mu \psi^{(\bar{\kappa}y)}$
$\displaystyle +\mskip4mu c_{220}\,t^{\beta}_{\rho\bar{\tau}}\mkern1.5mu \delta_{\sigma\bar{\nu}}\mkern1.5mu
t^{\gamma}_{\mu\bar{\kappa}}\mkern1.5mu \delta_{\beta\gamma}\mkern1.5mu t^{b}_{k\bar{i}}\mkern1.5mu
t^{c}_{l\bar{g}}\mkern1.5mu \delta_{y\bar{p}}\mkern1.5mu f^{abc}\,J^{(\rho\bar{i})}\mkern1.5mu
J^{(\bar{\tau}k)}\mkern1.5mu \psi^{(\sigma\bar{g})}\mkern1.5mu \psi^{(\mu\bar{p})}\mkern1.5mu
\psi^{(\bar{\nu}l)}\mkern1.5mu \psi^{(\bar{\kappa}y)}$
$\displaystyle +\mskip4mu c_{221}\,t^{\beta}_{\rho\bar{\tau}}\mkern1.5mu \delta_{\sigma\bar{\nu}}\mkern1.5mu
t^{\gamma}_{\mu\bar{\kappa}}\mkern1.5mu \delta_{\beta\gamma}\mkern1.5mu t^{a}_{k\bar{i}}\mkern1.5mu
t^{c}_{l\bar{g}}\mkern1.5mu t^{r}_{y\bar{p}}\mkern1.5mu \delta_{cr}\,J^{(\rho\bar{i})}\mkern1.5mu
J^{(\bar{\tau}k)}\mkern1.5mu \psi^{(\sigma\bar{g})}\mkern1.5mu \psi^{(\mu\bar{p})}\mkern1.5mu
\psi^{(\bar{\nu}l)}\mkern1.5mu \psi^{(\bar{\kappa}y)}$
$\displaystyle +\mskip4mu c_{222}\,t^{\beta}_{\rho\bar{\tau}}\mkern1.5mu \delta_{\sigma\bar{\nu}}\mkern1.5mu
t^{\gamma}_{\mu\bar{\kappa}}\mkern1.5mu \delta_{\beta\gamma}\mkern1.5mu t^{b}_{k\bar{i}}\mkern1.5mu
t^{a}_{l\bar{g}}\mkern1.5mu t^{r}_{y\bar{p}}\mkern1.5mu \delta_{br}\,J^{(\rho\bar{i})}\mkern1.5mu
J^{(\bar{\tau}k)}\mkern1.5mu \psi^{(\sigma\bar{g})}\mkern1.5mu \psi^{(\mu\bar{p})}\mkern1.5mu
\psi^{(\bar{\nu}l)}\mkern1.5mu \psi^{(\bar{\kappa}y)}$
$\displaystyle +\mskip4mu c_{223}\,t^{\beta}_{\rho\bar{\tau}}\mkern1.5mu \delta_{\sigma\bar{\nu}}\mkern1.5mu
t^{\gamma}_{\mu\bar{\kappa}}\mkern1.5mu \delta_{\beta\gamma}\mkern1.5mu t^{b}_{k\bar{i}}\mkern1.5mu
t^{c}_{l\bar{g}}\mkern1.5mu t^{a}_{y\bar{p}}\mkern1.5mu \delta_{bc}\,J^{(\rho\bar{i})}\mkern1.5mu
J^{(\bar{\tau}k)}\mkern1.5mu \psi^{(\sigma\bar{g})}\mkern1.5mu \psi^{(\mu\bar{p})}\mkern1.5mu
\psi^{(\bar{\nu}l)}\mkern1.5mu \psi^{(\bar{\kappa}y)}$
$\displaystyle +\mskip4mu c_{224}\,t^{\beta}_{\rho\bar{\tau}}\mkern1.5mu \delta_{\sigma\bar{\nu}}\mkern1.5mu
t^{\gamma}_{\mu\bar{\kappa}}\mkern1.5mu \delta_{\beta\gamma}\mkern1.5mu t^{b}_{k\bar{i}}\mkern1.5mu
t^{c}_{l\bar{g}}\mkern1.5mu t^{r}_{y\bar{p}}\mkern1.5mu d^{abh}\mkern1.5mu
d^{crh}\,J^{(\rho\bar{i})}\mkern1.5mu J^{(\bar{\tau}k)}\mkern1.5mu \psi^{(\sigma\bar{g})}\mkern1.5mu
\psi^{(\mu\bar{p})}\mkern1.5mu \psi^{(\bar{\nu}l)}\mkern1.5mu \psi^{(\bar{\kappa}y)}$
$\displaystyle +\mskip4mu c_{225}\,t^{\beta}_{\rho\bar{\tau}}\mkern1.5mu \delta_{\sigma\bar{\nu}}\mkern1.5mu
t^{\gamma}_{\mu\bar{\kappa}}\mkern1.5mu \delta_{\beta\gamma}\mkern1.5mu t^{b}_{k\bar{i}}\mkern1.5mu
t^{c}_{l\bar{g}}\mkern1.5mu t^{r}_{y\bar{p}}\mkern1.5mu d^{ach}\mkern1.5mu
d^{brh}\,J^{(\rho\bar{i})}\mkern1.5mu J^{(\bar{\tau}k)}\mkern1.5mu \psi^{(\sigma\bar{g})}\mkern1.5mu
\psi^{(\mu\bar{p})}\mkern1.5mu \psi^{(\bar{\nu}l)}\mkern1.5mu \psi^{(\bar{\kappa}y)}$
$\displaystyle +\mskip4mu c_{226}\,t^{\beta}_{\rho\bar{\tau}}\mkern1.5mu \delta_{\sigma\bar{\nu}}\mkern1.5mu
t^{\gamma}_{\mu\bar{\kappa}}\mkern1.5mu \delta_{\beta\gamma}\mkern1.5mu t^{b}_{k\bar{i}}\mkern1.5mu
t^{c}_{l\bar{g}}\mkern1.5mu t^{r}_{y\bar{p}}\mkern1.5mu d^{arh}\mkern1.5mu
d^{bch}\,J^{(\rho\bar{i})}\mkern1.5mu J^{(\bar{\tau}k)}\mkern1.5mu \psi^{(\sigma\bar{g})}\mkern1.5mu
\psi^{(\mu\bar{p})}\mkern1.5mu \psi^{(\bar{\nu}l)}\mkern1.5mu \psi^{(\bar{\kappa}y)}$
$\displaystyle +\mskip4mu c_{227}\,t^{\beta}_{\rho\bar{\tau}}\mkern1.5mu \delta_{\sigma\bar{\nu}}\mkern1.5mu
t^{\gamma}_{\mu\bar{\kappa}}\mkern1.5mu \delta_{\beta\gamma}\mkern1.5mu t^{b}_{k\bar{i}}\mkern1.5mu
t^{c}_{l\bar{g}}\mkern1.5mu t^{r}_{y\bar{p}}\mkern1.5mu d^{abh}\mkern1.5mu
f^{crh}\,J^{(\rho\bar{i})}\mkern1.5mu J^{(\bar{\tau}k)}\mkern1.5mu \psi^{(\sigma\bar{g})}\mkern1.5mu
\psi^{(\mu\bar{p})}\mkern1.5mu \psi^{(\bar{\nu}l)}\mkern1.5mu \psi^{(\bar{\kappa}y)}$
$\displaystyle +\mskip4mu c_{228}\,t^{\beta}_{\rho\bar{\tau}}\mkern1.5mu \delta_{\sigma\bar{\nu}}\mkern1.5mu
t^{\gamma}_{\mu\bar{\kappa}}\mkern1.5mu \delta_{\beta\gamma}\mkern1.5mu t^{b}_{k\bar{i}}\mkern1.5mu
t^{c}_{l\bar{g}}\mkern1.5mu t^{r}_{y\bar{p}}\mkern1.5mu d^{arh}\mkern1.5mu
f^{bch}\,J^{(\rho\bar{i})}\mkern1.5mu J^{(\bar{\tau}k)}\mkern1.5mu \psi^{(\sigma\bar{g})}\mkern1.5mu
\psi^{(\mu\bar{p})}\mkern1.5mu \psi^{(\bar{\nu}l)}\mkern1.5mu \psi^{(\bar{\kappa}y)}$
$\displaystyle +\mskip4mu c_{229}\,t^{\gamma}_{\rho\bar{\tau}}\mkern1.5mu \delta_{\beta\gamma}\mkern1.5mu
\delta_{k\bar{i}}\,\partial J^{\beta}\mkern1.5mu J^{a}\mkern1.5mu \psi^{(\rho\bar{i})}\mkern1.5mu
\psi^{(\bar{\tau}k)}$
$\displaystyle +\mskip4mu c_{230}\,t^{\gamma}_{\rho\bar{\tau}}\mkern1.5mu \delta_{\beta\gamma}\mkern1.5mu
t^{c}_{k\bar{i}}\mkern1.5mu d^{abc}\,\partial J^{\beta}\mkern1.5mu J^{b}\mkern1.5mu
\psi^{(\rho\bar{i})}\mkern1.5mu \psi^{(\bar{\tau}k)}$
$\displaystyle +\mskip4mu c_{231}\,t^{\gamma}_{\rho\bar{\tau}}\mkern1.5mu \delta_{\beta\gamma}\mkern1.5mu
t^{c}_{k\bar{i}}\mkern1.5mu f^{abc}\,\partial J^{\beta}\mkern1.5mu J^{b}\mkern1.5mu
\psi^{(\rho\bar{i})}\mkern1.5mu \psi^{(\bar{\tau}k)}$
$\displaystyle +\mskip4mu c_{232}\,\delta_{\rho\bar{\tau}}\mkern1.5mu \delta_{\beta\gamma}\mkern1.5mu
t^{a}_{k\bar{i}}\,J^{\beta}\mkern1.5mu \partial J^{\gamma}\mkern1.5mu \psi^{(\rho\bar{i})}\mkern1.5mu
\psi^{(\bar{\tau}k)}$
$\displaystyle +\mskip4mu c_{233}\,t^{\delta}_{\rho\bar{\tau}}\mkern1.5mu d^{\beta\gamma\delta}\mkern1.5mu
t^{a}_{k\bar{i}}\,J^{\beta}\mkern1.5mu \partial J^{\gamma}\mkern1.5mu \psi^{(\rho\bar{i})}\mkern1.5mu
\psi^{(\bar{\tau}k)}$
$\displaystyle +\mskip4mu c_{234}\,t^{\delta}_{\rho\bar{\tau}}\mkern1.5mu f^{\beta\gamma\delta}\mkern1.5mu
t^{a}_{k\bar{i}}\,J^{\beta}\mkern1.5mu \partial J^{\gamma}\mkern1.5mu \psi^{(\rho\bar{i})}\mkern1.5mu
\psi^{(\bar{\tau}k)}$
$\displaystyle +\mskip4mu c_{235}\,\delta_{\rho\bar{\tau}}\mkern1.5mu \delta_{\beta\gamma}\mkern1.5mu
t^{a}_{k\bar{i}}\,J^{\beta}\mkern1.5mu J^{\gamma}\mkern1.5mu \partial \psi^{(\rho\bar{i})}\mkern1.5mu
\psi^{(\bar{\tau}k)}$
$\displaystyle +\mskip4mu c_{236}\,t^{\delta}_{\rho\bar{\tau}}\mkern1.5mu d^{\beta\gamma\delta}\mkern1.5mu
t^{a}_{k\bar{i}}\,J^{\beta}\mkern1.5mu J^{\gamma}\mkern1.5mu \partial \psi^{(\rho\bar{i})}\mkern1.5mu
\psi^{(\bar{\tau}k)}$
$\displaystyle +\mskip4mu c_{237}\,\delta_{\rho\bar{\tau}}\mkern1.5mu \delta_{\beta\gamma}\mkern1.5mu
t^{a}_{k\bar{i}}\,J^{\beta}\mkern1.5mu J^{\gamma}\mkern1.5mu \psi^{(\rho\bar{i})}\mkern1.5mu \partial
\psi^{(\bar{\tau}k)}$
$\displaystyle +\mskip4mu c_{238}\,t^{\delta}_{\rho\bar{\tau}}\mkern1.5mu d^{\beta\gamma\delta}\mkern1.5mu
t^{a}_{k\bar{i}}\,J^{\beta}\mkern1.5mu J^{\gamma}\mkern1.5mu \psi^{(\rho\bar{i})}\mkern1.5mu \partial
\psi^{(\bar{\tau}k)}$
$\displaystyle +\mskip4mu c_{239}\,\delta_{\rho\bar{\tau}}\mkern1.5mu \delta_{\sigma\bar{\nu}}\mkern1.5mu
\delta_{\beta\gamma}\mkern1.5mu \delta_{k\bar{i}}\mkern1.5mu t^{a}_{l\bar{g}}\,J^{\beta}\mkern1.5mu
J^{\gamma}\mkern1.5mu \psi^{(\rho\bar{i})}\mkern1.5mu \psi^{(\sigma\bar{g})}\mkern1.5mu
\psi^{(\bar{\tau}k)}\mkern1.5mu \psi^{(\bar{\nu}l)}$
$\displaystyle +\mskip4mu c_{240}\,\delta_{\rho\bar{\tau}}\mkern1.5mu \delta_{\sigma\bar{\nu}}\mkern1.5mu
\delta_{\beta\gamma}\mkern1.5mu t^{b}_{k\bar{i}}\mkern1.5mu t^{c}_{l\bar{g}}\mkern1.5mu
d^{abc}\,J^{\beta}\mkern1.5mu J^{\gamma}\mkern1.5mu \psi^{(\rho\bar{i})}\mkern1.5mu
\psi^{(\sigma\bar{g})}\mkern1.5mu \psi^{(\bar{\tau}k)}\mkern1.5mu \psi^{(\bar{\nu}l)}$
$\displaystyle +\mskip4mu c_{241}\,\delta_{\rho\bar{\tau}}\mkern1.5mu
t^{\delta}_{\sigma\bar{\nu}}\mkern1.5mu d^{\beta\gamma\delta}\mkern1.5mu \delta_{k\bar{i}}\mkern1.5mu
t^{a}_{l\bar{g}}\,J^{\beta}\mkern1.5mu J^{\gamma}\mkern1.5mu \psi^{(\rho\bar{i})}\mkern1.5mu
\psi^{(\sigma\bar{g})}\mkern1.5mu \psi^{(\bar{\tau}k)}\mkern1.5mu \psi^{(\bar{\nu}l)}$
$\displaystyle +\mskip4mu c_{242}\,\delta_{\rho\bar{\tau}}\mkern1.5mu
t^{\delta}_{\sigma\bar{\nu}}\mkern1.5mu d^{\beta\gamma\delta}\mkern1.5mu t^{a}_{k\bar{i}}\mkern1.5mu
\delta_{l\bar{g}}\,J^{\beta}\mkern1.5mu J^{\gamma}\mkern1.5mu \psi^{(\rho\bar{i})}\mkern1.5mu
\psi^{(\sigma\bar{g})}\mkern1.5mu \psi^{(\bar{\tau}k)}\mkern1.5mu \psi^{(\bar{\nu}l)}$
$\displaystyle +\mskip4mu c_{243}\,\delta_{\rho\bar{\tau}}\mkern1.5mu
t^{\delta}_{\sigma\bar{\nu}}\mkern1.5mu d^{\beta\gamma\delta}\mkern1.5mu t^{b}_{k\bar{i}}\mkern1.5mu
t^{c}_{l\bar{g}}\mkern1.5mu d^{abc}\,J^{\beta}\mkern1.5mu J^{\gamma}\mkern1.5mu
\psi^{(\rho\bar{i})}\mkern1.5mu \psi^{(\sigma\bar{g})}\mkern1.5mu \psi^{(\bar{\tau}k)}\mkern1.5mu
\psi^{(\bar{\nu}l)}$
$\displaystyle +\mskip4mu c_{244}\,\delta_{\rho\bar{\tau}}\mkern1.5mu
t^{\delta}_{\sigma\bar{\nu}}\mkern1.5mu d^{\beta\gamma\delta}\mkern1.5mu t^{b}_{k\bar{i}}\mkern1.5mu
t^{c}_{l\bar{g}}\mkern1.5mu f^{abc}\,J^{\beta}\mkern1.5mu J^{\gamma}\mkern1.5mu
\psi^{(\rho\bar{i})}\mkern1.5mu \psi^{(\sigma\bar{g})}\mkern1.5mu \psi^{(\bar{\tau}k)}\mkern1.5mu
\psi^{(\bar{\nu}l)}$
$\displaystyle +\mskip4mu c_{245}\,t^{\delta}_{\rho\bar{\tau}}\mkern1.5mu
t^{\omega}_{\sigma\bar{\nu}}\mkern1.5mu \delta_{\beta\delta}\mkern1.5mu \delta_{\gamma\omega}\mkern1.5mu
\delta_{k\bar{i}}\mkern1.5mu t^{a}_{l\bar{g}}\,J^{\beta}\mkern1.5mu J^{\gamma}\mkern1.5mu
\psi^{(\rho\bar{i})}\mkern1.5mu \psi^{(\sigma\bar{g})}\mkern1.5mu \psi^{(\bar{\tau}k)}\mkern1.5mu
\psi^{(\bar{\nu}l)}$
$\displaystyle +\mskip4mu c_{246}\,t^{\delta}_{\rho\bar{\tau}}\mkern1.5mu
t^{\omega}_{\sigma\bar{\nu}}\mkern1.5mu \delta_{\beta\delta}\mkern1.5mu \delta_{\gamma\omega}\mkern1.5mu
t^{b}_{k\bar{i}}\mkern1.5mu t^{c}_{l\bar{g}}\mkern1.5mu d^{abc}\,J^{\beta}\mkern1.5mu J^{\gamma}\mkern1.5mu
\psi^{(\rho\bar{i})}\mkern1.5mu \psi^{(\sigma\bar{g})}\mkern1.5mu \psi^{(\bar{\tau}k)}\mkern1.5mu
\psi^{(\bar{\nu}l)}$
$\displaystyle +\mskip4mu c_{247}\,t^{\gamma}_{\rho\bar{\tau}}\mkern1.5mu \delta_{\beta\gamma}\mkern1.5mu
\delta_{k\bar{i}}\,J^{\beta}\mkern1.5mu \partial J^{a}\mkern1.5mu \psi^{(\rho\bar{i})}\mkern1.5mu
\psi^{(\bar{\tau}k)}$
$\displaystyle +\mskip4mu c_{248}\,t^{\gamma}_{\rho\bar{\tau}}\mkern1.5mu \delta_{\beta\gamma}\mkern1.5mu
t^{c}_{k\bar{i}}\mkern1.5mu d^{abc}\,J^{\beta}\mkern1.5mu \partial J^{b}\mkern1.5mu
\psi^{(\rho\bar{i})}\mkern1.5mu \psi^{(\bar{\tau}k)}$
$\displaystyle +\mskip4mu c_{249}\,t^{\gamma}_{\rho\bar{\tau}}\mkern1.5mu \delta_{\beta\gamma}\mkern1.5mu
t^{c}_{k\bar{i}}\mkern1.5mu f^{abc}\,J^{\beta}\mkern1.5mu \partial J^{b}\mkern1.5mu
\psi^{(\rho\bar{i})}\mkern1.5mu \psi^{(\bar{\tau}k)}$
$\displaystyle +\mskip4mu c_{250}\,t^{\gamma}_{\rho\bar{\tau}}\mkern1.5mu \delta_{\beta\gamma}\mkern1.5mu
\delta_{k\bar{i}}\,J^{\beta}\mkern1.5mu J^{a}\mkern1.5mu \partial \psi^{(\rho\bar{i})}\mkern1.5mu
\psi^{(\bar{\tau}k)}$
$\displaystyle +\mskip4mu c_{251}\,t^{\gamma}_{\rho\bar{\tau}}\mkern1.5mu \delta_{\beta\gamma}\mkern1.5mu
t^{c}_{k\bar{i}}\mkern1.5mu d^{abc}\,J^{\beta}\mkern1.5mu J^{b}\mkern1.5mu \partial
\psi^{(\rho\bar{i})}\mkern1.5mu \psi^{(\bar{\tau}k)}$
$\displaystyle +\mskip4mu c_{252}\,t^{\gamma}_{\rho\bar{\tau}}\mkern1.5mu \delta_{\beta\gamma}\mkern1.5mu
t^{c}_{k\bar{i}}\mkern1.5mu f^{abc}\,J^{\beta}\mkern1.5mu J^{b}\mkern1.5mu \partial
\psi^{(\rho\bar{i})}\mkern1.5mu \psi^{(\bar{\tau}k)}$
$\displaystyle +\mskip4mu c_{253}\,t^{\gamma}_{\rho\bar{\tau}}\mkern1.5mu \delta_{\beta\gamma}\mkern1.5mu
\delta_{k\bar{i}}\,J^{\beta}\mkern1.5mu J^{a}\mkern1.5mu \psi^{(\rho\bar{i})}\mkern1.5mu \partial
\psi^{(\bar{\tau}k)}$
$\displaystyle +\mskip4mu c_{254}\,t^{\gamma}_{\rho\bar{\tau}}\mkern1.5mu \delta_{\beta\gamma}\mkern1.5mu
t^{c}_{k\bar{i}}\mkern1.5mu d^{abc}\,J^{\beta}\mkern1.5mu J^{b}\mkern1.5mu \psi^{(\rho\bar{i})}\mkern1.5mu
\partial \psi^{(\bar{\tau}k)}$
$\displaystyle +\mskip4mu c_{255}\,t^{\gamma}_{\rho\bar{\tau}}\mkern1.5mu \delta_{\beta\gamma}\mkern1.5mu
t^{c}_{k\bar{i}}\mkern1.5mu f^{abc}\,J^{\beta}\mkern1.5mu J^{b}\mkern1.5mu \psi^{(\rho\bar{i})}\mkern1.5mu
\partial \psi^{(\bar{\tau}k)}$
$\displaystyle +\mskip4mu c_{256}\,\delta_{\rho\bar{\tau}}\mkern1.5mu
t^{\gamma}_{\sigma\bar{\nu}}\mkern1.5mu \delta_{\beta\gamma}\mkern1.5mu \delta_{k\bar{i}}\mkern1.5mu
\delta_{l\bar{g}}\,J^{\beta}\mkern1.5mu J^{a}\mkern1.5mu \psi^{(\rho\bar{i})}\mkern1.5mu
\psi^{(\sigma\bar{g})}\mkern1.5mu \psi^{(\bar{\tau}k)}\mkern1.5mu \psi^{(\bar{\nu}l)}$
$\displaystyle +\mskip4mu c_{257}\,\delta_{\rho\bar{\tau}}\mkern1.5mu
t^{\gamma}_{\sigma\bar{\nu}}\mkern1.5mu \delta_{\beta\gamma}\mkern1.5mu \delta_{k\bar{i}}\mkern1.5mu
t^{c}_{l\bar{g}}\mkern1.5mu d^{abc}\,J^{\beta}\mkern1.5mu J^{b}\mkern1.5mu \psi^{(\rho\bar{i})}\mkern1.5mu
\psi^{(\sigma\bar{g})}\mkern1.5mu \psi^{(\bar{\tau}k)}\mkern1.5mu \psi^{(\bar{\nu}l)}$
$\displaystyle +\mskip4mu c_{258}\,\delta_{\rho\bar{\tau}}\mkern1.5mu
t^{\gamma}_{\sigma\bar{\nu}}\mkern1.5mu \delta_{\beta\gamma}\mkern1.5mu t^{c}_{k\bar{i}}\mkern1.5mu
\delta_{l\bar{g}}\mkern1.5mu d^{abc}\,J^{\beta}\mkern1.5mu J^{b}\mkern1.5mu \psi^{(\rho\bar{i})}\mkern1.5mu
\psi^{(\sigma\bar{g})}\mkern1.5mu \psi^{(\bar{\tau}k)}\mkern1.5mu \psi^{(\bar{\nu}l)}$
$\displaystyle +\mskip4mu c_{259}\,\delta_{\rho\bar{\tau}}\mkern1.5mu
t^{\gamma}_{\sigma\bar{\nu}}\mkern1.5mu \delta_{\beta\gamma}\mkern1.5mu t^{c}_{k\bar{i}}\mkern1.5mu
\delta_{l\bar{g}}\mkern1.5mu f^{abc}\,J^{\beta}\mkern1.5mu J^{b}\mkern1.5mu \psi^{(\rho\bar{i})}\mkern1.5mu
\psi^{(\sigma\bar{g})}\mkern1.5mu \psi^{(\bar{\tau}k)}\mkern1.5mu \psi^{(\bar{\nu}l)}$
$\displaystyle +\mskip4mu c_{260}\,\delta_{\rho\bar{\tau}}\mkern1.5mu
t^{\gamma}_{\sigma\bar{\nu}}\mkern1.5mu \delta_{\beta\gamma}\mkern1.5mu t^{c}_{k\bar{i}}\mkern1.5mu
t^{r}_{l\bar{g}}\mkern1.5mu \delta_{cr}\,J^{\beta}\mkern1.5mu J^{a}\mkern1.5mu
\psi^{(\rho\bar{i})}\mkern1.5mu \psi^{(\sigma\bar{g})}\mkern1.5mu \psi^{(\bar{\tau}k)}\mkern1.5mu
\psi^{(\bar{\nu}l)}$
$\displaystyle +\mskip4mu c_{261}\,\delta_{\rho\bar{\tau}}\mkern1.5mu
t^{\gamma}_{\sigma\bar{\nu}}\mkern1.5mu \delta_{\beta\gamma}\mkern1.5mu t^{a}_{k\bar{i}}\mkern1.5mu
t^{r}_{l\bar{g}}\mkern1.5mu \delta_{br}\,J^{\beta}\mkern1.5mu J^{b}\mkern1.5mu
\psi^{(\rho\bar{i})}\mkern1.5mu \psi^{(\sigma\bar{g})}\mkern1.5mu \psi^{(\bar{\tau}k)}\mkern1.5mu
\psi^{(\bar{\nu}l)}$
$\displaystyle +\mskip4mu c_{262}\,\delta_{\rho\bar{\tau}}\mkern1.5mu
t^{\gamma}_{\sigma\bar{\nu}}\mkern1.5mu \delta_{\beta\gamma}\mkern1.5mu t^{c}_{k\bar{i}}\mkern1.5mu
t^{a}_{l\bar{g}}\mkern1.5mu \delta_{bc}\,J^{\beta}\mkern1.5mu J^{b}\mkern1.5mu
\psi^{(\rho\bar{i})}\mkern1.5mu \psi^{(\sigma\bar{g})}\mkern1.5mu \psi^{(\bar{\tau}k)}\mkern1.5mu
\psi^{(\bar{\nu}l)}$
$\displaystyle +\mskip4mu c_{263}\,\delta_{\rho\bar{\tau}}\mkern1.5mu
t^{\gamma}_{\sigma\bar{\nu}}\mkern1.5mu \delta_{\beta\gamma}\mkern1.5mu t^{c}_{k\bar{i}}\mkern1.5mu
t^{r}_{l\bar{g}}\mkern1.5mu d^{abh}\mkern1.5mu d^{crh}\,J^{\beta}\mkern1.5mu J^{b}\mkern1.5mu
\psi^{(\rho\bar{i})}\mkern1.5mu \psi^{(\sigma\bar{g})}\mkern1.5mu \psi^{(\bar{\tau}k)}\mkern1.5mu
\psi^{(\bar{\nu}l)}$
$\displaystyle +\mskip4mu c_{264}\,\delta_{\rho\bar{\tau}}\mkern1.5mu
t^{\gamma}_{\sigma\bar{\nu}}\mkern1.5mu \delta_{\beta\gamma}\mkern1.5mu t^{c}_{k\bar{i}}\mkern1.5mu
t^{r}_{l\bar{g}}\mkern1.5mu d^{ach}\mkern1.5mu d^{brh}\,J^{\beta}\mkern1.5mu J^{b}\mkern1.5mu
\psi^{(\rho\bar{i})}\mkern1.5mu \psi^{(\sigma\bar{g})}\mkern1.5mu \psi^{(\bar{\tau}k)}\mkern1.5mu
\psi^{(\bar{\nu}l)}$
$\displaystyle +\mskip4mu c_{265}\,\delta_{\rho\bar{\tau}}\mkern1.5mu
t^{\gamma}_{\sigma\bar{\nu}}\mkern1.5mu \delta_{\beta\gamma}\mkern1.5mu t^{c}_{k\bar{i}}\mkern1.5mu
t^{r}_{l\bar{g}}\mkern1.5mu d^{arh}\mkern1.5mu d^{bch}\,J^{\beta}\mkern1.5mu J^{b}\mkern1.5mu
\psi^{(\rho\bar{i})}\mkern1.5mu \psi^{(\sigma\bar{g})}\mkern1.5mu \psi^{(\bar{\tau}k)}\mkern1.5mu
\psi^{(\bar{\nu}l)}$
$\displaystyle +\mskip4mu c_{266}\,\delta_{\rho\bar{\tau}}\mkern1.5mu
t^{\gamma}_{\sigma\bar{\nu}}\mkern1.5mu \delta_{\beta\gamma}\mkern1.5mu t^{c}_{k\bar{i}}\mkern1.5mu
t^{r}_{l\bar{g}}\mkern1.5mu d^{abh}\mkern1.5mu f^{crh}\,J^{\beta}\mkern1.5mu J^{b}\mkern1.5mu
\psi^{(\rho\bar{i})}\mkern1.5mu \psi^{(\sigma\bar{g})}\mkern1.5mu \psi^{(\bar{\tau}k)}\mkern1.5mu
\psi^{(\bar{\nu}l)}$
$\displaystyle +\mskip4mu c_{267}\,\delta_{\rho\bar{\tau}}\mkern1.5mu
t^{\gamma}_{\sigma\bar{\nu}}\mkern1.5mu \delta_{\beta\gamma}\mkern1.5mu t^{c}_{k\bar{i}}\mkern1.5mu
t^{r}_{l\bar{g}}\mkern1.5mu d^{arh}\mkern1.5mu f^{bch}\,J^{\beta}\mkern1.5mu J^{b}\mkern1.5mu
\psi^{(\rho\bar{i})}\mkern1.5mu \psi^{(\sigma\bar{g})}\mkern1.5mu \psi^{(\bar{\tau}k)}\mkern1.5mu
\psi^{(\bar{\nu}l)}$
$\displaystyle +\mskip4mu c_{268}\,d^{abc}\,\partial J^{b}\mkern1.5mu \partial J^{c}$
$\displaystyle +\mskip4mu c_{269}\,d^{abc}\,J^{b}\mkern1.5mu \partial^{2}J^{c}$
$\displaystyle +\mskip4mu c_{270}\,f^{abc}\,J^{b}\mkern1.5mu \partial^{2}J^{c}$
$\displaystyle +\mskip4mu c_{271}\,\delta_{\rho\bar{\tau}}\mkern1.5mu \delta_{k\bar{i}}\mkern1.5mu
d^{abc}\,J^{b}\mkern1.5mu \partial J^{c}\mkern1.5mu \psi^{(\rho\bar{i})}\mkern1.5mu \psi^{(\bar{\tau}k)}$
$\displaystyle +\mskip4mu c_{272}\,\delta_{\rho\bar{\tau}}\mkern1.5mu \delta_{k\bar{i}}\mkern1.5mu
f^{abc}\,J^{b}\mkern1.5mu \partial J^{c}\mkern1.5mu \psi^{(\rho\bar{i})}\mkern1.5mu \psi^{(\bar{\tau}k)}$
$\displaystyle +\mskip4mu c_{273}\,\delta_{\rho\bar{\tau}}\mkern1.5mu t^{r}_{k\bar{i}}\mkern1.5mu
\delta_{cr}\,J^{a}\mkern1.5mu \partial J^{c}\mkern1.5mu \psi^{(\rho\bar{i})}\mkern1.5mu
\psi^{(\bar{\tau}k)}$
$\displaystyle +\mskip4mu c_{274}\,\delta_{\rho\bar{\tau}}\mkern1.5mu t^{r}_{k\bar{i}}\mkern1.5mu
\delta_{br}\,J^{b}\mkern1.5mu \partial J^{a}\mkern1.5mu \psi^{(\rho\bar{i})}\mkern1.5mu
\psi^{(\bar{\tau}k)}$
$\displaystyle +\mskip4mu c_{275}\,\delta_{\rho\bar{\tau}}\mkern1.5mu t^{a}_{k\bar{i}}\mkern1.5mu
\delta_{bc}\,J^{b}\mkern1.5mu \partial J^{c}\mkern1.5mu \psi^{(\rho\bar{i})}\mkern1.5mu
\psi^{(\bar{\tau}k)}$
$\displaystyle +\mskip4mu c_{276}\,\delta_{\rho\bar{\tau}}\mkern1.5mu t^{r}_{k\bar{i}}\mkern1.5mu
d^{abh}\mkern1.5mu d^{crh}\,J^{b}\mkern1.5mu \partial J^{c}\mkern1.5mu \psi^{(\rho\bar{i})}\mkern1.5mu
\psi^{(\bar{\tau}k)}$
$\displaystyle +\mskip4mu c_{277}\,\delta_{\rho\bar{\tau}}\mkern1.5mu t^{r}_{k\bar{i}}\mkern1.5mu
d^{ach}\mkern1.5mu d^{brh}\,J^{b}\mkern1.5mu \partial J^{c}\mkern1.5mu \psi^{(\rho\bar{i})}\mkern1.5mu
\psi^{(\bar{\tau}k)}$
$\displaystyle +\mskip4mu c_{278}\,\delta_{\rho\bar{\tau}}\mkern1.5mu t^{r}_{k\bar{i}}\mkern1.5mu
d^{arh}\mkern1.5mu d^{bch}\,J^{b}\mkern1.5mu \partial J^{c}\mkern1.5mu \psi^{(\rho\bar{i})}\mkern1.5mu
\psi^{(\bar{\tau}k)}$
$\displaystyle +\mskip4mu c_{279}\,\delta_{\rho\bar{\tau}}\mkern1.5mu t^{r}_{k\bar{i}}\mkern1.5mu
d^{abh}\mkern1.5mu f^{crh}\,J^{b}\mkern1.5mu \partial J^{c}\mkern1.5mu \psi^{(\rho\bar{i})}\mkern1.5mu
\psi^{(\bar{\tau}k)}$
$\displaystyle +\mskip4mu c_{280}\,\delta_{\rho\bar{\tau}}\mkern1.5mu t^{r}_{k\bar{i}}\mkern1.5mu
d^{ach}\mkern1.5mu f^{brh}\,J^{b}\mkern1.5mu \partial J^{c}\mkern1.5mu \psi^{(\rho\bar{i})}\mkern1.5mu
\psi^{(\bar{\tau}k)}$
$\displaystyle +\mskip4mu c_{281}\,\delta_{\rho\bar{\tau}}\mkern1.5mu t^{r}_{k\bar{i}}\mkern1.5mu
d^{arh}\mkern1.5mu f^{bch}\,J^{b}\mkern1.5mu \partial J^{c}\mkern1.5mu \psi^{(\rho\bar{i})}\mkern1.5mu
\psi^{(\bar{\tau}k)}$
$\displaystyle +\mskip4mu c_{282}\,\delta_{\rho\bar{\tau}}\mkern1.5mu \delta_{k\bar{i}}\mkern1.5mu
d^{abc}\,J^{b}\mkern1.5mu J^{c}\mkern1.5mu \partial \psi^{(\rho\bar{i})}\mkern1.5mu \psi^{(\bar{\tau}k)}$
$\displaystyle +\mskip4mu c_{283}\,\delta_{\rho\bar{\tau}}\mkern1.5mu t^{r}_{k\bar{i}}\mkern1.5mu
\delta_{cr}\,J^{a}\mkern1.5mu J^{c}\mkern1.5mu \partial \psi^{(\rho\bar{i})}\mkern1.5mu
\psi^{(\bar{\tau}k)}$
$\displaystyle +\mskip4mu c_{284}\,\delta_{\rho\bar{\tau}}\mkern1.5mu t^{a}_{k\bar{i}}\mkern1.5mu
\delta_{bc}\,J^{b}\mkern1.5mu J^{c}\mkern1.5mu \partial \psi^{(\rho\bar{i})}\mkern1.5mu
\psi^{(\bar{\tau}k)}$
$\displaystyle +\mskip4mu c_{285}\,\delta_{\rho\bar{\tau}}\mkern1.5mu t^{r}_{k\bar{i}}\mkern1.5mu
d^{abh}\mkern1.5mu d^{crh}\,J^{b}\mkern1.5mu J^{c}\mkern1.5mu \partial \psi^{(\rho\bar{i})}\mkern1.5mu
\psi^{(\bar{\tau}k)}$
$\displaystyle +\mskip4mu c_{286}\,\delta_{\rho\bar{\tau}}\mkern1.5mu t^{r}_{k\bar{i}}\mkern1.5mu
d^{arh}\mkern1.5mu d^{bch}\,J^{b}\mkern1.5mu J^{c}\mkern1.5mu \partial \psi^{(\rho\bar{i})}\mkern1.5mu
\psi^{(\bar{\tau}k)}$
$\displaystyle +\mskip4mu c_{287}\,\delta_{\rho\bar{\tau}}\mkern1.5mu t^{r}_{k\bar{i}}\mkern1.5mu
d^{abh}\mkern1.5mu f^{crh}\,J^{b}\mkern1.5mu J^{c}\mkern1.5mu \partial \psi^{(\rho\bar{i})}\mkern1.5mu
\psi^{(\bar{\tau}k)}$
$\displaystyle +\mskip4mu c_{288}\,\delta_{\rho\bar{\tau}}\mkern1.5mu \delta_{k\bar{i}}\mkern1.5mu
d^{abc}\,J^{b}\mkern1.5mu J^{c}\mkern1.5mu \psi^{(\rho\bar{i})}\mkern1.5mu \partial \psi^{(\bar{\tau}k)}$
$\displaystyle +\mskip4mu c_{289}\,\delta_{\rho\bar{\tau}}\mkern1.5mu t^{r}_{k\bar{i}}\mkern1.5mu
\delta_{cr}\,J^{a}\mkern1.5mu J^{c}\mkern1.5mu \psi^{(\rho\bar{i})}\mkern1.5mu \partial
\psi^{(\bar{\tau}k)}$
$\displaystyle +\mskip4mu c_{290}\,\delta_{\rho\bar{\tau}}\mkern1.5mu t^{a}_{k\bar{i}}\mkern1.5mu
\delta_{bc}\,J^{b}\mkern1.5mu J^{c}\mkern1.5mu \psi^{(\rho\bar{i})}\mkern1.5mu \partial
\psi^{(\bar{\tau}k)}$
$\displaystyle +\mskip4mu c_{291}\,\delta_{\rho\bar{\tau}}\mkern1.5mu t^{r}_{k\bar{i}}\mkern1.5mu
d^{abh}\mkern1.5mu d^{crh}\,J^{b}\mkern1.5mu J^{c}\mkern1.5mu \psi^{(\rho\bar{i})}\mkern1.5mu \partial
\psi^{(\bar{\tau}k)}$
$\displaystyle +\mskip4mu c_{292}\,\delta_{\rho\bar{\tau}}\mkern1.5mu t^{r}_{k\bar{i}}\mkern1.5mu
d^{arh}\mkern1.5mu d^{bch}\,J^{b}\mkern1.5mu J^{c}\mkern1.5mu \psi^{(\rho\bar{i})}\mkern1.5mu \partial
\psi^{(\bar{\tau}k)}$
$\displaystyle +\mskip4mu c_{293}\,\delta_{\rho\bar{\tau}}\mkern1.5mu t^{r}_{k\bar{i}}\mkern1.5mu
d^{abh}\mkern1.5mu f^{crh}\,J^{b}\mkern1.5mu J^{c}\mkern1.5mu \psi^{(\rho\bar{i})}\mkern1.5mu \partial
\psi^{(\bar{\tau}k)}$
$\displaystyle +\mskip4mu c_{294}\,\delta_{\rho\bar{\tau}}\mkern1.5mu \delta_{\sigma\bar{\nu}}\mkern1.5mu
\delta_{k\bar{i}}\mkern1.5mu \delta_{l\bar{g}}\mkern1.5mu d^{abc}\,J^{b}\mkern1.5mu J^{c}\mkern1.5mu
\psi^{(\rho\bar{i})}\mkern1.5mu \psi^{(\sigma\bar{g})}\mkern1.5mu \psi^{(\bar{\tau}k)}\mkern1.5mu
\psi^{(\bar{\nu}l)}$
$\displaystyle +\mskip4mu c_{295}\,\delta_{\rho\bar{\tau}}\mkern1.5mu \delta_{\sigma\bar{\nu}}\mkern1.5mu
\delta_{k\bar{i}}\mkern1.5mu t^{r}_{l\bar{g}}\mkern1.5mu \delta_{cr}\,J^{a}\mkern1.5mu J^{c}\mkern1.5mu
\psi^{(\rho\bar{i})}\mkern1.5mu \psi^{(\sigma\bar{g})}\mkern1.5mu \psi^{(\bar{\tau}k)}\mkern1.5mu
\psi^{(\bar{\nu}l)}$
$\displaystyle +\mskip4mu c_{296}\,\delta_{\rho\bar{\tau}}\mkern1.5mu \delta_{\sigma\bar{\nu}}\mkern1.5mu
\delta_{k\bar{i}}\mkern1.5mu t^{a}_{l\bar{g}}\mkern1.5mu \delta_{bc}\,J^{b}\mkern1.5mu J^{c}\mkern1.5mu
\psi^{(\rho\bar{i})}\mkern1.5mu \psi^{(\sigma\bar{g})}\mkern1.5mu \psi^{(\bar{\tau}k)}\mkern1.5mu
\psi^{(\bar{\nu}l)}$
$\displaystyle +\mskip4mu c_{297}\,\delta_{\rho\bar{\tau}}\mkern1.5mu \delta_{\sigma\bar{\nu}}\mkern1.5mu
\delta_{k\bar{i}}\mkern1.5mu t^{r}_{l\bar{g}}\mkern1.5mu d^{abh}\mkern1.5mu d^{crh}\,J^{b}\mkern1.5mu
J^{c}\mkern1.5mu \psi^{(\rho\bar{i})}\mkern1.5mu \psi^{(\sigma\bar{g})}\mkern1.5mu
\psi^{(\bar{\tau}k)}\mkern1.5mu \psi^{(\bar{\nu}l)}$
$\displaystyle +\mskip4mu c_{298}\,\delta_{\rho\bar{\tau}}\mkern1.5mu \delta_{\sigma\bar{\nu}}\mkern1.5mu
\delta_{k\bar{i}}\mkern1.5mu t^{r}_{l\bar{g}}\mkern1.5mu d^{arh}\mkern1.5mu d^{bch}\,J^{b}\mkern1.5mu
J^{c}\mkern1.5mu \psi^{(\rho\bar{i})}\mkern1.5mu \psi^{(\sigma\bar{g})}\mkern1.5mu
\psi^{(\bar{\tau}k)}\mkern1.5mu \psi^{(\bar{\nu}l)}$
$\displaystyle +\mskip4mu c_{299}\,\delta_{\rho\bar{\tau}}\mkern1.5mu \delta_{\sigma\bar{\nu}}\mkern1.5mu
\delta_{k\bar{i}}\mkern1.5mu t^{r}_{l\bar{g}}\mkern1.5mu d^{abh}\mkern1.5mu f^{crh}\,J^{b}\mkern1.5mu
J^{c}\mkern1.5mu \psi^{(\rho\bar{i})}\mkern1.5mu \psi^{(\sigma\bar{g})}\mkern1.5mu
\psi^{(\bar{\tau}k)}\mkern1.5mu \psi^{(\bar{\nu}l)}$
$\displaystyle +\mskip4mu c_{300}\,\delta_{\rho\bar{\tau}}\mkern1.5mu \delta_{\sigma\bar{\nu}}\mkern1.5mu
t^{r}_{k\bar{i}}\mkern1.5mu t^{h}_{l\bar{g}}\mkern1.5mu d^{crh}\,J^{a}\mkern1.5mu J^{c}\mkern1.5mu
\psi^{(\rho\bar{i})}\mkern1.5mu \psi^{(\sigma\bar{g})}\mkern1.5mu \psi^{(\bar{\tau}k)}\mkern1.5mu
\psi^{(\bar{\nu}l)}$
$\displaystyle +\mskip4mu c_{301}\,\delta_{\rho\bar{\tau}}\mkern1.5mu \delta_{\sigma\bar{\nu}}\mkern1.5mu
t^{a}_{k\bar{i}}\mkern1.5mu t^{h}_{l\bar{g}}\mkern1.5mu d^{bch}\,J^{b}\mkern1.5mu J^{c}\mkern1.5mu
\psi^{(\rho\bar{i})}\mkern1.5mu \psi^{(\sigma\bar{g})}\mkern1.5mu \psi^{(\bar{\tau}k)}\mkern1.5mu
\psi^{(\bar{\nu}l)}$
$\displaystyle +\mskip4mu c_{302}\,\delta_{\rho\bar{\tau}}\mkern1.5mu \delta_{\sigma\bar{\nu}}\mkern1.5mu
t^{r}_{k\bar{i}}\mkern1.5mu t^{h}_{l\bar{g}}\mkern1.5mu \delta_{br}\mkern1.5mu d^{ach}\,J^{b}\mkern1.5mu
J^{c}\mkern1.5mu \psi^{(\rho\bar{i})}\mkern1.5mu \psi^{(\sigma\bar{g})}\mkern1.5mu
\psi^{(\bar{\tau}k)}\mkern1.5mu \psi^{(\bar{\nu}l)}$
$\displaystyle +\mskip4mu c_{303}\,\delta_{\rho\bar{\tau}}\mkern1.5mu \delta_{\sigma\bar{\nu}}\mkern1.5mu
t^{r}_{k\bar{i}}\mkern1.5mu t^{h}_{l\bar{g}}\mkern1.5mu \delta_{br}\mkern1.5mu f^{ach}\,J^{b}\mkern1.5mu
J^{c}\mkern1.5mu \psi^{(\rho\bar{i})}\mkern1.5mu \psi^{(\sigma\bar{g})}\mkern1.5mu
\psi^{(\bar{\tau}k)}\mkern1.5mu \psi^{(\bar{\nu}l)}$
$\displaystyle +\mskip4mu c_{304}\,\delta_{\rho\bar{\tau}}\mkern1.5mu \delta_{\sigma\bar{\nu}}\mkern1.5mu
t^{r}_{k\bar{i}}\mkern1.5mu t^{h}_{l\bar{g}}\mkern1.5mu \delta_{rh}\mkern1.5mu d^{abc}\,J^{b}\mkern1.5mu
J^{c}\mkern1.5mu \psi^{(\rho\bar{i})}\mkern1.5mu \psi^{(\sigma\bar{g})}\mkern1.5mu
\psi^{(\bar{\tau}k)}\mkern1.5mu \psi^{(\bar{\nu}l)}$
$\displaystyle +\mskip4mu c_{305}\,\delta_{\rho\bar{\tau}}\mkern1.5mu \delta_{\sigma\bar{\nu}}\mkern1.5mu
t^{r}_{k\bar{i}}\mkern1.5mu t^{h}_{l\bar{g}}\mkern1.5mu d^{abe}\mkern1.5mu d^{eco}\mkern1.5mu
d^{orh}\,J^{b}\mkern1.5mu J^{c}\mkern1.5mu \psi^{(\rho\bar{i})}\mkern1.5mu \psi^{(\sigma\bar{g})}\mkern1.5mu
\psi^{(\bar{\tau}k)}\mkern1.5mu \psi^{(\bar{\nu}l)}$
$\displaystyle +\mskip4mu c_{306}\,\delta_{\rho\bar{\tau}}\mkern1.5mu \delta_{\sigma\bar{\nu}}\mkern1.5mu
t^{r}_{k\bar{i}}\mkern1.5mu t^{h}_{l\bar{g}}\mkern1.5mu d^{abe}\mkern1.5mu f^{eco}\mkern1.5mu
d^{orh}\,J^{b}\mkern1.5mu J^{c}\mkern1.5mu \psi^{(\rho\bar{i})}\mkern1.5mu \psi^{(\sigma\bar{g})}\mkern1.5mu
\psi^{(\bar{\tau}k)}\mkern1.5mu \psi^{(\bar{\nu}l)}$
$\displaystyle +\mskip4mu c_{307}\,\delta_{\rho\bar{\tau}}\mkern1.5mu \delta_{\sigma\bar{\nu}}\mkern1.5mu
t^{r}_{k\bar{i}}\mkern1.5mu t^{h}_{l\bar{g}}\mkern1.5mu f^{abe}\mkern1.5mu f^{eco}\mkern1.5mu
d^{orh}\,J^{b}\mkern1.5mu J^{c}\mkern1.5mu \psi^{(\rho\bar{i})}\mkern1.5mu \psi^{(\sigma\bar{g})}\mkern1.5mu
\psi^{(\bar{\tau}k)}\mkern1.5mu \psi^{(\bar{\nu}l)}$
$\displaystyle +\mskip4mu c_{308}\,\delta_{\rho\bar{\tau}}\mkern1.5mu \delta_{\sigma\bar{\nu}}\mkern1.5mu
t^{r}_{k\bar{i}}\mkern1.5mu t^{h}_{l\bar{g}}\mkern1.5mu d^{abe}\mkern1.5mu d^{ero}\mkern1.5mu
d^{och}\,J^{b}\mkern1.5mu J^{c}\mkern1.5mu \psi^{(\rho\bar{i})}\mkern1.5mu \psi^{(\sigma\bar{g})}\mkern1.5mu
\psi^{(\bar{\tau}k)}\mkern1.5mu \psi^{(\bar{\nu}l)}$
$\displaystyle +\mskip4mu c_{309}\,\delta_{\rho\bar{\tau}}\mkern1.5mu \delta_{\sigma\bar{\nu}}\mkern1.5mu
t^{r}_{k\bar{i}}\mkern1.5mu t^{h}_{l\bar{g}}\mkern1.5mu f^{abe}\mkern1.5mu d^{ero}\mkern1.5mu
d^{och}\,J^{b}\mkern1.5mu J^{c}\mkern1.5mu \psi^{(\rho\bar{i})}\mkern1.5mu \psi^{(\sigma\bar{g})}\mkern1.5mu
\psi^{(\bar{\tau}k)}\mkern1.5mu \psi^{(\bar{\nu}l)}$
$\displaystyle +\mskip4mu c_{310}\,\delta_{\rho\bar{\tau}}\mkern1.5mu \delta_{\sigma\bar{\nu}}\mkern1.5mu
t^{r}_{k\bar{i}}\mkern1.5mu t^{h}_{l\bar{g}}\mkern1.5mu d^{are}\mkern1.5mu d^{ebo}\mkern1.5mu
d^{och}\,J^{b}\mkern1.5mu J^{c}\mkern1.5mu \psi^{(\rho\bar{i})}\mkern1.5mu \psi^{(\sigma\bar{g})}\mkern1.5mu
\psi^{(\bar{\tau}k)}\mkern1.5mu \psi^{(\bar{\nu}l)}$
$\displaystyle +\mskip4mu c_{311}\,\delta_{\rho\bar{\tau}}\mkern1.5mu
t^{a}_{k\bar{i}}\,\partial^{2}J^{u(1)}\mkern1.5mu \psi^{(\rho\bar{i})}\mkern1.5mu \psi^{(\bar{\tau}k)}$
$\displaystyle +\mskip4mu c_{312}\,\delta_{\rho\bar{\tau}}\mkern1.5mu t^{a}_{k\bar{i}}\,\partial
J^{u(1)}\mkern1.5mu \partial \psi^{(\rho\bar{i})}\mkern1.5mu \psi^{(\bar{\tau}k)}$
$\displaystyle +\mskip4mu c_{313}\,\delta_{\rho\bar{\tau}}\mkern1.5mu t^{a}_{k\bar{i}}\,\partial
J^{u(1)}\mkern1.5mu \psi^{(\rho\bar{i})}\mkern1.5mu \partial \psi^{(\bar{\tau}k)}$
$\displaystyle +\mskip4mu c_{314}\,\delta_{\rho\bar{\tau}}\mkern1.5mu \delta_{\sigma\bar{\nu}}\mkern1.5mu
\delta_{k\bar{i}}\mkern1.5mu t^{a}_{l\bar{g}}\,\partial J^{u(1)}\mkern1.5mu \psi^{(\rho\bar{i})}\mkern1.5mu
\psi^{(\sigma\bar{g})}\mkern1.5mu \psi^{(\bar{\tau}k)}\mkern1.5mu \psi^{(\bar{\nu}l)}$
$\displaystyle +\mskip4mu c_{315}\,\delta_{\rho\bar{\tau}}\mkern1.5mu \delta_{\sigma\bar{\nu}}\mkern1.5mu
t^{b}_{k\bar{i}}\mkern1.5mu t^{c}_{l\bar{g}}\mkern1.5mu d^{abc}\,\partial J^{u(1)}\mkern1.5mu
\psi^{(\rho\bar{i})}\mkern1.5mu \psi^{(\sigma\bar{g})}\mkern1.5mu \psi^{(\bar{\tau}k)}\mkern1.5mu
\psi^{(\bar{\nu}l)}$
$\displaystyle +\mskip4mu c_{316}\,\delta_{\rho\bar{\tau}}\mkern1.5mu t^{a}_{k\bar{i}}\,J^{u(1)}\mkern1.5mu
\partial^{2}\psi^{(\rho\bar{i})}\mkern1.5mu \psi^{(\bar{\tau}k)}$
$\displaystyle +\mskip4mu c_{317}\,\delta_{\rho\bar{\tau}}\mkern1.5mu t^{a}_{k\bar{i}}\,J^{u(1)}\mkern1.5mu
\partial \psi^{(\rho\bar{i})}\mkern1.5mu \partial \psi^{(\bar{\tau}k)}$
$\displaystyle +\mskip4mu c_{318}\,\delta_{\rho\bar{\tau}}\mkern1.5mu t^{a}_{k\bar{i}}\,J^{u(1)}\mkern1.5mu
\psi^{(\rho\bar{i})}\mkern1.5mu \partial^{2}\psi^{(\bar{\tau}k)}$
$\displaystyle +\mskip4mu c_{319}\,\delta_{\rho\bar{\tau}}\mkern1.5mu \delta_{\sigma\bar{\nu}}\mkern1.5mu
t^{b}_{k\bar{i}}\mkern1.5mu t^{c}_{l\bar{g}}\mkern1.5mu f^{abc}\,J^{u(1)}\mkern1.5mu
\psi^{(\rho\bar{i})}\mkern1.5mu \partial \psi^{(\sigma\bar{g})}\mkern1.5mu \psi^{(\bar{\tau}k)}\mkern1.5mu
\psi^{(\bar{\nu}l)}$
$\displaystyle +\mskip4mu c_{320}\,t^{\gamma}_{\rho\bar{\tau}}\mkern1.5mu \delta_{\beta\gamma}\mkern1.5mu
t^{a}_{k\bar{i}}\,\partial^{2}J^{\beta}\mkern1.5mu \psi^{(\rho\bar{i})}\mkern1.5mu \psi^{(\bar{\tau}k)}$
$\displaystyle +\mskip4mu c_{321}\,t^{\gamma}_{\rho\bar{\tau}}\mkern1.5mu \delta_{\beta\gamma}\mkern1.5mu
t^{a}_{k\bar{i}}\,\partial J^{\beta}\mkern1.5mu \partial \psi^{(\rho\bar{i})}\mkern1.5mu
\psi^{(\bar{\tau}k)}$
$\displaystyle +\mskip4mu c_{322}\,t^{\gamma}_{\rho\bar{\tau}}\mkern1.5mu \delta_{\beta\gamma}\mkern1.5mu
t^{a}_{k\bar{i}}\,\partial J^{\beta}\mkern1.5mu \psi^{(\rho\bar{i})}\mkern1.5mu \partial
\psi^{(\bar{\tau}k)}$
$\displaystyle +\mskip4mu c_{323}\,\delta_{\rho\bar{\tau}}\mkern1.5mu
t^{\gamma}_{\sigma\bar{\nu}}\mkern1.5mu \delta_{\beta\gamma}\mkern1.5mu \delta_{k\bar{i}}\mkern1.5mu
t^{a}_{l\bar{g}}\,\partial J^{\beta}\mkern1.5mu \psi^{(\rho\bar{i})}\mkern1.5mu
\psi^{(\sigma\bar{g})}\mkern1.5mu \psi^{(\bar{\tau}k)}\mkern1.5mu \psi^{(\bar{\nu}l)}$
$\displaystyle +\mskip4mu c_{324}\,\delta_{\rho\bar{\tau}}\mkern1.5mu
t^{\gamma}_{\sigma\bar{\nu}}\mkern1.5mu \delta_{\beta\gamma}\mkern1.5mu t^{a}_{k\bar{i}}\mkern1.5mu
\delta_{l\bar{g}}\,\partial J^{\beta}\mkern1.5mu \psi^{(\rho\bar{i})}\mkern1.5mu
\psi^{(\sigma\bar{g})}\mkern1.5mu \psi^{(\bar{\tau}k)}\mkern1.5mu \psi^{(\bar{\nu}l)}$
$\displaystyle +\mskip4mu c_{325}\,\delta_{\rho\bar{\tau}}\mkern1.5mu
t^{\gamma}_{\sigma\bar{\nu}}\mkern1.5mu \delta_{\beta\gamma}\mkern1.5mu t^{b}_{k\bar{i}}\mkern1.5mu
t^{c}_{l\bar{g}}\mkern1.5mu d^{abc}\,\partial J^{\beta}\mkern1.5mu \psi^{(\rho\bar{i})}\mkern1.5mu
\psi^{(\sigma\bar{g})}\mkern1.5mu \psi^{(\bar{\tau}k)}\mkern1.5mu \psi^{(\bar{\nu}l)}$
$\displaystyle +\mskip4mu c_{326}\,\delta_{\rho\bar{\tau}}\mkern1.5mu
t^{\gamma}_{\sigma\bar{\nu}}\mkern1.5mu \delta_{\beta\gamma}\mkern1.5mu t^{b}_{k\bar{i}}\mkern1.5mu
t^{c}_{l\bar{g}}\mkern1.5mu f^{abc}\,\partial J^{\beta}\mkern1.5mu \psi^{(\rho\bar{i})}\mkern1.5mu
\psi^{(\sigma\bar{g})}\mkern1.5mu \psi^{(\bar{\tau}k)}\mkern1.5mu \psi^{(\bar{\nu}l)}$
$\displaystyle +\mskip4mu c_{327}\,t^{\gamma}_{\rho\bar{\tau}}\mkern1.5mu \delta_{\beta\gamma}\mkern1.5mu
t^{a}_{k\bar{i}}\,J^{\beta}\mkern1.5mu \partial^{2}\psi^{(\rho\bar{i})}\mkern1.5mu \psi^{(\bar{\tau}k)}$
$\displaystyle +\mskip4mu c_{328}\,t^{\gamma}_{\rho\bar{\tau}}\mkern1.5mu \delta_{\beta\gamma}\mkern1.5mu
t^{a}_{k\bar{i}}\,J^{\beta}\mkern1.5mu \partial \psi^{(\rho\bar{i})}\mkern1.5mu \partial
\psi^{(\bar{\tau}k)}$
$\displaystyle +\mskip4mu c_{329}\,t^{\gamma}_{\rho\bar{\tau}}\mkern1.5mu \delta_{\beta\gamma}\mkern1.5mu
t^{a}_{k\bar{i}}\,J^{\beta}\mkern1.5mu \psi^{(\rho\bar{i})}\mkern1.5mu \partial^{2}\psi^{(\bar{\tau}k)}$
$\displaystyle +\mskip4mu c_{330}\,\delta_{\rho\bar{\tau}}\mkern1.5mu
t^{\gamma}_{\sigma\bar{\nu}}\mkern1.5mu \delta_{\beta\gamma}\mkern1.5mu \delta_{k\bar{i}}\mkern1.5mu
t^{a}_{l\bar{g}}\,J^{\beta}\mkern1.5mu \psi^{(\rho\bar{i})}\mkern1.5mu \partial
\psi^{(\sigma\bar{g})}\mkern1.5mu \psi^{(\bar{\tau}k)}\mkern1.5mu \psi^{(\bar{\nu}l)}$
$\displaystyle +\mskip4mu c_{331}\,\delta_{\rho\bar{\tau}}\mkern1.5mu
t^{\gamma}_{\sigma\bar{\nu}}\mkern1.5mu \delta_{\beta\gamma}\mkern1.5mu t^{a}_{k\bar{i}}\mkern1.5mu
\delta_{l\bar{g}}\,J^{\beta}\mkern1.5mu \psi^{(\rho\bar{i})}\mkern1.5mu \partial
\psi^{(\sigma\bar{g})}\mkern1.5mu \psi^{(\bar{\tau}k)}\mkern1.5mu \psi^{(\bar{\nu}l)}$
$\displaystyle +\mskip4mu c_{332}\,\delta_{\rho\bar{\tau}}\mkern1.5mu
t^{\gamma}_{\sigma\bar{\nu}}\mkern1.5mu \delta_{\beta\gamma}\mkern1.5mu t^{b}_{k\bar{i}}\mkern1.5mu
t^{c}_{l\bar{g}}\mkern1.5mu d^{abc}\,J^{\beta}\mkern1.5mu \psi^{(\rho\bar{i})}\mkern1.5mu \partial
\psi^{(\sigma\bar{g})}\mkern1.5mu \psi^{(\bar{\tau}k)}\mkern1.5mu \psi^{(\bar{\nu}l)}$
$\displaystyle +\mskip4mu c_{333}\,\delta_{\rho\bar{\tau}}\mkern1.5mu
t^{\gamma}_{\sigma\bar{\nu}}\mkern1.5mu \delta_{\beta\gamma}\mkern1.5mu t^{b}_{k\bar{i}}\mkern1.5mu
t^{c}_{l\bar{g}}\mkern1.5mu f^{abc}\,J^{\beta}\mkern1.5mu \psi^{(\rho\bar{i})}\mkern1.5mu \partial
\psi^{(\sigma\bar{g})}\mkern1.5mu \psi^{(\bar{\tau}k)}\mkern1.5mu \psi^{(\bar{\nu}l)}$
$\displaystyle +\mskip4mu c_{334}\,t^{\gamma}_{\rho\bar{\tau}}\mkern1.5mu
\delta_{\sigma\bar{\nu}}\mkern1.5mu \delta_{\beta\gamma}\mkern1.5mu \delta_{k\bar{i}}\mkern1.5mu
t^{a}_{l\bar{g}}\,J^{\beta}\mkern1.5mu \psi^{(\rho\bar{i})}\mkern1.5mu \partial
\psi^{(\sigma\bar{g})}\mkern1.5mu \psi^{(\bar{\tau}k)}\mkern1.5mu \psi^{(\bar{\nu}l)}$
$\displaystyle +\mskip4mu c_{335}\,t^{\gamma}_{\rho\bar{\tau}}\mkern1.5mu
\delta_{\sigma\bar{\nu}}\mkern1.5mu \delta_{\beta\gamma}\mkern1.5mu t^{a}_{k\bar{i}}\mkern1.5mu
\delta_{l\bar{g}}\,J^{\beta}\mkern1.5mu \psi^{(\rho\bar{i})}\mkern1.5mu \partial
\psi^{(\sigma\bar{g})}\mkern1.5mu \psi^{(\bar{\tau}k)}\mkern1.5mu \psi^{(\bar{\nu}l)}$
$\displaystyle +\mskip4mu c_{336}\,t^{\gamma}_{\rho\bar{\tau}}\mkern1.5mu
\delta_{\sigma\bar{\nu}}\mkern1.5mu \delta_{\beta\gamma}\mkern1.5mu t^{b}_{k\bar{i}}\mkern1.5mu
t^{c}_{l\bar{g}}\mkern1.5mu d^{abc}\,J^{\beta}\mkern1.5mu \psi^{(\rho\bar{i})}\mkern1.5mu \partial
\psi^{(\sigma\bar{g})}\mkern1.5mu \psi^{(\bar{\tau}k)}\mkern1.5mu \psi^{(\bar{\nu}l)}$
$\displaystyle +\mskip4mu c_{337}\,t^{\gamma}_{\rho\bar{\tau}}\mkern1.5mu
\delta_{\sigma\bar{\nu}}\mkern1.5mu \delta_{\beta\gamma}\mkern1.5mu t^{b}_{k\bar{i}}\mkern1.5mu
t^{c}_{l\bar{g}}\mkern1.5mu f^{abc}\,J^{\beta}\mkern1.5mu \psi^{(\rho\bar{i})}\mkern1.5mu \partial
\psi^{(\sigma\bar{g})}\mkern1.5mu \psi^{(\bar{\tau}k)}\mkern1.5mu \psi^{(\bar{\nu}l)}$
$\displaystyle +\mskip4mu c_{338}\,\delta_{\rho\bar{\tau}}\mkern1.5mu
t^{\gamma}_{\sigma\bar{\nu}}\mkern1.5mu \delta_{\beta\gamma}\mkern1.5mu \delta_{k\bar{i}}\mkern1.5mu
t^{a}_{l\bar{g}}\,J^{\beta}\mkern1.5mu \psi^{(\rho\bar{i})}\mkern1.5mu \psi^{(\sigma\bar{g})}\mkern1.5mu
\psi^{(\bar{\tau}k)}\mkern1.5mu \partial \psi^{(\bar{\nu}l)}$
$\displaystyle +\mskip4mu c_{339}\,\delta_{\rho\bar{\tau}}\mkern1.5mu
t^{\gamma}_{\sigma\bar{\nu}}\mkern1.5mu \delta_{\beta\gamma}\mkern1.5mu t^{a}_{k\bar{i}}\mkern1.5mu
\delta_{l\bar{g}}\,J^{\beta}\mkern1.5mu \psi^{(\rho\bar{i})}\mkern1.5mu \psi^{(\sigma\bar{g})}\mkern1.5mu
\psi^{(\bar{\tau}k)}\mkern1.5mu \partial \psi^{(\bar{\nu}l)}$
$\displaystyle +\mskip4mu c_{340}\,\delta_{\rho\bar{\tau}}\mkern1.5mu
t^{\gamma}_{\sigma\bar{\nu}}\mkern1.5mu \delta_{\beta\gamma}\mkern1.5mu t^{b}_{k\bar{i}}\mkern1.5mu
t^{c}_{l\bar{g}}\mkern1.5mu d^{abc}\,J^{\beta}\mkern1.5mu \psi^{(\rho\bar{i})}\mkern1.5mu
\psi^{(\sigma\bar{g})}\mkern1.5mu \psi^{(\bar{\tau}k)}\mkern1.5mu \partial \psi^{(\bar{\nu}l)}$
$\displaystyle +\mskip4mu c_{341}\,\delta_{\rho\bar{\tau}}\mkern1.5mu
t^{\gamma}_{\sigma\bar{\nu}}\mkern1.5mu \delta_{\beta\gamma}\mkern1.5mu t^{b}_{k\bar{i}}\mkern1.5mu
t^{c}_{l\bar{g}}\mkern1.5mu f^{abc}\,J^{\beta}\mkern1.5mu \psi^{(\rho\bar{i})}\mkern1.5mu
\psi^{(\sigma\bar{g})}\mkern1.5mu \psi^{(\bar{\tau}k)}\mkern1.5mu \partial \psi^{(\bar{\nu}l)}$
$\displaystyle +\mskip4mu c_{342}\,t^{\gamma}_{\rho\bar{\tau}}\mkern1.5mu
\delta_{\sigma\bar{\nu}}\mkern1.5mu \delta_{\beta\gamma}\mkern1.5mu \delta_{k\bar{i}}\mkern1.5mu
t^{a}_{l\bar{g}}\,J^{\beta}\mkern1.5mu \psi^{(\rho\bar{i})}\mkern1.5mu \psi^{(\sigma\bar{g})}\mkern1.5mu
\psi^{(\bar{\tau}k)}\mkern1.5mu \partial \psi^{(\bar{\nu}l)}$
$\displaystyle +\mskip4mu c_{343}\,t^{\gamma}_{\rho\bar{\tau}}\mkern1.5mu
\delta_{\sigma\bar{\nu}}\mkern1.5mu \delta_{\beta\gamma}\mkern1.5mu t^{a}_{k\bar{i}}\mkern1.5mu
\delta_{l\bar{g}}\,J^{\beta}\mkern1.5mu \psi^{(\rho\bar{i})}\mkern1.5mu \psi^{(\sigma\bar{g})}\mkern1.5mu
\psi^{(\bar{\tau}k)}\mkern1.5mu \partial \psi^{(\bar{\nu}l)}$
$\displaystyle +\mskip4mu c_{344}\,t^{\gamma}_{\rho\bar{\tau}}\mkern1.5mu
\delta_{\sigma\bar{\nu}}\mkern1.5mu \delta_{\beta\gamma}\mkern1.5mu t^{b}_{k\bar{i}}\mkern1.5mu
t^{c}_{l\bar{g}}\mkern1.5mu d^{abc}\,J^{\beta}\mkern1.5mu \psi^{(\rho\bar{i})}\mkern1.5mu
\psi^{(\sigma\bar{g})}\mkern1.5mu \psi^{(\bar{\tau}k)}\mkern1.5mu \partial \psi^{(\bar{\nu}l)}$
$\displaystyle +\mskip4mu c_{345}\,t^{\gamma}_{\rho\bar{\tau}}\mkern1.5mu
\delta_{\sigma\bar{\nu}}\mkern1.5mu \delta_{\beta\gamma}\mkern1.5mu t^{b}_{k\bar{i}}\mkern1.5mu
t^{c}_{l\bar{g}}\mkern1.5mu f^{abc}\,J^{\beta}\mkern1.5mu \psi^{(\rho\bar{i})}\mkern1.5mu
\psi^{(\sigma\bar{g})}\mkern1.5mu \psi^{(\bar{\tau}k)}\mkern1.5mu \partial \psi^{(\bar{\nu}l)}$
$\displaystyle +\mskip4mu c_{346}\,\partial^{3}J^{a}$
$\displaystyle +\mskip4mu c_{347}\,\delta_{\rho\bar{\tau}}\mkern1.5mu
\delta_{k\bar{i}}\,\partial^{2}J^{a}\mkern1.5mu \psi^{(\rho\bar{i})}\mkern1.5mu \psi^{(\bar{\tau}k)}$
$\displaystyle +\mskip4mu c_{348}\,\delta_{\rho\bar{\tau}}\mkern1.5mu t^{c}_{k\bar{i}}\mkern1.5mu
d^{abc}\,\partial^{2}J^{b}\mkern1.5mu \psi^{(\rho\bar{i})}\mkern1.5mu \psi^{(\bar{\tau}k)}$
$\displaystyle +\mskip4mu c_{349}\,\delta_{\rho\bar{\tau}}\mkern1.5mu t^{c}_{k\bar{i}}\mkern1.5mu
f^{abc}\,\partial^{2}J^{b}\mkern1.5mu \psi^{(\rho\bar{i})}\mkern1.5mu \psi^{(\bar{\tau}k)}$
$\displaystyle +\mskip4mu c_{350}\,\delta_{\rho\bar{\tau}}\mkern1.5mu \delta_{k\bar{i}}\,\partial
J^{a}\mkern1.5mu \partial \psi^{(\rho\bar{i})}\mkern1.5mu \psi^{(\bar{\tau}k)}$
$\displaystyle +\mskip4mu c_{351}\,\delta_{\rho\bar{\tau}}\mkern1.5mu t^{c}_{k\bar{i}}\mkern1.5mu
d^{abc}\,\partial J^{b}\mkern1.5mu \partial \psi^{(\rho\bar{i})}\mkern1.5mu \psi^{(\bar{\tau}k)}$
$\displaystyle +\mskip4mu c_{352}\,\delta_{\rho\bar{\tau}}\mkern1.5mu t^{c}_{k\bar{i}}\mkern1.5mu
f^{abc}\,\partial J^{b}\mkern1.5mu \partial \psi^{(\rho\bar{i})}\mkern1.5mu \psi^{(\bar{\tau}k)}$
$\displaystyle +\mskip4mu c_{353}\,\delta_{\rho\bar{\tau}}\mkern1.5mu \delta_{k\bar{i}}\,\partial
J^{a}\mkern1.5mu \psi^{(\rho\bar{i})}\mkern1.5mu \partial \psi^{(\bar{\tau}k)}$
$\displaystyle +\mskip4mu c_{354}\,\delta_{\rho\bar{\tau}}\mkern1.5mu t^{c}_{k\bar{i}}\mkern1.5mu
d^{abc}\,\partial J^{b}\mkern1.5mu \psi^{(\rho\bar{i})}\mkern1.5mu \partial \psi^{(\bar{\tau}k)}$
$\displaystyle +\mskip4mu c_{355}\,\delta_{\rho\bar{\tau}}\mkern1.5mu t^{c}_{k\bar{i}}\mkern1.5mu
f^{abc}\,\partial J^{b}\mkern1.5mu \psi^{(\rho\bar{i})}\mkern1.5mu \partial \psi^{(\bar{\tau}k)}$
$\displaystyle +\mskip4mu c_{356}\,\delta_{\rho\bar{\tau}}\mkern1.5mu \delta_{\sigma\bar{\nu}}\mkern1.5mu
\delta_{k\bar{i}}\mkern1.5mu \delta_{l\bar{g}}\,\partial J^{a}\mkern1.5mu \psi^{(\rho\bar{i})}\mkern1.5mu
\psi^{(\sigma\bar{g})}\mkern1.5mu \psi^{(\bar{\tau}k)}\mkern1.5mu \psi^{(\bar{\nu}l)}$
$\displaystyle +\mskip4mu c_{357}\,\delta_{\rho\bar{\tau}}\mkern1.5mu \delta_{\sigma\bar{\nu}}\mkern1.5mu
\delta_{k\bar{i}}\mkern1.5mu t^{c}_{l\bar{g}}\mkern1.5mu d^{abc}\,\partial J^{b}\mkern1.5mu
\psi^{(\rho\bar{i})}\mkern1.5mu \psi^{(\sigma\bar{g})}\mkern1.5mu \psi^{(\bar{\tau}k)}\mkern1.5mu
\psi^{(\bar{\nu}l)}$
$\displaystyle +\mskip4mu c_{358}\,\delta_{\rho\bar{\tau}}\mkern1.5mu \delta_{\sigma\bar{\nu}}\mkern1.5mu
\delta_{k\bar{i}}\mkern1.5mu t^{c}_{l\bar{g}}\mkern1.5mu f^{abc}\,\partial J^{b}\mkern1.5mu
\psi^{(\rho\bar{i})}\mkern1.5mu \psi^{(\sigma\bar{g})}\mkern1.5mu \psi^{(\bar{\tau}k)}\mkern1.5mu
\psi^{(\bar{\nu}l)}$
$\displaystyle +\mskip4mu c_{359}\,\delta_{\rho\bar{\tau}}\mkern1.5mu \delta_{\sigma\bar{\nu}}\mkern1.5mu
t^{c}_{k\bar{i}}\mkern1.5mu t^{r}_{l\bar{g}}\mkern1.5mu \delta_{cr}\,\partial J^{a}\mkern1.5mu
\psi^{(\rho\bar{i})}\mkern1.5mu \psi^{(\sigma\bar{g})}\mkern1.5mu \psi^{(\bar{\tau}k)}\mkern1.5mu
\psi^{(\bar{\nu}l)}$
$\displaystyle +\mskip4mu c_{360}\,\delta_{\rho\bar{\tau}}\mkern1.5mu \delta_{\sigma\bar{\nu}}\mkern1.5mu
t^{a}_{k\bar{i}}\mkern1.5mu t^{r}_{l\bar{g}}\mkern1.5mu \delta_{br}\,\partial J^{b}\mkern1.5mu
\psi^{(\rho\bar{i})}\mkern1.5mu \psi^{(\sigma\bar{g})}\mkern1.5mu \psi^{(\bar{\tau}k)}\mkern1.5mu
\psi^{(\bar{\nu}l)}$
$\displaystyle +\mskip4mu c_{361}\,\delta_{\rho\bar{\tau}}\mkern1.5mu \delta_{\sigma\bar{\nu}}\mkern1.5mu
t^{c}_{k\bar{i}}\mkern1.5mu t^{r}_{l\bar{g}}\mkern1.5mu d^{abh}\mkern1.5mu d^{crh}\,\partial
J^{b}\mkern1.5mu \psi^{(\rho\bar{i})}\mkern1.5mu \psi^{(\sigma\bar{g})}\mkern1.5mu
\psi^{(\bar{\tau}k)}\mkern1.5mu \psi^{(\bar{\nu}l)}$
$\displaystyle +\mskip4mu c_{362}\,\delta_{\rho\bar{\tau}}\mkern1.5mu \delta_{\sigma\bar{\nu}}\mkern1.5mu
t^{c}_{k\bar{i}}\mkern1.5mu t^{r}_{l\bar{g}}\mkern1.5mu d^{ach}\mkern1.5mu d^{brh}\,\partial
J^{b}\mkern1.5mu \psi^{(\rho\bar{i})}\mkern1.5mu \psi^{(\sigma\bar{g})}\mkern1.5mu
\psi^{(\bar{\tau}k)}\mkern1.5mu \psi^{(\bar{\nu}l)}$
$\displaystyle +\mskip4mu c_{363}\,\delta_{\rho\bar{\tau}}\mkern1.5mu \delta_{\sigma\bar{\nu}}\mkern1.5mu
t^{c}_{k\bar{i}}\mkern1.5mu t^{r}_{l\bar{g}}\mkern1.5mu d^{ach}\mkern1.5mu f^{brh}\,\partial
J^{b}\mkern1.5mu \psi^{(\rho\bar{i})}\mkern1.5mu \psi^{(\sigma\bar{g})}\mkern1.5mu
\psi^{(\bar{\tau}k)}\mkern1.5mu \psi^{(\bar{\nu}l)}$
$\displaystyle +\mskip4mu c_{364}\,\delta_{\rho\bar{\tau}}\mkern1.5mu \delta_{k\bar{i}}\,J^{a}\mkern1.5mu
\partial^{2}\psi^{(\rho\bar{i})}\mkern1.5mu \psi^{(\bar{\tau}k)}$
$\displaystyle +\mskip4mu c_{365}\,\delta_{\rho\bar{\tau}}\mkern1.5mu t^{c}_{k\bar{i}}\mkern1.5mu
d^{abc}\,J^{b}\mkern1.5mu \partial^{2}\psi^{(\rho\bar{i})}\mkern1.5mu \psi^{(\bar{\tau}k)}$
$\displaystyle +\mskip4mu c_{366}\,\delta_{\rho\bar{\tau}}\mkern1.5mu t^{c}_{k\bar{i}}\mkern1.5mu
f^{abc}\,J^{b}\mkern1.5mu \partial^{2}\psi^{(\rho\bar{i})}\mkern1.5mu \psi^{(\bar{\tau}k)}$
$\displaystyle +\mskip4mu c_{367}\,\delta_{\rho\bar{\tau}}\mkern1.5mu \delta_{k\bar{i}}\,J^{a}\mkern1.5mu
\partial \psi^{(\rho\bar{i})}\mkern1.5mu \partial \psi^{(\bar{\tau}k)}$
$\displaystyle +\mskip4mu c_{368}\,\delta_{\rho\bar{\tau}}\mkern1.5mu t^{c}_{k\bar{i}}\mkern1.5mu
d^{abc}\,J^{b}\mkern1.5mu \partial \psi^{(\rho\bar{i})}\mkern1.5mu \partial \psi^{(\bar{\tau}k)}$
$\displaystyle +\mskip4mu c_{369}\,\delta_{\rho\bar{\tau}}\mkern1.5mu t^{c}_{k\bar{i}}\mkern1.5mu
f^{abc}\,J^{b}\mkern1.5mu \partial \psi^{(\rho\bar{i})}\mkern1.5mu \partial \psi^{(\bar{\tau}k)}$
$\displaystyle +\mskip4mu c_{370}\,\delta_{\rho\bar{\tau}}\mkern1.5mu \delta_{k\bar{i}}\,J^{a}\mkern1.5mu
\psi^{(\rho\bar{i})}\mkern1.5mu \partial^{2}\psi^{(\bar{\tau}k)}$
$\displaystyle +\mskip4mu c_{371}\,\delta_{\rho\bar{\tau}}\mkern1.5mu t^{c}_{k\bar{i}}\mkern1.5mu
d^{abc}\,J^{b}\mkern1.5mu \psi^{(\rho\bar{i})}\mkern1.5mu \partial^{2}\psi^{(\bar{\tau}k)}$
$\displaystyle +\mskip4mu c_{372}\,\delta_{\rho\bar{\tau}}\mkern1.5mu t^{c}_{k\bar{i}}\mkern1.5mu
f^{abc}\,J^{b}\mkern1.5mu \psi^{(\rho\bar{i})}\mkern1.5mu \partial^{2}\psi^{(\bar{\tau}k)}$
$\displaystyle +\mskip4mu c_{373}\,\delta_{\rho\bar{\tau}}\mkern1.5mu \delta_{\sigma\bar{\nu}}\mkern1.5mu
\delta_{k\bar{i}}\mkern1.5mu t^{c}_{l\bar{g}}\mkern1.5mu d^{abc}\,J^{b}\mkern1.5mu
\psi^{(\rho\bar{i})}\mkern1.5mu \partial \psi^{(\sigma\bar{g})}\mkern1.5mu \psi^{(\bar{\tau}k)}\mkern1.5mu
\psi^{(\bar{\nu}l)}$
$\displaystyle +\mskip4mu c_{374}\,\delta_{\rho\bar{\tau}}\mkern1.5mu \delta_{\sigma\bar{\nu}}\mkern1.5mu
\delta_{k\bar{i}}\mkern1.5mu t^{c}_{l\bar{g}}\mkern1.5mu f^{abc}\,J^{b}\mkern1.5mu
\psi^{(\rho\bar{i})}\mkern1.5mu \partial \psi^{(\sigma\bar{g})}\mkern1.5mu \psi^{(\bar{\tau}k)}\mkern1.5mu
\psi^{(\bar{\nu}l)}$
$\displaystyle +\mskip4mu c_{375}\,\delta_{\rho\bar{\tau}}\mkern1.5mu \delta_{\sigma\bar{\nu}}\mkern1.5mu
t^{c}_{k\bar{i}}\mkern1.5mu \delta_{l\bar{g}}\mkern1.5mu d^{abc}\,J^{b}\mkern1.5mu
\psi^{(\rho\bar{i})}\mkern1.5mu \partial \psi^{(\sigma\bar{g})}\mkern1.5mu \psi^{(\bar{\tau}k)}\mkern1.5mu
\psi^{(\bar{\nu}l)}$
$\displaystyle +\mskip4mu c_{376}\,\delta_{\rho\bar{\tau}}\mkern1.5mu \delta_{\sigma\bar{\nu}}\mkern1.5mu
t^{c}_{k\bar{i}}\mkern1.5mu \delta_{l\bar{g}}\mkern1.5mu f^{abc}\,J^{b}\mkern1.5mu
\psi^{(\rho\bar{i})}\mkern1.5mu \partial \psi^{(\sigma\bar{g})}\mkern1.5mu \psi^{(\bar{\tau}k)}\mkern1.5mu
\psi^{(\bar{\nu}l)}$
$\displaystyle +\mskip4mu c_{377}\,\delta_{\rho\bar{\tau}}\mkern1.5mu \delta_{\sigma\bar{\nu}}\mkern1.5mu
t^{c}_{k\bar{i}}\mkern1.5mu t^{r}_{l\bar{g}}\mkern1.5mu \delta_{cr}\,J^{a}\mkern1.5mu
\psi^{(\rho\bar{i})}\mkern1.5mu \partial \psi^{(\sigma\bar{g})}\mkern1.5mu \psi^{(\bar{\tau}k)}\mkern1.5mu
\psi^{(\bar{\nu}l)}$
$\displaystyle +\mskip4mu c_{378}\,\delta_{\rho\bar{\tau}}\mkern1.5mu \delta_{\sigma\bar{\nu}}\mkern1.5mu
t^{a}_{k\bar{i}}\mkern1.5mu t^{r}_{l\bar{g}}\mkern1.5mu \delta_{br}\,J^{b}\mkern1.5mu
\psi^{(\rho\bar{i})}\mkern1.5mu \partial \psi^{(\sigma\bar{g})}\mkern1.5mu \psi^{(\bar{\tau}k)}\mkern1.5mu
\psi^{(\bar{\nu}l)}$
$\displaystyle +\mskip4mu c_{379}\,\delta_{\rho\bar{\tau}}\mkern1.5mu \delta_{\sigma\bar{\nu}}\mkern1.5mu
t^{c}_{k\bar{i}}\mkern1.5mu t^{a}_{l\bar{g}}\mkern1.5mu \delta_{bc}\,J^{b}\mkern1.5mu
\psi^{(\rho\bar{i})}\mkern1.5mu \partial \psi^{(\sigma\bar{g})}\mkern1.5mu \psi^{(\bar{\tau}k)}\mkern1.5mu
\psi^{(\bar{\nu}l)}$
$\displaystyle +\mskip4mu c_{380}\,\delta_{\rho\bar{\tau}}\mkern1.5mu \delta_{\sigma\bar{\nu}}\mkern1.5mu
t^{c}_{k\bar{i}}\mkern1.5mu t^{r}_{l\bar{g}}\mkern1.5mu d^{abh}\mkern1.5mu d^{crh}\,J^{b}\mkern1.5mu
\psi^{(\rho\bar{i})}\mkern1.5mu \partial \psi^{(\sigma\bar{g})}\mkern1.5mu \psi^{(\bar{\tau}k)}\mkern1.5mu
\psi^{(\bar{\nu}l)}$
$\displaystyle +\mskip4mu c_{381}\,\delta_{\rho\bar{\tau}}\mkern1.5mu \delta_{\sigma\bar{\nu}}\mkern1.5mu
t^{c}_{k\bar{i}}\mkern1.5mu t^{r}_{l\bar{g}}\mkern1.5mu d^{ach}\mkern1.5mu d^{brh}\,J^{b}\mkern1.5mu
\psi^{(\rho\bar{i})}\mkern1.5mu \partial \psi^{(\sigma\bar{g})}\mkern1.5mu \psi^{(\bar{\tau}k)}\mkern1.5mu
\psi^{(\bar{\nu}l)}$
$\displaystyle +\mskip4mu c_{382}\,\delta_{\rho\bar{\tau}}\mkern1.5mu \delta_{\sigma\bar{\nu}}\mkern1.5mu
t^{c}_{k\bar{i}}\mkern1.5mu t^{r}_{l\bar{g}}\mkern1.5mu d^{arh}\mkern1.5mu d^{bch}\,J^{b}\mkern1.5mu
\psi^{(\rho\bar{i})}\mkern1.5mu \partial \psi^{(\sigma\bar{g})}\mkern1.5mu \psi^{(\bar{\tau}k)}\mkern1.5mu
\psi^{(\bar{\nu}l)}$
$\displaystyle +\mskip4mu c_{383}\,\delta_{\rho\bar{\tau}}\mkern1.5mu \delta_{\sigma\bar{\nu}}\mkern1.5mu
t^{c}_{k\bar{i}}\mkern1.5mu t^{r}_{l\bar{g}}\mkern1.5mu d^{abh}\mkern1.5mu f^{crh}\,J^{b}\mkern1.5mu
\psi^{(\rho\bar{i})}\mkern1.5mu \partial \psi^{(\sigma\bar{g})}\mkern1.5mu \psi^{(\bar{\tau}k)}\mkern1.5mu
\psi^{(\bar{\nu}l)}$
$\displaystyle +\mskip4mu c_{384}\,\delta_{\rho\bar{\tau}}\mkern1.5mu \delta_{\sigma\bar{\nu}}\mkern1.5mu
t^{c}_{k\bar{i}}\mkern1.5mu t^{r}_{l\bar{g}}\mkern1.5mu d^{ach}\mkern1.5mu f^{brh}\,J^{b}\mkern1.5mu
\psi^{(\rho\bar{i})}\mkern1.5mu \partial \psi^{(\sigma\bar{g})}\mkern1.5mu \psi^{(\bar{\tau}k)}\mkern1.5mu
\psi^{(\bar{\nu}l)}$
$\displaystyle +\mskip4mu c_{385}\,\delta_{\rho\bar{\tau}}\mkern1.5mu \delta_{\sigma\bar{\nu}}\mkern1.5mu
t^{c}_{k\bar{i}}\mkern1.5mu t^{r}_{l\bar{g}}\mkern1.5mu d^{arh}\mkern1.5mu f^{bch}\,J^{b}\mkern1.5mu
\psi^{(\rho\bar{i})}\mkern1.5mu \partial \psi^{(\sigma\bar{g})}\mkern1.5mu \psi^{(\bar{\tau}k)}\mkern1.5mu
\psi^{(\bar{\nu}l)}$
$\displaystyle +\mskip4mu c_{386}\,\delta_{\rho\bar{\tau}}\mkern1.5mu \delta_{\sigma\bar{\nu}}\mkern1.5mu
\delta_{k\bar{i}}\mkern1.5mu t^{c}_{l\bar{g}}\mkern1.5mu d^{abc}\,J^{b}\mkern1.5mu
\psi^{(\rho\bar{i})}\mkern1.5mu \psi^{(\sigma\bar{g})}\mkern1.5mu \psi^{(\bar{\tau}k)}\mkern1.5mu \partial
\psi^{(\bar{\nu}l)}$
$\displaystyle +\mskip4mu c_{387}\,\delta_{\rho\bar{\tau}}\mkern1.5mu \delta_{\sigma\bar{\nu}}\mkern1.5mu
\delta_{k\bar{i}}\mkern1.5mu t^{c}_{l\bar{g}}\mkern1.5mu f^{abc}\,J^{b}\mkern1.5mu
\psi^{(\rho\bar{i})}\mkern1.5mu \psi^{(\sigma\bar{g})}\mkern1.5mu \psi^{(\bar{\tau}k)}\mkern1.5mu \partial
\psi^{(\bar{\nu}l)}$
$\displaystyle +\mskip4mu c_{388}\,\delta_{\rho\bar{\tau}}\mkern1.5mu \delta_{\sigma\bar{\nu}}\mkern1.5mu
t^{c}_{k\bar{i}}\mkern1.5mu \delta_{l\bar{g}}\mkern1.5mu d^{abc}\,J^{b}\mkern1.5mu
\psi^{(\rho\bar{i})}\mkern1.5mu \psi^{(\sigma\bar{g})}\mkern1.5mu \psi^{(\bar{\tau}k)}\mkern1.5mu \partial
\psi^{(\bar{\nu}l)}$
$\displaystyle +\mskip4mu c_{389}\,\delta_{\rho\bar{\tau}}\mkern1.5mu \delta_{\sigma\bar{\nu}}\mkern1.5mu
t^{c}_{k\bar{i}}\mkern1.5mu \delta_{l\bar{g}}\mkern1.5mu f^{abc}\,J^{b}\mkern1.5mu
\psi^{(\rho\bar{i})}\mkern1.5mu \psi^{(\sigma\bar{g})}\mkern1.5mu \psi^{(\bar{\tau}k)}\mkern1.5mu \partial
\psi^{(\bar{\nu}l)}$
$\displaystyle +\mskip4mu c_{390}\,\delta_{\rho\bar{\tau}}\mkern1.5mu \delta_{\sigma\bar{\nu}}\mkern1.5mu
t^{c}_{k\bar{i}}\mkern1.5mu t^{r}_{l\bar{g}}\mkern1.5mu \delta_{cr}\,J^{a}\mkern1.5mu
\psi^{(\rho\bar{i})}\mkern1.5mu \psi^{(\sigma\bar{g})}\mkern1.5mu \psi^{(\bar{\tau}k)}\mkern1.5mu \partial
\psi^{(\bar{\nu}l)}$
$\displaystyle +\mskip4mu c_{391}\,\delta_{\rho\bar{\tau}}\mkern1.5mu \delta_{\sigma\bar{\nu}}\mkern1.5mu
t^{a}_{k\bar{i}}\mkern1.5mu t^{r}_{l\bar{g}}\mkern1.5mu \delta_{br}\,J^{b}\mkern1.5mu
\psi^{(\rho\bar{i})}\mkern1.5mu \psi^{(\sigma\bar{g})}\mkern1.5mu \psi^{(\bar{\tau}k)}\mkern1.5mu \partial
\psi^{(\bar{\nu}l)}$
$\displaystyle +\mskip4mu c_{392}\,\delta_{\rho\bar{\tau}}\mkern1.5mu \delta_{\sigma\bar{\nu}}\mkern1.5mu
t^{c}_{k\bar{i}}\mkern1.5mu t^{a}_{l\bar{g}}\mkern1.5mu \delta_{bc}\,J^{b}\mkern1.5mu
\psi^{(\rho\bar{i})}\mkern1.5mu \psi^{(\sigma\bar{g})}\mkern1.5mu \psi^{(\bar{\tau}k)}\mkern1.5mu \partial
\psi^{(\bar{\nu}l)}$
$\displaystyle +\mskip4mu c_{393}\,\delta_{\rho\bar{\tau}}\mkern1.5mu \delta_{\sigma\bar{\nu}}\mkern1.5mu
t^{c}_{k\bar{i}}\mkern1.5mu t^{r}_{l\bar{g}}\mkern1.5mu d^{abh}\mkern1.5mu d^{crh}\,J^{b}\mkern1.5mu
\psi^{(\rho\bar{i})}\mkern1.5mu \psi^{(\sigma\bar{g})}\mkern1.5mu \psi^{(\bar{\tau}k)}\mkern1.5mu \partial
\psi^{(\bar{\nu}l)}$
$\displaystyle +\mskip4mu c_{394}\,\delta_{\rho\bar{\tau}}\mkern1.5mu \delta_{\sigma\bar{\nu}}\mkern1.5mu
t^{c}_{k\bar{i}}\mkern1.5mu t^{r}_{l\bar{g}}\mkern1.5mu d^{ach}\mkern1.5mu d^{brh}\,J^{b}\mkern1.5mu
\psi^{(\rho\bar{i})}\mkern1.5mu \psi^{(\sigma\bar{g})}\mkern1.5mu \psi^{(\bar{\tau}k)}\mkern1.5mu \partial
\psi^{(\bar{\nu}l)}$
$\displaystyle +\mskip4mu c_{395}\,\delta_{\rho\bar{\tau}}\mkern1.5mu \delta_{\sigma\bar{\nu}}\mkern1.5mu
t^{c}_{k\bar{i}}\mkern1.5mu t^{r}_{l\bar{g}}\mkern1.5mu d^{arh}\mkern1.5mu d^{bch}\,J^{b}\mkern1.5mu
\psi^{(\rho\bar{i})}\mkern1.5mu \psi^{(\sigma\bar{g})}\mkern1.5mu \psi^{(\bar{\tau}k)}\mkern1.5mu \partial
\psi^{(\bar{\nu}l)}$
$\displaystyle +\mskip4mu c_{396}\,\delta_{\rho\bar{\tau}}\mkern1.5mu \delta_{\sigma\bar{\nu}}\mkern1.5mu
t^{c}_{k\bar{i}}\mkern1.5mu t^{r}_{l\bar{g}}\mkern1.5mu d^{ach}\mkern1.5mu f^{brh}\,J^{b}\mkern1.5mu
\psi^{(\rho\bar{i})}\mkern1.5mu \psi^{(\sigma\bar{g})}\mkern1.5mu \psi^{(\bar{\tau}k)}\mkern1.5mu \partial
\psi^{(\bar{\nu}l)}$
$\displaystyle +\mskip4mu c_{397}\,\delta_{\rho\bar{\tau}}\mkern1.5mu \delta_{\sigma\bar{\nu}}\mkern1.5mu
t^{c}_{k\bar{i}}\mkern1.5mu t^{r}_{l\bar{g}}\mkern1.5mu d^{arh}\mkern1.5mu f^{bch}\,J^{b}\mkern1.5mu
\psi^{(\rho\bar{i})}\mkern1.5mu \psi^{(\sigma\bar{g})}\mkern1.5mu \psi^{(\bar{\tau}k)}\mkern1.5mu \partial
\psi^{(\bar{\nu}l)}$
$\displaystyle +\mskip4mu c_{398}\,\delta_{\rho\bar{\tau}}\mkern1.5mu
t^{a}_{k\bar{i}}\,\partial^{3}\psi^{(\rho\bar{i})}\mkern1.5mu \psi^{(\bar{\tau}k)}$
$\displaystyle +\mskip4mu c_{399}\,\delta_{\rho\bar{\tau}}\mkern1.5mu
t^{a}_{k\bar{i}}\,\partial^{2}\psi^{(\rho\bar{i})}\mkern1.5mu \partial \psi^{(\bar{\tau}k)}$
$\displaystyle +\mskip4mu c_{400}\,\delta_{\rho\bar{\tau}}\mkern1.5mu t^{a}_{k\bar{i}}\,\partial
\psi^{(\rho\bar{i})}\mkern1.5mu \partial^{2}\psi^{(\bar{\tau}k)}$
$\displaystyle +\mskip4mu c_{401}\,\delta_{\rho\bar{\tau}}\mkern1.5mu
t^{a}_{k\bar{i}}\,\psi^{(\rho\bar{i})}\mkern1.5mu \partial^{3}\psi^{(\bar{\tau}k)}$
$\displaystyle +\mskip4mu c_{402}\,\delta_{\rho\bar{\tau}}\mkern1.5mu \delta_{\sigma\bar{\nu}}\mkern1.5mu
t^{b}_{k\bar{i}}\mkern1.5mu t^{c}_{l\bar{g}}\mkern1.5mu f^{abc}\,\psi^{(\rho\bar{i})}\mkern1.5mu
\partial^{2}\psi^{(\sigma\bar{g})}\mkern1.5mu \psi^{(\bar{\tau}k)}\mkern1.5mu \psi^{(\bar{\nu}l)}$
$\displaystyle +\mskip4mu c_{403}\,\delta_{\rho\bar{\tau}}\mkern1.5mu \delta_{\sigma\bar{\nu}}\mkern1.5mu
\delta_{k\bar{i}}\mkern1.5mu t^{a}_{l\bar{g}}\,\psi^{(\rho\bar{i})}\mkern1.5mu \partial
\psi^{(\sigma\bar{g})}\mkern1.5mu \psi^{(\bar{\tau}k)}\mkern1.5mu \partial \psi^{(\bar{\nu}l)}$
$\displaystyle +\mskip4mu c_{404}\,\delta_{\rho\bar{\tau}}\mkern1.5mu \delta_{\sigma\bar{\nu}}\mkern1.5mu
t^{a}_{k\bar{i}}\mkern1.5mu \delta_{l\bar{g}}\,\psi^{(\rho\bar{i})}\mkern1.5mu \partial
\psi^{(\sigma\bar{g})}\mkern1.5mu \psi^{(\bar{\tau}k)}\mkern1.5mu \partial \psi^{(\bar{\nu}l)}$
$\displaystyle +\mskip4mu c_{405}\,\delta_{\rho\bar{\tau}}\mkern1.5mu \delta_{\sigma\bar{\nu}}\mkern1.5mu
t^{b}_{k\bar{i}}\mkern1.5mu t^{c}_{l\bar{g}}\mkern1.5mu d^{abc}\,\psi^{(\rho\bar{i})}\mkern1.5mu \partial
\psi^{(\sigma\bar{g})}\mkern1.5mu \psi^{(\bar{\tau}k)}\mkern1.5mu \partial \psi^{(\bar{\nu}l)}$
$\displaystyle +\mskip4mu c_{406}\,\delta_{\rho\bar{\tau}}\mkern1.5mu \delta_{\sigma\bar{\nu}}\mkern1.5mu
t^{b}_{k\bar{i}}\mkern1.5mu t^{c}_{l\bar{g}}\mkern1.5mu f^{abc}\,\psi^{(\rho\bar{i})}\mkern1.5mu \partial
\psi^{(\sigma\bar{g})}\mkern1.5mu \psi^{(\bar{\tau}k)}\mkern1.5mu \partial \psi^{(\bar{\nu}l)}$
$\displaystyle +\mskip4mu c_{407}\,t^{\beta}_{\rho\bar{\tau}}\mkern1.5mu
t^{\gamma}_{\sigma\bar{\nu}}\mkern1.5mu \delta_{\beta\gamma}\mkern1.5mu \delta_{k\bar{i}}\mkern1.5mu
t^{a}_{l\bar{g}}\,\psi^{(\rho\bar{i})}\mkern1.5mu \partial \psi^{(\sigma\bar{g})}\mkern1.5mu
\psi^{(\bar{\tau}k)}\mkern1.5mu \partial \psi^{(\bar{\nu}l)}$
$\displaystyle +\mskip4mu c_{408}\,t^{\beta}_{\rho\bar{\tau}}\mkern1.5mu
t^{\gamma}_{\sigma\bar{\nu}}\mkern1.5mu \delta_{\beta\gamma}\mkern1.5mu t^{a}_{k\bar{i}}\mkern1.5mu
\delta_{l\bar{g}}\,\psi^{(\rho\bar{i})}\mkern1.5mu \partial \psi^{(\sigma\bar{g})}\mkern1.5mu
\psi^{(\bar{\tau}k)}\mkern1.5mu \partial \psi^{(\bar{\nu}l)}$
$\displaystyle +\mskip4mu c_{409}\,t^{\beta}_{\rho\bar{\tau}}\mkern1.5mu
t^{\gamma}_{\sigma\bar{\nu}}\mkern1.5mu \delta_{\beta\gamma}\mkern1.5mu t^{b}_{k\bar{i}}\mkern1.5mu
t^{c}_{l\bar{g}}\mkern1.5mu d^{abc}\,\psi^{(\rho\bar{i})}\mkern1.5mu \partial
\psi^{(\sigma\bar{g})}\mkern1.5mu \psi^{(\bar{\tau}k)}\mkern1.5mu \partial
\psi^{(\bar{\nu}l)}\,.$\appendeqnum{eq:op_What}\par}
\noindent All the coefficients are presented in the {\tt ancillary}
file of the arXiv version of this paper.

  %%%%%%%%%%%%%%%%%%%%%%%%%%%%%%%%%%%%%%%%%%%%%%%%%%%%%%%%%%%%%%%%%
  \subsection{\texorpdfstring{The invariant tensors contracted with
    the nonsinglet currents}{Explicit Field and OPE
   Mapping of the 9 Independent Adjoint Rank-4 Tensors in Eq. (4.13)}}
\label{app:rank4_adjoint}
%%%%%%%%%%%%%%%%%%%%%%%%%%%%%%%%%%%%%%%%%%%%%%%%%%%%%%

Because the $ f f$ symbols are removed from the
$(A.11)$ of \cite{Ahn1111}, we are left with
the first six invariant tensors of Table \ref{table5}.
For the remaining last three invariant tensors,
due to the Jacobi identity $(A.10)$ of \cite{Ahn1111},
three other equivalent  invariant tensors
can be written similarly.

{\footnotesize\setlength{\extrarowheight}{4.0pt}\renewcommand{\arraystretch}{1.22}
\begin{longtable}{|>{\centering\arraybackslash}p{0.65cm}|>{\centering\arraybackslash}p{4.60cm}|>{\centering\arraybackslash}p{10.10cm}|}
\hline
\Tstrut\textbf{\#} & \textbf{Invariant tensors} &
\textbf{The terms in $\hat{W}^{+(4),a}(w)$
%  [Eq.~\eqref{eq:op_What}] on
%  $\delta_{\rho\bar{\tau}}\,t^d_{k\bar{i}}\,J^b \partial J^c
  %  \psi^{(\rho\bar{i})}\psi^{(\bar{\tau}k)}$
}
\\[4pt]
\hline\hline
\endfirsthead
\hline
\Tstrut\textbf{\#} & \textbf{Invariant tensors} &
\textbf{The terms in $\hat{W}^{+(4),a}(w)$
%  [Eq.~\eqref{eq:op_What}] on
%  $\delta_{\rho\bar{\tau}}\,t^d_{k\bar{i}}\,J^b \partial J^c
%  \psi^{(\rho\bar{i})}\psi^{(\bar{\tau}k)}$
} \\[4pt]
\hline\hline
\endhead
\hline
\endfoot
1 & $\delta_{ab}\delta_{cd}$ &
  $c_{273}\,\delta_{ab}\delta_{cd}\,\delta_{\rho\bar{\tau}}\,t^d_{k\bar{i}}\,J^b \partial J^c
\psi^{(\rho\bar{i})}\psi^{(\bar{\tau}k)}
%=
%  c_{273}\,\delta_{\rho\bar{\tau}}\,t^d_{k\bar{i}}\,\delta_{cd}\,J%^a \partial J^c
%\psi^{(\rho\bar{i})}\psi^{(\bar{\tau}k)}
$
\\[4pt]
\hline
2 & $\delta_{ac}\delta_{bd}$ &
  $c_{274}\,\delta_{ac}\delta_{bd}\,\delta_{\rho\bar{\tau}}\,t^d_{k\bar{i}}\,J^b \partial J^c
\psi^{(\rho\bar{i})}\psi^{(\bar{\tau}k)}
%=
%  c_{274}\,\delta_{\rho\bar{\tau}}\,t^d_{k\bar{i}}\,\delta_{bd}\,J%^b \partial J^a
%\psi^{(\rho\bar{i})}\psi^{(\bar{\tau}k)}
$ \\[4pt]
\hline
3 & $\delta_{ad}\delta_{bc}$ &
  $c_{275}\,\delta_{ad}\delta_{bc}\,\delta_{\rho\bar{\tau}}\,t^d_{k\bar{i}}\,J^b \partial J^c
\psi^{(\rho\bar{i})}\psi^{(\bar{\tau}k)}
%=
%  c_{275}\,\delta_{\rho\bar{\tau}}\,t^a_{k\bar{i}}\,\delta_{bc}\,J%^b \partial J^c
%  \psi^{(\rho\bar{i})}\psi^{(\bar{\tau}k)}
$ \\[4pt]
\hline
4 & $d^{abe}d^{cde}$ &
  $c_{276}\,d^{abe}d^{cde}\,\delta_{\rho\bar{\tau}}\,t^d_{k\bar{i}}\,J^b \partial J^c
  \psi^{(\rho\bar{i})}\psi^{(\bar{\tau}k)}$ \\[4pt]
\hline
5 & $d^{ace}d^{bde}$ &
  $c_{277}\,d^{ace}d^{bde}\,\delta_{\rho\bar{\tau}}\,t^d_{k\bar{i}}\,J^b \partial J^c
  \psi^{(\rho\bar{i})}\psi^{(\bar{\tau}k)}$ \\[4pt]
\hline
6 & $d^{ade}d^{bce}$ &
  $c_{278}\,d^{ade}d^{bce}\,\delta_{\rho\bar{\tau}}\,t^d_{k\bar{i}}\,J^b \partial J^c
  \psi^{(\rho\bar{i})}\psi^{(\bar{\tau}k)}$ \\[4pt]
\hline
7 & $d^{abe}\,i f^{cde}$ &
  $ -i c_{279} \,d^{abe}\,i f^{cde}\,\delta_{\rho\bar{\tau}}\,t^d_{k\bar{i}}\,J^b \partial J^c
  \psi^{(\rho\bar{i})}\psi^{(\bar{\tau}k)}$ \\[4pt]
\hline
8 & $d^{ace}\,i f^{bde}$ &
  $ -i c_{280} \,d^{ace}\,i f^{bde}\,\delta_{\rho\bar{\tau}}\,t^d_{k\bar{i}}\,J^b \partial J^c
  \psi^{(\rho\bar{i})}\psi^{(\bar{\tau}k)}$ \\[4pt]
\hline
9 & $d^{ade}\,i f^{bce}$ &
  $-i c_{281} \,d^{ade}\,i f^{bce}\,\delta_{\rho\bar{\tau}}\,t^d_{k\bar{i}}\,J^b \partial J^c
  \psi^{(\rho\bar{i})}\psi^{(\bar{\tau}k)}$ \\[4pt]
\end{longtable}}
\vspace{2pt}
\tablecaption{
The appearance of the nine invariant tensors of
the nonsinglet spin-$4$ current.
\label{table5}} % Table 5
\section{\texorpdfstring{More on the nonsinglet superspin-$2$
multiplet  with two indices}{OPEs of (K, G+, G-, T) with
  (R-(2),ab, R+(5/2),ab, R-(5/2),ab, Rhat+(3),ab) Related to Section 5}}
\label{app:biadjoint_opes}
%%%%%%%%%%%%%%%%%%%%%%%%%%%%%%%%%%%%%%%%%%%%%%%%%%%%
%%%%%%%%%%%%%%%%%%%%%%%%%%%%%%%%%%%%%%%%%%%%%%%%%%%%

%%%%%%%%%%%%%%%%%%%%%%%%%%%%%%%%%%%%%%%%%%%%%%%%%%%%%%%%%%%
\subsection{\texorpdfstring{The action of the spin-$1$ current
  on the nonsinglet superspin-$2$ multiplet}{Action of the Spin-1 Current
  K(z)}}
\label{app:biadjoint_K}
%%%%%%%%%%%%%%%%%%%%%%%%%%%%%%%%%%%%%%%%%%%%%%%%%%%%%%%%%%%

Using the fundamental OPEs from~\eqref{eq:2.18} and~\eqref{eq:2.21},
\begin{equation}
K(z)\,J^c(w) = 0 + \cdots\,, \qquad
K(z)\,J_f^c(w) = 0 + \cdots\,, \qquad
K(z)\,T(w) = \frac{1}{(z-w)^2}\,K(w) + \cdots\,, \label{eq:appD_K_basic}
\end{equation}
the four primaries  constructed in Section~\ref{sec:5} carry
$U(1)_K$ charges $(0, +1, -1, 0)$
and they satisfy
\begin{align}
K(z)\,R^{-(2),ab}(w) &= \frac{1}{(z-w)^2}\left[\frac{2i N(2N+k)}{3}\,f^{abc} J^c + \frac{2i
  k(N+2k)}{3}\,f^{abc} J_f^c\right](w) + \cdots\,,
\label{eq:sec5-ope-K-rhat2}\\
K(z)\,R^{+(\frac{5}{2}),ab}(w) &= \frac{1}{(z-w)^2}\left[\frac{2}{3}\,\delta_{ab} G^+ -
  \frac{2i(k-N)}{3}\,f^{abc} G^{+,c}\right](w) \nonumber\\
&\eqop{+} \frac{1}{(z-w)}\,R^{+(\frac{5}{2}),ab}(w) + \cdots\,,
\label{eq:sec5-ope-K-r52p}\\
K(z)\,R^{-(\frac{5}{2}),ab}(w) &= -\,\frac{1}{(z-w)^2}\,\frac{2i(k-N)}{3}\,f^{abc} G^{-,c}(w)
- \frac{1}{(z-w)}\,R^{-(\frac{5}{2}),ab}(w) + \cdots\,,
\label{eq:sec5-ope-K-r52m}\\
K(z)\,\hat{R}^{+(3),ab}(w) &= \frac{1}{(z-w)^3}\,i k N\,f^{abc}\bigl(J^c + J_f^c\bigr)(w)
\nonumber\\
&\eqop{+} \frac{1}{(z-w)^2}\Biggl[-\,\frac{i k N}{2}\,f^{abc}\,\partial\bigl(J^c + J_f^c\bigr)
  + R^{-(2),ab} - \frac{2i(k-N)}{3}\,f^{abc} W^{+(2),c}
\nonumber\\
&\eqop{-} \frac{2i}{c+2}\,f^{abc}\Bigl(N(N+2k)\,K J^c + k(2N+k)\,K J_f^c\Bigr)\Biggr](w) + \cdots\,,
\label{eq:sec5-ope-K-rhat3}
\end{align}
where the first-order  poles of (\ref{eq:sec5-ope-K-rhat2}) and
(\ref{eq:sec5-ope-K-rhat3}) vanish, while the spin-$3$ current
$R^{+(3),ab}(w)$ satisfies
\begin{align}
  K(z)\,R^{+(3),ab}(w)\Bigg|_{\text{pole-2}} &=
  K(z)\,\hat{R}^{+(3),ab}(w)\Bigg|_{\text{pole-2}}
  \nonumber\\
&\eqop{+} \frac{2i}{(c+2)}\,f^{abc}\Bigl(N(N+2k)\,K J^c + k(2N+k)\,K J_f^c\Bigr)(w)\,.
  \label{eq:appD_K_R3_rel}
\end{align}

%%%%%%%%%%%%%%%%%%%%%%%%%%%%%%%%%%%%%%%%%%%%%%%%%%%%%%%
\subsection{\texorpdfstring{The action of the supercurrents
  on the nonsinglet superspin-$2$ multiplet}{Action of the Spin-3/2 Supercurrents G+(z) and G-(z)}}
\label{app:biadjoint_G}
%%%%%%%%%%%%%%%%%%%%%%%%%%%%%%%%%%%%%%%%%%%%%%%%%%%%

The action on the lowest component  and
the  same-charge actions on the second and third components
are given by
\begin{align}
G^+(z)\,R^{-(2),ab}(w) &= -\,\frac{1}{(z-w)}\,2(k+N)\,R^{+(\frac{5}{2}),[ab]}(w) + \cdots\,,
\label{eq:sec5-ope-Gp-rhat2}\\
G^-(z)\,R^{-(2),ab}(w) &= -\,\frac{1}{(z-w)^2}\,\frac{i M(k-N)}{3}\,f^{abc} G^{-,c}(w)
\nonumber\\
&\eqop{+} \frac{1}{(z-w)}\Biggl[2(k+N)\,R^{-(\frac{5}{2}),ab}
- \frac{i M(k-N)}{3}\,f^{abc}\partial G^{-,c}
\nonumber\\
&\eqop{-} \frac{2i(k+N)}{M}\,f^{abc}\bigl(J^c + J_f^c\bigr)G^-
- \frac{2(N+5k)}{3M}\bigl(J_f^b G^{-,a} - J_f^a G^{-,b}\bigr)
\nonumber\\
&\eqop{-} \frac{i(k+N)}{2}\bigl(d^{bre}f^{ace} - d^{are}f^{bce}\bigr)\bigl(J^c + J_f^c\bigr)G^{-,r}
\nonumber\\
&\eqop{+} \frac{5N+k}{6}\bigl(f^{are}f^{bce} - f^{ace}f^{bre}\bigr)J^c G^{-,r}
\nonumber\\
&\eqop{+} \frac{N+5k}{6}\bigl(d^{ace}d^{bre} - d^{are}d^{bce}\bigr)J_f^c G^{-,r}\Biggr](w) +
  \cdots\,,
\label{eq:sec5-ope-Gm-rhat2}\\
G^+(z)\,R^{+(\frac{5}{2}),ab}(w) &= 0 + \cdots\,, \nonumber\\
G^-(z)\,R^{-(\frac{5}{2}),ab}(w) &= -\,\frac{1}{(z-w)}\,f^{are} f^{bce}\,G^{-,c} G^{-,r}(w) +
  \cdots\,. \label{eq:sec5-ope-same-charge}
\end{align}

The opposite-charge actions
can be described by
\begin{align}
G^+(z)\,R^{-(\frac{5}{2}),ab}(w) &= \frac{1}{(z-w)^3}\,\frac{2i}{3}\,f^{abc}\Bigl[N(N+2k)\,J^c +
  k(2N+k)\,J_f^c\Bigr](w)
\nonumber\\
&\eqop{+} \frac{1}{(z-w)^2}\,R^{-(2),ab}(w) + \frac{1}{(z-w)}\Biggl[\frac{1}{4}\,\partial R^{-(2),ab} +
\hat{R}^{+(3),ab}
\nonumber\\
&\eqop{+} \frac{2i}{c+2}\,f^{abc}\Bigl(N(N+2k)\,J^c T + k(2N+k)\,J_f^c T\Bigr)\Biggr](w) + \cdots\,,
\label{eq:sec5-ope-Gp-r52m}
\end{align}
and
\par\vspace{3pt}{\normalsize\spaceskip=0.35em\relax\xspaceskip=0.35em\relax\rightskip=0pt plus
10em\relax\emergencystretch=8em\relax\setlength{\lineskiplimit}{2.8pt}\setlength{\lineskip}{3.8pt}\binoppenalty=10000\relpenalty=10000%
{\leftskip=1.4em\relax
\noindent\hspace*{-1.4em}$\displaystyle G^-(z)\,R^{+(\frac{5}{2}),ab}(w) =
\frac{1}{(z-w)^3}\Bigl[\frac{2}{3}(k+M+N)\,\delta_{ab} K$
$\displaystyle -\mskip4mu \frac{MN}{2}\,d^{abc} J^c$
$\displaystyle +\mskip4mu \frac{Mk}{2}\,d^{abc} J_f^c$
$\displaystyle +\mskip4mu \frac{i N(3M+4N+2k)}{6}\,f^{abc} J^c$
$\displaystyle +\mskip4mu \frac{i k(3M+2N+4k)}{6}\,f^{abc} J_f^c\Bigr](w)$
$\displaystyle +\mskip4mu \frac{1}{(z-w)^2}\Biggl[-\,R^{-(2),ab}$
$\displaystyle -\mskip4mu \frac{4}{3}(k+M+N)\,\delta_{ab} T$
$\displaystyle +\mskip4mu \frac{M}{2}\,d^{abc} W^{+(2),c}$
$\displaystyle +\mskip4mu \frac{i M}{2}\,f^{abc}\bigl(W^{+(2),c} + K^c\bigr)$
$\displaystyle +\mskip4mu \frac{i(k-M)(k+M+N)}{k M}\,f^{abc}\,K J^c$
$\displaystyle +\mskip4mu \frac{i(k+M+N)}{M}\,f^{abc}\,K J_f^c$
$\displaystyle +\mskip4mu \frac{2(M+3N)}{3M}\,\delta_{ab} J^c J^c$
$\displaystyle -\mskip4mu \frac{N}{M}\bigl(J^a J^b + J^b J^a\bigr)$
$\displaystyle +\mskip4mu \frac{N}{2}\,d^{abe} d^{cre}\,J^c J^r$
$\displaystyle -\mskip4mu \frac{N}{4}\bigl(d^{ace}d^{bre} + d^{bce}d^{are}\bigr)J^c J^r$
$\displaystyle -\mskip4mu \frac{i N(2k-M)}{4(2k+M)}\,f^{abe} d^{cre}\,J^c J^r$
$\displaystyle -\mskip4mu \frac{2(M+3N+3k)}{3M}\,\delta_{ab} J^c J_f^c$
$\displaystyle +\mskip4mu \frac{N+k-M}{M}\bigl(J^a J_f^b + J^b J_f^a\bigr)$
$\displaystyle -\mskip4mu \frac{3M-N+k}{3M}\bigl(J^a J_f^b - J^b J_f^a\bigr)$
$\displaystyle -\mskip4mu \frac{M+2N+2k}{4}\,d^{abe} d^{cre}\,J^c J_f^r$
$\displaystyle +\mskip4mu \frac{N+k}{4}\bigl(d^{ace}d^{bre} + d^{are}d^{bce}\bigr)J^c J_f^r$
$\displaystyle -\mskip4mu \frac{3M-N+k}{12}\bigl(d^{ace}d^{bre} - d^{are}d^{bce}\bigr)J^c J_f^r$
$\displaystyle -\mskip4mu \frac{i(M+N+k)}{4}\bigl(d^{bce}f^{are} + d^{ace}f^{bre}\bigr)J^c J_f^r$
$\displaystyle +\mskip4mu \frac{i(M+2N)}{8}\bigl(d^{bce}f^{are} - d^{ace}f^{bre}\bigr)J^c J_f^r$
$\displaystyle -\mskip4mu \frac{i(2k-M)}{8}\bigl(d^{bre}f^{ace} - d^{are}f^{bce}\bigr)J^c J_f^r$
$\displaystyle +\mskip4mu \frac{2(M+3k)}{3M}\,\delta_{ab} J_f^c J_f^c$
$\displaystyle -\mskip4mu \frac{k}{M}\bigl(J_f^a J_f^b + J_f^b J_f^a\bigr)$
$\displaystyle +\mskip4mu \frac{k}{2}\,d^{abe} d^{cre}\,J_f^c J_f^r$
$\displaystyle -\mskip4mu \frac{k}{4}\bigl(d^{ace}d^{bre} + d^{bce}d^{are}\bigr)J_f^c J_f^r$
$\displaystyle -\mskip4mu \frac{i k}{4}\bigl(d^{bce}f^{are} - d^{ace}f^{bre}\bigr)J_f^c J_f^r\Biggr](w)$
$\displaystyle +\mskip4mu \frac{1}{(z-w)}\Biggl[\frac{1}{4}\,\partial(\text{pole-}2)$
$\displaystyle +\mskip4mu \Biggl\{\hat{R}^{+(3),ab}$
$\displaystyle -\mskip4mu (k+M+N)\,\delta_{ab}\partial T$
$\displaystyle +\mskip4mu \frac{3M}{8}\,d^{abc}\partial W^{+(2),c}$
$\displaystyle +\mskip4mu \frac{3i M}{8}\,f^{abc}\,\partial\bigl(W^{+(2),c} + K^c\bigr)$
$\displaystyle +\mskip4mu i f^{abc}\!\left(\frac{2N(N+2k)}{c+2} - \frac{k+M+N}{M}\right) J^c T$
$\displaystyle +\mskip4mu i f^{abc}\!\left(\frac{2k(2N+k)}{c+2} - \frac{k+M+N}{M}\right) J_f^c T$
$\displaystyle +\mskip4mu \frac{4}{M}\bigl(\delta_{ab} G^{+,c}G^{-,c} - G^{+,b}G^{-,a}\bigr)$
$\displaystyle +\mskip4mu \bigl(d^{abe}d^{cre} - d^{are}d^{bce}\bigr)G^{+,c}G^{-,r}$
$\displaystyle -\mskip4mu \frac{2}{M}\,\delta_{ab}\bigl(J^c - J_f^c\bigr)W^{+(2),c}$
$\displaystyle -\mskip4mu \frac{2}{M}\bigl(J^a + J_f^a\bigr)W^{+(2),b}$
$\displaystyle +\mskip4mu \frac{4}{M}\,J^b W^{+(2),a}$
$\displaystyle -\mskip4mu \frac{1}{2}\bigl(d^{abe}d^{cre} + d^{ace}d^{bre} - 2 d^{are}d^{bce}\bigr)J^c W^{+(2),r}$
$\displaystyle +\mskip4mu \frac{1}{2}\bigl(d^{abe}d^{cre} - d^{ace}d^{bre}\bigr)J_f^c W^{+(2),r}$
$\displaystyle -\mskip4mu \frac{i}{2}\bigl(d^{bce}f^{are} + d^{ace}f^{bre} + d^{bre}f^{ace}\bigr)\bigl(J^c + J_f^c\bigr)W^{+(2),r}$
$\displaystyle -\mskip4mu \frac{2}{M}\Bigl(\bigl(J^a + J_f^a\bigr)K^b - \bigl(J^b + J_f^b\bigr)K^a\Bigr)$
$\displaystyle -\mskip4mu \frac{1}{2}\bigl(d^{ace}d^{bre} - d^{are}d^{bce}\bigr)\bigl(J^c + J_f^c\bigr)K^r$
$\displaystyle -\mskip4mu \frac{k+M+N}{3}\,\delta_{ab}\partial^2 K$
$\displaystyle +\mskip4mu \delta_{ab}\bigl(\partial J^c J^c + \partial J_f^c J_f^c\bigr)$
$\displaystyle +\mskip4mu \frac{M(k-M-N)+16}{2M^2}\,\delta_{ab}\,\partial J^c J_f^c$
$\displaystyle +\mskip4mu \frac{M(3M+N-k)-16}{2M^2}\,\delta_{ab}\,J^c \partial J_f^c$
$\displaystyle +\mskip4mu \frac{M}{8}\,d^{abc}\bigl(N\partial^2 J^c - k\partial^2 J_f^c\bigr)$
$\displaystyle -\mskip4mu \frac{i M}{8}\,f^{abc}\bigl(N\partial^2 J^c + k\partial^2 J_f^c\bigr)$
$\displaystyle -\mskip4mu \frac{3i(k+M)(k+M+N)}{4 k M}\,f^{abc}\,\partial K J^c$
$\displaystyle +\mskip4mu \frac{i(3k+M)(k+M+N)}{4 k M}\,f^{abc}\,K \partial J^c$
$\displaystyle -\mskip4mu \frac{3i(k+M+N)}{4M}\,f^{abc}\bigl(\partial K J_f^c - K \partial J_f^c\bigr)$
$\displaystyle +\mskip4mu \frac{M(M+2N-2k)-32}{4M^2}\,\partial J^a J_f^b$
$\displaystyle -\mskip4mu \frac{M(5M+2N-2k)-32}{4M^2}\,J^a \partial J_f^b$
$\displaystyle -\mskip4mu \frac{1}{4}\bigl(3\,\partial J^b J_f^a + J^b \partial J_f^a\bigr)$
$\displaystyle +\mskip4mu \frac{M(2k-3M-2N)+32}{16M}\,d^{abe}d^{cre}\bigl(\partial J^c J_f^r - J^c \partial J_f^r\bigr)$
$\displaystyle +\mskip4mu \frac{i}{2}\,d^{abe}f^{cre}\bigl(N\,\partial J^c J^r - k\,\partial J_f^c J_f^r\bigr)$
$\displaystyle +\mskip4mu \frac{i(3M+4N-4k)}{16}\,d^{abe}f^{cre}\,\partial J^c J_f^r$
$\displaystyle -\mskip4mu \frac{i\bigl(M(3M+4N-4k)-32\bigr)}{16M}\,d^{abe}f^{cre}\,J^c \partial J_f^r$
$\displaystyle -\mskip4mu \frac{i N(6k+M)}{8(2k+M)}\,f^{abe}d^{cre}\,\partial J^c J^r$
$\displaystyle +\mskip4mu \frac{3i k}{8}\,f^{abe}d^{cre}\,\partial J_f^c J_f^r$
$\displaystyle +\mskip4mu \frac{i(12k^2-3M^2-8MN)}{16(2k+M)}\,f^{abe}d^{cre}\,\partial J^c J_f^r$
$\displaystyle -\mskip4mu \frac{i(6k+M)}{16}\,f^{abe}d^{cre}\,J^c \partial J_f^r$
$\displaystyle +\mskip4mu \frac{1}{8}\,f^{abe}f^{cre}\bigl(N\,\partial J^c J^r + k\,\partial J_f^c J_f^r\bigr)$
$\displaystyle -\mskip4mu \frac{3M+2N}{16}\,f^{abe}f^{cre}\,\partial J^c J_f^r$
$\displaystyle +\mskip4mu \frac{M(3M+2N)-48}{16M}\,f^{abe}f^{cre}\,J^c \partial J_f^r$
$\displaystyle -\mskip4mu \frac{k+M+N}{k M}\,f^{abe}f^{cre}\,K J^c J_f^r$
$\displaystyle +\mskip4mu \frac{M(N-k)-16}{8M}\,d^{ace}d^{bre}\,\partial J^c J_f^r$
$\displaystyle -\mskip4mu \frac{M(2M+N-k)-16}{8M}\,d^{ace}d^{bre}\,J^c \partial J_f^r$
$\displaystyle +\mskip4mu \frac{3i}{4}\,d^{ace}f^{bre}\bigl(N\,\partial J^c J^r - k\,\partial J_f^c J_f^r\bigr)$
$\displaystyle +\mskip4mu \frac{3i(N-k)}{8}\,d^{ace}f^{bre}\,\partial J^c J_f^r$
$\displaystyle -\mskip4mu \frac{i\bigl(M(2M+3N-3k)-16\bigr)}{8M}\,d^{ace}f^{bre}\,J^c \partial J_f^r$
$\displaystyle +\mskip4mu \frac{i}{2M}\,f^{abc}\bigl(J^c J^d J^d + J_f^c J_f^d J_f^d\bigr)$
$\displaystyle +\mskip4mu \frac{i}{2M}\,f^{abc}\bigl(4\,J^c J^d J_f^d + J^d J^d J_f^c\bigr)$
$\displaystyle -\mskip4mu \frac{i}{2M}\,f^{abc}\bigl(J^c J_f^d J_f^d - 4\,J^d J_f^d J_f^c\bigr)$
$\displaystyle -\mskip4mu \frac{1}{M}\,d^{abc}\bigl(J^c J_f^d J_f^d - J^d J_f^d J_f^c\bigr)$
$\displaystyle +\mskip4mu \frac{2i}{M}\,f^{ade}\,J^b J^d J_f^e$
$\displaystyle -\mskip4mu \frac{1}{M}\bigl(d^{bde} J^a J_f^d J_f^e - d^{ade} J^b J_f^d J_f^e\bigr)$
$\displaystyle +\mskip4mu \frac{1}{M}\bigl(d^{bde} J^d J_f^e J_f^a - d^{ade} J^d J_f^e J_f^b\bigr)$
$\displaystyle -\mskip4mu \frac{i}{M}\bigl(f^{bde} J^d J_f^e J_f^a + f^{ade} J^d J_f^e J_f^b\bigr)$
$\displaystyle -\mskip4mu \frac{i}{4}\bigl(d^{acg}d^{bdh}f^{ghe} + d^{abg}d^{gch}f^{hde} + f^{acg}f^{bdh}f^{ghe}\bigr)J^c J^d J_f^e$
$\displaystyle +\mskip4mu \frac{i}{4}\bigl(2 f^{acg}d^{bdh}d^{ghe} + f^{abg}d^{gch}d^{hde}\bigr)J^c J^d J_f^e$
$\displaystyle -\mskip4mu \frac{1}{4}\bigl(d^{acg}f^{bdh}f^{ghe} + f^{acg}d^{bdh}f^{ghe} + d^{abg}f^{gch}f^{hde}\bigr)J^c J^d J_f^e$
$\displaystyle +\mskip4mu \frac{2k+M+4N}{4(2k+M)}\,f^{abg}d^{gch}f^{hde}\,J^c J^d J_f^e$
$\displaystyle -\mskip4mu \frac{1}{4}\bigl(d^{acg}d^{bdh} - d^{bcg}d^{adh}\bigr)d^{ghe}\,J^c J_f^d J_f^e$
$\displaystyle -\mskip4mu \frac{1}{4}\bigl(d^{abg} + i f^{abg}\bigr)\bigl(d^{gch}d^{hde} - d^{gdh}d^{hce}\bigr)J^c J_f^d J_f^e$
$\displaystyle -\mskip4mu \frac{i}{4}\Bigl(\bigl(f^{acg}d^{bdh} + f^{bcg}d^{adh}\bigr)d^{ghe} - d^{abg}f^{gch}d^{hde}\Bigr)J^c J_f^d J_f^e\Biggr\}\Biggr](w) + \cdots\,.$\appendeqnum{eq:sec5-ope-Gm-r52p}\par}\vspace{3pt}}

The action on the last component
is given by
{\allowdisplaybreaks
\begin{align}
G^+(z)\,\hat{R}^{+(3),ab}(w) &= -\,\frac{1}{(z-w)^3}\,\frac{i(k-N)(k+N)(2c+13)}{3(c+2)}\,f^{abc}
  G^{+,c}(w)
\nonumber\\
&\eqop{+} \frac{1}{(z-w)^2}\Biggl[\frac{5}{2}(k+N)\,R^{+(\frac{5}{2}),[ab]}
  - \frac{i(k-N)(k+N)}{c+2}\,f^{abc}\partial G^{+,c}
\nonumber\\
&\eqop{-} \frac{3i}{c+2}\,f^{abc}\Bigl(N(N+2k)\,J^c + k(2N+k)\,J_f^c\Bigr)G^+\Biggr](w)
\nonumber\\
&\eqop{+} \frac{1}{(z-w)}\Biggl[\frac{1}{2}(k+N)\,\partial R^{+(\frac{5}{2}),[ab]}
- \frac{2i(k-N)(k+N)}{c+2}\,f^{abc}\,G^{+,c} T
\nonumber\\
&\eqop{-} \frac{i}{c+2}\,f^{abc}\Bigl(N(N+2k)\,J^c + k(2N+k)\,J_f^c\Bigr)\partial G^+\Biggr](w) +
  \cdots\,,
\label{eq:sec5-ope-Gp-rhat3}
\end{align}}
and

{\normalsize\spaceskip=0.35em\relax\xspaceskip=0.35em\relax\rightskip=0pt plus
10em\relax\emergencystretch=8em\relax\setlength{\lineskiplimit}{2.8pt}\setlength{\lineskip}{3.8pt}\binoppenalty=10000\relpenalty=10000%
{\leftskip=1.4em\relax
\noindent\hspace*{-1.4em}$\displaystyle G^-(z)\,\hat{R}^{+(3),ab}(w) =
\frac{1}{(z-w)^3}\,i(k-N)\!\left(\frac{4k+3M+4N}{6} + \frac{3(k+N)}{c+2}\right)f^{abc} G^{-,c}(w)$
$\displaystyle +\mskip4mu \frac{1}{(z-w)^2}\Biggl[\frac{1}{2}(5k+4M+5N)\,R^{-(\frac{5}{2}),ab}$
$\displaystyle +\mskip4mu i(k-N)\!\left(\frac{M}{6} + \frac{k+N}{c+2}\right)f^{abc}\partial G^{-,c}$
$\displaystyle -\mskip4mu 3i f^{abc}\!\left(\frac{k+N}{2M} + \frac{N(N+2k)}{c+2}\right)J^c G^-$
$\displaystyle -\mskip4mu 3i f^{abc}\!\left(\frac{k+N}{2M} + \frac{k(2N+k)}{c+2}\right)J_f^c G^-$
$\displaystyle +\mskip4mu \frac{3k-N}{2M}\bigl(J_f^b G^{-,a} - J_f^a G^{-,b}\bigr)$
$\displaystyle +\mskip4mu \frac{i M}{4}\bigl(d^{bce}f^{are} - d^{ace}f^{bre}\bigr)\bigl(J^c +
J_f^c\bigr)G^{-,r}$
$\displaystyle -\mskip4mu \frac{i(2M+3N+3k)}{8}\bigl(d^{bre}f^{ace} - d^{are}f^{bce}\bigr)\bigl(J^c +
J_f^c\bigr)G^{-,r}$
$\displaystyle +\mskip4mu \frac{k-3N}{8}\bigl(f^{are}f^{bce} - f^{ace}f^{bre}\bigr)J^c G^{-,r}$
$\displaystyle -\mskip4mu \frac{3k-N}{8}\bigl(d^{ace}d^{bre} - d^{are}d^{bce}\bigr)J_f^c G^{-,r}\Biggr](w)$
$\displaystyle +\mskip4mu \frac{1}{(z-w)}\Biggl[\frac{1}{5}\,\partial(\text{pole-}2)$
$\displaystyle +\mskip4mu \Biggl\{\frac{8M}{5}\,\partial R^{-(\frac{5}{2}),ab}$
$\displaystyle +\mskip4mu i\Bigl(f^{acd}\bigl(J^c + J_f^c\bigr)R^{-(\frac{5}{2}),db} - f^{bcd}\bigl(J^c + J_f^c\bigr)R^{-(\frac{5}{2}),da}\Bigr)$
$\displaystyle -\mskip4mu i(k-N)\!\left(\frac{7M}{60} + \frac{k+N}{5(c+2)}\right)f^{abc}\partial^2 G^{-,c}$
$\displaystyle +\mskip4mu \frac{2i(k-N)(k+N)}{c+2}\,f^{abc}\,G^{-,c} T$
$\displaystyle -\mskip4mu i f^{abc}\!\left(\frac{6(k+N)}{5M} - \frac{3N(N+2k)}{5(c+2)}\right)\partial J^c G^-$
$\displaystyle -\mskip4mu i f^{abc}\!\left(\frac{6(k+N)}{5M} - \frac{3k(2N+k)}{5(c+2)}\right)\partial J_f^c G^-$
$\displaystyle +\mskip4mu i f^{abc}\!\left(\frac{4(k+N)}{5M} - \frac{2N(N+2k)}{5(c+2)}\right)J^c \partial G^-$
$\displaystyle +\mskip4mu i f^{abc}\!\left(\frac{4(k+N)}{5M} - \frac{2k(2N+k)}{5(c+2)}\right)J_f^c \partial G^-$
$\displaystyle -\mskip4mu f^{abe} f^{cre}\,W^{+(2),c} G^{-,r}$
$\displaystyle +\mskip4mu \frac{3k+2M+3N}{5}\,i f^{abe} d^{cre}\,\partial\bigl(J^c + J_f^c\bigr)G^{-,r}$
$\displaystyle -\mskip4mu \frac{2(k-M+N)}{5}\,i f^{abe} d^{cre}\bigl(J^c + J_f^c\bigr)\partial G^{-,r}$
$\displaystyle -\mskip4mu \frac{1}{10}\,f^{abe} f^{cre}\Bigl((k+2N)\,\partial J^c - (2k+N)\,\partial J_f^c\Bigr)G^{-,r}$
$\displaystyle +\mskip4mu \frac{1}{15}\,f^{abe} f^{cre}\Bigl((k+2N)\,J^c - (2k+N)\,J_f^c\Bigr)\partial G^{-,r}$
$\displaystyle +\mskip4mu \frac{3k+4M+3N}{10}\,i\bigl(d^{bce}f^{are} - d^{ace}f^{bre}\bigr)\partial\bigl(J^c + J_f^c\bigr)G^{-,r}$
$\displaystyle -\mskip4mu \frac{k-2M+N}{5}\,i\bigl(d^{bce}f^{are} - d^{ace}f^{bre}\bigr)\bigl(J^c + J_f^c\bigr)\partial G^{-,r}\Biggr\}\Biggr](w) + \cdots\,.$\appendeqnum{eq:sec5-ope-Gm-rhat3}\par}\vspace{3pt}}
\noindent For comparison,
we present the following OPEs
{\allowdisplaybreaks
\begin{align}
G^+(z)\,R^{+(3),ab}(w) &= -\,\frac{1}{(z-w)^3}\,\frac{3i}{4}(k-N)(k+N)\,f^{abc} G^{+,c}(w)
\nonumber\\
&\eqop{+} \frac{1}{(z-w)^2}\Bigl[\frac{5}{2}(k+N)\,R^{+(\frac{5}{2}),[ab]}
- \frac{i}{12}(k-N)(k+N)\,f^{abc}\partial G^{+,c}\Bigr](w)
\nonumber\\
&\eqop{+} \frac{1}{(z-w)}\Bigl[\frac{1}{2}(k+N)\,\partial R^{+(\frac{5}{2}),[ab]}
\nonumber\\
&\eqop{-} \frac{i}{24}(k-N)(k+N)\,f^{abc}\partial^2 G^{+,c}\Bigr](w) + \cdots\,,
\label{eq:sec5-ope-Gp-R3p}
\end{align}}
{\normalsize\spaceskip=0.35em\relax\xspaceskip=0.35em\relax\rightskip=0pt plus
10em\relax\emergencystretch=8em\relax\setlength{\lineskiplimit}{2.8pt}\setlength{\lineskip}{3.8pt}\binoppenalty=10000\relpenalty=10000%
{\leftskip=1.4em\relax
\noindent\hspace*{-1.4em}$\displaystyle G^-(z)\,R^{+(3),ab}(w) =
\frac{1}{(z-w)^3}\,\frac{i(k-N)(3k+2M+3N)}{4}\,f^{abc} G^{-,c}(w)$
$\displaystyle +\mskip4mu \frac{1}{(z-w)^2}\Biggl[\frac{k+N}{3(3k+2M+3N)}\,\partial(\text{pole-}3)$
$\displaystyle +\mskip4mu \Biggl\{\frac{1}{2}(5k+4M+5N)\,R^{-(\frac{5}{2}),ab}$
$\displaystyle +\mskip4mu \frac{i M(k-N)}{6}\,f^{abc}\partial G^{-,c}$
$\displaystyle -\mskip4mu \frac{3i(k+N)}{2M}\,f^{abc}\bigl(J^c + J_f^c\bigr)G^-$
$\displaystyle +\mskip4mu \frac{3k-N}{2M}\bigl(J_f^b G^{-,a} - J_f^a G^{-,b}\bigr)$
$\displaystyle +\mskip4mu \frac{i M}{4}\bigl(d^{bce}f^{are} - d^{ace}f^{bre}\bigr)\bigl(J^c + J_f^c\bigr)G^{-,r}$
$\displaystyle -\mskip4mu \frac{i(2M+3N+3k)}{8}\bigl(d^{bre}f^{ace} - d^{are}f^{bce}\bigr)\bigl(J^c + J_f^c\bigr)G^{-,r}$
$\displaystyle +\mskip4mu \frac{k-3N}{8}\bigl(f^{are}f^{bce} - f^{ace}f^{bre}\bigr)J^c G^{-,r}$
$\displaystyle -\mskip4mu \frac{3k-N}{8}\bigl(d^{ace}d^{bre} - d^{are}d^{bce}\bigr)J_f^c G^{-,r}\Biggr\}\Biggr](w)$
$\displaystyle +\mskip4mu \frac{1}{(z-w)}\Biggl[\frac{k+N}{10(3k+2M+3N)}\,\partial^2(\text{pole-}3)$
$\displaystyle +\mskip4mu \frac{1}{5}\,\partial(\text{pole-}2)$
$\displaystyle +\mskip4mu \Biggl\{\frac{8M}{5}\,\partial R^{-(\frac{5}{2}),ab}$
$\displaystyle +\mskip4mu i\Bigl(f^{acd}\bigl(J^c + J_f^c\bigr)R^{-(\frac{5}{2}),db} - f^{bcd}\bigl(J^c + J_f^c\bigr)R^{-(\frac{5}{2}),da}\Bigr)$
$\displaystyle -\mskip4mu \frac{7M(k-N)}{60}\,i f^{abc}\partial^2 G^{-,c}$
$\displaystyle -\mskip4mu \frac{6(k+N)}{5M}\,i f^{abc}\,\partial\bigl(J^c + J_f^c\bigr)G^-$
$\displaystyle +\mskip4mu \frac{4(k+N)}{5M}\,i f^{abc}\bigl(J^c + J_f^c\bigr)\partial G^-$
$\displaystyle -\mskip4mu f^{abe} f^{cre}\,W^{+(2),c} G^{-,r}$
$\displaystyle +\mskip4mu \frac{3k+2M+3N}{5}\,i f^{abe} d^{cre}\,\partial\bigl(J^c + J_f^c\bigr)G^{-,r}$
$\displaystyle -\mskip4mu \frac{2(k-M+N)}{5}\,i f^{abe} d^{cre}\bigl(J^c + J_f^c\bigr)\partial G^{-,r}$
$\displaystyle -\mskip4mu \frac{1}{10}\,f^{abe} f^{cre}\Bigl((k+2N)\,\partial J^c - (2k+N)\,\partial J_f^c\Bigr)G^{-,r}$
$\displaystyle +\mskip4mu \frac{1}{15}\,f^{abe} f^{cre}\Bigl((k+2N)\,J^c - (2k+N)\,J_f^c\Bigr)\partial G^{-,r}$
$\displaystyle +\mskip4mu \frac{3k+4M+3N}{10}\,i\bigl(d^{bce}f^{are} - d^{ace}f^{bre}\bigr)\partial\bigl(J^c + J_f^c\bigr)G^{-,r}$
$\displaystyle -\mskip4mu \frac{k-2M+N}{5}\,i\bigl(d^{bce}f^{are} - d^{ace}f^{bre}\bigr)\bigl(J^c + J_f^c\bigr)\partial G^{-,r}\Biggr\}\Biggr](w) + \cdots\,.$\appendeqnum{eq:sec5-ope-Gm-R3p}\par}\vspace{3pt}}

%%%%%%%%%%%%%%%%%%%%%%%%%%%%%%%%%%%%%%%%%%%%%%%%%%%%%%%%%%%%%
\subsection{\texorpdfstring{The action of the spin-$2$ current
  on the nonsinglet superspin-$2$ multiplet}{Action of the Stress-Energy
  Tensor T(z)}}
\label{app:biadjoint_T}
%%%%%%%%%%%%%%%%%%%%%%%%%%%%%%%%%%%%%%%%%%%%%%%%%%%%%%%%%%%%

All four fields of the canonical multiplet  are primaries
\begin{align}
T(z)\,R^{-(2),ab}(w) &= \frac{1}{(z-w)^2}\,2\,R^{-(2),ab}(w) + \frac{1}{(z-w)}\,\partial
  R^{-(2),ab}(w) + \cdots\,, \label{eq:sec5-ope-T-rhat2}\\
T(z)\,R^{+(\frac{5}{2}),ab}(w) &= \frac{1}{(z-w)^2}\,\frac{5}{2}\,R^{+(\frac{5}{2}),ab}(w) +
  \frac{1}{(z-w)}\,\partial R^{+(\frac{5}{2}),ab}(w) + \cdots\,, \label{eq:sec5-ope-T-r52p}\\
T(z)\,R^{-(\frac{5}{2}),ab}(w) &= \frac{1}{(z-w)^2}\,\frac{5}{2}\,R^{-(\frac{5}{2}),ab}(w) +
  \frac{1}{(z-w)}\,\partial R^{-(\frac{5}{2}),ab}(w) + \cdots\,, \label{eq:sec5-ope-T-r52m}\\
T(z)\,\hat{R}^{+(3),ab}(w) &= \frac{1}{(z-w)^2}\,3\,\hat{R}^{+(3),ab}(w) +
  \frac{1}{(z-w)}\,\partial\hat{R}^{+(3),ab}(w) + \cdots\,. \label{eq:sec5-ope-T-rhat3}
\end{align}

%%%%%%%%%%%%%%%%%%%%%%%%%%%%%%%%%%%%%%%%%%%%%%%%%%%%%%%
\subsection{\texorpdfstring{The nonsinglet spin-$3$ current with two
    indices in terms of the known currents}{The nonsinglet spin-3 current with two indices in terms of the known currents}}
%%%%%%%%%%%%%%%%%%%%%%%%%%%%%%%%%%%%%%%%%%%%%%%%%%%%%%%%

%%%%%%%%%%%%%%%%%%%%%%%%%%%%%%%%%%%%%%%%%%%%%%%%%%%%%%%%%%
%\subsection[\texorpdfstring{The nonsinglet spin-$3$ current with two
%  indices in terms of the known currents}{Macroscopic
%Absorption of the
%  Quartic-Fermion Operator of arXiv:2107.01781 Eq. (6.10) into Rhat+(3),a%b(w)}]{\texorpdfstring{Macroscopic
%Absorption of the Quartic-Fermion Operator of
%  \texttt{arXiv:\allowbreak 2107.01781} Eq.~(6.10) into $\hat{R}^{+(3),ab%}(w)$}{Macroscopic Absorption of
%the
%  Quartic-Fermion Operator of arXiv:2107.01781 Eq. (6.10) into Rhat+(3),ab(w)}}
\label{app:biadjoint_eq610}

Let us introduce the equation $(6.10)$ of \cite{Ahn2107}
appearing in the nonsinglet spin-$3$ current with two indices
\begin{equation}
\mathcal{O}^{ab}(w) \equiv i
  f^{\alpha\beta\gamma}\,t^\alpha_{\rho\bar{\sigma}}\,t^\beta_{\mu\bar{\nu}}\,t^b_{j\bar{i}}\,t^a_{l\bar{k}}\,J^\gamma
  \psi^{(\rho\bar{i})}\psi^{(\bar{\sigma}j)}\psi^{(\mu\bar{k})}\psi^{(\bar{\nu}l)}(w)\,.
  \label{eq:appD_O610_def}
\end{equation}
This quartic term in the fermions does not cancel against any
other term in $R^{+(3),ab}(w)$.
The presence of four distinct $SU(M)$ fundamental and antifundamental
indices $(j, \bar{i}, l, \bar{k})$ on $t^b_{j\bar{i}} t^a_{l\bar{k}}$ in~\eqref{eq:appD_O610_def}
appeared to prevent rewriting $R^{+(3),ab}(w)$ in terms of
the known lower-spin  currents.
Let us check this possibility for the known currents more closely.

\paragraph{\texorpdfstring{Step 1: The $SU(N)$ commutator relation between the
generators and the completeness relation.}{Step 1: The SU(N) commutator relation between the generators and the completeness relation.}}
Using the fundamental commutator relation
$[t^\gamma, t^\alpha] = i f^{\gamma\alpha\beta} t^\beta = i f^{\alpha\beta\gamma} t^\beta$
together with the defining-representation $SU(N)$
completeness (Fierz) relation $
  t^\alpha_{\rho\bar{\sigma}} t^\alpha_{\lambda\bar{\nu}} =
  \delta_{\rho\bar{\nu}}\delta_{\lambda\bar{\sigma}} -
  \frac{1}{N}\delta_{\rho\bar{\sigma}}\delta_{\lambda\bar{\nu}}$
from the equation $(2.29)$ of \cite{Ahn2011}, we have
  \begin{equation}
    i f^{\alpha\beta\gamma}\,t^\alpha_{\rho\bar{\sigma}}\,t^\beta_{\mu\bar{\nu}}
=  t^\alpha_{\rho\bar{\sigma}}\,[t^\gamma, t^\alpha]_{\mu\bar{\nu}}
= \delta_{\rho\bar{\nu}}\,t^\gamma_{\mu\bar{\sigma}} -
\delta_{\mu\bar{\sigma}}\,t^\gamma_{\rho\bar{\nu}}\,,
\label{eq:appD_SUN_comp}
\end{equation}
  where the terms of $\frac{1}{N}$ cancel
  between the two commutator terms.
  Substituting~\eqref{eq:appD_SUN_comp} into
  $\mathcal{O}^{ab}(w)$, the two Kronecker-delta terms form an $(a
  \leftrightarrow b)$ antisymmetric pair and factorize identically into $SU(N)$-singlet $M \times M$
  operator matrices:
\begin{equation}
-\,\mathcal{O}^{ab}(w) =
  t^b_{j\bar{i}}\,t^a_{l\bar{k}}\,\mathcal{A}_{l\bar{i}}\,\mathcal{B}_{j\bar{k}}(w) - (a
  \leftrightarrow b)\,, \;\;
\mathcal{A}_{l\bar{i}} \equiv \delta_{\rho\bar{\tau}}\,\psi^{(\rho\bar{i})}\psi^{(\bar{\tau}l)}\,,
  \;\;
\mathcal{B}_{j\bar{k}} \equiv t^\gamma_{\mu\bar{\sigma}}\,J^\gamma
  \psi^{(\mu\bar{k})}\psi^{(\bar{\sigma}j)}\,, \label{eq:appD_AB_fact}
\end{equation}
where all
normal-ordering rearrangement contractions vanish identically by
the tracelessness of the $SU(M)$ generators.

        \paragraph{\texorpdfstring{Step 2: The $SU(M)$ completeness relation.}{Step 2: The SU(M) completeness relation.}}
By the definitions~\eqref{eq:2.13}--\eqref{eq:2.20} in Appendix~\ref{app:sec2_empty}, the $SU(M)$
traces of $\mathcal{A}_{l\bar{i}}$ and $\mathcal{B}_{j\bar{k}}$ are
given by
\bea
\delta_{l\bar{i}}\mathcal{A}_{l\bar{i}} = J_f^{u(1)},
\qquad t^c_{l\bar{i}}\mathcal{A}_{l\bar{i}} =
-\,J_f^c,
\qquad \delta_{j\bar{k}}\mathcal{B}_{j\bar{k}} = J^\gamma
J_f^\gamma, \qquad t^r_{j\bar{k}}\mathcal{B}_{j\bar{k}} =
W^{+(2),r}\Big|_{J^\gamma\psi^2}
\label{sumtrace}
\eea
where the last term of (\ref{sumtrace})
is given by the fourth term of
$W^{+(2),r}$ in~\eqref{eq:2.20}.
By applying
the $SU(M)$ completeness relation
$ t^c_{i\bar{l}}\,t^c_{l'\bar{i}'} =
  \delta_{i\bar{i}'}\delta_{l'\bar{l}} -
  \frac{1}{M}\delta_{i\bar{l}}\delta_{l'\bar{i}'}$ from $(2.29)$
  of \cite{Ahn2011},
the above two matrices can be written in terms of the 
known currents:
\begin{equation}
  \mathcal{A}_{l\bar{i}} = \frac{1}{M}\,\delta_{l\bar{i}}\,J_f^{u(1)} -
  t^c_{i\bar{l}}\,J_f^c\,, \qquad
  \mathcal{B}_{j\bar{k}} = \frac{1}{M}\,\delta_{j\bar{k}}\,
  J^\gamma J_f^\gamma + 
  t^r_{k\bar{j}}\,W^{+(2),r}\Big|_{J^\gamma\psi^2}\,. \label{eq:appD_AB_SUM}
\end{equation}

\paragraph{\texorpdfstring{Step 3: Evaluation of the closed $SU(M)$ matrix traces.}{Step 3: Evaluation of the closed SU(M) matrix traces.}}
Inserting~\eqref{eq:appD_AB_SUM} into~\eqref{eq:appD_AB_fact} chains the matrix indices in cyclic
  order $(j\bar{i})(i\bar{l})(l\bar{k})(k\bar{j})$ into a single $SU(M)$ trace for each of the four
terms:
\begin{enumerate}
\item \emph{$J_f^{u(1)} J^\gamma J_f^\gamma$} term:
  there is no contribution
  due to the tracelessness of $SU(M)$.
  %proportional to $\frac{1}{M^2}\,\mathrm{Tr}(t^b
  %t^a - t^a t^b) = 0$, vanishing identically.
\item \emph{$J_f^{u(1)} W^{+(2),r}$} term:
  by using $\frac{1}{M}\,\mathrm{Tr}\bigl([t^b, t^a] t^r\bigr) =
  -\frac{i}{M} f^{abr}$ and writing  the spin-$1$ current $J_f^{u(1)}$
  as the spin-$1$ known current $K$ 
  via \eqref{eq:2.16}, this term provides
  $\frac{(k+M+N)}{kM}\,i f^{abc}\,K W^{+(2),c}$.
\item \emph{$J_f^c J^\gamma J_f^\gamma$} term:
  by using $-\frac{1}{M}\,\mathrm{Tr}\bigl([t^a, t^b] t^c\bigr) =\allowbreak -\frac{i}{M}
  f^{abc}$ and writing the quadratic fermionic terms
$J^\gamma J_f^\gamma$ in terms of stress energy tensor
  from \eqref{eq:2.16} (that is, $J^\gamma J_f^\gamma =-(k+M+N)\,T$ plus other terms), this
produces $\frac{(k+M+N)}{M}\,i f^{abc}\,T J_f^c$.
\item \emph{$J_f^c W^{+(2),r}$} term: by using the
property $\bigl(\mathrm{Tr}(t^b t^c t^a t^r)\bigr)^* =
\allowbreak
  \mathrm{Tr}(t^a t^c t^b t^r)$, so the real part of
  $-\,\mathrm{Tr}(t^b t^c t^a t^r -\allowbreak t^a t^c t^b t^r)$
  cancels automatically for arbitrary $M$,
  we are left with
  the purely imaginary combination $-\frac{i}{4}\bigl(d^{bce}f^{are} -\allowbreak
  d^{ace}f^{bre}\bigr) +\allowbreak \frac{i}{4}\bigl(d^{bre}f^{ace} -\allowbreak d^{are}f^{bce}\bigr)$ from $(2.19)$ of \cite{Ahn2011}.
\end{enumerate}
Consequently, for arbitrary $(k, N, M)$,
one obtains the following identity
\begin{align}
-\,\mathcal{O}^{ab}(w) &= \Biggl(\frac{(k+M+N)}{M}\,i f^{abc}\,T J_f^c
+ \frac{(k+M+N)}{kM}\,i f^{abc}\,K W^{+(2),c}
\nonumber\\
&\eqop{-} \frac{i}{4}\bigl(d^{bce}f^{are} - d^{ace}f^{bre}\bigr) J_f^c W^{+(2),r}
+ \frac{i}{4}\bigl(d^{bre}f^{ace} - d^{are}f^{bce}\bigr) J_f^c W^{+(2),r}\Biggr)\Bigg|_{J^\gamma\psi^4}\,.
\label{eq:appD_O610_macro}
\end{align}
On the right-hand side of (\ref{eq:appD_O610_macro}),
we should take the quartic fermionic terms.

%\paragraph{One-to-One Correspondence with the Factored Coefficients
%  in~(\ref{eq:sec5-rhat3p-explicit}).}
Among the $38$ composite structures of $\hat{R}^{+(3),ab}(w)$
in~\eqref{eq:sec5-rhat3p-explicit}, exactly seven carry a
non-zero $J^\gamma\psi^4$ projection,
and their coefficients in~\eqref{eq:sec5-rhat3p-explicit}
match~\eqref{eq:appD_O610_macro}
  (together with the Virasoro-primary shift~\eqref{eq:sec5-rhat3p-def}) term by term in  Table \ref{table6}.

{\small\setlength{\extrarowheight}{3.5pt}\renewcommand{\arraystretch}{1.22}
\begin{center}
\begin{tabular}{|>{\centering\arraybackslash}p{4.38cm}|>{\centering\arraybackslash}p{6.15cm}|>{\centering\arraybackslash}p{4.82cm}|}
\hline
\Tstrut\textbf{Composite in~\eqref{eq:sec5-rhat3p-explicit}} & \textbf{Coefficient
  in~\eqref{eq:sec5-rhat3p-explicit}} & \textbf{The terms 
  in~\eqref{eq:appD_O610_macro}} \\[4pt]
\hline\hline
$i f^{abc}\,T J_f^c$ & $\TDstrut\displaystyle \frac{(k+M+N)}{M} -
\frac{2k(k+2N)}{(c+2)}\BDstrut$ & The first term with the
contribution from~\eqref{eq:sec5-rhat3p-def}. \\[5pt]
\hline
$i f^{abc}\,K W^{+(2),c}$ & $\TDstrut\displaystyle \frac{(k+M+N)}{kM}\BDstrut$ & The second
  term  \\[5pt]
\hline
\Tstrut$i\bigl(d^{bce}f^{are} - d^{ace}f^{bre}\bigr)$\par$J_f^c W^{+(2),r}\Bstrut$ & $\TDstrut\displaystyle
  -\frac{1}{4}\BDstrut$ & The third term  \\[5pt]
\hline
\Tstrut$i\bigl(d^{bre}f^{ace} - d^{are}f^{bce}\bigr)$\par$J_f^c W^{+(2),r}\Bstrut$ & $\TDstrut\displaystyle
  \frac{1}{4}\BDstrut$ & The fourth term  \\[5pt]
\hline
\end{tabular}
\end{center}}
\tablecaption{Term-by-term comparison of the quartic-fermion
structures in $\hat{R}^{+(3),ab}(w)$.
\label{table6}} % Table 6

According to (\ref{eq:2.27}), the nonsinglet spin-$3$ current
can be obtained from the second and the first order poles of
the OPE $G^{-}(z) \, G^{+(\frac{5}{2}),a}(w)$.
Moreover, the nonsinglet spin-$\frac{5}{2}$ current
$G^{+(\frac{5}{2}),a}(w)$ can be written in terms of other currents
from (\ref{eq:sec5-coset-bridges}).
The only contribution to the quartic fermionic term
comes from the last term in the second equation of
(\ref{eq:sec5-coset-bridges}).
From the OPE $G^{-}(z) \, G^{+,a}(w)$ (\ref{eq:2.21}), the corresponding
term is given by the $W^{+(2),a}(w)$ in the first order pole.
After collecting the factors, the contribution from
the term $i f^{abc} \, W^{+(3),c}$ leads to the coefficient
of  $f^{abe}f^{cre}\,J_f^c W^{+(2),r}$
as follows:
\bea
%&&
%\frac{2k(k+M)(3k+2M)}{(k-2)(k+2)(2k+M)(3k+M+3N)(3k+2M+2N)\,a_1}
\frac{1}{2}
\, (-1)\, \frac{2(k^2-1)(2k+M+N)}{k(2k+M)(3k+M+3N)}
=
- \frac{(k^2-1)(2k+M+N)}{k(2k+M)(3k+M+3N)}.
\label{FIVE}
\eea

On the other hand, from the first equation of
(\ref{eq:sec5-coset-bridges}), the nonsinglet spin-$2$ current
$W^{-(2),r}$ can be written in terms of other currents.
The only contribution comes from the $W^{+(2),r}$.
Then
the coefficient
becomes
\bea
\frac{2(k^2-1)(2k+M+N)}{k(2k+M)(3k+M+3N)}.
\eea

Finally, the coefficient of $f^{abe} f^{cre}\, J_f^c \, W^{+(2),r}$
is given by (\ref{FIVE}).
Then the three contributions vanish.

We also have the following Table as before.

{\small\setlength{\extrarowheight}{3.2pt}\renewcommand{\arraystretch}{1.20}
  \begin{longtable}{|>{\centering\arraybackslash}p{9.15cm}|>
      {\centering\arraybackslash}p{6.25cm}|}
\hline
\textbf{The equations of Section~2}\TBstrut &
\textbf{The equations of Appendix~\ref{app:biadjoint_opes}}
\\[2pt]
\hline\hline
\endfirsthead
\hline
\textbf{The equations of Section~2}\TBstrut &
\textbf{The equations of Appendix~\ref{app:biadjoint_opes}}
\\[2pt]
\hline\hline
\endhead
\endfoot
\hline
\endlastfoot
\Tstrut the first-third of each of
\eqref{eq:2.21},\;
\eqref{eq:2.25},\; 
\eqref{eq:2.27}  & 
\eqref{eq:sec5-ope-K-rhat2}--\eqref{eq:appD_K_R3_rel} \\[3pt]
\hline
\Tstrut the 4th of each of \eqref{eq:2.21},\;
\eqref{eq:2.25},\;
\eqref{eq:2.27} & 
\eqref{eq:sec5-ope-Gp-rhat2} \\[3pt]
\hline
\Tstrut the 8th of \eqref{eq:2.21},\;
the 4th of \eqref{eq:2.25},\;
the 4th of \eqref{eq:2.27} & 
\eqref{eq:sec5-ope-Gm-rhat2} \\[3pt]
\hline
\Tstrut the 5th and the 9th of \eqref{eq:2.21},\;
the 5th of \eqref{eq:2.25},\;
the 5th of \eqref{eq:2.27}  & 
the 1st and the 2nd of
\eqref{eq:sec5-ope-same-charge} \\[3pt]
\hline
\Tstrut the 6th of \eqref{eq:2.21},\;
%\eqref{eq:2.24},\;
the 6th of \eqref{eq:2.25},
 \; the 6th of \eqref{eq:2.27}  
 & \eqref{eq:sec5-ope-Gp-r52m} \\[3pt]
\hline
\Tstrut the 10th of \eqref{eq:2.21},
\; the 6th of \eqref{eq:2.25},\;
the 7th of \eqref{eq:2.27}  & 
\eqref{eq:sec5-ope-Gm-r52p} \\[3pt]
\hline
\Tstrut the 7th of \eqref{eq:2.21},\;
the 7th of \eqref{eq:2.25},\;
the 8th of \eqref{eq:2.27}  &
\eqref{eq:sec5-ope-Gp-rhat3},\; \eqref{eq:sec5-ope-Gp-R3p} \\[3pt]
\hline
\Tstrut the 11th of \eqref{eq:2.21},\;
the 7th of \eqref{eq:2.25},\;
the 9th of \eqref{eq:2.27}  & 
\eqref{eq:sec5-ope-Gm-rhat3},\; \eqref{eq:sec5-ope-Gm-R3p} \\[3pt]
\hline
\Tstrut the 12th of \eqref{eq:2.21},\;
the 8th-10th of \eqref{eq:2.25},\;
the 10th-12th of
\eqref{eq:2.27}  &
\eqref{eq:sec5-ope-T-rhat2}--\eqref{eq:sec5-ope-T-rhat3} \\[3.5pt]
\end{longtable}}
\tablecaption{The relevant equations in Section~$2$
  and Appendix~D. } % Table 7

%%%%%%%%%%%%%%%%%%%%%%%%%%%%%%%%%%%%%%%%%%%%%%%%%%%%%%%%%%%%%%%%%%%
\subsection{The invariant tensors contracted with the nonsinglet
  currents with two indices}
\label{app:rank4_biadjoint}
%%%%%%%%%%%%%%%%%%%%%%%%%%%%%%%%%%%%%%%%%%%%%%%%%%%%%%%%%%%%%

The first four invariant tensors
of Table \ref{table8} are symmetric while
the last four are antisymmetric  under 
$a \leftrightarrow b$.
Note that $ i(d^{bce}f^{ade} - d^{ace}f^{bde})$ can be written in terms of
  the fifth and the sixth invariant tensors of Table \ref{table8}
  from the Jacobi identity $(A.10)$ of \cite{Ahn1111}
  (See also \cite{Azcarraga9706}).
 By using the equation $(A.11)$ of \cite{Ahn1111}, we
can check that   the combination of the
seventh and eighth invariant tensors of Table \ref{table8}
leads to the  linear combination of the
product of two deltas $(\delta_{ad} \delta_{bc}-
\delta_{ac} \delta_{bd})$ which is antisymmetric
under $a \leftrightarrow b$.
  
{\footnotesize\setlength{\extrarowheight}{4.4pt}\renewcommand{\arraystretch}{1.22}
\begin{longtable}{|>{\centering\arraybackslash}p{0.65cm}|>{\centering\arraybackslash}p{5.00cm}|>{\centering\arraybackslash}p{8.75cm}|}
  \hline
  \Tstrut\textbf{\#} &
  \Tstrut\textbf{Invariant tensors} & \textbf{The terms of currents with
    two indices} \\[3pt]
\hline\hline
\endfirsthead
\hline
\Tstrut\textbf{\#} &
\Tstrut\textbf{Invariant tensors} & \textbf{The terms of currents with
two indices} \\[3pt]
\hline\hline
\endhead
\hline
\endfoot 1 &
\Tstrut$d^{abe}d^{cde}$ &
\Tstrut The fifth term of $\bar{Q}_{\mathrm{bos}}^{(2),ab}(w)$ in
\eqref{eq:appF_Qbos_explicit} \\[5pt]
  \hline
  2 &
\Tstrut$d^{ace}d^{bde} + d^{ade}d^{bce}$ &
\Tstrut
The last term of $\bar{Q}_{\mathrm{bos}}^{(2),ab}(w)$ in
\eqref{eq:appF_Qbos_explicit} \\[5pt]
  \hline
  3 &
  \Tstrut$d^{abe}\,i f^{cde}$
%  \par
%      {\scriptsize(equiv.\ $i(d^{bce}f^{ade} + d^{ace}f^{bde})$)}
      &
  \Tstrut The second term of $R^{+(\frac{5}{2}),(ab)}(w)$ in
  \eqref{eq:sec5-r52p-sym} \\[5pt]
  \hline
  4 &
\Tstrut$f^{ace}f^{bde} + f^{bce}f^{ade}$ &
\Tstrut
The last  term of $R^{+(\frac{5}{2}),(ab)}(w)$ in
\eqref{eq:sec5-r52p-sym} \\[5pt]
\hline
  \hline
5 &
\Tstrut$i f^{abe}d^{cde}$ &
\Tstrut The fourth term of $R^{-(2),ab}(w)$ in
\eqref{eq:sec5-rhat2m-macro} \\[5pt]
  \hline
  6 &
  \Tstrut$i(d^{bde}f^{ace} - d^{ade}f^{bce})$
%  \par
%      {\scriptsize(paired with $i(d^{bce}f^{ade} - d^{ace}f^{bde})$)$^\s%tar$}
      &
  \Tstrut The fifth  term of
  $R^{-(2),ab}(w)$ in \eqref{eq:sec5-rhat2m-macro}
 \\[5pt]
  \hline
  7 &
  \Tstrut$f^{abe}f^{cde}$
  %\par
  %       {\scriptsize(Jacobi:
%           $f^{ace}f^{bde} - f^{ade}f^{bce}$)}
         &
  \Tstrut The sixth (last) term of
  $R^{-(2),ab}(w)$ in \eqref{eq:sec5-rhat2m-macro} \\[5pt]
  \hline
  8 &
\Tstrut$d^{ace}d^{bde} - d^{ade}d^{bce}$ &
\Tstrut The last term of $Q^{ab}(w)$ in
\eqref{eq:appF_Qbos_explicit} \\[5pt]
\end{longtable}}
\vspace{2pt}
\tablecaption{ The appearance of eight invariant tensors
  of the terms in the currents with two indices.
\label{table8}} % Table 8
%{\footnotesize\noindent
%  $^\star$Via the $f$-derivation identity
%$f^{abe}d^{cde} =\allowbreak -\frac{1}{2}(d^{bce}f^{ade} -\allowbreak
%  d^{ace}f^{bde}) -\allowbreak \frac{1}{2}(d^{bde}f^{ace} -\allowbreak
%d^{ade}f^{bce})$, the three $(a \leftrightarrow b)$-antisymmetric $\{df\%}$
%  combinations $\{i f^{abe}d^{cde},\allowbreak\, i(d^{bce}f^{ade} - d^{a%ce}f^{bde}),\allowbreak\,
%  i(d^{bde}f^{ace} - d^{ade}f^{bce})\}$ span a $2$-dimensional subspace.
%%%%%
  %  \par
%  \noindent $^{\star\star}$
%  Under $\mathrm{Tr}(t^a t^b) = \delta_{ab}$, the Macfarlane identity
%  $d^{ace}d^{bde} -\allowbreak d^{ade}d^{bce} =\allowbreak f^{abe}f^{cde%} -\allowbreak
%\frac{4}{M}(\delta_{ac}\delta_{bd} -\allowbreak
  %  \delta_{ad}\delta_{bc})$ relates $d^{ace}d^{bde} - d^{ade}d^{bce}$ and $f^{abe}f^{cde}$ to the
% 
%  disconnected antisymmetric contraction $J^a K^b - J^b K^a$.
%}

%%%%%%%%%%%%%%%%%%%%%%%%%%%%%%%%%%%%%%%%%%%%%%%%%%
%%%%%%%%%%%%%%%%%%%%%%%%%%%%%%%%%%%%%%%%%%%%%%%%%%%
% =========================================================================
% Appendix E: Summary Tables of Higher-Spin Primary and Quasi-Primary Operators
% =========================================================================
\section{\texorpdfstring{More on the OPEs in Section~$6$}{OPE G-,a(z) W-(3),0(w) and Summary Tables of Higher-Spin Operators in the Coset OPEs}}
\label{app:summary_tables}
%%%%%%%%%%%%%%%%%%%%%%%%%%%%%%%%%%%%%%%%%%%%%%%%%%%%%%%
%%%%%%%%%%%%%%%%%%%%%%%%%%%%%%%%%%%%%%%%%%%%%%%%%%%%%%%%

%%%%%%%%%%%%%%%%%%%%%%%%%%%%%%%%%%%%%%%%%%%%%%%%%%%%%  
\subsection{\texorpdfstring{Another example}{OPE G-,a(z) W-(3),0(w)}}
\label{sec:ope-gm-wm30}
%%%%%%%%%%%%%%%%%%%%%%%%%%%%%%%%%%%%%%%%%%%%%%%%%%%%%%%

We can compute, as in Section 6, 
\par\nobreak\vspace{3pt}%
{\small\spaceskip=0.38em\relax\xspaceskip=0.38em\relax\rightskip=0pt plus
10em\relax\emergencystretch=8em\relax\setlength{\lineskiplimit}{3pt}\setlength{\lineskip}{4pt}%
\settowidth{\eqhang}{$\displaystyle G^{-,a}(z)\,W^{-(3),0}(w)\;$}%
{\leftskip=\eqhang\relax%
\noindent\hspace*{-\eqhang}\makebox[\eqhang][r]{$G^{-,a}(z)\,W^{-(3),0}(w)\;$}$\displaystyle
=\;\frac{1}{(z-w)^{3}}\,c_{1}\,G^{-,a}(w)$
$\displaystyle +\;\frac{1}{(z-w)^{2}}\Bigl[c_{2}\,G^{-(\frac{5}{2}),a}(w)$
$\displaystyle +\;c_{3}\,V^{-(\frac{5}{2}),a}(w)$
$\displaystyle +\;c_{4}\,\hat{V}^{-(\frac{5}{2}),a}(w)$
$\displaystyle +\;c_{5}\,\partial G^{-,a}(w)$
$\displaystyle +\;c_{6}\,K G^{-,a}(w)$
$\displaystyle +\;c_{7}\,J^a G^{-}(w)$ $\displaystyle +\;c_{8}\,J_f^a G^{-}(w)\Bigr]$
$\displaystyle +\;\frac{1}{(z-w)}\Bigl[c_{9}\,G^{-(\frac{7}{2}),a}(w)$
$\displaystyle +\;c_{10}\,\hat{G}^{-(\frac{7}{2}),a}(w)$
$\displaystyle +\;c_{11}\,\partial G^{-(\frac{5}{2}),a}(w)$
$\displaystyle +\;c_{12}\,\partial V^{-(\frac{5}{2}),a}(w)$
$\displaystyle +\;c_{13}\,\partial \hat{V}^{-(\frac{5}{2}),a}(w)$
$\displaystyle +\;c_{14}\,\partial^{2} G^{-,a}(w)$
$\displaystyle +\;c_{15}\,W^{+(2),a} G^{-}(w)$
$\displaystyle +\;c_{16}\,J^a J^c G^{-,c}(w)$
$\displaystyle +\;c_{17}\,J^a J_f^c G^{-,c}(w)$
$\displaystyle +\;c_{18}\,J_f^a J^c G^{-,c}(w)$
$\displaystyle +\;c_{19}\,d^{abc}\,W^{+(2),b} G^{-,c}(w)$
$\displaystyle +\;c_{20}\,i f^{abc}\,W^{+(2),b} G^{-,c}(w)$
$\displaystyle +\;c_{21}\,K \partial G^{-,a}(w)$
$\displaystyle +\;c_{22}\,\partial K G^{-,a}(w)$
$\displaystyle +\;c_{23}\,\partial J^a G^{-}(w)$
$\displaystyle +\;c_{24}\,J^a \partial G^{-}(w)$
$\displaystyle +\;c_{25}\,\partial J_f^a G^{-}(w)$
$\displaystyle +\;c_{26}\,J_f^a \partial G^{-}(w)$
$\displaystyle +\;c_{27}\,d^{abc}\,\partial J^b G^{-,c}(w)$
$\displaystyle +\;c_{28}\,i f^{abc}\,\partial J^b G^{-,c}(w)$
$\displaystyle +\;c_{29}\,d^{abc}\,J^b \partial G^{-,c}(w)$
$\displaystyle +\;c_{30}\,d^{abc}\,\partial J_f^b G^{-,c}(w)$
$\displaystyle +\;c_{31}\,i f^{abc}\,\partial J_f^b G^{-,c}(w)$
$\displaystyle +\;c_{32}\,d^{abc}\,J_f^b \partial G^{-,c}(w)$
$\displaystyle +\;c_{33}\,(K J^a) G^{-}(w)$
$\displaystyle +\;c_{34}\,(J^c J^c) G^{-,a}(w)$
$\displaystyle +\;c_{35}\,(J^c J_f^c) G^{-,a}(w)$
$\displaystyle +\;c_{36}\,(J_f^c J_f^c) G^{-,a}(w)$
$\displaystyle +\;c_{37}\,d^{abe} d^{ecd}\,J^b J^c G^{-,d}(w)$
$\displaystyle +\;c_{38}\,d^{abe} d^{ecd}\,J^b J_f^c G^{-,d}(w)$
$\displaystyle +\;c_{39}\,d^{abe} d^{ecd}\,J_f^b J^c G^{-,d}(w)$
$\displaystyle +\;c_{40}\,i d^{abe} f^{ecd}\,J^b J^c G^{-,d}(w)$
$\displaystyle +\;c_{41}\,i d^{abe} f^{ecd}\,J^b J_f^c G^{-,d}(w)$
$\displaystyle +\;c_{42}\,i d^{abe} f^{ecd}\,J_f^b J^c G^{-,d}(w)$
$\displaystyle +\;c_{43}\,i f^{abe} d^{ecd}\,J^b J_f^c G^{-,d}(w)$
$\displaystyle +\;c_{44}\,f^{abe} f^{ecd}\,J^b J^c G^{-,d}(w)$
$\displaystyle +\;c_{45}\,f^{abe} f^{ecd}\,J^b J_f^c G^{-,d}(w)$
$\displaystyle +\;c_{46}\,T G^{-,a}(w)$
$\displaystyle +\;c_{47}\,T_B G^{-,a}(w)$
$\displaystyle +\;c_{48}\,K^a G^{-}(w)$
$\displaystyle +\;c_{49}\,R^{-(2),ac} G^{-,c}(w)$
$\displaystyle +\;c_{50}\,J^c R^{-(\frac{5}{2}),ac}(w)$
$\displaystyle +\;c_{51}\,K V^{-(\frac{5}{2}),a}(w)$
$\displaystyle +\;c_{52}\,d^{abc}\,J^b V^{-(\frac{5}{2}),c}(w)$
$\displaystyle +\;c_{53}\,i f^{abc}\,J^b V^{-(\frac{5}{2}),c}(w)$
$\displaystyle +\;c_{54}\,d^{abc}\,J_f^b V^{-(\frac{5}{2}),c}(w)$
$\displaystyle +\;c_{55}\,i f^{abc}\,J_f^b V^{-(\frac{5}{2}),c}(w)$
$\displaystyle +\;c_{56}\,d^{abc}\,K^b G^{-,c}(w)$
$\displaystyle +\;c_{57}\,i f^{abc}\,K^b G^{-,c}(w)$
$\displaystyle +\;c_{58}\,J^a G^{-(\frac{5}{2}),0}(w)$
$\displaystyle +\;c_{59}\,K \hat{V}^{-(\frac{5}{2}),a}(w)$
\mbox{$\displaystyle +\;c_{60}\,d^{abc}\,J^b \hat{V}^{-(\frac{5}{2}),c}(w)\Bigr] +
\cdots\,.$}\appendeqnum{eq:sec6-gm-wm30-ope}\par}\smallskip}

\par\medskip\noindent In the 't~Hooft-like large-$(N, k)$ limit~\eqref{eq:sec6-thooft-def}, the $60$ coupling constants 
in~\eqref{eq:sec6-gm-wm30-ope} behave at leading order
as
\par\nobreak\vspace{3pt}%
{\footnotesize\spaceskip=0.35em\relax\xspaceskip=0.35em\relax\rightskip=0pt plus
14em\relax\emergencystretch=10em\relax\setlength{\lineskiplimit}{2.2pt}\setlength{\lineskip}{3.6pt}\binoppenalty=10000\relpenalty=10000%
\noindent$\displaystyle c_{1} \rightarrow \frac{36b_1^{2}k^{7}(7\lambda - 19)(\lambda + 1)(\lambda +
2)}{5M^{2}\lambda^{7}}\,,$\allowbreak\hskip 1.15em plus 0.3em minus 0.2em\relax
$\displaystyle c_{2} \rightarrow -\frac{216b_1^{2}k^{4}(3\lambda -
1)}{5a_1M^{2}\lambda^{4}}\,,$\allowbreak\hskip 1.15em plus 0.3em minus 0.2em\relax
$\displaystyle c_{3} \rightarrow \frac{108b_1^{2}k^{6}(7\lambda - 19)(\lambda +
2)}{5M^{2}\lambda^{6}}\,,$\allowbreak\hskip 1.15em plus 0.3em minus 0.2em\relax
$\displaystyle c_{4} \rightarrow -\frac{864b_1^{2}k^{5}(2\lambda -
9)}{5a_1M^{2}\lambda^{5}}\,,$\allowbreak\hskip 1.15em plus 0.3em minus 0.2em\relax
$\displaystyle c_{5} \rightarrow \frac{96b_1^{2}k^{5}(\lambda - 2)(\lambda + 1)(\lambda +
2)}{5M^{2}\lambda^{6}(\lambda - 1)}\,,$\allowbreak\hskip 1.15em plus 0.3em minus 0.2em\relax
$\displaystyle c_{6} \rightarrow \frac{288b_1^{2}k^{6}(\lambda - 2)(\lambda + 1)(\lambda +
2)}{5M^{3}\lambda^{7}(\lambda - 1)}\,,$\allowbreak\hskip 1.15em plus 0.3em minus 0.2em\relax
$\displaystyle c_{7} \rightarrow \frac{288b_1^{2}k^{6}(\lambda - 2)(\lambda + 1)(\lambda +
2)}{5M^{3}\lambda^{7}}\,,$\allowbreak\hskip 1.15em plus 0.3em minus 0.2em\relax
$\displaystyle c_{8} \rightarrow \frac{288b_1^{2}k^{6}(\lambda - 2)(\lambda + 1)(\lambda +
2)}{5M^{3}\lambda^{6}(\lambda - 1)}\,,$\allowbreak\hskip 1.15em plus 0.3em minus 0.2em\relax
$\displaystyle c_{9} \rightarrow -\frac{72b_1^{2}k^{3}(\lambda + 2)}{a_1M^{3}\lambda^{3}(M - 2)(M +
2)(\lambda - 2)(5\lambda + 6)}\bigl(5M^{2}\lambda$ $\displaystyle -\mskip3mu 8M^{2}$
$\displaystyle +\mskip3mu 12\bigr)\,,$\allowbreak\hskip 1.15em plus 0.3em minus 0.2em\relax
$\displaystyle c_{10} \rightarrow -\frac{864b_1^{2}k^{5}(4\lambda + 7)}{a_1M^{2}\lambda^{5}(5\lambda +
6)}\,,$\allowbreak\hskip 1.15em plus 0.3em minus 0.2em\relax
$\displaystyle c_{11} \rightarrow -\frac{36b_1^{2}k^{4}}{5a_1M^{2}\lambda^{4}(5\lambda +
6)}\bigl(55\lambda^{2}$ $\displaystyle +\mskip3mu 76\lambda$
$\displaystyle +\mskip3mu 23\bigr)\,,$\allowbreak\hskip 1.15em plus 0.3em minus 0.2em\relax
$\displaystyle c_{12} \rightarrow \frac{270b_1^{2}k^{6}(\lambda - 1)(\lambda + 1)(\lambda +
2)}{M^{2}\lambda^{6}(5\lambda + 6)}\,,$\allowbreak\hskip 1.15em plus 0.3em minus 0.2em\relax
$\displaystyle c_{13} \rightarrow -\frac{72b_1^{2}k^{5}}{5a_1M^{2}\lambda^{5}(5\lambda +
6)}\bigl(60\lambda^{2}$ $\displaystyle -\mskip3mu 88\lambda$
$\displaystyle -\mskip3mu 159\bigr)\,,$\allowbreak\hskip 1.15em plus 0.3em minus 0.2em\relax
$\displaystyle c_{14} \rightarrow -\frac{105b_1^{2}k^{7}(\lambda - 1)(\lambda + 1)^{2}(\lambda +
2)}{M^{2}\lambda^{7}(5\lambda + 6)}\,,$\allowbreak\hskip 1.15em plus 0.3em minus 0.2em\relax
$\displaystyle c_{15} \rightarrow \frac{288b_1^{2}k^{5}(\lambda - 2)(\lambda + 1)(\lambda +
2)}{5M^{3}\lambda^{6}(\lambda - 1)}\,,$\allowbreak\hskip 1.15em plus 0.3em minus 0.2em\relax
$\displaystyle c_{16} \rightarrow \frac{90b_1^{2}k^{5}(\lambda - 1)(2\lambda - 1)(\lambda + 1)^{2}(\lambda +
2)}{M\lambda^{7}(M - 2)(M + 2)(5\lambda + 6)}\,,$\allowbreak\hskip 1.15em plus 0.3em minus 0.2em\relax
$\displaystyle c_{17} \rightarrow -\frac{360b_1^{2}k^{6}(\lambda - 1)(\lambda + 1)^{2}(\lambda +
2)}{M^{2}\lambda^{6}(M - 2)(M + 2)(5\lambda + 6)}\,,$\allowbreak\hskip 1.15em plus 0.3em minus 0.2em\relax
$\displaystyle c_{18} \rightarrow \frac{360b_1^{2}k^{6}(\lambda - 1)(\lambda + 1)^{2}(\lambda +
2)}{M^{2}\lambda^{6}(M - 2)(M + 2)(5\lambda + 6)}\,,$\allowbreak\hskip 1.15em plus 0.3em minus 0.2em\relax
$\displaystyle c_{19} \rightarrow -\frac{180b_1^{2}k^{6}(\lambda - 1)(\lambda + 1)^{2}(\lambda +
2)}{M\lambda^{6}(M - 2)(M + 2)(5\lambda + 6)}\,,$\allowbreak\hskip 1.15em plus 0.3em minus 0.2em\relax
$\displaystyle c_{20} \rightarrow -\frac{120b_1^{2}k^{6}(\lambda - 1)(\lambda + 1)^{3}(\lambda +
2)}{M\lambda^{6}(M - 2)(M + 2)(5\lambda + 6)}\,,$\allowbreak\hskip 1.15em plus 0.3em minus 0.2em\relax
$\displaystyle c_{21} \rightarrow -\frac{24b_1^{2}k^{6}(\lambda + 1)(\lambda + 2)}{5M^{3}\lambda^{7}(M -
2)(M + 2)(\lambda - 1)(5\lambda + 6)}\bigl(25M^{2}\lambda^{3}$ $\displaystyle -\mskip3mu 45M^{2}\lambda^{2}$
$\displaystyle +\mskip3mu 80\lambda^{2}$ $\displaystyle -\mskip3mu 9M^{2}\lambda$
$\displaystyle -\mskip3mu 64\lambda$ $\displaystyle +\mskip3mu 73M^{2}$
$\displaystyle -\mskip3mu 192\bigr)\,,$\allowbreak\hskip 1.15em plus 0.3em minus 0.2em\relax
$\displaystyle c_{22} \rightarrow -\frac{360b_1^{2}k^{6}(\lambda - 1)(\lambda + 1)^{2}(\lambda +
2)}{M\lambda^{7}(M - 2)(M + 2)(5\lambda + 6)}\,,$\allowbreak\hskip 1.15em plus 0.3em minus 0.2em\relax
$\displaystyle c_{23} \rightarrow -\frac{36b_1^{2}k^{6}(\lambda + 1)(\lambda + 2)}{5M^{3}\lambda^{7}(M -
2)(M + 2)(5\lambda + 6)}\bigl(25M^{2}\lambda^{3}$ $\displaystyle -\mskip3mu 20M^{2}\lambda^{2}$
$\displaystyle +\mskip3mu 80\lambda^{2}$ $\displaystyle -\mskip3mu 9M^{2}\lambda$
$\displaystyle -\mskip3mu 64\lambda$ $\displaystyle +\mskip3mu 48M^{2}$
$\displaystyle -\mskip3mu 192\bigr)\,,$\allowbreak\hskip 1.15em plus 0.3em minus 0.2em\relax
$\displaystyle c_{24} \rightarrow -\frac{6b_1^{2}k^{5}(\lambda + 1)(\lambda + 2)}{5M^{2}\lambda^{7}(5\lambda
+ 6)}\bigl(105\lambda^{3}$ $\displaystyle +\mskip3mu 421\lambda^{2}$ $\displaystyle -\mskip3mu 425\lambda$
$\displaystyle -\mskip3mu 849\bigr)\,,$\allowbreak\hskip 1.15em plus 0.3em minus 0.2em\relax
$\displaystyle c_{25} \rightarrow -\frac{36b_1^{2}k^{6}(\lambda + 1)(\lambda + 2)}{5M^{3}\lambda^{6}(M -
2)(M + 2)(\lambda - 1)(5\lambda + 6)}\bigl(25M^{2}\lambda^{3}$ $\displaystyle -\mskip3mu 45M^{2}\lambda^{2}$
$\displaystyle +\mskip3mu 80\lambda^{2}$ $\displaystyle -\mskip3mu 9M^{2}\lambda$
$\displaystyle -\mskip3mu 64\lambda$ $\displaystyle +\mskip3mu 73M^{2}$
$\displaystyle -\mskip3mu 192\bigr)\,,$\allowbreak\hskip 1.15em plus 0.3em minus 0.2em\relax
$\displaystyle c_{26} \rightarrow -\frac{18b_1^{2}k^{5}(\lambda + 1)(\lambda +
2)}{5M^{2}\lambda^{6}(5\lambda + 6)}\bigl(35\lambda^{2}$ $\displaystyle +\mskip3mu 162\lambda$
$\displaystyle +\mskip3mu 111\bigr)\,,$\allowbreak\hskip 1.15em plus 0.3em minus 0.2em\relax
$\displaystyle c_{27} \rightarrow -\frac{90b_1^{2}k^{7}(\lambda - 1)^{2}(\lambda + 1)^{2}(\lambda +
2)}{M\lambda^{7}(M - 2)(M + 2)(5\lambda + 6)}\,,$\allowbreak\hskip 1.15em plus 0.3em minus 0.2em\relax
$\displaystyle c_{28} \rightarrow \frac{6b_1^{2}k^{6}(\lambda + 1)(\lambda + 2)}{5M^{2}\lambda^{7}(M - 2)(M
+ 2)(5\lambda + 6)}\bigl(55M^{2}\lambda^{3}$ $\displaystyle -\mskip3mu 70\lambda^{3}$
$\displaystyle +\mskip3mu 16M^{2}\lambda^{2}$ $\displaystyle -\mskip3mu 364\lambda^{2}$
$\displaystyle +\mskip3mu 121M^{2}\lambda$ $\displaystyle -\mskip3mu 634\lambda$
$\displaystyle +\mskip3mu 204M^{2}$ $\displaystyle -\mskip3mu 516\bigr)\,,$\allowbreak\hskip 1.15em plus
0.3em minus 0.2em\relax $\displaystyle c_{29} \rightarrow \frac{60b_1^{2}k^{7}(\lambda - 1)^{2}(\lambda +
1)^{2}(\lambda + 2)}{M\lambda^{7}(M - 2)(M + 2)(5\lambda + 6)}\,,$\allowbreak\hskip 1.15em plus 0.3em minus
0.2em\relax $\displaystyle c_{30} \rightarrow -\frac{90b_1^{2}k^{7}(\lambda - 1)(\lambda + 1)^{2}(\lambda +
2)}{M\lambda^{6}(M - 2)(M + 2)(5\lambda + 6)}\,,$\allowbreak\hskip 1.15em plus 0.3em minus 0.2em\relax
$\displaystyle c_{31} \rightarrow -\frac{6b_1^{2}k^{6}(\lambda + 1)(\lambda + 2)}{5M^{2}\lambda^{6}(M - 2)(M
+ 2)(5\lambda + 6)}\bigl(20M^{2}\lambda^{2}$ $\displaystyle +\mskip3mu 70\lambda^{2}$
$\displaystyle -\mskip3mu 151M^{2}\lambda$ $\displaystyle +\mskip3mu 604\lambda$
$\displaystyle -\mskip3mu 188M^{2}$ $\displaystyle +\mskip3mu 602\bigr)\,,$\allowbreak\hskip 1.15em plus
0.3em minus 0.2em\relax $\displaystyle c_{32} \rightarrow \frac{60b_1^{2}k^{7}(\lambda - 1)(\lambda +
1)^{2}(\lambda + 2)}{M\lambda^{6}(M - 2)(M + 2)(5\lambda + 6)}\,,$\allowbreak\hskip 1.15em plus 0.3em minus
0.2em\relax $\displaystyle c_{33} \rightarrow \frac{720b_1^{2}k^{5}(\lambda - 1)(\lambda + 1)^{2}(\lambda +
2)}{M^{2}\lambda^{7}(M - 2)(M + 2)(5\lambda + 6)}\,,$\allowbreak\hskip 1.15em plus 0.3em minus 0.2em\relax
$\displaystyle c_{34} \rightarrow -\frac{18b_1^{2}k^{5}(\lambda + 2)}{5M^{3}\lambda^{7}(M - 2)(M +
2)(\lambda - 1)(5\lambda + 6)}$ $\displaystyle \times\mskip2mu\bigl(50M^{2}\lambda^{5}$
$\displaystyle -\mskip3mu 25M^{2}\lambda^{4}$ $\displaystyle -\mskip3mu 100M^{2}\lambda^{3}$
$\displaystyle +\mskip3mu \,130M^{2}\lambda^{2}$ $\displaystyle -\mskip3mu 320\lambda^{2}$
$\displaystyle -\mskip3mu 14M^{2}\lambda$ $\displaystyle +\mskip3mu 256\lambda$
$\displaystyle -\mskip3mu 217M^{2}$ $\displaystyle +\mskip3mu 768\bigr)\,,$\allowbreak\hskip 1.15em plus
0.3em minus 0.2em\relax $\displaystyle c_{35} \rightarrow -\frac{180b_1^{2}k^{5}(\lambda - 1)(\lambda +
1)^{2}(\lambda + 2)}{M\lambda^{6}(M - 2)(M + 2)(5\lambda + 6)}\,,$\allowbreak\hskip 1.15em plus 0.3em minus
0.2em\relax $\displaystyle c_{36} \rightarrow \frac{9b_1^{2}k^{4}(\lambda + 1)(\lambda +
2)}{5M^{2}\lambda^{6}(5\lambda + 6)}\bigl(185\lambda^{2}$ $\displaystyle +\mskip3mu 282\lambda$
$\displaystyle +\mskip3mu 61\bigr)\,,$\allowbreak\hskip 1.15em plus 0.3em minus 0.2em\relax
$\displaystyle c_{37} \rightarrow \frac{45b_1^{2}k^{5}(\lambda - 1)^{2}(\lambda + 1)^{2}(\lambda +
2)}{\lambda^{7}(M - 2)(M + 2)(5\lambda + 6)}\,,$\allowbreak\hskip 1.15em plus 0.3em minus 0.2em\relax
$\displaystyle c_{38} \rightarrow -\frac{90b_1^{2}k^{6}(\lambda - 1)(\lambda + 1)^{2}(\lambda +
2)}{M\lambda^{6}(M - 2)(M + 2)(5\lambda + 6)}\,,$\allowbreak\hskip 1.15em plus 0.3em minus 0.2em\relax
$\displaystyle c_{39} \rightarrow \frac{90b_1^{2}k^{6}(\lambda - 1)(\lambda + 1)^{2}(\lambda +
2)}{M\lambda^{6}(M - 2)(M + 2)(5\lambda + 6)}\,,$\allowbreak\hskip 1.15em plus 0.3em minus 0.2em\relax
$\displaystyle c_{40} \rightarrow \frac{45b_1^{2}k^{6}(4\lambda - 3)(\lambda - 1)(\lambda + 1)^{2}(\lambda +
2)}{M\lambda^{7}(M - 2)(M + 2)(5\lambda + 6)}\,,$\allowbreak\hskip 1.15em plus 0.3em minus 0.2em\relax
$\displaystyle c_{41} \rightarrow -\frac{45b_1^{2}k^{5}(\lambda - 1)(\lambda + 1)^{2}(\lambda +
2)}{\lambda^{6}(M - 2)(M + 2)(5\lambda + 6)}\,,$\allowbreak\hskip 1.15em plus 0.3em minus 0.2em\relax
$\displaystyle c_{42} \rightarrow \frac{270b_1^{2}k^{6}(\lambda - 1)(\lambda + 1)^{2}(\lambda +
2)}{M\lambda^{6}(M - 2)(M + 2)(5\lambda + 6)}\,,$\allowbreak\hskip 1.15em plus 0.3em minus 0.2em\relax
$\displaystyle c_{43} \rightarrow -\frac{90b_1^{2}k^{6}(\lambda - 1)(\lambda + 1)^{2}(\lambda +
2)}{M\lambda^{6}(M - 2)(M + 2)(5\lambda + 6)}\,,$\allowbreak\hskip 1.15em plus 0.3em minus 0.2em\relax
$\displaystyle c_{44} \rightarrow -\frac{9b_1^{2}k^{5}(\lambda + 1)(\lambda + 2)}{10M^{2}\lambda^{7}(M -
2)(M + 2)(5\lambda + 6)}\bigl(170M^{2}\lambda^{3}$ $\displaystyle -\mskip3mu 480\lambda^{3}$
$\displaystyle +\mskip3mu 99M^{2}\lambda^{2}$ $\displaystyle -\mskip3mu 496\lambda^{2}$
$\displaystyle -\mskip3mu 518M^{2}\lambda$ $\displaystyle +\mskip3mu 1872\lambda$
$\displaystyle -\mskip3mu 455M^{2}$ $\displaystyle +\mskip3mu 1920\bigr)\,,$\allowbreak\hskip 1.15em plus
0.3em minus 0.2em\relax $\displaystyle c_{45} \rightarrow -\frac{9b_1^{2}k^{5}(\lambda + 1)(\lambda +
2)}{5M^{2}\lambda^{6}(M - 2)(M + 2)(5\lambda + 6)}\bigl(85M^{2}\lambda^{2}$
$\displaystyle -\mskip3mu 240\lambda^{2}$ $\displaystyle +\mskip3mu 62M^{2}\lambda$
$\displaystyle -\mskip3mu 248\lambda$ $\displaystyle -\mskip3mu 59M^{2}$
$\displaystyle +\mskip3mu 136\bigr)\,,$\allowbreak\hskip 1.15em plus 0.3em minus 0.2em\relax
$\displaystyle c_{46} \rightarrow -\frac{18b_1^{2}k^{5}(\lambda + 1)(\lambda +
2)}{5M^{2}\lambda^{7}(5\lambda + 6)}\bigl(185\lambda^{2}$ $\displaystyle +\mskip3mu 282\lambda$
$\displaystyle +\mskip3mu 61\bigr)\,,$\allowbreak\hskip 1.15em plus 0.3em minus 0.2em\relax
$\displaystyle c_{47} \rightarrow \frac{576b_1^{2}k^{6}(\lambda - 2)(\lambda + 2)}{5M^{3}\lambda^{7}(\lambda
- 1)}\,,$\allowbreak\hskip 1.15em plus 0.3em minus 0.2em\relax
$\displaystyle c_{48} \rightarrow \frac{36b_1^{2}k^{4}(\lambda + 2)(7\lambda +
12)}{M^{2}\lambda^{6}}\,,$\allowbreak\hskip 1.15em plus 0.3em minus 0.2em\relax
$\displaystyle c_{49} \rightarrow \frac{180b_1^{2}k^{5}(\lambda - 1)(\lambda + 1)^{2}(\lambda +
2)}{M\lambda^{5}(M - 2)(M + 2)(5\lambda + 6)}\,,$\allowbreak\hskip 1.15em plus 0.3em minus 0.2em\relax
$\displaystyle c_{50} \rightarrow \frac{18b_1^{2}k^{4}(\lambda + 1)(\lambda + 2)}{5M\lambda^{6}(5\lambda +
6)}\bigl(35\lambda^{2}$ $\displaystyle +\mskip3mu 62\lambda$
$\displaystyle -\mskip3mu 9\bigr)\,,$\allowbreak\hskip 1.15em plus 0.3em minus 0.2em\relax
$\displaystyle c_{51} \rightarrow -\frac{1080b_1^{2}k^{6}(\lambda - 1)(\lambda + 1)(\lambda +
2)}{M^{2}\lambda^{6}(M - 2)(M + 2)(5\lambda + 6)}\,,$\allowbreak\hskip 1.15em plus 0.3em minus 0.2em\relax
$\displaystyle c_{52} \rightarrow -\frac{45b_1^{2}k^{6}(4\lambda - 7)(\lambda - 1)(\lambda + 1)(\lambda +
2)}{M\lambda^{6}(M - 2)(M + 2)(5\lambda + 6)}\,,$\allowbreak\hskip 1.15em plus 0.3em minus 0.2em\relax
$\displaystyle c_{53} \rightarrow \frac{18b_1^{2}k^{5}(\lambda + 2)}{5M^{2}\lambda^{6}(5\lambda +
6)}\bigl(55\lambda^{3}$ $\displaystyle +\mskip3mu 46\lambda^{2}$ $\displaystyle -\mskip3mu 131\lambda$
$\displaystyle -\mskip3mu 102\bigr)\,,$\allowbreak\hskip 1.15em plus 0.3em minus 0.2em\relax
$\displaystyle c_{54} \rightarrow -\frac{180b_1^{2}k^{6}(\lambda - 1)(\lambda + 1)(\lambda +
2)}{M\lambda^{5}(M - 2)(M + 2)(5\lambda + 6)}\,,$\allowbreak\hskip 1.15em plus 0.3em minus 0.2em\relax
$\displaystyle c_{55} \rightarrow \frac{18b_1^{2}k^{5}(\lambda + 2)}{5M^{2}\lambda^{5}(5\lambda +
6)}\bigl(55\lambda^{2}$ $\displaystyle +\mskip3mu 91\lambda$
$\displaystyle +\mskip3mu 8\bigr)\,,$\allowbreak\hskip 1.15em plus 0.3em minus 0.2em\relax
$\displaystyle c_{56} \rightarrow \frac{180b_1^{2}k^{6}(\lambda - 1)(\lambda + 1)(\lambda +
2)}{M\lambda^{6}(M - 2)(M + 2)(5\lambda + 6)}\,,$\allowbreak\hskip 1.15em plus 0.3em minus 0.2em\relax
$\displaystyle c_{57} \rightarrow -\frac{180b_1^{2}k^{6}(\lambda - 1)(\lambda + 1)^{2}(\lambda +
2)}{M\lambda^{6}(M - 2)(M + 2)(5\lambda + 6)}\,,$\allowbreak\hskip 1.15em plus 0.3em minus 0.2em\relax
$\displaystyle c_{58} \rightarrow \frac{96b_1k^{2}(2\lambda + 3)}{M\lambda^{4}}\,,$\allowbreak\hskip 1.15em
plus 0.3em minus 0.2em\relax
$\displaystyle c_{59} \rightarrow \frac{4320b_1^{2}k^{5}(\lambda - 1)(\lambda + 1)}{a_1M^{2}\lambda^{5}(M -
2)(M + 2)(5\lambda + 6)}\,,$\allowbreak\hskip 1.15em plus 0.3em minus 0.2em\relax
$\displaystyle c_{60} \rightarrow -\frac{540b_1^{2}k^{5}(\lambda - 1)(\lambda + 1)}{a_1M\lambda^{5}(M - 2)(M
+ 2)(5\lambda + 6)}\,.$\appendeqnum{eq:sec6-gm-wm30-thooft}\par\vspace{2pt}
}\smallskip

\bigskip
In the remaining subsections, we summarize the appearances of
the higher-spin currents across all $128$
OPEs (\texttt{\#1}--\texttt{\#128}). In particular,
all $48$ spin-$4$ singular poles ($44$ first-order poles
with $h_L + h_R = 5$ and $4$ second-order poles
with $h_L + h_R = 6$) close completely on the lower-spin
($h \le \frac{7}{2}$) currents of Sections~2--5,
their derivatives, and normal-ordered composites,
together with the singlet spin-$4$
currents $W^{(4)}(w),\, W^{+(4),0}(w)$ (appearing
nontrivially in $7$ poles in Subsection~\ref{app:sum_singlet_4})
and the nonsinglet spin-$4$ current
$ \hat{W}^{+(4),a}(w)$
supplemented solely by the bosonic adjoint spin-$4$ primary
$P_{(4)}^a(w)$\footnote{This can be written in terms of
$\tilde{R}^a$ appearing in \cite{AhnKang2505} plus other known terms.}.
%and the traceless two-index spin-$4$ Virasoro
%quasiprimaries $R^{+(4),ab}(w),\, R^{-(4),ab}(w)$
%($\delta_{ab} R^{\pm(4),ab} = 0$, appearing nontrivially
%in $20$ poles in Subsection~\ref{app:sum_nonsinglet_4}).
%Following the highest ($+$) and lowest ($-$) component sign
%conventions of~\cite{Ahn2107}, $R^{+(4),ab}(w)$ denotes the
%Virasoro quasiprimary traceless projection of
%$\left.W^{+(2),a}(z)\,W^{+(3),b}(w)\right|_{\text{pole-1}}$
%(\texttt{\#62}), whereas $R^{-(4),ab}(w)$ denotes the
%traceless open two-index Virasoro quasiprimary in
%$\left.J_f^a(z)\,\hat{W}^{+(4),b}(w)\right|_{\text{pole-1}}$
%(\texttt{\#16}) and $\left.J^a(z)\,
%\hat{W}^{+(4),b}(w)\right|_{\text{pole-1}}$ (\texttt{\#103}).

 \subsection{\texorpdfstring{The appearance of the singlet spin-$4$ current }{Singlet Spin-4 Sector (7 OPEs, 7 Poles, 7 Operator Structures)}}
\label{app:sum_singlet_4}

In the
Table below, we summarize all $7$ spin-$4$ singular poles in \texttt{\#1}--\texttt{\#128} where the singlet spin-$4$ currents $W^{(4)}(w)$ and $W^{+(4),0}(w)$ appear nontrivially.

{\footnotesize\setlength{\extrarowheight}{3.4pt}\renewcommand{\arraystretch}{1.20}
\begin{longtable}{|>{\centering\arraybackslash}p{4.15cm}|>{\centering\arraybackslash}p{2.05cm}|>{\centering\arraybackslash}p{8.75cm}|}
\hline
\textbf{The LHS of OPE }\TBstrut & \textbf{The order of pole} & \textbf{The current} \\[2pt]
\hline\hline
\endfirsthead
\hline
\textbf{The LHS of OPE }\TBstrut & \textbf{The order of pole} & \textbf{The current} \\[2pt]
\hline\hline
\endhead
\hline
\endfoot
$G^{+,a}(z)\,G^{-(\frac{7}{2}),b}(w)$ & pole-1 & \mbox{$\delta_{ab}\,W^{+(4),0}(w)$} \\
$G^{-,a}(z)\,G^{+(\frac{7}{2}),b}(w)$ & pole-1 & \mbox{$\delta_{ab}\,W^{+(4),0}(w)$} \\
$G^{+(\frac{5}{2}),0}(z)\,G^{-(\frac{5}{2}),0}(w)$ & pole-1 & \mbox{$W^{+(4),0}(w)$} \\
$G^{+(\frac{5}{2}),a}(z)\,G^{-(\frac{5}{2}),b}(w)$ & pole-1 & \mbox{$\delta_{ab}\,W^{+(4),0}(w)$} \\
$P^{a}(z)\,P^{b}(w)$ & pole-2 & \mbox{$\delta_{ab}\,W^{(4)}(w)$} \\
$W^{+(3),0}(z)\,W^{+(3),0}(w)$ & pole-2 & \mbox{$W^{+(4),0}(w)$} \\
$W^{+(3),a}(z)\,W^{+(3),b}(w)$ & pole-2 & \mbox{$\delta_{ab}\,W^{+(4),0}(w)$} \\
\end{longtable}}
\tablecaption{The appearance of the singlet spin-$4$ currents $W^{(4)}$ and $W^{+(4),0}$.} % Table 9

%%%%%%%%%%%%%%%%%%%%%%%%%%%%%%%%%%%%%%%%%%%%%%%%%%%%%%%
\subsection{\texorpdfstring{The appearance of the nonsinglet spin-$4$ current}{Nonsinglet Spin-4 Sector (20 OPEs, 20 Poles, 30 Operator Structures)}}
\label{app:sum_nonsinglet_4}

In the
Table below, we summarize all $20$ spin-$4$ singular poles in \texttt{\#1}--\texttt{\#128} where the nonsinglet spin-$4$ currents
$P_{(4)}^a(w)$ and $\hat{W}^{+(4),a}(w)$ appear nontrivially.

{\footnotesize\setlength{\extrarowheight}{3.4pt}\renewcommand{\arraystretch}{1.20}
\begin{longtable}{|>{\centering\arraybackslash}p{4.15cm}|>{\centering\arraybackslash}p{2.05cm}|>{\centering\arraybackslash}p{8.75cm}|}
\hline
\textbf{The LHS of OPE }\TBstrut & \textbf{The order of pole} &
\textbf{The current} \\[2pt]
\hline\hline
\endfirsthead
\hline
\textbf{The LHS of OPE }\TBstrut & \textbf{The order of pole} & \textbf{The current} \\[2pt]
\hline\hline
\endhead
\hline
\endfoot
$J_f^a(z)\,\hat{W}^{+(4),b}(w)$ & pole-1 &
\mbox{$i f^{abc}\,P_{(4)}^c(w)$},\; \mbox{$i f^{abc}\,\hat{W}^{+(4),c}(w)$} \\
\hline
$G^{+,a}(z)\,G^{-(\frac{7}{2}),0}(w)$ & pole-1 &
\mbox{$\hat{W}^{+(4),a}(w)$} \\
\hline
$G^{+,a}(z)\,G^{-(\frac{7}{2}),b}(w)$ & pole-1 & \mbox{$i f^{abc}\,P_{(4)}^c(w)$},\; \mbox{$d^{abc}\,\hat{W}^{+(4),c}(w)$},\; \mbox{$i f^{abc}\,\hat{W}^{+(4),c}(w)$} \\
\hline
$G^{-,a}(z)\,G^{+(\frac{7}{2}),0}(w)$ & pole-1 &  \mbox{$\hat{W}^{+(4),a}(w)$} \\
\hline
$G^{-,a}(z)\,G^{+(\frac{7}{2}),b}(w)$ & pole-1 & \mbox{$i f^{abc}\,P_{(4)}^c(w)$},\; \mbox{$d^{abc}\,\hat{W}^{+(4),c}(w)$},\; \mbox{$i f^{abc}\,\hat{W}^{+(4),c}(w)$}
\\
\hline
$W^{+(2),a}(z)\,W^{+(3),b}(w)$ & pole-1 &  \mbox{$i f^{abc}\,\hat{W}^{+(4),c}(w)$} \\
\hline
$W^{+(2),a}(z)\,W^{-(3),b}(w)$ & pole-1 &  \mbox{$i f^{abc}\,P_{(4)}^c(w)$},\; \mbox{$i f^{abc}\,\hat{W}^{+(4),c}(w)$} \\
\hline
$W^{-(2),a}(z)\,W^{+(3),b}(w)$ & pole-1 &  \mbox{$i f^{abc}\,P_{(4)}^c(w)$},\; \mbox{$i f^{abc}\,\hat{W}^{+(4),c}(w)$} \\
\hline
$W^{-(2),a}(z)\,W^{-(3),b}(w)$ & pole-1 & \mbox{$i f^{abc}\,P_{(4)}^c(w)$},\; \mbox{$i f^{abc}\,\hat{W}^{+(4),c}(w)$} \\
\hline
$G^{+(\frac{5}{2}),0}(z)\,G^{-(\frac{5}{2}),a}(w)$ & pole-1 &  \mbox{$\hat{W}^{+(4),a}(w)$} \\
\hline
$G^{-(\frac{5}{2}),0}(z)\,G^{+(\frac{5}{2}),a}(w)$ & pole-1 &  \mbox{$\hat{W}^{+(4),a}(w)$} \\
\hline
$G^{+(\frac{5}{2}),a}(z)\,G^{-(\frac{5}{2}),b}(w)$ & pole-1 &  \mbox{$i f^{abc}\,P_{(4)}^c(w)$},\; \mbox{$d^{abc}\,\hat{W}^{+(4),c}(w)$},\; \mbox{$i f^{abc}\,\hat{W}^{+(4),c}(w)$} \\
\hline
$J^{a}(z)\,\hat{W}^{+(4),b}(w)$ & pole-1 & \mbox{$i f^{abc}\,P_{(4)}^c(w)$} \\
\hline
$K^{a}(z)\,W^{+(3),b}(w)$ & pole-1 &  \mbox{$i f^{abc}\,P_{(4)}^c(w)$} \\
\hline
$K^{a}(z)\,W^{-(3),b}(w)$ & pole-1 &  \mbox{$i f^{abc}\,P_{(4)}^c(w)$} \\
\hline
$W^{+(2),a}(z)\,P^{b}(w)$ & pole-1 & \mbox{$i f^{abc}\,P_{(4)}^c(w)$} \\
\hline
$W^{-(2),a}(z)\,P^{b}(w)$ & pole-1 & \mbox{$i f^{abc}\,P_{(4)}^c(w)$} \\
\hline
$P^{a}(z)\,P^{b}(w)$ & pole-2 &  \mbox{$d^{abc}\,P_{(4)}^c(w)$} \\
\hline
$W^{+(3),a}(z)\,W^{+(3),0}(w)$ & pole-2 & \mbox{$\hat{W}^{+(4),a}(w)$} \\
\hline
$W^{+(3),a}(z)\,W^{+(3),b}(w)$ & pole-2 & \mbox{$d^{abc}\,\hat{W}^{+(4),c}(w)$} \\
\end{longtable}}
\tablecaption{The appearance of the nonsinglet spin-$4$ currents
  $P_{(4)}^a$ and $\hat{W}^{+(4),a}$.}
% Table 10

%%%%%%%%%%%%%%%%%%%%%%%%%%%%%%%%%%%%%%%%%%%%%%%%%%%%
\subsection{\texorpdfstring{The appearance of the singlet
    spin-$\protect\frac{7}{2}$ current }{Singlet Spin-7/2 Sector (16 OPEs, 16 Poles, 22 Operator Structures)}}
\label{app:sum_singlet_72}
%%%%%%%%%%%%%%%%%%%%%%%%%%%%%%%%%%%%%%%%%%%%%%%%%%%%%
{\footnotesize\setlength{\extrarowheight}{2.8pt}\renewcommand{\arraystretch}{1.16}
\begin{longtable}{|>{\centering\arraybackslash}p{4.15cm}|>{\centering\arraybackslash}p{2.05cm}|>{\centering\arraybackslash}p{8.75cm}|}
\hline
\textbf{The LHS of OPE }\TBstrut & \textbf{The order of pole} &
\textbf{The current} \\[2pt]
\hline\hline
\endfirsthead
\hline
\textbf{The LHS of OPE }\TBstrut & \textbf{The order of pole} &
\textbf{The current} \\[2pt]
\hline\hline
\endhead
\hline
\endfoot
$J_f^a(z)\,G^{+(\frac{7}{2}),b}(w)$ & pole-1 & \mbox{$\delta_{ab}\,G^{+(\frac{7}{2}),0}(w)$},\;
  \mbox{$\delta_{ab}\,\hat{G}^{+(\frac{7}{2}),0}(w)$} \\
$J_f^a(z)\,G^{-(\frac{7}{2}),b}(w)$ & pole-1 & \mbox{$\delta_{ab}\,G^{-(\frac{7}{2}),0}(w)$},\;
  \mbox{$\delta_{ab}\,\hat{G}^{-(\frac{7}{2}),0}(w)$} \\
$G^{+,a}(z)\,W^{-(3),b}(w)$ & pole-1 & \mbox{$\delta_{ab}\,G^{+(\frac{7}{2}),0}(w)$},\;
  \mbox{$\delta_{ab}\,\hat{G}^{+(\frac{7}{2}),0}(w)$} \\
$G^{-,a}(z)\,W^{-(3),b}(w)$ & pole-1 & \mbox{$\delta_{ab}\,G^{-(\frac{7}{2}),0}(w)$},\;
  \mbox{$\delta_{ab}\,\hat{G}^{-(\frac{7}{2}),0}(w)$} \\
$W^{-(2),0}(z)\,G^{+(\frac{5}{2}),0}(w)$ & pole-1 & \mbox{$\hat{G}^{+(\frac{7}{2}),0}(w)$} \\
$W^{-(2),0}(z)\,G^{-(\frac{5}{2}),0}(w)$ & pole-1 & \mbox{$\hat{G}^{-(\frac{7}{2}),0}(w)$} \\
$W^{-(2),a}(z)\,G^{+(\frac{5}{2}),b}(w)$ & pole-1 &
  \mbox{$\delta_{ab}\,\hat{G}^{+(\frac{7}{2}),0}(w)$} \\
$W^{-(2),a}(z)\,G^{-(\frac{5}{2}),b}(w)$ & pole-1 &
  \mbox{$\delta_{ab}\,\hat{G}^{-(\frac{7}{2}),0}(w)$} \\
$G^{+}(z)\,W^{(3)}(w)$ & pole-1 & \mbox{$\hat{G}^{+(\frac{7}{2}),0}(w)$} \\
$G^{-}(z)\,W^{(3)}(w)$ & pole-1 & \mbox{$\hat{G}^{-(\frac{7}{2}),0}(w)$} \\
$J^{a}(z)\,G^{+(\frac{7}{2}),b}(w)$ & pole-1 & \mbox{$\delta_{ab}\,G^{+(\frac{7}{2}),0}(w)$},\;
  \mbox{$\delta_{ab}\,\hat{G}^{+(\frac{7}{2}),0}(w)$} \\
$J^{a}(z)\,G^{-(\frac{7}{2}),b}(w)$ & pole-1 & \mbox{$\delta_{ab}\,G^{-(\frac{7}{2}),0}(w)$},\;
  \mbox{$\delta_{ab}\,\hat{G}^{-(\frac{7}{2}),0}(w)$} \\
$K^{a}(z)\,G^{+(\frac{5}{2}),b}(w)$ & pole-1 &
  \mbox{$\delta_{ab}\,\hat{G}^{+(\frac{7}{2}),0}(w)$} \\
$K^{a}(z)\,G^{-(\frac{5}{2}),b}(w)$ & pole-1 &
  \mbox{$\delta_{ab}\,\hat{G}^{-(\frac{7}{2}),0}(w)$} \\
$G^{+,a}(z)\,P^{b}(w)$ & pole-1 & \mbox{$\delta_{ab}\,\hat{G}^{+(\frac{7}{2}),0}(w)$} \\
$G^{-,a}(z)\,P^{b}(w)$ & pole-1 & \mbox{$\delta_{ab}\,\hat{G}^{-(\frac{7}{2}),0}(w)$} \\[3.5pt]
\end{longtable}}
\tablecaption{The appearance of the singlet
    spin-$\frac{7}{2}$ current.} % Table 11

%%%%%%%%%%%%%%%%%%%%%%%%%%%%%%%%%%%%%%%%%%%%%%%%%%%%%%%%%%%%%%
\subsection{\texorpdfstring{The appearance of the nonsinglet
    spin-$\protect\frac{7}{2}$ current}{Nonsinglet Spin-7/2 Sector (32 OPEs, 32 Poles, 66 Operator Structures)}}
\label{app:sum_nonsinglet_72}
%%%%%%%%%%%%%%%%%%%%%%%%%%%%%%%%%%%%%%%%%%%%%%%%%%%%%%%%%%%%%%%
{\footnotesize\setlength{\extrarowheight}{3.4pt}\renewcommand{\arraystretch}{1.20}
\begin{longtable}{|>{\centering\arraybackslash}p{4.15cm}|>{\centering\arraybackslash}p{2.05cm}|>{\centering\arraybackslash}p{8.75cm}|}
\hline
\textbf{The LHS of OPE }\TBstrut & \textbf{The order of pole} &
\textbf{The current} \\[2pt]
\hline\hline
\endfirsthead
\hline
\textbf{The LHS of OPE }\TBstrut & \textbf{The order of pole} &
\textbf{The current} \\[2pt]
\hline\hline
\endhead
\endfoot
\hline
\endlastfoot
\rule{0pt}{3.5ex}$J_f^a(z)\,G^{+(\frac{7}{2}),0}(w)$\rule[-1.4ex]{0pt}{0pt} & pole-1 &
\rule{0pt}{3.5ex}\mbox{$G^{+(\frac{7}{2}),a}(w)$},\;
  \mbox{$\hat{G}^{+(\frac{7}{2}),a}(w)$}\rule[-1.4ex]{0pt}{0pt} \\[2pt]
\hline
\rule{0pt}{3.5ex}$J_f^a(z)\,G^{-(\frac{7}{2}),0}(w)$\rule[-1.4ex]{0pt}{0pt} & pole-1 &
\rule{0pt}{3.5ex}\mbox{$G^{-(\frac{7}{2}),a}(w)$},\;
  \mbox{$\hat{G}^{-(\frac{7}{2}),a}(w)$}\rule[-1.4ex]{0pt}{0pt} \\[2pt]
\hline
\rule{0pt}{3.5ex}$J_f^a(z)\,G^{+(\frac{7}{2}),b}(w)$\rule[-1.4ex]{0pt}{0pt} & pole-1 &
\rule{0pt}{3.5ex}\mbox{$d^{abc}\,G^{+(\frac{7}{2}),c}(w)$},\;
  \mbox{$i f^{abc}\,G^{+(\frac{7}{2}),c}(w)$},\; \mbox{$d^{abc}\,\hat{G}^{+(\frac{7}{2}),c}(w)$},\;
  \mbox{$i f^{abc}\,\hat{G}^{+(\frac{7}{2}),c}(w)$}\rule[-1.4ex]{0pt}{0pt} \\[2pt]
\hline
\rule{0pt}{3.5ex}$J_f^a(z)\,G^{-(\frac{7}{2}),b}(w)$\rule[-1.4ex]{0pt}{0pt} & pole-1 &
\rule{0pt}{3.5ex}\mbox{$d^{abc}\,G^{-(\frac{7}{2}),c}(w)$},\;
  \mbox{$i f^{abc}\,G^{-(\frac{7}{2}),c}(w)$},\; \mbox{$d^{abc}\,\hat{G}^{-(\frac{7}{2}),c}(w)$},\;
  \mbox{$i f^{abc}\,\hat{G}^{-(\frac{7}{2}),c}(w)$}\rule[-1.4ex]{0pt}{0pt} \\[2pt]
\hline
\rule{0pt}{3.5ex}$G^{+,a}(z)\,W^{+(3),b}(w)$\rule[-1.4ex]{0pt}{0pt} & pole-1 &
\rule{0pt}{3.5ex}\mbox{$i f^{abc}\,G^{+(\frac{7}{2}),c}(w)$},\; \mbox{$i
  f^{abc}\,\hat{G}^{+(\frac{7}{2}),c}(w)$}\rule[-1.4ex]{0pt}{0pt} \\[2pt]
\hline
\rule{0pt}{3.5ex}$G^{+,a}(z)\,W^{-(3),0}(w)$\rule[-1.4ex]{0pt}{0pt} & pole-1 &
\rule{0pt}{3.5ex}\mbox{$G^{+(\frac{7}{2}),a}(w)$},\;
  \mbox{$\hat{G}^{+(\frac{7}{2}),a}(w)$}\rule[-1.4ex]{0pt}{0pt} \\[2pt]
\hline
\rule{0pt}{3.5ex}$G^{+,a}(z)\,W^{-(3),b}(w)$\rule[-1.4ex]{0pt}{0pt} & pole-1 &
\rule{0pt}{3.5ex}\mbox{$d^{abc}\,G^{+(\frac{7}{2}),c}(w)$},\; \mbox{$i
  f^{abc}\,G^{+(\frac{7}{2}),c}(w)$},\; \mbox{$d^{abc}\,\hat{G}^{+(\frac{7}{2}),c}(w)$},\; \mbox{$i
  f^{abc}\,\hat{G}^{+(\frac{7}{2}),c}(w)$}\rule[-1.4ex]{0pt}{0pt} \\[2pt]
\hline
\rule{0pt}{3.5ex}$G^{-,a}(z)\,W^{+(3),b}(w)$\rule[-1.4ex]{0pt}{0pt} & pole-1 &
\rule{0pt}{3.5ex}\mbox{$i f^{abc}\,\hat{G}^{-(\frac{7}{2}),c}(w)$}\rule[-1.4ex]{0pt}{0pt} \\[2pt]
\hline
\rule{0pt}{3.5ex}$G^{-,a}(z)\,W^{-(3),0}(w)$\rule[-1.4ex]{0pt}{0pt} & pole-1 &
\rule{0pt}{3.5ex}\mbox{$G^{-(\frac{7}{2}),a}(w)$},\;
  \mbox{$\hat{G}^{-(\frac{7}{2}),a}(w)$}\rule[-1.4ex]{0pt}{0pt} \\[2pt]
\hline
\rule{0pt}{3.5ex}$G^{-,a}(z)\,W^{-(3),b}(w)$\rule[-1.4ex]{0pt}{0pt} & pole-1 &
\rule{0pt}{3.5ex}\mbox{$d^{abc}\,G^{-(\frac{7}{2}),c}(w)$},\; \mbox{$i
  f^{abc}\,G^{-(\frac{7}{2}),c}(w)$},\; \mbox{$d^{abc}\,\hat{G}^{-(\frac{7}{2}),c}(w)$},\; \mbox{$i
  f^{abc}\,\hat{G}^{-(\frac{7}{2}),c}(w)$}\rule[-1.4ex]{0pt}{0pt} \\[2pt]
\hline
\rule{0pt}{3.5ex}$W^{+(2),a}(z)\,G^{+(\frac{5}{2}),b}(w)$\rule[-1.4ex]{0pt}{0pt} & pole-1 &
\rule{0pt}{3.5ex}\mbox{$i
  f^{abc}\,\hat{G}^{+(\frac{7}{2}),c}(w)$}\rule[-1.4ex]{0pt}{0pt} \\[2pt]
\hline
\rule{0pt}{3.5ex}$W^{+(2),a}(z)\,G^{-(\frac{5}{2}),b}(w)$\rule[-1.4ex]{0pt}{0pt} & pole-1 &
\rule{0pt}{3.5ex}\mbox{$i
  f^{abc}\,G^{-(\frac{7}{2}),c}(w)$},\; \mbox{$i
f^{abc}\,\hat{G}^{-(\frac{7}{2}),c}(w)$}\rule[-1.4ex]{0pt}{0pt} \\[2pt]
\hline
\rule{0pt}{3.5ex}$W^{-(2),0}(z)\,G^{+(\frac{5}{2}),a}(w)$\rule[-1.4ex]{0pt}{0pt} & pole-1 &
\rule{0pt}{3.5ex}\mbox{$\hat{G}^{+(\frac{7}{2}),a}(w)$}\rule[-1.4ex]{0pt}{0pt} \\[2pt]
\hline
\rule{0pt}{3.5ex}$W^{-(2),0}(z)\,G^{-(\frac{5}{2}),a}(w)$\rule[-1.4ex]{0pt}{0pt} & pole-1 &
\rule{0pt}{3.5ex}\mbox{$\hat{G}^{-(\frac{7}{2}),a}(w)$}\rule[-1.4ex]{0pt}{0pt} \\[2pt]
\hline
\rule{0pt}{3.5ex}$W^{-(2),a}(z)\,G^{+(\frac{5}{2}),0}(w)$\rule[-1.4ex]{0pt}{0pt} & pole-1 &
\rule{0pt}{3.5ex}\mbox{$\hat{G}^{+(\frac{7}{2}),a}(w)$}\rule[-1.4ex]{0pt}{0pt} \\[2pt]
\hline
\rule{0pt}{3.5ex}$W^{-(2),a}(z)\,G^{-(\frac{5}{2}),0}(w)$\rule[-1.4ex]{0pt}{0pt} & pole-1 &
\rule{0pt}{3.5ex}\mbox{$\hat{G}^{-(\frac{7}{2}),a}(w)$}\rule[-1.4ex]{0pt}{0pt} \\[2pt]
\hline
\rule{0pt}{3.5ex}$W^{-(2),a}(z)\,G^{+(\frac{5}{2}),b}(w)$\rule[-1.4ex]{0pt}{0pt} & pole-1 &
\rule{0pt}{3.5ex}\mbox{$d^{abc}\,\hat{G}^{+(\frac{7}{2}),c}(w)$},\; \mbox{$i
  f^{abc}\,\hat{G}^{+(\frac{7}{2}),c}(w)$}\rule[-1.4ex]{0pt}{0pt} \\[2pt]
\hline
\rule{0pt}{3.5ex}$W^{-(2),a}(z)\,G^{-(\frac{5}{2}),b}(w)$\rule[-1.4ex]{0pt}{0pt} & pole-1 &
\rule{0pt}{3.5ex}\mbox{$d^{abc}\,\hat{G}^{-(\frac{7}{2}),c}(w)$},\; \mbox{$i
  f^{abc}\,\hat{G}^{-(\frac{7}{2}),c}(w)$}\rule[-1.4ex]{0pt}{0pt} \\[2pt]
\hline
\rule{0pt}{3.5ex}$G^{+}(z)\,P^{a}(w)$\rule[-1.4ex]{0pt}{0pt} & pole-1 &
\rule{0pt}{3.5ex}\mbox{$\hat{G}^{+(\frac{7}{2}),a}(w)$}\rule[-1.4ex]{0pt}{0pt} \\[2pt]
\hline
\rule{0pt}{3.5ex}$G^{-}(z)\,P^{a}(w)$\rule[-1.4ex]{0pt}{0pt} & pole-1 &
\rule{0pt}{3.5ex}\mbox{$\hat{G}^{-(\frac{7}{2}),a}(w)$}\rule[-1.4ex]{0pt}{0pt} \\[2pt]
\hline
\rule{0pt}{3.5ex}$J^{a}(z)\,G^{+(\frac{7}{2}),0}(w)$\rule[-1.4ex]{0pt}{0pt} & pole-1 &
\rule{0pt}{3.5ex}\mbox{$G^{+(\frac{7}{2}),a}(w)$},\;
  \mbox{$\hat{G}^{+(\frac{7}{2}),a}(w)$}\rule[-1.4ex]{0pt}{0pt} \\[2pt]
\hline
\rule{0pt}{3.5ex}$J^{a}(z)\,G^{-(\frac{7}{2}),0}(w)$\rule[-1.4ex]{0pt}{0pt} & pole-1 &
\rule{0pt}{3.5ex}\mbox{$G^{-(\frac{7}{2}),a}(w)$},\;
  \mbox{$\hat{G}^{-(\frac{7}{2}),a}(w)$}\rule[-1.4ex]{0pt}{0pt} \\[2pt]
\hline
\rule{0pt}{3.5ex}$J^{a}(z)\,G^{+(\frac{7}{2}),b}(w)$\rule[-1.4ex]{0pt}{0pt} & pole-1 &
\rule{0pt}{3.5ex}\mbox{$d^{abc}\,G^{+(\frac{7}{2}),c}(w)$},\;
  \mbox{$i f^{abc}\,G^{+(\frac{7}{2}),c}(w)$},\; \mbox{$d^{abc}\,\hat{G}^{+(\frac{7}{2}),c}(w)$},\;
  \mbox{$i f^{abc}\,\hat{G}^{+(\frac{7}{2}),c}(w)$}\rule[-1.4ex]{0pt}{0pt} \\[2pt]
\hline
\rule{0pt}{3.5ex}$J^{a}(z)\,G^{-(\frac{7}{2}),b}(w)$\rule[-1.4ex]{0pt}{0pt} & pole-1 &
\rule{0pt}{3.5ex}\mbox{$d^{abc}\,G^{-(\frac{7}{2}),c}(w)$},\;
  \mbox{$i f^{abc}\,G^{-(\frac{7}{2}),c}(w)$},\; \mbox{$d^{abc}\,\hat{G}^{-(\frac{7}{2}),c}(w)$},\;
  \mbox{$i f^{abc}\,\hat{G}^{-(\frac{7}{2}),c}(w)$}\rule[-1.4ex]{0pt}{0pt} \\[2pt]
\hline
\rule{0pt}{3.5ex}$K^{a}(z)\,G^{+(\frac{5}{2}),0}(w)$\rule[-1.4ex]{0pt}{0pt} & pole-1 &
\rule{0pt}{3.5ex}\mbox{$\hat{G}^{+(\frac{7}{2}),a}(w)$}\rule[-1.4ex]{0pt}{0pt} \\[2pt]
\hline
\rule{0pt}{3.5ex}$K^{a}(z)\,G^{-(\frac{5}{2}),0}(w)$\rule[-1.4ex]{0pt}{0pt} & pole-1 &
\rule{0pt}{3.5ex}\mbox{$\hat{G}^{-(\frac{7}{2}),a}(w)$}\rule[-1.4ex]{0pt}{0pt} \\[2pt]
\hline
\rule{0pt}{3.5ex}$K^{a}(z)\,G^{+(\frac{5}{2}),b}(w)$\rule[-1.4ex]{0pt}{0pt} & pole-1 &
\rule{0pt}{3.5ex}\mbox{$i f^{abc}\,G^{+(\frac{7}{2}),c}(w)$},\;
  \mbox{$d^{abc}\,\hat{G}^{+(\frac{7}{2}),c}(w)$},\; \mbox{$i
  f^{abc}\,\hat{G}^{+(\frac{7}{2}),c}(w)$}\rule[-1.4ex]{0pt}{0pt} \\[2pt]
\hline
\rule{0pt}{3.5ex}$K^{a}(z)\,G^{-(\frac{5}{2}),b}(w)$\rule[-1.4ex]{0pt}{0pt} & pole-1 &
\rule{0pt}{3.5ex}\mbox{$i f^{abc}\,G^{-(\frac{7}{2}),c}(w)$},\;
  \mbox{$d^{abc}\,\hat{G}^{-(\frac{7}{2}),c}(w)$},\; \mbox{$i
  f^{abc}\,\hat{G}^{-(\frac{7}{2}),c}(w)$}\rule[-1.4ex]{0pt}{0pt} \\[2pt]
\hline
\rule{0pt}{3.5ex}$G^{+,a}(z)\,W^{(3)}(w)$\rule[-1.4ex]{0pt}{0pt} & pole-1 &
\rule{0pt}{3.5ex}\mbox{$\hat{G}^{+(\frac{7}{2}),a}(w)$}\rule[-1.4ex]{0pt}{0pt} \\[2pt]
\hline
\rule{0pt}{3.5ex}$G^{-,a}(z)\,W^{(3)}(w)$\rule[-1.4ex]{0pt}{0pt} & pole-1 &
\rule{0pt}{3.5ex}\mbox{$\hat{G}^{-(\frac{7}{2}),a}(w)$}\rule[-1.4ex]{0pt}{0pt} \\[2pt]
\hline
\rule{0pt}{3.5ex}$G^{+,a}(z)\,P^{b}(w)$\rule[-1.4ex]{0pt}{0pt} & pole-1 &
\rule{0pt}{3.5ex}\mbox{$d^{abc}\,\hat{G}^{+(\frac{7}{2}),c}(w)$},\; \mbox{$i
  f^{abc}\,\hat{G}^{+(\frac{7}{2}),c}(w)$}\rule[-1.4ex]{0pt}{0pt} \\[2pt]
\hline
\rule{0pt}{3.5ex}$G^{-,a}(z)\,P^{b}(w)$\rule[-1.4ex]{0pt}{0pt} & pole-1 &
\rule{0pt}{3.5ex}\mbox{$d^{abc}\,\hat{G}^{-(\frac{7}{2}),c}(w)$},\; \mbox{$i
  f^{abc}\,\hat{G}^{-(\frac{7}{2}),c}(w)$}\rule[-1.4ex]{0pt}{0pt} \\[2.5pt]
\end{longtable}}
\tablecaption{The appearance of the nonsinglet
    spin-$\frac{7}{2}$ current.} % Table 12

%%%%%%%%%%%%%%%%%%%%%%%%%%%%%%%%%%%%%%%%%%%%%%%%%%%%%%%%%%%%
\subsection{\texorpdfstring{The appearance of the singlet
    spin-$3$ current}{Singlet Spin-3 Sector (21 OPEs, 21 Poles, 53 Operator Structures)}}
\label{app:sum_singlet_3}
%%%%%%%%%%%%%%%%%%%%%%%%%%%%%%%%%%%%%%%%%%%%%%%%%%%%%%%%%%%%%%
{\footnotesize\setlength{\extrarowheight}{3.8pt}\renewcommand{\arraystretch}{1.24}
\begin{longtable}{|>{\centering\arraybackslash}p{4.15cm}|>{\centering\arraybackslash}p{2.05cm}|>{\centering\arraybackslash}p{8.75cm}|}
\hline
\textbf{The LHS of OPE }\TBstrut & \textbf{The order of pole} &
\textbf{The current} \\[2pt]
\hline\hline
\endfirsthead
\hline
\textbf{The LHS of OPE }\TBstrut & \textbf{The order of pole} &
\textbf{The current} \\[2pt]
\hline\hline
\endhead
\hline
\endfoot
$J_f^a(z)\,\hat{W}^{+(4),b}(w)$ & pole-2 & \mbox{$\delta_{ab}\,W^{(3)}(w)$},\;
  \mbox{$\delta_{ab}\,W^{+(3),0}(w)$},\; \mbox{$\delta_{ab}\,W^{-(3),0}(w)$} \\
$G^{+,a}(z)\,G^{-(\frac{5}{2}),b}(w)$ & pole-1 & \mbox{$\delta_{ab}\,W^{+(3),0}(w)$} \\
$G^{-,a}(z)\,G^{+(\frac{5}{2}),b}(w)$ & pole-1 & \mbox{$\delta_{ab}\,W^{+(3),0}(w)$} \\
$G^{+,a}(z)\,G^{-(\frac{7}{2}),b}(w)$ & pole-2 & \mbox{$\delta_{ab}\,W^{(3)}(w)$},\;
  \mbox{$\delta_{ab}\,W^{+(3),0}(w)$},\; \mbox{$\delta_{ab}\,W^{-(3),0}(w)$} \\
$G^{-,a}(z)\,G^{+(\frac{7}{2}),b}(w)$ & pole-2 & \mbox{$\delta_{ab}\,W^{(3)}(w)$},\;
  \mbox{$\delta_{ab}\,W^{+(3),0}(w)$},\; \mbox{$\delta_{ab}\,W^{-(3),0}(w)$} \\
$W^{+(2),a}(z)\,W^{-(2),b}(w)$ & pole-1 & \mbox{$\delta_{ab}\,W^{(3)}(w)$},\;
  \mbox{$\delta_{ab}\,W^{+(3),0}(w)$},\; \mbox{$\delta_{ab}\,W^{-(3),0}(w)$} \\
$W^{+(2),a}(z)\,W^{+(3),b}(w)$ & pole-2 & \mbox{$\delta_{ab}\,W^{(3)}(w)$},\;
  \mbox{$\delta_{ab}\,W^{+(3),0}(w)$},\; \mbox{$\delta_{ab}\,W^{-(3),0}(w)$} \\
$W^{+(2),a}(z)\,W^{-(3),b}(w)$ & pole-2 & \mbox{$\delta_{ab}\,W^{(3)}(w)$},\;
  \mbox{$\delta_{ab}\,W^{+(3),0}(w)$},\; \mbox{$\delta_{ab}\,W^{-(3),0}(w)$} \\
$W^{-(2),0}(z)\,W^{+(3),0}(w)$ & pole-2 & \mbox{$W^{(3)}(w)$},\; \mbox{$W^{+(3),0}(w)$},\;
  \mbox{$W^{-(3),0}(w)$} \\
$W^{-(2),0}(z)\,W^{-(3),0}(w)$ & pole-2 & \mbox{$W^{(3)}(w)$},\; \mbox{$W^{+(3),0}(w)$},\;
  \mbox{$W^{-(3),0}(w)$} \\
$W^{-(2),a}(z)\,W^{+(3),b}(w)$ & pole-2 & \mbox{$\delta_{ab}\,W^{(3)}(w)$},\;
  \mbox{$\delta_{ab}\,W^{+(3),0}(w)$},\; \mbox{$\delta_{ab}\,W^{-(3),0}(w)$} \\
$W^{-(2),a}(z)\,W^{-(3),b}(w)$ & pole-2 & \mbox{$\delta_{ab}\,W^{(3)}(w)$},\;
  \mbox{$\delta_{ab}\,W^{+(3),0}(w)$},\; \mbox{$\delta_{ab}\,W^{-(3),0}(w)$} \\
$G^{+(\frac{5}{2}),0}(z)\,G^{-(\frac{5}{2}),0}(w)$ & pole-2 & \mbox{$W^{(3)}(w)$},\;
  \mbox{$W^{+(3),0}(w)$},\; \mbox{$W^{-(3),0}(w)$} \\
$G^{+(\frac{5}{2}),a}(z)\,G^{-(\frac{5}{2}),b}(w)$ & pole-2 &
  \mbox{$\delta_{ab}\,W^{(3)}(w)$},\; \mbox{$\delta_{ab}\,W^{+(3),0}(w)$},\;
  \mbox{$\delta_{ab}\,W^{-(3),0}(w)$} \\
$J^{a}(z)\,W^{+(3),b}(w)$ & pole-1 & \mbox{$\delta_{ab}\,W^{(3)}(w)$},\;
  \mbox{$\delta_{ab}\,W^{+(3),0}(w)$},\; \mbox{$\delta_{ab}\,W^{-(3),0}(w)$} \\
$J^{a}(z)\,\hat{W}^{+(4),b}(w)$ & pole-2 & \mbox{$\delta_{ab}\,W^{(3)}(w)$},\;
  \mbox{$\delta_{ab}\,W^{+(3),0}(w)$},\; \mbox{$\delta_{ab}\,W^{-(3),0}(w)$} \\
$K^{a}(z)\,W^{+(3),b}(w)$ & pole-2 & \mbox{$\delta_{ab}\,W^{(3)}(w)$},\;
  \mbox{$\delta_{ab}\,W^{+(3),0}(w)$},\; \mbox{$\delta_{ab}\,W^{-(3),0}(w)$} \\
$K^{a}(z)\,W^{-(3),b}(w)$ & pole-2 & \mbox{$\delta_{ab}\,W^{(3)}(w)$},\;
  \mbox{$\delta_{ab}\,W^{+(3),0}(w)$},\; \mbox{$\delta_{ab}\,W^{-(3),0}(w)$} \\
$W^{-(2),0}(z)\,W^{(3)}(w)$ & pole-2 & \mbox{$W^{(3)}(w)$} \\
$W^{+(2),a}(z)\,P^{b}(w)$ & pole-2 & \mbox{$\delta_{ab}\,W^{(3)}(w)$} \\
$W^{-(2),a}(z)\,P^{b}(w)$ & pole-2 & \mbox{$\delta_{ab}\,W^{(3)}(w)$} \\[3.5pt]
\end{longtable}}
\tablecaption{The appearance of the singlet
    spin-$3$ current.} % Table 13

%%%%%%%%%%%%%%%%%%%%%%%%%%%%%%%%%%%%%%%%%%%%%%%%%%%%%%%%%%%%%%
\subsection{\texorpdfstring{The appearance of the nonsinglet spin-$3$ current}{Nonsinglet Spin-3 Sector (45 OPEs, 45 Poles, 132 Operator Structures)}}
\label{app:sum_nonsinglet_3}
%%%%%%%%%%%%%%%%%%%%%%%%%%%%%%%%%%%%%%%%%%%%%%%%%%%%%%%%%%%%%%%
{\footnotesize\setlength{\LTpost}{-2pt}\setlength{\extrarowheight}{2.5pt}\renewcommand{\arraystretch}{1.12}
\begin{longtable}{|>{\centering\arraybackslash}p{4.15cm}|>{\centering\arraybackslash}p{2.05cm}|>{\centering\arraybackslash}p{8.75cm}|}
\hline
\textbf{The LHS of OPE }\TBstrut & \textbf{The order of pole} &
\textbf{The current} \\[2pt]
\hline\hline
\endfirsthead
\hline
\textbf{The LHS of OPE }\TBstrut & \textbf{The order of pole} &
\textbf{The current} \\[2pt]
\hline\hline
\endhead
\endfoot
\hline
\endlastfoot
\rule{0pt}{3.5ex}$J_f^a(z)\,W^{+(3),b}(w)$\rule[-1.4ex]{0pt}{0pt} & pole-1 &
\rule{0pt}{3.5ex}\mbox{$i f^{abc}\,P^{c}(w)$},\; \mbox{$i
  f^{abc}\,W^{+(3),c}(w)$}\rule[-1.4ex]{0pt}{0pt} \\[2pt]
\hline
\rule{0pt}{3.5ex}$J_f^a(z)\,W^{-(3),b}(w)$\rule[-1.4ex]{0pt}{0pt} & pole-1 &
\rule{0pt}{3.5ex}\mbox{$i f^{abc}\,W^{-(3),c}(w)$},\; \mbox{$i
  f^{abc}\,P^{c}(w)$}\rule[-1.4ex]{0pt}{0pt} \\[2pt]
\hline
\rule{0pt}{3.5ex}$J_f^a(z)\,W^{+(4),0}(w)$\rule[-1.4ex]{0pt}{0pt} & pole-2 &
\rule{0pt}{3.5ex}\mbox{$P^{a}(w)$},\; \mbox{$W^{+(3),a}(w)$},\;
  \mbox{$W^{-(3),a}(w)$}\rule[-1.4ex]{0pt}{0pt} \\[2pt]
\hline
\rule{0pt}{3.5ex}$J_f^a(z)\,\hat{W}^{+(4),b}(w)$\rule[-1.4ex]{0pt}{0pt} & pole-2 &
\rule{0pt}{3.5ex}\mbox{$d^{abc}\,P^{c}(w)$},\;
  \mbox{$d^{abc}\,W^{-(3),c}(w)$},\; \mbox{$i f^{abc}\,W^{-(3),c}(w)$},\; \mbox{$i
  f^{abc}\,P^{c}(w)$},\; \mbox{$d^{abc}\,W^{+(3),c}(w)$},\; \mbox{$i f^{abc}\,W^{+(3),c}(w)$}\rule[-1.4ex]{0pt}{0pt} \\[2pt]
\hline
\rule{0pt}{3.5ex}$G^{+,a}(z)\,G^{-(\frac{5}{2}),0}(w)$\rule[-1.4ex]{0pt}{0pt} & pole-1 &
\rule{0pt}{3.5ex}\mbox{$W^{+(3),a}(w)$}\rule[-1.4ex]{0pt}{0pt} \\[2pt]
\hline
\rule{0pt}{3.5ex}$G^{+,a}(z)\,G^{-(\frac{5}{2}),b}(w)$\rule[-1.4ex]{0pt}{0pt} & pole-1 &
\rule{0pt}{3.5ex}\mbox{$i f^{abc}\,P^{c}(w)$},\;
  \mbox{$d^{abc}\,W^{+(3),c}(w)$},\; \mbox{$i f^{abc}\,W^{+(3),c}(w)$}\rule[-1.4ex]{0pt}{0pt} \\[2pt]
\hline
\rule{0pt}{3.5ex}$G^{-,a}(z)\,G^{+(\frac{5}{2}),0}(w)$\rule[-1.4ex]{0pt}{0pt} & pole-1 &
\rule{0pt}{3.5ex}\mbox{$W^{+(3),a}(w)$}\rule[-1.4ex]{0pt}{0pt} \\[2pt]
\hline
\rule{0pt}{3.5ex}$G^{-,a}(z)\,G^{+(\frac{5}{2}),b}(w)$\rule[-1.4ex]{0pt}{0pt} & pole-1 &
\rule{0pt}{3.5ex}\mbox{$i f^{abc}\,P^{c}(w)$},\;
  \mbox{$d^{abc}\,W^{+(3),c}(w)$},\; \mbox{$i f^{abc}\,W^{+(3),c}(w)$}\rule[-1.4ex]{0pt}{0pt} \\[2pt]
\hline
\rule{0pt}{3.5ex}$G^{+,a}(z)\,G^{-(\frac{7}{2}),0}(w)$\rule[-1.4ex]{0pt}{0pt} & pole-2 &
\rule{0pt}{3.5ex}\mbox{$P^{a}(w)$},\; \mbox{$W^{+(3),a}(w)$},\;
  \mbox{$W^{-(3),a}(w)$}\rule[-1.4ex]{0pt}{0pt} \\[2pt]
\hline
\rule{0pt}{3.5ex}$G^{+,a}(z)\,G^{-(\frac{7}{2}),b}(w)$\rule[-1.4ex]{0pt}{0pt} & pole-2 &
\rule{0pt}{3.5ex}\mbox{$d^{abc}\,P^{c}(w)$},\;
  \mbox{$d^{abc}\,W^{-(3),c}(w)$},\; \mbox{$i f^{abc}\,W^{-(3),c}(w)$},\; \mbox{$i
  f^{abc}\,P^{c}(w)$},\; \mbox{$d^{abc}\,W^{+(3),c}(w)$},\; \mbox{$i f^{abc}\,W^{+(3),c}(w)$}\rule[-1.4ex]{0pt}{0pt} \\[2pt]
\hline
\rule{0pt}{3.5ex}$G^{-,a}(z)\,G^{+(\frac{7}{2}),0}(w)$\rule[-1.4ex]{0pt}{0pt} & pole-2 &
\rule{0pt}{3.5ex}\mbox{$P^{a}(w)$},\; \mbox{$W^{+(3),a}(w)$},\;
  \mbox{$W^{-(3),a}(w)$}\rule[-1.4ex]{0pt}{0pt} \\[2pt]
\hline
\rule{0pt}{3.5ex}$G^{-,a}(z)\,G^{+(\frac{7}{2}),b}(w)$\rule[-1.4ex]{0pt}{0pt} & pole-2 &
\rule{0pt}{3.5ex}\mbox{$d^{abc}\,P^{c}(w)$},\;
  \mbox{$d^{abc}\,W^{-(3),c}(w)$},\; \mbox{$i f^{abc}\,W^{-(3),c}(w)$},\; \mbox{$i
  f^{abc}\,P^{c}(w)$},\; \mbox{$d^{abc}\,W^{+(3),c}(w)$},\; \mbox{$i f^{abc}\,W^{+(3),c}(w)$}\rule[-1.4ex]{0pt}{0pt} \\[2pt]
\hline
\rule{0pt}{3.5ex}$W^{+(2),a}(z)\,W^{-(2),b}(w)$\rule[-1.4ex]{0pt}{0pt} & pole-1 &
\rule{0pt}{3.5ex}\mbox{$i f^{abc}\,P^{c}(w)$},\; \mbox{$i
  f^{abc}\,W^{+(3),c}(w)$}\rule[-1.4ex]{0pt}{0pt} \\[2pt]
\hline
\rule{0pt}{3.5ex}$W^{-(2),a}(z)\,W^{-(2),b}(w)$\rule[-1.4ex]{0pt}{0pt} & pole-1 &
\rule{0pt}{3.5ex}\mbox{$i f^{abc}\,P^{c}(w)$},\; \mbox{$i
  f^{abc}\,W^{+(3),c}(w)$}\rule[-1.4ex]{0pt}{0pt} \\[2pt]
\hline
\rule{0pt}{3.5ex}$W^{+(2),a}(z)\,W^{+(3),0}(w)$\rule[-1.4ex]{0pt}{0pt} & pole-2 &
\rule{0pt}{3.5ex}\mbox{$W^{+(3),a}(w)$}\rule[-1.4ex]{0pt}{0pt} \\[2pt]
\hline
\rule{0pt}{3.5ex}$W^{+(2),a}(z)\,W^{+(3),b}(w)$\rule[-1.4ex]{0pt}{0pt} & pole-2 &
\rule{0pt}{3.5ex}\mbox{$i f^{abc}\,W^{-(3),c}(w)$},\; \mbox{$i
  f^{abc}\,P^{c}(w)$},\; \mbox{$d^{abc}\,W^{+(3),c}(w)$},\; \mbox{$i f^{abc}\,W^{+(3),c}(w)$}\rule[-1.4ex]{0pt}{0pt} \\[2pt]
\hline
\rule{0pt}{3.5ex}$W^{+(2),a}(z)\,W^{-(3),0}(w)$\rule[-1.4ex]{0pt}{0pt} & pole-2 &
\rule{0pt}{3.5ex}\mbox{$P^{a}(w)$},\; \mbox{$W^{+(3),a}(w)$},\;
  \mbox{$W^{-(3),a}(w)$}\rule[-1.4ex]{0pt}{0pt} \\[2pt]
\hline
\rule{0pt}{3.5ex}$W^{+(2),a}(z)\,W^{-(3),b}(w)$\rule[-1.4ex]{0pt}{0pt} & pole-2 &
\rule{0pt}{3.5ex}\mbox{$d^{abc}\,P^{c}(w)$},\;
  \mbox{$d^{abc}\,W^{-(3),c}(w)$},\; \mbox{$i f^{abc}\,W^{-(3),c}(w)$},\; \mbox{$i
  f^{abc}\,P^{c}(w)$},\; \mbox{$d^{abc}\,W^{+(3),c}(w)$},\; \mbox{$i f^{abc}\,W^{+(3),c}(w)$}\rule[-1.4ex]{0pt}{0pt} \\[2pt]
\hline
\rule{0pt}{3.5ex}$W^{-(2),0}(z)\,W^{+(3),a}(w)$\rule[-1.4ex]{0pt}{0pt} & pole-2 &
\rule{0pt}{3.5ex}\mbox{$P^{a}(w)$},\; \mbox{$W^{+(3),a}(w)$},\;
  \mbox{$W^{-(3),a}(w)$}\rule[-1.4ex]{0pt}{0pt} \\[2pt]
\hline
\rule{0pt}{3.5ex}$W^{-(2),0}(z)\,W^{-(3),a}(w)$\rule[-1.4ex]{0pt}{0pt} & pole-2 &
\rule{0pt}{3.5ex}\mbox{$P^{a}(w)$},\; \mbox{$W^{+(3),a}(w)$},\;
  \mbox{$W^{-(3),a}(w)$}\rule[-1.4ex]{0pt}{0pt} \\[2pt]
\hline
\rule{0pt}{3.5ex}$W^{-(2),a}(z)\,W^{+(3),0}(w)$\rule[-1.4ex]{0pt}{0pt} & pole-2 &
\rule{0pt}{3.5ex}\mbox{$P^{a}(w)$},\; \mbox{$W^{+(3),a}(w)$},\;
  \mbox{$W^{-(3),a}(w)$}\rule[-1.4ex]{0pt}{0pt} \\[2pt]
\hline
\rule{0pt}{3.5ex}$W^{-(2),a}(z)\,W^{+(3),b}(w)$\rule[-1.4ex]{0pt}{0pt} & pole-2 &
\rule{0pt}{3.5ex}\mbox{$d^{abc}\,P^{c}(w)$},\;
  \mbox{$d^{abc}\,W^{-(3),c}(w)$},\; \mbox{$i f^{abc}\,W^{-(3),c}(w)$},\; \mbox{$i
  f^{abc}\,P^{c}(w)$},\; \mbox{$d^{abc}\,W^{+(3),c}(w)$},\; \mbox{$i f^{abc}\,W^{+(3),c}(w)$}\rule[-1.4ex]{0pt}{0pt} \\[2pt]
\hline
\rule{0pt}{3.5ex}$W^{-(2),a}(z)\,W^{-(3),0}(w)$\rule[-1.4ex]{0pt}{0pt} & pole-2 &
\rule{0pt}{3.5ex}\mbox{$P^{a}(w)$},\; \mbox{$W^{+(3),a}(w)$},\;
  \mbox{$W^{-(3),a}(w)$}\rule[-1.4ex]{0pt}{0pt} \\[2pt]
\hline
\rule{0pt}{3.5ex}$W^{-(2),a}(z)\,W^{-(3),b}(w)$\rule[-1.4ex]{0pt}{0pt} & pole-2 &
\rule{0pt}{3.5ex}\mbox{$d^{abc}\,P^{c}(w)$},\;
  \mbox{$d^{abc}\,W^{-(3),c}(w)$},\; \mbox{$d^{abc}\,W^{+(3),c}(w)$},\; \mbox{$i
  f^{abc}\,W^{+(3),c}(w)$}\rule[-1.4ex]{0pt}{0pt} \\[2pt]
\hline
\rule{0pt}{3.5ex}$G^{+(\frac{5}{2}),0}(z)\,G^{-(\frac{5}{2}),a}(w)$\rule[-1.4ex]{0pt}{0pt} & pole-2 &
\rule{0pt}{3.5ex}\mbox{$P^{a}(w)$},\;
  \mbox{$W^{+(3),a}(w)$},\; \mbox{$W^{-(3),a}(w)$}\rule[-1.4ex]{0pt}{0pt} \\[2pt]
\hline
\rule{0pt}{3.5ex}$G^{-(\frac{5}{2}),0}(z)\,G^{+(\frac{5}{2}),a}(w)$\rule[-1.4ex]{0pt}{0pt} & pole-2 &
\rule{0pt}{3.5ex}\mbox{$P^{a}(w)$},\;
  \mbox{$W^{+(3),a}(w)$},\; \mbox{$W^{-(3),a}(w)$}\rule[-1.4ex]{0pt}{0pt} \\[2pt]
\hline
\rule{0pt}{3.5ex}$G^{+(\frac{5}{2}),a}(z)\,G^{-(\frac{5}{2}),b}(w)$\rule[-1.4ex]{0pt}{0pt} & pole-2 &
\rule{0pt}{3.5ex}\mbox{$d^{abc}\,P^{c}(w)$},\;
  \mbox{$d^{abc}\,W^{-(3),c}(w)$},\; \mbox{$i f^{abc}\,W^{-(3),c}(w)$},\; \mbox{$i
  f^{abc}\,P^{c}(w)$},\; \mbox{$d^{abc}\,W^{+(3),c}(w)$},\; \mbox{$i f^{abc}\,W^{+(3),c}(w)$}\rule[-1.4ex]{0pt}{0pt} \\[2pt]
\hline
\rule{0pt}{3.5ex}$J^{a}(z)\,W^{+(3),b}(w)$\rule[-1.4ex]{0pt}{0pt} & pole-1 &
\rule{0pt}{3.5ex}\mbox{$i f^{abc}\,P^{c}(w)$}\rule[-1.4ex]{0pt}{0pt} \\[2pt]
\hline
\rule{0pt}{3.5ex}$J^{a}(z)\,W^{-(3),b}(w)$\rule[-1.4ex]{0pt}{0pt} & pole-1 &
\rule{0pt}{3.5ex}\mbox{$i f^{abc}\,P^{c}(w)$}\rule[-1.4ex]{0pt}{0pt} \\[2pt]
\hline
\rule{0pt}{3.5ex}$J^{a}(z)\,W^{+(4),0}(w)$\rule[-1.4ex]{0pt}{0pt} & pole-2 &
\rule{0pt}{3.5ex}\mbox{$P^{a}(w)$},\; \mbox{$W^{+(3),a}(w)$},\;
  \mbox{$W^{-(3),a}(w)$}\rule[-1.4ex]{0pt}{0pt} \\[2pt]
\hline
\rule{0pt}{3.5ex}$J^{a}(z)\,\hat{W}^{+(4),b}(w)$\rule[-1.4ex]{0pt}{0pt} & pole-2 &
\rule{0pt}{3.5ex}\mbox{$d^{abc}\,P^{c}(w)$},\;
  \mbox{$d^{abc}\,W^{-(3),c}(w)$},\; \mbox{$i f^{abc}\,W^{-(3),c}(w)$},\; \mbox{$i
  f^{abc}\,P^{c}(w)$},\; \mbox{$d^{abc}\,W^{+(3),c}(w)$},\; \mbox{$i f^{abc}\,W^{+(3),c}(w)$}\rule[-1.4ex]{0pt}{0pt} \\[2pt]
\hline
\rule{0pt}{3.5ex}$W^{+(2),a}(z)\,K^{b}(w)$\rule[-1.4ex]{0pt}{0pt} & pole-1 &
\rule{0pt}{3.5ex}\mbox{$i f^{abc}\,P^{c}(w)$}\rule[-1.4ex]{0pt}{0pt} \\[2pt]
\hline
\rule{0pt}{3.5ex}$W^{-(2),a}(z)\,K^{b}(w)$\rule[-1.4ex]{0pt}{0pt} & pole-1 &
\rule{0pt}{3.5ex}\mbox{$i f^{abc}\,P^{c}(w)$}\rule[-1.4ex]{0pt}{0pt} \\[2pt]
\hline
\rule{0pt}{3.5ex}$K^{a}(z)\,W^{+(3),0}(w)$\rule[-1.4ex]{0pt}{0pt} & pole-2 &
\rule{0pt}{3.5ex}\mbox{$P^{a}(w)$},\; \mbox{$W^{+(3),a}(w)$},\;
  \mbox{$W^{-(3),a}(w)$}\rule[-1.4ex]{0pt}{0pt} \\[2pt]
\hline
\rule{0pt}{3.5ex}$K^{a}(z)\,W^{+(3),b}(w)$\rule[-1.4ex]{0pt}{0pt} & pole-2 &
\rule{0pt}{3.5ex}\mbox{$d^{abc}\,P^{c}(w)$},\;
  \mbox{$d^{abc}\,W^{-(3),c}(w)$},\; \mbox{$i f^{abc}\,W^{-(3),c}(w)$},\; \mbox{$i
  f^{abc}\,P^{c}(w)$},\; \mbox{$d^{abc}\,W^{+(3),c}(w)$},\; \mbox{$i f^{abc}\,W^{+(3),c}(w)$}\rule[-1.4ex]{0pt}{0pt} \\[2pt]
\hline
\rule{0pt}{3.5ex}$K^{a}(z)\,W^{-(3),0}(w)$\rule[-1.4ex]{0pt}{0pt} & pole-2 &
\rule{0pt}{3.5ex}\mbox{$P^{a}(w)$},\; \mbox{$W^{+(3),a}(w)$},\;
  \mbox{$W^{-(3),a}(w)$}\rule[-1.4ex]{0pt}{0pt} \\[2pt]
\hline
\rule{0pt}{3.5ex}$K^{a}(z)\,W^{-(3),b}(w)$\rule[-1.4ex]{0pt}{0pt} & pole-2 &
\rule{0pt}{3.5ex}\mbox{$d^{abc}\,P^{c}(w)$},\;
  \mbox{$d^{abc}\,W^{-(3),c}(w)$},\; \mbox{$d^{abc}\,W^{+(3),c}(w)$},\; \mbox{$i
  f^{abc}\,W^{+(3),c}(w)$}\rule[-1.4ex]{0pt}{0pt} \\[2pt]
\hline
\rule{0pt}{3.5ex}$W^{+(2),a}(z)\,W^{(3)}(w)$\rule[-1.4ex]{0pt}{0pt} & pole-2 &
\rule{0pt}{3.5ex}\mbox{$P^{a}(w)$}\rule[-1.4ex]{0pt}{0pt} \\[2pt]
\hline
\rule{0pt}{3.5ex}$W^{-(2),a}(z)\,W^{(3)}(w)$\rule[-1.4ex]{0pt}{0pt} & pole-2 &
\rule{0pt}{3.5ex}\mbox{$P^{a}(w)$}\rule[-1.4ex]{0pt}{0pt} \\[2pt]
\hline
\rule{0pt}{3.5ex}$W^{+(2),a}(z)\,P^{b}(w)$\rule[-1.4ex]{0pt}{0pt} & pole-2 &
\rule{0pt}{3.5ex}\mbox{$d^{abc}\,P^{c}(w)$}\rule[-1.4ex]{0pt}{0pt} \\[2pt]
\hline
\rule{0pt}{3.5ex}$W^{-(2),0}(z)\,P^{a}(w)$\rule[-1.4ex]{0pt}{0pt} & pole-2 &
\rule{0pt}{3.5ex}\mbox{$P^{a}(w)$}\rule[-1.4ex]{0pt}{0pt} \\[2pt]
\hline
\rule{0pt}{3.5ex}$W^{-(2),a}(z)\,P^{b}(w)$\rule[-1.4ex]{0pt}{0pt} & pole-2 &
\rule{0pt}{3.5ex}\mbox{$d^{abc}\,P^{c}(w)$}\rule[-1.4ex]{0pt}{0pt} \\[2pt]
\hline
\rule{0pt}{3.5ex}$P^{a}(z)\,P^{b}(w)$\rule[-1.4ex]{0pt}{0pt} & pole-3 &
\rule{0pt}{3.5ex}\mbox{$i f^{abc}\,P^{c}(w)$}\rule[-1.4ex]{0pt}{0pt} \\[2pt]
\hline
\rule{0pt}{3.5ex}$W^{+(3),a}(z)\,W^{+(3),0}(w)$\rule[-1.4ex]{0pt}{0pt} &
pole-3 &
\rule{0pt}{3.5ex}\mbox{$P^{a}(w)$},\; \mbox{$W^{+(3),a}(w)$},\;
  \mbox{$W^{-(3),a}(w)$}\rule[-1.4ex]{0pt}{0pt} \\[2pt]
\hline
\rule{0pt}{3.5ex}$W^{+(3),a}(z)\,W^{+(3),b}(w)$\rule[-1.4ex]{0pt}{0pt} &
pole-3 &
\rule{0pt}{3.5ex}\mbox{$i f^{abc}\,W^{-(3),c}(w)$},\; \mbox{$i
  f^{abc}\,P^{c}(w)$},\; \mbox{$i
f^{abc}\,W^{+(3),c}(w)$}\rule[-1.4ex]{0pt}{0pt} \\[2.5pt]
\end{longtable}}
\tablecaption{The appearance of the nonsinglet spin-$3$ current.}
% Table 14

%%%%%%%%%%%%%%%%%%%%%%%%%%%%%%%%%%%%%%%%%%%%%%%%%%%%%%%%%%%%%%%%%%
%%%%%%%%%%%%%%%%%%%%%%%%%%%%%%%%%%%%%%%%%%%%%%%%%%%%%%%%%%%%%%%%%%%%
% =========================================================================
% Appendix F: More on the $128$ OPEs
% =========================================================================
\section{\texorpdfstring{ More on the $128$ OPEs}{Singular Pole Expressions of OPEs 1 to 7 and 125}}
\label{app:opes_1_to_16}
%%%%%%%%%%%%%%%%%%%%%%%%%%%%%%%%%%%%%%%%%%%%%%%%%%%%%%%
%%%%%%%%%%%%%%%%%%%%%%%%%%%%%%%%%%%%%%%%%%%%%%%%%%%%%%%

We
present the explicit OPEs for channels
\texttt{\#1}--\texttt{\#7}---describing
the action of the fermionic $SU(M)_{NM}$ current $J_f^a(z)$ on
$(W^{-(2),0},\allowbreak\,
W^{-(2),b},\allowbreak\, G^{\pm(\frac{5}{2}),0},\allowbreak\,
G^{\pm(\frac{5}{2}),b},\allowbreak\,
W^{+(3),0})$---together with channel \texttt{\#125}
($P^a(z)\,P^b(w)$ for poles of
spin $\le 4$, i.e., $\text{pole-}6$ through $\text{pole-}2$,
written with
local coupling constants $c_1, c_2, \dots$ in each OPE, with their explicit rational
$(k, N, M)$
expressions omitted).

In the second-order pole of \texttt{\#125} in~\eqref{eq:appF_ope_125},
$P_{(4)}^c(w)$ denotes the spin-$4$ purely bosonic primary
(continuing $P^c(w) \equiv P_{(3)}^c(w)$),
and $Q^{ab}(w)$ denotes the spin-$3$ purely bosonic 
primary current of~\cite{AhnKang2505,Ahn2011}
(expanded explicitly in~\eqref{eq:appF_Qbos_explicit}).
In
parallel with the spin-$3$  primary $\hat{R}^{+(3),ab}(w)$
of~\eqref{eq:sec5-rhat3p-def}, the
spin-$2$ $(a \leftrightarrow b)$-symmetric and
spin-$3$ $(a \leftrightarrow b)$-antisymmetric purely bosonic
primaries are defined from
the singular poles of $K^a(z)\,K^b(w)$~\cite{Ahn2011} by
{\small
\begin{align}
\bar{Q}_{\mathrm{bos}}^{(2),ab}(w) &\equiv K^a(z)\,K^b(w)\Bigg|_{\text{pole-}2}
  - \frac{2N(k^2-1)(2k+M+N)}{k(2k+M)}\,i f^{abc}\partial J^c(w) \nonumber\\
&\eqop{-} \frac{16N(k^2-1)(2k+M+N)}{(2k+M)\,c_B}\,\delta_{ab} T_B(w)\,, \nonumber\\[2pt]
\bar{Q}_{\mathrm{bos}}^{(3,\mathrm{odd}),ab}(w) &\equiv K^a(z)\,K^b(w)\Bigg|_{\text{pole-}1}
  - \frac{1}{2}\partial\bar{Q}_{\mathrm{bos}}^{(2),ab}(w)
  - \frac{8N(k^2-1)(2k+M+N)}{(2k+M)\,c_B}\,\delta_{ab}\partial T_B(w) \nonumber\\
&\eqop{-} \frac{16N(k^2-1)(2k+M+N)}{k(2k+M)(c_B+2)}\,i f^{abc} T_B J^c(w) \nonumber\\
&\eqop{-} \frac{2N(k^2-1)(2k+M+N)(c_B-10)}{3k(2k+M)(c_B+2)}\,i f^{abc}\partial^2 J^c(w)\,,
\label{eq:appF_Qbos_pole2_defs}
\end{align}}%
where $c_B \equiv c_{\mathrm{boson}}$ is the bosonic coset central
charge~\eqref{eq:2.10}.
Both $\bar{Q}_{\mathrm{bos}}^{(2),ab}(w)$ and $\bar{Q}_{\mathrm{bos}}^{(3,\mathrm{odd}),ab}(w)$ (as well as
$Q^{ab}(w)$) satisfy the primary OPEs
with the stress-energy tensor
$T(z)$ of~\eqref{eq:2.16}
{\small
\begin{align}
  T(z)\,\bar{Q}_{\mathrm{bos}}^{(2),ab}(w) &\mkern-2mu=\mkern-2mu
  %T_B(z)\,\bar{Q}_{\mathrm{bos}}^{(2),ab}(w)
  %\mkern-2mu
  %=\mkern-2mu
  \frac{1}{(z-w)^2}\,2\,\bar{Q}_{\mathrm{bos}}^{(2),ab}(w)
  \mkern-1mu+\mkern-1mu \frac{1}{(z-w)}\,\partial\bar{Q}_{\mathrm{bos}}^{(2),ab}(w)
  \mkern-1mu+\mkern-1mu \cdots\,, \nonumber\\
T(z)\,\bar{Q}_{\mathrm{bos}}^{(3,\mathrm{odd}),ab}(w) &\mkern-2mu=\mkern-2mu
  %T_B(z)\,\bar{Q}_{\mathrm{bos}}^{(3,\mathrm{odd}),ab}(w)
%\mkern-2mu
%=\mkern-2mu
\frac{1}{(z-w)^2}\,3\,\bar{Q}_{\mathrm{bos}}^{(3,\mathrm{odd}),ab}(w)
  \mkern-1mu+\mkern-1mu \frac{1}{(z-w)}\,\partial\bar{Q}_{\mathrm{bos}}^{(3,\mathrm{odd}),ab}(w)
  \mkern-1mu+\mkern-1mu \cdots\,, \nonumber\\
  T(z)\,Q^{ab}(w) &\mkern-2mu=\mkern-2mu
  %T_B(z)\,Q^{ab}(w)
  %\mkern-2mu=\mkern-2mu
  \frac{1}{(z-w)^2}\,3\,Q^{ab}(w)
  \mkern-1mu+\mkern-1mu \frac{1}{(z-w)}\,\partial Q^{ab}(w)
  \mkern-1mu+\mkern-1mu \cdots
\label{eq:appF_T_Qbar_opes}
\end{align}}%
and
$\mathrm{Tr}\bigl(t^a t^b t^{(c} t^d t^e t^{g)}\bigr)$,
$\mathrm{Tr}\bigl(t^a t^{(c} t^{|b|} t^d t^e t^{g)}\bigr)$, and
$\mathrm{Tr}\bigl(t^a t^{(c} t^d t^{|b|} t^e t^{g)}\bigr)$ denote defining-representation $SU(M)$ traces
symmetrized with unit weight over $(c, d, e, g)$ with the vertical-bar-enclosed index $|b|$ held fixed at
its slot and excluded from the symmetrization, as written out in~\eqref{eq:appF_sym6_def} (for $M \ge 6$).

\medskip

The OPEs (\texttt{\#1}--\texttt{\#7} and \texttt{\#125})
are given by

{\small\spaceskip=0.36em\relax\xspaceskip=0.36em\relax\rightskip=0pt plus
10em\relax\emergencystretch=8em\relax\setlength{\lineskiplimit}{2.8pt}\setlength{\lineskip}{3.6pt}\binoppenalty=10000\relpenalty=10000%
\settowidth{\eqhang}{$\displaystyle J_f^a(z)\,W^{-(2),0}(w)\;$}%
{\leftskip=\eqhang\relax
\noindent\hspace*{-\eqhang}\makebox[\eqhang][r]{$\displaystyle J_f^a(z)\,W^{-(2),0}(w)\;$}$\displaystyle
=\;\frac{1}{(z-w)^{2}}\Bigl[c_{1}\,J^{a}$ $\displaystyle +\mskip4mu c_{2}\,J_f^{a}\Bigr](w)$
$\displaystyle +\mskip4mu \frac{1}{(z-w)}\Bigl[c_{3}\,K^{a}$
$\displaystyle +\mskip4mu c_{4}\,W^{+(2),a}$
$\displaystyle +\mskip4mu c_{5}\,W^{-(2),a}\Bigr](w)$ $+ \cdots\,.$\appendeqnum{eq:appF_ope_1}\par
}\vspace{4pt}}

{\small\spaceskip=0.36em\relax\xspaceskip=0.36em\relax\rightskip=0pt plus
10em\relax\emergencystretch=8em\relax\setlength{\lineskiplimit}{2.8pt}\setlength{\lineskip}{3.6pt}\binoppenalty=10000\relpenalty=10000%
\settowidth{\eqhang}{$\displaystyle J_f^a(z)\,W^{-(2),b}(w)\;$}%
{\leftskip=\eqhang\relax
\noindent\hspace*{-\eqhang}\makebox[\eqhang][r]{$\displaystyle J_f^a(z)\,W^{-(2),b}(w)\;$}$\displaystyle
=\;\frac{1}{(z-w)^{2}}\Bigl[c_{1}\,\delta_{ab}\,K$
$\displaystyle +\mskip4mu c_{2}\,d^{abc}\,J^{c}$
$\displaystyle +\mskip4mu c_{3}\,d^{abc}\,J_f^{c}\Bigr](w)$
$\displaystyle +\mskip4mu \frac{1}{(z-w)}\Bigl[c_{4}\,d^{abc}\,K^{c}$
$\displaystyle +\mskip4mu c_{5}\,i f^{abc}\,K^{c}$
$\displaystyle +\mskip4mu c_{6}\,d^{abc}\,W^{+(2),c}$
$\displaystyle +\mskip4mu c_{7}\,i f^{abc}\,W^{+(2),c}$
$\displaystyle +\mskip4mu c_{8}\,d^{abc}\,W^{-(2),c}$
$\displaystyle +\mskip4mu c_{9}\,i f^{abc}\,W^{-(2),c}$
$\displaystyle +\mskip4mu c_{10}\,R^{-(2),ab}\Bigr](w)$ $+ \cdots\,.$\appendeqnum{eq:appF_ope_2}\par
}\vspace{4pt}}

{\small\spaceskip=0.36em\relax\xspaceskip=0.36em\relax\rightskip=0pt plus
10em\relax\emergencystretch=8em\relax\setlength{\lineskiplimit}{2.8pt}\setlength{\lineskip}{3.6pt}\binoppenalty=10000\relpenalty=10000%
\settowidth{\eqhang}{$\displaystyle J_f^a(z)\,G^{+(\frac{5}{2}),0}(w)\;$}%
{\leftskip=\eqhang\relax
\noindent\hspace*{-\eqhang}\makebox[\eqhang][r]{$\displaystyle
J_f^a(z)\,G^{+(\frac{5}{2}),0}(w)\;$}$\displaystyle =\;\frac{1}{(z-w)^{2}}\,c_{1}\,G^{+,a}(w)$
$\displaystyle +\mskip4mu \frac{1}{(z-w)}\Bigl[c_{2}\,V^{+(\frac{5}{2}),a}$
$\displaystyle +\mskip4mu c_{3}\,\hat{V}^{+(\frac{5}{2}),a}\Bigr](w)$
$+ \cdots\,.$\appendeqnum{eq:appF_ope_3}\par
}\vspace{4pt}}

{\small\spaceskip=0.36em\relax\xspaceskip=0.36em\relax\rightskip=0pt plus
10em\relax\emergencystretch=8em\relax\setlength{\lineskiplimit}{2.8pt}\setlength{\lineskip}{3.6pt}\binoppenalty=10000\relpenalty=10000%
\settowidth{\eqhang}{$\displaystyle J_f^a(z)\,G^{-(\frac{5}{2}),0}(w)\;$}%
{\leftskip=\eqhang\relax
\noindent\hspace*{-\eqhang}\makebox[\eqhang][r]{$\displaystyle
J_f^a(z)\,G^{-(\frac{5}{2}),0}(w)\;$}$\displaystyle =\;\frac{1}{(z-w)^{2}}\,c_{1}\,G^{-,a}(w)$
$\displaystyle +\mskip4mu \frac{1}{(z-w)}\Bigl[c_{2}\,V^{-(\frac{5}{2}),a}$
$\displaystyle +\mskip4mu c_{3}\,\hat{V}^{-(\frac{5}{2}),a}\Bigr](w)$
$+ \cdots\,.$\appendeqnum{eq:appF_ope_4}\par
}\vspace{4pt}}

{\small\spaceskip=0.36em\relax\xspaceskip=0.36em\relax\rightskip=0pt plus
10em\relax\emergencystretch=8em\relax\setlength{\lineskiplimit}{2.8pt}\setlength{\lineskip}{3.6pt}\binoppenalty=10000\relpenalty=10000%
\settowidth{\eqhang}{$\displaystyle J_f^a(z)\,G^{+(\frac{5}{2}),b}(w)\;$}%
{\leftskip=\eqhang\relax
\noindent\hspace*{-\eqhang}\makebox[\eqhang][r]{$\displaystyle
J_f^a(z)\,G^{+(\frac{5}{2}),b}(w)\;$}$\displaystyle
=\;\frac{1}{(z-w)^{2}}\Bigl[c_{1}\,\delta_{ab}\,G^+$
$\displaystyle +\mskip4mu c_{2}\,d^{abc}\,G^{+,c}$
$\displaystyle +\mskip4mu c_{3}\,i f^{abc}\,G^{+,c}\Bigr](w)$
$\displaystyle +\mskip4mu \frac{1}{(z-w)}\Bigl[c_{4}\,\delta_{ab}\,G^{+(\frac{5}{2}),0}$
$\displaystyle +\mskip4mu c_{5}\,\delta_{ab}\,\partial G^+$
$\displaystyle +\mskip4mu c_{6}\,d^{abc}\,G^{+(\frac{5}{2}),c}$
$\displaystyle +\mskip4mu c_{7}\,i f^{abc}\,G^{+(\frac{5}{2}),c}$
$\displaystyle +\mskip4mu c_{8}\,d^{abc}\,V^{+(\frac{5}{2}),c}$
$\displaystyle +\mskip4mu c_{9}\,i f^{abc}\,V^{+(\frac{5}{2}),c}$
$\displaystyle +\mskip4mu c_{10}\,d^{abc}\,\hat{V}^{+(\frac{5}{2}),c}$
$\displaystyle +\mskip4mu c_{11}\,i f^{abc}\,\hat{V}^{+(\frac{5}{2}),c}$
$\displaystyle +\mskip4mu c_{12}\,d^{abc}\,\partial G^{+,c}$
$\displaystyle +\mskip4mu c_{13}\,i f^{abc}\,\partial G^{+,c}$
$\displaystyle +\mskip4mu c_{14}\,R^{+(\frac{5}{2}),[ab]}$
$\displaystyle +\mskip4mu c_{15}\,\delta_{ab}\,J^c G^{+,c}$
$\displaystyle +\mskip4mu c_{16}\,J^a G^{+,b}$
$\displaystyle +\mskip4mu c_{17}\,J^b G^{+,a}$
$\displaystyle +\mskip4mu c_{18}\,i f^{abc}\,K G^{+,c}$
$\displaystyle +\mskip4mu c_{19}\,d^{abc}\,J^{c} G^{+}$
$\displaystyle +\mskip4mu c_{20}\,i f^{abc}\,J^{c} G^{+}$
$\displaystyle +\mskip4mu c_{21}\,i f^{abc}\,J_f^{c} G^{+}$
$\displaystyle +\mskip4mu c_{22}\,d^{ace} d^{ebd}\,J^c G^{+,d}$
$\displaystyle +\mskip4mu c_{23}\,i d^{ace} f^{ebd}\,J^c G^{+,d}$
$\displaystyle +\mskip4mu c_{24}\,i d^{ace} f^{ebd}\,J_f^c G^{+,d}$
$\displaystyle +\mskip4mu c_{25}\,i f^{ace} d^{ebd}\,J^c G^{+,d}$
$\displaystyle +\mskip4mu c_{26}\,i f^{ace} d^{ebd}\,J_f^c G^{+,d}$
$\displaystyle +\mskip4mu c_{27}\,f^{ace} f^{ebd}\,J_f^c G^{+,d}\Bigr](w)$
$+ \cdots\,.$\appendeqnum{eq:appF_ope_5}\par
}\vspace{4pt}}

{\small\spaceskip=0.36em\relax\xspaceskip=0.36em\relax\rightskip=0pt plus
10em\relax\emergencystretch=8em\relax\setlength{\lineskiplimit}{2.8pt}\setlength{\lineskip}{3.6pt}\binoppenalty=10000\relpenalty=10000%
\settowidth{\eqhang}{$\displaystyle J_f^a(z)\,G^{-(\frac{5}{2}),b}(w)\;$}%
{\leftskip=\eqhang\relax
\noindent\hspace*{-\eqhang}\makebox[\eqhang][r]{$\displaystyle
J_f^a(z)\,G^{-(\frac{5}{2}),b}(w)\;$}$\displaystyle
=\;\frac{1}{(z-w)^{2}}\Bigl[c_{1}\,\delta_{ab}\,G^-$
$\displaystyle +\mskip4mu c_{2}\,d^{abc}\,G^{-,c}$
$\displaystyle +\mskip4mu c_{3}\,i f^{abc}\,G^{-,c}\Bigr](w)$
$\displaystyle +\mskip4mu \frac{1}{(z-w)}\Bigl[c_{4}\,\delta_{ab}\,G^{-(\frac{5}{2}),0}$
$\displaystyle +\mskip4mu c_{5}\,\delta_{ab}\,\partial G^-$
$\displaystyle +\mskip4mu c_{6}\,d^{abc}\,G^{-(\frac{5}{2}),c}$
$\displaystyle +\mskip4mu c_{7}\,i f^{abc}\,G^{-(\frac{5}{2}),c}$
$\displaystyle +\mskip4mu c_{8}\,d^{abc}\,V^{-(\frac{5}{2}),c}$
$\displaystyle +\mskip4mu c_{9}\,i f^{abc}\,V^{-(\frac{5}{2}),c}$
$\displaystyle +\mskip4mu c_{10}\,d^{abc}\,\hat{V}^{-(\frac{5}{2}),c}$
$\displaystyle +\mskip4mu c_{11}\,i f^{abc}\,\hat{V}^{-(\frac{5}{2}),c}$
$\displaystyle +\mskip4mu c_{12}\,d^{abc}\,\partial G^{-,c}$
$\displaystyle +\mskip4mu c_{13}\,i f^{abc}\,\partial G^{-,c}$
$\displaystyle +\mskip4mu c_{14}\,R^{-(\frac{5}{2}),ab}$
$\displaystyle +\mskip4mu c_{15}\,\delta_{ab}\,J^c G^{-,c}$
$\displaystyle +\mskip4mu c_{16}\,J^a G^{-,b}$
$\displaystyle +\mskip4mu c_{17}\,J^b G^{-,a}$
$\displaystyle +\mskip4mu c_{18}\,i f^{abc}\,K G^{-,c}$
$\displaystyle +\mskip4mu c_{19}\,d^{abc}\,J^{c} G^{-}$
$\displaystyle +\mskip4mu c_{20}\,i f^{abc}\,J^{c} G^{-}$
$\displaystyle +\mskip4mu c_{21}\,i f^{abc}\,J_f^{c} G^{-}$
$\displaystyle +\mskip4mu c_{22}\,d^{ace} d^{ebd}\,J^c G^{-,d}$
$\displaystyle +\mskip4mu c_{23}\,i d^{ace} f^{ebd}\,J^c G^{-,d}$
$\displaystyle +\mskip4mu c_{24}\,i d^{ace} f^{ebd}\,J_f^c G^{-,d}$
$\displaystyle +\mskip4mu c_{25}\,i f^{ace} d^{ebd}\,J^c G^{-,d}$
$\displaystyle +\mskip4mu c_{26}\,i f^{ace} d^{ebd}\,J_f^c G^{-,d}$
$\displaystyle +\mskip4mu c_{27}\,f^{ace} f^{ebd}\,J_f^c G^{-,d}\Bigr](w)$
$+ \cdots\,.$\appendeqnum{eq:appF_ope_6}\par
}\vspace{4pt}}

{\small\spaceskip=0.36em\relax\xspaceskip=0.36em\relax\rightskip=0pt plus
10em\relax\emergencystretch=8em\relax\setlength{\lineskiplimit}{2.8pt}\setlength{\lineskip}{3.6pt}\binoppenalty=10000\relpenalty=10000%
\settowidth{\eqhang}{$\displaystyle J_f^a(z)\,W^{+(3),0}(w)\;$}%
{\leftskip=\eqhang\relax
\noindent\hspace*{-\eqhang}\makebox[\eqhang][r]{$\displaystyle J_f^a(z)\,W^{+(3),0}(w)\;$}$\displaystyle
=\;\frac{1}{(z-w)^{2}}\Bigl[c_{1}\,K^{a}$
$\displaystyle +\mskip4mu c_{2}\,W^{-(2),a}\Bigr](w)$
$\displaystyle +\mskip4mu \frac{1}{(z-w)}\Bigl[c_{3}\,\partial K^{a}$
$\displaystyle +\mskip4mu c_{4}\,\partial W^{+(2),a}$
$\displaystyle +\mskip4mu c_{5}\,\partial W^{-(2),a}$
$\displaystyle +\mskip4mu c_{6}\,\partial^{2} J_f^{a}$
$\displaystyle +\mskip4mu c_{7}\,G^+ G^{-,a}$ $\displaystyle +\mskip4mu c_{8}\,G^{+,a} G^-$
$\displaystyle +\mskip4mu c_{9}\,i f^{abc}\,J^b W^{+(2),c}$
$\displaystyle +\mskip4mu c_{10}\,d^{abc}\,\partial J^b J_f^c$
$\displaystyle +\mskip4mu c_{11}\,i f^{abc}\,\partial J^b J_f^c$
$\displaystyle +\mskip4mu c_{12}\,(J^c J^c) J_f^a$
$\displaystyle +\mskip4mu c_{13}\,(J^c J_f^c) J^a$
$\displaystyle +\mskip4mu c_{14}\,d^{abe} d^{ecd}\,J^b J^c J_f^d$
$\displaystyle +\mskip4mu c_{15}\,d^{abe} d^{ecd}\,J_f^b J^c J^d$
$\displaystyle +\mskip4mu c_{16}\,i d^{abe} f^{ecd}\,J^b J^c J_f^d$
$\displaystyle +\mskip4mu c_{17}\,J^c R^{-(2),ac}$
$\displaystyle +\mskip4mu c_{18}\,i f^{abc}\,J_f^b K^c\Bigr](w)$
$+ \cdots\,.$\appendeqnum{eq:appF_ope_7}\par
}\vspace{4pt}}

{\small\spaceskip=0.36em\relax\xspaceskip=0.36em\relax\rightskip=0pt plus
10em\relax\emergencystretch=8em\relax\setlength{\lineskiplimit}{2.8pt}\setlength{\lineskip}{3.6pt}\binoppenalty=10000\relpenalty=10000%
\settowidth{\eqhang}{$\displaystyle P^a(z)\,P^b(w)\;$}%
{\leftskip=\eqhang\relax
\noindent\hspace*{-\eqhang}\makebox[\eqhang][r]{$\displaystyle P^a(z)\,P^b(w)\;$}$\displaystyle
=\;\frac{1}{(z-w)^{6}}\,c_{1}\,\delta_{ab}$
$\displaystyle +\mskip4mu \frac{1}{(z-w)^{5}}\,c_{2}\,i f^{abc}\,J^{c}(w)$
$\displaystyle +\mskip4mu \frac{1}{(z-w)^{4}}\Bigl[c_{3}\,\delta_{ab}\,T_B$
$\displaystyle +\mskip4mu c_{4}\,d^{abc}\,K^{c}$
$\displaystyle +\mskip4mu c_{5}\,i f^{abc}\,\partial J^{c}$
$\displaystyle +\mskip4mu c_{6}\,\delta_{ab}\,J^c J^c$
$\displaystyle +\mskip4mu c_{7}\,J^a J^b$
$\displaystyle +\mskip4mu c_{8}\,d^{ace} d^{ebd}\,J^c J^d$
$\displaystyle +\mskip4mu c_{9}\,f^{ace} f^{ebd}\,J^c J^d\Bigr](w)$
$\displaystyle +\mskip4mu \frac{1}{(z-w)^{3}}\Bigl[c_{10}\,\delta_{ab}\,\partial T_B$
$\displaystyle +\mskip4mu c_{11}\,i f^{abc}\,P^{c}$
$\displaystyle +\mskip4mu c_{12}\,d^{abc}\,\partial K^{c}$
$\displaystyle +\mskip4mu c_{13}\,i f^{abc}\,\partial^{2} J^{c}$
$\displaystyle +\mskip4mu c_{14}\,\delta_{ab}\,\partial J^c J^c$
$\displaystyle +\mskip4mu c_{15}\,J^{a} \partial J^{b}$
$\displaystyle +\mskip4mu c_{16}\,J^{b} \partial J^{a}$
$\displaystyle +\mskip4mu c_{17}\,d^{abc} d^{cde}\,\partial J^d J^e$
$\displaystyle +\mskip4mu c_{18}\,f^{abc} f^{cde}\,\partial J^d J^e$
$\displaystyle +\mskip4mu c_{19}\,i f^{abc}\,(J^e J^e) J^c$
$\displaystyle +\mskip4mu c_{20}\,i f^{abc} d^{cdq} d^{qep}\,J^d J^e J^p$
$\displaystyle +\mskip4mu c_{21}\,d^{ace} d^{ebd}\,J^c \partial J^d$
$\displaystyle +\mskip4mu c_{22}\,i d^{acg} f^{gbh} d^{hed}\,J^c J^e J^d$
$\displaystyle +\mskip4mu c_{23}\,i f^{abc}\,T_B J^c$
$\displaystyle +\mskip4mu c_{24}\,i f^{abc} d^{cde}\,J^d K^e$
$\displaystyle +\mskip4mu c_{25}\,i d^{abc} f^{cde}\,J^d K^e$
$\displaystyle +\mskip4mu c_{26}\,i d^{ace} f^{ebd}\,J^c K^d\Bigr](w)$
$\displaystyle +\mskip4mu \frac{1}{(z-w)^{2}}\Bigl[c_{27}\,\delta_{ab}\,W^{(4)}$
$\displaystyle +\mskip4mu c_{28}\,\delta_{ab}\,\partial^{2} T_B$
$\displaystyle +\mskip4mu c_{29}\,d^{abc}\,d^{cde}\,J^d \, P^e$
$\displaystyle +\mskip4mu c_{30}\,d^{abc}\,P_{(4)}^{c}$
$\displaystyle +\mskip4mu c_{31}\,d^{abc}\,\partial P^{c}$
$\displaystyle +\mskip4mu c_{32}\,i f^{abc}\,\partial P^{c}$
$\displaystyle +\mskip4mu c_{33}\,d^{abc}\,\partial^{2} K^{c}$
$\displaystyle +\mskip4mu c_{34}\,i f^{abc}\,\partial^{2} K^{c}$
$\displaystyle +\mskip4mu c_{35}\,d^{abc}\,\partial^{3} J^{c}$
$\displaystyle +\mskip4mu c_{36}\,i f^{abc}\,\partial^{3} J^{c}$
$\displaystyle +\mskip4mu c_{37}\,\partial Q^{ab}$
$\displaystyle +\mskip4mu c_{38}\,\partial Q^{ba}$
$\displaystyle +\mskip4mu c_{39}\,\partial^{2} \bar{Q}_{\mathrm{bos}}^{(2),ab}$
$\displaystyle +\mskip4mu c_{40}\,\partial \bar{Q}_{\mathrm{bos}}^{(3,\mathrm{odd}),ab}$
$\displaystyle +\mskip4mu c_{41}\,\delta_{ab}\,(J^c J^c)(J^d J^d)$
$\displaystyle +\mskip4mu c_{42}\,\delta_{ab}\,\partial(\partial J^c J^c)$
$\displaystyle +\mskip4mu c_{43}\,\delta_{ab} d^{cde}\,\partial(J^c J^d J^e)$
$\displaystyle +\mskip4mu c_{44}\,\delta_{ab}\,\partial J^{c} \partial J^{c}$
$\displaystyle +\mskip4mu c_{45}\,d^{abc}\,(\partial J^d J^d) J^c$
$\displaystyle +\mskip4mu c_{46}\,i f^{abc}\,(\partial J^d J^d) J^c$
$\displaystyle +\mskip4mu c_{47}\,d^{abc} d^{deg}\,(J^d J^e J^g) J^c$
$\displaystyle +\mskip4mu c_{48}\,i f^{abc} d^{deg}\,(J^d J^e J^g) J^c$
$\displaystyle +\mskip4mu c_{49}\,i d^{abc} f^{cde}\,\partial(\partial J^d J^e)$
$\displaystyle +\mskip4mu c_{50}\,f^{abc} f^{cde}\,\partial(\partial J^d J^e)$
$\displaystyle +\mskip4mu c_{51}\,d^{abc}\,\partial \bigl((J^d J^d) J^c\bigr)$
$\displaystyle +\mskip4mu c_{52}\,i f^{abc}\,\partial \bigl((J^d J^d) J^c\bigr)$
$\displaystyle +\mskip4mu c_{53}\,d^{abc} d^{cdg} d^{geh}\,\partial(J^d J^e J^h)$
$\displaystyle +\mskip4mu c_{54}\,i f^{abc} d^{cdg} d^{geh}\,\partial(J^d J^e J^h)$
$\displaystyle +\mskip4mu c_{55}\,d^{abc} d^{cdg} d^{geh}\,J^d J^e \partial J^h$
$\displaystyle +\mskip4mu c_{56}\,i f^{abc} d^{cdg} d^{geh}\,J^d J^e \partial J^h$
$\displaystyle +\mskip4mu c_{57}\,i d^{abc} d^{cdg} f^{geh}\,J^d J^e \partial J^h$
$\displaystyle +\mskip4mu c_{58}\,f^{abc} d^{cdg} f^{geh}\,J^d J^e \partial J^h$
$\displaystyle +\mskip4mu c_{59}\,d^{abc} d^{cdp} d^{peh} d^{hqg}\,J^d J^e (J^q J^g)$
$\displaystyle +\mskip4mu c_{60}\,i f^{abc} d^{cdp} d^{peh} d^{hqg}\,J^d J^e (J^q J^g)$
$\displaystyle +\mskip4mu c_{61}\,\partial(J^{a} \partial J^{b})$
$\displaystyle +\mskip4mu c_{62}\,\partial(J^{b} \partial J^{a})$
$\displaystyle +\mskip4mu c_{63}\,d^{abc} d^{cde}\,\partial(\partial J^d J^e)$
$\displaystyle +\mskip4mu c_{64}\,i f^{abc} d^{cde}\,\partial(\partial J^d J^e)$
$\displaystyle +\mskip4mu c_{65}\,i d^{ace} f^{ebd}\,\partial(J^c \partial J^d)$
$\displaystyle +\mskip4mu c_{66}\,d^{acg} d^{gbh} d^{hed}\,\partial(J^c J^e J^d)$
$\displaystyle +\mskip4mu c_{67}\,i d^{acg} f^{gbh} d^{hed}\,\partial(J^c J^e J^d)$
$\displaystyle +\mskip4mu c_{68}\,f^{acg} f^{gbh} d^{hed}\,\partial(J^c J^e J^d)$
$\displaystyle +\mskip4mu c_{69}\,(J^c J^c) J^a J^b$
$\displaystyle +\mskip4mu c_{70}\,d^{ace} d^{ebd}\,(J^p J^p) J^c J^d$
$\displaystyle +\mskip4mu c_{71}\,i d^{ace} f^{ebd}\,(J^p J^p) J^c J^d$
$\displaystyle +\mskip4mu c_{72}\,f^{ace} f^{ebd}\,(J^p J^p) J^c J^d$
$\displaystyle +\mskip4mu c_{73}\,J^{a} \partial^{2} J^{b}$
$\displaystyle +\mskip4mu c_{74}\,d^{ace} d^{ebd}\,J^{c} \partial^{2} J^{d}$
$\displaystyle +\mskip4mu c_{75}\,i d^{ace} f^{ebd}\,J^{c} \partial^{2} J^{d}$
$\displaystyle +\mskip4mu c_{76}\,f^{ace} f^{ebd}\,J^{c} \partial^{2} J^{d}$
$\displaystyle +\mskip4mu c_{77}\,d^{acg} d^{gbh} d^{hed}\,\partial J^{c} J^{e} J^{d}$
$\displaystyle +\mskip4mu c_{78}\,i d^{acg} f^{gbh} d^{hed}\,\partial J^{c} J^{e} J^{d}$
$\displaystyle +\mskip4mu c_{79}\,f^{acg} f^{gbh} d^{hed}\,\partial J^{c} J^{e} J^{d}$
$\displaystyle +\mskip4mu c_{80}\,d^{bpe} d^{ecd}\,J^{a} J^p J^c J^d$
$\displaystyle +\mskip4mu c_{81}\,d^{ape} d^{ecd}\,J^{b} J^p J^c J^d$
$\displaystyle +\mskip4mu c_{82}\,\delta_{ab}\,T_B^2$
$\displaystyle +\mskip4mu c_{83}\,\delta_{ab}\,T_B J^c J^c$
$\displaystyle +\mskip4mu c_{84}\,\delta_{ab}\,\partial(J^c K^c)$
$\displaystyle +\mskip4mu c_{85}\,\delta_{ab}\,K^{c} K^{c}$
$\displaystyle +\mskip4mu c_{86}\,\delta_{ab}\,K^{c} \partial J^{c}$
$\displaystyle +\mskip4mu c_{87}\,d^{abc}\,T_B K^c$
$\displaystyle +\mskip4mu c_{88}\,d^{abc}\,(J^d K^d) J^c$
$\displaystyle +\mskip4mu c_{89}\,d^{abc} d^{cde}\,K^{d} K^{e}$
$\displaystyle +\mskip4mu c_{90}\,i f^{abc} d^{cde}\,K^{d} K^{e}$
$\displaystyle +\mskip4mu c_{91}\,i d^{abc} f^{cde}\,K^{d} K^{e}$
$\displaystyle +\mskip4mu c_{92}\,f^{abc} f^{cde}\,K^{d} K^{e}$
$\displaystyle +\mskip4mu c_{93}\,d^{abc}\,\partial(T_B J^c)$
$\displaystyle +\mskip4mu c_{94}\,i f^{abc}\,\partial(T_B J^c)$
$\displaystyle +\mskip4mu c_{95}\,d^{abc}\,T_B \partial J^c$
$\displaystyle +\mskip4mu c_{96}\,i f^{abc}\,T_B \partial J^c$
$\displaystyle +\mskip4mu c_{97}\,d^{abc} d^{cde}\,T_B J^d J^e$
$\displaystyle +\mskip4mu c_{98}\,i f^{abc} d^{cde}\,T_B J^d J^e$
$\displaystyle +\mskip4mu c_{99}\,i d^{abc} f^{cde}\,\partial(J^d K^e)$
$\displaystyle +\mskip4mu c_{100}\,d^{abc} d^{cdg} d^{geh}\,J^d J^e K^h$
$\displaystyle +\mskip4mu c_{101}\,i d^{abc} d^{cdg} f^{geh}\,J^d J^e K^h$
$\displaystyle +\mskip4mu c_{102}\,f^{abc} d^{cdg} f^{geh}\,J^d J^e K^h$
$\displaystyle +\mskip4mu c_{103}\,d^{abc} f^{cdg} f^{geh}\,J^d J^e K^h$
$\displaystyle +\mskip4mu c_{104}\,i f^{abc} f^{cdg} f^{geh}\,J^d J^e K^h$
$\displaystyle +\mskip4mu c_{105}\,d^{abc} d^{cdg} d^{geh}\,K^d J^e J^h$
$\displaystyle +\mskip4mu c_{106}\,\partial(J^{a} K^{b})$
$\displaystyle +\mskip4mu c_{107}\,\partial(J^{b} K^{a})$
$\displaystyle +\mskip4mu c_{108}\,T_B J^a J^b$
$\displaystyle +\mskip4mu c_{109}\,d^{ace} d^{ebd}\,T_B J^c J^d$
$\displaystyle +\mskip4mu c_{110}\,K^{a} K^{b}$
$\displaystyle +\mskip4mu c_{111}\,K^{a} \partial J^{b}$
$\displaystyle +\mskip4mu c_{112}\,\partial J^{a} K^{b}$
$\displaystyle +\mskip4mu c_{113}\,d^{ace} d^{ebd}\,K^{c} K^{d}$
$\displaystyle +\mskip4mu c_{114}\,d^{ace} d^{ebd}\,K^{c} \partial J^{d}$
$\displaystyle +\mskip4mu c_{115}\,d^{ace} d^{ebd}\,\partial J^{c} K^{d}$
$\displaystyle +\mskip4mu c_{116}\,i d^{ace} f^{ebd}\,K^{c} K^{d}$
$\displaystyle +\mskip4mu c_{117}\,i d^{ace} f^{ebd}\,K^{c} \partial J^{d}$
$\displaystyle +\mskip4mu c_{118}\,i d^{ace} f^{ebd}\,\partial J^{c} K^{d}$
$\displaystyle +\mskip4mu c_{119}\,i f^{ace} d^{ebd}\,K^{c} \partial J^{d}$
$\displaystyle +\mskip4mu c_{120}\,f^{ace} f^{ebd}\,K^{c} \partial J^{d}$
$\displaystyle +\mskip4mu c_{121}\,d^{acg} d^{gbh} d^{hed}\,K^{c} J^{e} J^{d}$
$\displaystyle +\mskip4mu c_{122}\,i d^{acg} f^{gbh} d^{hed}\,K^{c} J^{e} J^{d}$
$\displaystyle +\mskip4mu c_{123}\,f^{acg} f^{gbh} d^{hed}\,K^{c} J^{e} J^{d}$
$\displaystyle +\mskip4mu c_{124}\,\delta_{ab}\,J^{c} P^{c}$
$\displaystyle +\mskip4mu c_{125}\,f^{abc} f^{cde}\,J^{d} P^{e}$
$\displaystyle +\mskip4mu c_{126}\,J^{a} P^{b}$
$\displaystyle +\mskip4mu c_{127}\,J^{b} P^{a}$
$\displaystyle +\mskip4mu c_{128}\,d^{ace} d^{ebd}\,J^{c} P^{d}$
$\displaystyle +\mskip4mu c_{129}\,d^{ace}\,K^c \bar{Q}_{\mathrm{bos}}^{(2),eb}$
$\displaystyle +\mskip4mu c_{130}\,d^{ace}\,\partial J^c \bar{Q}_{\mathrm{bos}}^{(2),eb}$
$\displaystyle +\mskip4mu c_{131}\,d^{ace}\,J^c Q^{eb}$
$\displaystyle +\mskip4mu c_{132}\,d^{ace}\,J^c Q^{be}$
$\displaystyle +\mskip4mu c_{133}\,d^{ace} d^{cpq}\,(J^p J^q) \bar{Q}_{\mathrm{bos}}^{(2),eb}$
$\displaystyle +\mskip4mu c_{134}\,i f^{ace}\,\partial J^c \bar{Q}_{\mathrm{bos}}^{(2),eb}$
$\displaystyle +\mskip4mu c_{135}\,i f^{ace}\,J^c Q^{eb}$
$\displaystyle +\mskip4mu c_{136}\,i f^{ace}\,J^c Q^{be}$
$\displaystyle +\mskip4mu c_{137}\,i f^{ace} d^{cpq}\,(J^p J^q) \bar{Q}_{\mathrm{bos}}^{(2),eb}$
$\displaystyle +\mskip4mu c_{138}\,d^{acg} d^{bdh}\,J^c J^d \bar{Q}_{\mathrm{bos}}^{(2),gh}$
$\displaystyle +\mskip4mu c_{139}\,i d^{acg} f^{bdh}\,J^c J^d \bar{Q}_{\mathrm{bos}}^{(2),gh}$
$\displaystyle +\mskip4mu c_{140}\,d^{bcd}\,J^a J^c K^d$
$\displaystyle +\mskip4mu c_{141}\,d^{acd}\,J^b J^c K^d$
$\displaystyle +\mskip4mu c_{142}\,i f^{bcd}\,J^a J^c K^d$
$\displaystyle +\mskip4mu c_{143}\,(J^a J^c) J^b J^c$
$\displaystyle +\mskip4mu c_{144}\,f^{beg} f^{gcd}\,J^a J^e J^c J^d$
$\displaystyle +\mskip4mu c_{145}\,\mathrm{Tr}\bigl(t^a t^b t^{(c} t^d t^e t^{g)}\bigr) J^c J^d J^e J^g$
$\displaystyle +\mskip4mu c_{146}\,\mathrm{Tr}\bigl(t^a t^{(c} t^{|b|} t^d t^e t^{g)}\bigr) J^c J^d J^e J^g$
$\displaystyle +\mskip4mu c_{147}\,\mathrm{Tr}\bigl(t^a t^{(c} t^d t^{|b|} t^e t^{g)}\bigr) J^c J^d J^e
J^g\Bigr](w)$ $+ \cdots\,.$\appendeqnum{eq:appF_ope_125}\par
}\vspace{4pt}}

\noindent Here the spin-$2$ and spin-$3$ bosonic  primaries
in~\eqref{eq:appF_Qbos_pole2_defs}--\eqref{eq:appF_T_Qbar_opes}
 and the spin-$3$
primary  of~\cite{AhnKang2505,Ahn2011}
are given by\footnote{When (\ref{eq:appF_ope_125}) is expanded 
  in the  bosonic generator basis of Section~\ref{sec:2},
  then the total number of terms is equal to
325 in Table~4.}
{\small\allowdisplaybreaks
\begin{align}
\bar{Q}_{\mathrm{bos}}^{(2),ab}(w) &= \left[\frac{8(k+N)(k+M+N)}{M}
  - \frac{16N(k^2-1)(2k+M+N)}{(2k+M)\,c_B}\right]\delta_{ab} T_B(w) \nonumber\\
&\eqop{-} \frac{4k}{M}\,\delta_{ab} J^c J^c(w)
  + \frac{2k(2k+M+2N)}{2k+M}\,d^{abc} K^c(w) \nonumber\\
&\eqop{-} \frac{2N(2k+M+N)}{k M}\bigl(J^a J^b + J^b J^a\bigr)(w) \nonumber\\
&\eqop{+} \frac{N(4k+M)(2k+M+N)}{(2k+M)^2}\,d^{abe} d^{cde}\,J^c J^d(w) \nonumber\\
&\eqop{-} \frac{N(2k+M+N)}{2k+M}\bigl(d^{ace} d^{bde} + d^{ade} d^{bce}\bigr)J^c J^d(w)\,, \nonumber\\[3pt]
%%%%%%%%%%%%%%%%%%%%%%%%%%%%%%%%%%%%%%%%%%%%%%%%
  \bar{Q}_{\mathrm{bos}}^{(3,\mathrm{odd}),ab}(w) &= \frac{4}{a_1}\,i f^{abc} P^c(w) \nonumber\\
&\eqop{+} \left[\frac{8(k+N)(k+M+N)}{k M}
  - \frac{16N(k^2-1)(2k+M+N)}{k(2k+M)(c_B+2)}\right] i f^{abc} T_B J^c(w) \nonumber\\
&\eqop{-} \frac{N(2k+M+N)}{k(2k+M)}\left[\frac{k^2 M^2 + 24 k^2 + 24 k M + 8 M^2}{3 M(3k+2M)}
  - \frac{8(k^2-1)}{c_B+2}\right] i f^{abc}\partial^2 J^c(w) \nonumber\\
&\eqop{+} \frac{2N(2k+M+N)}{k(2k+M)}\bigl(J^a \partial J^b - J^b \partial J^a\bigr)(w)
  + \frac{k N(2k+M+N)}{(2k+M)(3k+2M)}\,f^{abc} f^{cde}\,\partial J^d J^e(w) \nonumber\\
&\eqop{-} \frac{4(3k^2 + 2k M + 4k N + 2 M N + 2 N^2)}{k M(3k+2M)}\,i f^{abc}\,(J^d J^d) J^c(w) \nonumber\\
&\eqop{+} \frac{2N(2k+M+N)}{(2k+M)(3k+2M)}\,i f^{abc} d^{cdg} d^{geh}\,J^d J^e J^h(w) \nonumber\\
&\eqop{-} \frac{N(2k+M+N)}{(2k+M)^2}\,i\bigl(d^{acg} f^{gbh} - d^{bcg} f^{gah}\bigr) d^{hed}\,J^c J^e J^d(w)
\nonumber\\
&\eqop{+} \frac{2k+M+2N}{k+M}\,i f^{abc} d^{cde}\,J^d K^e(w)
  - \frac{2k+M+2N}{2k+M}\,i\bigl(d^{ace} f^{bde} - d^{bce} f^{ade}\bigr)J^c K^d(w)\,, \nonumber\\[3pt]
%%%%%%%%%%%%%%%%%%%%%%%%%%%%%%%%%%%%%%%%%%%%%%%%%%%%%%%%%
  Q^{ab}(w) &= \frac{N(k+2N)(3k+2M+2N)\,a_1}{6(k+M)(3k+2M)}\Biggl[
  -\,\frac{6(k^2 + 3k M + M^2 + 4)}{k M N}\,J^a K^b \nonumber\\
&\eqop{+} \frac{6(k^3 - 2k^2 M - 3k M^2 - M^3 + 4k + 4M)}{k(k+M)M N}\,J^b K^a \nonumber\\
&\eqop{-} \frac{6k(2k+M)}{(k+M)(k+2M)N}\,\delta_{ab} J^c K^c
  - \frac{3(k^2-4)M}{4k N}\,i f^{abc}\partial K^c \nonumber\\
&\eqop{+} \frac{3(2k+M)^2}{2(k+M)N}\,f^{ace} f^{bde}\,J^c K^d
  - \frac{3M(2k+M)}{4(k+M)N}\bigl(d^{ace} d^{bde} + d^{ade} d^{bce}\bigr)J^c K^d \nonumber\\
&\eqop{-} \frac{3(2k^3 + 2k^2 M + k M^2 + 8k + 8M)}{4k(k+M)N}\bigl(d^{ace} d^{bde} - d^{ade}
d^{bce}\bigr)J^c K^d
\Biggr](w)\,, \label{eq:appF_Qbos_explicit}
\end{align}}
\noindent while in terms $c_{145}$--$c_{147}$ of~\eqref{eq:appF_ope_125}, standard vertical bars $|b|$
inside symmetrization parentheses $(c \cdots g)$ indicate that the index $b$ is held fixed at its
matrix-product position and excluded from the unit-weight symmetrization over the $4! = 24$ permutations
$\pi \in S_4$ of $(c, d, e, g)$ where $S_4$ is a symmetric group
for four indices:
{\small
\begin{align}
t^{(c} t^d t^e t^{g)} &\equiv \frac{1}{24}\sum_{\pi \in S_4} t^{\pi(c)} t^{\pi(d)} t^{\pi(e)} t^{\pi(g)}\,,
&
t^{(c} t^{|b|} t^d t^e t^{g)} &\equiv \frac{1}{24}\sum_{\pi \in S_4} t^{\pi(c)} t^b t^{\pi(d)} t^{\pi(e)}
t^{\pi(g)}\,, \nonumber\\
t^{(c} t^d t^{|b|} t^e t^{g)} &\equiv \frac{1}{24}\sum_{\pi \in S_4} t^{\pi(c)} t^{\pi(d)} t^b t^{\pi(e)}
t^{\pi(g)}\,. && \label{eq:appF_sym6_def}
\end{align}}

%%%%%%%%%%%%%%%%%%%%%%%%%%%%%%%%%%%%%%%%%%%%%%%%%%%%%%%%%%%%%
%%%%%%%%%%%%%%%%%%%%%%%%%%%%%%%%%%%%%%%%%%%%%%%%%%%%%%%%%%%%%
% =========================================================================
% Appendix G: The $98$ previously known OPEs
% =========================================================================
\section{\texorpdfstring{The $98$ previously known OPEs}{The 98 previously known OPEs}}
\label{app:excluded_98_opes}
%%%%%%%%%%%%%%%%%%%%%%%%%%%%%%%%%%%%%%%%%%%%%%%%%%%%%%%%%%%
%%%%%%%%%%%%%%%%%%%%%%%%%%%%%%%%%%%%%%%%%%%%%%%%%%%%%%%%%%%

There are 
exactly $98$ such previously known OPEs
(\texttt{G1}--\texttt{G98} below), consisting of $70$ channels
involving the $\mathcal{N}=2$ superconformal
generators (\texttt{G1}--\texttt{G70}) and
$28$ other cases
(\texttt{G71}--\texttt{G98}); among these $98$ channels, $78$
possess nonvanishing singular poles while
$20$ are identically regular. Combining the $128$
new channels of Section~\ref{sec:6} with the $98$
previously known channels below gives $128 + 98 = 226$
channels.

Every entry below is
evaluated in the exact same canonical independent operator basis as in Section~\ref{sec:6} and
Appendix~\ref{app:opes_1_to_16}.

{\footnotesize\setlength{\extrarowheight}{3.4pt}\renewcommand{\arraystretch}{1.22}
\begin{longtable}{|@{\hspace{3.6pt}}c@{\hspace{3.6pt}}|@{\hspace{3.6pt}}c@{\hspace{3.6pt}}|@{\hspace{5pt}}c@{\hspace{5pt}}|@{\hspace{3.6pt}}c@{\hspace{3.6pt}}|@{\hspace{3.6pt}}c@{\hspace{3.6pt}}|@{\hspace{3.6pt}}c@{\hspace{3.6pt}}|@{\hspace{3.6pt}}c@{\hspace{3.6pt}}|@{\hspace{3.6pt}}c@{\hspace{3.6pt}}|@{\hspace{3.6pt}}c@{\hspace{3.6pt}}|@{\hspace{3.6pt}}c@{\hspace{3.6pt}}|}
\hline
\textbf{\#}\TBstrut & \textbf{The OPE} & \textbf{$q$} & \textbf{pole-6} &
\textbf{pole-5} & \textbf{pole-4} & \textbf{pole-3} & \textbf{pole-2} & \textbf{pole-1} & \textbf{Ref.} \\[2pt]
\hline\hline
\endfirsthead
\hline
\textbf{\#}\TBstrut & \textbf{The OPE} & \textbf{$q$} & \textbf{pole-6} &
\textbf{pole-5} & \textbf{pole-4} & \textbf{pole-3} & \textbf{pole-2} & \textbf{pole-1} & \textbf{Ref.} \\[2pt]
\hline\hline
\endhead
\hline
\endfoot
\multicolumn{10}{|@{\hspace{4pt}}l@{\hspace{4pt}}|}{\TBstrut\textbf{I.\  $(K, G^+, G^-, T) \times
(K, G^+, G^-, T)
    $ }} \\
\hline
\texttt{G1} & $K(z)\,K(w)$ & $0$ & --- & --- & --- & --- & $1$ & $0$ & \eqref{eq:2.18}, \cite{Ahn2107} \\
\texttt{G2} & $K(z)\,G^+(w)$ & $+1$ & --- & --- & --- & --- & $0$ & $1$ & \eqref{eq:2.18}, \cite{Ahn2107} \\
\texttt{G3} & $K(z)\,G^-(w)$ & $-1$ & --- & --- & --- & --- & $0$ & $1$ & \eqref{eq:2.18}, \cite{Ahn2107} \\
\texttt{G4} & $K(z)\,T(w)$ & $0$ & --- & --- & --- & $0$ & $1$ & $0$ & \eqref{eq:2.18}, \cite{Ahn2107} \\
\texttt{G5} & $G^+(z)\,G^+(w)$ & $+2$ & --- & --- & --- & $0$ & $0$ & $0$ & \eqref{eq:2.18}, \cite{Ahn2107} \\
\texttt{G6} & $G^+(z)\,G^-(w)$ & $0$ & --- & --- & --- & $1$ & $1$ & $4^{a}$ & \eqref{eq:2.18}, \cite{Ahn2107} \\
\texttt{G7} & $G^-(z)\,G^-(w)$ & $-2$ & --- & --- & --- & $0$ & $0$ & $0$ & \eqref{eq:2.18}, \cite{Ahn2107} \\
\texttt{G8} & $T(z)\,G^+(w)$ & $+1$ & --- & --- & --- & $0$ & $1$ & $1$ & \eqref{eq:2.18}, \cite{Ahn2107} \\
\texttt{G9} & $T(z)\,G^-(w)$ & $-1$ & --- & --- & --- & $0$ & $1$ & $1$ & \eqref{eq:2.18}, \cite{Ahn2107} \\
\texttt{G10} & $T(z)\,T(w)$ & $0$ & --- & --- & $1$ & $0$ & $1$ & $1$ & \eqref{eq:2.18}, \cite{Ahn2107} \\
\hline
\multicolumn{10}{|@{\hspace{4pt}}l@{\hspace{4pt}}|}{\TBstrut\textbf{
    II.\ $(K, G^+, G^-, T) \times (J^a, K^a, W^{(3)}, P^a)$ }} \\
\hline
\texttt{G11} & $K(z)\,J^a(w)$ & $0$ & --- & --- & --- & --- & $0$ & $0$ & \cite{Ahn2107} \\
\texttt{G12} & $K(z)\,K^a(w)$ & $0$ & --- & --- & --- & $0$ & $0$ & $0$ & \cite{Ahn2107} \\
\texttt{G13} & $K(z)\,W^{(3)}(w)$ & $0$ & --- & --- & $0$ & $0$ & $0$ & $0$ & \cite{Ahn2107} \\
\texttt{G14} & $K(z)\,P^a(w)$ & $0$ & --- & --- & $0$ & $0$ & $0$ & $0$ & \cite{Ahn2107} \\
\texttt{G15} & $G^+(z)\,J^a(w)$ & $+1$ & --- & --- & --- & --- & $0$ & $1$ & \cite{Ahn2107} \\
\texttt{G16} & $G^+(z)\,K^a(w)$ & $+1$ & --- & --- & --- & $0$ & $1$ & $2$ & \eqref{eq:2.22}, \cite{Ahn2107} \\
\texttt{G17} & $G^-(z)\,J^a(w)$ & $-1$ & --- & --- & --- & --- & $0$ & $1$ & \cite{Ahn2107} \\
\texttt{G18} & $G^-(z)\,K^a(w)$ & $-1$ & --- & --- & --- & $0$ & $1$ & $2$ & \eqref{eq:2.22}, \cite{Ahn2107} \\
\texttt{G19} & $T(z)\,J^a(w)$ & $0$ & --- & --- & --- & $0$ & $1$ & $1$ & \cite{Ahn2107,Ahn2011} \\
\texttt{G20} & $T(z)\,K^a(w)$ & $0$ & --- & --- & $0$ & $0$ & $1$ & $1$ &
\cite{Ahn2107,Ahn2011} \\
\texttt{G21} & $T(z)\,W^{(3)}(w)$ & $0$ & --- & $0$ & $0$ & $0$ & $1$ & $1$ &
\cite{Ahn2107,Ahn2011} \\
\texttt{G22} & $T(z)\,P^a(w)$ & $0$ & --- & $0$ & $0$ & $0$ & $1$ & $1$ &
\cite{Ahn2107,Ahn2011} \\
\hline
\multicolumn{10}{|@{\hspace{4pt}}l@{\hspace{4pt}}|}{\TBstrut\textbf{III.\ $(K, G^+, G^-, T) \times (J_f^a, G^{\pm,a}, W^{+(2),a})$ }} \\
\hline
\texttt{G23} & $K(z)\,J_f^a(w)$ & $0$ & --- & --- & --- & --- & $0$ & $0$ & \eqref{eq:2.21}, \cite{Ahn2107} \\
\texttt{G24} & $K(z)\,G^{+,a}(w)$ & $+1$ & --- & --- & --- & --- & $0$ & $1$ & \eqref{eq:2.21}, \cite{Ahn2107} \\
\texttt{G25} & $K(z)\,G^{-,a}(w)$ & $-1$ & --- & --- & --- & --- & $0$ & $1$ & \eqref{eq:2.21}, \cite{Ahn2107} \\
\texttt{G26} & $K(z)\,W^{+(2),a}(w)$ & $0$ & --- & --- & --- & $0$ & $2$ & $0$ & \eqref{eq:2.21}, \cite{Ahn2107} \\
\texttt{G27} & $G^+(z)\,J_f^a(w)$ & $+1$ & --- & --- & --- & --- & $0$ & $1$ & \eqref{eq:2.21}, \cite{Ahn2107} \\
\texttt{G28} & $G^+(z)\,G^{+,a}(w)$ & $+2$ & --- & --- & --- & $0$ & $0$ & $0$ & \eqref{eq:2.21}, \cite{Ahn2107} \\
\texttt{G29} & $G^+(z)\,G^{-,a}(w)$ & $0$ & --- & --- & --- & $0$ & $2$ & $3$ & \eqref{eq:2.21}, \cite{Ahn2107} \\
\texttt{G30} & $G^+(z)\,W^{+(2),a}(w)$ & $+1$ & --- & --- & --- & $0$ & $1$ & $1$ & \eqref{eq:2.21}, \cite{Ahn2107} \\
\texttt{G31} & $G^-(z)\,J_f^a(w)$ & $-1$ & --- & --- & --- & --- & $0$ & $1$ & \eqref{eq:2.21}, \cite{Ahn2107} \\
\texttt{G32} & $G^-(z)\,G^{+,a}(w)$ & $0$ & --- & --- & --- & $0$ & $2$ & $5$ & \eqref{eq:2.21}, \cite{Ahn2107} \\
\texttt{G33} & $G^-(z)\,G^{-,a}(w)$ & $-2$ & --- & --- & --- & $0$ & $0$ & $0$ & \eqref{eq:2.21}, \cite{Ahn2107} \\
\texttt{G34} & $G^-(z)\,W^{+(2),a}(w)$ & $-1$ & --- & --- & --- & $0$ & $1$ & $3$ & \eqref{eq:2.21}, \cite{Ahn2107} \\
\texttt{G35} & $T(z)\,J_f^a(w)$ & $0$ & --- & --- & --- & $0$ & $1$ & $1$ & \eqref{eq:2.21}, \cite{Ahn2107} \\
\texttt{G36} & $T(z)\,G^{+,a}(w)$ & $+1$ & --- & --- & --- & $0$ & $1$ & $1$ & \eqref{eq:2.21}, \cite{Ahn2107} \\
\texttt{G37} & $T(z)\,G^{-,a}(w)$ & $-1$ & --- & --- & --- & $0$ & $1$ & $1$ & \eqref{eq:2.21}, \cite{Ahn2107} \\
\texttt{G38} & $T(z)\,W^{+(2),a}(w)$ & $0$ & --- & --- & $0$ & $0$ & $1$ & $1$ & \eqref{eq:2.21}, \cite{Ahn2107} \\
\hline
\multicolumn{10}{|@{\hspace{4pt}}l@{\hspace{4pt}}|}{\TBstrut\textbf{IV.\ $(K, G^+, G^-, T) \times (W^{-(2),0}, G^{\pm(\frac{5}{2}),0}, W^{+(3),0})$ }} \\
\hline
\texttt{G39} & $K(z)\,W^{-(2),0}(w)$ & $0$ & --- & --- & --- & $0$ & $1$ & $0$ & \eqref{eq:2.25}, \cite{Ahn2107} \\
\texttt{G40} & $K(z)\,G^{+(\frac{5}{2}),0}(w)$ & $+1$ & --- & --- & --- & $0$ & $1$ & $1$ & \eqref{eq:2.25}, \cite{Ahn2107} \\
\texttt{G41} & $K(z)\,G^{-(\frac{5}{2}),0}(w)$ & $-1$ & --- & --- & --- & $0$ & $1$ & $1$ & \eqref{eq:2.25}, \cite{Ahn2107} \\
\texttt{G42} & $K(z)\,W^{+(3),0}(w)$ & $0$ & --- & --- & $0$ & $0$ & $3^{a}$ & $0$ & \eqref{eq:2.25}, \cite{Ahn2107} \\
\texttt{G43} & $G^+(z)\,W^{-(2),0}(w)$ & $+1$ & --- & --- & --- & $0$ & $0$ & $1$ & \eqref{eq:2.25}, \cite{Ahn2107} \\
\texttt{G44} & $G^+(z)\,G^{+(\frac{5}{2}),0}(w)$ & $+2$ & --- & --- & $0$ & $0$ & $0$ & $0$ & \eqref{eq:2.25}, \cite{Ahn2107} \\
\texttt{G45} & $G^+(z)\,G^{-(\frac{5}{2}),0}(w)$ & $0$ & --- & --- & $0$ & $1$ & $1$ & $2$ & \eqref{eq:2.25}, \cite{Ahn2107} \\
\texttt{G46} & $G^+(z)\,W^{+(3),0}(w)$ & $+1$ & --- & --- & $0$ & $1$ & $1$ & $1$ & \eqref{eq:2.25}, \cite{Ahn2107} \\
\texttt{G47} & $G^-(z)\,W^{-(2),0}(w)$ & $-1$ & --- & --- & --- & $0$ & $0$ & $1$ & \eqref{eq:2.25}, \cite{Ahn2107} \\
\texttt{G48} & $G^-(z)\,G^{+(\frac{5}{2}),0}(w)$ & $0$ & --- & --- & $0$ & $1$ & $1$ & $2$ & \eqref{eq:2.25}, \cite{Ahn2107} \\
\texttt{G49} & $G^-(z)\,G^{-(\frac{5}{2}),0}(w)$ & $-2$ & --- & --- & $0$ & $0$ & $0$ & $0$ & \eqref{eq:2.25}, \cite{Ahn2107} \\
\texttt{G50} & $G^-(z)\,W^{+(3),0}(w)$ & $-1$ & --- & --- & $0$ & $1$ & $1$ & $1$ & \eqref{eq:2.25}, \cite{Ahn2107} \\
\texttt{G51} & $T(z)\,W^{-(2),0}(w)$ & $0$ & --- & --- & $0$ & $0$ & $1$ & $1$ & \eqref{eq:2.25}, \cite{Ahn2107} \\
\texttt{G52} & $T(z)\,G^{+(\frac{5}{2}),0}(w)$ & $+1$ & --- & --- & $0$ & $0$ & $1$ & $1$ & \eqref{eq:2.25}, \cite{Ahn2107} \\
\texttt{G53} & $T(z)\,G^{-(\frac{5}{2}),0}(w)$ & $-1$ & --- & --- & $0$ & $0$ & $1$ & $1$ & \eqref{eq:2.25}, \cite{Ahn2107} \\
\texttt{G54} & $T(z)\,W^{+(3),0}(w)$ & $0$ & --- & $0$ & $1$ & $0$ & $1$ & $1$ & \eqref{eq:2.25}, \cite{Ahn2107} \\
\hline
\multicolumn{10}{|@{\hspace{4pt}}l@{\hspace{4pt}}|}{\TBstrut\textbf{V.\ $(K, G^+, G^-, T) \times (W^{-(2),a}, G^{\pm(\frac{5}{2}),a}, W^{+(3),a})$}} \\
\hline
\texttt{G55} & $K(z)\,W^{-(2),a}(w)$ & $0$ & --- & --- & --- & $0$ & $2$ & $0$ & \eqref{eq:2.27}, \cite{Ahn2107} \\
\texttt{G56} & $K(z)\,G^{+(\frac{5}{2}),a}(w)$ & $+1$ & --- & --- & --- & $0$ & $1$ & $1$ & \eqref{eq:2.27}, \cite{Ahn2107} \\
\texttt{G57} & $K(z)\,G^{-(\frac{5}{2}),a}(w)$ & $-1$ & --- & --- & --- & $0$ & $1$ & $1$ & \eqref{eq:2.27}, \cite{Ahn2107} \\
\texttt{G58} & $K(z)\,W^{+(3),a}(w)$ & $0$ & --- & --- & $0$ & $2$ & $5$ & $0$ & \eqref{eq:2.27}, \cite{Ahn2107} \\
\texttt{G59} & $G^+(z)\,W^{-(2),a}(w)$ & $+1$ & --- & --- & --- & $0$ & $0$ & $1$ & \eqref{eq:2.27}, \cite{Ahn2107} \\
\texttt{G60} & $G^+(z)\,G^{+(\frac{5}{2}),a}(w)$ & $+2$ & --- & --- & $0$ & $0$ & $0$ & $0$ & \eqref{eq:2.27}, \cite{Ahn2107} \\
\texttt{G61} & $G^+(z)\,G^{-(\frac{5}{2}),a}(w)$ & $0$ & --- & --- & $0$ & $2$ & $1$ & $4$ & \eqref{eq:2.27}, \cite{Ahn2107} \\
\texttt{G62} & $G^+(z)\,W^{+(3),a}(w)$ & $+1$ & --- & --- & $0$ & $1$ & $1$ & $3$ & \eqref{eq:2.27}, \cite{Ahn2107} \\
\texttt{G63} & $G^-(z)\,W^{-(2),a}(w)$ & $-1$ & --- & --- & --- & $0$ & $0$ & $1$ & \eqref{eq:2.27}, \cite{Ahn2107} \\
\texttt{G64} & $G^-(z)\,G^{+(\frac{5}{2}),a}(w)$ & $0$ & --- & --- & $0$ & $2$ & $1$ & $2$ & \eqref{eq:2.27}, \cite{Ahn2107} \\
\texttt{G65} & $G^-(z)\,G^{-(\frac{5}{2}),a}(w)$ & $-2$ & --- & --- & $0$ & $0$ & $0$ & $0$ & \eqref{eq:2.27}, \cite{Ahn2107} \\
\texttt{G66} & $G^-(z)\,W^{+(3),a}(w)$ & $-1$ & --- & --- & $0$ & $1$ & $1$ & $1$ & \eqref{eq:2.27}, \cite{Ahn2107} \\
\texttt{G67} & $T(z)\,W^{-(2),a}(w)$ & $0$ & --- & --- & $0$ & $0$ & $1$ & $1$ & \eqref{eq:2.27}, \cite{Ahn2107} \\
\texttt{G68} & $T(z)\,G^{+(\frac{5}{2}),a}(w)$ & $+1$ & --- & --- & $0$ & $0$ & $1$ & $1$ & \eqref{eq:2.27}, \cite{Ahn2107} \\
\texttt{G69} & $T(z)\,G^{-(\frac{5}{2}),a}(w)$ & $-1$ & --- & --- & $0$ & $0$ & $1$ & $1$ & \eqref{eq:2.27}, \cite{Ahn2107} \\
\texttt{G70} & $T(z)\,W^{+(3),a}(w)$ & $0$ & --- & $0$ & $2$ & $0$ & $1$ & $1$ & \eqref{eq:2.27}, \cite{Ahn2107} \\
\hline
\multicolumn{10}{|@{\hspace{4pt}}l@{\hspace{4pt}}|}
            {\TBstrut\textbf{VI.}\ Purely bosonic OPEs among
                $(J^a, K^a, W^{(3)}, P^a)$ } \\
\hline
\texttt{G71} & $J^a(z)\,J^b(w)$ & $0$ & --- & --- & --- & --- & $1$ & $1$ & \eqref{eq:2.7}, \cite{Ahn2011} \\
\texttt{G72} & $J^a(z)\,K^b(w)$ & $0$ & --- & --- & --- & $0$ & $0$ & $1$ & \cite{Ahn2011} \\
\texttt{G73} & $J^a(z)\,W^{(3)}(w)$ & $0$ & --- & --- & $0$ & $0$ & $0$ & $0$ & \cite{Ahn2011} \\
\texttt{G74} & $J^a(z)\,P^b(w)$ & $0$ & --- & --- & $0$ & $0$ & $0$ & $1$ & \cite{Ahn2011} \\
\texttt{G75} & $K^a(z)\,K^b(w)$ & $0$ & --- & --- & $1$ & $1$ & $7^{b}$ & $17^{b}$ & \eqref{eq:appF_Qbos_pole2_defs}, \cite{Ahn2011} \\
\texttt{G76} & $K^a(z)\,W^{(3)}(w)$ & $0$ & --- & $0$ & $0$ & $0$ & $1$ & $2$ & \cite{Ahn2011} \\
\texttt{G77} & $K^a(z)\,P^b(w)$ & $0$ & --- & $0$ & $0$ & $1$ & $9^{b}$ & $31$ & \cite{AhnKang2505,Ahn2011} \\
\hline
\hline
\texttt{G78} & $W^{(3)}(z)\,W^{(3)}(w)$ & $0$ & $1$ & $0$ & $2$ & $2$ & $6$ & ---$^\dagger$ & \cite{AhnKang2505,Ahn2011} \\
\texttt{G79} & $W^{(3)}(z)\,P^a(w)$ & $0$ & $0$ & $0$ & $1$ & $2$ & $7$ & ---$^\dagger$ & \cite{AhnKang2505,Ahn2011} \\
\hline
\multicolumn{10}{|@{\hspace{4pt}}l@{\hspace{4pt}}|}
{\TBstrut\textbf{VII.}\ Other remaining cases  } \\
\hline
\texttt{G80} & $J^a(z)\,J_f^b(w)$ & $0$ & --- & --- & --- & --- & $0$ & $0$ & \cite{Ahn2107} \\
\texttt{G81} & $K^a(z)\,J_f^b(w)$ & $0$ & --- & --- & --- & $0$ & $0$ & $0$ & \cite{Ahn2107} \\
\texttt{G82} & $W^{(3)}(z)\,J_f^a(w)$ & $0$ & --- & --- & $0$ & $0$ & $0$ & $0$ & \cite{Ahn2107} \\
\texttt{G83} & $P^a(z)\,J_f^b(w)$ & $0$ & --- & --- & $0$ & $0$ & $0$ & $0$ & \cite{Ahn2107} \\
\texttt{G84} & $J^a(z)\,G^{+,b}(w)$ & $+1$ & --- & --- & --- & --- & $0$ & $3$ & \cite{Ahn2107} \\
\texttt{G85} & $J^a(z)\,G^{-,b}(w)$ & $-1$ & --- & --- & --- & --- & $0$ & $3$ & \cite{Ahn2107} \\
\texttt{G86} & $K^a(z)\,G^{+,b}(w)$ & $+1$ & --- & --- & --- & $0$ & $3$ & $19$ & \cite{Ahn2107} \\
\texttt{G87} & $K^a(z)\,G^{-,b}(w)$ & $-1$ & --- & --- & --- & $0$ & $3$ & $19$ & \cite{Ahn2107} \\
\texttt{G88} & $J_f^a(z)\,J_f^b(w)$ & $0$ & --- & --- & --- & --- & $1$ & $1$ & \eqref{eq:2.15}, \cite{Ahn2107} \\
\texttt{G89} & $J_f^a(z)\,G^{+,b}(w)$ & $+1$ & --- & --- & --- & --- & $0$ & $3$ & \cite{Ahn2107} \\
\texttt{G90} & $J_f^a(z)\,G^{-,b}(w)$ & $-1$ & --- & --- & --- & --- & $0$ & $3$ & \cite{Ahn2107} \\
\texttt{G91} & $J_f^a(z)\,W^{+(2),b}(w)$ & $0$ & --- & --- & --- & $0$ & $4$ & $8$ & \cite{Ahn2107} \\
\texttt{G92} & $G^{+,a}(z)\,G^{+,b}(w)$ & $+2$ & --- & --- & --- & $0$ & $0$ & $0$ & \cite{Ahn2107} \\
\texttt{G93} & $G^{+,a}(z)\,G^{-,b}(w)$ & $0$ & --- & --- & --- & $1$ & $5$ & $15$ & \cite{Ahn2107} \\
\texttt{G94} & $G^{-,a}(z)\,G^{-,b}(w)$ & $-2$ & --- & --- & --- & $0$ & $0$ & $0$ & \cite{Ahn2107} \\
\texttt{G95} & $G^{+,a}(z)\,W^{+(2),b}(w)$ & $+1$ & --- & --- & --- & $0$ & $3$ & $19^{c}$ & \eqref{eq:sec5-seed-gp}, \cite{Ahn2107} \\
\texttt{G96} & $G^{-,a}(z)\,W^{+(2),b}(w)$ & $-1$ & --- & --- & --- & $0$ & $3$ & $4$ & \eqref{eq:sec5-seed-gm}, \cite{Ahn2107} \\
\texttt{G97} & $W^{+(2),a}(z)\,W^{+(2),b}(w)$ & $0$ & --- & --- & $1$ & $2$ & $12$ & $15^{d}$ & \eqref{eq:sec5-seed-ww}, \cite{Ahn2107} \\
\texttt{G98} & $W^{-(2),0}(z)\,W^{-(2),0}(w)$ & $0$ & --- & --- & $1$ & $0$ & $3$ & $3$ & \cite{Ahn2107} \\[4pt]
\end{longtable}}
\vspace{1pt}
\tablecaption{The numbers of operators at each pole with $U(1)$ charge $q$.
 $^\dagger$As in \texttt{\#125}--\texttt{\#128} of Section~\ref{sec:6}, for
  \texttt{G78}--\texttt{G79} ($h_L + h_R = 6$), \text{pole-}1 carries
   spin~$5$ outside the 
spin $\le 4$ scope of this table.
$^{a}$The shifted stress-energy tensor
%In the $7$-dimensional spin-$2$ singlet basis $\{T, T_B, W^{-(2),0}, \partial K,% K^2, J^c J^c,
%J^c J_f^c\}$,
%$T - \frac{1}{2(k+M+N)}(J^c + J_f^c)^2$
in~\eqref{eq:2.18} and~\eqref{eq:2.25} expands into
$T_B$, $W^{-(2),0}$, and $J^c J^c$.
%, giving $4$ terms (with $\partial K$) in \texttt{G6} and $3$ in
%\texttt{G42}.
$^{b}$Spins $\le 3$ in \texttt{G75} and \texttt{G77} are counted in the expanded $T_B$, $J^a$, $K^a$, $W^{(3)}$ and $P^a$ basis.
%matching \text{pole-}4 ($7$) and \text{pole-}3 ($17$) of \texttt{\#125}
%in~\eqref{eq:appF_ope_125}.
%; using $(\bar{Q}_{\mathrm{bos}}^{(2),ab},
%\bar{Q}_{\mathrm{bos}}^{(3,\mathrm{odd}),ab}, Q^{ab})$ of~\eqref{eq:appF_Qbos_po%le2_defs}
%and~\eqref{eq:appF_Qbos_explicit}, \texttt{G75} contracts to $(1, 1, 3, 5)$ and %\texttt{G77} \text{pole-}2 to
%$4$.
$^{c}$The $R^{+(\frac{5}{2}),(ab)}$ is expanded
using~\eqref{eq:sec5-r52p-sym} as in \texttt{\#5} of
Appendix~\ref{app:opes_1_to_16}.
%gives $19$ terms in \texttt{G95}.
%($4$ compact terms
%in~\eqref{eq:sec5-seed-gp}).
$^{d}$The primary $\hat{R}^{+(3),ab}$ comes from~\eqref{eq:sec5-rhat3p-def}.
%gives $15$
%terms in \texttt{G97}.
%($70$ if expanded via~\eqref{eq:sec5-rhat3p-superpartner}).
}

%\medskip

Among the four $\mathcal{N}=2$
multiplets $(1,\frac{3}{2},\frac{3}{2},2)$,
$(1,\frac{3}{2},\frac{3}{2},2)^a$,
$(2,\frac{5}{2},\frac{5}{2},3)$,
and $(2,\frac{5}{2},\frac{5}{2},3)^a$
introduced in Eq.~(1.3) of~\cite{Ahn2107} (see also~\cite{CH1906}),
the seven  super OPEs containing
at least one superspin-$1$ multiplet (\textbf{Class 1}
through \textbf{Class 7}) comprise $100$ component OPEs in total.
The next 
Table~\ref{table_classAG} summarizes how
these $100$ channels partition into $68$ previously known
channels above (\texttt{G1}--\texttt{G10},
\texttt{G23}--\texttt{G70}, and
\texttt{G88}--\texttt{G97}) and $32$
new channels determined in Section~\ref{sec:6}.

{\footnotesize\setlength{\extrarowheight}{3.4pt}\renewcommand{\arraystretch}{1.22}
\begin{longtable}{|@{\hspace{3.4pt}}c@{\hspace{3.4pt}}|@{\hspace{3.4pt}}c@{\hspace{3.4pt}}|@{\hspace{3.4pt}}c@{\hspace{3.4pt}}|@{\hspace{3.4pt}}c@{\hspace{3.4pt}}|@{\hspace{3.4pt}}>{\centering\arraybackslash}p{4.05cm}@{\hspace{3.4pt}}|@{\hspace{3.4pt}}c@{\hspace{3.4pt}}|}
\hline
\textbf{Class}\TBstrut & \textbf{The OPE} & \textbf{The No.} &
\textbf{Sing.+ Reg.} &
\textbf{Channels
%  (Sec.~\ref{sec:6} / App.~\ref{app:excluded_98_opes})
} & \textbf{Ref.} \\[2pt]
\hline\hline
\endfirsthead
\hline
\textbf{Class}\TBstrut & \textbf{The  OPE} &
\textbf{The No.} & \textbf{Sing.+Reg.} &
\textbf{Channels
%  (Sec.~\ref{sec:6} / App.~\ref{app:excluded_98_opes})
} & \textbf{Ref.} \\[2pt]
\hline\hline
\endhead
\hline
\endfoot
\textbf{Class 1} & $(1,\frac{3}{2},\frac{3}{2},2) \times (1,\frac{3}{2},\frac{3}{2},2)$ & $10$ & $8$ + $2$ & \texttt{G1}--\texttt{G10} & \eqref{eq:2.18}, \cite{Ahn2107} \\
\textbf{Class 2} & $(1,\frac{3}{2},\frac{3}{2},2) \times (1,\frac{3}{2},\frac{3}{2},2)^a$ & $16$ & $13$ + $3$ & \texttt{G23}--\texttt{G38} & \eqref{eq:2.21}, \cite{Ahn2107} \\
\textbf{Class 3} & $(1,\frac{3}{2},\frac{3}{2},2) \times (2,\frac{5}{2},\frac{5}{2},3)$ & $16$ & $14$ + $2$ & \texttt{G39}--\texttt{G54} & \eqref{eq:2.25}, \cite{Ahn2107} \\
\textbf{Class 4} & $(1,\frac{3}{2},\frac{3}{2},2) \times (2,\frac{5}{2},\frac{5}{2},3)^a$ & $16$ & $14$ + $2$ & \texttt{G55}--\texttt{G70} & \eqref{eq:2.27}, \cite{Ahn2107} \\
\textbf{Class 5} & $(1,\frac{3}{2},\frac{3}{2},2)^a \times (1,\frac{3}{2},\frac{3}{2},2)^b$ & $10$ & $8$ + $2$ & \texttt{G88}--\texttt{G97} &
Sec.~\ref{sec:5}, \cite{Ahn2107} \\
\hline
\hline
\textbf{Class 6} & $(1,\frac{3}{2},\frac{3}{2},2)^a \times (2,\frac{5}{2},\frac{5}{2},3)$ & $16$ & $16$ + $0$ & \texttt{\#1}, \texttt{\#3}, \texttt{\#4}, \texttt{\#7}, \texttt{\#17}, \texttt{\#19}, \texttt{\#21}, \texttt{\#22}, \texttt{\#25}, \texttt{\#26}, \texttt{\#29}, \texttt{\#33}, \texttt{\#45}, \texttt{\#49}, \texttt{\#50}, \texttt{\#61} & Sec.~\ref{sec:6} (new) \\[3pt]
\hline
\textbf{Class 7} & $(1,\frac{3}{2},\frac{3}{2},2)^a \times (2,\frac{5}{2},\frac{5}{2},3)^b$ & $16$ & $16$ + $0$ & \texttt{\#2}, \texttt{\#5}, \texttt{\#6}, \texttt{\#8}, \texttt{\#18}, \texttt{\#20}, \texttt{\#23}, \texttt{\#24}, \texttt{\#27}, \texttt{\#28}, \texttt{\#30}, \texttt{\#34}, \texttt{\#46}, \texttt{\#51}, \texttt{\#52}, \texttt{\#62} & Sec.~\ref{sec:6} (new) \\[3pt]
\hline
\textbf{Total}\TBstrut & \textbf{All $7$ classes} & $\mathbf{100}$ & $\mathbf{89}$ + $\mathbf{11}$ & \textbf{$68$ of \texttt{G}'s $+$
  $32$ of \texttt{\#}'s} & \cite{Ahn2107}, Sec.~\ref{sec:6} \\[2pt]
\end{longtable}}
\tablecaption{The summary of
  the $100$ superspin-$1$ multiplet OPE channels (\textbf{Class 1--7}: $68$ previously known \protect\texttt{G} channels and $32$ new \protect\texttt{\#} channels) based on Eq.~(1.3) of~\cite{Ahn2107}.
  We also include the trivial cases where the OPEs are regular in the fourth
  column.
  \label{table_classAG}}

%%%%%%%%%%%%%%%%%%%%%%%%%%%%%%%%%%%%%%%%%%%%%%%%%%%%%%%%%%%%%
%%%%%%%%%%%%%%%%%%%%%%%%%%%%%%%%%%%%%%%%%%%%%%%%%%%%%%%%%%%%%%
% References
% =========================================================================
{\small\raggedright
  }

\end{document}